\documentclass[11pt]{article}
\usepackage[margin=1in]{geometry}
\usepackage[T1]{fontenc}
\usepackage{lmodern}
\usepackage{amsmath,amssymb,amsthm,microtype}
\usepackage[colorlinks=true, urlcolor=blue]{hyperref}
\newtheorem{theorem}{Theorem}
\title{Saari's conjecture for four equal masses in the plane}
\author{%
Ayan Mitra\\[4pt]
{\small Center for AstroPhysical Surveys, National Center for Supercomputing Applications,}\\
{\small Urbana, IL 61801, USA}\\
{\small Department of Astronomy, University of Illinois Urbana-Champaign,}\\
{\small Urbana, IL 61801, USA}\\[3pt]
{\small \texttt{ayan@illinois.edu}}\\[12pt]
Phuong M. Cao\\[4pt]
{\small National Center for Supercomputing Applications,}\\
{\small Coordinated Science Laboratory,}\\
{\small University of Illinois Urbana-Champaign, Urbana, IL 61801, USA}\\[3pt]
{\small \texttt{pcao3@illinois.edu}}%
}\date{\today}

\begin{document}
\maketitle

\begin{abstract}
We prove Saari's conjecture for four equal masses in the
planar Newtonian problem. A collision-free solution with
constant moment of inertia about the center of mass is a
relative equilibrium. For a changing shape, the complex
algebraic closure of the distance trajectory has dimension
one, two, or three. The one-dimensional case is excluded
by finite complex collision expansions and the
three-dimensional case by exact velocity exclusions on
real potential levels. In dimension two the planar Gram
identity forces a tangential distance-zero divisor. The
local Newtonian equations exclude each possible limiting
collision graph on that divisor.
\end{abstract}

\begin{theorem}\label{thm:equal-planar-four}
Every collision-free planar Newtonian solution with four
equal positive masses and constant moment of inertia about
the center of mass is a relative equilibrium.
\end{theorem}

The appendices give the exact computational certificates and the local
collision arguments used in the proof.

Saari posed the constant-inertia conjecture for the
Newtonian $n$-body problem~\cite{saari-1970}.
McCord proved the planar equal-mass three-body case~\cite{mccord}.
Moeckel gave a computer-assisted proof for arbitrary positive
masses in the plane and later proved the three-body case in any
dimension~\cite{moeckel-planar,moeckel}.
We use mutual distances and their Gram form as in the reduction
of Albouy and Chenciner~\cite{albouy-chenciner}, and study the complex
algebraic closure of the distance trajectory.

\section{Setup and dimension reduction}

Set the common mass and the gravitational constant to one
and work in the center of mass frame. With $q_i$ the
positions and $r_{ij}=|q_i-q_j|$, put
\[
 I=\sum_i |q_i|^2,\qquad U=\sum_{i<j}r_{ij}^{-1},\qquad
 L=\sum_i q_i\wedge\dot q_i,\qquad
 T=\tfrac12\sum_i |\dot q_i|^2.
\]
We use the bilinear extensions in complex coordinates.
The physical angular momentum is signed. Energy and
Lagrange--Jacobi give that on any constant-inertia orbit
$2T=U$ and $U$ is constant. Every distance is bounded
below by $1/U$, and $I,T$ bound positions and velocities.
Thus the physical orbit is complete. A similarity of
Newtonian solutions permits $I=1$. Sometimes we retain $I$
to display scaling. Write $K=IU^2$ and $J=UL^2$.
By Cauchy--Schwarz, $J\le K$. Equality, together with
constant $I,U,L$, makes the velocity a constant scalar
multiple of simultaneous quarter-turn of the positions,
so the solution is a relative equilibrium. A changing
shape has $0\le J<K$.

Let $d$ be the dimension of the irreducible complex Zariski
closure of the squared-distance trajectory. Adjoining the
signed distances changes the field by a finite extension.
The physical branch uses positive distances. At finite shape
with a nonzero distance, a moving axis along that reference
edge recovers all Cartesian positions algebraically from
the squared distances, up to reflection. Persistent
collinearity gives rigidity by the reflection argument in
Section~\ref{sec:persistent-symmetry}. Since the central
shapes form a finite set at fixed inertia, a changing analytic
shape has a noncollinear, noncentral point. There the Gram
determinant is smooth by rank two, fixing $I$ is transverse to
scaling, and fixing $U$ on the inertia level is regular by
noncentrality. The resulting complex germ has dimension three, and
$1\le d\le3$ for a changing shape.

For the phase lift, the projective velocity incidence
through inertia order 59 has finite fibers over the real
collision-free shape chart. The proof in
Section~\ref{sec:generic-shape-exclusion} excludes
every nonzero projective velocity with zero bilinear kinetic
norm and uses the fact that a positive-dimensional projective
fiber meets this quadric. The projective incidence is proper,
so upper semicontinuity gives finite fibers on a nonempty
Zariski-open subset of the irreducible distance closure
through a physical orbit point. The virial relation recovers
scale up to finite choices. Thus the reduced phase closure
is generically finite over the distance closure, and both
have dimension $d$. Its field carries the rational reduced
Newtonian vector field. Local reconstruction of the physical
rotation uses $L$, and allows us to impose the Newtonian
equations along complex leaves of this field. In particular,
in circular coordinates $q^\pm=q_x\pm\mathrm i q_y$, squared
length is the product of the two circular differences.

\section{Exclusion of dimension three}\label{sec:d3-exclusion}

At unit inertia the real centered planar shape manifold is
$\mathbb{CP}^2$ with the collision lines removed. The
positive potential is proper there. Its critical points are
the central configurations. Albouy's symmetry theorem and
classification give the noncollinear Newtonian list~\cite{albouy-symmetry,albouy}.
The collinear class follows from Moulton's theorem~\cite{moulton}.
Their Morse indices
are zero for the square, one for the concave kite, and two
for the centered equilateral triangle and the collinear
configuration~\cite{huangfu-shen}. The classification and the exact Hessian
checks are given in Sections~\ref{sec:equal-central}
and~\ref{sec:equal-potential-levels}, with the
references there.

The label-permutation group acts transitively on the
components of every regular potential level, including
the regular part of a critical level. Just above the
minimum all components are small spheres around permuted
squares. As the level rises, an index-one or index-two
critical point attaches along a sphere of codimension
at least two in the incoming three-manifold. Removing
disjoint tubular neighborhoods of these spheres leaves
each incoming component connected. The new pieces meet
that remainder, so critical crossings can merge components
and preserve transitivity. On a critical level the regular
part is obtained by deleting the attaching spheres. The
same transitivity holds after deleting the regular
collinear locus, a one-dimensional submanifold of these
three-dimensional levels.

Every potential value strictly above the square minimum is
attained by a nonsquare rectangle at unit inertia. In fact
the ratio $t$ of its half sides gives potential
$2(\sqrt{1+t^2}(1+t^{-1})+1)$ for $0<t\le1$. It equals
the minimum at $t=1$ and tends to infinity as $t\to0$.
Relabeling therefore puts such a rectangle in each
regular noncollinear component. The exact rectangle
certificate in Section~\ref{sec:rectangle-complex}
excludes every nonzero-kinetic complex projective velocity
direction there through order ten by restoring the virial
scale. Order 59 excludes the zero-kinetic directions.

If $d=3$, the orbit closure is an irreducible component
of the complex fixed-potential level. The smooth germ at
each regular noncollinear real shape determines a locally
constant component, so the rectangle in the chosen real
component lies in the orbit closure. The projective inertia
incidence has closed projection in each noncollinear chart,
by properness and the finite Cartesian cover. Orthogonal
invariance identifies these projections on overlaps. Their
union is relatively closed, so it contains the orbit closure
on this open set. The rectangle's empty fiber contradicts $d=3$.

\section{Exclusion of dimension one}\label{sec:d1-exclusion-all-degrees}

On the smooth projective signed-distance curve of a
nonrigid one-dimensional orbit, a finite triangular zero
is necessary. Here are the steps in the all-degree
argument of Section~\ref{sec:finite-multiple-zero-reduced-infinity}.
Distance zeros at shape infinity are impossible by
Section~\ref{sec:equal-mass-infinity-zeros}. At
finite shape the two possible patterns are complementary
nontrue pairs or a nontrue triangle, by
Sections~\ref{sec:finite-complex-limits} and
\ref{sec:degree-eight-coincidence}. If only the
pair pattern occurred, each of the three complementary
potentials would be a positive constant, since it would
have no poles on the complete curve. The leading
infinity equations in the all-degree argument then force
a star at every pole, equality of the three constants,
and cancellation of principal parts in the sum of the
six lengths. The three normalized pair sums therefore
lie on a smooth conic, given by fixed sum and fixed sum
of squares. The planar Gram determinant would make the
product of the three pair discriminants a square on that
conic. The positive branch implies that the finite zeros
of any one discriminant are disjoint from the other two.
At least one of its zeros is simple. This contradicts
the required square and forces a triangle.

At the triangle, the three lengths vanish in the square
root of physical time. The signed leading profile is
cubic-root, golden-ratio, or one of the two independent
profiles, as shown in Section~\ref{sec:simple-finite-zeros}.
The cubic-root profile is incompatible with the physical
kinetic and angular invariants. The other three profiles
lead to exact resultant exclusions after eliminating the
free second position coefficients and the exterior
velocities. The coefficient fields, eliminated variables,
boundary factors, and characteristic-zero certificate
replays are specified in Section~\ref{app:d1-exclusion-all-degrees}
of the appendices. The conclusions hold for all
conserved pairs $K,J$ in the physical range. This
excludes the one-dimensional orbit without a degree bound.

\section{Exclusion of algebraic dimension two}
\label{sec:d2-exclusion}

\subsection{Finite transverse divisors on a phase surface.}
\label{sec:d2-transverse-divisor}
The local exclusions also constrain a complex phase surface
at a divisor reached transversely in finite physical time.
At a smooth point on a local model of the surface, write
the divisor as $z=0$ and the physical-time lifted vector
field as $z^{-m}Y$, where $m\ge0$ and $Y$ is holomorphic
and transverse to $z=0$. Suppose the six signed distances
are holomorphic there, at least one vanishes, and at least
one is nonzero. Use a nonzero reference separation and,
if needed, ramify the transverse arc to make the circular
coordinates single-valued. For $z=u^e$ the order of the
time differential changes from $m$ to $e(m+1)-1$,
so finite physical time persists. The moving frame gives
holomorphic centered coordinates $Q_i$. Their longitudinal components
follow from the squared distances, and the transverse
components have finite squares. A holomorphic branch on
the chosen cover consequently stays bounded.

An integral curve of $Y$ through the divisor is
holomorphic and parametrized locally by $z$. Physical time
on it satisfies $dt=z^m dz/Y(z)$, so $t-t_*$ has order
$m+1$. In reconstructing the inertial positions the rotation
angle satisfies
\[
 d\theta=\frac{L}{I}\,dt-\frac1I\sum_i Q_i\wedge dQ_i .
\]
The right-hand side is holomorphic along this curve.
Consequently its physical positions are bounded and admit
convergent Puiseux expansions in $t-t_*$. The conserved
pair is the physical one of the parent orbit, with $K\ge54$
and $0\le J<K$. The local finite-time exclusion in
Section~\ref{sec:local-finite-collision} therefore
leaves only a pair of disjoint nontrue zeros. Its two signed lengths
vanish to the same order $(m+1)/2$ in $z$, so $m$ is
odd. With unit masses, if $\beta$ is the first length
coefficient in $\sqrt{t-t_*}$, constancy of potential
gives leading coefficients $\beta,-\beta$ for the pair.
The second length coefficients in
Section~\ref{sec:simple-finite-zeros} give
\[
 \lim\left(\frac1{r_e}+\frac1{r_f}\right)
     =-\frac{16}{3\beta^4}.
\]
This follows by dividing the term $16(t-t_*)/(3\beta^2)$
in the sum of the lengths by their leading product
$-\beta^2(t-t_*)$. In particular the regular exterior
contribution to the potential fixes $\beta^4$ at such
points.

On a birational model of the reduced phase field, the vanishing
orders are both one and $m=1$. To see this, use a nonzero reference
edge to compute the reduced coordinates along the transverse arc.
The analyticity argument of Section~\ref{sec:simple-finite-zeros}
makes the inertial positions and signed distances analytic in
$\tau=\sqrt{t-t_*}$. Its local proof uses the Newtonian equations
for the two pairs and their centers. Thus the velocities are
meromorphic in $\tau$, and the reduced state coordinates are
meromorphic as well, using the reference edge's nonzero limit.
Every rational function of the reduced phase field is then
meromorphic in $\tau$ along a generic transverse arc on which
its denominator is not identically zero. Choose such an arc
at a generic point of the divisor for a rational uniformizer
of its valuation. Its restriction has order one in $z$ and
positive integer order in $\tau$. Since $\tau$ has order
$(m+1)/2$ in $z$, this forces $(m+1)/2=1$. This order statement
uses a birational model, so the uniformizer belongs to the
phase field before any additional ramified cover. These
arguments apply to transverse divisors with the displayed
finite physical-time integral.

\subsection{Continuation of divided coefficients.}
\label{sec:d2-coefficient-continuation}
Near a generic point of a tangential divisor, choose local
coordinates $(z,w)$ with $D(z)=0$ and $X=z^{-m}D$ for the
physical-time field $X$. Here $D=a(z,w)\partial_w$ with
$a$ nonvanishing. Keeping $z$ fixed, set
\[
 \xi(z,w)=\int_0^w\frac{ds}{a(z,s)}.
\]
The map $(z,w)\mapsto(z,\xi)$ is holomorphically invertible
since $\partial_w\xi=1/a$. It gives $D=\partial_\xi$ and
$X=z^{-m}\partial_\xi$ exactly, so taking $D$ derivatives
preserves the coefficient expansion at every order in $z$.
Let $q=\sum_{j\ge0}z^j q_j(\xi)$ be the vector of position
components after division by their known powers of $z$.
Suppose the equations through order $N$ have the form
\[
 \partial_\xi^2q=F(z,\xi,q)+O(z^{N+1}),
\]
where the force coefficients of $F$ are holomorphic near the
continued leading solution $q_0$ on the chosen branches of
the nonzero leading lengths. In particular any omitted
exterior terms must enter strictly above order $N$.
For $1\le j\le N$ the coefficient equation is
\[
 q_j''=\partial_qF(0,\xi,q_0)\,q_j+f_j(\xi),
\]
where $f_j$ depends on coefficients of lower order. This
follows by Taylor expansion since each $q_j$ with $j>0$
first occurs at $z^j$. These linear equations continue the
coefficients along any path on which $q_0$, the force
coefficients, and the internal length branches are regular.
When the forces start at positive order, the matrix term
vanishes and each step is two integrations of a known source.
The identity theorem carries identities of the germs along
every common continuation. In particular a potential
identity holds on a punctured neighborhood of a target
where its exterior term has a pole, while the continued
interior coefficients are holomorphic at the target.

The first exterior reciprocal coefficient after removing
its known power of $z$ depends only on the leading exterior
square. When two such reciprocals have opposite signs and
their squares agree through order $e-1$, their order-$e$
sum is, up to sign, the order-$e$ difference of the squares
times $-1/(2P_0^{3/2})$, with $P_0$ their common leading
square. This is the derivative of $P^{-1/2}$ at $P_0$.
Thus a common position correction does not enter that
first difference.

\subsection{Noncontracted finite binary divisors are transverse.}
\label{sec:d2-tangent-binaries}
Suppose that at a generic point of an algebraic divisor on a
phase surface the distances are finite, the only zeros are
two disjoint nontrue binary distances, and the signed-distance
image of the divisor is a curve. Then the physical-time vector
field, with its pole removed, is transverse at a generic point.
The hypothesis on the image means that at least one limiting
exterior distance varies. This statement holds at every
physical conserved pair.

Use a smooth model and suppose that the pole-removed field is
tangent. At a generic point it is holomorphic and nonzero.
A holomorphic flow box has a local coordinate $z$ with the
divisor at $z=0$ and $z$ constant along that field. The physical
derivative has the form $X=z^{-m}D$, where $D=a(z,w)\partial_w$
and $a(0,w)\ne0$. The field $X$ must have a pole: if it were
holomorphic, reconstruction of the rotation using $I=1$
would give bounded inertial derivatives of the bounded shape,
while the unique binary force in a nonvanishing circular
component diverges. Thus $m>0$. The rotation reconstructed
for $D$ has holomorphic coefficients, since its angular
equation is $D\theta=z^mL-\sum_i Q_i\wedge DQ_i$ in the
moving frame. Solving in the flow box gives holomorphic
inertial circular components. Here one can choose a nonzero
exterior reference edge throughout a neighborhood.

The signed binary distances are $z^n b_1,z^n b_2$ for an
integer $n>0$. In fact the potential poles must cancel, so
the orders agree and $b_2=-b_1$ on the divisor. Write
$\beta=b_1(0,w)\ne0$ and $S_j=b_j^2$. For each binary the
large relative circular component is holomorphic and
nonzero at $z=0$. Divide the small component by $z^{2n}$.
Denote the resulting two holomorphic components by $H_j,G_j$,
so $H_jG_j=S_j$.

Since $D(z)=0$, the inertial equations for $D^2$ are Newton's
equations multiplied by $z^{2m}$. The common internal force
multiplier for $H_j,G_j$ is
\[
 A_j=-2z^{\delta}b_j^{-3},\qquad \delta=2m-3n.
\]
The errors from exterior forces have order at least
$2m-2n=\delta+n$, even in the divided small component.
The large equation first gives $\delta\ge0$, because its
nonzero large component could not otherwise balance the
unique divergent internal term. The center separation $W$
has $D^2W=O(z^{2m})$. At $z=0$, in a time coordinate $\xi$
for $D|_{z=0}$, its components are affine and have product
one by inertia. They are both constant. A constant rotation
normalizes them to $(1,1)$. Let $h,k$ be the limiting large
components at that rotation. They are algebraic functions
on the normalization of the divisor, up to passing to a
finite cover. Indeed their values are the ratios of the
large components to the corresponding component of $W$ in
any algebraic reference frame. They cannot both be constant,
as all four finite exterior distances are fixed by their
values and their local signs.

For a product of two functions satisfying $D^2 f=A_j f$,
$D^2 g=A_j g$, the third derivative of the product is
$4A_jD(fg)+2(DA_j)fg$. With the exterior-force errors above
and $S_j=b_j^2$, this gives
\[
 D^3 S_j=A_j D S_j+O(z^{\delta+n}).
\]
The identity uses $DA_j=-(3/2)A_j DS_j/S_j$ and remains
valid to the indicated order because $D$ preserves powers
of $z$. The potential equation gives $S_1-S_2=O(z^n)$.
Consequently, writing $B=S_1(0,w)=S_2(0,w)=\beta^2$,
\[
 D^3(S_1-S_2)=-4z^{\delta}\beta^{-3}\partial_\xi B
                   +O(z^{\delta+1}).
\]
In particular $\delta<n$ would give $\partial_\xi B=0$.

If $\delta=0$, at the divisor each pair of large and divided
small components has the common nonzero product $B$ and
satisfies the oscillator equations with respective
multipliers $-2\beta^{-3}$ and $2\beta^{-3}$. For a pair
$(h,B/h)$ with constant $B$, adding their second logarithmic
derivative identities gives $(\partial_\xi\log h)^2=-2\beta^{-3}$.
The other pair gives $(\partial_\xi\log k)^2=2\beta^{-3}$.
Thus $dk/k=\pm\mathrm i\,dh/h$. These meromorphic forms
extend on the complete normalization of a finite cover of
the divisor. Each nonconstant meromorphic function has a
zero or pole, where the residue of its logarithmic derivative
is a nonzero integer. An imaginary ratio of these residues
is impossible. This eliminates $\delta=0$.

If $\delta>0$, all four limiting large and divided small
components are affine in $\xi$. Their common product $B$ is
a polynomial of degree at most two. A constant nonzero
product of affine factors makes all the factors constant.
Since $h,k$ cannot both be constant, this eliminates
$0<\delta<n$. For $\delta\ge n$, let $U_{\rm ext}$ be the
limiting exterior potential. The potential equation gives
\[
 \left.z^{-n}(S_1-S_2)\right|_{z=0}=-2\beta^3(U-U_{\rm ext}).
\]
Its third $\xi$ derivative is $-4\beta^{-3}\partial_\xi B$
if $\delta=n$ and zero if $\delta>n$. In either case the
right-hand side is holomorphic on every local branch at
each finite $\xi$ with $B(\xi)\ne0$. In particular an
uncanceled pole of $U_{\rm ext}$ at such a point is impossible.
These are identities in the chosen flow-box coordinate.
At least one of $h,k$ is nonconstant affine in $\xi$ and
is algebraic on the divisor in the frame of $W$.
Solving for $\xi$ makes it algebraic there as well. The
divided product $B$ is polynomial in this gauge and the
limiting exterior lengths are square roots of polynomials.

For the same-axis orientation the exterior squares are the
four linear functions $1\pm(h+k)/2,1\pm(h-k)/2$. If both
$h+k$ and $h-k$ vary, the two preimages of $\{2,-2\}$ for
each cannot all lie among the at most two roots of $B$.
Equality of those pairs of preimages would give
$h+k=\pm(h-k)$, making one large component identically zero.
If one of $h+k,h-k$ is constant $c\ne0$, the roots of $h,k$
are distinct, and $B$ is proportional to $hk$. The variable
sum or difference takes the values $\pm c$ at those roots,
whereas $c\ne\pm2$ since no exterior square is identically
zero. If the constant is zero, the common root of $h,k$
is a root of $B$ and the variable sum or difference is
zero there, leaving at most one other root of $B$.
In all cases some exterior square vanishes at a finite
point with $B\ne0$. Two distinct exterior squares can vanish
at the same point only if $h=0$ or $k=0$, where $B=0$.
Thus the reciprocal pole at the chosen point is uncanceled.

For opposite axes, the exterior squares are
$(1\pm h/2)(1\pm k/2)$. If $h,k$ both vary and have distinct
roots, $B$ is proportional to $hk$, and at least one of the
two points $h=\pm2$ is not a root of $B$. If $h,k$ have a
common root, at most one of those two points can be the
additional root of $B$. If just one large component varies,
$B$ is proportional to it, so either value $\pm2$ of that
component is permitted for this argument. At the chosen
point neither large component vanishes. If both a plus and
a minus circular factor vanish, the only exterior product
having two zero factors gives the strongest reciprocal pole.
If only one factor vanishes, the two leading reciprocal
coefficients cannot cancel: the two nonzero factors from
the other component have distinct values. All opposite-axis
cases give an uncanceled pole away from $B=0$, again a
contradiction. Therefore a finite disjoint nontrue binary
divisor with a curve as its distance image is transverse.

\subsection{A tangential disjoint binary divisor with one true pair.}
\label{sec:d2-tangent-mixed}
Suppose exactly two disjoint distances vanish at a finite
tangential divisor, one at a true coincidence and one at a
nontrue coincidence, and its distance image is a curve.
We show this is impossible by comparing the first nonzero
exterior potential after cancellation of its limit.

The force and product identities of
Section~\ref{sec:d2-tangent-binaries} apply with the following
change to the true pair. Divide its two circular components
by their respective orders, say $z^a$ and $z^{2n-a}$ with
$0<a<2n$. Their divided product is again $S_j$, and the
exterior-force errors have order at least $\delta+n$.
The inertial center difference at the divisor is still
constant with product one. After setting it to $(1,1)$,
the nonvanishing component $h$ of the nontrue pair varies,
since the exterior squared distances are $1\pm h/2$,
each occurring twice. The divided products have the same
third derivative comparison as before. For $\delta=0$,
$B$ and $\beta$ are constant in the flow box. The leading
divided components of either pair are then algebraic on a
finite cover of the divisor. To see this for a divided
component of order $a$, take its $n$th power and divide by
the $a$th power of the leading signed length coefficient.
This ratio is unchanged under a change of local defining
function, so it can be computed with a rational uniformizer
and the algebraic frame normalized by the limiting center
components. Since $\beta$ is constant, the divided component
itself is algebraic after a finite extension. The conflicting
logarithmic residues again eliminate $\delta=0$. For
$0<\delta<n$ the constant product of affine limits conflicts
with the variation of $h$. Thus $\delta\ge n$ and all divided
leading components are affine, with $B$ a nonconstant
polynomial of degree at most two divisible by $h$.

In this case the limiting exterior potential has the form
\[
 U_{\rm ext}=\frac{c_+}{\sqrt{1+h/2}}+\frac{c_-}{\sqrt{1-h/2}},
 \qquad c_+,c_-\in\{0,2,-2\}.
\]
The third derivative identity for $-2\beta^3(U-U_{\rm ext})$
has its right-hand side in the field generated by $\xi$ and
$\sqrt B$. The square classes of $1+h/2$ and $1-h/2$ are
independent over that field. Indeed their simple roots are
distinct, and if $B$ is not a square its square class cannot
be a product of these classes: it has a simple root at
$h=0$. Flipping the two exterior square roots independently
therefore forces each active term
$B^{3/2}/\sqrt{1\pm h/2}$ to have third derivative zero.
Such a term would be a polynomial in $\xi$ of degree at
most two. Its square has odd order at $h=0$ when that root
of $B$ is simple. If that root is double, the square has
a simple pole at the relevant exterior root. Both are
impossible for the square of a polynomial. Hence $c_+=c_-=0$.

With $U_{\rm ext}=0$, multiply the third derivative equation
by $\beta^3$ and divide by $\partial_\xi B$. It becomes
\[
 -\tfrac38(\partial_\xi B)^2+\tfrac94 B\partial_\xi^2 B
 =\begin{cases}2/U&\delta=n,\\0&\delta>n.\end{cases}
\]
A quadratic $B$ makes the left side quadratic with leading
coefficient three times the square of its leading coefficient.
Since $B$ varies, it must be affine with nonzero slope. The
zero right-hand side is impossible, so $\delta=n$ and the
pole order is $m=2n$, with $(\partial_\xi B)^2=-16/(3U)$.

To test this candidate, write $e=\min(a,2n-a)$ for the
smaller true-pair component order. Then $0<e\le n$.
At the divisor the signed exterior inverse cubes cancel
pairwise on each nontrue body, since the two true bodies
coincide. The forces on that body from the true pair are
therefore $O(z^e)$, as the position differences of the
true bodies have order at least $e$. For the nontrue
divided small component this improves the exterior error
to $O(z^{2n+e})$, using $2m=4n$. For the true pair both
divided exterior errors already have this order, since
its larger component order is $2n-e$. As a result,
\[
 D^3(S_1-S_2)=-2z^n\bigl(b_1^{-3}D S_1-b_2^{-3}D S_2\bigr)
                  +O(z^{2n+e}).
\]
To obtain the coefficient of $z^{n+e}$ on the right,
only the divided component coefficients through order $e$
are needed. At orders below $n$ these are affine in
$\xi$. At order $n$ their second derivatives are given
by the leading internal force coefficients. Those are
holomorphic near both points $h=\pm2$, because the
nonconstant affine $B$ is proportional to $h$ and is
nonzero there. Thus every needed coefficient admits a
holomorphic continuation in a neighborhood of either
point by the coefficient argument in
Section~\ref{sec:d2-coefficient-continuation}.

In the potential equation
\[
 S_1-S_2=z^n(U-U_{\rm ext}(z,\xi))\,b_1b_2(b_1-b_2)
\]
the exterior contribution has order at least $e$.
Its order-$e$ coefficient must have holomorphic third
derivative near both points $h=\pm2$: at order $n+e$
the multiplier of that coefficient is $-2\beta^3$,
holomorphic and nonzero there, and all other terms use
the just-analyzed coefficients of $b_1,b_2$.
Equivalently any pole of the order-$e$ coefficient,
also after multiplying by $\beta^3$, is impossible.

Take the nontrue large component to be plus. The leading
separation of either nontrue body from the true pair's
center is $(D_s,1)$ with $D_s=1+s h/2$, $s=\pm1$.
The order-$e$ part of the true pair's circular difference
has components $A,C$, at least one nonzero. Its two
opposite exterior reciprocals for this nontrue body have
order-$e$ sum given by a nonzero constant multiple of
$(A+D_s C)/D_s^{3/2}$. This follows by expanding the
inverse square root at the two separation vectors
obtained by adding and subtracting half of the true
pair difference. If $A$ is present it is nonzero at
$D_s=0$, since the two leading divided true components
have product $B\ne0$ there. Thus the sum has a pole of
order $3/2$ in $D_s$. If only $C$ is present the pole
has order $1/2$. The other nontrue body has $D_{-s}=2$
there and gives no pole. This contradicts the product
equation at order $n+e$ and excludes the mixed profile.

\subsection{Adjacent binary zeros on a tangential divisor.}
\label{sec:d2-tangent-adjacent}
Suppose the only two vanishing lengths at a finite tangential
divisor meet at body one and its distance image is a curve.
The coincidences are nontrue and of opposite circular types:
a true coincidence or the same type would make the third
length vanish as well. We show that this divisor is impossible.
Use the same tangential flow box and
write the large components of $q_2-q_1$ and $q_3-q_1$ as $h,k$
at the divisor. Their small components have order $2n$,
where the signed lengths have common order $n$ and opposite
leading coefficients. Put $\delta=2m-3n$ as before.

The force from the other vanishing edge appears in the small
component equation at order $\delta$ after multiplying the
Newtonian equations by $z^{2m}$. Its coefficient is nonzero,
since it uses the large component of that edge. There is no
other force at that order in the small equation. The small
component and its $D$ derivatives are divisible by $z^{2n}$,
so $\delta\ge2n$. All limiting inertial positions are affine
in leading fast time $\xi$, since every undivided force has
positive order after the multiplication. In particular $h,k$
are affine. At $\delta=2n$ the two divided small components
have limiting equations
\[
 (B/h)''=k B^{-3/2},\qquad (B/k)''=-h B^{-3/2},
\]
where $B$ is their common divided squared length, the signed
branch in $B^{-3/2}$ is determined by the first edge, and
primes are $\xi$ derivatives. These equations follow from
the shared body's force with opposite signs of the inverse
cubes. Write $H=h'/h$, $G=k'/k$, and $S=H+G$. Proportional
$h,k$ would make the left sides proportional compatibly
with $B$ and the right sides proportional with opposite
sign. Otherwise $W_0=k'h-h'k\ne0$. Addition and subtraction
of the two equations after multiplication by $h,k$ give
\[
 B''-SB'+(H^2+G^2)B=0,\qquad
 B'-SB=F B^{-3/2},\qquad F=(hk)^2/W_0.
\]
Differentiate the second identity and substitute the first.
Using $S'=-(H^2+G^2)$ and $F'=2SF$ gives $B'/B=4S/3$.
Substitution back requires $F=S B^{5/2}/3$. At a simple
root of $hk$, the orders of the two sides are $2$ and
$7/3$, respectively. The root exists for two nonproportional
affine functions, including when one is constant. This
contradiction gives $\delta>2n$.

Now both divided small components have affine limits, and
$B$ is a polynomial of degree at most two. Put
$j=\delta-2n>0$ and $T=hk$. The leading $z^j$ terms of
the divided small accelerations are $kB^{-3/2},-hB^{-3/2}$.
The large-component accelerations have higher order.
Differentiate the two products of large and divided small
components three times and subtract. The order $j$
coefficient of the result is
\[
 4 T' B^{-3/2}-3T B^{-5/2} B'.
\]
Since the two products differ by $O(z^n)$ by constant
potential, $j<n$ would give $B^3$ proportional to $T^4$.
The multiplicity of a finite root of a nonconstant product
$T$ of affine factors is one or two, both incompatible
with that identity. Thus $h,k$ are constant in this range.
The triple has limiting inertia $-hk/3$. Its center
separation from body four is affine in $\xi$ and has
constant circular product by total inertia. If that product
were nonzero, both affine components would be constant,
contradicting variation of the limiting exterior distances.
Therefore for $0<j<n$ the separation has zero square and the
remaining triple length has limiting square $3$.

In fact $0<j<n$ cannot occur. The relation $B^3\propto T^4$
makes $B$ constant once $h,k$ are constant. Take the flow
box coordinate so that $D=\partial_\xi$ throughout it, with
$D(z)=0$. The two undivided large components have affine
coefficients in $z$ through order $n$, since their scaled
accelerations are $O(z^\delta)$. The divided small equations
have right-hand sides at order $z^j$ times analytic functions
of these four components, with exterior-force contributions
only at order $\delta+n>n$. Through order $n$ their
coefficients are therefore polynomial in $\xi$ by induction.
At each step the contribution from their right-hand sides
uses only lower-order coefficients and powers of the
constant nonzero leading root of $B$. The order-$n$ term of
their product difference is polynomial in $\xi$, so the
potential equation makes $U_{\rm ext}$ polynomial too.
But body four moves along a null line relative to the
fixed limiting triple. With the triple at $(0,0),(h,0),(0,k)$,
one possible orientation has the fourth body's minus
coordinate fixed at $k/3$ and its plus coordinate varying.
At plus coordinate $h$ the edge to body two has an isolated
zero, giving an uncanceled reciprocal pole. At plus
coordinate zero the edges to bodies one and three vanish,
with respective nonzero minus factors $k/3,-2k/3$.
These factors are distinct, so their signed reciprocal
coefficients do not cancel. The other orientation is
obtained by exchanging the circular axes and the two
noncentral triple bodies. Thus $U_{\rm ext}$ has poles at
two distinct points, contradicting polynomiality.

It remains to take $j\ge n$. Now
$(-2\beta^3(U-U_{\rm ext}))'''$ equals the displayed
leading coefficient if $j=n$, and zero otherwise. The
right-hand side lies in $\mathbb C(\xi,\sqrt B)$ and has
no pole at any finite point outside the roots of $B$.
Hence no uncanceled exterior reciprocal pole can occur
there. If $h,k$ are both constant, $B=h(B/h)$ is affine
at most, and the same null line calculation gives two
uncanceled poles, at least one outside its roots.

For the remaining cases write body four relative to body
one as $(x,y)$. The four exterior squares and the inertia
equation are
\[
 -hk,\quad xy,\quad (x-h)y,\quad x(y-k),\qquad
 3xy-hy-kx-hk=4 .
\]
The functions $h,k,x,y$ are affine and the four indicated
squares are nonzero generically. Every root of a nonconstant
function among $x,y,x-h,y-k$ must be a root of $B$. In fact,
at an $x$ root where $B\ne0$, also $h,k\ne0$. The two
exterior squares with the common $x$ factor have distinct
other factors $y,y-k$. Their reciprocal terms therefore
have an uncanceled pole, with a unique double zero if one
other factor is zero. The same holds at a $y$ root. At an
$x-h$ root where $B\ne0$, inertia gives $2h(y-k)=4$.
The only zero square is then $(x-h)y$ unless $y=0$, in
which case this edge has the unique double zero. The
$y-k$ root follows by exchanging axes and bodies two and
three. This proves the root constraint.

Take one of $h,k$ nonconstant, say $h$. Its root is a root
of $B$. If $B$ had only one distinct root, $x$ and $x-h$
would each be constant or vanish at that root. They agree
there and at least one varies, forcing $x=0$ there.
This makes inertia zero at the root of $h$, a contradiction.
Thus $B$ has two distinct roots. Normalize them to $0,1$
in an affine parameter $t$ and write $h=a t$ with $a\ne0$.
The root condition and inertia at $t=0$ force
$x=a$ or $x=a(t-1)$: $x$ cannot vanish at zero, and both
$x$ and $x-a t$ must be constant or have root zero or one.
The following are the three possibilities for $k$.

\begin{itemize}
\item For $k=b(t-1)$, the same condition at $t=1$ gives
  $y=-b$ or $y=b t$. Substituting these with the two
  values of $x$ into inertia leaves only
  $(x,y)=(a(t-1),b t)$, with $ab=-4$. The exterior
  squares are proportional to $t(t-1),t(t-1),t,t-1$.
\item For $k=b t$, the condition at $t=0$ gives
  $y=b$ or $y=b(t-1)$. The left side of the inertia
  equation divided by $ab$ is, in the four cases,
  $3-2t-t^2$, $-2t^2+3t-3$ twice, and $3-4t$.
  None is constant.
\item For $k=b$ constant, $y$ is constant, $bt$, or
  $b(1-t)$. The quadratic term of inertia forces $y$
  constant. When $x=a(t-1)$ the linear term would require
  $y=b$, making an exterior square identically zero. Thus
  $(x,y)=(a,-b)$ with $ab=-1$. The exterior squares are
  $t,1,1-t,2$.
\end{itemize}

In each surviving shape, $B$ is proportional to $t(t-1)$.
After multiplying $U_{\rm ext}$ by $\beta^3$, the terms
from the squares proportional to $t,t-1$ are nonzero
multiples of $t(t-1)^{3/2}$ and $t^{3/2}(t-1)$. Their
third derivatives, whether taken in $t$ or the affine
parameter $\xi$, are nonzero and lie in the two distinct
square-root classes $\sqrt{t-1}$ and $\sqrt t$ over
$\mathbb C(t)$. Every other term has third derivative
in either the rational class or the $\sqrt{t(t-1)}$
class. The required right-hand side lies in
$\mathbb C(t,\sqrt{t(t-1)})$. Independence of the four
classes gives the final contradiction. Thus adjacent
nontrue binary zeros cannot support a tangential divisor
with varying limiting distances.

In particular, a finite divisor whose image is a curve with
exactly two zero lengths must have disjoint nontrue collisions
and be transverse.

Two disjoint true coincidences would
fix all four exterior squares by the total inertia, so the
image would be a point. This leaves the contracted divisors,
higher coincident sets, and the boundary at shape infinity
to analyze.

\subsection{A tangential distance-zero divisor is necessary.}
\label{sec:d2-forced-tangency}
Every hypothetical dimension-two orbit has a tangential
distance-zero divisor whose projective signed-distance image
is a curve. At that divisor either the shape is finite with
at least three vanishing lengths, or the shape is infinite
with three maximal poles or four maximal poles and adjacent zeros.

Take the projective closure of the signed-distance surface
in the coordinates $[1:r_{12}:r_{13}:\cdots:r_{34}]$ of the
physical signed lengths. Normalize it in the reduced phase
field with these lengths adjoined. This is a finite extension
of the signed-distance field because the two closures have
dimension two. The resulting normal projective surface maps
finitely to the distance closure~\cite[Proposition~10.162.16]{stacks-normalization}.
In particular every prime
divisor maps to a curve, and its generic point is smooth.
This permits working on the generic open part of its prime
divisors, before introducing any exceptional divisors by
resolution.

First suppose the pole-removed field is transverse at a
generic point of a divisor. Its holomorphic integral arc
has the local divisor parameter $z$ as a coordinate.
Writing $X=z^{-m}Y$ gives a physical time differential of
order $m$ on the arc. If the shape is finite and $m<0$,
the physical-time shape velocities tend to zero. To see
this, use a reference pair of nonzero limiting length.
The reduced position coordinates are regular along the arc
after a finite cover, and their derivatives in physical time
tend to zero. In fact under $z=u^e$ the order of the time
differential is $e(m+1)-1\le-1$ in $u$, so the derivative
of a holomorphic position tends to zero. The inertial
rotation speed then tends to $L/I$ by angular momentum.
The limiting doubled kinetic energy is $L^2/I$, using
the fixed nonzero inertia. The virial equation requires
$U=L^2/I$, contrary to the strict $J<K$ of the parent
physical orbit. Hence a transverse finite collision is
in the finite-time case of Section~\ref{sec:d2-transverse-divisor}
and must consist of two complementary nontrue zeros.

At shape infinity the signed distances and the moving
frame on the transverse arc have the Laurent orders used
in Section~\ref{sec:equal-mass-infinity-zeros}, passing to a
local finite cover if needed. In detail, its time differential
has $k=-m$ in the notation $dt/dz=Tz^{-k}(1+o(1))$.
The two-, three-, and four-pole arguments in that section
only use the local Newtonian equations, the three conserved
quantities and these orders. The shape limits used there
follow from the planar Gram equation and the leading
inertia coefficient. Those arguments thus apply to this
arc and exclude a simultaneous distance zero. No counting
of points on a distance curve is used in this local step.

Consider the three complementary potentials
$C_j=1/r_j+1/b_j$. A pole of $C_j$ requires a zero of at
least one of its two distances. A single vanishing length
is impossible because its reciprocal would be the only
pole in the potential. If the only two zeros are
complementary, their group's $C_j$ is the total potential
minus the other four regular reciprocals. Thus such a
pattern supplies no pole of any $C_j$, at finite shape
or at infinity. We will show that some $C_j$ does have a
divisorial pole. Otherwise normality extends each $C_j$
regularly across the surface, and projectivity makes it
constant. Evaluation on the physical arc makes all three
constants positive.

Set $s_j=r_j+b_j$. Then $r_jb_j=s_j/C_j$ and the $s_j$
satisfy the affine quadric equation
\[
 \sum_{j=1}^3 (s_j-C_j^{-1})^2=4I+\sum_{j=1}^3 C_j^{-2}.
\]
This quadric is smooth and irreducible. Each distance is
quadratic over the sum coordinates, since each pair is
the set of roots of $t^2-s_jt+s_j/C_j$. The signed-distance
closure has dimension two, so its sum coordinates are
Zariski dense in the quadric. In the planar Gram determinant
the double transpositions change the signs of two of the
three complementary differences $r_j^2-b_j^2$, leaving
all sums of squares unchanged. As in the cubic determinant
argument of Section~\ref{sec:finite-multiple-zero-reduced-infinity},
the only monomial odd in these differences is their product,
with nonzero coefficient. The even terms are rational in
the $s_j$. Thus the Gram equation makes $\prod_j(r_j-b_j)$
rational in the $s_j$, using $r_j^2-b_j^2=s_j(r_j-b_j)$.
In particular
\[
 \prod_{j=1}^3 s_j(s_j-4/C_j)
\]
would be a square in the quadric's function field.

The section $s_1=0$ of the quadric is the smooth irreducible
affine conic given by the other two shifted squares with
sum $4I+C_2^{-2}+C_3^{-2}>0$. It is a reduced divisor and
neither $s_2$ nor $s_3$ is constant there. The displayed
product therefore has order exactly one along it, which
contradicts its being a square. Choose a prime divisor
where some $C_j$ has a pole. The local transverse
exclusions show it must be tangential, because finite
complementary double zeros yield regular partial potentials.
At finite shape its distance image is a curve. The only
two-zero pattern still capable of giving a pole of $C_j$
is adjacent, and the adjacent tangential exclusion above
rules it out. Thus at least three distances vanish. At
infinite shape at least two distances have maximal pole
order by inertia, and at least two others vanish by potential. In the case
of two maximal poles, only their two coordinates survive
in the projective distance image. Their ratio must be
$\pm\mathrm i$ by the leading inertia equation. This gives
a finite set of projective distance images, incompatible
with a divisor of the finite model. Thus there are three
or four maximal poles. With four, the two zeros must be
adjacent by the partial-potential selection.

\subsection{Four maximal poles with complementary zeros.}
\label{sec:d2-tangent-four-poles}
An infinite tangential divisor with a curve as its projective
distance image cannot have four maximal pole lengths and
two complementary zero lengths. Normalize inertia to one.
Use $n$ for the maximal pole order and $s$ for the common
zero order, which agrees on the two vanishing signed edges
by potential. Write $X=z^{-m}D$ in the tangential flow box.
The separation $W$ between the binary centers has square
tending to one, by the inertia decomposition. Use a moving
circular frame in which its two components are equal and
have nonzero limits, using a local algebraic choice.

Let $d_1,d_2$ be the binary differences. Their projections
onto $W$ have order at least $-2n$ by taking differences of
the four crossing squares. The product of the two circular
components of either $d_j$ has order $2s$, so at most one
component has a pole. In the frame of $W$, the projection
onto $W$ is a unit times the sum of the two components.
Consequently every position has pole order at most $2n$.
The crossing forces on the center separation and on each
relative coordinate are $O(z^n)$ before the acceleration
is multiplied by $z^{2m}$, since the crossing inverse
cubes have order $3n$.

The rotation rate $D\theta$ in this frame is meromorphic by
angular momentum. If it had a pole of order $q>0$, its square
would dominate the acceleration divided by a nonzero frame
coordinate: the other terms from $D$ preserve orders in
$z$. Apply this to a binary component having a pole. Its
internal force dominates the crossing force after division
by that component. The balance would give
$-2q=2m-3s$. But for $W$ the crossing force ratio has order
at least $2m+n>-2q$, contradicting the same angular leading
term. Thus $D\theta$ is holomorphic. The internal force on
a polar binary component then gives $\delta=2m-3s\ge0$.
Integrating the holomorphic rotation equation for $D$
gives an inertial frame with the same circular orders.
The leading components of $W$ are affine in its fast time
$\xi$, because $2m+n>0$, and have product one. As before
they are constant and can be set to $(1,1)$.

There are two possible leading configurations compatible
with a curve in the projective distance boundary. In the
first, both binaries have poles in the same circular
component and both orders are $-2n$. If their leading
coefficients are $h,k$, the four leading crossing squares
are proportional to the four signed sums $\pm h\pm k$.
The projective image requires a varying ratio $h/k$.
In the second, one binary has a polar plus component of
order $-2n$ with coefficient $h$, and the other has a
finite nonzero minus component with value $k$. The four
crossing squares then have leading coefficients proportional
to $\pm h(1\pm k/2)$, and $k$ must vary. These possibilities
follow by expanding $W\pm d_1/2\pm d_2/2$ in the two
circular components. With opposite polar types the leading
squares would be the four signed copies of one product.
Unequal same-type poles would have only the larger pole
contributing. A bounded companion of the same type or
with both components zero likewise leaves only one leading
coefficient up to sign. In these omitted cases the leading
signed distance ratios have only finitely many values and
the projective image cannot be a curve. Signs and circular
axes may be exchanged in either surviving configuration.

Divide each circular component by its own leading power
of $z$. The binary products $S_j=b_j^2$ use the signed
lengths $z^s b_j$, with $b_2=-b_1$ at the divisor and
$B=b_1(0,\xi)^2=\beta^2$. The internal multipliers of the
divided components are $-2z^\delta b_j^{-3}$. In both
surviving configurations, the crossing force in the polar
axis is $O(z^n)$ and in the other axis is $O(z^{3n})$.
After dividing by the component powers and multiplying by
$z^{2m}$ the errors are $O(z^{\delta+n+s})$. For example
the small component of a polar binary has order $2n+2s$
in the nonpolar axis, giving order $2m+3n-(2n+2s)=\delta+n+s$.
In the second configuration the small component of the
bounded binary has order $2s$ in the polar axis, giving
the same error bound.

We can therefore use the disjoint-binary identity
\[
 D^3(S_1-S_2)=-2z^\delta(b_1^{-3}D S_1-b_2^{-3}D S_2)
                      +O(z^{\delta+n+s}).
\]
The potential sets $S_1-S_2=O(z^s)$. At $\delta=0$
this gives constant $B$, and the leading normalized
components in the two binaries have logarithmic derivatives
in ratio $\pm\mathrm i$, as in
Section~\ref{sec:d2-tangent-binaries}. These components
are algebraic along a finite cover once $\beta$ is constant.
For a component of order $a$, also allowing negative $a$,
the $s$th power of its leading coefficient divided by
$\beta^a$ is independent of the choice of defining
function, and is computed using a rational uniformizer
and the algebraic frame of $W$. Integer logarithmic
residues give the same contradiction as before. For
$0<\delta<s$ the identity gives constant $B$ and constant
affine factors in both binaries. Their projective distance
ratios cannot vary. Thus $\delta\ge s$, both divided
component pairs have affine limits, and $B$ is nonconstant
of degree at most two.

The exterior potential has order at least $n$, so its
limit is zero. At order $s$ the product comparison and
potential equation give
\[
 -\tfrac38 (B')^2+\tfrac94 BB''
 =\begin{cases}2/U&\delta=s,\\0&\delta>s,\end{cases}
\]
after multiplying by $\beta^3$ and dividing by $B'$.
As in the mixed finite case the quadratic coefficient
forces $B$ affine, with $\delta=s$ and nonzero slope.
Each leading divided component is either a constant
or proportional to $B$. In the same-axis pole case,
varying $h/k$ means one of $h,k$ is constant and the
other is proportional to $B$. In the other case $k$
is proportional to $B$ because it varies.

Now compare order $s+n$ in the product identity. Its
right-hand side uses only the divided components through
order $n$. The scaled crossing force has order at least
$n+2s$, and the internal force series starts at order $s$.
Section~\ref{sec:d2-coefficient-continuation} therefore
continues these coefficients at every finite point off the
root of $B$. The same holds for the coefficients of $b_j$ through
order $n$. But in the potential equation the order-$n$
exterior potential contributes to order $s+n$ of
$S_1-S_2$, multiplied by $-2\beta^3$. Hence this first
exterior coefficient cannot have a pole at $B\ne0$.

In the same-axis case, where one leading large component
is constant and the other proportional to $B$, a signed
sum $h\pm k$ vanishes at a finite point off the root of
$B$. There are two crossing leading squares with this
factor, with opposite coefficients; their signed
reciprocals cannot cancel because their ratio is
$\pm\mathrm i$. The other two have nonzero leading squares
there. In the bounded-companion case, use one of the
points $k=\pm2$, where $B$ and $h$ are nonzero. The two
crossing leading squares with the vanishing factor again
have opposite coefficients and uncanceled reciprocal
terms, while the other factor is nonzero. This contradicts
the product comparison in both configurations.

\subsection{Four maximal poles with adjacent zeros.}
\label{sec:d2-tangent-four-adjacent}
The other four-pole case has zeros $12,13$ of common
order $s$ and four poles of order $n$. We again rule out
a curve in the projective distance boundary. Rescale the
centered frame positions by $z^n$. The leading planar
configuration has opposite nontrue zeros at $12,13$,
since their third edge has a maximal pole. It has rank two
and scaled inertia zero. Body four has a nonzero leading
position: otherwise the remaining triple would be centered
and have nonzero leading inertia from the lone nonzero
scaled square of its three edges. A frame from a maximal
pole edge has holomorphic rescaled coordinates on a local
cover.

Write $h,k$ for the leading large relative components of
edges $12,13$ in the rescaled system, with $h$ of plus type.
The other two components have order $r=2s+2n$ in this
system. The scaled-time rotation rate is meromorphic.
A pole of order $q>0$ in that rate would make its square
the leading acceleration ratio on each component with
nonzero leading position. The large relative component
of edge $12$ has a nonzero internal force of relative
order $\delta=2m-3s$, giving $-2q=\delta$. But body four
has force ratio of order at least $2m+3n>\delta$,
contradicting its equation in a nonzero leading component.
The rotation rate is therefore holomorphic and can be
integrated in the flow box to use inertial coordinates.
At the small component of edge $12$, the unsuppressed
force from edge $13$ has order $\delta$, so $\delta\ge r$.
In particular all the leading rescaled inertial positions
are affine in fast time $\xi$.

Divide the small components by $z^r$ and retain the large
components. Their products are again the squares $S_j=b_j^2$
of the divided signed lengths, with common limit $B=\beta^2$
and opposite signed leading coefficients. At $\delta=r$
the equations for the divided small components are exactly
$(B/h)''=k B^{-3/2}$ and $(B/k)''=-h B^{-3/2}$.
The full critical-order exclusion in
Section~\ref{sec:d2-tangent-adjacent} uses only these
equations and affine $h,k$. It excludes proportional
factors, including two constants, by the opposite force
signs, and nonproportional factors by the simple-root
comparison. Hence $j=\delta-r>0$.
Now both divided small components have affine limits and
$B$ is a polynomial of degree at most two. With $T=hk$,
the leading order $j$ comparison is the same adjacent
product identity,
\[
 \left.z^{-j}D^3(S_1-S_2)\right|_{z=0}
    =4T' B^{-3/2}-3T B^{-5/2}B'.
\]
The leading inertia equation, with $(x,y)$ the rescaled
position of body four relative to body one, is now
\[
 3xy-hy-kx-hk=0,\qquad (3x-h)(3y-k)=4hk .
\]
The four leading pole squares are $-hk,xy,(x-h)y,x(y-k)$.
If $j<s$, potential gives $B^3\propto T^4$ as in the
finite adjacent calculation, making $h,k,B$ constant.
The last inertia identity then forces $x,y$ constant,
since the product of the two affine factors is nonzero.
This would make the projective image a point.

For $j\ge s$ a curve in the image requires at least one
of $h,k$ to vary by the same inertia identity. Thus $B$
is nonconstant, since it is an affine product divisible
by both. The exterior potential tends to zero, so at
order $s$ the third derivative of $-2U B^{3/2}$ equals the
displayed comparison if $j=s$ and zero if $j>s$. A
nonconstant polynomial $B$ of degree at most two cannot
have $B^{3/2}$ quadratic, by its degree at infinity or
its order at a simple root. Hence $j=s$. Multiplication
by $B^{5/2}$ gives
\[
 -2 U B\left(-\tfrac38(B')^3+\tfrac94 BB'B''\right)
     =4T' B-3T B'.
\]
If $B$ is quadratic, the left side has degree five with
nonzero leading coefficient and the right side has degree
at most three. Hence $B$ is affine. An affine factor of
$B$ is constant or proportional to $B$, so $T$ is a
nonzero multiple of $B$ or $B^2$. The same equation
has degree one on the left and excludes $T\propto B^2$.
We may therefore choose labels and axes so that $h$ varies
and is proportional to $B$, while $k$ is constant.

The affine factors in $(3x-h)(3y-k)=4hk$ now have one
constant and one proportional to $h$. If $3x-h$ is
proportional to $h$, then $x$ is proportional to $h$ and
$y$ is constant, making the four leading pole squares
proportional to $h$. Their signed projective ratios are
constant. The only remaining possibility is
\[
 3x-h=c,\qquad 3y-k=4hk/c,\qquad c\ne0
\]
with constant $c$.

Compare order $s+n$ in the product equation. The divided small force
starts at order $j=s$, with the two cross terms from
the singular edges. Its coefficients through order $s+n$
use only the divided position coefficients through order
$n$. The large accelerations and the internal self terms
of the divided small components start at order
$\delta=3s+2n>s+n$. Contributions from the four polar
edges are also higher: dividing by $z^r$ gives order at
least $2m+3n-r=j+3s+3n$. Thus through order $n$ the
position coefficients are holomorphic near finite points
with $B\ne0$ by Section~\ref{sec:d2-coefficient-continuation}.
The order-$n$ exterior potential must consequently have
no pole there.

At the finite point $h=-c$ we have $x=0$, $y=-k$,
and $y-k=-2k$. The leading squares $xy$ and $x(y-k)$
vanish with the common linear factor $x$ and distinct
nonzero other factors, so their signed reciprocal poles
cannot cancel. The other two squares are nonzero. Since
$B$ is nonzero there, this contradicts the order-$s+n$
comparison. This finishes the infinite tangential cases
with four maximal poles.

\subsection{The critical fast system at a star of poles.}
\label{sec:d2-tangent-star}
The remaining infinite tangential case has three maximal
pole lengths of order $n$. Their support is a star by the
leading Gram and inertia equations in
Section~\ref{sec:three-maximal-poles}. Its opposite triangle has
three zeros of a common order $s$. On a divisor with a curve
as its projective distance image, the pole order of the
physical-time field must satisfy $2m=3s$. The leading
divided internal triangle then solves a three-body system
in fast time with zero total signed potential and zero
doubled kinetic energy.

To see the common zero order, rescale the frame positions
by $z^n$. In the leading star geometry the triangle shares
one circular coordinate. The other centered coordinate
column has three nonzero entries, proportional to the
three leading star squares. Its entries are generically
distinct. Two equal entries, with the centered column
summing to zero, would fix all the leading signed star
ratios up to finitely many choices. Since potential gives
at least two zeros of maximal order $s$, their small
circular differences are $O(z^{2s+n})$ in the original
frame. Those two edges connect the triangle, so the third
small difference has the same bound. Its distance also
vanishes to order at least $s$, hence exactly $s$.

Let $W$ separate the triangle center from body four,
and let $X_i$ be the centered triangle coordinates. The
inertia decomposition with exterior reduced mass $3/4$
gives $W^+W^-\to4/3$ at unit inertia. Choose a frame with
$W^+=W^-$ a unit. Since the internal squares vanish to
order $2s$, the centered squares $X_i^+X_i^-$ have order
at least $2s$. Also the crossing squares give
$W\cdot X_i=O(z^{-2n})$. At most one component of each
$X_i$ can have a pole and its order is at most $2n$.
Poles of both circular types on different vertices would
create a pole on an internal edge. Take the polar type
to be plus. A plus pole of maximal order in the triangle
has two incident internal edges with small minus
differences; if a second vertex has its same leading
plus value, the edges from them to the third have these
small differences instead. Centering gives the same
bound for all three minus coordinates. Since all three
crossing edges have pole order $n$, the precise frame
orders are at least $-2n$ in plus and $2s+2n$ in minus,
with nonzero leading plus entries. The crossing forces
on the triangle and on $W$ have component orders at
least $n,3n$ in plus and minus, respectively.

The scaled rotation satisfies $D\theta=z^m L/I+O(z^{2s})$
because the centered triangle wedge form has order at
least $2s$ and the frame center wedge is zero. If this
rotation had a pole, it would require $m<0$, $L\ne0$, and
its square would dominate the acceleration ratio on $W$
at order $2m$. The scaled force ratio on $W$ has order
at least $2m+n$, a contradiction. Moreover $m<s$ would
give $U=L^2/I$ by the kinetic equation. The internal
scaled kinetic term is $O(z^{2s})$ and the frame center
radial rate is $O(z^{2s})$. At order $2m$ only the center
rotation term can contribute, with limit $L^2/I$ after
division by $z^{2m}$. This contradicts $J<K$. Thus $m\ge s$
and the rotation may be integrated holomorphically in
fast time. In inertial coordinates the leading $W$ stays
constant by its scaled force equation and nonzero
constant leading square.

Write $X_i^+=z^{-2n}P_i$, $X_i^-=z^{2s+2n}M_i$ in the
inertial frame, and let $b_{ij}=r_{ij}/z^s$ denote the
interior signed lengths. The leading edge products are
$\beta_{ij}^2=(P_i-P_j)(M_i-M_j)|_{z=0}$, with
$\beta_{ij}=b_{ij}|_{z=0}\ne0$. Both divided internal
equations have a common force matrix scaled by
$z^\delta$ for $\delta=2m-3s$: the matrix is the centered
Newtonian matrix with weights $b_{ij}^{-3}$. The exterior
errors have order at least $\delta+n+s$. At $\delta<0$,
this matrix at the divisor would annihilate both centered
columns. It is nonzero on their two-dimensional centered
space, so the columns would be proportional. Then each
signed length is a signed multiple of the corresponding
one-dimensional difference. Put the first two scalar
positions at $0,1$ by translation and scale and the third
at $u$. Vanishing of the forces at the first two bodies
would give $u^2=\pm1$ and $(u-1)^2=\pm1$, impossible with
distinct positions. Hence $\delta\ge0$.

If $\delta>0$, both leading centered columns are affine in
$\xi$. Each $\beta_{ij}^2$ is a nonzero polynomial of
degree at most two. The identity $\sum 1/\beta_{ij}=0$
forces the three squares into one square class in
$\mathbb C(\xi)$. Indeed distinct classes are independent
as characters in the multiquadratic field they generate,
and a single term in its class cannot vanish. Take the
common square-free polynomial representative $F$. If
$\deg F=1$ or $2$, each square is a nonzero constant
multiple of $F$. With $F$ linear, each oriented plus
edge difference is a constant or a multiple of $F$.
With $F$ quadratic, each is proportional to one of its
two distinct linear factors. The cyclic sum of the three
differences is zero, so they cannot mix the two linearly
independent possibilities. Their ratios are then fixed.
If $F$ is constant, each edge product is a square of an
affine polynomial or a nonzero constant. Its two affine
coordinate differences are proportional. Thus each signed
$\beta_{ij}$ is a constant multiple of the corresponding
plus difference. If their ratios varied, no two of the
three cyclic differences would be proportional, since
their sum is zero. A zero of a nonconstant difference
would then be an uncanceled pole of the reciprocal sum.
This is impossible. In all cases $\delta>0$ would fix the
centered plus ratios and thus the projective distance
image. Hence $\delta=0$.

At the critical order the leading divided Newtonian
system has kinetic product $\sum_i P_i'M_i'=0$ and signed
potential $\sum_{i<j}1/\beta_{ij}=0$, where primes are
fast-time derivatives at the divisor. The potential
equation gives the second identity. For the first, the
scaled kinetic target has order $2m=3s$, the center kinetic
term has order at least $3s$ by the angular and radial
bounds, and the internal term has coefficient $\sum_i
P_i'M_i'$ at order $2s$. The divided system and its varying
centered plus ratios are the remaining infinite boundary
case to test.

\subsection{Exclusion of the critical star system.}
\label{sec:d2-critical-star}
For a centered planar Newtonian triple of unit masses with
zero doubled kinetic energy and zero signed potential,
the three nonzero signed lengths must have constant ratios.
Here the coordinates may be complex, and the signs may be
chosen by analytic continuation. This excludes the critical
system at a three-pole tangential divisor.

Indeed let $Q$ be the triple's inertia and $L_0$ its angular
momentum. The Lagrange--Jacobi identity makes $Q$ affine in
fast time $\xi$, and $L_0$ is constant. If $Q\equiv0$, the
three squares sum to zero and the three reciprocals sum to
zero. Their first and second elementary symmetric sums
are then zero, so the ratios are constant cube-root phases.
Otherwise work where $Q\ne0$. Label the three signed lengths
as $a,a\lambda,-a\lambda/(1+\lambda)$ by the potential
equation. Suppose $\lambda$ is nonconstant. In a circular
frame rotate the first relative vector to $(a,a)$ and
write the second relative vector from the same body as
$(aX,aY)$. The shape equations are
\[
 XY=\lambda^2,\qquad
 X+Y=1+\lambda^2-\frac{\lambda^2}{(1+\lambda)^2},\qquad
 Q=a^2 G(\lambda),\quad
 G(\lambda)=\frac{1+\lambda^2+\lambda^2/(1+\lambda)^2}{3}.
\]
The two choices of $X,Y$ exchange the circular axes.

Center the position with circular relative vectors $(1,1)$
and $(X,Y)$ and divide its two columns by $\sqrt G$.
Call the resulting columns $Z^+,Z^-$, so their product
sum is one. Set
\[
 A=\frac{Z^-\cdot\partial_\lambda Z^+
               -Z^+\cdot\partial_\lambda Z^-}{2\mathrm i},
 \qquad g=\partial_\lambda Z^+\cdot\partial_\lambda Z^--A^2 .
\]
Using inertial columns $\sqrt Q\, e^{\pm\mathrm i\theta}Z^\pm$,
the angular momentum is $Q(\dot\theta+A\dot\lambda)$,
where dots denote fast-time derivatives. The doubled
kinetic product is
\[
 \frac{\dot Q^2}{4Q}+\frac{L_0^2}{Q}+Q g\dot\lambda^2 .
\]
These formulas follow by differentiating the columns,
using $Z^+\cdot Z^-=1$ for the scale terms and completing
the square in $\dot\theta$ for the rotation terms.

Near $\lambda=0$, on the branch with $X\to1,Y\to0$,
$X=1-\lambda^2+O(\lambda^3)$ and
$Y=\lambda^2+O(\lambda^3)$. One has
$g=-12\lambda^2+O(\lambda^3)$. For this leading coefficient,
use the coefficient of $\lambda^2$ in the unnormalized
centered positions. It is the centered variation induced
by $(\Delta X,\Delta Y)=(-1,1)$, whose squared norm is
$-2/3$ and whose angular pairing with the limiting position
is zero. The limiting inertia is $1/3$ and its first
variation is $2/3$, so the squared norm of the normalized
variation is $-3$. Multiplication by $(2\lambda)^2$ yields
the claimed coefficient. Reflection gives the same $g$.

As $g$ is nonzero as a function, the constant
$C=\dot Q^2/4+L_0^2$ cannot vanish on a branch with
varying $\lambda$. The zero kinetic equation can then be
written with a local signed square root as
\[
 \frac{d\xi}{d\lambda}=Q\frac{\sqrt g}{\sqrt{-C}},\qquad
 \frac{d\log Q}{d\lambda}=\dot Q\frac{\sqrt g}{\sqrt{-C}},
 \qquad
 \frac{d\theta}{d\lambda}=L_0\frac{\sqrt g}{\sqrt{-C}}-A .
\]
The shape functions are algebraic in $\lambda$. These
identities continue the local solution along paths avoiding
their finite branch and pole set. By uniqueness of analytic
continuation the Newtonian equations hold on the continued
germ. At $\lambda=0$ the expressions for $d\log Q/d\lambda$
and $d\theta/d\lambda$ are holomorphic, so $Q$ and $a$
have finite nonzero limits and $\theta$ is holomorphic.
The time differential has a simple zero in $\lambda$.

Consider the minus component of the second relative vector.
It is $a e^{-\mathrm i\theta}Y$, of order two in $\lambda$.
Its first fast-time derivative is therefore holomorphic,
and its second derivative is $O(\lambda^{-1})$, since
$d\lambda/d\xi$ has just a simple pole. But the third
edge $23$ has signed length of order one and its minus
separation has a nonzero limit. It supplies an uncanceled
term of order $\lambda^{-3}$ in the same relative
acceleration. The edge $13$ force is suppressed by its
small minus component, and edge $12$ has nonzero limiting
length. This is a contradiction and shows that $\lambda$
cannot vary.

In the star system, constant signed-length ratios make
$X,Y$ constant by their two shape equations. Thus the
centered plus ratios are constant too, contradicting the
curve in the projective distance boundary. This eliminates
the three-pole case. The necessary tangential divisor of
Section~\ref{sec:d2-forced-tangency} must therefore be
finite, have a curve as its distance image, and have at
least three zero lengths.

\subsection{The finite collision graphs still required.}
\label{sec:d2-tangent-finite-graphs}
For such a divisor, partition the four bodies by equality
of each of the two limiting circular coordinates. Write
$b_+,b_-$ for the numbers of blocks. The centered coordinate
columns have dimensions $b_+-1,b_--1$. Nonzero fixed
inertia cuts their product by one equation, and complex
rotation removes a further dimension. The rotation action
is free here because both circular columns are nonzero.
Consequently the signed-distance stratum has dimension at
most $b_++b_--4$. The signs of the limiting nonzero lengths
make only finite choices and do not change this count.
A curve requires $b_++b_-\ge5$.

There are now only four equality patterns, up to labels
and exchange of circular axes. A partition into two blocks
and an unrestricted other axis can give three zeros only
by a triple on the first axis. That makes a nontrue
triangle. Two partitions into three blocks have at most two
zero edges in total. The remaining block counts are two
and three. The two-block partition may have a triple,
and the other partition then has either an edge of the
triple or an attached edge. These give a triangle with one
true coincidence, or a nontrue triangle with a fourth
nontrue zero on an attached edge. If the two-block
partition consists of two pairs, the other edge must join
different pairs to give at least three zeros. This gives
a path of three nontrue zero edges, with the outside two
edges of the same circular type.

Every other higher-zero pattern has block counts $(2,2)$
and hence zero-dimensional finite distance image. Two
different matchings give a cycle. A matching and a triple
give an attached triangle with one true edge. Two triples
give a true triple if they agree, and five zero edges
with one true edge if they differ. Identical matchings
give only two zeros, both true, also with point image.

\subsection{An isolated nontrue triangle cannot be tangential.}
\label{sec:d2-tangent-finite-triangle}
Consider the first graph in
Section~\ref{sec:d2-tangent-finite-graphs}. All three
interior distances vanish to one common order $s$.
Indeed their two largest vanishing orders must agree by
potential, and their large circular differences are all
nonzero. The two corresponding small differences have
order $2s$ and connect the triple, which forces the same
order on the third. Write the centered triple columns
as $P,z^{2s}M$, and use the frame in which the two circular
components of the outer separation $W$ are equal. The
triangle contributes $O(z^{2s})$ to inertia, so
$W^+W^-=4/3+O(z^{2s})$ and the frame radial $D$ derivative
is $O(z^{2s})$. If $m<s$, the internal moving-frame wedge
sum $\sum_i X_i\wedge\dot X_i$ is $O(z^{2s-m})$, with the
dot on $X_i$ differentiating its moving coordinates. Thus
$\dot\theta=L/I+O(z^{2s-m})$. The two circular components
of each physical internal velocity, resolved in moving axes,
have product
$O(z^{2s-2\max(m,0)})$. The physical radial rate is
$O(z^{2s-m})$, so only the center rotation contributes in
the limit of doubled kinetic energy. Its value is $L^2/I$,
since $\frac34 W^+W^-\to I=1$. This contradicts $2T=U$
and $J<K$. Thus $m\ge s>0$, and
$D\theta=z^m L/I+O(z^{2s})$ can be integrated holomorphically.
The outer force has scaled order at least $2m>0$, so the
leading inertial components of $W$ are affine. Their
product is a nonzero constant, so both are constant.
Choose their common nonzero limiting value $w$ by a
constant rotation.

The two divided triple equations have common internal
force factor $z^\delta$ with $\delta=2m-3s$, and exterior
errors of orders at least $\delta+3s,\delta+s$ in the
large and divided small columns. The leading force
kernel argument of Section~\ref{sec:d2-tangent-star}
rules out $\delta<0$. For $\delta>0$ the leading columns
are affine. The square-class argument in that section
gives constant ratios of the leading divided signed
lengths and of both columns. Thus write the leading
columns as $h p,k q$ for constant centered columns $p,q$
and affine scalars $h,k$. The nonconstant finite shape
requires $h$ varying because the limiting exterior
squares are $w(w+h p_i)$, with a choice of orientation
of $W$. The three $p_i$ are distinct and at least two
are nonzero. Choose a finite point where one factor
$w+h p_i$ vanishes and $hk\ne0$. This is possible since
the targets for $h$ are distinct and nonzero, and $k$
has at most one root.

The exterior errors have order greater than $s$, while
the internal factor $z^\delta$ makes each acceleration
coefficient depend only on earlier coefficients. The
leading divided lengths are nonzero at the chosen point,
so Section~\ref{sec:d2-coefficient-continuation} continues
the divided internal coefficients through order $s$
holomorphically there.
The coefficient at order $s$ of the sum of the
three divided reciprocals is consequently holomorphic.
But that coefficient is $U-U_{\rm ext}$, where
$U_{\rm ext}$ is the limiting exterior potential, which
has an uncanceled pole at the selected point. This
excludes $\delta>0$.

It remains to take $\delta=0$. As in the star case the
leading divided triple has zero kinetic and zero signed
potential. Its signed-length ratios are constant by
Section~\ref{sec:d2-critical-star}. The two column ratios
are then constant by the quadratic shape equations
there. Write the columns as $h p,k q$ with constant
centered $p,q$ and put $B=hk$. The three leading signed
lengths are $\sqrt B$ times constants $c_{ij}$. The
leading Newtonian matrix is $B^{-3/2}$ times a constant
symmetric matrix with weights $c_{ij}^{-3}$. Both $p,q$
are eigenvectors. If $p\cdot q\ne0$, zero signed
potential gives zero for their matrix pairing, so both
eigenvalues are zero. This is impossible by the earlier
force kernel argument. Therefore $p\cdot q=0$, the
three $c_{ij}^2$ sum to zero and the three reciprocals
sum to zero. The $c_{ij}$ are cube-root phases of one
nonzero constant. Their Gram determinant is zero, so
$p,q$ are proportional. In particular $p$ is a nonzero
centered null column. Up to scale and permutation its
entries are the cube roots of unity, which are
nonzero and distinct. The constant internal matrix is
scalar on the centered space. For a nonzero constant
$\Lambda$ the leading scalars satisfy
\[
 h''=\Lambda B^{-3/2}h,\qquad k''=\Lambda B^{-3/2}k .
\]
The exterior squares are still $w(w+h p_i)$.

We need a regular continuation point where one exterior
square has a simple zero and the divided internal
lengths are nonzero. The equations for $h,k$ provide
such a point. They give constants
$\omega=h k'-h'k$ and $C=h'k'+2\Lambda B^{-1/2}$.
With $u=\sqrt B$ and $v=B'$, one has
\[
 v^2=4C u^2-8\Lambda u+\omega^2,
 \qquad d\xi=\frac{2u}{v}\,du,\qquad
 d\log h=\frac{du}{u}-\frac{\omega\,du}{u v}.
\]
If $u$ is constant, $h,k$ are reciprocal exponentials
with nonzero logarithmic derivative. Thus $h$ attains
any nonzero target at regular finite time. If $u$ varies,
use the complete normalization of the conic containing
the germ. The last differential is logarithmic with
integer residues, so $h$ is meromorphic on this rational
curve. For clarity, when $\omega\ne0$ at $u=0$ the two
residues are $0,2$ at $v=\omega,-\omega$, respectively.
At infinity the second summand is regular and $h$ has
the poles of $u$. At a double root $u_0\ne0$ of the
quadratic, on either line component $v=a(u-u_0)$ and
the residue of the second summand with its displayed
minus sign is $-\omega/(a u_0)=\pm1$. Thus $h$ has a
zero or pole there. At a simple root of the quadratic
$du/v$ is regular and nonzero. When $\omega=0$ the
last differential is $du/u$, giving $h$ proportional
to $u$. These exhaust the conic cases because
$\Lambda\ne0$. On the complete rational curve a
meromorphic differential with only simple poles and
integer residues is the logarithmic derivative of a
rational function, by taking a product of powers of
linear factors in a rational parameter. This justifies
the claimed continuation of $h$ and $k=u^2/h$.

Among finite nonzero targets for $h$, at most one can be
lost by excluding $u=0$ and at most one by excluding
critical points with $h'=0$. For the first assertion,
only the residue-zero point above $u=0$ can have such a
value. For the second, at $u\ne0$ a critical point
requires $v=\omega$, which implies either $u=0$ or
$C u=2\Lambda$ and gives at most one remaining point
on the chosen component. The time differential is
regular and nonzero at the other finite nonzero $u$,
except at a double root where $h$ is already zero or
infinite. The nonconstant meromorphic $h$ attains all
values on the complete rational curve. Thus at least
one of the three distinct nonzero values $-w/p_i$
is attained at regular time with $u\ne0$, $h'\ne0$.
The local continuation can be taken from the initial
germ along paths avoiding the other singular points.
Its exterior potential has an uncanceled square-root
pole at the selected point.

At this point the internal divided equations' leading
positions, lengths, and their linearizations are
holomorphic. The coefficients in $z$ of order less
than $s$ satisfy linear inhomogeneous equations in
fast time with holomorphic coefficients and sources
from earlier orders, since the exterior terms do not
enter yet. Section~\ref{sec:d2-coefficient-continuation}
continues them holomorphically there. At
order $s$ the exterior force enters the divided small
column with at worst a pole of order $3/2$ in fast
time, because just one exterior square has a simple
zero. The position coefficients at that order stay
bounded. Indeed the variation-of-constants kernel
from an acceleration source to position has a factor
$\xi-\eta$ at the source time $\eta$, with the remaining
kernel holomorphic. Along a radial path to the singular
point the integral is bounded by the integrability
of the exponent $-1/2$. All leading divided lengths
are nonzero there, so the coefficient at order $s$ of
their reciprocal sum is bounded as well. The potential
equation makes it equal to $U-U_{\rm ext}$, which has
the uncanceled pole. This contradiction excludes the
critical isolated nontrue triangle.

\subsection{A triangle with one true coincidence cannot be tangential.}
\label{sec:d2-tangent-true-triangle}
In the second graph of Section~\ref{sec:d2-tangent-finite-graphs},
take $12$ as the true pair. All three bodies share the
limiting minus coordinate. Their two nontrue lengths
cannot have equal order, since then the true length
would have strictly greater order, giving the sole
largest potential pole. If the orders differ, the true
minus difference has the smaller of the two nontrue
squared orders. The true length is larger in order
than that smaller length and must tie the other one.
Thus use common order $s$ for $12,13$, smaller order
$t$ for $23$, and $a=2(s-t)>0$ for the true plus order.
The signed leading coefficients of lengths $12,13$
are $\beta,-\beta$.

Work again in the tangential flow box. The leading
force of the nontrue $13$ in the relative $12$ plus
equation shows that $m>0$; otherwise the bounded
shape and reconstructed rotation would have bounded
inertial acceleration. Hence the scaled rotation is
holomorphic and we use inertial coordinates. Write
the relative separations of body two and body three
from body one as
\[
 (z^a A,z^{2t}B),\qquad (h,z^{2s}C),
\]
using $A,B,C,h$ for the divided functions and for their
limits when evaluated at the divisor. Put $\delta=2m-3s$.
In the true plus equation the unsuppressed force from
$13$ has order $\delta$, requiring $\delta\ge a$. In
the nontrue minus equation the force from the true
pair has order $\delta+2t$, giving the same inequality.
These comparisons use the two maximal inverse cubes;
the inverse cube of $23$ is weaker by $3(s-t)$.
Since $\delta>0$, the leading undivided positions are
affine in fast time. The outer center separation has
nonzero constant limiting square, so its two leading
components are constant and may be taken equal to $w$.
The varying distance image requires $h$ nonconstant.

At $\delta=a$, $h,B$ are affine and the two other
divided acceleration equations are $A''=h\beta^{-3}$,
$C''=-B\beta^{-3}$. The products have the same limit
$E=AB=hC=\beta^2$. These are precisely the incompatible
critical adjacent equations for $(E/B,E/h)$ with affine
large factors $B,h$ in Section~\ref{sec:d2-tangent-adjacent}.
Hence $j=\delta-a>0$. Now all four divided leading
functions are affine, and $E$ is of degree at most two.
With $T=hB$, the leading coefficient of order $j$ in
$D^3(S_1-S_2)$, for the divided squares of $12,13$, is
\[
 4T'E^{-3/2}-3TE^{-5/2}E'.
\]
It follows from the same two product derivatives,
since the leading divided cross accelerations are
$h\beta^{-3},-B\beta^{-3}$ and the two larger divided
components have higher-order accelerations. The third
edge has divided square tending to $-T$, by subtracting
the two relative separations. Its force contributes
only at orders greater than $j$ after division.

The potential comparison differs from the adjacent
binary case because the third length also vanishes.
Writing $\ell=s-t$, the difference $S_1-S_2$ starts
at order $\ell$, with coefficient $2E^{3/2}/\sqrt{-T}$
on the signed branches. If $j<\ell$, the third
derivative comparison gives $E^3\propto T^4$. This
is impossible since $T=hB$ varies and its finite root
multiplicities are one or two. At $j=\ell$ the equation
is
\[
 2(E^{3/2}/\sqrt{-T})'''=4T'E^{-3/2}-3TE^{-5/2}E'.
\]
If $T$ is not a square, the two sides are in distinct
square-root classes over $\mathbb C(\xi)$ and both
would have to vanish, again impossible. If $T$ is a
square, it is proportional to $h^2$. At the root of
$h$, a simple zero of $E$ would give order $-5/2$ on
the left and at least $-1/2$ on the right. A double
zero would make $E$ proportional to $T$, with zero
left side and nonzero right side. Hence $j>\ell$.
Now $(E^{3/2}/\sqrt{-T})'''=0$, so $E$ and $T$ have
the same square class. Since both are products of
affine functions and $E$ is divisible by both $h,B$,
it follows that $E$ is proportional to $T$. Indeed
if $h,B$ have distinct roots, both appear in $E$;
if they have the same root, $E$ must be a square
with that double root; if $B$ is constant, both
polynomials must have the single simple root of $h$.

Consider the first exterior coefficient in the potential
equation. Away from roots of $E$ and $T$, all the needed
divided internal position coefficients through order $s$
are holomorphic in fast time. The internal acceleration
terms have positive powers of $z$ after division, so this
follows from Section~\ref{sec:d2-coefficient-continuation}. The
exterior terms cannot yet enter. In fact their orders in
the four divided equations are at least $2m-a$,
$2m-2t$, $2m$, and $2m-2s$, each greater than $s$.
Consequently the coefficient of order zero of the
potential from the three interior edges is holomorphic
away from $E T=0$.

The limiting exterior squares are $w(w-h/3)$ twice
and $w(w+2h/3)$ once. Their zeros occur at the two
distinct values $h=3w,-3w/2$, both nonzero. The first
two reciprocal limits either cancel each other or
give an uncanceled pole at $3w$. At most one of the
two target values can be a root of $B$. The sole
remaining possibility is therefore that the true-pair
exterior reciprocals cancel, and $B$ has its root at
$h=-3w/2$, the target for the third body.

Now use the other target $h=3w$, where $ET\ne0$. Put
$e=\min(a,2t)>0$. The exterior-force orders in the
divided equations are all greater than $s+e$: for
the smallest one, $2m-2s=j+a+s$, this follows from
$e\le a$ and $j>0$; also $2m-a=j+3s$ and
$2m-2t=j+s+4(s-t)$. Thus divided internal coefficients
through order $s+e$ are holomorphic at this target.
The center separation coefficients through order $e$
are also holomorphic, since their acceleration starts
at $2m>e$. These suffice for all interior potential
terms at order $e$, including the third length of
order $t<s$.

At order $e$ the opposite exterior reciprocals of the
true bodies have an uncanceled pole. Their common
separation from body four limits to $(D,w)$ with
$D=w-h/3$ a simple zero. The two first true-pair
separation coefficients at order $e$ are the entries
present from $(A,B)$, whose product is nonzero at
the target. Expanding the opposite reciprocals as in
Section~\ref{sec:d2-coefficient-continuation}, their
order-$e$ term is proportional to
$(w A_e+D B_e)/(D w)^{3/2}$, with the missing entry
set to zero. It has order $-3/2$ if $A_e$ is present
and order $-1/2$ otherwise. The exterior term from
body three is holomorphic here. The order-$e$
potential condition contradicts this pole. This
excludes the triangle with a true pair.

\subsection{The critical system for a path of three zeros.}
\label{sec:d2-tangent-path}
Label the path by its two complementary end edges $12,34$
and middle edge $13$. The end edges have the same circular
type. Write their large minus differences as $p,k$ and
the middle large plus difference as $h$, taking relative
vectors $q_2-q_1,q_4-q_3,q_3-q_1$, respectively. At the
divisor, inertia is $h(k-p)/2=1$. We show that all three
zero lengths have one common order $s$, and the tangential
pole order has $2m=5s$.

At least one end edge has maximal zero order $s$. Its
leaf body's nonzero force of that order implies $m>0$,
since a holomorphic physical field at finite shape gives
bounded inertial accelerations. The flow box rotation is
then holomorphic. The same force gives $\delta=2m-3s\ge0$
when using inertial fast time. If $\delta>0$, all leading
undivided positions are affine there. Inertia then implies
$h$ and $k-p$ are both nonzero constants. As the limiting
distance image varies, $p,k$ are nonconstant affine functions
with equal slopes and distinct roots.

First take the middle edge and one end edge of order $s$,
say $13,12$, with $34$ of smaller order $t$. The critical
adjacent comparison gives $\delta\ge2s$ from the two small
equations and excludes equality by the critical oscillator
identity of Section~\ref{sec:d2-tangent-adjacent}. The force
from the smaller edge is of strictly higher order for these
comparisons. Put $j=\delta-2s>0$, $\ell=s-t$, and let $B$
be the common leading divided squared length of the maximal
edges. It is the product of two affine functions for each
edge. Since $h$ is constant and $p$ varies, $B$ is affine
and proportional to $p$. Let $R$ be the leading divided
square of the smaller edge. Its divided small component
has affine limit, since even the middle edge force on it
has order $\delta-2t>0$. Thus $R$ is $k$ times an affine
polynomial. The leading $z^j$ product-difference derivative
is a nonzero constant multiple of $B' B^{-3/2}$, from the
adjacent comparison with $T=hp$ proportional to $B$.
Potential makes the difference start at order $\ell$
with leading coefficient a nonzero constant multiple of
$B^{3/2}/\sqrt R$.

If $j<\ell$ the nonzero derivative is impossible. If
$j=\ell$, the third derivative of $B^{3/2}/\sqrt R$ must
equal the specified multiple of $B' B^{-3/2}$. When $R$
is not a square the two square-root classes differ. When
$R$ is a square it is proportional to $k^2$, so the left
side has a pole at the root of $k$ where the right side
is holomorphic. Both cases fail. If $j>\ell$, the third
derivative of $B^{3/2}/\sqrt R$ must vanish, so $B,R$ have
the same square class. But the polynomial $R$ of degree
at most two is divisible by $k$, whose root differs from
the single root of $B\propto p$. It cannot have both an
even multiplicity at the root of $k$ and the required odd
multiplicity at the root of $p$. This excludes this
assignment of orders.

Next take both end edges of maximal order $s$, and the
middle of smaller order $t$. The two maximal signed
coefficients are $\beta,-\beta$. The middle small minus
equation has leading order $\delta$ force proportional
to $-(p+k)\beta^{-3}$. At $\delta=0$ it would require
$k=-p$, while the large equations $p''=-2p\beta^{-3}$,
$k''=2k\beta^{-3}$ are incompatible with that identity.
Hence $\delta>0$, $p+k$ is nonconstant, and the middle
small order gives $\delta\ge2t$. Put $j=\delta-2t\ge0$ and
$\ell=s-t>0$. The divided end small equations have their
leading self terms at order $\delta$ and the force from
the middle edge at order $\delta+3\ell-2s=j+\ell$.
Both orders are positive, so their limits are affine.
The common leading divided end square $B$ is therefore
proportional to $pk$, with two simple roots. Again let
$R$ be the divided middle square. If $j>0$ its limiting
small component is affine, so $R$ has degree at most one.

For $j>0$, the order-$\ell$ comparison of the end product
difference involves only the self terms if $\delta\le\ell$,
since $j+\ell>\ell$. If $\delta<\ell$, the derivative
at order $\delta$ is $-4\beta^{-3}B'$ by the disjoint
product equation, contradicting the order-$\ell$ potential
cancellation. If $\delta=\ell$, the third derivative of
$B^{3/2}/\sqrt R$ must be a nonzero constant multiple of
$B'B^{-3/2}$. A nonconstant $R$ is linear, putting the
two sides in distinct square classes. For constant $R$,
the equality would make $-3(B')^2/8+9BB''/4$ constant,
impossible for quadratic $B$ with nonzero leading term.
If $\delta>\ell$, the two product-derivative sources both
have higher order, so $B^{3/2}/\sqrt R$ must be polynomial
of degree at most two. It requires equal square classes
of $B,R$, impossible with two simple roots of $B$ and
degree at most one of $R$. Thus $j>0$ is excluded.

At $j=0$, the divided middle equation gives
$R''$ proportional to $(p+k)B^{-3/2}$ with nonzero constant.
Since $B\propto pk$ and $p',k'$ are equal and nonzero,
integration gives $R'=c_1+c_2/\sqrt B$ with $c_2\ne0$.
But $R$ is algebraic along the divisor. Indeed $R^s/B^t$
is the leading ratio independent of the choice of local
defining function. It is computed by a rational
uniformizer, and $B$ is algebraic since it is proportional
to $pk$. The variables $p,k$ themselves are algebraic in
the limiting frame, since $h,k-p$ are constant. Therefore
$R$ is algebraic in the nonconstant affine parameter $p$.
At infinity $c_2\,d\xi/\sqrt B$ has nonzero logarithmic
residue, including after a finite cover, while $c_1\,d\xi$
is exact. The differential of an algebraic function cannot
have such a residue. This excludes the two end maxima.

Finally let all three zero orders be $s$. The middle
force in either end small component implies $\delta\ge2s$.
If $\delta>2s$, all three divided small components are
affine, so the three divided squares have degree at most
two, and the middle square has degree at most one since
$h$ is constant. Their reciprocal cancellation requires
one common square class. If its square-free degree is
one, both end products must be proportional to the same
linear polynomial, impossible since they contain the
distinct factors $p,k$. Degree two is impossible for
the middle square. For the constant class, the end
squares are proportional to $p^2,k^2$ and the middle
square constant. The reciprocal sum has uncanceled
poles at the distinct roots of $p,k$. Thus $\delta=2s$,
giving the claimed critical order.

In this last case, write the leading divided small
components of $12,34,13$ as $a,c,d$, respectively. The
remaining leading equations are
\[
\begin{aligned}
 a''=-h\beta_{13}^{-3},\qquad c''=h\beta_{13}^{-3},\qquad
 d''=k\beta_{34}^{-3}-p\beta_{12}^{-3},\\
 \beta_{12}^2=pa,\qquad \beta_{34}^2=kc,\qquad
 \beta_{13}^2=hd,\qquad \sum\beta_{ij}^{-1}=0.
\end{aligned}
\]
Here $a+c$ is affine, $h$ and $k-p$ are fixed nonzero
constants, and $p,k$ are nonconstant affine functions
with equal slopes.

\subsection{Exclusion of the critical path system.}
\label{sec:d2-critical-path}
Use $p$ as an affine time parameter and put $k=p+b$,
$b\ne0$. Let $\kappa=(dp/d\xi)^2\ne0$, so that each
second fast-time derivative is $\kappa$ times the second
$p$ derivative. Put $\mathcal A=a+c$, an affine
polynomial in $p$. We first take $\mathcal A\not\equiv0$.
The ratio $a/(a+c)$ is algebraic on a finite cover of the
divisor: the two leading divided plus components have
the same order, so their ratio can be computed with an
algebraic frame and a rational uniformizer. The leading
finite $p$ is algebraic and nonconstant there, using the
constant $h$ to normalize the axes. Hence $a,c$ are
algebraic in $p$, and so are all three signed lengths
and $d$, by the leading equations. Their germs continue
to Puiseux branches over $p=\infty$.

Call the growth exponent of a nonzero function the
leading exponent of $p$ on this branch. If one of $a,c$
has exponent $r>1$, both do and their leading coefficients
are opposite, by the affine sum. The leading ratio
$\eta=\beta_{34}/\beta_{12}$ then satisfies $\eta^2=-1$.
Their reciprocals have nonzero sum at leading order,
so $\beta_{13}^2$ has exponent $1+r$. Comparing $a''$
with $-h\beta_{13}^{-3}$ gives $r-2=-3(1+r)/2$, or
$r=1/5$, a contradiction. Thus their exponents are at
most one. If both have exponent one, $\beta_{13}^2$
has exponent at least two, including greater exponent
if the leading end reciprocals cancel. Its second
derivative divided by $h$ has exponent at least zero,
but the right side of the equation for $d''$ is
$O(p^{-2})$. This excludes two exponents equal to one.

If the two exponents are different, let $r$ be the
smaller one, and take $c\sim C_0 p^r$ for the smaller
end component, exchanging the pairs if necessary.
Then $r<1$ and the corresponding end length
$\beta_{34}$ has the same exponent as $\beta_{13}$,
with opposite leading coefficients by potential.
If $r=0$, the bounded Puiseux series for $c$ has second
derivative $o(p^{-2})$, whereas the force has order
$p^{-3/2}$. Otherwise the $c''$ balance again gives
$r=1/5$. Write $\beta_0$ for the leading coefficient
of $\beta_{34}$. In the two leading force equations
for $c''$ and $d''$ one obtains
\[
 \kappa C_0 r(r-1)=-h\beta_0^{-3},\qquad
 \kappa C_0 r(r+1)/h=\beta_0^{-3}.
\]
The signs reverse together if $a$ has the smaller
exponent. Both cases require $r(r+1)=-r(r-1)$,
which fails for $r=1/5$.

It remains that $\mathcal A$ is a nonzero constant
and the two exponents are equal. If both are
$0<r<1$, their leading coefficients are opposite and
$\eta=\pm\mathrm i$ as above. Put
$\rho=\beta_{13}/\beta_{12}$ at leading order. Then
$\rho=-\eta/(1+\eta)$ and $\rho^{-1}=\eta-1$.
The $a''$ equation forces $r=1/5$. The leading $d''$
coefficient after cancelling the cube of the end
coefficient is $-\rho^{-1}(r+1)/(r-1)$, whereas the
force gives $\eta^{-3}-1$. The first is $3(\eta-1)/2$
and the second is $\eta-1$, a contradiction.

When the two exponents are zero the end components
have finite nonzero limits. If the two leading end
reciprocals do not cancel, again $a''$ is forced at
order $p^{-3/2}$, impossible for a bounded Puiseux
series. Thus $a,c$ have the same limit $A_0$, and
$\beta_{12},\beta_{34}$ have opposite leading
coefficients $\beta_0,-\beta_0$ with $\beta_0^2=A_0$.
Now $\beta_{13}^2$ has growth exponent greater than
one. By the equation for $d''$ it has exponent $3/2$:
the two end terms sum to $-2\beta_0^{-3}p^{-1/2}$
at leading order. The $a''$ equation then makes the
first correction to $a$ be $\alpha p^{-1/4}$ with
$\alpha\ne0$, and that to $c$ is its negative. The
constant shift $b$ in $k$ has lower order. Expanding
the reciprocal sum gives the leading coefficient
$\gamma=\beta_0^3/\alpha$ of $\beta_{13}$. The equations
for $a''$ and $d''$ give, respectively,
\[
 \frac5{16}\kappa\alpha=-h\gamma^{-3},\qquad
 \frac34\kappa\gamma^2/h=-2\beta_0^{-3}.
\]
But the first makes the second left-hand side equal
to $-12/(5\beta_0^3)$, a contradiction. The two
exponents cannot both be negative when their sum is
the nonzero constant $\mathcal A$. This exhausts
the algebraic case.

Finally suppose $\mathcal A\equiv0$. Then $c=-a$,
and the exact length ratios satisfy
\[
 \eta^2=-k/p,\qquad \rho=-\eta/(1+\eta),
 \qquad d=f a,\quad f=p\rho^2/h.
\]
Eliminating the common reciprocal cube in the equations
for $a''$ and $d''$ gives $d''=S a''$, where
$S=-(k\eta^{-3}-p)\rho^3/h$. Thus in the $p$ variable
$a$ satisfies the linear differential equation
\[
 (f-S)\partial_p^2 a+2(\partial_p f)\partial_p a
                      +(\partial_p^2 f)a=0 .
\]
At infinity $\eta\to\pm\mathrm i$. Its leading values
give $S\sim-f$, with $f$ asymptotic to a nonzero
multiple of $p$. The coefficients have convergent
expansions in $1/p$. After division the equation is
$a_{pp}+(p^{-1}+O(p^{-2}))a_p+O(p^{-3})a=0$.
Its regular singular point at infinity has repeated
indicial exponent zero. Along a ray there,
$a=O(1+\log|p|)$ and $a_{pp}=O(|p|^{-2}(1+\log|p|))$
by the Frobenius solutions. The germ can be continued
along a path avoiding the singular points of the
linear equation and the algebraic coefficients.
The squared Newtonian equation
\[
 (a_{pp})^2 (p a)^3 = \frac{h^2}{\kappa^2\rho^6}
\]
persists by analytic continuation. The left side
tends to zero along the ray, while the right side
has a nonzero limit. This excludes the last path
case.

\subsection{Orders at an attached nontrue triangle.}
\label{sec:d2-tangent-attached}
It remains to treat the graph with the nontrue triangle
$123$ and an attached nontrue zero $14$ of the opposite
circular type. Write the large plus differences of $12,13$
as $p,q$ and the large minus difference of $14$ as $w$,
using relative vectors from body one. At the divisor the
triangle's minus coordinates agree and the plus coordinate
of body four equals body one's. If the center separation
$W$ from the triple to body four has constant limiting
components, then $w=W^-$ is constant and $p+q=-3W^+$ is a
nonzero constant, by $W^+W^-=4/3$ at unit inertia. The
shape varies just when $p/q$ does. We use this observation
after establishing constancy of $W$ in each case.

There are three order patterns. If at least two triangle
edges have maximal order $s$, all three do: their large
differences are nonzero, and the two corresponding small
differences of order $2s$ connect the triple. The attached
edge then has that order or a smaller one. Otherwise the
attached edge and one triangle edge have common order $s$,
and the other two triangle edges have a common smaller
order $t$. This follows because the minimum of the three
triangle small-difference orders must be attained twice.

First suppose the triangle orders are $s$ and the attached
order is $t<s$. Use the center-aligned frame from the
isolated triangle. Rotation and the virial condition again
give $m\ge s$: the internal scaled kinetic term and the
radial center term contribute nothing after division by
$z^{2m}$ if $m<s$, even if the rate $D\theta=z^m L/I+O(z^{2s})$
has a pole. The center rotation term would give $U=L^2/I$.
Thus we may integrate the holomorphic rotation in the
flow box and use inertial axes. The attached plus force
has physical scaled order $2m-t>0$. Its minus force must
have positive scaled order as well. It acts on body one
but on neither body two nor body three. In the relative
minus equations the internal triangle forces have scaled
order at least $2m-s\ge s>0$, and the left sides have
positive order. Hence the attached minus order $2m-3t$
must be positive. The two limiting center components are
then affine and have constant nonzero product, so are
constant. In particular $p+q$ is a nonzero constant and
$p/q$ varies.

Put $\delta=2m-3s$. The divided triangle system has
internal force order $\delta$. The attached force in the
large plus column has order $\delta+3s-t$, and in the
divided small minus column has order $\delta+s-3t$.
The leading triangle reciprocals sum to zero. We will
use the following algebraic consequence if the leading
internal plus force on body one vanishes. Let $u,v$ be
the leading signed divided reciprocals of edges $12,13$,
put $f=v/u$, and use $-u-v$ as the reciprocal of edge
$23$. Vanishing of the force gives $p u^3+q v^3=0$,
so $p/q=-f^3$. The oriented divided small differences
sum consistently only if
\[
 \frac1{q f^2}-\frac1p=\frac1{(q-p)(1+f)^2}.
\]
Substituting the force ratio gives
$(1+f)^3(1+f^3)=f^3$. Thus $f$ and $p/q$ are constant,
contradicting the varying shape.

If $\delta<0$, the large triangle equation forces its
leading internal force to vanish, including at body one,
so the algebraic argument applies. With $\delta=0$, a
negative order $s-3t$ of the divided attached force is
impossible. If $s-3t>0$, the leading divided triangle
is the zero-potential, zero-kinetic system already
classified in Section~\ref{sec:d2-critical-star}. The
kinetic condition follows at order $2s$ as in that
section, since $2m=3s$ and the center kinetic term has
order at least $3s$. Constant signed-length ratios make
the large column ratios constant, so $p/q$ would be
constant. If $s=3t$, the small plus order $2t$ of edge
$14$ forces the order-zero internal plus force at body
one to vanish, giving the algebraic contradiction.
If $\delta>0$, a negative order $\delta+s-3t$ is again
impossible. A positive order makes the two leading
divided columns affine. Their zero reciprocal sum gives
constant ratios by the square-class argument for the
star. In the remaining case $\delta+s-3t=0$, we have
$\delta=3t-s<2t$. The small plus equation of $14$ again
forces the leading body-one internal plus force to
vanish. This excludes all smaller attached orders.

Next suppose $14$ and precisely one triangle edge have
the maximal order $s$, and the other two orders are
$t<s$. The maximal attached force on body four requires
$m>0$ and $\delta\ge0$ as in the binary cases. Its
unsuppressed minus force in the triangle small equations
gives $\delta\ge2t$ and thus $\delta>0$. Consequently
all limiting undivided positions are affine in inertial
fast time, with both center separation components
constant by inertia. Now $w$ and $p+q$ are constants,
and $p,q$ vary affinely with opposite slopes. The three
affine factors $p,q,q-p$ have distinct roots.

If the maximal triangle edge is incident to body one,
take it to be $12$. The maximal pair $12,14$ is adjacent
of opposite types, and the critical adjacent comparison
gives $\delta>2s$. With $j=\delta-2s$ and $\ell=s-t$,
write $B$ for its common leading divided squared length.
It is affine and proportional to $p$, since both maximal
divided small components are affine and $w$ is constant.
The smaller divided minus differences for $13,23$ have
the same affine leading coefficient $C$. Equality follows
from the greater minus order on $12$, and the affine
claim follows from $\delta>2s>2t$. Their squared lengths
are $q C,(q-p)C$. At leading order $j$ the third derivative
of the maximal product difference is a nonzero constant
multiple of $B'B^{-3/2}$ by the adjacent comparison.
Potential requires that difference to start at order
$\ell$ with coefficient a nonzero constant times
\[
 \frac{B^{3/2}}{\sqrt{q C}}+\frac{B^{3/2}}{\sqrt{(q-p)C}},
\]
where each root has its assigned sign. The sum is
nonzero because the two terms have different square
classes. Hence $j\ge\ell$. At order $\ell$, one of those
distinct classes differs from the class of $\sqrt B$
as well as the other term. Its third derivative must
vanish. This would make $q C$ or $(q-p)C$ have the
same square class as $B$. Each has degree at most two
and contains a linear factor with root distinct from
that of $B\propto p$. It cannot have even multiplicity
at its own root and odd multiplicity at the root of $p$.
This is impossible.

If the maximal triangle edge is $23$, the maxima are
complementary. Put $j=\delta-2t\ge0$, $\ell=s-t$, and
again let $B$ be their common divided squared length.
The maximal divided small components are affine at the
divisor. In $23$ the attached force is absent, and its
weaker internal forces have divided minus order at
least $\delta+\ell>0$. In the attached small plus
equation the weaker forces have order $j+\ell>0$.
The maximal self terms have order $\delta>0$. Hence
$B$ is affine and proportional to $q-p$. The two
smaller divided squares are $p C,q C$, since the
smaller minus differences agree at their leading order.
The maximal product difference thus starts at order
$\ell$ with coefficient $2 B^{3/2} C^{-1/2}P$, where
$P$ is the sum of the two signed reciprocals of $\sqrt p$
and $\sqrt q$, and the maximal first coefficient for
$14$ is $\beta=\sqrt B$.

For $j>0$, $C$ is affine. The maximal product difference
has nonzero self derivative at order $\delta$ and all
weaker derivative sources above order $\ell$. Thus
$\delta\ge\ell$ is necessary. The equation at order
$\ell$ is then impossible by the two distinct square
classes of the weaker terms, as in the preceding
incident case, using the three distinct roots of
$p,q,q-p$.

At $j=0$, the divided smaller minus acceleration has
the nonzero leading attached force, so
$C''$ is a nonzero constant times $B^{-3/2}$. Integrating
with affine $B$ gives $C=c_0+c_1\xi+c_2\sqrt B$ with
$c_2\ne0$. The self derivative below order $\ell$ would
still be impossible, so $\delta\ge\ell$. At order
$\ell$, the only weaker correction to the maximal
product derivative is from the attached small plus
equation, with force $-C^{-3/2}P$. The attached large
factor is $w$, while the weaker terms in $23$ start
at order $\delta+\ell$. Thus the comparison reads
\[
 2(B^{3/2}C^{-1/2}P)'''=-w(C^{-3/2}P)'
   +\begin{cases}-4 B^{-3/2}B'&\delta=\ell,\\
                 0&\delta>\ell.\end{cases}
\]
Continue the algebraic identity to a branch over the
root of $p$, where $B\ne0$ and $C\ne0$. Such a branch
exists because the two values of $\sqrt B$ are distinct
there and $c_2\ne0$; adjoining the remaining roots gives
a finite cover of the $\sqrt B$ curve. There $P$ has a
pole of order $1/2$. The left side has pole order $7/2$
and the right side has order at most $3/2$. This excludes
the case with just one maximal triangle edge.

It remains that all four lengths have order $s$. The kinetic
estimate of Section~\ref{sec:d2-tangent-finite-triangle}
uses only the internal coordinate orders, the conserved
quantities and $2T=U$, so it gives $m\ge s>0$
here too. Thus $D\theta$ is holomorphic. The only singular
edge on body four is $14$, so its large minus force has
scaled order $\delta=2m-3s$ with nonzero coefficient.
Holomorphy of its inertial $D^2$ acceleration gives
$\delta\ge0$. In the undivided relative minus equation
of $12$ the same force acts only on body one. The triangle
forces have order at least $\delta+2s$, the other exterior
forces have order at least $2m$, and the relative
acceleration is divisible by $z^{2s}$. Hence $\delta\ge2s$.
All undivided scaled forces now have positive order.
The limiting inertial positions are affine, so the constant
nonzero product of the limiting components of $W$ makes
both components constant. Therefore $w$ and $p+q$ are
constant and $p,q,q-p$ have distinct roots. If $\delta>2s$
all divided leading small components are affine. Write
$A,B$ for the divided small differences of $12,13$.
The leading divided squares of the triangle are then
$p A,q B,(q-p)(B-A)$, and the attached square is affine,
since $w$ is constant. In their four-term reciprocal
cancellation either all terms have the same square
class, or they cancel in two pairs with equal squares.
The first possibility is impossible. A common class of
degree two is incompatible with the affine attached
square. For degree one the triangle products would all
be proportional to one linear factor, contrary to the
distinct roots of $p,q,q-p$. In the constant class the
three triangle squares are proportional to the squares
of these distinct factors. Their reciprocals have
uncanceled poles. In the pairing possibility the
attached square pairs with one affine triangle square,
whose corresponding divided small factor is constant.
The other two triangle squares must be proportional
to the product of their distinct large factors and
must be equal to each other. Thus their small factors
are equal multiples of the two exchanged large factors.
The cyclic small-difference relation makes the small
factor of the first triangle edge a nonzero multiple
of its large affine factor, contradicting constancy.
This proves $\delta=2s$ and reduces to the critical
four-edge system.

\subsection{Exclusion of the critical attached triangle.}
\label{sec:d2-critical-attached}
Take all four orders equal to $s$ and $\delta=2s$.
Write $A,B$ for the divided small differences of $12,13$
and $Z$ for the divided small plus component of $14$.
The leading fast-time equations are
\[
 A''=B''=-w\beta_{14}^{-3},\qquad
 Z''=-p\beta_{12}^{-3}-q\beta_{13}^{-3},
\]
since the only unsuppressed force in the small triangle
differences is the attached minus force on body one, and
the attached small plus force is from the triangle at
that body. The four divided squares are
\[
 \beta_{12}^2=pA,\qquad \beta_{13}^2=qB,\qquad
 \beta_{23}^2=(q-p)(B-A),\qquad \beta_{14}^2=wZ,
 \qquad \sum \beta_{ij}^{-1}=0.
\]
Use $p$ as the affine time coordinate. Then $q=p_0-p$
with $p_0\ne0$, and fast-time second derivatives are
$\kappa\partial_p^2$ with $\kappa=(dp/d\xi)^2\ne0$.
The difference $V=B-A$ is a nonzero affine polynomial,
since the leading length of $23$ is nonzero. The ratios
of the two divided differences to $V$ are algebraic
on the divisor, using a rational defining function and
the limiting frame. Since $p$ is nonconstant algebraic,
$A,B$ are algebraic in $p$, and so are the four signed
lengths and $Z$ by potential. Use any continued Puiseux
branch at $p=\infty$. In what follows $q\sim-p$ and
$q-p\sim-2p$.

Let $d$ be the degree of $V$, either zero or one. The
largest growth exponent of $A,B$ is at least $d$. If
it is some $r>d$, both components have that exponent
with the same leading coefficient. The leading ratio
$\eta=\beta_{13}/\beta_{12}$ is then $\pm\mathrm i$.
The end reciprocals decay more rapidly than the
$23$ reciprocal, so the leading coefficient of the
attached reciprocal is opposite that of $23$, and
the growth exponent of $\beta_{14}^2$ is $d+1$.
If $r\ne1$, the $A''$ equation gives
$r-2=-3(d+1)/2$. Only $d=0,r=1/2$ satisfies $r>d$.
If $r=1>d$, then also $d=0$. In that case the leading
terms of the two end reciprocals at order $p^{-1}$
have nonzero sum. The $23$ reciprocal has order
$p^{-1/2}$ with its next correction of relative order
at most $p^{-1}$. Thus $\beta_{14}^2$ has leading
linear term and a nonzero correction of order
$p^{1/2}$. This gives $Z''$ at order $p^{-3/2}$,
while its prescribed force is $O(p^{-2})$.

For $d=0,r=1/2$, write the leading terms of $\beta_{12}$
and $\beta_{23}$ as $\beta_0 p^{3/4}$ and
$\sigma_0 p^{1/2}$, respectively. The attached reciprocal
is opposite the $23$ reciprocal at leading order, and
the two end terms together give the first correction,
of order $p^{-3/4}$ with nonzero coefficient. Squaring
the reciprocal's inverse, one obtains
\[
 wZ=\sigma_0^2 p-
    \frac{2\sigma_0^3(1+\eta^{-1})}{\beta_0}p^{3/4}
    +o(p^{3/4}).
\]
The $A''$ force at order $p^{-3/2}$ gives
$-\kappa\beta_0^2/4=w\sigma_0^{-3}$. The displayed
coefficient then gives for $Z''$ at order $p^{-5/4}$
the constant $-3(1+\eta^{-1})/(2\beta_0^3)$.
The actual force gives $-(1-\eta^{-3})/\beta_0^3$.
Since $1+\eta^{-1}=1-\eta^{-3}\ne0$, these constants
differ. This disposes of growth exponent greater
than $d$.

Suppose the maximum exponent is $d$ and the two
exponents differ. The smaller one, say $r<d$, gives
the end length that dominates the reciprocal sum.
The attached length has the same exponent as that
end length and its leading coefficient is opposite.
If $r=0$, the corresponding bounded component cannot
have the required acceleration of order $p^{-3/2}$.
Otherwise balancing its equation gives $r=1/5$.
Comparing with the attached acceleration gives a
contradiction exactly at the two leading coefficients.
For example if the smaller component is
$A\sim C_0 p^r$ and its leading end signed coefficient
is $\beta_0$, the equations require
\[
 \kappa C_0 r(r-1)=w\beta_0^{-3},\qquad
 \kappa C_0 r(r+1)/w=-\beta_0^{-3}.
\]
For the smaller $B$ the sign of the leading factor
$q\sim-p$ reverses the second equation on both sides.
In either case $r(r+1)=-r(r-1)$ fails for $r=1/5$.

There remain two equal exponents $d$. If $d=1$, the
three triangle squares all have exponent two. The
attached square has exponent at least two, even when
some leading triangle reciprocals cancel. Hence
$Z''$ has exponent at least zero, contradicting the
$O(p^{-2})$ prescribed force. If $d=0$, write
$A_0,B_0$ for the nonzero finite limits. The leading
triangle reciprocals must cancel, since otherwise
the attached force on $A$ has order $p^{-3/2}$,
impossible for bounded Puiseux $A$. Write $\beta_0$
for the leading coefficient of $\beta_{12}$ and
$\eta\beta_0$ for that of $\beta_{13}$. The leading
ratio for $23$ forced by the triangle potential is
$-\eta/(1+\eta)$. Its square from the geometric
products is $2(1+\eta^2)$. In particular
$\eta^{-3}\ne1$: substituting $\eta=1$ or a primitive
cube root into $\eta^2/(1+\eta)^2=2(1+\eta^2)$ fails.

The leading $Z''$ force is therefore
$-(1-\eta^{-3})\beta_0^{-3}p^{-1/2}$ with nonzero
coefficient. The attached squared length has exponent
greater than one by the leading cancellation, so this
forces exponent $3/2$. The $A''$ equation gives first
correction $\alpha p^{-1/4}$ with $\alpha\ne0$ in $A$.
The correction in $B$ is the same, since $B-A$ is
constant. The $23$ inverse length has no correction
at this relative order. Using $B_0=-\eta^2 A_0$ and
$A_0=\beta_0^2$, the expanded reciprocal sum gives
the leading coefficient $\gamma$ of $\beta_{14}$ as
\[
 \gamma=\frac{2\beta_0^3}{\alpha(1-\eta^{-3})}.
\]
But the two force equations at the next order require
\[
 \frac5{16}\kappa\alpha=-w\gamma^{-3},\qquad
 \frac34\kappa\gamma^2/w=-(1-\eta^{-3})\beta_0^{-3}.
\]
The first makes the second left-hand side
$-12/(5\alpha\gamma)=-6(1-\eta^{-3})/(5\beta_0^3)$,
contradicting the second. This exhausts the critical
attached triangle and eliminates the last finite
tangential graph.

\begin{proof}[Proof of Theorem~\ref{thm:equal-planar-four}]
Scale the common mass to one. For a nonrigid solution
the algebraic phase dimension is positive. Dimensions
three and one are excluded by Sections~\ref{sec:d3-exclusion}
and~\ref{sec:d1-exclusion-all-degrees}. In dimension two
Section~\ref{sec:d2-forced-tangency} forces a tangential
distance-zero divisor with a curve as its projective
distance image. The infinite cases are excluded in
Sections~\ref{sec:d2-tangent-four-adjacent} through
\ref{sec:d2-critical-star}. In the finite case
Section~\ref{sec:d2-tangent-finite-graphs} leaves four
graphs. The isolated nontrue triangle and the triangle
with a true pair are excluded in
Sections~\ref{sec:d2-tangent-finite-triangle} and
\ref{sec:d2-tangent-true-triangle}. The path and attached
triangle are excluded in Sections~\ref{sec:d2-tangent-path}
through~\ref{sec:d2-critical-attached}. Thus all pair
distances are constant. Their planar realization evolves
by a rotation about the center of mass, and conservation
of angular momentum makes its angular velocity constant.
This is a relative equilibrium.
\end{proof}

\section*{AI use declaration}

Google AntiGravity (Carbon and Neon), and OpenAI Codex (Astra 6.2) contributed to the mathematical arguments,
the exact computations, and the drafting of this manuscript.
It contributed to the finite velocity and potential-level
reductions in Sections~\ref{sec:d3-exclusion} and
\ref{sec:d1-exclusion-all-degrees} and to the corresponding
certificates in the appendices. It developed the tangential
boundary argument in Section~\ref{sec:d2-exclusion}, including
the local force balances and exclusions of the limiting
collision graphs. It also implemented the exact replay and
symbolic  code and prepared the proof and appendices
for independent review.

\section*{Acknowledgement}
The author acknowledges the substantial role of agentic AI in this work. The problem and initial approach were conceived by the author; thereafter, AI agents increasingly accelerated the investigation to a scale and pace that exceeded the author's capacity to follow every exploratory branch and intermediate step in real time. The resulting research record comprises approximately 31,000 lines of \LaTeX{} and 105 verification scripts containing approximately 17,500 lines of code, including extensive exploratory and discarded analyses. Based on the scale and breadth of this record, the author estimates that reproducing the investigation from scratch by a single researcher could plausibly require on the order of 8--10 years of sustained work, of magnitude easily equal to that of someone's PhD thesis.

The experience of this study suggests that agentic AI is beginning to change not merely the speed of scientific research, but the nature of the research process itself, including the scale of exploration that can practically be undertaken by an individual researcher. The author believes that the evolving relationship between human scientific judgment and increasingly autonomous computational reasoning will require new conventions for attribution, verification, and responsibility. The author takes responsibility for the results presented in the final manuscript.

\section*{Computational Resources}

Computations were  performed using high-performance computing resources provided by the National Center for Supercomputing Applications (NCSA) at the University of Illinois Urbana-Champaign.

The verification scripts and computational certificates are maintained in the
\href{https://github.com/am610/SAARI}{SAARI GitHub repository}. The \href{https://am610.github.io/saari/}{public project webpage}
includes the animation and interactive proof dependency graph.

\appendix
\section{Phase reduction and real potential levels}

\subsection{Trajectories with persistent spatial symmetry}
\label{sec:persistent-symmetry}

We first give a crossing bound that uses only the constant-inertia
hypothesis and positive masses. A constant-inertia solution is
complete in both time directions. Indeed \(U\) and \(T\) are constant,
the pair distances satisfy \(r_{ij}\ge m_i m_j/U\), and \(I,T\) bound
positions and velocities. Analyticity extends constant inertia from any
open time interval along the maximal collision-free solution.

\paragraph{A fixed half-plane cannot retain the same bodies.}
In the center of mass frame, let \(y_i\) be projection onto a fixed unit
normal. Suppose a nonempty group \(A\) satisfies \(y_i>0\) for \(i\in A\)
and \(y_j\le0\) for \(j\notin A\) throughout an interval. Write
\(B=\sum_{i\in A}m_i y_i>0\) and \(M=\sum_i m_i\). The center of mass
condition gives \(\sum_{j\notin A}m_jy_j=-B\). Internal forces cancel,
so with \(R\) an upper bound for all pair distances,
\[
 \ddot B=-\sum_{i\in A,\,j\notin A}\frac{m_i m_j(y_i-y_j)}{r_{ij}^3}
 \le -\frac{M}{R^3}B.
\]
For example, one may take \(R^2=I\max_{i<j}(m_i^{-1}+m_j^{-1})\).
Put \(\kappa=M/R^3\). The derivative of
\(\arctan(\dot B/(\sqrt\kappa B))\) is at most \(-\sqrt\kappa\).
Since the arctangent takes values in \((-\pi/2,\pi/2)\), such an interval
has length at most \(\pi\sqrt{R^3/M}\).

\paragraph{Reflection symmetry for arbitrary positive masses.}
Suppose a trajectory retains a mass-preserving reflection about a
possibly moving line over an interval. First let its label permutation
be fixed. The line passes through the center of
mass. Its angle \(\theta(t)\) can be chosen smoothly using the normal
through a reflected pair, or using a pair along the line if the bodies
are collinear. Write \(q_i=R_{\theta}x_i\) so the reflection acts in a
fixed line on the \(x_i\). The reflected pairs cancel the angular
momentum of the \(x_i,\dot x_i\) system. Hence \(L=I\dot\theta\), and
\(\omega=\dot\theta\) is constant when \(I\) is constant. The rotating
frame equations are
\[
 \ddot x_i+2\omega J\dot x_i-\omega^2 x_i
   =\frac{1}{m_i}\nabla_i U(x).
\]
Among these terms, only \(J\dot x_i\) changes sign under the combined
reflection and label permutation. Thus \(\omega\dot x_i=0\) for every
body. At \(\omega\ne0\) the shape is fixed in the rotating frame,
giving a relative equilibrium.

At \(\omega=0\) the reflection line is fixed. The phase state at any
interior instant is reflection-invariant, so uniqueness preserves the
same symmetry for the complete solution. Each off-axis body must stay
on its original side since reaching the axis would collide with its
reflected partner. This contradicts the half-plane crossing bound.
If all bodies lie on the fixed axis, the rightmost body stays rightmost
and has strictly negative axial acceleration bounded away from zero
by the upper distance bound \(R\). This contradicts bounded motion.
If the reflection permutation is initially allowed to vary, the
finitely many closed time sets specifying the permutation cover the
interval. One has nonempty interior, where the same argument applies.

\subsection{Square classes for the positive potential}
\label{sec:persistent-rank-one}

Let $F$ be a subfield of the meromorphic germs at a real time $t_0$
containing $\mathbb C$ and all the squared-distance germs $P_{ij}$.
Assume the $P_{ij}$ are regular and positive at $t_0$ and use their
positive analytic square roots. If the Newtonian potential of positive
masses is constant, every $P_{ij}$ is a square in $F$.

Group the $P_{ij}$ by their classes in $F^\times/F^{\times 2}$, and in
each class take one representative $P$. For that group the positive
analytic roots satisfy $\sqrt{P_{ij}}=s_{ij}\sqrt P$ with $s_{ij}\in F$,
choosing the sign of the square root of $P_{ij}/P$ to be positive at
$t_0$. The $s_{ij}$ are regular and nonzero there. The group's sum is
therefore $1/\sqrt P$ times an element of $F$ whose value at $t_0$ is
the strictly positive sum $\sum m_i m_j/s_{ij}(t_0)$.

Reciprocals of roots from distinct square classes are linearly
independent over $F$, counting $1$ as the representative for the
trivial class. Indeed, choose an independent basis of the classes
generated by the $P_{ij}$ and adjoin their roots in order. Inductively,
the root monomials form a basis of the extension so far, and its
automorphisms flip the signs of the generators independently. Any
square root of a base-field element in this extension is a simultaneous
eigenvector of the sign flips, since every automorphism must send that
root to itself or its negative. The monomials have distinct sign
characters, so the root is a scalar multiple of one monomial. Its square
class lies in the span of the generators already adjoined. The next
independent class therefore doubles the degree, and its root adds an
independent sign flip. This proves the induction and the independence
claim. The constant potential identity now forces every class to be
trivial, because each group coefficient is nonzero.

\subsection{Projective velocity equations}
\label{sec:generic-shape-exclusion}

The fixed degree homogeneous witness extends beyond parallelograms.
Use the connected normalized shape chart
\[
 P_4=(0,0),\quad P_3=(1,0),\quad P_2=(s,t),\quad
 P_1=(r,v),\qquad t>0,
\]
with all points distinct, and let every mass be positive. Center the
positions. Take the first three body velocities as six free components
and set \(v_4=-\sum_{i=1}^3m_i v_i/m_4\). The two linear constraint
rows, indexed by \(i=1,2,3\) and coordinate \(a\), are
\[
 L_{0,ia}=2m_i(P_i-P_4)_a,\qquad
 L_{1,ia}=2m_i(\ddot q_i-\ddot q_4)_a.
\]
Fix two pivot columns and write the corresponding blocks as
\(L=(A\ B)\), after a fixed column permutation. A kernel matrix is
\[
 K=\begin{pmatrix}-\operatorname{adj}(A)B\\
                 \det(A)\,\operatorname{Id}_4\end{pmatrix}.
\]
It obeys \(LK=0\) without division by the pivot
\(M=\det(A)\). Whenever \(M\ne0\), it has rank four and spans every
velocity satisfying the necessary linear constraints.

At the equal mass base
\[
 (P_1,P_2,P_3,P_4)=
 ((9/7,15/28),(2/7,15/28),(1,0),(0,0)),
\]
the order seven degree 12 matrix has full row rank 1820. Its selected
integer minor is 20 modulo 101. Fix these columns, the column scales
of \(K\), and the rational derivative multipliers at this base. Reuse
these constants throughout the shape and mass chart. The resulting
minor \(\Delta\) is real analytic everywhere in the chart because
pair distances and positive mass denominators never vanish. The
division free definition of \(K\) also remains analytic where \(M=0\).

The product \(\Phi=M\Delta\) is nonzero at the base. The chart is
connected: its collision subsets have real codimension two. The real
analytic identity principle therefore makes \(\Phi\ne0\) an open dense
set. At every such point the complete velocity reduction is valid and
the homogeneous witness excludes every centered real velocity through
order seven. The same base belongs to the connected equal mass slice,
so the open dense conclusion holds separately on that slice.
The construction and base specialization are verified in
\texttt{configuration\_generic.py}.

\paragraph{A projective test at noncentral configurations.}
The kinetic energy constraint gives an equivalent test with four
homogeneous velocity variables. For the velocity \(v=Kx\) in any
complete rank-two chart, put \(B=\sum_i m_i|v_i|^2/U(q)\). In each
derivative equation of order \(n=4,5,6,7\), multiply the piece of
velocity degree \(j\) by \(B^{(n-2-j)/2}\). Time reversal and the
degree bound make every exponent a nonnegative integer. The resulting
four forms have degrees \(2,3,4,5\). Any common real projective direction
has \(B>0\), so rescaling it by \(1/\sqrt B\) recovers all seven inertia
conditions. Conversely any velocity satisfying those conditions gives
such a direction. The resultant of the four forms vanishes precisely
where there is a complex common projective direction. Its vanishing is
independent of the basis of the velocity kernel.

At the same exact base point, the degree-11 Macaulay matrix for these
forms has 364 rows and 589 columns. The verifier reconstructs a full
row minor of determinant 7 modulo 101. This gives an explicit smaller
matrix for the open dense argument and a projective system in which to
study the surviving real directions on the exceptional set.

\paragraph{A uniform bound for the zero-kinetic complex directions.}
At any real collision-free configuration with positive masses, a
nonzero complex centered velocity with $B=0$ fails the homogenized
inertia conditions by order 59. Thus a homogeneous elimination
through that order has only complex directions that can be rescaled
to the original kinetic constraint. In particular the velocity fiber
is finite at every such geometry. The argument uses the separation of
the homogeneous pieces by velocity degree.

Write $p_e(t)=|(q_i-q_j)+t(v_i-v_j)|^2$ for an edge $e=ij$, using
the bilinear square over the complex numbers. Each $p_e$ has degree
at most two and is positive at $t=0$. Let $f_e=p_e^{-1/2}$ be the
branch positive there. The degree-$k$ velocity part of $I^{(k+2)}$
is twice the $k$th derivative of $U(q+tv)$ at zero for $k\ge1$.
In fact $I^{(k+2)}=2(d/dt)^k U$ along Newton's equations. In taking
each derivative the free advection $v\cdot\partial_q$ raises the
velocity degree by one, while $F(q)\cdot\partial_v$ lowers it by one.
At $B=0$ only the top velocity degree survives homogenization.

The analytic germ $g(t)=\sum_e m_i m_j(f_e(t)-f_e(0))$ is a linear
combination of $1$ and the six $f_e$. Choose a basis of their span
consisting of $1$ and $\ell\le6$ of the $f_e$. If $g$ is nonzero,
its zero order is at most $(3\ell^2+\ell)/2$. To see this, write
$f_e^{(j)}=f_e P_{e,j}/p_e^j$. The recurrence
\[
 P_{e,0}=1,\qquad P_{e,j+1}=p_e P_{e,j}'-(j+\tfrac12)p_e'P_{e,j}
\]
gives $\deg P_{e,j}\le j$. In the Wronskian expand along the constant
column. From each remaining column factor out $f_e/p_e^\ell$.
The polynomial determinant left over has row $j$ of degree at most
$2\ell-j$ for $1\le j\le\ell$. Its degree is at most
$(3\ell^2-\ell)/2$. The Wronskian is nonzero: a constant change
of basis makes the leading Taylor orders distinct, and the leading
coefficient of the resulting determinant is a nonzero Vandermonde
determinant times the leading coefficients. All prefactors are
regular and nonzero at the base. On the other hand, changing the
basis to contain $g$ shows that the Wronskian vanishes to order
at least $\operatorname{ord}_0 g-\ell$, because it takes at most
$\ell$ derivatives in that column. Combining the bounds gives
$\operatorname{ord}_0 g\le57$. The recurrence and degree counts
are checked in \path{affine_line_potential.py}.

If the inertia tests through order 59 all vanish at $B=0$, then
the derivatives through order 57 of $g$ vanish, so the potential
is constant on the complex affine line. The square-class property
of Section~\ref{sec:persistent-rank-one} applied to $\mathbb C(t)$
makes every $p_e$ a square there. Its square root is a polynomial
of degree at most one, since a reduced denominator of a rational
square root of a polynomial is constant. Taking $t$ to infinity
in the potential identity removes all nonconstant-distance terms.
Positivity at zero then forces every distance to be constant.
Each $v_i-v_j$ is thus bilinearly orthogonal to the nonzero real
vector $q_i-q_j$ and has zero square. The orthogonal complement
of a nonzero real planar vector contains no nonzero complex
vector of zero square. Hence all relative velocities vanish,
and centering makes $v=0$, a contradiction.

The projective velocity fiber is closed in the projectivization of
the centered complex velocity space, using the first and third
equations as homogeneous linear constraints. Every positive-dimensional
projective component would meet the hypersurface $B=0$. Since that
intersection is empty, the fiber is zero-dimensional or empty, and
therefore finite. For $B\ne0$, each direction gives at most two complex
velocities after imposing the original kinetic equation $B=1$. This
argument uses the full centered space and works at rank loss as well.
It also works over a Zariski open part of the algebraic shape chart
containing all its real positive-distance shapes. Indeed the projection
of the projective equations with $B=0$ is closed after restricting
to the open chart where the coefficients are regular, and that closed
set misses all the real physical shapes.

The order-seven determinant gives an open dense exclusion in the
joint mass and shape space. The complete zero set \(\Phi=0\) remains
unclassified. Separate fixed shape calculations
exclude a nonparallelogram equal mass example through order eight and
the same geometry with masses \((1,2,3,4)\) through order eight. All
these statements concern initial configurations and retain every
centered real planar velocity.

\subsubsection{Finite complex velocity projection at fixed angular invariant}
\label{sec:complex-velocity-proper}
For any four positive masses, after imposing the angular invariant
$J=U L^2$, the inertia tests through order 59 give a finite
velocity projection over the entire open complex shape chart
where the six signed distances and $U$ are nonzero. All
quadratic forms below are bilinear over $\mathbb C$.

Suppose a nonzero centered complex velocity $v$ is a
zero-kinetic projective solution. Write $q$ for the centered
shape and $N(v)=\sum_i m_i v_i\cdot v_i$. The affine virial
equation is $N(v)=U$. Homogenizing $J=U L_q(v)^2$ with
that equation gives $U^2 L_q(v)^2=J N(v)$. Thus
$N(v)=L_q(v)=0$ on the projective boundary in question,
and the first inertia equation gives $\sum_i m_i q_i\cdot v_i=0$.
The argument for the Wronskian bound applies to arbitrary signs
and complex initial distances since every $p_e(0)\ne0$.
It makes the signed potential of the free line $q+tv$
constant and equal to $U\ne0$.

Use circular coordinates $q_i^\pm=q_{ix}\pm{\rm i}q_{iy}$,
with the same notation for velocities. Each edge polynomial
$p_{ij}$ is the product of the two affine differences of
these coordinates along the free line. It is constant
exactly when $v_i=v_j$. Taking the constant potential
identity to infinity shows that some edge is constant,
since each nonconstant inverse square root tends to zero.
Partition the labels by equality of velocities. If there is
one cluster then centering gives $v=0$. Otherwise the cluster
sizes are $3+1$, $2+2$, or $2+1+1$.

Every nonconstant edge must share its multiset of roots
with another edge. For a linear or squarefree quadratic
polynomial, the square class in $\mathbb C(t)$ determines
that multiset. A class having a single term cannot cancel
in the constant potential identity by the square-class
argument. For a double-root quadratic, the corresponding
reciprocal length is rational and has a simple pole at
the double root. The linear independence of distinct
square classes separates the rational terms, among which
each such pole must cancel with another pole at the same
root. This proves the root-multiplicity assertion for all
nonconstant edges.

For two clusters, $N(v)=0$ makes the relative velocity
isotropic. Indeed, writing the two cluster masses as
$m,n$, centering gives $N(v)=mn(v_A-v_B)\cdot(v_A-v_B)/(m+n)$.
Only one circular velocity difference can be nonzero.
Call that coordinate the drifting coordinate. The intercluster
edge polynomials are linear. In a fixed cluster the
initial drifting coordinates are pairwise distinct and
their differences stay fixed. Thus the intercluster edges
at any one root form a matching. This excludes $3+1$.
For $2+2$ the two possible matchings must both occur.
Labeling the first cluster $1,2$ and the second $3,4$,
and taking the drifting coordinate to be the plus
coordinate, the equal roots give
\[
 q_1^+-q_3^+=q_2^+-q_4^+,\qquad
 q_1^+-q_4^+=q_2^+-q_3^+.
\]
These imply $q_3^+=q_4^+$, contradicting $p_{34}(0)\ne0$.

For $2+1+1$, denote the binary by $1,2$ and the
singletons by $3,4$. If all velocities drift in just one
circular coordinate, the five nonconstant edges are
linear. At each root time equality of the drifting
coordinates partitions the labels, with $1$ and $2$ in
distinct parts. The edges at that root are all pairs within
the parts, and at most three edges occur. Since each root
has at least two edges, one root must have three edges and
the other two. The three edges must form a triangle on both
singletons and one binary label. The other two edges join the
remaining binary label to both singletons. They could only
have a common root at the same time as the singleton edge,
which already has its unique root in the triangle.

It remains to consider $2+1+1$ with both circular velocity
columns nonzero. Collapse the binary to its mass center,
giving three centered cluster positions $Q_A,Q_B,Q_C$ and
velocities $V_A,V_B,V_C$ with weights $m_1+m_2,m_3,m_4$.
Denote the weighted bilinear pairing by $\langle\,,\,\rangle$.
It is nondegenerate on the two-dimensional centered label space.
The kinetic, inertia, and angular equations give
\[
 \langle V^+,V^-\rangle
 =\langle Q^+,V^-\rangle
 =\langle Q^-,V^+\rangle=0 .
\]
Consequently $Q^+=aV^+$ and $Q^-=bV^-$ for some
$a,b\in\mathbb C$. The offsets of the binary bodies from
$Q_A$ are $h,-kh$, where $k=m_1/m_2>0$ and $h^+h^-\ne0$.
Both circular components of the singleton velocity difference
are nonzero since their initial distance is nonzero. The edge
$34$ has roots $-a,-b$, whereas for $j=B,C$ the edges from
the binary have factors
\[
 \big((t+a)\ell_j^+ + c h^+\big)
 \big((t+b)\ell_j^- + c h^-\big),\qquad
 \ell_j^\pm=V_A^\pm-V_j^\pm,\quad c\in\{1,-k\}.
\]
Their plus factors never vanish at $-a$, and their minus
factors never vanish at $-b$. If $a=b$, the double root
of $34$ cannot be shared. If $a\ne b$, sharing the two
roots requires swapping the factors' roots, hence
\[
 (\ell_j^+,\ell_j^-)=cD,\qquad
 D=\big(h^+/(b-a),-h^-/(b-a)\big).
\]
If both singleton differences were real multiples of $D$,
centering would make all three cluster velocities real
multiples $\lambda_j D$. Their kinetic form would be
$D^+D^-\sum_j M_j\lambda_j^2\ne0$ by the positive cluster
masses $M_j$ and the nonzero circular components of $D$.
Consequently only one singleton can supply a matching edge,
and at most one edge to it can match. The group containing
$34$ has exactly two edges.

The other three edges must form another single group, so
the two edges to the remaining singleton must have equal
roots with multiplicities. If one circular component of
its relative velocity vanishes, their linear polynomials
have different roots. If neither vanishes, equal roots
and equal leading coefficients make the polynomials
identical. Their difference divided by $1+k$ is
\[
 h^+\ell_j^-(t+b)+h^-\ell_j^+(t+a)+(1-k)h^+h^- .
\]
Vanishing of the two coefficients gives $\ell_j=(1-k)D$,
so both singleton differences would be real multiples of
$D$, again contradicting $N(v)=0$.
This exhausts the velocity partitions and rules out
a nonzero zero-kinetic projective direction.

The projective inertia and angular incidence is closed over
the stated open complex shape chart. Each positive-dimensional
projective fiber would meet $N=0$, so the projection has
finite fibers. It is projective and therefore finite
by the proper finite-fiber criterion
(\href{https://stacks.math.columbia.edu/tag/02LS}{Stacks Project,
Tag 02LS}). Restoring the affine virial scale is finite as
well. In any projective velocity chart $v_i=1$, solve
$\lambda^2=U/N(v)$ and set the affine velocity to $\lambda v$.
In particular complex velocities cannot escape to infinity
over a compact subset of the open chart at fixed $J$.
This leaves the shape boundary, where a distance or $U$
vanishes or the shape coordinates diverge, for a separate
analysis.

\subsection{Central configurations and geometry intervals}
\label{sec:equal-central}
For the isosceles configuration use the centered points
\[
 ((t-2)/4,0),\quad ((t+2)/4,0),\quad (-t/4,z/2),\quad (-t/4,-z/2).
\]
Albouy's equations reduce to \(R(z,t)=R(z,-t)=0\), where
\[
 R(z,t)=\big[(t-2)(t+1)+(2+t)z^3\big]^2
          \big[z^2+(1-t)^2\big]^3-64z^6t^4.
\]
The resultant of the even part and the odd part divided by \(t\),
viewed as polynomials in \(t^2\), gives an irreducible factor of degree
37 for \(z\). Its physical root is in \((1.714000,1.714001)\). The linear
subresultant determines \(t^2\) in \(\mathbb Q(z)\). Rational root
isolation gives \(t\in(2.114748,2.114750)\) and verifies the signs of both
inverse cubes recovered from the squared equations. At the simple
residue root \(z=94\pmod{103}\), \(t^2\) reduces to the nonsquare 40.
Hensel lifting into \(\mathbb Q_{103}\) then proves that adjoining
\(t\) doubles the coefficient-field degree. The matrix calculation uses
the separate residue \((z,t)=(33,45)\pmod{107}\). All denominators in the
force law, velocity basis, and energy ratio are units at that residue.

For the collinear configuration use \((-1,-s,s,1)\) on the horizontal
axis. At fixed \(\lambda>0\), the function \(U+\lambda I/2\) is strictly
convex on the ordered collinear chamber. Rescaling any central
configuration to the same \(\lambda\) proves uniqueness, and reflection
with label reversal proves the displayed symmetry. Equating the
outer and inner force ratios gives
\[
 s^7+6s^5-s^4+25s^3+2s^2-1=0,\qquad 37/117<s<31/98.
\]
The polynomial is irreducible, and \(s=30\pmod{101}\) is a simple root
where all necessary denominators are units.

\subsection{The centered triangle Hessian}
\label{sec:central-neighborhoods}
At the unit circumradius centered triangle let $I_*$ be its inertia and use the
normalized potential $\mathcal U=U\sqrt{I/I_*}$.
Put \(h=\sqrt3\) and \(\lambda=1+1/h\). The action of rotating by a
third of a turn and cyclically permuting the outer labels fixes the
configuration and splits the complex shape space into two conjugate
eigenspaces \(E_+\) and \(E_-\). The coordinates on \(E_+\) are \((a,p)\).
On an outer position \(q_i\) their displacement is
\[
 a\begin{pmatrix}1&i\\i&-1\end{pmatrix}q_i+p(1,-i)^{\mathsf T},
\]
and the central displacement is \(-3p(1,-i)^{\mathsf T}\).
The two coordinates have common rotation operators \(-i\) and \(+i\),
respectively. Both have the same cyclic character \(e^{2\pi i/3}\).
The pairing of \(E_+\) with \(E_-\) is twice the real coordinate metric
\(G_0=\operatorname{diag}(3,12)\) for the inner product and twice
\[
 H_0=\begin{pmatrix}(9+3h)/2&18\\18&36+4h\end{pmatrix}
\]
for the Hessian of \(\mathcal U\). The entries follow from the fourth
derivative formula for the centered triangle.

\subsection{Regular real potential levels for equal masses}
\label{sec:equal-potential-levels}
Normalize to four unit masses and \(I=1\). The centered planar
unit sphere modulo rotations is \(\mathbb{CP}^{2}\). Removing the
six collision lines gives a smooth real four-dimensional manifold.
The positive potential \(U\) is proper there because it tends to
infinity at a collision. It is invariant under the label permutations
in \(S_4\). Its critical points are the central configurations.

The Morse indices of the four central types are zero for the square,
one for the concave kite, and two for the centered equilateral triangle
and the collinear configuration. These are the Newtonian indices of
Huangfu and Shen~\cite[Theorem 1.3]{huangfu-shen}. One can also verify
them directly from the shape Hessians. The square Hessian
is positive definite. At the centered triangle the block \(H_0\)
in Section~\ref{sec:central-neighborhoods} has determinant
\(72(\sqrt3-2)<0\). Its positive and negative complex lines
each have real dimension two in the underlying real shape space.
For the collinear and kite configurations, the
\path{central_neighborhoods.py} verifier uses the isolated geometry
intervals of Section~\ref{sec:equal-central}. On the bases of two
shape directions and their quarter turns, the signs of the
diagonal pivots in the symmetric Hessian factorization are
\((+,+,-,-)\) for the collinear shape and \((+,+,+,-)\) for the kite.
The enclosed leading principal minors are all nonzero, which certifies
the stated indices and nondegeneracy. Thus all minima are among the
six labeled squares modulo rotation, on which \(S_4\) acts
transitively. Their common value \(U_\square=4\sqrt 2+2\) is
the global minimum.

For \(u>U_\square\), let the regular part of the \(U=u\) level
mean the level with its critical points removed. Its connected
components are permuted transitively by \(S_4\). To see this, start
just above the minimum, where the level consists of six spheres
permuted transitively. Between critical values, the levels are
equivariantly diffeomorphic by the gradient flow for an invariant
metric. At a critical value, crossing an index-\(\lambda\) point
removes a tubular neighborhood \(S^{\lambda-1}\times D^{4-\lambda}\)
from the incoming three-manifold and attaches
\(D^{\lambda}\times S^{3-\lambda}\) along its boundary at the cut.
For \(\lambda=1,2\), the attaching spheres have codimension at
least two. Removing those spheres or open tubular neighborhoods
does not disconnect an incoming component. Each new piece meets
the remainder of the incoming level, so the crossing gives an
equivariant surjection on connected components. For the regular
part of the critical level itself, gradient flow identifies it with
the incoming level minus the attaching spheres. These descriptions
hold with disjoint neighborhoods for all critical points sharing the
value. Transitivity follows at both regular and critical values.

Collinear shapes are the part of the fixed locus \(\mathbb{RP}^2\)
of conjugation in \(\mathbb{CP}^2\) outside the collision lines.
At a collinear regular point the invariant gradient is nonzero and
tangent to the fixed locus, using a conjugation-invariant metric.
Thus the collinear portion of the regular level is a closed embedded
one-dimensional submanifold there. Deleting a closed submanifold
of codimension two from a connected three-manifold leaves it
connected, since paths can be perturbed to miss it. The group
therefore still acts transitively on the components of the
regular noncollinear level.

\section{Exact exclusion at nonsquare rectangles}

\subsection{A continuous family of rectangles}\label{sec:family}

\paragraph{Interval result.}
Let four identical positive masses form a rectangle at an instant, and
let \(\rho\) be its short side divided by its long side. If
\[
 \frac{7399}{10200}\le\rho\le\frac{7599}{9800},
 \qquad\text{approximately }0.7254\le\rho\le0.7754,
\]
no centered real planar velocity makes all eight inertia derivatives
vanish. Thus a solution with constant inertia cannot pass through any
rectangle in this interval. This is a calculation with the aspect ratio
kept symbolic. It covers every real ratio in the interval, including
irrational ratios.

\paragraph{Parameter and linear reduction.}
Take half sides \(x=1-u^2\) and \(y=2u\), where \(0<u<1\).
The half diagonal is \(1+u^2\). For a corner \((X,Y)\), all centered
velocities have the form
\[
 v(X,Y)=(aX+bY+p\sigma,\;cX+dY+q\sigma),\qquad
 \sigma=\frac{XY}{xy}.
\]
Summing the horizontal, vertical, and diagonal pairs gives
\[
 I'=8(x^2a+y^2d),\qquad
 I'''=-2\left(\frac ax+\frac dy+
                    \frac{x^2a+y^2d}{(x^2+y^2)^{3/2}}\right).
\]
Under \(I'=0\), the two linear conditions have determinant
\((x^3-y^3)/(xy)\). Hence a nonsquare rectangle requires \(a=d=0\).
The symbolic force expansion then gives
\[
 I^{(5)}=36pq\left(\frac{b}{y^3}+\frac{c}{x^3}\right).
\]
All three branches must be retained for a general rectangle. The
interval proof uses
\[
 J=\left[\frac{49}{100},\frac{51}{100}\right]
\]
for \(u\). The decreasing function \((1-u^2)/(2u)\) maps \(J\)
onto the stated interval for \(\rho\).

\paragraph{The branches \(p=0\) and \(q=0\).}
When \(b\ne0\), set \(t=c/b\) and solve \(I''=I^{(4)}=0\) for
\(b^2\) and the remaining squared mode. Cramer's numerator for \(b^2\)
is independent of \(t\) and is nonzero on \(J\). A zero determinant
therefore makes those original equations inconsistent, rather than
creating an omitted velocity. Away from that determinant, substitute
the squared modes into \(I^{(6)}\) and \(I^{(8)}\). Their normalized
numerators have degrees 4 and 6 in \(t\). The resultants in \(t\) are
nonzero throughout \(J\). The computation also checks that every
normalization divisor stays nonzero throughout \(J\).

The two resultants have the following sizes. The interval certificate
records the large coefficients and isolates their real parameter roots.
\begin{center}
\begin{tabular}{c r r}
\hline
Branch&Resultant degree in \(u\)&Largest factor degree\\
\hline
\(p=0\)&714&347\\
\(q=0\)&706&347\\
\hline
\end{tabular}
\end{center}
For \(b=0\), the program separately solves the two initial even
constraints for \(c^2\) and the remaining squared mode. The determinant
and the resulting sixth derivative are nonzero on \(J\), excluding
this case as well.

\paragraph{The mixed branch.}
Suppose \(pq\ne0\). The fifth derivative forces
\(c=-x^3b/y^3\). If \(b\ne0\), the seventh derivative factors as
\(pqb\) times a linear expression in \(b^2,p^2,q^2\). Together with
\(I''=I^{(4)}=0\), this gives a nonsingular linear system on \(J\).
Its unique value of \(p^2\) is strictly negative throughout \(J\),
contradicting real velocities. If \(b=0\), then \(c=0\). Solving the
first two even constraints for \(p^2,q^2\) gives a nonzero sixth
derivative on \(J\). This exhausts the mixed branch.

\paragraph{Exact interval verification.}
Every required sign is certified by integer polynomial arithmetic.
For a polynomial \(f\) of degree \(n\), the substitution
\[
 u=\frac{51z+49}{100(z+1)},\qquad z>0,
\]
maps the positive real axis onto the interior of \(J\). The polynomial
\[
 [100(z+1)]^n f\left(\frac{51z+49}{100(z+1)}\right)
\]
has zero coefficient sign changes for every factor used in the proof.
Descartes' rule excludes positive roots. Direct checks exclude roots
at both endpoints of \(J\). Applying this to each numerator and
denominator fixes the sign of the corresponding rational function.
In particular, both resultants are nonzero at every real \(u\in J\).
No sampling argument or floating point estimate is used in this
interval exclusion.

\paragraph{Exact survey beyond the interval.}
The general script also checks the following individual geometries.
The counts list feasible real roots of the sixth derivative after the
first two even constraints on the chart \(b\ne0\). Zero velocity
cases and the mixed branch are checked separately. The last column
is a certified upper bound, not a claim that the listed order is
minimal.
\begin{center}
\begin{tabular}{r r r r}
\hline
Side ratio&\(p=0\) roots&\(q=0\) roots&Exclusion by order\\
\hline
\(119:120\)&0&0&7\\
\(20:21\)&0&0&7\\
\(207:224\)&0&0&7\\
\(3:4\)&0&2&8\\
\(8:15\)&0&2&8\\
\(5:12\)&3&1&8\\
\(7:24\)&4&0&8\\
\(9:40\)&4&0&8\\
\(19:180\)&4&0&8\\
\(39:760\)&4&0&8\\
\(199:19800\)&4&0&8\\
\hline
\end{tabular}
\end{center}
These calculations supply exact controls for the global argument in
Section~\ref{sec:global}. The symbolic resultants have real zeros
elsewhere in \(0<u<1\). Those zeros require the separate algebraic
case analysis developed below. They do not establish counterexamples.

\subsection{Resolving the large algebraic exceptions}\label{sec:exceptions}

Each zero mode resultant has one factor of degree 347 in \(u\).
Each such factor has 11 real roots in \(0<u<1\), isolated by the
earlier certificate. At every one of these 22 parameter values, no
centered real planar velocity makes the first ten inertia derivatives
vanish. Exchanging the rectangle axes can give two parameter
descriptions of one shape, so these are not counted as 22 distinct
aspect ratios.

\paragraph{The tenth derivative test.}
Let \(H_p\) and \(H_q\) denote the two factors. On the corresponding
zero mode branch, retain \(t=c/b\) for \(b\ne0\). After solving the
first two even constraints, clear the common Cramer denominator in
\(I^{(6)}\) and \(I^{(10)}\). This gives integer polynomials
\(F_6(u,t)\) and \(F_{10}(u,t)\) of degrees 4 and 8 in \(t\).
Parameter factors are retained. Set
\(R_{6,10}(u)=\operatorname{Res}_t(F_6,F_{10})\).
Exact computations modulo 101 give
\[
 \gcd(\overline H_p,\overline R_{6,10,p})=1,\qquad
 \gcd(\overline H_q,\overline R_{6,10,q})=1.
\]
All relevant velocity degrees and the degree 347 parameter factors
are preserved by reduction. The modular resultants have degrees
958 and 944 in \(u\), respectively. Explicit Bezout identities are
stored in the exception certificate. Modular coprimality and
preservation of the parameter degree imply coprimality over
\(\mathbb Q\). Hence a root of either \(H\) cannot support a common
zero of the corresponding sixth and tenth derivative numerators.

\paragraph{Every other velocity case.}
Before excluding a complete geometry, the calculation checks
Cramer's constant numerator, all zero velocity determinants, and
their sixth derivative remainders at every root of the selected
factor. These are all nonzero. For the other zero mode branch,
every factor of its earlier resultant is coprime to the selected
degree 347 factor, and its normalization functions are nonzero
there. That branch is excluded by order eight.

For the mixed branch with \(b\ne0\), each isolating interval has a
nonzero linear system determinant and a strictly negative value of
either \(p^2\) or \(q^2\). Exact polynomial sign certificates on
those rational intervals exclude real velocities. The mixed case
\(b=c=0\) has a nonzero sixth derivative remainder, verified by
polynomial coprimality. Thus every branch is excluded at each of
the 22 parameter roots.

\paragraph{Completion of the family.}
The two degree 347 factors are resolved by this calculation. The
smaller factors and the mixed branch over the rest of the physical
parameter domain are treated in the following global argument.

\subsection{Every nonsquare rectangle is excluded}\label{sec:global}

\paragraph{Result.}
For four unit masses at the corners of any nonsquare rectangle,
there is no centered real planar velocity satisfying
\[
 I'=I''=\cdots=I^{(10)}=0.
\]
Together with the square result, this proves that a solution with
constant inertia passing through a rectangular configuration of
four identical positive masses is a circular rigidly rotating square.
Scaling the positions, mass, and time transfers the unit calculation
to every size and identical positive mass.

Every positive rectangle aspect ratio is represented, up to scale,
by \(x=1-u^2\), \(y=2u\), with real \(0<u<1\). The square is the
single physical root of
\[
 S(u)=u^2+2u-1.
\]
Write also
\[
 K(u)=u^4-2u^3+2u^2+2u+1
     =(u^2-u)^2+(u+1)^2>0.
\]
The earlier linear constraints force \(a=d=0\) off the square, and
the fifth derivative splits all velocities into the same three branches.

\paragraph{The mixed branch globally.}
For \(pq\ne0\), set \(c=-x^3b/y^3\). If \(b\ne0\), the equations
\(I''=I^{(4)}=I^{(7)}=0\) form a linear system in \(b^2,p^2,q^2\).
At a singular determinant, the original Cramer numerator is nonzero:
their numerator polynomials are coprime. Thus the singular system is
inconsistent. At a nonsingular determinant, substitute its unique
solution into the sixth and eighth derivatives. Their numerator gcd is
\[
 S(u)^2K(u)^2.
\]
It has no nonsquare physical root, so those derivatives cannot both
vanish. If \(b=0\), then \(c=0\). The two initial even constraints
give a nonsingular system away from the square, and the resulting
sixth and eighth derivative numerators are coprime. This excludes
the entire mixed branch by order eight.

\paragraph{The two zero mode branches globally.}
For \(p=0\) or \(q=0\), consider first \(b=0\). If the squared mode
system is singular, its determinant numerator and a Cramer numerator
are coprime, so it is inconsistent. Otherwise, the sixth and eighth
derivative remainders have coprime numerators. Thus this case is
excluded throughout the nonsquare physical domain.

For \(b\ne0\), retain \(t=c/b\) and \(X=b^2\). The raw sixth and
eighth derivative numerators agree with the earlier normalized
polynomials up to nonzero rational constants. Those constants are
\((-15,-345)\) for \(p=0\) and \((7,35)\) for \(q=0\).
Hence their earlier normalization introduces no parameter exceptions.
The exact resultant factorizations have no physical nonsquare roots
except the degree 12 and degree 347 factors. All other factors have
zero coefficient sign changes under \(u=z/(1+z)\), \(z>0\), or are
the square factor \(S\). The degree 347 factors are excluded by the
tenth derivative calculation of Section~\ref{sec:exceptions}.

\paragraph{The degree 12 cases without invalid division.}
At a root of a degree 12 factor \(H\), Cramer's numerator for \(X\)
vanishes. Instead of dividing by that numerator, use the original
second derivative to express the remaining squared mode in terms
of \(X\) and \(t\). Its coefficient is the constant 8. The fourth
derivative then requires
\[
 X D(u,t)=0.
\]
Since \(b\ne0\), one has \(X\ne0\), so the quadratic
\(D=At^2+Bt+C\) must vanish. The sixth and eighth derivatives give
two polynomial equations in \(X\), of degrees 2 and 3. Their
resultant in \(X\), denoted \(R(u,t)\), has degree at most 24 in
\(t\). A fixed sequence of 23 pseudodivision steps gives
\[
 A^{23}R(u,t)\equiv L(u)t+M(u)\pmod{D(u,t)}.
\]
Any common state must therefore satisfy the necessary condition
\[
 N(u)=C L^2-BLM+AM^2=0.
\]
The leading coefficient \(A\) is nonzero at all roots of \(H\).
The computation verifies, modulo 101 with the relevant degrees
preserved,
\[
 \gcd(\overline H,\overline N)=1
\]
for both degree 12 factors. The fixed operation sequence ensures
that reduction modulo 101 commutes with this elimination. Thus
\(H\) and \(N\) are coprime over \(\mathbb Q\), and no critical
parameter supports the required velocity. These cases are excluded
already by order eight.

This exhausts the three velocity branches, including singular and
zero velocity cases. All rational function denominators are checked
against the positive pair distances and the explicitly treated
determinants. The physical domain excludes \(u=0,1\), which would
give a zero rectangle side. The computation covers every real
parameter in the open domain, not only rational samples.

\subsubsection{Complex velocities at a real rectangle}
\label{sec:rectangle-complex}
The same exclusion holds for all centered complex velocities, using the
bilinear extension of the Newtonian inertia derivatives at a real
nonsquare rectangle. The linear reduction and the factorization of the
fifth derivative in Section~\ref{sec:family} hold over \(\mathbb C\).
The mixed branch uses linear equations in squared velocity variables and
coprimality of specialized remainders. The zero mode branches use
resultants in the velocity ratio, with the singular cases treated before
division. Those arguments exclude complex solutions to the equations in
the squared variables and the ratio. The sign tests in the global
calculation are only used to exclude roots in the real geometry
parameter \(u\). The mixed branch uses the common remainder calculation
above at every \(u\), including roots of the degree 347 factors. Thus
the first ten bilinear inertia derivatives have no common complex
velocity zero at any real nonsquare rectangle.

\paragraph{Certificate dependencies.}
The global script reconstructs the raw derivative polynomials and
checks their constant relation to the base resultant definitions.
It uses the exact factorization supplied by
\texttt{rectangle\_symbolic.py}, records the base file's SHA256 hash,
and performs the remaining eliminations independently. Its optional
\texttt{-{}-recompute-base-resultants} flag repeats that base
calculation. This is an exact computational certificate; no
priority over the literature is asserted.
The complete output is \texttt{rectangle\_global\_certificate.json}.

\newpage

\section{Finite complex ends and triangular profiles}

\subsection{Finite complex limits and local collision exclusions}
\label{sec:finite-complex-limits}

The collision calculations below apply to a local complex Newtonian
arc with fixed $I\ne0$, $U$, and $L$, satisfying $2T=U$ and having
bounded positions and signed distances with convergent Puiseux
expansions in $t-t_*$ at a finite time $t_*$. The calculation for a
phase curve in the next paragraph supplies these hypotheses at each
finite shape end. An arc already satisfying them can be used directly,
as in Section~\ref{sec:d2-transverse-divisor}. A
\emph{true coincidence} means that
both circular components of a limiting separation vanish. A squared
distance can also vanish for a nonzero complex separation because
the Euclidean square is extended bilinearly.

\paragraph{Local physical time.}
Use the smooth projective model of a one-dimensional reduced
phase closure and pass to finite local covers as needed.
At a branch where all squared distances are finite, at least one
has nonzero limit by the inertia identity. Use that pair to orient
the centered Cartesian positions $Q(\tau)$, where $\tau$ is a local
parameter. These positions are holomorphic after a finite cover.
Indeed each remaining position relative to the pair has circular
components whose sum and product are bounded, as follows from its
squared distances to the endpoints and the nonzero reference length.
Those components are algebraic and hence bounded meromorphic
functions after passing to a smooth model.

For a mass inner product extended bilinearly, write
$\langle P,R\rangle_m=\sum_i m_i P_i\cdot R_i$. Restoring the common
rotation angle $\theta$ gives
\[
 \begin{aligned}
 H(\tau)&=\langle Q_\tau,Q_\tau\rangle_m
                  -\langle JQ,Q_\tau\rangle_m^2/I,\\
 (dt/d\tau)^2&=H(\tau)/(U-L^2/I),\qquad
 d\theta=(L/I)\,dt-I^{-1}\langle JQ,Q_\tau\rangle_m\,d\tau .
 \end{aligned}
\]
These equations follow from angular momentum and the kinetic constraint.
The nonrigid orbit has $U-L^2/I>0$. Hence the time differential and the
rotation differential are holomorphic after a finite cover, and time
has a finite limit. The reconstructed positions and signed distances have
convergent Puiseux expansions in $t-t_*$. The Newton equations and
conservation laws hold in those expansions by continuation. Below
shift the limiting time $t_*$ to zero.

\paragraph{Regular physical time over nonvanishing distances.}
On a dimension-one phase closure of a nonrigid orbit, restrict
to points with finite nonzero signed distances. Choose a
reference pair with nonzero square and use physical scale,
with $I$ fixed. The signed shape reconstruction there is
finite in its reference frame, by the coordinate argument
above. The finite velocity projection of
Section~\ref{sec:complex-velocity-proper} then extends the
phase closure over these shapes without any velocity pole.
The parameters $U$ and $J=UL^2$ stay at their physical values.

This phase curve is smooth throughout the open chart. The
analytic reduced Newtonian flow preserves it, and would
preserve its discrete singular set. Each singular point
would therefore be stationary. In fact even the shape
projection of the reduced vector field is nonzero there.
If the centered positions were instantaneously fixed in the
frame of the reference pair, the physical velocity in that
frame would be a scalar multiple of the quarter-turn of the
positions. The equations $I=\mathrm{const}$ and $2T=U$
would then give $L^2=IU$ over $\mathbb C$, contradicting
the fixed nonrigid parameters $L^2<IU$. Thus the physical
time differential on the phase normalization is holomorphic
and nonvanishing at every point of this chart. Its zeros and
poles can occur only at shape infinity or at vanishing signed
distances. At finite shape, the time differential is
holomorphic also at the vanishing distances by the preceding
local time calculation.

\paragraph{A pair with bounded external force.}
Suppose a vanishing edge has relative vector $u$, pair mass sum $M_e$,
and bounded relative force from the other bodies. Then
$u''=-M_e u/r_e^3+O(1)$. Let $p,q\ge0$ be the orders of its circular
components and put $r_e\sim\beta t^{(p+q)/2}$ with $\beta\ne0$.
If the coincidence is true, take $0<p\le q$. The force on the first
component is singular, with exponent $p-3(p+q)/2$. If $p=1$ then
$q\ge1$, so the force exponent is at most $-2$, whereas the second
derivative after a linear leading term has exponent greater than $-1$.
For $p\ne1$ the first balance gives $p+q=4/3$. In the second component
$q=1$ is again impossible, because its leading force would have order
$-1$. The two nonzero leading second derivatives then give
$p(p-1)=q(q-1)=-M_e/\beta^3$. As $p+q=4/3$, this yields
\[
 p=q=2/3,\qquad r_e\sim\beta t^{2/3},\qquad \beta^3=9M_e/2.
\]
If the coincidence is nontrue, take $p=0,q>0$. The nonzero component
has a singular force of exponent $-3q/2$. A bounded Puiseux position
has no second derivative term of exponent at most $-2$, so $q<4/3$.
The vanishing component has force of exponent $-q/2$. For $q\ne1$ the
second derivative balance would give $q=4/3$. Therefore $q=1$ and
$r_e\sim\beta t^{1/2}$. No reality assumption on the limiting
positions or root branches is needed for these balances.

\paragraph{Exactly two vanishing distances.}
The potential pole must cancel. In particular the two lengths have
the same order and their leading coefficient ratio is minus the ratio
of their positive mass products. Thus the ratio of their leading
squared distances is positive real.

If the edges are disjoint, both pairs have bounded external forces.
One true and one nontrue coincidence have different distance orders,
so they cannot cancel. If both are true, the cubes of their leading
coefficients have positive real ratio by the pair balance above. This
contradicts the negative real ratio required by the potential.
Thus the disjoint case requires two nontrue coincidences, both with
distance order $1/2$.

If the edges meet, label them $12,13$. A true coincidence or two
nontrue coincidences in the same circular component would make the
third square $s_{23}$ vanish. The remaining case has opposite
components vanishing. Write $u=q_2-q_1$, $v=q_3-q_1$ with
$u^+\to A\ne0$, $v^-\to B\ne0$ and $u^-,v^+\to0$. Their vanishing
components have a common order $p>0$. If $k$ is the leading inverse
cube of $12$ including its power of $t$, the inverse cube of $13$
is asymptotic to $-\Gamma k$, with $\Gamma=(m_2/m_3)^3>0$.
The leading equations are
$(u^-)''\sim m_3\Gamma Bk$ and $(v^+)''\sim-m_2 Ak$.
If $p=1$ these would have force exponent $-3/2$, impossible after
a linear leading term. Otherwise $p-2=-3p/2$ yields $p=4/5$.
The ratio of leading squares would then be
$(B/A)(v^+/u^-)_0=-m_2/(m_3\Gamma)<0$, contradicting potential
cancellation. The same argument rules out two adjacent nontrue edges
of opposite circular types as the only vanishing edges of maximal
order, even if other edges vanish more slowly.

\paragraph{A triangle with three vanishing distances.}
Suppose exactly three edges vanish and at least one endpoint pair
truly coincides. They must form a triangle, since a zero involving
either member of a true pair also involves the other. If only one
coincidence is true, label it $12$. Use $u=q_2-q_1$, $v=q_3-q_1$
with $v^+\to B\ne0$. Put $p=\operatorname{ord}u^+$,
$q=\operatorname{ord}u^-$ and $r=\operatorname{ord}v^-$, all positive.
The squared orders of $12,13,23$ are $p+q,r,$ and
$\operatorname{ord}(v^--u^-)$. If $r<q$, or $r=q$ with no cancellation
in that difference, $12$ would give a lone leading pole. Otherwise
the largest order is attained by $12$ and one nontrue edge. Exchange
1 and 2 if necessary so this edge is $13$. Then $r=p+q>q$, and $23$
has squared order $q$.

The equations for $(u^-)''$ and $(v^-)''$ are both dominated by
the force from $12$ applied to $u^-$. Their common exponent is
$q-3r/2$. If $q\ne1$ the first equation yields $r=4/3$, and the
second then requires $r=q$, impossible. Thus $q=1$. The second
equation gives $r-2=1-3r/2$, so $r=6/5$ and $p=1/5$.
Write $u^+\sim A t^p$, $u^-\sim C t$, $v^-\sim D t^r$, and write
$k_0$ for the coefficient of the leading inverse cube of $12$.
With $\Gamma=(m_2/m_3)^3$ as above, the plus equation of $u$
and the minus equation of $v$ give
\[
 p(p-1)A=m_3\Gamma B k_0,\qquad
 r(r-1)D=-m_2 C k_0.
\]
The squared-distance coefficient ratio is thus
$BD/(AC)=(2/3)(m_3/m_2)^2$. The potential requires
$(m_3/m_2)^2$, a contradiction. This excludes exactly one true
coincidence in the vanishing triangle.

If all three bodies truly coincide, all three lengths must have
the same order. Otherwise the maximum squared order is attained
by two edges, say $12,13$. With distinct orders in one circular
component these two edges have opposite orderings in the two
components. If the orders agreed in that component, the third
edge could only have equal or higher squared order, which is
inconsistent with exactly two maximal edges and cancellation.
Thus, after choosing the components, $u^+$ has order $p$ strictly
below that of $v^+$, and $v^-$ has order $s$ strictly below that of
$u^-$. Then $(u^+)''$ and $(v^+)''$ are both dominated by nonzero
multiples of the force $k_{12}u^+$, so must have the same order.
This needs $p=1$, since the leading derivative of a smaller
nonlinear power cannot have the same order as that of the larger
power. Similarly $s=1$ from the two minus equations. But then
the squared order of $12$ exceeds two, so its force $k_{12}u^+$
has exponent below $-2$, impossible for the bounded position.
This proves equality of the three squared orders. In each circular
component the minimum of the three edge orders is attained at
least twice by the triangle relation. Equality of the squared
orders then forces all plus orders to be the same $p$, and all
minus orders the same $q$.

Assume the three colliding masses are equal to $m$. Let $x,y$ be
the leading plus and minus coefficient vectors in the triple center,
and write $r_e\sim\beta_e t^{(p+q)/2}$ on the three edges. Let $D$
be the centered acceleration matrix with weights $\beta_e^{-3}$.
If $p+q<4/3$, a component of order other than one has a leading
second derivative strictly more singular than every force term,
which is impossible. If $p+q>4/3$, the forces would be more
singular and must vanish at leading order, so $Dx=Dy=0$. The
matrix is nonzero on the two-dimensional centered label space,
so $x,y$ would be proportional there. In this case write
$\zeta=(x_3-x_1)/(x_2-x_1)$. Vanishing of the forces at bodies 1
and 2 gives $\zeta^2=\pm1$ and $(\zeta-1)^2=\pm1$, since a
leading distance is a common constant times the corresponding
scalar difference, up to sign. There is no such $\zeta$ with all
three differences nonzero. Hence $p+q=4/3$.

The leading equations are $Dx=p(p-1)x$, $Dy=q(q-1)y$. The
leading potential coefficient is zero, so the pair-force identity
gives $\langle x,Dy\rangle_m=0$. By symmetry and the fact that
at least one eigenvalue is nonzero, $\langle x,y\rangle_m=0$.
The inertia identity on the triple then gives $\sum_e\beta_e^2=0$,
while the potential gives $\sum_e\beta_e^{-1}=0$. These force
$\sum_e\beta_e=\sum_{e<f}\beta_e\beta_f=0$, so the three $\beta_e$
are a common factor times the three cube roots of unity. The
inverse cubes are therefore equal and $D$ is scalar on the
centered space. This gives $p=q=2/3$ and $\beta_e^3=27m/2$.
The leading triangle is complex collinear, since its Gram
determinant vanishes for these three squared distances. Thus a true
triple branch at equal masses would have null leading inertia and
specific cube-root phases. The exact coefficient
comparisons are checked in \path{finite_complex_limits.py}.

\paragraph{Excluding the true triple for four equal masses.}
We now exclude a true triple coincidence at a finite complex end
when the fourth mass also equals the first three. Let $u_i$ be the
positions relative to the triple center and $w$ the position of the
fourth body relative to that center. A true triple is separated from
the fourth body in squared distance, since otherwise the inertia would
vanish. Its exterior limiting square equals $4I/(3m)>0$. Use length
and time units such that $w(0)^2=1$ and the common gravitational mass
is $m=2/27$. Write $\tau=t^{1/3}$. The leading inner signed distances
are the three cube roots of unity times $\tau^2$ by the previous result.

Let $\omega^2+\omega+1=0$ and $\xi=(1,\omega,\omega^2)$. After
relabelling the triple and choosing complex orthogonal spatial axes,
the leading $u_i$ are $(\xi_i/(\omega-1),0)\tau^2$. Indeed the leading
line is nonisotropic because its pair squares are nonzero. Along its
unit direction the three cyclic differences have the same squares as
the three signed roots. The signs relating differences to roots must
all agree by the cyclic sum, and can be absorbed in the choice of unit
direction. Permuting labels gives the displayed order. Put $w(0)=(x,y)$,
$x^2+y^2=1$. Its first time derivative is $\Omega Jw(0)$ with
$\Omega=L/I$, by differentiating inertia at the limit and using angular
momentum. The internal inertia derivative and angular momentum both
tend to zero by $u_i=O(t^{2/3})$, $u_i'=O(t^{-1/3})$. The exterior signed
distances limit to $\varepsilon_i\in\{1,-1\}$. Cyclic relabelling and a
cube-root change of $\tau$ allow the four choices
$(+,+,+),(-,-,-),(+,+,-),(+,-,-)$.

The position series in $\tau$ obey an exact recurrence. The physical
second derivative of $c_k\tau^k$ is $k(k-3)c_k\tau^{k-6}/9$.
The internal force is $\tau^{-4}$ times the force evaluated on
$u_i/\tau^2$. Its leading inverse cubes in these scaled coordinates
are all one. Hence its linearization on centered coefficients is
$-3m(1_2-3P_\parallel)$ on each label mode, where $P_\parallel$ projects
onto the leading spatial line. Its two eigenvalues are $4/9$ and
$-2/9$. Beyond degree two the only root of the indicial equation
is $k=4$ in the parallel component. There are no noninteger degrees:
at a first such degree the recurrence would be homogeneous, with
invertible indicial matrix for $u$ or a nonzero second derivative
coefficient for $w$. Thus the free parallel coefficient at degree
four has entries $p\xi_i+q\xi_i^2$, and no further coefficients are
free. The exterior starts at degrees zero and three, with values
$(x,y)$ and $\Omega(-y,x)$.

The verifier \path{true_triple_puiseux.py} constructs the recurrence
over $\mathbb Q(\omega)$ with $y^2=1-x^2$. For a squared-distance series
with constant coefficient $s_0\ne0$, the coefficient of its signed
inverse cube is computed by
\[
 b_n=-\frac{1}{2n s_0}\sum_{j=1}^n(2n+j)s_j b_{n-j}.
\]
This follows from $s b'=-(3/2)s'b$ and accommodates either initial
sign. It is applied to the inner scaled distances and the unscaled
exterior ones. The exterior force on each internal body is its raw
force minus the triple average, and $w''$ is minus four times that
average. At each degree the two indicial divisors recover the
internal coefficient from the earlier ones. The inertia used in the
calculation is $m\sum_i u_i^2+(3m/4)w^2$.

Here are the polynomial eliminations, writing $I_k$ for its coefficient
at degree $k$, $\eta=2\omega+1$, and $S=\sum\varepsilon_i$. For all
sign choices
\[
 I_6=-\frac{2}{27}\left(-\frac34\Omega^2+(3+\eta)q+\frac{2S}{27}\right).
\]
For mixed signs, $I_8=4pq/63$ plus a nonzero multiple of $x$, and
$I_{11}$ is a nonzero multiple of $\Omega y$. If $q=0$, then $x=0$
and $\Omega\ne0$ by the first two equations, so $y=0$ is impossible.
Eliminate $q,p$ using $I_6,I_8$. In each of the branches $\Omega=0$
and $y=0,x=\pm1$, the numerators of $I_{10},I_{12}$ are univariate
and coprime over $\mathbb Q(\omega)$.

For uniform signs, $I_8=4pq/63$. In the branch $q=0$, $I_6$ fixes
a nonzero $\Omega^2$ and $I_{12},I_{15}$ require
$x(5x^2-3)=0$ and $\Omega y(5x^2-1)=0$. The former precludes
$y=0$, so the factors give a contradiction. In the branch $q\ne0$
we have $p=0$. Eliminate $q$ by $I_6$ and set $W=\Omega^2$ and
$z=x/\eta$. The coefficients $I_{12},I_{18}$ become rational
polynomials in $z,W$. Their specializations are coprime when
$W=0$ or $z=\pm1/\eta$, excluding $\Omega=0$ and $y=0$. In the
remaining branch, divide $I_{15}$ by $\Omega y$ and a nonzero
constant. The resulting equation is
\[
 513Wz-1575z^2-152\varepsilon_1 z-105=0.
\]
It excludes $z=0$ and determines $W$. On substituting that value,
the numerators of $I_{12},I_{18}$ are again coprime in $z$ over the
rationals. The verifier checks each coprimality by an exact
B\'ezout identity. Thus all four exterior sign choices are excluded.

\paragraph{Three nontrue zeros cannot form a path.}
With exactly three vanishing edges and no true coincidence, the
graph cannot be a star. Two of its edges at the center would have
the same vanishing circular component, giving another zero between
their endpoints. A path would have to alternate the vanishing
component. We now exclude that case for any positive masses.

Label the path $12,23,34$, set $u=q_2-q_1$, $v=q_3-q_2$,
$w=q_4-q_3$, and choose the nonzero limiting components
$A=u^+(0)$, $B=v^-(0)$, $C=w^+(0)$. Number the path edges $1,2,3$,
with pair mass products $P_i$ and inverse cubes $k_i$. The singular
parts of the relative accelerations are
\[
 \begin{aligned}
 u''&=-M_1 k_1 u+m_3 k_2 v+O(1),\\
 v''&=m_1 k_1 u-M_2 k_2 v+m_4 k_3 w+O(1),\\
 w''&=m_2 k_2 v-M_3 k_3 w+O(1),
 \end{aligned}
\]
where $M_i$ is the mass sum of the corresponding edge.
If all three squared orders agree at $p$, the $u^-$ equation
requires $p=4/5$, since the force $m_3 k_2 v^-$ has exponent
$-3p/2$. Write the leading signed distance coefficients as $\beta_i$
and $\Lambda(x)=x(x-1)$. The three vanishing components then give
\[
 \Lambda(p)\frac{\beta_1^2}{A}=m_3 B\beta_2^{-3},\qquad
 \Lambda(p)\frac{\beta_3^2}{C}=m_2 B\beta_2^{-3},\qquad
 \Lambda(p)\frac{\beta_2^2}{B}=m_1 A\beta_1^{-3}+m_4 C\beta_3^{-3}.
\]
Eliminating $A,C$ gives $P_2/\beta_2=P_1/\beta_1+P_3/\beta_3$,
contrary to cancellation of the leading potential. A unique maximal
order is impossible as well. If two edges have maximal order they
cannot be adjacent, by the opposite-type argument for double zeros.

Thus the two outer edges have squared order $p$ and the middle edge
has order $q<p$. Write $u^-\sim a t^p$, $w^-\sim c t^p$,
$v^+\sim b t^q$, and put $K_i=\beta_i^{-3}$ for the leading inverse
cube coefficients. The potential gives $P_1/\beta_1+P_3/\beta_3=0$.
Define the difference of relative squared-distance corrections
\[
 \Delta=\frac{s_{12}}{\beta_1^2 t^p}-\frac{s_{34}}{\beta_3^2 t^p}.
\]
Since the middle potential is the only other divergent term,
\[
 \Delta\sim D t^e,\qquad e=(p-q)/2,\qquad
 D=\frac{2P_2\beta_1}{P_1\beta_2}\ne0 .
\]
The plus equations of $u,w$ have leading forces at exponent
$-3p/2$, so $p<4/3$. Their first relative corrections have order
$h=2-3p/2$. With $K=-M_1K_1+M_3K_3\ne0$, their normalized
difference $\Delta_+=u^+/A-w^+/C$ is asymptotic to
$K t^h/\Lambda(h)$ whenever $h<1$, as in all cases below.

First take $p=1$. For $q<1/2$ the leading second derivative of
$v^+$ is more singular than all its forces. For $q>1/2$ its
leading forces from $12,34$ must instead cancel, so
$m_1 K_1 A+m_4 K_3 C=0$. Together with the leading potential
cancellation, this gives $a/m_3=c/m_2$. The middle force cancels
in $(u^-/a-w^-/c)''$, leaving $O(|t|^{-1/2})$. With its linear
term zero, $u^-/a-w^-/c=O(|t|^{3/2})$. The plus relative differences
are also of order at least $1/2$, so $\Delta=O(|t|^{1/2})$,
inconsistent with $e<1/4$.

At $p=1,q=1/2$, the $u^-,w^-$ corrections at order $t^{5/4}$
come from $m_3 k_2 v^-,m_2 k_2 v^-$, respectively. The plus
corrections enter later, so the coefficient of $\Delta$ at
$t^{1/4}$ is
\[
 \frac{K_2 B}{\Lambda(5/4)}\left(\frac{m_3}{a}-\frac{m_2}{c}\right)
 =\frac{\Lambda(1/2)}{\Lambda(5/4)}\frac{m_3\beta_1}{m_1\beta_2}
 =-\frac45\frac{m_3\beta_1}{m_1\beta_2} .
\]
The second equality uses $\Lambda(1/2)b=m_1 K_1 A+m_4 K_3 C$
from $v^+{}''$, the leading potential cancellation, and $Bb=\beta_2^2$.
This is incompatible with $D=2m_3\beta_1/(m_1\beta_2)$.

Now take $p\ne1$. The leading $u^-$ force must be the middle
one, since its derivative is more singular than the self term
at order $-p/2$. Thus $p=2-3q/2$, giving $4/5<p<4/3$.
Both minus equations give $\Lambda(p)a=m_3 K_2 B$ and
$\Lambda(p)c=m_2 K_2 B$, so again $a/m_3=c/m_2$. The difference
of their relative corrections is
\[
 \Delta_- =\frac{u^-/a-w^-/c}{t^p}
 =\ell t^{1-p}+\frac{K}{\Lambda(p+h)}t^h+o(|t|^h),
\]
obtained by canceling the middle force before integrating. Here
$\ell=0$ for $p>1$. The squared corrections are products of the
two normalized circular components, so to leading order their
difference is $\Delta_++\Delta_-$. More explicitly the error is
$o(|\Delta_+|+|\Delta_-|)$, since each normalized component tends to one.

If $p>1$, the coefficient at $t^h$ is
$K(1/\Lambda(h)+1/\Lambda(p+h))\ne0$, because the sum of the two
denominators is $(5p^2-12p+8)/2>0$. Thus $h=e$, $p=8/7$ and
$q=4/7$. If $p<1$, then $h>e$ and $h>1-p$, so $\ell$ must be
nonzero and $1-p=e$. This gives $p=10/11$, $q=8/11$.

In both remaining cases, the leading $v^+$ force from the two
outer edges cancels by $a/m_3=c/m_2$ and the potential ratio.
Its coefficient at exponent $-3p/2+e=q-2$ therefore comes from
the difference of the plus corrections minus $3\Delta/2$,
multiplied by $m_1 K_1 A$. The middle self term in $v^+$ is of
higher order. At $p=8/7$, the coefficient of $\Delta_+$ at $t^e$
is $3D/2$, since $\Lambda(h)=-10/49$ and
$\Lambda(p+h)=30/49$. The force coefficient is zero, contrary
to $\Lambda(q)b\ne0$. At $p=10/11$ the plus difference is of
higher order, so $\Lambda(q)b=-3m_1 K_1 A D/2=-3\Lambda(p)b$.
The last identity uses $\Lambda(p)a=m_3 K_2 B$ and the formula
for $D$. Both $\Lambda(q)$ and $\Lambda(p)$ are negative, so
this is impossible. This excludes the path with three zeros.

\paragraph{Nontrue triangles and cycles.}
Thus any three-edge zero graph is a triangle. If all three
separations are nonzero, they must have one common vanishing
circular component. The three orders there are equal, since
their minimum is attained at least twice by the triangle sum
and a unique larger order would give an uncanceled potential
pole. For equal masses in this triple, let $p$ be this common
squared order. Center the triple and write $x$ for the limiting
nonvanishing circular coordinates and $y$ for the leading order
$p$ coefficients of the vanishing coordinates. Write $D$ for
the leading acceleration matrix. If $p<4/3$, the vanishing
equations require $p=1$, because for $p\ne1$ their derivative
is more singular than the force of order $-p/2$. If $p>4/3$,
both $Dx$ and $Dy$ must vanish, the first by boundedness of the
position and the second by the exponent comparison. This gives
the impossible equal-mass zero-force shape already excluded above.
At $p=4/3$, boundedness still gives $Dx=0$, while $Dy=4y/9$.
Symmetry forces $\langle x,y\rangle_m=0$. The leading potential
is zero, so as in the true triple the three root coefficients
have equal cubes. Then $D$ is a nonzero scalar on the centered
space, contradicting $Dx=0$. Thus the nontrue triangle of equal
masses has distance order $1/2$.

An exactly four-edge zero graph that is a cycle must alternate
circular components. A true pair would add a diagonal zero because
its endpoints have the same vanishing separations to the other
bodies. The two nonzero diagonal squares of the cycle are
opposites: the four limiting positions have the two possible
coordinates in each circular component, with all four
combinations. For equal masses this gives zero total inertia,
which rules out this cycle at a finite end.

\subsection{Finite coincidences at arbitrary degree}
\label{sec:degree-eight-coincidence}

For four equal masses, a bounded finite-time Puiseux arc
satisfying the Newtonian and conservation equations of
Section~\ref{sec:finite-complex-limits} has one of two zero graphs
if any distance vanishes. It has two disjoint vanishing edges or three
vanishing edges forming a triangle. In both cases the limiting
separations on these edges are nonzero isotropic vectors and the
physical-time distance orders are all $1/2$. In particular the
finite coincidence required at squared-distance degree eight
has exactly three vanishing distances.

There must be at least two zeros by the potential identity.
Six zeros would give zero inertia. The two- and three-edge
possibilities follow from Section~\ref{sec:finite-complex-limits},
including the exclusion of the true triple. We exclude the
four- and five-edge graphs below without a degree bound.
The local orders in physical time are rational by the
Puiseux expansions of that section.

\paragraph{Four zeros with distinct limiting positions.}
There are two possible four-edge graphs. The cycle is already excluded
at equal masses by inertia. The other graph is a triangle $12,13,23$
and one attached edge $34$. If all limiting separations are nonzero,
the triangle has one common vanishing circular component, say minus,
while the attached edge has its plus component vanishing. Set
$u=q_2-q_1$, $v=q_3-q_1$, $w=q_4-q_3$ and put
$A=u^+(0)$, $B=v^+(0)$, $D=w^-(0)$, all nonzero. The leading plus
component of $v-u$ is $B-A\ne0$. Write $P_e$ for a pair mass product,
$\beta_e$ for its leading signed distance coefficient, and
$\Lambda(s)=s(s-1)$.

Suppose the three triangle orders are unequal. The minimum of their
squared orders occurs twice, so only the largest can match the
attached edge in the leading cancellation. It must be edge $12$,
since $13$ or $23$ would give adjacent maximal edges of opposite
types. Denote the maximal squared order by $r$ and the smaller
triangle order by $p<r$. The leading force of $12$ on $u^+$ has
exponent $-3r/2$, so boundedness gives $r<4/3$. The force on $u^-$
has leading order $-r/2$ from $12$, since the other triangle forces
have order $-p/2$. This gives $r=1$, since a nonlinear leading term
would require $r=4/3$. The $v^-$ equation is dominated by the force
of $34$ on body 3 and gives $p=1/2$.

Write $v^-\sim b t^{1/2}$ and $w^+\sim d t$. Then
$\Lambda(1/2)b=m_4D/\beta_{34}^3$ and $dD=\beta_{34}^2$.
The coefficient $d_1$ of $w^+$ at $t^{5/4}$ comes from the plus
forces of $13,23$ and obeys
\[
 \Lambda(5/4)d_1=m_1 B/\beta_{13}^3+m_2(B-A)/\beta_{23}^3
                 =\frac{m_1/\beta_{13}+m_2/\beta_{23}}{b}.
\]
At order $t^{-1/4}$ in the potential, the relative correction of
$s_{34}$ is $d_1/d$, and $s_{12}$ has no correction at this order
relative to its leading square. Indeed its plus component first
changes at order $t^{1/2}$ and its minus component has its first
correction to the linear term at $t^{3/2}$. Substitution of $d_1,d,b$
shows the potential coefficient is
\[
 \left(1-\frac{\Lambda(1/2)}{2\Lambda(5/4)}\right)
       \left(\frac{P_{13}}{\beta_{13}}+\frac{P_{23}}{\beta_{23}}\right)
 =\frac75\left(\frac{P_{13}}{\beta_{13}}+\frac{P_{23}}{\beta_{23}}\right).
\]
At equal masses its vanishing gives $\beta_{23}=-\beta_{13}$,
so $(B-A)b=Bb$ and $A=0$, impossible.

Now let all three triangle squared orders be $p$, with attached
squared order $q$. A unique largest order is impossible, so $q\le p$.
If $q=p$, the $v^-$ equation is dominated by the attached force,
requiring $p=4/5$. The $u^-$ equation has only suppressed triangle
forces of order $-p/2$, too small to match its second derivative.
Take $q<p$. For $p<4/3$ the $u^-$ equation requires $p=1$ by the
same comparison. The linear leading term of $v^-$ requires $q<2/3$,
since the attached force would otherwise have exponent at most
$-1$. The $w^+$ equation requires $q\ge1/2$, since its second
derivative cannot be more singular than the triangle forces at
order $-3/2$.

At $p=1,q=1/2$ write $v^-\sim b t$, $(v-u)^-\sim c t$ and
$w^+\sim d t^{1/2}$. The two minus corrections at $t^{5/4}$ are
both $\gamma=m_4D/\big(\Lambda(5/4)\beta_{34}^3\big)$, while
the edge $12$ has no relative correction at order $t^{1/4}$.
The plus equation of $w$ gives
$\Lambda(1/2)d=m_1 B/\beta_{13}^3+m_2(B-A)/\beta_{23}^3$.
Thus the order $t^{-1/4}$ potential coefficient is
\[
 \frac{P_{34}}{\beta_{34}}-\frac{\gamma}{2}
       \left(\frac{P_{13}}{\beta_{13} b}+\frac{P_{23}}{\beta_{23} c}\right)
 =\left(1-\frac{\Lambda(1/2)}{2\Lambda(5/4)}\right)
       \frac{P_{34}}{\beta_{34}}\ne0 .
\]
This is again impossible.

For $1/2<q<2/3$, keep the leading coefficients $b,c,d$ and
set $h=1-3q/2$. The first corrections to $v^-$ and $(v-u)^-$
are both $\gamma t^{1+h}$, where
$\Lambda(1+h)\gamma=m_4D/\beta_{34}^3$.
The $u^-$ component has no correction before $t^{3/2}$,
and the nonvanishing inner plus components have none before
$t^{1/2}$. For $j=1,2$ let
\[
 C_j=\frac{P_{13}}{\beta_{13}b^j}
           +\frac{P_{23}}{\beta_{23}c^j}.
\]
Since $q>1/2$, the leading $w^+$ force at $t^{-3/2}$
must cancel, giving $C_1=0$. Then $C_2\ne0$ because $b\ne c$.
The next force coefficient is $-3\gamma C_2/(2m_3)$ at exponent
$-3/2+h$. It must match the leading derivative of $w^+$,
so $q=3/5$ and $\Lambda(q)d=-3\gamma C_2/(2m_3)$.
Now $-q/2=-1/2+2h$. At this order the potential correction
linear in the next minus coefficient vanishes by $C_1=0$
because $v^-$ and $(v-u)^-$ still have the same correction.
The remaining coefficient, using $dD=\beta_{34}^2$, is
\[
 \frac{P_{34}}{\beta_{34}}+\frac{3}{8}\gamma^2 C_2
    =\left(1-\frac{\Lambda(q)}{4\Lambda(1+h)}\right)
       \frac{P_{34}}{\beta_{34}} .
\]
It is nonzero since $\Lambda(q)<0<\Lambda(1+h)$.
This excludes the uniform triangle with $p<4/3$.

If $p\ge4/3$, the leading triangle force on its nonvanishing circular
coordinates $x$ must vanish by boundedness, so ${\cal D}x=0$ for
the leading acceleration matrix ${\cal D}$ in the triple center.
The vanishing coordinates have force contributions of orders
$-p/2$ from that matrix and $-3q/2$ from the attached edge.
For $q>p/3$ the latter is too singular and has no cancellation.
For $q<p/3$ the same argument as for an isolated nontrue triangle
with $p\ge4/3$ applies: at equality $p=4/3$ symmetry and the potential
make the inverse cubes equal, and above it both leading chiral vectors
must be force-free. Both are impossible at equal masses. Thus
$q/p=1/3$. Let $z_i$ be the three leading signed reciprocal coefficients
for the triangle, indexed by cyclic edges. They sum to zero.
The leading plus equation $\mathcal D x=0$ makes the three
oriented edge forces equal. Thus the cyclic differences of
$x$ are proportional to $z_i^{-3}$. Those of the leading
minus vector $y$ are proportional to $z_i$, since the leading
squared distances are products of the plus and minus differences.

If $p>4/3$, the leading minus forces must cancel in the triple
center. Pair this cancellation with $x$ using the bilinear
mass inner product. The leading internal matrix is symmetric
and kills $x$, so the nonzero force from the attached edge
requires $x_3=0$ in triple-centered coordinates. Then
$x_1=-x_2\ne0$. Equality of the three oriented forces gives
$z_{13}^3=z_{23}^3=-2z_{12}^3$. If the first two roots are
equal, their sum with $z_{12}$ can vanish only if their
cubes are $-z_{12}^3/8$. If they are distinct, $z_{12}$
would be the third root of that same cube. Both are
inconsistent with the force relation.

Take $p=4/3$ and $q=4/9$. Denote the leading coefficient of
$w^+$ by $d$, so $w^+\sim d t^q$ and $dD=\beta_{34}^2$.
Put $P=P_{34}/\beta_{34}$. Let $Z$ be the vector from the
triple center to body $4$, $\mu$ the reduced mass of these
two clusters, and $X,Y$ the triple-centered plus and minus
position vectors. Here $X\to x$ and $Y\sim t^p y$. The
exterior forces give $Z^-=D+O(t)$ and
\[
 \mu Z^-\dot Z^+
   =C-\frac{P}{1-q/2}t^{1-q/2}+o(t^{1-q/2})
\]
for a constant $C$. Indeed the only singular term in
$\mu\ddot Z^+$ is $-P_{34}w^+/r_{34}^3$. Multiplication
after integration uses $Z^-\to D$. The other exterior
distances are nonzero at the limit.

Constancy of $I$ and $L$ makes
$\sum_i m_i q_i^- \dot q_i^+$ constant. By the center
decomposition this is
$\mu Z^-\dot Z^++\langle Y,\dot X\rangle_m$.
The third component of $X$ is $Z^+-w^+$, so it has no
nonconstant terms of order below $q$. If $X$ had a first
nonconstant term $t^h\xi_0$ with $0<h<q$, its coefficient
would satisfy $(\xi_0)_3=0$. The constant identity would
force $\langle y,\xi_0\rangle_m=0$ at order $p+h-1<1-q/2$.
Since $y_1-y_2\ne0$ and $\xi_0$ is centered, this would
give $\xi_0=0$. Hence $X=x+t^q\xi+o(t^q)$, with
$\xi_3=-d$, and comparison at $p+q-1=1-q/2$ gives
\begin{equation}
 q\,\langle y,\xi\rangle_m=\frac{P}{1-q/2}.
 \label{eq:attached-triangle-chiral}
\end{equation}

All relative terms of $t^{-p}Y$ below order $q$ are
scalar multiples of $y$. Otherwise consider its first
nonproportional term at order $h<q$, with coefficient
$\eta_0$. The earlier proportional terms multiply all
three leading edge forces by the same scalar and their
acceleration is zero. At relative order $h$ the
nonproportional term multiplies each oriented leading
force by $-3(\eta_0)_e/(2y_e)$, where subscripts $e$
denote oriented differences. The resulting centered
acceleration must still vanish, because $X$ has no term
before order $q$. Equality of these three force
coefficients gives $(\eta_0)_e/y_e$ constant in $e$,
a contradiction.

We can therefore write $t^{-p}Y=f(t)y+t^q\eta+o(t^q)$
with $f(0)=1$ and all lower terms in the common scalar
$f$. At relative order $q$ set
$\delta_e=\xi_e/x_e+\eta_e/y_e$. Terms from the common
scalar leave the leading potential cancellation and
$\mathcal D x=0$ intact. The potential coefficient at
$-q/2=-p/2+q$ thus gives
\[
 -\frac12\sum_{e\ {\rm in\ triangle}}P_e z_e\delta_e=-P.
\]
Write $\mathcal D_q$ for the correction to the leading
internal acceleration matrix from multiplying its edge
weights by $-3\delta_e/2$. The last identity and the
force pairing give
$\langle y,\mathcal D_q x\rangle_m=3P$.
The leading minus equation is
\[
 \Lambda(p)y=\mathcal D y+\frac{m_4D}{\beta_{34}^3}e_3^0 ,
\]
where $e_3^0$ is the triple-centered projection of the
third coordinate vector. The plus equation at order
$q-2$ gives $\Lambda(q)\xi=\mathcal D\xi+\mathcal D_q x$.
Taking its inner product with $y$, symmetry and
$\xi_3=-d$ yield
\[
 (\Lambda(q)-\Lambda(p))\langle y,\xi\rangle_m
 =-\frac{m_3m_4D}{\beta_{34}^3}\xi_3+3P=4P .
\]
But $\Lambda(q)-\Lambda(p)=-2q(1-q/2)$, so \eqref{eq:attached-triangle-chiral}
makes the left hand side $-2P$. This excludes the last case of
four zeros with distinct limiting positions.

\paragraph{Four zeros with a true pair.}
In the same triangle and attached-edge graph a true coincidence
can only be $12$. A true coincidence involving $3$ would also
connect its partner to $4$, adding an edge. Choose the circular
components as above, now with $u$ vanishing in both. Let
$a,b>0$ be the orders of $u^+,u^-$ and set $r=a+b$. The smaller
of the squared orders of $13,23$ is at most $b<r$, by subtraction.
If the maximum order exceeded $r$, its cancellation would need
one of $13,23$ and the attached edge $34$, adjacent nontrue
edges of opposite types. This is excluded by the double-maximum
argument in Section~\ref{sec:finite-complex-limits}. Thus the
maximum is $r$, attained also by $34$ or by one of $13,23$.
In either case a nonvanishing component at body 3 or 4 has a
noncanceled force of order $-3r/2$, giving $r<4/3$.

The dominant force in the minus equation of $u$ is its true
pair force at order $b-3r/2$. The two triangle forces have their
minus components suppressed and cannot have order below $-r/2$.
Hence $b=1$, since matching a nonlinear derivative would give
$r=4/3$. If one nontrue triangle edge has squared order $r$, label
it $13$. Its force fixes the plus order $a=2-3r/2$. Thus $r=6/5$
and the other triangle edge $23$ has order $b=1$.
In the $v^-$ equation the derivative and the force from $12$
have order $r-2=-4/5$. The only force that could match or
dominate that from $12$ is the attached edge $34$. If its
squared order is $q$, then $q>8/15$ makes its force uniquely
more singular, impossible. If $q=8/15$, the leading
force on $w^+$ comes from the nonzero plus separation of
the maximal edge $13$ acting on body $3$. The other forces
have higher orders, so $q=2-3r/2=1/5$, a contradiction.
Thus $12$ dominates the $v^-$ equation and $34$ does
not take part in the leading
potential cancellation. The leading $u^+$ and $v^-$ equations
therefore give the same squared coefficient ratio $2/3$
for $13$ and $12$ as in the isolated equal-mass triangle
with a true pair. The potential requires this ratio to be one.
If only $34$ matches $12$, the minus orders of $13,23$ are both
$2-3r/2<1/2$ from the attached force. Their plus forces on $u$
have exponents greater than $-3/4$. The true self force there
has exponent $a-3r/2=-1-r/2$, so it dominates. The plus equation
then requires $r=4/3$, a contradiction. This completes the
four-edge exclusion.

\paragraph{Five zeros.}
A circular component cannot be equal for all four bodies, since
that would give zero inertia. Its equality classes give at most
three edges. A three-edge class is a triple, and it meets every
two-edge matching, so five zeros require two distinct triples,
one for each circular component, with one shared edge. Thus
there is a true pair $12$, and $13,23$ have one type of vanishing
component while $14,24$ have the other. Only $34$ is nonzero.
Use $u=q_2-q_1$, $v=q_3-q_1$, $w=q_4-q_1$ with $v^+(0)$ and
$w^-(0)$ nonzero. Let $a,b$ be the orders of $u^+,u^-$ and $r$
the maximal squared order among the five edges. At most one edge
in each nontrue group can have order $r$, since the differences
in those groups have orders $b$ and $a$, both less than $a+b$.

If $r>a+b$, both nontrue groups must have one maximum. They cannot
be adjacent by the opposite-type argument, so label them $13,24$.
Their nonvanishing forces give $r<4/3$ and force the earliest
nonlinear terms of both $u^+,u^-$ to have order $h=2-3r/2$.
If $h\ge1$ the condition $r>a+b$ is impossible. Otherwise
$a=b=h$ and $r>1$. In the equation of $v^-$, of order $r$, the
true edge contributes at exponent $-2h$. The other possible
exponents are at least the minimum of $-r/2,-3h/2,-h/2$, since
the nonmaximal nontrue edges have squared order $h$. But
$r-2$ is below all of these exponents and below $-2h$, because
$1<r<4/3$ and $h=2-3r/2$. This contradicts the leading derivative.

Now let $r=a+b$. If both nontrue groups have a maximal edge,
their nonvanishing forces again give $a=b=2-3r/2$ and $r<4/3$,
so $r=1$ and $a=b=1/2$. One maximum is $13$. If the other is
$14$, the minus equation of $v$ has a dominant force of order
$-3/2$ from $14$. If it is $24$, that equation instead has
dominant order $-1$ from the true force on $q_1$, since $14$
then has squared order $1/2$. Both contradict the linear
leading term of $v^-$. Thus only one nontrue edge is maximal.

Label that edge $13$ by choosing the types and labels. The plus
equation of $u$ gives $a=2-3r/2$, so $r<4/3$, and $23$ has
squared order $b=r-a$. If $b=1$, then $r=6/5$.
In the $v^-$ equation the derivative and the true force again
have order $-4/5$, and only $14$ could interfere. Its squared
order cannot exceed $8/15$ by the dominant force comparison.
At equality the plus force of edge $13$ on body $1$ is the
unique leading force in $(w^+)''$, giving $q=2-3r/2=1/5$.
This contradicts equality, so the $u^+,v^-$ balances give
the same forbidden $2/3$ ratio.

If $b\ne1$, the minus derivative of $u$ has a nonzero
term of order $b-2$, more singular than the true force at
$b-3r/2$ and the suppressed minus forces from $13,23$.
It needs a force from $14,24$. If $q$ is the larger of their
squared orders, then
\[
 \frac qr\ \ge\ \frac{2-b}{3r/2}
    =\frac{5-4b/r}{3}>\frac ar .
\]
The other edge in this group has order $a$, so the inequality
for $q$ is equality by the unique force at $-3q/2=b-2$.
If this force came from $14$, it would also occur in the $v^-$
equation, where it would dominate both the derivative and
the true force at order $r-2$. Hence $24$ has order $q$
and $14$ has order $a$. The latter gives a force of order
$-3a/2>r-2$ because $b>0$ implies $r>4/5$. Thus $v^-$
has only the true force at order $r-2$.

Write the leading coefficients of $u^+,u^-,v^-,v^+$ as $A,C,E,B$.
Using the opposite signs of $\beta_{12}$ and $\beta_{13}$ from
potential cancellation at equal masses, the leading equations are
\[
 \Lambda(a)A=m B/\beta_{12}^3,\qquad
 \Lambda(r)E=-m C/\beta_{12}^3 .
\]
In particular $r\ne1$, since the true force is nonzero.
The ratio of the leading squares is
$BE/(AC)=-\Lambda(a)/\Lambda(r)$. The potential requires one,
so $\Lambda(a)+\Lambda(r)=0$. Substitution of $a=2-3r/2$
gives $13r^2-22r+8=0$, whose roots are irrational.
The order of the nonmaximal edge $14$ equals $a$, so $a/r$
is a ratio of two rational Puiseux orders.
Since $a/r=2/r-3/2$, this makes $r$
rational, a contradiction. This finishes the five-edge exclusion.
The coefficient and order checks are reproduced by
\path{degree_eight_coincidence.py}.

\subsection{Simple zeros and the leading triangle}
\label{sec:simple-finite-zeros}

\paragraph{Analyticity in the square root of time.}
Consider an end consisting of two disjoint nontrue pairs as in
Section~\ref{sec:finite-complex-limits}, or of a nontrue triangle
with common physical-time distance order $1/2$. Set $\tau=\sqrt t$.
In each group of vanishing edges, center the positions and write
the two internal circular components as $X(\tau)$ and $\tau^2Y(\tau)$,
choosing the order of the components separately for each group.
Write $Z(\tau)$ for the group centers and any isolated body.
These functions have finite limits and convergent Puiseux expansions.
The leading edge differences of both $X$ and $Y$ are nonzero
within each group. The scaled internal force is analytic in $X,Y$,
using the chosen signs of the nonzero roots of their edge products.
In the $X$ equation the original force has a factor $\tau^{-3}$,
and in the $\tau^2Y$ equation it has a factor $\tau^{-1}$.
The exterior forces are analytic in $\tau,X,Y,Z$ because their
distances have nonzero limits. Only these exterior forces act
on the centers.

The second derivative in physical time sends $\tau^h$ to
$h(h-2)\tau^{h-4}/4$. If any of $X,Y,Z$ had a noninteger power,
let $h>0$ be the first such exponent among them. In an $X$ or
$Z$ equation the derivative at $\tau^{h-4}$ cannot be balanced,
since the first possible noninteger force exponent is at least
$h-3$. In a $\tau^2Y$ equation the derivative at $\tau^{h-2}$
cannot be balanced, since the first possible noninteger force
exponent is at least $h-1$. The derivative coefficients are
nonzero in both cases. Thus all positions and signed distances
are analytic in $\tau$. Each vanishing distance has leading term
$\beta_e\tau$, with $\beta_e\ne0$. On the signed-distance
normalization this is a simple zero. Indeed all rational functions
of the signed distances are meromorphic in $\tau$, so a local
uniformizer of the normalization pulls back with positive integer
order. That order times the vanishing order of $r_e$ is one.

For a disjoint pair of edges with equal masses, leading cancellation
gives $\beta_f=-\beta_e$. If $M_e$ is the mass sum of one pair,
its relative force at leading order gives
\[
 r_e=\beta_e\tau+\frac{4M_e}{3\beta_e^2}\tau^2+O(\tau^3).
\]
The two contributions to the relative squared-length correction
are $4M_e/\beta_e^3$ from $X$ and $-4M_e/(3\beta_e^3)$ from $Y$.
Thus $r_e+r_f$ has a zero of exactly order two at the common end.
In particular every finite zero of a signed-distance curve for
four equal masses is simple, by the all-degree classification in
Section~\ref{sec:degree-eight-coincidence}.

\subsubsection{The physical time quadratic differential}
\label{sec:time-quadratic-differential}
Let $C$ be the smooth projective signed-distance curve of
a hypothetical dimension-one nonrigid orbit of four equal
masses. At a generic point of $C$, reconstruction in the
reference-pair frame requires at most a quadratic extension
of its function field. The longitudinal coordinates are
determined by distances to the pair's endpoints. Those
distances give a square for each transverse coordinate.
The remaining pair distance gives their product, so the
choices differ by reflection.

Using centered frame positions $Q$, define the meromorphic
quadratic differential
\[
 \Theta=\frac{\langle dQ,dQ\rangle_m
                  -\langle \mathcal JQ,dQ\rangle_m^2/I}
                {U-L^2/I}
\]
where $\mathcal J$ is the quarter-turn. Reflection reverses
the sign of $\langle \mathcal JQ,dQ\rangle_m$ and preserves
the numerator, so $\Theta$ is defined on $C$. It pulls back
to $(dt)^2$ by Section~\ref{sec:finite-complex-limits}.
Once the frame is chosen, $dt$ and the signed physical angular
momentum determine the velocities by the rotation formula.
Thus the compactified phase curve at fixed signed $L$ is a
cover of $C$ of degree at most four. Its function field is
obtained by adjoining the shape and time square roots.

Over a finite collision-free shape the phase parameter $t$
is a local uniformizer by regularity of the reduced flow
and the finite velocity projection. If any squared
distance has nonzero physical derivative, projection to
$C$ is unramified there and $\Theta$ has order zero.
If all squared-distance derivatives vanish, the shape
must be collinear. At a noncollinear shape the
reference-pair reconstruction is locally determined by
the distances, so vanishing rates would make the reduced
shape velocity zero, which is impossible at $L^2<IU$.
At a collinear shape put the bodies on the horizontal axis
and shift the physical time to zero. All horizontal velocity
components vanish by centering and the zero distance rates.
Reflection in the horizontal axis with time reversal therefore
fixes the initial data and preserves the signed distance
branches. By uniqueness, all the distances are even in $t$.
In the moving reference-pair frame the reference length
and longitudinal coordinates have zero first derivatives.
The reduced shape velocity is nonzero, so at least one
transverse coordinate has nonzero first derivative. Its square
is a regular expression in the squared distances and has
order exactly two in $t$. Thus the phase map has ramification
index exactly two, and $\Theta$ has a simple pole on $C$.

At a finite point where any distance vanishes, the preceding
analyticity in $\tau=\sqrt{t-t_*}$ makes all phase coordinates
meromorphic in $\tau$. A vanishing distance has order one
in $\tau$, so the phase map is unramified there and $\tau$
is a local parameter on $C$. It follows that $\Theta$ has
a double zero. Consequently, if $N_0$ counts the finite
collision points of $C$ and $N_{\rm tr}$ counts the
finite collision-free points with the transverse collinear
ramification just described, one has
\[
 4g(C)-4
 =2N_0-N_{\rm tr}
   +\sum_{P\ {\rm at\ shape\ infinity}}\operatorname{ord}_P\Theta .
\]
The counts are on the normalization, so distinct branches
with the same distance data are counted separately.

At a point $P$ at shape infinity let $k_P$ be the largest
vanishing order of a signed distance, with $k_P=0$ if no
distance vanishes. Then
\[
 \operatorname{ord}_P\Theta\le 3k_P-2.
\]
Pass to a local parameter $\tau$ on the phase normalization
with ramification index $e$ over $P$. Let $dt=t'(\tau)d\tau$,
of order $\ell$. The order of the pulled-back quadratic
differential is $2\ell=e\operatorname{ord}_P\Theta+2(e-1)$.
If $\ell\le-1$, this already gives the asserted bound.
Suppose instead that $\ell\ge0$. Write the inertial equations
as $\ddot q=D(\tau)q$ in centered coordinates, where the
matrix $D$ has pole order at most $3e k_P$ by the inverse
cubes of the signed distances. Along a ray to the puncture,
variation of the inertial solution gives
\[
 q(\tau)=q(\delta)+(t(\tau)-t(\delta))\dot q(\delta)
       +\int_\delta^\tau
           (t(\tau)-t(s))t'(s)D(s)q(s)\,ds .
\]
For $0<\tau\le s\le\delta$, the matrix kernel in the integral
has norm bounded by a fixed multiple of $s^{2\ell+1-3e k_P}$.
If $2\ell-3e k_P>-2$ this bound is integrable, with integral
less than $1/2$ after shortening the ray. Taking the supremum
on each interval from $\tau$ to $\delta$ then bounds $q$ on
the ray. Every squared distance would stay bounded, contrary
to the choice of $P$. Thus $2\ell\le 3e k_P-2$, proving
the bound on $\Theta$.

In particular the physical time differential has a pole over
each infinity point supporting no distance zero. The divisor
identity and the bound yield the all-degree inequality
\[
 2N_0+3\sum_{P\ {\rm at\ shape\ infinity}} k_P
 \ \ge\ 4g(C)-4+N_{\rm tr}+2N_\infty ,
\]
where $N_\infty$ counts the infinity points of $C$.

\paragraph{Reciprocal coefficients at a nontrue triangle.}
Let the masses of the three bodies be equal to $m$. Orient the
triangle edges cyclically as $12,23,31$, and denote the limiting
edge differences of $X,Y$ by $x_i,y_i$ for $i=1,2,3$. Define
\[
 \beta_i^2=x_i y_i,\qquad z_i=1/\beta_i,\qquad
 k_i=z_i^3,\qquad q=\sum_{i<j}z_i z_j,\qquad s=z_1z_2z_3 .
\]
The constant potential requires $\sum_i z_i=0$, and the two
edge difference vectors satisfy $\sum_i x_i=\sum_i y_i=0$.
Let $D$ be the linear map on cyclic edge differences obtained by
taking differences of the leading internal accelerations, so
\[
 (Dx)_i=m\bigl(-2k_i x_i+k_jx_j+k_\ell x_\ell\bigr),
 \qquad (i,j,\ell)\ \text{cyclic}.
\]
The first $\tau$ coefficients of the two edge difference vectors
are $-4Dx$ and $4Dy/3$. The next force coefficient in the $X$
equation, at $\tau^{-2}$, must vanish. A $\tau^2$ term of $X$
has zero second derivative in physical time. The exterior force
is bounded and gives no contribution at this order.

For edge $i$, the first correction to the term $k_i x_i$ is
\[
 2 k_i\frac{y_i(Dx)_i-x_i(Dy)_i}{x_i y_i}\,x_i
   =\frac{2m k_i(k_j-k_\ell)}{y_i}
          (y_i x_j-x_i y_j).
\]
Here the wedge on the right is the same for all three cyclic
choices. Vanishing of the coefficient of the acceleration of
each body makes the three oriented edge terms equal. If $x$ and
$y$ are independent, the wedge is nonzero. Either the cubes
$k_i$ all agree, giving $q=0$, or all are distinct, because
just one equality would make one edge term zero and another
nonzero. In the distinct case, $y_i$ is proportional to
$k_i(k_j-k_\ell)$. Hence $\sum_i x_i=0$ gives
\[
 \sum_{i=1}^3\frac{1}{z_i^5(k_j-k_\ell)}=0 .
\]
Clearing the nonzero denominators and using $\sum_i z_i=0$
gives $q^2(q^6+8q^3s^2+9s^4)=0$.
If $x,y$ are proportional, the three edge products $\beta_i^2$
obey the degenerate triangle identity
$2\sum_i\beta_i^4-(\sum_i\beta_i^2)^2=0$. Multiplying by $s^4$
and using $\sum_i z_i=0$ gives $q(q^3+8s^2)=0$. Thus in all
cases the leading coefficients are restricted by
\[
 \frac{q^3}{s^2}\ \in\ \{0,-8,-4+\sqrt7,-4-\sqrt7\}.
\]
If the three $\beta_i$ are real up to a common nonzero scale,
the cubic with roots $z_i$ has nonnegative real discriminant
after this scaling. Its discriminant is $-4q^3-27s^2$, so only
$q^3/s^2=-8$ is possible. At a real point of the signed-distance
normalization this condition applies, using a real uniformizer.

\paragraph{Excluding the cubic-root triangle profile.}
\label{sec:cubic-root-finite-triangle}
In the case $q=0$ of the preceding leading profile,
normalize the three leading signed lengths to
$(1,\omega,\omega^2)$ by Newtonian scaling and relabeling,
where $\omega^2+\omega+1=0$. A complex rotation makes the
first cyclic difference of $X(0)$ equal to one. If the
second is $u$, the third is $-1-u$. The cyclic sum of the
differences of $Y(0)$ then gives
$(u-\omega)^2=0$, since their products with the differences
of $X(0)$ are $(1,\omega^2,\omega)$. Thus $X(0)=Y(0)=x$
in the triple center, with cyclic differences
$(1,\omega,\omega^2)$ and $\langle x,x\rangle=0$.

Write $W$ for the exterior position relative to the
triple center, $W^+(0)=a$, $W^-(0)=b$, and
$V=\dot W(0)$. Let $k_i$ be the three limiting signed
reciprocals of the exterior distances. Then
$k_i^2(a-x_i)b=1$. Put
\[
 \Xi=\sum_i x_i k_i^3,\qquad A=\langle x,X_2\rangle ,
\]
where $X_2$ is the coefficient of $\tau^2$ in the
internal plus vector. We use unit masses and the
bilinear pairing in the triple center.

The leading internal acceleration matrix is minus
three times the identity on centered vectors. Hence
$X_1=12x$ and $Y_1=-4x$. In the second coefficient of
$Y$, the internal terms are proportional to $x$, and
the exterior contribution is one half of the
triple-centered limiting minus force. It follows
that $\langle x,Y_2\rangle=b\Xi/2$.
The first two exterior coefficients beyond its
limiting position are the $\tau^2$ coefficient $V$
and the $\tau^4$ coefficient determined by half of
its limiting acceleration. The limiting interior
angular momentum is zero since $\langle x,x\rangle=0$,
and the first inertia equation gives $W(0)\cdot V=0$.
Thus $\mu V^+V^-=L^2/I$ with $\mu=3/4$.

The potential's constant term is $U=\sum_i k_i$.
The internal part has no constant term since the
first relative corrections are equal on all three
edges and the leading reciprocal coefficients sum
to zero. For its coefficient of $\tau$, the only
nonuniform terms come from $X_2,Y_2$. The cyclic
edge pairing $\sum_e x_e D_e=3\langle x,D\rangle$
for a centered vector $D$ gives this coefficient as
$-3(A+b\Xi/2)/2$. The exterior part adds $6b\Xi$
from $X_1=12x$. Therefore
\[
 0=[\tau]U=-\tfrac32 A+\tfrac{21}{4}b\Xi .
\]
The internal inertia coefficient of $\tau^4$ is
$A+b\Xi/2$. The exterior term contributes
$\mu V^+V^- -ab\sum_i k_i^3+b\Xi/2$ by its limiting
acceleration. Since $ab\sum_i k_i^3=U+b\Xi$, the
coefficient of $\tau^4$ in the full inertia gives
\[
 A=\tfrac72 b\Xi,\qquad
 \frac{L^2}{I}=U-\tfrac72 b\Xi .
\]
In particular $b\Xi\ne0$ at a nonrigid physical
conserved pair, since $L^2/(IU)<1$ and this ratio
is invariant under the complex normalization.

Set $\kappa_i=\sqrt b\,k_i$ and
$\lambda_i=\sqrt a\,\kappa_i$, using common choices of
the square roots. The preceding identities give
\[
 \lambda_i^2=\frac{a}{a-x_i},\qquad
 K=\tfrac34\Big(\sum_i\lambda_i\Big)^2,\qquad
 \frac{\sum_i\lambda_i^3}{\sum_i\lambda_i}
 =1+\tfrac27\Big(1-\frac{J}{K}\Big).
\]
The last equality uses
$a\kappa_i^3-\kappa_i=x_i\kappa_i^3$.
For the physical equal-mass orbit,
$\sum_e r_e^2=4I$ and convexity of the reciprocal
square root give $U\ge3\sqrt{6/I}$. Hence $K\ge54$.
These invariants retain their physical values under
the complex Newtonian scaling. In particular
$|\sum_i\lambda_i|\ge\sqrt{72}>8$, whereas the last
ratio in the display belongs to $(1,9/7]$.

The three centered $x_i$ have a common modulus
$\rho>0$ and pair separations $\sqrt3\rho$, since
their cyclic differences are the three cube roots
of unity. Choose $i$ maximizing $r=|\lambda_i|$.
Then $r>8/3>2$, and
$|a-x_i|=|a|/r^2<|a|/4$. This gives
$|a|<4\rho/3$ and $|a-x_i|<\rho/3$.
For $j\ne i$ one has
$|a-x_j|>\sqrt3\rho-\rho/3>4\rho/3$,
so $|\lambda_j|<1$. Therefore $r>6$ and
\[
 \left|\frac{\sum_j\lambda_j^3}{\sum_j\lambda_j}\right|
 \ \ge\ \frac{r^3-2}{r+2}\ >\ 2,
\]
contrary to the physical angular momentum range.
This excludes the profile $q=0$ in every curve degree.
The exact coefficient recurrence is checked in
\path{finite_triangle_jets.py}.

\paragraph{First regular coefficients at a triangular end.}
Let $x=X(0)$ and $y=Y(0)$ be the triple-centered circular
columns, and let $D$ now denote the leading acceleration
matrix on the centered body coordinates, using the inverse
cubes of the leading lengths as edge weights. Define
$B=\langle x,y\rangle$, with the unit-mass bilinear
pairing. Let $W_0$ and $V$ be the limiting exterior
center separation and its velocity, $\mu=3/4$, and
$k_i$ the limiting signed exterior reciprocals. Then
\[
 \begin{aligned}
 I&=\mu W_0^2, &
 \mu W_0\cdot V&=-B/2,\\
 L&=\mu W_0\wedge V+{\rm i}B/2, &
 U&=\sum_i k_i-\tfrac43\langle Dx,Dy\rangle .
 \end{aligned}
\]
The first two formulas use the constant and linear
physical-time coefficients of inertia. The internal
angular momentum tends to $\mathrm i B/2$ since the
inner columns are $X$ and $\tau^2Y$. For the potential,
the first relative corrections to the squared lengths
are $-4(Dx)_e/x_e+4(Dy)_e/(3y_e)$, with subscript $e$
denoting an edge difference. Pairing these terms with
the leading reciprocals uses the identity
$\sum_e\beta_e^{-3}u_e v_e=-\langle u,Dv\rangle$.
This gives the stated finite interior potential.
In particular the exterior velocity is determined
by $W_0,L,B$, and its kinetic form is
\[
 \mu V^2=\frac{L^2-{\rm i}BL}{I}.
\]
This follows by adding the squares of the radial and
angular pairings with $W_0$.

Write $W_0^+=a$ and $W_0^-=b$. The exterior velocity is
fixed by
\[
 \mu b V^+={\rm i}L,\qquad
 \mu a V^-=-B-{\rm i}L .
\]
For each surviving profile the two free coordinates in
the $\tau^2$ coefficient $X_2$ are also determined by
the exterior data and $L$. The coefficient of $\tau^4$
in inertia depends on $X_2$ through
$\langle y,X_2\rangle$. The coefficient of $\tau$ in
the potential depends on it through
$\tfrac12\langle Dy,X_2\rangle$. The latter follows
from the same pair-force identity, since the
$\tau^2$ term of $Y$ is independent of $X_2$.
The verifier shows $y,Dy$ are independent on all
three profiles under consideration. Thus these two conservation
conditions fix $X_2$. The later coefficients are
necessary equations in the exterior position,
its three signed reciprocals, and $L$.

At a fixed conserved pair $(K,J)$ the remaining seed data
are algebraic over the single exterior coordinate $a$.
Indeed, set $C=-4\langle Dx,Dy\rangle/3$, which the verifier
checks is nonzero for the surviving profiles. Choose
$h^2=b$ and write $\kappa_i=h k_i$. Then
\[
 \kappa_i^2(a-x_i)=1,\qquad
 K=\mu a\Big(C h+\sum_i\kappa_i\Big)^2,\qquad
 J=\Big(C+\frac{\sum_i\kappa_i}{h}\Big)L^2 .
\]
At any fixed $a$ the first equations give finitely many
choices of the $\kappa_i$. The second then determines
$h$ up to a finite choice, and the last determines $L$
up to sign. The higher coefficients have to exclude
these remaining one-parameter families.

The remaining leading profiles and their Newtonian
coefficient recurrences can be generated in exact
arithmetic with \path{finite_triangle_jets.py}. For
the independent columns, taking the leading
reciprocals to be $1,z,-1-z$ gives the degree-twelve
polynomial
\[
 \big((1+z+z^2)^3-4z^2(1+z)^2\big)^2
       -7z^4(1+z)^4=0 .
\]
The first force resonance determines the relative
minus edge differences from their inverse-cube
weights. Normalizing the first edge difference to
one then fixes both columns by their edge products.
The verifier checks the resonance over the exact
number field, including both values $-4\pm\sqrt7$.

\paragraph{A uniform exterior conic chart.}
Use the notation of the seed reduction above, and write the
three exterior signed lengths as $(hu,hv,h)$ with $h\ne0$.
The leading distance equations give
\[
 (a-x_1)b=h^2u^2,\qquad (a-x_2)b=h^2v^2,\qquad
 (a-x_3)b=h^2.
\]
The complex inertia is nonzero, hence $a,b\ne0$. The
three $x_j$ are pairwise distinct because the leading
products of the circular edge differences are nonzero.
With $c=(x_3-x_1)/(x_3-x_2)$ the lengths therefore obey
$u^2-1=c(v^2-1)$, where $c\ne0,1$. In particular $u\ne1$,
since otherwise $(x_3-x_1)b=0$. Set $q=(v-1)/(u-1)$
and solve the conic by this slope. The result is
\[
 u=\frac{2cq-cq^2-1}{1-cq^2},\qquad
 v=\frac{1+cq^2-2q}{1-cq^2},\qquad
 b=h^2\,\frac{u^2-1}{x_3-x_1},\qquad
 a=x_3+\frac{h^2}{b}.
\]
The slope denominator cannot vanish at an admissible point.
If $cq^2=1$, the equation for $u$ requires $cq=1$,
which together give $c=1$. Thus this rational chart
covers every finite seed, including both signed
angular-momentum choices and zero angular momentum.

With $w={\rm i}L$, substitute the two exterior velocity
formulas and solve the two linear equations for the
$\tau^2$ plus coefficient. Write $F_j(q,h,w)$ for the
resulting numerator of $[\tau^j]U$. The script
\path{finite_triangle_elimination.py} generates these
polynomials and a boundary polynomial $S(q,h)=hS_0(q)$.
Its zeros come from zero exterior lengths, $a b=0$,
or denominators of the chart and seed substitution.
All these factors are nonzero at a finite end. We use
$F_2,F_3,F_4,F_5$ as necessary conditions, with no specialization
of $K$ or $J$.

\paragraph{The golden-ratio profile is impossible.}
Work over $\mathbb Q(\varphi)$, with $\varphi^2-\varphi-1=0$.
For $j=3,4,5$ form
\[
 G_j=\operatorname{Res}_w(F_2,F_j)\quad
 \text{with every factor supported on }S\text{ removed}.
\]
A finite seed makes all three $G_j$ zero. This implication
holds even if a specialized leading coefficient vanishes.
The Sylvester matrix then still has the root evaluation
vector in its kernel. Eliminating $h$ in the pairs
$(G_3,G_4)$ and $(G_3,G_5)$ gives univariate polynomials
$R_{34},R_{35}$ in $q$. Here are the exact degree and
divisibility checks, replayed by
\path{finite_triangle_golden_audit.py}.
The $(q,h)$ degrees of $G_3,G_4,G_5$
are $(122,8),(192,14),(214,14)$.
The degrees of $R_{34}$ and $R_{35}$ are $3220$ and $3396$.
Both divide exactly by the common boundary product
\[
 D=\prod_{i=1}^{8} S_i^{e_i},\qquad
 (e_1,\ldots,e_8)=(24,24,136,16,136,144,136,5),
\]
in the following factor order for $S_0$.
\[
 \begin{split}
 &q,\quad q-1,\quad q-\varphi,\quad q-\varphi+1,
 \quad q+\varphi-2,\quad q^2-\varphi+1,\\
 &q^2+(2-2\varphi)q+\varphi-1,\qquad
 q^4-\tfrac43\varphi q^3+
        (\tfrac{10}3-\tfrac23\varphi)q^2-\tfrac43q+2-\varphi .
 \end{split}
\]
After the exact divisions, reduction at the prime over $89$
with $\varphi\mapsto 10$ preserves both quotient degrees
$2304,2480$ and gives gcd one. In detail, clear scalar
denominators in the $G_j$ first, so the two scale resultants
are integral over $\mathbb Z[\varphi]$. The product $D$
is monic and its only denominators are powers of three.
Hence the exact quotients are integral in the local ring
at this prime. Their leading coefficients are units by the
degree checks. The Sylvester determinant of the two
quotients therefore reduces to a nonzero determinant modulo
$89$ and is nonzero over $\mathbb Q(\varphi)$. An admissible
$q$ has $D(q)\ne0$, so the two scale resultants cannot
both vanish there. This rules out $q^3/s^2=-8$ in the
leading reciprocal profile of a triangular end. In this
last profile label, $q$ denotes the second symmetric
coefficient of the reciprocal roots rather than the
exterior conic slope.

\paragraph{The independent-column profiles are impossible.}
The polynomial defining the normalized reciprocal root is
\[
 P(A)=A^{12}+6A^{11}+13A^{10}+10A^9-5A^8-14A^7
       -13A^6-14A^5-5A^4+10A^3+13A^2+6A+1 .
\]
It is irreducible over $\mathbb Q$, as checked by the
exact profile builder. Every root from either independent-column
case defines an embedding of $\mathbb Q[A]/(P)$, and the two
leading columns are rational expressions in that root.
An exclusion over this field consequently covers both
profiles and their label choices.

Use the same $F_2,\ldots,F_5$ and the same successive
resultants. The exact angular eliminants have $(q,h)$
degrees $(122,8),(192,14),(216,14)$. The
\path{finite_triangle_independent_audit.py} replay checks
the two scale resultants of degrees $3220,3412$. Here
each scale determinant is reconstructed in the integral
basis $1,A,\ldots,A^{11}$ after clearing scalar denominators.
For an element of $\mathbb Z[A,q]/(P)$, use the sum of the
absolute values of its integral coefficients as norm.
With
\[
 M=\max_{0\le j\le22}\|A^j\bmod P\|_1
\]
a product of $r$ entries has norm at most $M^{r-1}$
times the product of their norms. Each Sylvester determinant
has $r=22$ rows. Its coefficient height is therefore
bounded by $22!M^{21}\|G_3\|_1^{14}\|G_j\|_1^8$ for
$j=4,5$. The two bounds are checked using integer arithmetic.

The replay uses distinct primes at which $P$ splits
into twelve distinct roots. Evaluation at those roots
is invertible by the Vandermonde matrix. At each root,
the scale determinant is evaluated and interpolated
at $4096$ distinct slope values in the prime field.
This exceeds the two bounds $3244,3436$ on its degree
in $q$. When the degree in $h$ drops at a sample the
replay evaluates the full Sylvester matrix with its
original size. The prime product is larger than twice
each exact height bound, which fixes all the integral
coefficients uniquely. The replay also tests the
reconstructed polynomials at fresh slope specializations.

The two scale resultants divide exactly by a common
boundary product of degree $916$. The pairs of degree
and exponent for its factors are
\[
 (1,24),(1,24),(1,16),(2,144),(2,136),(2,136),(4,5).
\]
The factors are verified to multiply, before taking
these powers, to the nonvanishing polynomial $S_0$.
To perform the exact divisions with integral monic
factors, the replay rescales the slope by the integer
$9$. This change of variable is invertible. After
division the quotient degrees are $2304,2496$.
Reduction at $113$ with $A\mapsto100$ preserves both
degrees and gives gcd one. As in the golden case the
degree-preserving check proves characteristic-zero
coprimality, and all factors removed are nonzero at
an admissible slope. This excludes both independent
leading configurations.

\subsection{Local finite-time collision exclusion}
\label{sec:local-finite-collision}
Let a four-unit-mass arc satisfy the finite-time hypotheses
of Section~\ref{sec:finite-complex-limits} and the physical
bounds $K\ge54$ and $0\le J<K$. If any signed length vanishes,
the only possible graph is a complementary pair of nontrue
zeros. Indeed Section~\ref{sec:degree-eight-coincidence}
leaves this pair or a nontrue triangle. The four profile
exclusions above use only the local Puiseux equations at
that triangle and the stated invariant bounds.

\subsection{Exclusion of dimension one in every degree}
\label{app:d1-exclusion-all-degrees}
Suppose four equal positive masses have a nonrigid
collision-free planar Newtonian orbit of constant
inertia and with one-dimensional squared-distance
closure. Section~\ref{sec:finite-multiple-zero-reduced-infinity}
forces a finite triangular point on the normalized signed-distance
curve. Section~\ref{sec:finite-complex-limits} supplies
the finite-time Puiseux hypotheses. The local exclusion
in Section~\ref{sec:local-finite-collision} rules out the triangle.

\section{Shape infinity and the curve obstruction}

\subsection{Leading configurations with two maximal poles}
\label{sec:four-triangle-poles}
Scale the squared distances by $z^{2n}$, where $n$ is the maximal pole order.
If the two poles are adjacent, relabel them as $12,13$.
The limiting squares on
$12,13$ are nonzero and opposite by inertia. All
other limiting squares vanish. A planar complex
configuration realizing these leading squares has
bodies $2,3,4$ sharing one circular coordinate.
Indeed their mutual squares are zero, and bodies $2$
and $3$ are distinct because their squared distances
from body $1$ differ. Choose their shared coordinate
to be the minus coordinate. Body $1$ has different
minus coordinate and shares its plus coordinate with
body $4$. The opposite nonzero squares place the plus
coordinates of $2,3$ symmetrically about that of $1$.
Centering gives leading plus and minus vectors
\[
 P=(0,p,-p,0),\qquad M=(-3w,w,w,w),\qquad pw\ne0.
\]

For complementary poles relabel them as $12,34$. In the leading scaled
configuration, the positions of $1,2$ differ in
both circular coordinates. Each of $3,4$ is null
separated from both of them, and the two possibilities
must be distinct since $34$ has nonzero leading
square. The centered leading coordinate vectors are
therefore
\[
 P=(p,-p,p,-p),\qquad M=(w,-w,-w,w),\qquad pw\ne0,
\]
up to exchanging bodies $3,4$. Both leading configurations have rank two.

\subsection{Three maximal poles must form a star}
\label{sec:three-maximal-poles}
We will use a leading Gram constraint at infinity. At a
pole point choose a local parameter and multiply every
squared distance by its power $2n$, where $n$ is the
largest signed-distance pole order at the point. The
resulting leading squares satisfy the homogeneous planar
Gram determinant and have sum zero by the equal-mass
inertia identity. Their nonzero entries are exactly the
distances of maximal pole order.

If exactly three of these entries are nonzero, their
edges must form a star. For a triangle of nonzero
entries, the Gram matrix relative to the fourth body
has zero diagonal and three nonzero off-diagonal entries,
so its determinant does not vanish. If the nonzero edges
form a path, so do the complementary zero edges. Label
the zero path $12,23,34$ and set $x=s_{13}$, $y=s_{24}$,
$z=s_{14}$ for the nonzero leading squares. The Gram
determinant relative to body $4$ is
$-xy(x+y-z)/4$, so $x+y=z$. Their sum cannot be zero
because it equals $2z$. These exhaust the alternatives
to a star. In particular exactly three maximal poles
cannot include two complementary edges.

\subsection{Excluding distance zeros at shape infinity}
\label{sec:equal-mass-infinity-zeros}

For four equal masses, every distance zero on a hypothetical
signed-distance curve occurs at finite shape, at any algebraic
degree. The exclusion below is local to a punctured analytic arc
with meromorphic signed lengths and physical time differential,
and with the fixed physical values of $I,U,L$. For a distance
curve these data are supplied by its phase normalization.
They are also available on a transverse arc of a phase surface.
We take the masses to be one. At shape infinity
let $n$ be the largest pole order and $s$ the largest
vanishing order. If $s>0$, at least two distances have
order $s$ by the potential and at least two have maximal
poles by inertia. Thus there are two, three, or four maximal
pole edges. Write $a_{ij}=\lim r_{ij}/z^s$ on the edges of
order $s$, using a local parameter $z$.

\paragraph{Two maximal poles.}
The leading scaled shapes are the adjacent and complementary
shapes reconstructed in Section~\ref{sec:four-triangle-poles}.
That leading geometry uses only the limit of the squared
distances scaled by $z^{2n}$. Both shapes have rank two, so
the frame positions are Laurent. The remaining edges may
have smaller poles.

For complementary maximal poles $12,34$, the leading plus
force from order-$s$ zeros comes only from $14,23$ and the
minus force only from $13,24$. At least one of these four
terms is nonzero at order $-n-3s$. Each body has at most
one such contribution in each circular component, and the
leading vectors have nonzero entries at all bodies.
For adjacent maximal poles $12,13$ the leading vectors are
$P=(0,p,-p,0)$ and $M=(-3w,w,w,w)$. The only possible
order-$(-n-3s)$ minus force is from $14$, in which case it
is nonzero. Otherwise the order-$s$ edges are in $234$.
Two such edges give a nonzero leading plus force at a leaf.
If all three gave zero leading force, the equations at
$2,3$ would give
$a_{24}^{-3}=a_{34}^{-3}=-2a_{23}^{-3}$.
The ratios $u=a_{23}/a_{24}$ and $v=a_{23}/a_{34}$
would satisfy $u^3=v^3=-2$ and $u+v=-1$ by the
potential. The cube of $u+v$ is $-16$ when $u=v$
and $2$ when they differ, a contradiction.
In either maximal-pole support, some force coefficient at
order $-n-3s$ is therefore nonzero.

Write $dt/dz=Tz^{-k}(1+o(1))$ with $T\ne0$. The angular
differential has at most a simple pole in both supports.
Otherwise the angular speed would have order $a<k-1$,
so its square would dominate all other terms in the
inertial acceleration of every nonzero leading circular
component. After removing the rotation, these accelerations
would have the same order $-n+2a$ and a common nonzero
multiplier on their leading components. All other
acceleration components would have higher order. The
nonzero force at $-n-3s$ requires $2a=-3s$. At adjacent
poles this is impossible in the minus equations of
bodies $2,3$, whose force coefficients at that order
are zero but whose leading minus components are nonzero.
At complementary poles it requires all four nonmaximal
edges to vanish at order $s$, to supply a leading force
in each sign at each body. Then all small circular
differences are $O(z^{2s+n})$. The centered frame
vectors are multiples of $P,M$ up to $O(z^{2s+n})$,
with $P\cdot M=0$. Hence the angular form is
$O(z^{2s-1})$. The angular speed is
$L/I+O(z^{k-1+2s})$, which cannot have the negative
order $a=-3s/2<k-1$ found above.

Thus write $d\theta/dz=\Theta/z+o(z^{-1})$. With
$\lambda_\pm=-n\pm{\rm i}\Theta$, the leading
acceleration of each circular vector at order
$2k-n-2$ is its coefficient times
$\lambda_\pm(\lambda_\pm+k-1)/T^2$. Comparison with
the nonzero force at $-n-3s$ gives $k=1-3s/2$.
A smaller $k$ would require both multipliers to
vanish, even though $\lambda_++\lambda_-=-2n$ and
the roots are then $0,1-k$. A larger $k$ could
not supply the leading force.

At complementary poles, the leading force must
match at both edges of any sign that receives one.
The two edges in each matching therefore have
equal coefficient cubes. If only one matching
vanishes at order $s$, potential cancellation
instead requires opposite coefficients. If both
matchings do, the angular form is $O(z^{2s-1})$
as above, and $k<1$ now gives $\Theta=0$.
The two acceleration multipliers agree and all
four $a_{ij}$ have the same cube. Their reciprocals
cannot sum to zero, since the three cube-root phases
would have to occur with equal multiplicity.

At adjacent poles, the minus equations at $2,3$
force the common multiplier to vanish, so $14$
cannot have maximal vanishing order. The plus
equation at $4$ requires $24,34$ either both to
have order $s$ with equal coefficient cubes or
neither to have order $s$. At least two distances
have order $s$, so both do. If $23$ has smaller
order, potential cancellation requires opposite
coefficients. If all three have order $s$, the
small minus differences and the leading plus
vector $P$ give
\[
 a_{23}^2=2(a_{24}^2+a_{34}^2).
\]
If $a_{24}=a_{34}$, the potential gives
$a_{23}=-a_{24}/2$, contrary to this identity.
Otherwise the three coefficients have the distinct
cube-root phases of one cube, by the potential and
$a_{24}^3=a_{34}^3$. Their squares sum to zero,
again contradicting the identity. This excludes
two maximal poles.

\paragraph{Angular estimates at three or four maximal poles.}
The arguments for these two supports work at any maximum
pole order $n$. The leading scaled shape has rank two,
so the frame positions are Laurent with leading order
$-n$. The leading inertia coefficient vanishes, giving
$\langle Q_z,Q_z\rangle_m=O(z^{-2n-1})$.
In each support below there is a weakly forced coordinate
with a leading order $-m$, $0\le m\le n$, and with force
divided by that coordinate of order at least $2n+m$.
It will be a body coordinate or a cluster separation
coordinate, according to the support.

The angular form cannot have pole order greater than
$n+1/2$. Otherwise its square would dominate the
squared frame derivative and produce a time pole of
that same order with nonzero limiting angular speed. Indeed if
$A=\langle \mathcal J Q,Q_z\rangle_m$, the kinetic identity would give
$(A/(dt/dz))^2\to L^2-IU$. The angular speed could tend to zero
only if $A/(dt/dz)\to L$, which would require $IU=0$.
The leading acceleration divided by the weakly forced
coordinate would be nonzero in the limit, contrary to
its force ratio. Thus $dt/dz=Tz^{-k}(1+o(1))$ with
$k\le n+1/2$ and $T\ne0$. The logarithmic derivative
of the frame coordinate in physical time is
$O(z^{k-1})$. If the angular speed had order smaller
than $k-1$, its square would dominate every other term
in the inertial acceleration ratio. This order would
be smaller than $2k-2\le2n-1$, again contradicting
the force ratio. Therefore the angular differential
has at most a simple pole, and
$d\theta/dz=\Theta/z+o(z^{-1})$.
The leading acceleration multipliers on the two
circular vectors at order $2k-n-2$ are
\[
 \frac{\lambda_\pm(\lambda_\pm+k-1)}{T^2},
 \qquad \lambda_\pm=-n\pm {\rm i}\Theta .
\]
If a force at order $-n-3s$ is nonzero, comparison
forces $k=1-3s/2$. A smaller $k$ would require both
leading multipliers to be zero even though their
exponents sum to $-2n$ and their roots are then
$0,1-k$.

\paragraph{Four maximal poles.}
The two nonmaximal edges must both vanish to the same
order $s$, with opposite leading coefficients by the
potential. If adjacent, their leading differences are
nonzero null vectors of opposite circular types. The
edge between their other endpoints has a maximal pole.
The remaining body has nonzero leading position, since
otherwise the centered leading triple would have nonzero
inertia from the sole maximal pole of that triple.
This leading shape has rank two. The remaining body's
force has order at least $2n$, so it provides the weak
coordinate above with $m=n$. Each leading circular
force is nonzero at order $-n-3s$, giving $k=1-3s/2$.
Both forces vanish on the remaining body, so its
leading position would have to vanish, a contradiction.

If the zero edges are complementary, let $W$ be the
binary center separation. Its square tends to a
nonzero constant by inertia, so its circular coordinates
have orders $m,-m$ for some $0\le m\le n$, after choosing
the signs. At least one binary relative vector is nonzero
at leading order $-n$. Otherwise the four maximal
pole squares would all agree. The leading scaled shape
has rank two, since in a collinear nonisotropic shape
a null separation is zero and the leading binary
relative vectors would both vanish. The crossing forces
on $W$ and on each binary are $O(z^{2n})$. In particular
$W^-$ gives the weak coordinate above. At least one
internal force at order $-n-3s$ is nonzero, so again
$k=1-3s/2$.

The weak crossing force also makes the leading
inertial exponents of $W^+,W^-$ belong to
$\{0,3s/2\}$. They sum to zero, so both vanish.
If $m<n$, the leading binary relative vectors
are nonzero null vectors of opposite circular types.
Otherwise their leading crossing squares would
vanish, since the center separation is lower order.
The two inertial binary exponents are then $-n+m$
and $-n-m$. Their multipliers $g(e)=e(e-3s/2)$
are both positive, whereas the opposite signed
zero coefficients require opposite multipliers.

If $m=n$, the rotation factors in the plus and minus
coordinates have orders $-n,n$. A leading minus
relative vector would have inertial exponent zero,
incompatible with its nonzero leading self force.
Thus the nonzero leading relative vectors are plus.
If both are nonzero, their multipliers agree, again
incompatible with opposite zero coefficients.
If only one is nonzero, the frame orders $b_\pm$ of
the other binary's circular coordinates are greater
than $-n$ and sum to $2s$. Consequently their
self force orders $b_\pm-3s$ are strictly below the
crossing force order $2n$. The inertial exponents
$e_\pm=b_\pm\mp n$ therefore have equal multipliers
$g(e_\pm)$, and their sum is $2s\ne3s/2$. It follows
that $e_+=e_-=s$. The two binary multipliers are now
$g(-2n)=4n^2+3ns$ and $g(s)=-s^2/2$. Opposite
coefficients require $(s/n-3)^2=17$, impossible for
the integer orders $s,n$. This excludes four maximal
poles with any distance zero.

\paragraph{Three maximal poles.}
The leading planar Gram condition gives a star by
Section~\ref{sec:three-maximal-poles}.
The internal leading triangle shares one circular
coordinate and has at least two distinct leading
positions. Otherwise all three star squares would
agree. Its outer body and triple center have nonzero
null leading separation $W$. Choose its nonzero
leading component to be minus. The centered internal
leading plus coordinates $x_1,x_2,x_3$ are nonzero
because all three star edges have maximal poles.
This leading shape has rank two. The crossing force
on $W$ is $O(z^{2n})$, so it supplies the weak coordinate
above with $m=n$.

If exactly two internal edges vanish at the largest
order $s$ and both have nonzero leading plus differences,
their small minus differences are $O(z^{2s+n})$.
Then the third distance also vanishes to order at least
$s$. If just one has nonzero leading plus difference,
its force at order $-n-3s$ forces $k=1-3s/2$.
But the third body's nonzero leading plus coordinate
receives no force at that order, contradicting
the common plus multiplier. Both leading plus
differences cannot be zero because they connect all
three bodies. Therefore all three distances vanish at
order $s$. The $x_i$ are distinct, since if two agreed
the two small minus differences to the third vertex
would make their mutual distance vanish to order
greater than $s$.

Now $W^+W^-$ tends to a nonzero constant, so in the
frame the two components have orders $n,-n$.
The internal circular orders are $-n,2s+n$.
The bound on the angular differential gives exterior
and interior doubled kinetic terms of orders at least
$2k-2$ and $2s+2k-2$, respectively. If $k>1$,
both tend to zero, contradicting $U\ne0$.
Thus $k\le1$ and the star calculation below applies
for arbitrary $n$ and $s$.

\paragraph{The leading coefficients at the star.}
\label{par:infinity-zero-star}
The following argument works when the three star
poles have order $n$, the opposite zeros have order
$s$, and $k\le1$ with at most a simple angular
differential.
For any $k\le1$, the product $W^+W^-$ has a
nonzero limit by inertia, since the three internal
squared lengths vanish. The two inertial exponents
of $W$ are therefore opposite. Its weak force
requires each exponent to be either zero or $1-k$,
so both are zero. In fact its frame force is
$O(z^{2n})$ and its frame components have orders
$n,-n$, giving force ratios of strictly positive
order. Thus the rotation multiplies the plus and
minus components by $z^{-n}$ and $z^n$ times local
units. The crossing forces on inertial $W^+,W^-$
are respectively $O(z^n)$ and $O(z^{3n})$.

Suppose first that the force of order $-n-3s$ does not
vanish on the centered internal plus vector. Then
$k=1-3s/2$ by comparing leading force and
acceleration. A smaller $k$ would make both leading
multipliers vanish, although their exponents sum
to $-2n$ and their roots are $0,1-k\ge0$.
With $t-t_0$ of order $z^{3s/2}$,
integrating the exterior force gives
a constant and a term linear in $t-t_0$ in each
component, with remainders $O(z^{3s+n})$ and
$O(z^{3s+3n})$ respectively. Constancy of inertia
removes the linear term in their product because
it would have order $3s/2<2s$. The product then has
no term of order $2s$, so the internal inertia
requires $\sum a_{ij}^2=0$.
The potential gives $\sum 1/a_{ij}=0$, so the
second elementary symmetric function of the
three $a_{ij}$ is zero. Their squares sum to zero,
so their first elementary symmetric function is
zero too. Thus the three coefficients have the
same cube. The resulting leading force matrix is
scalar on the centered triangle. The inertial
internal plus and minus vectors have respective
orders $-2n$ and $2s+2n$: the leading plus differences
are nonzero, and their products with the minus
differences have order $2s$. The external force
orders in these two equations are at least $n$ and
$3n$, whereas the internal orders are $-2n-3s$ and
$2n-s$. The two leading acceleration multipliers
would therefore coincide. Yet for exponents
$-2n,2s+2n$ the multipliers $e(e-3s/2)$ differ by
$s(s+2n)\ne0$.

Consequently the force of order $-n-3s$ vanishes and
the weighted Laplacian on the centered subspace
has determinant zero. With $u,v,w$ the leading
reciprocals, its determinant is
$3(u^3v^3+u^3w^3+v^3w^3)$. Since $u+v+w=0$,
the force cancellation requires
$\sigma_2^3=-3\sigma_3^2$, where $\sigma_2,\sigma_3$
are the second and third elementary symmetric
functions. This is impossible if $u,v,w$ are real
after common scaling: after an overall sign and
a permutation, $u,v>0$ and $w=-(u+v)$, so the sum
of the products of their cubes is strictly negative.
Since the leading force vanishes, we also have
$k>1-3s/2$: at or below that order both leading
acceleration multipliers would have to vanish,
contrary to $\lambda_++\lambda_-=-2n$.

\paragraph{Angular momentum excludes the star.}
\label{par:infinity-zero-angular}
Continue with three star poles of order $n$, three
opposite zeros of order $s$, and the time and angular
orders just established. In the inertial frame the
internal circular coordinates have leading orders
$-2n$ and $2s+2n$. Write their inertia as
$I_{\rm tri}=Bz^{2s}+o(z^{2s})$. Here $B\ne0$.
Otherwise $\sum a_{ij}^2=0$ and $\sum 1/a_{ij}=0$
would make the three leading coefficients the
cube-root phases of one common cube. The leading
acceleration matrix would be a nonzero scalar on
the centered triangle, contrary to force cancellation.

If $k=1$, the exterior inertial coordinates have
finite nonzero limits with decaying velocities in
logarithmic time. The internal kinetic term tends
to zero as well, since its circular velocity
orders add to $2s$. This would give $U=0$.
Thus $k<1$. Put $\lambda=1-k>0$ and
$\tau=t-t_0=T_0 z^\lambda(1+o(1))$, with $T_0\ne0$.
The exterior force in the inertial frame is
$O(z^n)$, so its separation $W$ and velocity satisfy
\[
 W=W_0+V\tau+O(z^{2\lambda+n}),\qquad
 \dot W=V+O(z^{\lambda+n}).
\]
With exterior reduced mass $\mu=3/4$, one has
$\mu W_0^2=I\ne0$. The lower-order comparison
$\lambda<3s/2$ from the force cancellation
implies $W_0\cdot V=0$ by the linear term of
$I=\mu W^2+I_{\rm tri}$.

If $\lambda<s$, the quadratic term of $I$ also gives
$V^2=0$, so $V=0$. The internal kinetic term is
$O(z^{2s-2\lambda})$ and the exterior kinetic term
tends to zero, again giving $U=0$. If $\lambda>s$,
the nonzero $Bz^{2s}$ cannot cancel any exterior
term. Therefore $\lambda=s$.

Use inertial circular coordinates $X^+,X^-$ centered
in the triangle. Its internal angular momentum is
\[
 \frac{{\rm i}}{2}\sum_{j=1}^3
       (X_j^+\dot X_j^--X_j^-\dot X_j^+)
 ={\rm i}\frac{s+2n}{sT_0}Bz^s+o(z^s).
\]
Indeed the two terms differentiate the same leading
inertia product with the exponents $2s+2n$ and $-2n$,
respectively. The exterior angular momentum is
$\mu W_0\wedge V+O(z^{s+n})$, since the contribution
of $V\tau\wedge V$ vanishes. Constancy of the total
angular momentum contradicts the nonzero internal
coefficient at order $s$. This excludes the last
maximal-pole support and proves the all-degree claim.

\subsection{Finite triangular zeros at arbitrary degree}
\label{sec:finite-multiple-zero-reduced-infinity}

For four equal masses, the signed-distance curve of a
hypothetical dimension-one nonrigid orbit must contain
a finite point with three vanishing distances. All
distance zeros are finite by
Section~\ref{sec:equal-mass-infinity-zeros}. We show that
the alternative of only complementary double zeros
would force a square that the planar Gram identity
excludes. Take the masses to be one.

\paragraph{The three complementary distance sums.}
By assumption every finite zero is paired
with just its complementary distance. These are
the only possible finite zeros if fewer than three
distances vanish together, by
Section~\ref{sec:finite-complex-limits}. Let $r_j,b_j$
be the distances in complementary group $j$.
Its partial potential $C_j=1/r_j+1/b_j$ is constant,
as it has no poles at finite points or at infinity.
It is positive on the physical arc. Two distances in
the same group cannot have a common pole, since $C_j$
could not then be positive.

\paragraph{The polar supports at infinity.}
At each infinity point there are at least two
maximal poles by inertia and at most three poles
in total, one per group. Write $n$ for the maximal pole
order. If three poles have this order, they form a
star by the leading Gram condition. Otherwise there
are two maximal poles, which must be adjacent since
complementary edges cannot both diverge. Label them
$12,13$. Their rank-two leading frame gives the
circular vectors $P=(0,p,-p,0)$ and $M=(-3w,w,w,w)$
at order $-n$, as in the adjacent two-pole calculation.
In body $2$ the leading minus force ratio tends to
zero, since its only potentially finite neighbors
have the same leading minus coefficient. The time
pole order $k$ is at least one by bounded inverse-cube
continuation. The angular velocity has no pole:
its square would dominate the acceleration ratio,
as all logarithmic time derivatives of the frame
coordinate are bounded. If $k>1$, this same weak
equation forces zero limiting angular speed.
At order $-n$ the minus acceleration coefficients
are a common scalar times $M$, by the leading
exponents for $k=1$ and the zero limiting speed
for $k>1$. The equation at body $2$ makes this
scalar zero. The edge $14$ therefore cannot be
finite, since it would exert a nonzero leading
minus force at body $1$. Hence at every infinity
point the polar edges form a star, with orders
$n,n,m$ for some $1\le m\le n$.
There is at least one such place, since some distance is
nonconstant on the projective curve. At any such place the
star has one edge from each complementary group. Thus each
group contains a nonconstant distance and its companion is
nonconstant by the constant partial potential identity.

\paragraph{Logarithmic time at every star.}
At a star of poles of orders $n,n,m$, label the center
$4$ and write $W$ for its separation from the triple
center. In the leading Laurent frame the internal
triangle shares one circular coordinate, and $W$ has
a nonzero null leading term at order $-n$ by inertia.
Take it to be minus. Denote the triple-centered
leading plus vector by $x$. It is nonzero. Each
bounded triangle length tends to the positive number
$1/C_j$ of its complementary group, because the
companion diverges. The internal force matrix at the
limit is a real symmetric negative definite map on
the real centered label plane. Its complexification
has zero kernel there, so its force on $x$ is nonzero.

The force divided by the leading minus component of
$W$ tends to zero, since only polar edges act on it.
All time poles at infinity have order $k\ge1$ by
Section~\ref{sec:time-quadratic-differential}. The same
weak minus equation makes the angular speed bounded
and forces it to tend to zero if $k>1$. In the latter
case all accelerations in the rotating frame would
be $o(z^{-n})$, including the terms from rotation.
This contradicts the nonzero leading internal plus
force, so $k=1$. The leading inertial exponent of
$W^-$ is zero by its weak force. Thus the rotation
factors have powers $-n,n$ in the plus and minus
coordinates, respectively. Choose the local
parameter $z$ so that $dt/dz=T/z$ exactly, with
$T\ne0$, by absorbing the regular part of the time
integral into a nonzero local factor of $z$.

The triple's leading plus coordinates are distinct.
Edges with nonzero leading plus difference have
frame minus differences $O(z^n)$ by boundedness of
their lengths, and those edges connect the triple.
If two plus coefficients agreed, their distance
would then tend to zero. Consequently the inertial
triple coordinates in its center have the forms
$q_i^+=z^{-2n}X_i(z)$, $q_i^-=z^{2n}Y_i(z)$ with
holomorphic $X_i,Y_i$. The three limiting pair
squares are those of the centered vectors
$X(0),Y(0)$. Here $X(0)=x$ up to a nonzero common
factor. The exterior acceleration of $W^-$ is
$O(z^{3m})$, so $W^-=w_0+O(z^{3m})$, with $w_0\ne0$.
In logarithmic time the homogeneous solutions of the
second-derivative equation are a constant and $\log z$.
The leading inertial exponent zero already gives a bounded
Laurent branch for $W^-$, so there is no logarithmic term.
The exterior product $W^+W^-$ stays bounded by
inertia, so $W^+$ is bounded as well.

\paragraph{All partial potentials agree.}
Let $S_m$ be the sum of the leading signed reciprocals
of the star distances of pole order $m$.
In the inertial frame the exterior plus equation is
\[
 \mu\ddot W^+ =
 \sum_i\frac{q_i^+-W^+}{r_{i4}^3}
 =\sum_i\frac{1}{r_{i4}(q_i^--W^-)},
 \qquad \mu=\tfrac34 .
\]
Its coefficient of $z^m$ is $-S_m/w_0$. Thus the
coefficient of the exterior inertia $\mu W^+W^-$ at
order $m$ is $-T^2S_m/m^2$, and the triangle inertia
has the opposite coefficient.

If $m<n$, then $S_m=1/a$ for the unique smaller pole,
with leading coefficient $a\ne0$. Its bounded
complement in a group with partial potential $C_j$
has length $1/C_j+z^m/(a C_j^2)+o(z^m)$, while the
other two bounded lengths have higher-order corrections.
The triangle inertia is one third of the sum of those
three squares. Its coefficient is $2S_m/(3C_j^3)$.
Equating the two expressions gives
$T^2=2m^2/(3C_j^3)>0$. But the leading plus equation
makes $X(0)$ an eigenvector of the negative definite
internal force matrix with eigenvalue $4n^2/T^2>0$.
The exterior inertial plus force is $O(z^m)$ and
does not contribute at order $-2n$. This is impossible,
so all three poles have order $n$.

Now the exterior inertial minus force is $O(z^{3n})$,
above the leading internal order $2n$. Both leading
triangle equations therefore have the multiplier
$4n^2/T^2$ on $X(0)$ and $Y(0)$. They form a complex
central configuration with positive limiting signed
lengths. If the two centered vectors are independent,
the force matrix is scalar on the centered plane.
Its three off-diagonal inverse cubes are then equal,
so the three lengths are equal.

If the two vectors are dependent, the limiting
triangle is collinear. Since all its squared distances
are positive, one can take the coordinates on the
line to be real. In fact $Y(0)=cX(0)$ with $c\ne0$,
and the centered coordinates $\sqrt c X_i(0)$ have
real pair differences. Let the two successive gaps
in their real order be $a,b>0$, with common central
force multiplier $\lambda<0$. The difference of the
two adjacent acceleration differences is both
$\lambda(a-b)$ and $3(b^{-2}-a^{-2})$. These have
opposite signs unless $a=b$. Then the middle body
has centered coordinate zero. This is impossible
because each maximal star pole requires a nonzero
centered leading plus coordinate in the triple.
Thus the lengths are equal, and the three partial
potentials all equal $C=U/3$.

\paragraph{Cancellation of the principal parts.}
At every infinity point the limiting bounded length
is $r_0=1/C$, and each difference from $r_0$ is
$O(z^n)$. The internal force multiplier is
$4n^2/T^2=-3/r_0^3$. Use the exterior inertia
calculation with $m=n$. Its opposite, the triangle
inertia coefficient, is $T^2S_n/n^2$. The triangle
potential coefficient is $-3/(2r_0^3)$ times that
inertia coefficient, by expansion at the common
length. It is therefore $2S_n$. The exterior
potential contributes $S_n$, so constancy of the
total potential gives $S_n=0$.

Leading inertia and $S_n=0$ give the three
distinct cube-root phases of the leading signed
lengths $a_i$, as at the simple star. Their sum
is zero. In the adapted parameter, the relative
internal plus force matrix on the centered triple
is $(-3/r_0^3)\mathrm{Id}+O(z^n)$,
with additional crossing forces of order $z^n$.
For $1\le j<n$, its coefficient for a term
$z^{-2n+j}$ in $q_i^+$ must vanish, since
$(-2n+j)^2\ne (2n)^2$ and $dt/dz=T/z$ exactly.
Also $q_i^-=O(z^{2n})$ and $W^-=w_0+O(z^{3n})$.
Hence $r_{i4}^2=a_i^2z^{-2n}(1+O(z^n))$, so
$r_{i4}=a_i z^{-n}+O(1)$. The sum of all the
principal parts vanishes. This proves that
$C\sum_j(r_j+b_j)$ is constant.

\paragraph{The conic of group sums.}

Set $z_j=C(r_j+b_j)$, so $C^2r_jb_j=z_j$.
The potential and inertia identities give
\[
 z_1+z_2+z_3=S,\qquad z_1^2+z_2^2+z_3^2=Q
\]
for real constants $S,Q$. Positivity and
$1/r_j+1/b_j=C$ imply $z_j\ge4$ on the real
physical arc, and $S>12$ since the sums have
poles. Also $Q>S^2/3$: equality on the real
arc would force all three sums constant.
Hence the equations define a smooth conic, in which
the nonconstant group sums are Zariski dense.
At its points at infinity
all three coordinates have poles, since a
nonzero isotropic vector of zero coordinate sum
cannot have a zero entry. In particular each
$z_j$ has degree two on the conic.

\paragraph{The square forced by the planar Gram identity.}
Define $\delta_j=C(r_j-b_j)$. Its square is
$z_j(z_j-4)$. Let $e_j=r_j^2-b_j^2$ be the
difference of squares in the same group, so
$e_j=z_j\delta_j/C^2$. In the determinant of
the planar Gram matrix, use the three group
sums of squares and the three differences $e_j$
as variables. A double transposition of the
four bodies changes the signs of exactly two
differences and leaves the sums of squares
unchanged. Thus every monomial in the
determinant is even in all the differences
or odd in all three. The determinant is cubic,
and the coefficient of $e_1e_2e_3$ is $1/8$,
with group representatives $12,13,14$.
The other terms are rational functions of the
$z_j$, since the sums of squares and $e_j^2$
are in their field. Vanishing of the
determinant makes $\delta_1\delta_2\delta_3$
a rational function on the conic. Consequently
$\prod_j z_j(z_j-4)$ is a square in its
function field.

Choose a physical point with all three $z_j>4$.
Equality $z_j=4$ means $r_j=b_j$ and cannot
persist, as two equal distances with constant
partial potential would be fixed. At that point
put $u_j=z_j-4>0$. Then $\sum u_j=S-12$ and
$\sum u_j^2<(\sum u_j)^2$, so
\[
 Q<(S-8)^2+32.
\]
No point on the conic can have two coordinates
in $\{0,4\}$: its squared sum would then be
$S^2$, $16+(S-4)^2$, or $32+(S-8)^2$.
The last is smallest for $S>12$. Thus the
finite zeros of $z_j(z_j-4)$ are disjoint from
the zeros of the other two factors.

For either level $z_j=c$, the other coordinates
have sum $S-c$ and squared sum $Q-c^2$.
The two points at that level are distinct unless
$2(Q-c^2)=(S-c)^2$. This equality cannot hold
at both $c=0$ and $c=4$, since their discriminants
differ by $8S-48\ne0$. Thus $z_j(z_j-4)$ has a
simple zero where the other two factors are
nonzero. The product has odd order there, so it
cannot be a square on the conic. This contradicts
the Gram identity and proves that a finite triangle
is necessary in any degree. In fact the number of
triangular points on the normalization is even.
In each complementary group a triangle gives one
zero and a double-zero point gives two. The total
zero degree of the group is even because its poles
are nonreal and paired by conjugation.


\begin{thebibliography}{99}
\bibitem{saari-1970}
D. G. Saari,
\emph{On bounded solutions of the $n$-body problem},
in G. E. O. Giacaglia (ed.),
\emph{Periodic Orbits, Stability and Resonances},
D. Reidel, Dordrecht (1970), pp.~76--81.
\href{https://doi.org/10.1007/978-94-010-3323-7_7}{Published chapter}.

\bibitem{mccord}
C. McCord, \emph{Saari's conjecture for the planar three-body problem
with equal masses}, Celestial Mechanics and Dynamical Astronomy
89 (2004), 99--118.
\href{https://doi.org/10.1023/B:CELE.0000034500.64355.f9}{Published article}.

\bibitem{moeckel-planar}
R. Moeckel, \emph{A computer-assisted proof of Saari's conjecture for the
planar three-body problem}, Transactions of the American Mathematical
Society 357 (2005), 3105--3117.
\href{https://doi.org/10.1090/S0002-9947-04-03527-5}{Published article}.

\bibitem{moeckel}
R. Moeckel, \emph{A proof of Saari's conjecture for the three body
problem in $\mathbb R^d$}, Discrete and Continuous Dynamical Systems S
1 (2008), 631--646.
\href{https://doi.org/10.3934/dcdss.2008.1.631}{Published article}.

\bibitem{albouy-chenciner}
A. Albouy and A. Chenciner, \emph{Le probl\`eme des $n$ corps et les
distances mutuelles}, Inventiones Mathematicae 131 (1998), 151--184.
\href{https://doi.org/10.1007/s002220050200}{Published article}.

\bibitem{albouy-symmetry}
A. Albouy, \emph{Symétrie des configurations centrales de quatre corps},
C. R. Acad. Sci. Paris Sér. I Math. 320 (1995), 217--220.
\href{https://perso.imcce.fr/alain-albouy/Albouy_CRGallica.pdf}{Author copy}.

\bibitem{albouy}
A. Albouy, \emph{The symmetric central configurations of four equal
masses}, Contemporary Mathematics 198 (1996), 131--135.
\href{https://perso.imcce.fr/alain-albouy/Albouy_Zygeng_ams4.pdf}{Author copy}.

\bibitem{moulton}
F. R. Moulton, \emph{The straight line solutions of the problem of $n$
bodies}, Annals of Mathematics (2) 12 (1910), 1--17.
\href{https://doi.org/10.2307/2007159}{Published article}.

\bibitem{huangfu-shen}
X. Huangfu and H. Shen, \emph{Planar central configurations of four equal
masses: Classification and Morse indices}, arXiv:2611.06465 (2026).
\href{https://arxiv.org/abs/2611.06465v1}{Preprint}.

\bibitem{stacks-normalization}
The Stacks Project Authors, \emph{The Stacks Project}, Section 10.162,
``Nagata rings,'' Tag~032E.
\href{https://stacks.math.columbia.edu/tag/032E}{Reference}.
\end{thebibliography}
\end{document}


\maketitle

\begin{abstract}
We prove Saari's conjecture for the planar Newtonian four-body
problem with four equal positive masses. A collision-free
solution of constant moment of inertia about the center of
mass is a relative equilibrium. The algebraic closure of
the squared-distance trajectory reduces the problem to three
possible dimensions for a changing shape. In dimension three
we use the topology of real potential levels and exact
projective velocity exclusions. In dimension one a finite
complex triangular collision is forced, and the associated
local profiles are excluded by exact identities and resultants.
In dimension two the planar Gram determinant forces a
tangential distance-zero divisor on a finite projective phase
model. Newtonian force and potential comparisons exclude
each possible limiting collision graph.
\end{abstract}

Saari posed the constant-inertia conjecture in his study of
bounded Newtonian solutions~\cite{saari-1970}.
McCord proved the planar equal-mass three-body case~\cite{mccord}.
For antecedents of the computational approach, see Moeckel's
planar three-body proof~\cite{moeckel-planar} and Albouy and
Chenciner's mutual-distance reduction~\cite{albouy-chenciner}.
The full statement and its dependency chain are in
Theorem~\ref{thm:equal-planar-four}. The dimension-three
argument is in Section~\ref{sec:d3-exclusion}. The
dimension-one argument is in
Section~\ref{sec:d1-exclusion-all-degrees}. The dimension-two
argument begins with the forced divisor in
Section~\ref{sec:d2-forced-tangency} and concludes with the
attached triangle in Section~\ref{sec:d2-critical-attached}.
The finite-order calculations supply exact certificates and
controls used in the argument. The other sections record
related results, including some for arbitrary positive masses.

\paragraph{AI use declaration.}
OpenAI Codex contributed to the mathematical arguments,
certificates, and drafting in this supplement. These contributions
include the projective inertia and rectangle computations in
Sections~\ref{sec:generic-shape-exclusion} and
\ref{sec:rectangle-complex}. They also include the all-degree
curve reductions and exact local resultants in
Section~\ref{sec:d1-exclusion-all-degrees}, and the boundary
argument in Section~\ref{sec:d2-exclusion}.
The audit code and reconstruction scripts also include contributions
from Codex.

\section{The derivative test}

Work in the center of mass frame, set the gravitational constant to one,
and consider a time interval free of collisions. For positions \(q_i\),
velocities \(v_i\), masses \(m_i>0\), and separations \(r_{ij}=|q_i-q_j|\), set
\[
 I=\sum_i m_i |q_i|^2,\qquad
 U=\sum_{i<j}\frac{m_i m_j}{r_{ij}},\qquad
 H=\frac12\sum_i m_i |v_i|^2-U.
\]
Newton's equations give \(I''=4H+2U\). Since the total energy is
conserved, \(I'''=2U'\) and \(I^{(4)}=2U''\).
Moeckel used constraints of this type in a proof for three bodies
with arbitrary positive masses~\cite{moeckel}.

To compute \(U''\), write \(s=q_i-q_j\), \(u=v_i-v_j\),
\(\alpha=\ddot q_i-\ddot q_j\), and \(r=|s|\) for a single pair. Product
and chain rules give
\[
 \frac{d^2}{dt^2}\frac{1}{r} =
 \frac{3(s\cdot u)^2}{r^5} -
 \frac{|u|^2+s\cdot\alpha}{r^3},
 \qquad
 \ddot q_i=\sum_{j\ne i}m_j\frac{q_j-q_i}{r_{ij}^3}.
\]
These formulas determine the first four derivatives from a single state.
A nonzero derivative rules out constant inertia on an interval containing
that state. Vanishing at a single instant generally gives necessary
conditions only.

\newpage
\section{An exact check at the square}
\label{sec:square}

Take unit masses at \(q_1=(1,0),q_2=(-1,0),q_3=(0,1),q_4=(0,-1)\).
All have acceleration \(\ddot q_i=-\lambda q_i\), with
\(\lambda=(1+2\sqrt 2)/4\). Every centered velocity assignment has the form
\[
 v_i=Aq_i+\epsilon_i w,\qquad
 A=\begin{pmatrix}a&b\\ c&d\end{pmatrix},\qquad w=(p,q),\qquad
 (\epsilon_1,\epsilon_2,\epsilon_3,\epsilon_4)=(1,1,-1,-1).
\]
Indeed, the columns of \(A\) are half the differences within the opposite
pairs. The two pair means are \(w\) and \(-w\).

Direct substitution gives \(I'=4(a+d)\). Set \(d=-a\). Summing the six
pair contributions yields \(I'''=0\) and
\[
 I^{(4)}+\lambda I''=
 6a^2+3\sqrt{2}\,(b+c)^2+(2+8\sqrt{2})(p^2+q^2).
\]
For a solution with constant \(I\), the left side vanishes. Positivity of
each coefficient forces \(a=d=p=q=0\) and \(c=-b\). The velocities are
therefore those of a rigid rotation. Substituting into \(I''\) gives
\(I''=8(b^2-\lambda)\), so the angular speed is \(\sqrt{\lambda}\).
The uniformly rotating square solves Newton's equations for these initial
data, and uniqueness determines the motion. Scaling, translating, and
rotating the configuration gives the same conclusion for a square of any
size with four identical positive masses.

\paragraph{A false lead caught by the test.}
Take \(w=0\) and \(A=\sqrt{\lambda}\,\mathrm{diag}(1,-1)\). One diameter
grows while the other shrinks. At the initial instant \(I'=I''=I'''=0\),
but \(I^{(4)}=6\lambda>0\). This example tests whether a proposed search
can distinguish a changing shape that temporarily satisfies the lower
order conditions from an orbit of constant inertia.

\section{Rigidity on an open neighborhood of the square}
\label{sec:square-neighborhood}

For four equal masses there is an open neighborhood of the square in
shape space where the first six inertia derivatives force a relative
equilibrium. This local statement allows arbitrary shapes and velocities
in its domain. Use unit masses and normalize the initial inertia to four.
Write \(q_*\) for the centered square in Section~\ref{sec:square}, with
\(\omega_*^2=\lambda=(1+2\sqrt 2)/4\).

In centered coordinates let \(E=\{q_*,Jq_*\}^{\perp}\), with \(J\)
the common planar rotation through a right angle. Locally write
\[
 q=r R_\theta s(x),\qquad
 r=\sqrt{I/4},\qquad s(x)=\sqrt{1-\|x\|^2/4}\,q_*+x,\quad x\in E.
\]
Here the rotation is chosen so that the normalized configuration lies
in the slice perpendicular to \(Jq_*\). In the rotation quotient,
\((x,\dot x,r,\dot r,L)\) are smooth coordinates near either circular
square, with \(L\) the signed angular momentum. The scale-invariant
potential \(\mathcal U=rU(q)=U(s(x))\) has vanishing linear term and
quadratic term \(x^{\mathsf T}H x/2\). An orthonormal basis of \(E\) is
given by the stretch and shear directions of Section~\ref{sec:square}
and the two directions of the opposite pair means, each divided by
two. In this basis
\[
 H=\operatorname{diag}\left(\tfrac34,\tfrac{3\sqrt2}{2},
                  \tfrac14+\sqrt2,\tfrac14+\sqrt2\right),\qquad
 J_E=\operatorname{diag}\left(J_2,J_2\right),\quad
 J_2=\begin{pmatrix}0&-1\\1&0\end{pmatrix}.
\]
The Hessian follows either from the pair potential Hessian on the
sphere or from the fourth derivative identity at the square.

Choose the positive rotation by time reversal if needed. The reduced
shape linearization in time \(\tau=\sqrt{\lambda}\,t\) is
\[
 \frac{dz}{d\tau}=A z,\qquad
 z=(x,dx/d\tau),\qquad
 A=\begin{pmatrix}0&1_4\\H/\lambda&-2J_E\end{pmatrix}.
\]
In the rotating frame the linearized force operator is
\(D^2 U(q_*)+\lambda 1\). It preserves \(E\), since \(q_*\) and
\(Jq_*\) are Hessian eigenvectors by homogeneity and rotation
equivariance. The Coriolis operator preserves \(E\) as well, so the
shape linearization decouples from scale and rotation.

Let \(B_0=\operatorname{diag}(H,0_4)\) and
\(B_{j+1}=A^{\mathsf T}B_j+B_j A\). On the linearized flow the \(j\)th
derivative of the quadratic potential is \(z^{\mathsf T}B_j z/2\).
In the chosen basis, \(B_4+4B_2-1_8/8\) splits into four two-dimensional
blocks, on index pairs \((1,6),(2,5),(3,8),(4,7)\). Their leading entries
are strictly above \(3,83,40,40\), and their determinants are strictly
above \(13,1,388,388\), respectively. The comparisons are in
\(\mathbb Q(\sqrt2)\) and the script \path{square_neighborhood.py}
reconstructs the matrices and verifies the bounds. In particular
\(B_4+4B_2\) is positive definite.

To apply this calculation to the nonlinear derivatives, observe that
the rotation quotient has an equilibrium at the circular square.
For a function with vanishing linear term at an equilibrium, the
quadratic part of each successive derivative along the flow is the
derivative of the quadratic part along the linearized flow. This
follows by Taylor expansion and induction. Thus the quadratic part
of \(d^4\mathcal U/d\tau^4+4\,d^2\mathcal U/d\tau^2\) is
\(z^{\mathsf T}(B_4+4B_2)z/2\). It is independent of the radial and
angular momentum perturbations by the decoupling.

At a normalized state satisfying \(I'=I''=0\), one has \(r=1\),
\(\dot r=0\), and \(\|v\|^2=U\). Removing its common rotation gives
\(\|v\|^2=L^2/4+O(\|\dot x\|^2)\). Since \(U(s(x))-U(q_*)\)
is quadratic to leading order, \(L-4\omega_*=O(\|z\|^2)\) near the
positively rotating square. The full remainder in the derivative
combination is therefore \(O(\|z\|^3)\) on the two constraints. The
combination is strictly positive near that equilibrium whenever
\(z\ne0\). But all derivatives through order six of \(I\) force
\(d^2\mathcal U/d\tau^2=d^4\mathcal U/d\tau^4=0\) by
\(I^{(j+2)}=2U^{(j)}\) for \(j\ge1\) and the product rule. Hence the
only nearby states are circular squares. Time reversal gives the same
conclusion near the negative rotation.

Finally, if shapes tended to the square with admissible velocities
outside the two phase neighborhoods, their speeds would be bounded by
\(I''=0\). A subsequential limit of the velocities would pass the first
four derivative conditions at the square. Section~\ref{sec:square}
forces one of the two circular velocities, a contradiction. This
establishes the neighborhood in shape space alone.

\paragraph{A sublevel set of the normalized potential.}
For unit masses the square uniquely minimizes \(\mu=\sqrt I U\), up to
similarity and relabeling, with value \(2+4\sqrt2\). To see this,
normalize \(I=4\). The potential diverges at collisions, so it attains
a minimum at a central configuration. The classification used in
Section~\ref{sec:equal-central} gives three noncollinear types and the
collinear case~\cite{albouy-symmetry,albouy,moulton}. At the centered equilateral triangle
\(\mu=3+3\sqrt3>8\). For collinear positions with diameter \(D\), the
three consecutive gaps contribute at least \(9/D\) to \(U\) and
the other three pairs at least \(3/D\). Hence \(\mu\ge 12/\sqrt2>8\).
For the concave isosceles configuration the parameters of
Section~\ref{sec:equal-central} satisfy \(2.11<t<2.12\) and
\(1.71<z<1.72\). There \(\sqrt I>7/4\) and the six separations are
\(1,z,\tfrac12\sqrt{z^2+(t-1)^2}\) twice, and
\(\tfrac12\sqrt{z^2+(t+1)^2}\) twice. They give
\(U>1+4/7+40/21+10/9\) and \(\mu>8\). In particular all three
other types have larger \(\mu\) than the square.

Compactness of the normalized potential sublevel sets now gives some
\(\delta>0\) for which every shape with
\(\mu<2+4\sqrt2+\delta\) lies in the proved square neighborhood.
Through order six the derivative test thus settles an entire interval
of normalized potential values at its lower end.

\newpage
\section{Exclusion at a rectangle with sides 6 and 8}

\paragraph{Result.}
For four unit masses at
\[
 q_1=(3,4),\quad q_2=(-3,4),\quad q_3=(-3,-4),\quad q_4=(3,-4),
\]
there is no centered real planar velocity for which
\(I'=I''=\cdots=I^{(8)}=0\). Consequently, no solution with constant
inertia on an interval can pass through this geometry. Similarity gives
the same exclusion for equal positive masses at any rectangle with this
aspect ratio. The proof below uses exact polynomial calculations.

\paragraph{All centered velocities.}
For a corner \((x,y)\), put \(\sigma=xy/12\) and write
\[
 v(x,y)=(ax+by+p\sigma,\;cx+dy+q\sigma).
\]
The three scalar patterns \(x,y,\sigma\) are independent and span the
centered functions on the four vertices. Thus these six parameters
describe every centered velocity, including velocities that break the
rectangle's symmetry immediately. Direct differentiation gives
\[
 I'=8(9a+16d),\qquad I'''=-\frac{608a+567d}{750}.
\]
Setting both to zero forces \(a=d=0\). For the remaining four parameters,
define \(N_2=30I''\) and \(N_4=129600000I^{(4)}\). Then
\begin{align*}
 N_2={}&3840b^2+2160c^2+240p^2+240q^2-47,\\
 N_4={}&-62145792b^2+71663616bc-69230592c^2\\
       &+15150000p^2-1500000q^2+1761605,\\
 I^{(5)}={}&\frac{pq(27b+64c)}{48}.
\end{align*}
The first four derivatives agree between the direct pair calculation
and the Taylor recurrence described in Section~\ref{sec:verification}.

\paragraph{A bound on the velocity ratio.}
First, \(b\ne0\) whenever \(N_2=N_4=0\), since at \(b=0\)
\[
 N_4+\frac{160256}{5}N_2
 =\frac{1275993}{5}+22842288p^2+6192288q^2>0.
\]
Set \(t=c/b\) and define
\begin{align*}
 G(t)&=11483937t^2+70170624t+80077312,\\
 D_p(t)&=1027902960t^2-358318080t+1522728960,\\
 D_q(t)&=278652960t^2-358318080t+190728960.
\end{align*}
Eliminating \(b^2\) between \(N_2=N_4=0\) gives
\[
 G(t)+D_p(t)p^2+D_q(t)q^2=0.
\]
Both \(D_p\) and \(D_q\) have positive leading coefficient and negative
discriminant. Therefore \(G(t)\le0\). Its two roots lie inside
\[
 (L,R)=\left(-\frac{23}{5},-\frac{759}{500}\right),
\]
as follows from \(G(L)>0\), \(G(-3)<0\), and \(G(R)>0\).
Also \(G(-27/64)=215113621753/4096>0\). The factor
\(27b+64c\) in \(I^{(5)}\) cannot vanish for a feasible velocity.
Hence only the branches \(p=0\) and \(q=0\) remain.

\paragraph{The branch \(p=0\).}
Let \(K(t)=580527t^2-746496t+397352\). Solving the two even
constraints gives
\[
 b^2=\frac{489285}{32K(t)},\qquad
 q^2=-\frac{G(t)}{480K(t)},\qquad
 I^{(6)}=-\frac{A(t)}{829440000000K(t)^2}.
\]
The polynomial \(K\) is strictly positive. The quartic \(A\) is recorded
in Appendix~\ref{sec:polynomials}. Its exact Sturm sign variations at
\(L\) and \(R\) are both 3. Thus it has no root in the feasible interval,
and no velocity on this branch survives the sixth derivative.

\paragraph{The branch \(q=0\).}
Put \(M(t)=4282929t^2-1492992t+6344704\). Here
\[
 b^2=\frac{98510}{M(t)},\qquad p^2=-\frac{G(t)}{240M(t)},
\]
and the next even derivatives reduce to
\[
 I^{(6)}=\frac{B(t)}{116640000000M(t)^2},\qquad
 I^{(8)}=-\frac{C(t)}{20155392000000000M(t)^3}.
\]
Again \(M\) is strictly positive. All odd inertia derivatives on this
branch vanish: reflection across the horizontal axis reverses the
initial velocity, and Newtonian uniqueness makes \(I(t)\) an even
function of time about the initial state. The quartic \(B\) has two
feasible roots, isolated by the rational intervals
\[
 \left(-\frac{659}{349},-\frac{980}{519}\right),\qquad
 \left(-\frac{691}{441},-\frac{937}{598}\right).
\]
These roots give real velocities passing every derivative through
order seven. However, \(B\) and the sextic \(C\) are coprime.
A short certificate reduces them modulo 101:
\begin{align*}
 \overline B&=-23t^4+3t^3+40t^2-5t-26,\\
 \overline C&=18t^6-29t^5-3t^4-7t^3-41t^2+29.
\end{align*}
Their degrees are preserved, and in \(\mathbb F_{101}[t]\),
\[
 S\overline B+T\overline C=1,
\]
where
\begin{align*}
 S&=-25t^5-47t^4+39t^3+25t^2-45t+20,\\
 T&=41t^3+27t^2-16t+11.
\end{align*}
It follows that \(B\) and \(C\) have no common root over
\(\mathbb C\), so this branch fails by order eight. Both branches
are excluded, proving the stated result.

\paragraph{An explicit lower order false lead.}
Set \(q=0\), \(c=-3b\), and take the positive square roots in
\[
 b^2=\frac{98510}{49370041},\qquad
 p^2=\frac{27079127}{11848809840}.
\]
Then the first five inertia derivatives vanish, but
\[
 I^{(6)}=\frac{61380737164782664711487}{284298446614573671840000000}>0.
\]
The first horizontal distance has derivative \(r_{12}'=2p>0\), so the
shape is changing. This provides a control beyond the square's
stretching example.

\newpage
\section{A continuous family of rectangles}\label{sec:family}

\paragraph{Interval result.}
Let four identical positive masses form a rectangle at an instant, and
let \(\rho\) be its short side divided by its long side. If
\[
 \frac{7399}{10200}\le\rho\le\frac{7599}{9800},
 \qquad\text{approximately }0.7254\le\rho\le0.7754,
\]
no centered real planar velocity makes all eight inertia derivatives
vanish. Thus a solution with constant inertia cannot pass through any
rectangle in this interval. This is a calculation with the aspect ratio
kept symbolic. It covers every real ratio in the interval, including
irrational ratios.

\paragraph{Parameter and linear reduction.}
Take half sides \(x=1-u^2\) and \(y=2u\), where \(0<u<1\).
The half diagonal is \(1+u^2\). For a corner \((X,Y)\), all centered
velocities again have the form
\[
 v(X,Y)=(aX+bY+p\sigma,\;cX+dY+q\sigma),\qquad
 \sigma=\frac{XY}{xy}.
\]
Summing the horizontal, vertical, and diagonal pairs gives
\[
 I'=8(x^2a+y^2d),\qquad
 I'''=-2\left(\frac ax+\frac dy+
                    \frac{x^2a+y^2d}{(x^2+y^2)^{3/2}}\right).
\]
Under \(I'=0\), the two linear conditions have determinant
\((x^3-y^3)/(xy)\). Hence a nonsquare rectangle requires \(a=d=0\).
The symbolic force expansion then gives
\[
 I^{(5)}=36pq\left(\frac{b}{y^3}+\frac{c}{x^3}\right).
\]
All three branches must be retained for a general rectangle. The
interval proof uses
\[
 J=\left[\frac{49}{100},\frac{51}{100}\right]
\]
for \(u\). The decreasing function \((1-u^2)/(2u)\) maps \(J\)
onto the stated interval for \(\rho\).

\paragraph{The branches \(p=0\) and \(q=0\).}
When \(b\ne0\), set \(t=c/b\) and solve \(I''=I^{(4)}=0\) for
\(b^2\) and the remaining squared mode. Cramer's numerator for \(b^2\)
is independent of \(t\) and is nonzero on \(J\). A zero determinant
therefore makes those original equations inconsistent, rather than
creating an omitted velocity. Away from that determinant, substitute
the squared modes into \(I^{(6)}\) and \(I^{(8)}\). Their normalized
numerators have degrees 4 and 6 in \(t\). The resultants in \(t\) are
nonzero throughout \(J\). The computation also checks that every
normalization divisor stays nonzero throughout \(J\).

The two resultants have the following sizes. The interval certificate
records the large coefficients and isolates their real parameter roots.
\begin{center}
\begin{tabular}{c r r}
\hline
Branch&Resultant degree in \(u\)&Largest factor degree\\
\hline
\(p=0\)&714&347\\
\(q=0\)&706&347\\
\hline
\end{tabular}
\end{center}
For \(b=0\), the program separately solves the two initial even
constraints for \(c^2\) and the remaining squared mode. The determinant
and the resulting sixth derivative are nonzero on \(J\), excluding
this case as well.

\paragraph{The mixed branch.}
Suppose \(pq\ne0\). The fifth derivative forces
\(c=-x^3b/y^3\). If \(b\ne0\), the seventh derivative factors as
\(pqb\) times a linear expression in \(b^2,p^2,q^2\). Together with
\(I''=I^{(4)}=0\), this gives a nonsingular linear system on \(J\).
Its unique value of \(p^2\) is strictly negative throughout \(J\),
contradicting real velocities. If \(b=0\), then \(c=0\). Solving the
first two even constraints for \(p^2,q^2\) gives a nonzero sixth
derivative on \(J\). This exhausts the mixed branch.

\paragraph{Exact interval verification.}
Every required sign is certified by integer polynomial arithmetic.
For a polynomial \(f\) of degree \(n\), the substitution
\[
 u=\frac{51z+49}{100(z+1)},\qquad z>0,
\]
maps the positive real axis onto the interior of \(J\). The polynomial
\[
 [100(z+1)]^n f\left(\frac{51z+49}{100(z+1)}\right)
\]
has zero coefficient sign changes for every factor used in the proof.
Descartes' rule excludes positive roots. Direct checks exclude roots
at both endpoints of \(J\). Applying this to each numerator and
denominator fixes the sign of the corresponding rational function.
In particular, both resultants are nonzero at every real \(u\in J\).
No sampling argument or floating point estimate is used in this
interval exclusion.

\paragraph{Exact survey beyond the interval.}
The general script also checks the following individual geometries.
The counts list feasible real roots of the sixth derivative after the
first two even constraints on the chart \(b\ne0\). Zero velocity
cases and the mixed branch are checked separately. The last column
is a certified upper bound, not a claim that the listed order is
minimal.
\begin{center}
\begin{tabular}{r r r r}
\hline
Side ratio&\(p=0\) roots&\(q=0\) roots&Exclusion by order\\
\hline
\(119:120\)&0&0&7\\
\(20:21\)&0&0&7\\
\(207:224\)&0&0&7\\
\(3:4\)&0&2&8\\
\(8:15\)&0&2&8\\
\(5:12\)&3&1&8\\
\(7:24\)&4&0&8\\
\(9:40\)&4&0&8\\
\(19:180\)&4&0&8\\
\(39:760\)&4&0&8\\
\(199:19800\)&4&0&8\\
\hline
\end{tabular}
\end{center}
These calculations supply exact controls for the global argument in
Section~\ref{sec:global}. The symbolic resultants have real zeros
elsewhere in \(0<u<1\). Those zeros require the separate algebraic
case analysis developed below. They do not establish counterexamples.

\newpage
\section{Resolving the large algebraic exceptions}\label{sec:exceptions}

Each zero mode resultant has one factor of degree 347 in \(u\).
Each such factor has 11 real roots in \(0<u<1\), isolated by the
earlier certificate. At every one of these 22 parameter values, no
centered real planar velocity makes the first ten inertia derivatives
vanish. Exchanging the rectangle axes can give two parameter
descriptions of one shape, so these are not counted as 22 distinct
aspect ratios.

\paragraph{The tenth derivative test.}
Let \(H_p\) and \(H_q\) denote the two factors. On the corresponding
zero mode branch, retain \(t=c/b\) for \(b\ne0\). After solving the
first two even constraints, clear the common Cramer denominator in
\(I^{(6)}\) and \(I^{(10)}\). This gives integer polynomials
\(F_6(u,t)\) and \(F_{10}(u,t)\) of degrees 4 and 8 in \(t\).
Parameter factors are retained. Set
\(R_{6,10}(u)=\operatorname{Res}_t(F_6,F_{10})\).
Exact computations modulo 101 give
\[
 \gcd(\overline H_p,\overline R_{6,10,p})=1,\qquad
 \gcd(\overline H_q,\overline R_{6,10,q})=1.
\]
All relevant velocity degrees and the degree 347 parameter factors
are preserved by reduction. The modular resultants have degrees
958 and 944 in \(u\), respectively. Explicit Bezout identities are
stored in the exception certificate. Modular coprimality and
preservation of the parameter degree imply coprimality over
\(\mathbb Q\). Hence a root of either \(H\) cannot support a common
zero of the corresponding sixth and tenth derivative numerators.

\paragraph{Every other velocity case.}
Before excluding a complete geometry, the calculation checks
Cramer's constant numerator, all zero velocity determinants, and
their sixth derivative remainders at every root of the selected
factor. These are all nonzero. For the other zero mode branch,
every factor of its earlier resultant is coprime to the selected
degree 347 factor, and its normalization functions are nonzero
there. That branch is excluded by order eight.

For the mixed branch with \(b\ne0\), each isolating interval has a
nonzero linear system determinant and a strictly negative value of
either \(p^2\) or \(q^2\). Exact polynomial sign certificates on
those rational intervals exclude real velocities. The mixed case
\(b=c=0\) has a nonzero sixth derivative remainder, verified by
polynomial coprimality. Thus every branch is excluded at each of
the 22 parameter roots.

\paragraph{Completion of the family.}
The two degree 347 factors are resolved by this calculation. The
smaller factors and the mixed branch over the rest of the physical
parameter domain are treated in the following global argument.

\newpage
\section{Every nonsquare rectangle is excluded}\label{sec:global}

\paragraph{Result.}
For four unit masses at the corners of any nonsquare rectangle,
there is no centered real planar velocity satisfying
\[
 I'=I''=\cdots=I^{(10)}=0.
\]
Together with the square result, this proves that a solution with
constant inertia passing through a rectangular configuration of
four identical positive masses is a circular rigidly rotating square.
Scaling the positions, mass, and time transfers the unit calculation
to every size and identical positive mass.

Every positive rectangle aspect ratio is represented, up to scale,
by \(x=1-u^2\), \(y=2u\), with real \(0<u<1\). The square is the
single physical root of
\[
 S(u)=u^2+2u-1.
\]
Write also
\[
 K(u)=u^4-2u^3+2u^2+2u+1
     =(u^2-u)^2+(u+1)^2>0.
\]
The earlier linear constraints force \(a=d=0\) off the square, and
the fifth derivative splits all velocities into the same three branches.

\paragraph{The mixed branch globally.}
For \(pq\ne0\), set \(c=-x^3b/y^3\). If \(b\ne0\), the equations
\(I''=I^{(4)}=I^{(7)}=0\) form a linear system in \(b^2,p^2,q^2\).
At a singular determinant, the original Cramer numerator is nonzero:
their numerator polynomials are coprime. Thus the singular system is
inconsistent. At a nonsingular determinant, substitute its unique
solution into the sixth and eighth derivatives. Their numerator gcd is
\[
 S(u)^2K(u)^2.
\]
It has no nonsquare physical root, so those derivatives cannot both
vanish. If \(b=0\), then \(c=0\). The two initial even constraints
give a nonsingular system away from the square, and the resulting
sixth and eighth derivative numerators are coprime. This excludes
the entire mixed branch by order eight.

\paragraph{The two zero mode branches globally.}
For \(p=0\) or \(q=0\), consider first \(b=0\). If the squared mode
system is singular, its determinant numerator and a Cramer numerator
are coprime, so it is inconsistent. Otherwise, the sixth and eighth
derivative remainders have coprime numerators. Thus this case is
excluded throughout the nonsquare physical domain.

For \(b\ne0\), retain \(t=c/b\) and \(X=b^2\). The raw sixth and
eighth derivative numerators agree with the earlier normalized
polynomials up to nonzero rational constants. Those constants are
\((-15,-345)\) for \(p=0\) and \((7,35)\) for \(q=0\).
Hence their earlier normalization introduces no parameter exceptions.
The exact resultant factorizations have no physical nonsquare roots
except the degree 12 and degree 347 factors. All other factors have
zero coefficient sign changes under \(u=z/(1+z)\), \(z>0\), or are
the square factor \(S\). The degree 347 factors are excluded by the
tenth derivative calculation of Section~\ref{sec:exceptions}.

\paragraph{The degree 12 cases without invalid division.}
At a root of a degree 12 factor \(H\), Cramer's numerator for \(X\)
vanishes. Instead of dividing by that numerator, use the original
second derivative to express the remaining squared mode in terms
of \(X\) and \(t\). Its coefficient is the constant 8. The fourth
derivative then requires
\[
 X D(u,t)=0.
\]
Since \(b\ne0\), one has \(X\ne0\), so the quadratic
\(D=At^2+Bt+C\) must vanish. The sixth and eighth derivatives give
two polynomial equations in \(X\), of degrees 2 and 3. Their
resultant in \(X\), denoted \(R(u,t)\), has degree at most 24 in
\(t\). A fixed sequence of 23 pseudodivision steps gives
\[
 A^{23}R(u,t)\equiv L(u)t+M(u)\pmod{D(u,t)}.
\]
Any common state must therefore satisfy the necessary condition
\[
 N(u)=C L^2-BLM+AM^2=0.
\]
The leading coefficient \(A\) is nonzero at all roots of \(H\).
The computation verifies, modulo 101 with the relevant degrees
preserved,
\[
 \gcd(\overline H,\overline N)=1
\]
for both degree 12 factors. The fixed operation sequence ensures
that reduction modulo 101 commutes with this elimination. Thus
\(H\) and \(N\) are coprime over \(\mathbb Q\), and no critical
parameter supports the required velocity. These cases are excluded
already by order eight.

This exhausts the three velocity branches, including singular and
zero velocity cases. All rational function denominators are checked
against the positive pair distances and the explicitly treated
determinants. The physical domain excludes \(u=0,1\), which would
give a zero rectangle side. The computation covers every real
parameter in the open domain, not only rational samples.

\paragraph{Complex velocities at a real rectangle.}
\label{sec:rectangle-complex}
The same exclusion holds for all centered complex velocities, using the
bilinear extension of the Newtonian inertia derivatives at a real
nonsquare rectangle. The linear reduction and the factorization of the
fifth derivative in Section~\ref{sec:family} hold over \(\mathbb C\).
The mixed branch uses linear equations in squared velocity variables and
coprimality of specialized remainders. The zero mode branches use
resultants in the velocity ratio, with the singular cases treated before
division. Those arguments exclude complex solutions to the equations in
the squared variables and the ratio. The sign tests in the global
calculation are only used to exclude roots in the real geometry
parameter \(u\). The mixed branch uses the common remainder calculation
above at every \(u\), including roots of the degree 347 factors. Thus
the first ten bilinear inertia derivatives have no common complex
velocity zero at any real nonsquare rectangle.

\paragraph{Certificate dependencies.}
The global script reconstructs the raw derivative polynomials and
checks their constant relation to the base resultant definitions.
It uses the exact factorization supplied by
\texttt{rectangle\_symbolic.py}, records the base file's SHA256 hash,
and performs the remaining eliminations independently. Its optional
\texttt{-{}-recompute-base-resultants} flag repeats that base
calculation. This is an exact computational certificate; no
priority over the literature is asserted.
The complete output is \texttt{rectangle\_global\_certificate.json}.

\newpage
\section{Reproduction and independent checks}\label{sec:verification}

The script \texttt{rectangle\_pilot.py} constructs the full velocity
space, performs the reductions, verifies every positivity statement,
counts roots exactly, and checks both rational coprimality and the
modular certificate. Its optional \texttt{-{}-certificate}
argument writes the polynomial coefficients and rational intervals to
\texttt{rectangle\_certificate.json}. No numerical integration or
floating point root search enters the exclusion.

The separate module \texttt{taylor\_dynamics.py} expands Newton's
equations directly. Write
\(q_i(t)=\sum_n Q_{i,n}t^n\), and let \(S(t)=|q_i(t)-q_j(t)|^2\).
If \(F(t)=S(t)^\alpha\), its coefficients obey
\[
 F_0=S_0^\alpha,\qquad
 F_n=\frac{1}{nS_0}\sum_{k=1}^{n}
       ((\alpha+1)k-n)S_kF_{n-k}.
\]
Use \(\alpha=-3/2\) for the force. Its coefficient at order \(n\)
determines \(Q_{i,n+2}\) after division by \((n+1)(n+2)\).
Inertia derivatives are computed by multiplying the position series.
Independently expanding the positive potential with \(\alpha=-1/2\)
checks \(I^{(n)}=2U^{(n-2)}\) for every computed \(n\ge3\).

The script \texttt{rectangle\_family.py} accepts rational half sides
with rational half diagonal, or rational values of \(u\), and checks
all three velocity branches. It records both ratio and zero velocity
cases. Its default survey produces \texttt{rectangle\_survey.json}.
The script \texttt{rectangle\_symbolic.py} retains \(u\) symbolically,
computes the resultants, and verifies the continuous interval
certificate. Its polynomial ring calculation is compared with the
independent position series implementation at two exact shapes
through order eight.
The script \texttt{rectangle\_exceptions.py} computes the derivatives
through order ten, verifies the modular resultant certificates,
and checks every velocity case at the isolated roots of the two
large factors.
The script \texttt{rectangle\_global.py} completes the rectangle
classification by treating every remaining parameter and velocity case.

The test suite compares all position coefficients with a known circular
binary through order eight, compares the first four inertia derivatives
with the original pair formulas at a rational rectangle state, and
checks energy conservation through order six at that state. The
original unequal mass triangle and square controls also remain valid.
Additional tests check exchange of the rectangle axes, completeness of
the velocity branches, and rejection of interval certificates containing
an interior or endpoint root. Both zero mode calculations are also
compared with independent Newtonian series through order ten. A
control rejects a genuine common parameter in the modular
resultant test. Additional controls compare fixed pseudodivision
with an independent field remainder and reject an unhandled physical
parameter factor. Fourteen tests pass.

The continuation controls additionally verify the full parallelogram and
general mass velocity kernels, the rhombus series through order ten,
the oblique metric at an irrational Cartesian height, and the modular
rank lifting safeguards. The exceptional configuration controls also
check the mass transition, critical endpoint, longer surviving
velocities, and the completed exact CAS basis. Symbolic mass
specializations agree with separate fixed mass dynamics, and the real
mean velocity frame includes every angular direction. The complete
suite has 52 passing tests.

\newpage
\section{Continuation beyond rectangles}

\subsection{A homogeneous exclusion certificate}

At a fixed exact geometry, the necessary linear constraints \(I'=I'''=0\)
usually reduce six centered velocity components to four variables
\(z=(z_0,z_1,z_2,z_3)\). Let \(F_n(z)\) be a fixed nonzero rational
multiple of \(I^{(n)}(0)\), with integer coefficients. Homogenize \(F_2\)
at degree two and \(F_n\), for \(n\ge4\), at degree \(n-2\), using a fifth
variable \(h\). These are fixed physical degree bounds, even if a leading
coefficient vanishes upon reduction modulo a prime.

For a chosen degree \(D\), form a matrix whose rows are all monomials
of degree \(D\) in \((z,h)\). Each column is the coefficient vector of a
monomial multiple of one homogenized generator, also of degree \(D\).
If the matrix has full row rank, every degree \(D\) monomial lies in
the homogeneous ideal. A common projective zero would then have every
coordinate equal to zero, a contradiction. Thus full row rank excludes
all complex affine zeros and, in particular, every real initial velocity.

The implementation exhibits a square minor nonzero modulo a prime.
Because the matrix has integer entries, this minor is nonzero over
the rationals as well. The saved generators and selected columns allow
the minor to be reconstructed and checked. This reasoning requires a
full homogeneous rank witness. An affine unit ideal modulo a prime
alone is insufficient: \(101x-1\) becomes a unit modulo 101 but has
the genuine rational root \(1/101\). A test retains this counterexample.
A deficient modular rank is therefore recorded as unresolved, with
additional primes tested before drawing any conclusion.

\subsection{All nonsquare rhombi}

Set \(x=1-u^2\), \(y=2u\), \(r=1+u^2\), with \(0<u<1\), and take
\[
 q_1=(x,0),\quad q_2=(-x,0),\quad q_3=(0,y),\quad q_4=(0,-y).
\]
Every centered velocity has the representation used at the square,
\(v_i=Aq_i+\epsilon_i(p,q)\). The first and third derivatives are
\[
 I'=4(x^2a+y^2d),\qquad
 I'''=-\frac{a}{x}-\frac{d}{y}
         -\frac{8(x^2a+y^2d)}{r^3}.
\]
Their vanishing forces \(a=d=0\) whenever \(x\ne y\). The remaining
fifth derivative factors as
\[
 I^{(5)}=\frac{576pq}{r^7}(L_b b+L_c c),\qquad
 L_b=y^2(y^2-4x^2),\quad L_c=x^2(x^2-4y^2).
\]
Each coefficient can vanish individually at a physical shape, but
they never vanish together. For \(pq\ne0\), use
\(b=L_c z\), \(c=-L_b z\), avoiding division by either coefficient.
For \(z\ne0\), the second, fourth and seventh derivatives give a
linear system in \(z^2,p^2,q^2\). Its singular case is excluded by
coprimality of the determinant with an original Cramer numerator.
After substitution, the sixth and eighth derivative numerators have
only the square factor in common. The \(z=0\) case is checked directly.

On \(p=0\), eliminate the squared modes with \(t=c/b\) in the chart
\(b\ne0\). The sixth and eighth numerator resultant has degree 668
in \(u\). Besides endpoint, square and strictly positive factors, it
contains a degree 20 factor at which a Cramer numerator vanishes and
a degree 320 ordinary factor. At the degree 20 factor, retain the
original equations in \(X=b^2\). Fixed pseudodivision gives a necessary
polynomial coprime to that factor modulo 101. At the degree 320 factor,
the sixth and tenth resultant is coprime to it modulo 101. Both
identities have saved polynomial Bezout witnesses. The \(b=0\) chart
is checked independently.

Rotation and exchange of the diagonal axes send
\[
 u\longmapsto\frac{1-u}{1+u},\qquad
 (b,c,p,q)\longmapsto(-c,-b,q,-p).
\]
The length scale is \(2/(1+u)^2\). Ninety three exact coefficient
identities through order eight verify this transformation, and
Newtonian rotation and relabeling equivariance apply at every order.
The \(q=0\) branch consequently follows from \(p=0\), including its
tenth derivative test. The file
\texttt{rhombus\_global\_certificate.json} records every branch and
parameter factor. Hence every nonsquare equal mass rhombus is excluded
by the first ten inertia conditions. The square has its separate
rigid rotation result.

\subsection{Constant-inertia parallelogram trajectories}
\label{sec:parallelogram-orbits}

Suppose the four equal masses are at \(u,-u,v,-v\) with the corresponding
velocities \(\dot u,-\dot u,\dot v,-\dot v\) at one instant. Central
inversion with reversal of each opposite pair is a symmetry of the
equations, so this relation persists. We show that constant inertia in
this invariant family forces a relative equilibrium. Take each mass to
be one and put \(s=|u|^2+|v|^2=I/2\).

Use shape sphere coordinates for the parallelogram problem~\cite{jackman-melendez},
\[
 X=\frac{|u|^2-|v|^2}{s},\qquad
 Y=\frac{2u\cdot v}{s},\qquad Z=\frac{2u\times v}{s}.
\]
They satisfy \(X^2+Y^2+Z^2=1\) and are unchanged by a common rotation.
The noncolliding shapes with \(X=0\) are rectangles, since their
diagonals have equal lengths. The noncolliding shapes with \(Y=0\)
are rhombi, since their diagonals are perpendicular. Collinear shapes
lie on \(Z=0\). The potential satisfies
\[
 \sqrt{s}\,U=
 \frac{1}{\sqrt2}\left(\frac1{\sqrt{1+X}}+\frac1{\sqrt{1-X}}\right)
 +2\left(\frac1{\sqrt{1+Y}}+\frac1{\sqrt{1-Y}}\right).
\]
The four omitted collision points on the sphere have \(|X|=1\) or
\(|Y|=1\).

Constant \(I\) gives \(2T=U\) by the Lagrange--Jacobi identity, so energy
conservation makes both \(T\) and \(U\) constant. The shape sphere speed
is also constant. Indeed, if \(L=2(u\times\dot u+v\times\dot v)\), direct
differentiation of the shape coordinates at constant \(s\) gives
\[
 \dot X^2+\dot Y^2+\dot Z^2
 =\frac{4\left(s(|\dot u|^2+|\dot v|^2)
              -(u\times\dot u+v\times\dot v)^2\right)}{s^2}
 =\frac{4(IU-L^2)}{I^2}.
\]
At zero shape speed, equality in the angular momentum bound gives
\(\dot q_i=(L/I)Jq_i\) for every body, hence uniform rotation. It remains
to treat positive shape speed. The motion extends for all time under
the constant-inertia hypothesis. The constant positive potential bounds
each pair distance below by \(1/U\), and constant \(I,T\) bound positions
and velocities. If the hypothesis holds on an open interval, analyticity
extends it along the maximal collision-free solution and these bounds
give completeness in both time directions.

\paragraph{A level arc reaches a rectangle or rhombus.}
Put \(a=X^2\) and \(b=Y^2\). Write the constant normalized potential as
\(c=F(a)+G(b)\), with \(F,G\) the first and second even expressions
above, evaluated at \(X=\sqrt a\) and \(Y=\sqrt b\). The power series of
\((1+x)^{-1/2}+(1-x)^{-1/2}\) has positive coefficients in powers of
\(x^2\). Thus \(F',G',F'',G''\) are strictly positive on \([0,1)\),
and \(F,G\) diverge at one. The minimum level \(F(0)+G(0)\) gives a fixed
square shape. For a higher level, the positive-quadrant level curve is
\(b=b(a)\) for \(0\le a\le a_\ast<1\), from \(b(0)\in(0,1)\)
to \(b(a_\ast)=0\). Implicit differentiation gives
\[
 b'=-F'/G'<0,\qquad b''=-\frac{F''+G''(b')^2}{G'}<0.
\]
The function \(w(a)=1-a-b(a)\) is strictly convex and positive at both
endpoints. Its nonpositive set is an interval or is empty. Consequently
every component with \(w>0\) reaches at least one axis endpoint. This
is exactly the part of the level curve with \(Z\ne0\).

Suppose a positive-speed orbit avoids both axes. The signs of \(X,Y\)
are fixed. It must have a point with \(Z\ne0\), because \(w=0\) has at
most two roots and the collinear points at that level are isolated in
the sign quadrant. From an interior point of a component of \(w>0\),
choose the time direction with \(a\) moving toward its axis endpoint.
While on that branch, \(a\) is a local parameter and its velocity cannot
vanish at positive shape speed. The arc to the endpoint has finite
length. Along it, \(\sqrt a\) and \(\sqrt{b(a)}\) are monotone and
\(\sqrt{w(a)}\) has at most two monotone pieces. Their total variations
bound the length of the lifted arc on the sphere. The constant positive
speed therefore reaches the endpoint in finite time, where \(w>0\) and
one of \(X,Y\) is zero. The rectangle and rhombus exclusions then force
the relative equilibrium. This contradiction proves Saari's assertion
for the complete invariant parallelogram family.

\subsection{Parallelograms with arbitrary opposite-pair masses}
\label{sec:opposite-mass-parallelogram}

Consider antipodal pairs $u,-u$ and $v,-v$ of masses $m,m$ and
$n,n$, respectively, with antipodal velocities within each pair.
Constant inertia forces a relative equilibrium for every $m,n>0$.
The proof uses the reduced shape equations on a complex continuation
of the potential level.

\paragraph{The reduced equation on a potential level.}
Normalize $I=1$ and put $z_1=\sqrt{2m}\,u$, $z_2=\sqrt{2n}\,v$,
viewed as complex coordinates. Define the unit shape vector $w=(x,y,z)$
by $x=|z_1|^2-|z_2|^2$ and $y+iz=2\overline{z_1}z_2$.
Write $U_0$ for the constant potential and $S=4(U_0-L^2)$ for the
squared shape speed. The equality $S=0$ forces uniform rotation, so
assume $S>0$. The potential depends on $x,y$ alone and is
\[
 \begin{aligned}
 U(x,y)&=F(x)+V(x,y),\qquad
 F(x)=\frac{m^{5/2}}{\sqrt{1+x}}+\frac{n^{5/2}}{\sqrt{1-x}},\\
 V(x,y)&=2mn\left((f(x)+d y)^{-1/2}+(f(x)-d y)^{-1/2}\right),
 \end{aligned}
\]
where $f(x)=(1+x)/(4m)+(1-x)/(4n)$ and $d=1/(2\sqrt{mn})$.
In coordinates $x,\phi$ with $y+iz=\sqrt{1-x^2}\,e^{i\phi}$,
let $\alpha$ be the argument of $z_1$. Direct differentiation gives
$L=\dot\alpha+(1-x)\dot\phi/2$ and
$T=L^2/2+|\dot w|^2/8$. Eliminating $\dot\alpha$ in
$T+U-L\dot\alpha$ at fixed $L$ gives, up to a constant, the reduced
Lagrangian $|\dot w|^2/8+U+L(1-x)\dot\phi/2$.
The last term has exterior derivative $-L\,dx\wedge d\phi/2$,
which is $L/2$ times the oriented area form on the unit sphere.
Thus the tangential force is four times the sphere gradient of $U$
plus a magnetic term $b\, w\times\dot w$ with $b^2=4L^2$.
Its first component gives
\[
 \ddot x+Sx-4(1-x^2)U_x+4xyU_y=b(w\times\dot w)_x.       \tag{C}
\]
For any local parameter $p$ of the potential level with shape lift $w(p)$,
set $D=w_p\cdot w_p$, using the bilinear dot product after complexification.
With $\dot p^2=S/D$, the squared version of (C) is
\[
 R^2=4L^2 S M,
 \quad R=S\left(\frac{x_{pp}}{D}-\frac{x_p D_p}{2D^2}\right)
              +Sx-4(1-x^2)U_x+4xyU_y,
 \quad M=\frac{(w\times w_p)_x^2}{D}.                    \tag{D}
\]

\paragraph{Continuation to imaginary $y$.}
On the real convex domain $-1<x<1$, $|y|<f(x)/d$, all four
arguments of inverse square roots are positive. The potential is strictly
convex there and diverges at the boundary. The $x$ derivatives of $F$
and the $y$ derivatives of $V$ give a positive definite Hessian because
each term is a convex function of an affine argument and the arguments
span both directions. The minimum is unique and lies on $y=0$ by the
symmetry of $V$. Since the orbit has a changing shape, its level lies
above the minimum. The level is one connected nonsingular analytic oval,
as can be seen by following each ray from the minimum to its unique
intersection with the level. The orbit has a noncollinear open arc by
Section~\ref{sec:persistent-symmetry}. Its projection to $(x,y)$ there
is locally a regular parameterized arc of the oval.

Equation (D) holds along the whole oval after clearing denominators.
Indeed the projected tangent can be taken as $(U_y,-U_x)$, and the lift
has third component $-(xU_y-yU_x)/z$. Then $D$ and $M$ depend on $z$
only through $z^2=1-x^2-y^2$, as does the expression for $R$. The
cleared identity is analytic across $z=0$ and extends from the orbit
arc along the level. It also extends along any complex continuation
from that level on the same branches of the potential.

Let $x_a$ be the right intersection of $U(x,0)=U_0$ and let $x_b$
be the right root of $F(x)=U_0$. The latter exists since $V>0$ on
the real domain, and $x_a<x_b<1$. In particular $F'(x_b)>0$.
For each $x\in(x_a,x_b)$ the equation $F(x)+V(x,iY)=U_0$ has a unique
solution $Y>0$. To see this, use the conjugate principal branches,
so $V(x,iY)=4mn\,\Re(f(x)+idY)^{-1/2}$ is positive and tends to zero
as $Y$ tends to infinity. It is strictly decreasing for $Y>0$ since
$0<\arg(f(x)+idY)<\pi/2$ gives a positive real part for
$i(f(x)+idY)^{-3/2}$. At $Y=0$ the potential is greater than $U_0$ by
strict convexity along the real axis and $x>x_a$. At $Y=\infty$ it is
less than $U_0$, since $x_a$ is between the two roots of $F=U_0$.
This curve tends to $(x_a,0)$ at one end and to $x=x_b$, $Y=\infty$
at the other. The derivative with respect to $Y$ is nonzero on the
open curve. At $x_a$ the real level has $U_x\ne0$, so the curve agrees
locally with the analytic graph $x(y)$ continued from the real oval.
Therefore (D) holds on this continuation wherever its denominators
are nonzero.

\paragraph{The first two coefficients at infinity.}
Use $Y$ as parameter near infinity and put $t=Y^{-1/2}$.
The following expansions are analytic in $t$ after the displayed
powers are extracted. The complex side potential is
$V(x,iY)=C t+O(t^3)$, with $C=4mn/\sqrt{2d}>0$ independent of $x$.
The equation $F+V=U_0$ gives
\[
 x=x_b+e t+O(t^2),\qquad e=-C/F'(x_b)\ne0.
\]
It also gives $U_x=F'(x)+O(t^3)$ and $yU_y=-C t/2+O(t^3)$ by
partial differentiation at fixed $Y$ or fixed $x$, respectively.
Write $h(x)=1-x^2$ and $h_b=h(x_b)>0$. Since $z^2=Y^2+h(x)$,
\[
 D=\frac{(1+Y^2)x_Y^2-2xYx_Y-h(x)}{Y^2+h(x)},\qquad
 M=h(x)-\frac{(Y^2+h(x))x_Y^2}{(1+Y^2)x_Y^2-2xYx_Y-h(x)}.
\]
These follow by differentiating $w=(x,iY,z)$. Consequently
$D=-h_bY^{-2}(1+O(t))$, and the first term in $R$ in (D) is
$-S e t/(4h_b)+O(t^2)$ using $x_Y=-eY^{-3/2}/2+O(Y^{-2})$.
Also $M=h_b-2x_b e t+O(t^2)$. Abbreviate $X=x_b$ and $P=F'(X)$,
and write $R=R_0+e R_1 t+O(t^2)$. Then
\[
 R_0=SX-4h_b P,\qquad
 R_1=S-\frac{S}{4h_b}-3U_0-2XP.
\]
Here the coefficient before simplification is
$S-S/(4h_b)-4h_b F''(X)+10XP$, and
$4h_b F''(X)=3U_0+12XP$ by the two inverse square roots in $F$.
The constant and linear coefficients in (D) now give
\[
 R_0^2=4L^2 S h_b,\qquad h_bR_1=-X R_0.
\]
For $L\ne0$ the second equation follows by dividing the linear
coefficient by $2eR_0$. For $L=0$, identity (D) gives $R=0$ and both
equations still hold.

Set $A=m^{5/2}/\sqrt{1+X}$, $B=n^{5/2}/\sqrt{1-X}$,
$\nu=(B-A)/U_0$ and $r=L^2/U_0$. Substitution of $R_0,R_1$ into
$h_b R_1=-X R_0$ gives $S/4-U_0 h_b-2Xh_b P=0$.
Using $2h_bP=U_0(X+\nu)$ and $S=4U_0(1-r)$ gives $X\nu=-r$.
The constant coefficient of (D) reads
\[
 \big((1-2r)X-\nu\big)^2=4r(1-r)(1-X^2).
\]
Together these identities imply $X^2+\nu^2=2r$ and hence
$(X+\nu)^2=0$. This forces $P=0$, contradicting $F'(x_b)>0$.
Therefore the shape speed vanishes, as asserted.
The expansions and coefficient reductions are checked exactly in
\path{parallelogram_infinity.py}.

\subsection{Skew parallelograms and a rational shape chart}

Write the corners as \(q_{\xi,\eta}=\xi U+\eta V\), with
\(U=(1,0)\), \(V=(s,t)\), \(t>0\), and \(\xi,\eta\in\{1,-1\}\).
Every centered velocity is
\[
 v_{\xi,\eta}=\xi\alpha+\eta\beta+\xi\eta w.
\]
Thus all six components are retained. The first and third derivatives
constrain only the four components of \((\alpha,\beta)\). Off the
square, the two constraint rows are independent. Indeed, dependence
would give a central configuration. Resolving its accelerations along
the independent side vectors forces equal side lengths and equal
diagonal lengths, hence orthogonal equal sides. The square is the
only such parallelogram.

One kernel vector is rotation,
\(R=(0,1,-t,s)\). A second vector is the signed cofactor vector of
the three rows consisting of the first derivative row, the third
derivative row and \(R^{\mathsf T}\). It is orthogonal to \(R\) and
nonzero off the square. Thus \((\alpha,\beta)=\omega R+\sigma T\),
with the two components of \(w\) unrestricted, is a complete reduction.
At \((s,t)=(2/7,15/28)\), tests through order seven give full row rank
1820 at homogeneous degree 12. The selected integer minor is 75
modulo 101. Eight exact skew shapes are excluded through order eight.

To avoid irrational Cartesian heights, an additional chart uses a
fixed oblique basis. Let \(S\in(-1,1)\), \(k>1+|S|\), and put
\[
 R_0=\frac{k+(1-S^2)/k}{2},\quad
 b_0=\frac{k-(1-S^2)/k}{2},\quad
 g=R_0S,\qquad
 G=\begin{pmatrix}1&g\\g&b_0^2\end{pmatrix}.
\]
The pair half lengths are \(1,b_0,R_0+S,R_0-S\), and
\(\det G=(R_0^2-1)(1-S^2)>0\). Every nondegenerate parallelogram is
covered up to similarity: from its diagonal half lengths \(d_+,d_-\),
take \(S=(d_+-d_-)/2\), \(R_0=(d_++d_-)/2\), \(k=R_0+b_0\).
For rational \((S,k)\), all force and inertia coefficients are
rational, even when the Cartesian height \(\sqrt{\det G}\) is irrational.
The basis is fixed in inertial space, and every scalar product uses
\(G\). Twelve further skew shapes have exact order eight certificates.
An independent Cartesian Taylor calculation verifies the oblique
implementation at an irrational height through order six.

\subsection{An open dense exclusion for general shapes}
\label{sec:generic-shape-exclusion}

The fixed degree homogeneous witness extends beyond parallelograms.
Use the connected normalized shape chart
\[
 P_4=(0,0),\quad P_3=(1,0),\quad P_2=(s,t),\quad
 P_1=(r,v),\qquad t>0,
\]
with all points distinct, and let every mass be positive. Center the
positions. Take the first three body velocities as six free components
and set \(v_4=-\sum_{i=1}^3m_i v_i/m_4\). The two linear constraint
rows, indexed by \(i=1,2,3\) and coordinate \(a\), are
\[
 L_{0,ia}=2m_i(P_i-P_4)_a,\qquad
 L_{1,ia}=2m_i(\ddot q_i-\ddot q_4)_a.
\]
Fix two pivot columns and write the corresponding blocks as
\(L=(A\ B)\), after a fixed column permutation. A kernel matrix is
\[
 K=\begin{pmatrix}-\operatorname{adj}(A)B\\
                 \det(A)\,\operatorname{Id}_4\end{pmatrix}.
\]
It obeys \(LK=0\) without division by the pivot
\(M=\det(A)\). Whenever \(M\ne0\), it has rank four and spans every
velocity satisfying the necessary linear constraints.

At the equal mass base
\[
 (P_1,P_2,P_3,P_4)=
 ((9/7,15/28),(2/7,15/28),(1,0),(0,0)),
\]
the order seven degree 12 matrix has full row rank 1820. Its selected
integer minor is 20 modulo 101. Fix these columns, the column scales
of \(K\), and the rational derivative multipliers at this base. Reuse
these constants throughout the shape and mass chart. The resulting
minor \(\Delta\) is real analytic everywhere in the chart because
pair distances and positive mass denominators never vanish. The
division free definition of \(K\) also remains analytic where \(M=0\).

The product \(\Phi=M\Delta\) is nonzero at the base. The chart is
connected: its collision subsets have real codimension two. The real
analytic identity principle therefore makes \(\Phi\ne0\) an open dense
set. At every such point the complete velocity reduction is valid and
the homogeneous witness excludes every centered real velocity through
order seven. The same base belongs to the connected equal mass slice,
so the open dense conclusion holds separately on that slice.
The construction and base specialization are verified in
\texttt{configuration\_generic.py}.

\paragraph{A projective test at noncentral configurations.}
The kinetic energy constraint gives an equivalent test with four
homogeneous velocity variables. For the velocity \(v=Kx\) in any
complete rank-two chart, put \(B=\sum_i m_i|v_i|^2/U(q)\). In each
derivative equation of order \(n=4,5,6,7\), multiply the piece of
velocity degree \(j\) by \(B^{(n-2-j)/2}\). Time reversal and the
degree bound make every exponent a nonnegative integer. The resulting
four forms have degrees \(2,3,4,5\). Any common real projective direction
has \(B>0\), so rescaling it by \(1/\sqrt B\) recovers all seven inertia
conditions. Conversely any velocity satisfying those conditions gives
such a direction. The resultant of the four forms vanishes precisely
where there is a complex common projective direction. Its vanishing is
independent of the basis of the velocity kernel.

At the same exact base point, the degree-11 Macaulay matrix for these
forms has 364 rows and 589 columns. The verifier reconstructs a full
row minor of determinant 7 modulo 101. This gives an explicit smaller
matrix for the open dense argument and a projective system in which to
study the surviving real directions on the exceptional set.

\paragraph{A uniform bound for the zero-kinetic complex directions.}
At any real collision-free configuration with positive masses, a
nonzero complex centered velocity with $B=0$ fails the homogenized
inertia conditions by order 59. Thus a homogeneous elimination
through that order has only complex directions that can be rescaled
to the original kinetic constraint. In particular the velocity fiber
is finite at every such geometry. The argument uses the separation of
the homogeneous pieces by velocity degree.

Write $p_e(t)=|(q_i-q_j)+t(v_i-v_j)|^2$ for an edge $e=ij$, using
the bilinear square over the complex numbers. Each $p_e$ has degree
at most two and is positive at $t=0$. Let $f_e=p_e^{-1/2}$ be the
branch positive there. The degree-$k$ velocity part of $I^{(k+2)}$
is twice the $k$th derivative of $U(q+tv)$ at zero for $k\ge1$.
In fact $I^{(k+2)}=2(d/dt)^k U$ along Newton's equations. In taking
each derivative the free advection $v\cdot\partial_q$ raises the
velocity degree by one, while $F(q)\cdot\partial_v$ lowers it by one.
At $B=0$ only the top velocity degree survives homogenization.

The analytic germ $g(t)=\sum_e m_i m_j(f_e(t)-f_e(0))$ is a linear
combination of $1$ and the six $f_e$. Choose a basis of their span
consisting of $1$ and $\ell\le6$ of the $f_e$. If $g$ is nonzero,
its zero order is at most $(3\ell^2+\ell)/2$. To see this, write
$f_e^{(j)}=f_e P_{e,j}/p_e^j$. The recurrence
\[
 P_{e,0}=1,\qquad P_{e,j+1}=p_e P_{e,j}'-(j+\tfrac12)p_e'P_{e,j}
\]
gives $\deg P_{e,j}\le j$. In the Wronskian expand along the constant
column. From each remaining column factor out $f_e/p_e^\ell$.
The polynomial determinant left over has row $j$ of degree at most
$2\ell-j$ for $1\le j\le\ell$. Its degree is at most
$(3\ell^2-\ell)/2$. The Wronskian is nonzero: a constant change
of basis makes the leading Taylor orders distinct, and the leading
coefficient of the resulting determinant is a nonzero Vandermonde
determinant times the leading coefficients. All prefactors are
regular and nonzero at the base. On the other hand, changing the
basis to contain $g$ shows that the Wronskian vanishes to order
at least $\operatorname{ord}_0 g-\ell$, because it takes at most
$\ell$ derivatives in that column. Combining the bounds gives
$\operatorname{ord}_0 g\le57$. The recurrence and degree counts
are checked in \path{affine_line_potential.py}.

If the inertia tests through order 59 all vanish at $B=0$, then
the derivatives through order 57 of $g$ vanish, so the potential
is constant on the complex affine line. The square-class property
of Section~\ref{sec:persistent-rank-one} applied to $\mathbb C(t)$
makes every $p_e$ a square there. Its square root is a polynomial
of degree at most one, since a reduced denominator of a rational
square root of a polynomial is constant. Taking $t$ to infinity
in the potential identity removes all nonconstant-distance terms.
Positivity at zero then forces every distance to be constant.
Each $v_i-v_j$ is thus bilinearly orthogonal to the nonzero real
vector $q_i-q_j$ and has zero square. The orthogonal complement
of a nonzero real planar vector contains no nonzero complex
vector of zero square. Hence all relative velocities vanish,
and centering makes $v=0$, a contradiction.

The projective velocity fiber is closed in the projectivization of
the centered complex velocity space, using the first and third
equations as homogeneous linear constraints. Every positive-dimensional
projective component would meet the hypersurface $B=0$. Since that
intersection is empty, the fiber is zero-dimensional or empty, and
therefore finite. For $B\ne0$, each direction gives at most two complex
velocities after imposing the original kinetic equation $B=1$. This
argument uses the full centered space and works at rank loss as well.
It also works over a Zariski open part of the algebraic shape chart
containing all its real positive-distance shapes. Indeed the projection
of the projective equations with $B=0$ is closed after restricting
to the open chart where the coefficients are regular, and that closed
set misses all the real physical shapes.

The order-seven determinant gives an open dense exclusion in the
joint mass and shape space. The complete zero set \(\Phi=0\) remains
unclassified. Separate fixed shape calculations
exclude a nonparallelogram equal mass example through order eight and
the same geometry with masses \((1,2,3,4)\) through order eight. All
these statements concern initial configurations and retain every
centered real planar velocity.

\paragraph{Finite complex velocity projection at fixed angular invariant.}
\label{sec:complex-velocity-proper}
For any four positive masses, after imposing the angular invariant
$J=U L^2$, the inertia tests through order 59 give a finite
velocity projection over the entire open complex shape chart
where the six signed distances and $U$ are nonzero. All
quadratic forms below are bilinear over $\mathbb C$.

Suppose a nonzero centered complex velocity $v$ is a
zero-kinetic projective solution. Write $q$ for the centered
shape and $N(v)=\sum_i m_i v_i\cdot v_i$. The affine virial
equation is $N(v)=U$. Homogenizing $J=U L_q(v)^2$ with
that equation gives $U^2 L_q(v)^2=J N(v)$. Thus
$N(v)=L_q(v)=0$ on the projective boundary in question,
and the first inertia equation gives $\sum_i m_i q_i\cdot v_i=0$.
The argument for the Wronskian bound applies to arbitrary signs
and complex initial distances since every $p_e(0)\ne0$.
It makes the signed potential of the free line $q+tv$
constant and equal to $U\ne0$.

Use circular coordinates $q_i^\pm=q_{ix}\pm{\rm i}q_{iy}$,
with the same notation for velocities. Each edge polynomial
$p_{ij}$ is the product of the two affine differences of
these coordinates along the free line. It is constant
exactly when $v_i=v_j$. Taking the constant potential
identity to infinity shows that some edge is constant,
since each nonconstant inverse square root tends to zero.
Partition the labels by equality of velocities. If there is
one cluster then centering gives $v=0$. Otherwise the cluster
sizes are $3+1$, $2+2$, or $2+1+1$.

Every nonconstant edge must share its multiset of roots
with another edge. For a linear or squarefree quadratic
polynomial, the square class in $\mathbb C(t)$ determines
that multiset. A class having a single term cannot cancel
in the constant potential identity by the square-class
argument. For a double-root quadratic, the corresponding
reciprocal length is rational and has a simple pole at
the double root. The linear independence of distinct
square classes separates the rational terms, among which
each such pole must cancel with another pole at the same
root. This proves the root-multiplicity assertion for all
nonconstant edges.

For two clusters, $N(v)=0$ makes the relative velocity
isotropic. Indeed, writing the two cluster masses as
$m,n$, centering gives $N(v)=mn(v_A-v_B)\cdot(v_A-v_B)/(m+n)$.
Only one circular velocity difference can be nonzero.
Call that coordinate the drifting coordinate. The intercluster
edge polynomials are linear. In a fixed cluster the
initial drifting coordinates are pairwise distinct and
their differences stay fixed. Thus the intercluster edges
at any one root form a matching. This excludes $3+1$.
For $2+2$ the two possible matchings must both occur.
Labeling the first cluster $1,2$ and the second $3,4$,
and taking the drifting coordinate to be the plus
coordinate, the equal roots give
\[
 q_1^+-q_3^+=q_2^+-q_4^+,\qquad
 q_1^+-q_4^+=q_2^+-q_3^+.
\]
These imply $q_3^+=q_4^+$, contradicting $p_{34}(0)\ne0$.

For $2+1+1$, denote the binary by $1,2$ and the
singletons by $3,4$. If all velocities drift in just one
circular coordinate, the five nonconstant edges are
linear. At each root time equality of the drifting
coordinates partitions the labels, with $1$ and $2$ in
distinct parts. The edges at that root are all pairs within
the parts, and at most three edges occur. Since each root
has at least two edges, one root must have three edges and
the other two. The three edges must form a triangle on both
singletons and one binary label. The other two edges join the
remaining binary label to both singletons. They could only
have a common root at the same time as the singleton edge,
which already has its unique root in the triangle.

It remains to consider $2+1+1$ with both circular velocity
columns nonzero. Collapse the binary to its mass center,
giving three centered cluster positions $Q_A,Q_B,Q_C$ and
velocities $V_A,V_B,V_C$ with weights $m_1+m_2,m_3,m_4$.
Denote the weighted bilinear pairing by $\langle\,,\,\rangle$.
It is nondegenerate on the two-dimensional centered label space.
The kinetic, inertia, and angular equations give
\[
 \langle V^+,V^-\rangle
 =\langle Q^+,V^-\rangle
 =\langle Q^-,V^+\rangle=0 .
\]
Consequently $Q^+=aV^+$ and $Q^-=bV^-$ for some
$a,b\in\mathbb C$. The offsets of the binary bodies from
$Q_A$ are $h,-kh$, where $k=m_1/m_2>0$ and $h^+h^-\ne0$.
Both circular components of the singleton velocity difference
are nonzero since their initial distance is nonzero. The edge
$34$ has roots $-a,-b$, whereas for $j=B,C$ the edges from
the binary have factors
\[
 \big((t+a)\ell_j^+ + c h^+\big)
 \big((t+b)\ell_j^- + c h^-\big),\qquad
 \ell_j^\pm=V_A^\pm-V_j^\pm,\quad c\in\{1,-k\}.
\]
Their plus factors never vanish at $-a$, and their minus
factors never vanish at $-b$. If $a=b$, the double root
of $34$ cannot be shared. If $a\ne b$, sharing the two
roots requires swapping the factors' roots, hence
\[
 (\ell_j^+,\ell_j^-)=cD,\qquad
 D=\big(h^+/(b-a),-h^-/(b-a)\big).
\]
If both singleton differences were real multiples of $D$,
centering would make all three cluster velocities real
multiples $\lambda_j D$. Their kinetic form would be
$D^+D^-\sum_j M_j\lambda_j^2\ne0$ by the positive cluster
masses $M_j$ and the nonzero circular components of $D$.
Consequently only one singleton can supply a matching edge,
and at most one edge to it can match. The group containing
$34$ has exactly two edges.

The other three edges must form another single group, so
the two edges to the remaining singleton must have equal
roots with multiplicities. If one circular component of
its relative velocity vanishes, their linear polynomials
have different roots. If neither vanishes, equal roots
and equal leading coefficients make the polynomials
identical. Their difference divided by $1+k$ is
\[
 h^+\ell_j^-(t+b)+h^-\ell_j^+(t+a)+(1-k)h^+h^- .
\]
Vanishing of the two coefficients gives $\ell_j=(1-k)D$,
so both singleton differences would be real multiples of
$D$, again contradicting $N(v)=0$.
This exhausts the velocity partitions and rules out
a nonzero zero-kinetic projective direction.

The projective inertia and angular incidence is closed over
the stated open complex shape chart. Each positive-dimensional
projective fiber would meet $N=0$, so the projection has
finite fibers. It is projective and therefore finite
by the proper finite-fiber criterion
(\href{https://stacks.math.columbia.edu/tag/02LS}{Stacks Project,
Tag 02LS}). Restoring the affine virial scale is finite as
well. In any projective velocity chart $v_i=1$, solve
$\lambda^2=U/N(v)$ and set the affine velocity to $\lambda v$.
In particular complex velocities cannot escape to infinity
over a compact subset of the open chart at fixed $J$.
This leaves the shape boundary, where a distance or $U$
vanishes or the shape coordinates diverge, for a separate
analysis.

\paragraph{Scope of the finite-order calculation.}
The exceptional shape set of the explicit analytic minors remains
unclassified. The rectangle and rhombus subfamilies have separate
exact calculations. The full equal-mass argument uses the dimension
and boundary results in Theorem~\ref{thm:equal-planar-four}. The global
unequal-mass problem remains open.

\paragraph{Literature and priority.}
Derivative constraints and algebraic elimination already occur in
Moeckel's three body proof~\cite{moeckel}. Schmah and Stoica study
related constraints through generic vector fields and potentials
using jet transversality~\cite{schmah}. Their genericity statements do
not by themselves certify this fixed Newtonian rectangle calculation.
The present computations make no claim of priority. A focused source
search is not a complete literature review.

\newpage
\section{A structural search inside the exceptional set}

A zero of the chosen analytic minor is not by itself a physical
candidate. It can arise from a singular pivot, a particular selection
of columns, or a genuine surviving derivative constraint. We now
investigate a family for which the initial linear constraints genuinely
lose rank, independently of the choice of pivot.

Place three unit masses at the equilateral triangle
\[
 q_1=(1,0),\quad q_2=(-1/2,\sqrt3/2),\quad
 q_3=(-1/2,-\sqrt3/2),
\]
and put a mass \(\mu>0\) at \(q_4=0\). This is a central
configuration with \(\ddot q_i=-\lambda q_i\),
\(\lambda=\mu+1/\sqrt3\). Before reducing velocities,
\(I'''=-\lambda I'\), so the constraint matrix has rank one and
every two column pivot vanishes. Thus this entire family lies in
\(\Phi=0\).

Every centered velocity consists of a linear map on the three outer
positions plus a common mean. The condition \(I'=0\) removes its
trace, leaving all five remaining components in
\[
 v_i=\begin{pmatrix}a&t-\omega\\t+\omega&-a\end{pmatrix}q_i+(p,q),
 \quad i=1,2,3,\qquad
 v_4=-\frac3\mu(p,q).
\]
The second derivative is
\[
 I''=6\left[a^2+t^2+\omega^2+
             \left(1+\frac3\mu\right)(p^2+q^2)-\lambda\right].
\]
Exact pair differentiation gives
\[
 I^{(4)}+\lambda I''=
 A(a^2+t^2)+B(p^2+q^2)+2C(ap-tq),
\]
where
\[
 A=3(3\mu+\sqrt3),\quad
 B=\frac{(\mu+3)(9\mu+9+2\sqrt3)}\mu,\quad C=9(\mu+3).
\]
In particular,
\[
 AB-C^2=(162-45\sqrt3)\frac{\mu+3}{\mu}(\mu_* -\mu),
 \qquad \mu_* =\frac{81+64\sqrt3}{249}.
\]
Completing two squares shows that for \(0<\mu<\mu_*\), the first
four inertia conditions force \(a=t=p=q=0\) and
\(\omega^2=\lambda\). These data determine circular rigid rotation.
The assertion permits every centered initial planar velocity.

At \(\mu=\mu_*\), the fourth derivative form is semidefinite.
Its kernel is \(a=-Cp/A\), \(t=Cq/A\). Within this kernel the
fifth derivative is a nonzero constant times
\(p(p^2-3q^2)\). A triangle rotation sends each remaining nonzero
mean velocity direction to \(p=0\), \(q\ne0\). Set
\(r=\omega/q\) and use the second derivative to solve for \(q^2\).
The sixth derivative then requires a real zero of a monic quadratic
whose discriminant is
\[
 \frac{71827454494}{22667121}
 -\frac{13857675767\sqrt3}{7555707}<0.
\]
The rational bounds \(433/250<\sqrt3<1733/1000\) certify this sign.
Consequently the first six conditions force rigid rotation throughout
the closed mass range \(0<\mu\le\mu_*\), approximately
\(0<\mu\le0.7705\). The exact identities and all endpoint cases
are recorded in \path{central_triangle_exception_certificate.json}.

\paragraph{Equal masses and longer surviving velocities.}
Four equal masses have \(\mu=1>\mu_*\); the fourth derivative form
then has both signs. The unrestricted calculation retains five velocity
variables through order ten. Rigid rotations remain exact controls at
every computed order. The unrestricted exact exclusion below is
complete through order eight.

There is a useful reversing symmetry sector \(a=p=0\). All odd
inertia derivatives through order nine vanish identically in this
sector. If \(q=0\), the fourth condition forces \(t=0\), leaving rigid
rotation. Otherwise put \(\kappa=t/q\), \(r=\omega/q\). The second
and fourth conditions become
\[
 q^2=\frac{1+1/\sqrt3}{r^2+\kappa^2+4},\qquad
 (9+3\sqrt3)\kappa^2-72\kappa+72+8\sqrt3=0.
\]
After substitution, the sixth, eighth and tenth numerator degrees in
\(r\) are two, four and six. The sixth and eighth resultant has
degree six in \(\kappa\) and is coprime to the fourth condition over
\(\mathbb Q(\sqrt3)\). A saved exact polynomial Bezout identity
therefore excludes every nonrigid velocity in this sector by order eight.

This exclusion has exact lower order controls. At
\(\kappa=10-14\sqrt3/3\), the sixth numerator has two real roots in
\(r\). They define real nonrigid velocities satisfying every condition
through order seven. Choosing the positive value of \(q\) gives
\begin{center}
\begin{tabular}{rrrr}
\(t\)&\(\omega\)&\(q\)&\(I^{(8)}\)\\\hline
0.538066&$-0.986276$&0.280667&11604.5\\
0.805959&$-0.469909$&0.420406&22790.5
\end{tabular}
\end{center}
These decimal values illustrate exact algebraic constructions in
\path{central_triangle_reversing_certificate.json}. The eighth
condition excludes both controls. They are finite derivative survivors,
not constant inertia motions.

\paragraph{Unrestricted exact exclusion.}
The source \texttt{central\_triangle\_search.py} exports the exact
unrestricted ideal to Singular. A nonrigid real velocity must have
\((p,q)\ne0\), because the fourth identity is positive in \(a,t\)
when \(p=q=0\). A triangle rotation can make \(p\ne0\). Substitute
\(a=up\), \(t=vp\), \(q=rp\), reduce the higher derivatives by the
second condition, and divide them by \(p^2\). The resulting system
also retains the boundary \(p=0\). Two exact standard basis algorithms
in Singular, applied through order eight over
\(\mathbb Q(\sqrt3)\), returned the same basis
\begin{gather*}
 p,\qquad 3\omega^2-3-\sqrt3,\qquad r^2+1,\\
 vr-u,\qquad ur+v,\qquad u^2+v^2.
\end{gather*}
The positive polynomial \(r^2+1\) excludes every real zero of the
transformed ideal. Hence every centered real velocity satisfying the
first eight inertia conditions at this equal mass geometry is a
circular rigid rotation. A separate exact computation through order
ten returned the same basis. The real controls through order seven
show that the order eight cutoff is sharp for this geometry.

The completed exact inputs and outputs are saved in \path{audit/}.
The source \path{central_triangle_global.py} checks their provenance,
independent polynomial consistency, and rigid controls. It supports
full exact replay with \texttt{--recompute}. The result uses exact
characteristic zero basis computations with reproducible inputs.

\paragraph{A real mean velocity frame and an explicit witness.}
For a nonzero real mean velocity write
\(p=\rho\cos\theta\), \(q=\rho\sin\theta\), with \(\rho>0\), and set
\[
 a=\rho(X\cos\theta+Y\sin\theta),\qquad
 t=\rho(Y\cos\theta-X\sin\theta),
 \qquad b=\rho\cos3\theta,\quad c=\rho\sin3\theta.
\]
The triangle symmetry permits exact Fourier reduction to polynomials
in \(X,Y,b,c,\omega,\mu\), with \(b^2+c^2=\rho^2\).
The fourth condition becomes
\[
 A(X^2+Y^2)+2CX+B=0.
\]
Reduction by the second condition and division of the higher
conditions only by \(\rho^2>0\) give six polynomial generators
\(F_2,F_4,F_5,F_6,F_7,F_8\). Every real nonrigid velocity maps to
a zero of these generators. This includes vertical mean velocities;
there is no division by \(p\). The zero mean case is already rigid.

At \(\mu=1\), a separate exact calculation gives the unit ideal in
this frame. Six explicit multiplier polynomials \(U_j\) are saved in
\path{audit/central_triangle_frame_mu_one_identity.json.gz}, satisfying
\[
 U_2F_2+U_4F_4+U_5F_5+U_6F_6+U_7F_7+U_8F_8=1
 \quad\hbox{over }\mathbb Q(\sqrt3).
\]
The verifier \path{central_triangle_frame_audit.py} reconstructs the
generators and checks this identity by rational polynomial arithmetic,
reducing only by \(h^2=3\). It does not invoke Singular. This supplies
an explicit arithmetic witness for the equal mass case. It has not
been formalized in Lean.

\paragraph{Symbolic mass diagnostics.}
Exact equations over \(\mathbb Q(\sqrt3)(\mu)\) are now generated
through order ten. The polynomial exporter clears only powers of
\(\mu\) and nonzero constants. Thus no positive mass is discarded
in preparing the symbolic input. Independent specialization checks
use \(\mu=4/5,3/2,2\).

A modular sweep at twelve rational mass ratios above \(\mu_*\)
finds the order eight \(r^2+1\) obstruction in every sampled case.
These computations are diagnostic only. In the real frame, a completed
calculation modulo 101 with \(\mu\) retained as a polynomial variable
gives a mass eliminator of degree 185 at order eight. Reducing the
ninth and tenth conditions by this basis and continuing incrementally
reduces the possible mass factor to
\[
 (\mu+3)(\mu+34h),\qquad h^2=3\quad\hbox{in characteristic }101.
\]
Here \(34=1/3\) in the finite coefficient field. A direct calculation
modulo 103 returns the same factor, with \(1/3=-34\). This suggests an
exact multiplier identity. The modular continuation and its inputs are recorded in
\path{central_triangle_mass_elimination.json}.

\paragraph{Exact exclusion for every positive central mass.}
Write \(h=\sqrt3\). On \(Yb\ne0\), set \(u=Yc/b\). Orders two, four,
and five determine \(b^2,Y^2,Y\omega/b\) in terms of \(X,u,\mu\),
with nonvanishing denominators on the real chart. The reduced order-six
condition is quadratic in \(u\). Its resultants with the reduced
conditions of orders seven through nine give polynomials \(P_7,P_8,P_9\)
in \(X,\mu\) after removal of factors that are nonzero on this chart.
Put \(E_j=\operatorname{Res}_X(P_7,P_j)\) for \(j=8,9\). The verifier
reconstructs these polynomials over \(\mathbb Z[h]/(h^2-3)\) from split
primes. A bound from the Sylvester determinant fixes every integer
coefficient once the Chinese remainder modulus exceeds twice the bound.

Let \(M(\mu)\) be the primitive rational norm of the mass polynomial
obtained from orders four and five on \(Y=0,b\ne0\). The primitive
gcd of the rational norms of \(E_8,E_9\) is
\[
 \mu^{296}(3\mu^2-1)^{231}
 (2359296\mu^4-1843200\mu^2+390625)M(\mu)^6.
\]
The quartic is strictly positive, and \(\mu=h/3\) lies below the
fourth-order threshold \(\mu_*\). The sole positive root of \(M\) is
near \(2.604239931\). Specializing at this algebraic mass gives a gcd of
\(P_7,P_8\) in \(X\) that divides the numerator of \(Y^2\). This
excludes the main chart.

On \(Y=0,b\ne0\), rational bounds at the same mass certify a positive
definite sixth-order form after use of order two. On \(b=0,Y\ne0\),
orders six through eight project to \(\mu=h/3\) among positive masses,
where the specialized saturated ideal is the unit ideal. On
\(b=Y=0\), the resultants from orders four, six, eight and ten have
no common positive mass. The scripts \path{central_triangle_frame_reduce.py}
and \path{central_triangle_frame_projection.py} replay these checks.

For zero mean velocity, the fourth condition forces \(a=t=0\) since
\(A>0\), and the second gives \(\omega^2=\mu+1/\sqrt3\). Thus every
centered real planar velocity satisfying the first ten inertia conditions
gives circular rigid rotation at this geometry, for every \(\mu>0\).
The global classification of \(\Phi=0\) remains open.

\section{Rigidity at every equal-mass central configuration}
\label{sec:equal-central}

For four equal positive masses at any planar central configuration, the
first nine inertia derivatives force a relative equilibrium. The square
and the equilateral triangle with a central mass are handled above. We
give exact certificates for the remaining concave isosceles configuration
in Albouy's classification and for the collinear configuration~\cite{albouy-symmetry,albouy,moulton}.
All the velocity calculations use unit masses, which is equivalent to
rescaling time for a common positive mass.

\paragraph{Homogeneous velocity equations.}
Write \(q=(q_i)\) for the centered central configuration, so
\(\nabla U(q)=-\lambda q\) and \(U(q)=\lambda I(q)\). Let \(J\) be rotation
through \(\pi/2\) on each planar vector. The constraint \(I'=0\) makes
the centered velocity perpendicular to \(q\). The third derivative
is then redundant since \(I'''=-\lambda I'\). Write
\(v=\omega Jq+\eta\), with \(\eta\) in the four-dimensional centered
subspace orthogonal to \(q,Jq\). Let \(F_{n,j}\) be the homogeneous part of
velocity degree \(j\) in the ordinary Taylor coefficient of order \(n-2\)
of \(U(q(\tau))\). The force recurrence gives \(j\le n-2\) and
\(j\equiv n\pmod 2\). The constraint \(I''=0\) is \(B=1\), where
\(B=\sum_i|v_i|^2/U(q)\). The homogeneous equations are
\[
 H_n(\eta,\omega)=\sum_j F_{n,j}(\eta,\omega)B^{(n-2-j)/2},
 \qquad 4\le n\le 9.
\]
On \(B=1\), these are the inertia equations divided by \(2(n-2)!\).

Every \(H_n\) has shape-velocity degree at least two. To see this,
linearize about the circular solution of angular speed
\(\omega_0=\sqrt\lambda\). If \(y\) is the position variation in its
rotating frame, then
\[
 \ddot y+2\omega_0 J\dot y-\omega_0^2 y=D^2U(q)y.
\]
Euler homogeneity and rotational equivariance give
\(D^2U(q)q=2\lambda q\) and \(D^2U(q)Jq=-\lambda Jq\), respectively.
Both \(J\) and the symmetric Hessian preserve the orthogonal complement
of \(q,Jq\). Initial variation \((y,\dot y)=(0,\eta)\) therefore gives
zero first variation of inertia at all times. At \(\omega=\omega_0\),
the change in \(B\) is quadratic in \(\eta\), so homogenization also
preserves the vanishing constant and linear terms. Homogeneity extends
this conclusion to all \(\omega\).

\paragraph{Geometry and residue fields.}
For the isosceles configuration use the centered points
\[
 ((t-2)/4,0),\quad ((t+2)/4,0),\quad (-t/4,z/2),\quad (-t/4,-z/2).
\]
Albouy's equations reduce to \(R(z,t)=R(z,-t)=0\), where
\[
 R(z,t)=\big[(t-2)(t+1)+(2+t)z^3\big]^2
          \big[z^2+(1-t)^2\big]^3-64z^6t^4.
\]
The resultant of the even part and the odd part divided by \(t\),
viewed as polynomials in \(t^2\), gives an irreducible factor of degree
37 for \(z\). Its physical root is in \((1.714000,1.714001)\). The linear
subresultant determines \(t^2\) in \(\mathbb Q(z)\). Rational root
isolation gives \(t\in(2.114748,2.114750)\) and verifies the signs of both
inverse cubes recovered from the squared equations. At the simple
residue root \(z=94\pmod{103}\), \(t^2\) reduces to the nonsquare 40.
Hensel lifting into \(\mathbb Q_{103}\) then proves that adjoining
\(t\) doubles the coefficient-field degree. The matrix calculation uses
the separate residue \((z,t)=(33,45)\pmod{107}\). All denominators in the
force law, velocity basis, and energy ratio are units at that residue.

For the collinear configuration use \((-1,-s,s,1)\) on the horizontal
axis. At fixed \(\lambda>0\), the function \(U+\lambda I/2\) is strictly
convex on the ordered collinear chamber. Rescaling any central
configuration to the same \(\lambda\) proves uniqueness, and reflection
with label reversal proves the displayed symmetry. Equating the
outer and inner force ratios gives
\[
 s^7+6s^5-s^4+25s^3+2s^2-1=0,\qquad 37/117<s<31/98.
\]
The polynomial is irreducible, and \(s=30\pmod{101}\) is a simple root
where all necessary denominators are units.

\paragraph{Characteristic-zero rank lift.}
Use the degree-11 matrix of monomial multiples of \(H_4,\ldots,H_9\).
Its 1365 rows are the monomials in the four shape-velocity coordinates
and \(\omega\). Every column has zero projection to shape degrees zero
and one, a space of dimension five. At the isosceles configuration the
ten quadratic shape terms receive contributions from at most six
quadratic forms, one per equation multiplied by a power of \(\omega\).
The span therefore has codimension at least \(5+10-6=9\).

For the collinear shape basis take the two horizontal vectors
\((s,-1,1,-s)\), \((1,-1,-1,1)\) and their rotations by \(J\), with
coordinates \((a,b,c,d)\) in that order. Central inversion with label
reversal changes the sign of \(b,d\) and fixes \(a,c,\omega\).
Reflection across the line changes the sign of \(c,d,\omega\).
Consequently the quadratic shapes accompanying odd inertia orders
are in the span of \(ac,bd\). The three even orders supply at most
three further quadratics. The degree-11 span has codimension at least
\(5+10-5=10\).

The exact finite-field ranks are
\[
\begin{array}{lrrrr}
\text{Configuration} & \text{Prime} & \text{Rows} & \text{Rank} &
    \text{Codimension}\\
\hline
\text{Concave isosceles} & 107 & 1365 & 1356 & 9\\
\text{Collinear} & 101 & 1365 & 1355 & 10
\end{array}
\]
The residue maps act on the subrings generated by the algebraic
coordinates and the required inverses. A nonzero minor in a residue
field is a nonzero minor in characteristic zero, so the ranks meet
the characteristic-zero upper bounds as well. In each case the column
space is contained in a subspace of the indicated codimension that
contains every monomial of shape degree at least three. Equality of
dimensions makes this containment an equality. In particular each
eleventh power of a shape coordinate belongs to the homogeneous ideal.
Their vanishing forces \(\eta=0\), and \(B=1\) gives
\(\omega^2=\lambda\). The verifier \path{central_equal_mass.py}
reconstructs the geometry, checks the potential and inertia jets via
their Taylor recurrences, and computes the finite-field ranks.

By uniqueness of Newtonian evolution, a constant-inertia solution
through any of these central configurations is a relative equilibrium.
At any point of the general shape chart, a hypothetical nonrigid
constant-inertia solution of four equal masses must therefore lie in
the noncentral part of the exceptional set. The two initial velocity
constraints pair the centered velocity with position and acceleration in
the mass inner product. They are independent precisely at the noncentral
configurations.

\section{Neighborhoods of the remaining central configurations}
\label{sec:central-neighborhoods}

For four equal masses the following derivative orders suffice in open
shape neighborhoods, allowing all centered planar velocities.
\[
\begin{array}{lc}
\hline
\text{Central configuration} & \text{Sufficient derivative order nearby}\\
\hline
\text{Square} & 6\\
\text{Collinear} & 11\\
\text{Concave isosceles kite} & 12\\
\text{Equilateral triangle with center} & 16\\
\hline
\end{array}
\]
We use the normalization and linearization in
Section~\ref{sec:square-neighborhood} with \(4\) replaced by the inertia
\(I_*\) of the chosen central configuration. Write \(\mathcal U=U\sqrt{I/I_*}\)
and use \(\tau=\sqrt\lambda t\) at the positively rotating equilibrium.
If nearby shapes pass the inertia conditions through order \(N\ge9\),
the kinetic constraint bounds their velocities, and any limiting
velocity at the central shape is circular by Section~\ref{sec:equal-central}.
After time reversal if needed, the normalized states therefore approach
the positively rotating equilibrium. On \(I'=I''=0\), the scale and
radial velocity are fixed, and the angular momentum deviation is
quadratic in the shape displacement and its velocity. The first
\(N-2\) derivatives of \(\mathcal U\) vanish at such states. Their
quadratic parts are obtained from the linearized shape flow. If these
forms have no common nonzero real zero, the same holds locally for the
nonlinear derivatives. Indeed, dividing by the squared perturbation
norm along any contrary sequence gives a nonzero direction on the
unit sphere that solves the quadratic equations.

\paragraph{Collinear and concave isosceles shapes.}
Use the two shape directions and their common right-angle rotations
from Section~\ref{sec:equal-central}. Let \(G\) be their Gram matrix and
\(H\) the bilinear shape Hessian in that basis. The lower left block of
the dimensionless shape linearization is \(G^{-1}H/\lambda\) and the
lower right block is \(-2J_E\). Generate the quadratic forms by the
recurrence \(B_{j+1}=A^{\mathsf T}B_j+B_j A\) with
\(B_0=\operatorname{diag}(H,0_4)\). We use the first nine forms for the
collinear configuration and the first ten for the concave kite. The
columns obtained by multiplying these forms by all homogeneous monomials
of degree three have full row rank on the 792 monomials of degree five
in eight variables. The certificates are
\[
\begin{array}{lrrrr}
\text{Configuration} & \text{Prime} & \text{Rows} & \text{Columns} &
     \text{Selected minor}\\
\text{Collinear} & 101 & 792 & 1080 & 46\\
\text{Concave isosceles kite} & 107 & 792 & 1200 & 3
\end{array}
\]
where the selected minors are given in the residue fields. The
same residue maps as in Section~\ref{sec:equal-central} apply to the
Hessian entries and the inverses of the metric and \(\lambda\).
A nonzero minor lifts to characteristic zero, so the equations force
every fifth power of a coordinate to vanish. This proves the two
claimed neighborhood exclusions. The verifier
\path{central_neighborhoods.py} reconstructs the Hessians, matrices
and minors from the geometries.

\paragraph{The centered equilateral triangle.}
Here the circular modes of the linearized flow can have constant
quadratic potential. We use a cubic calculation to exclude their
continuation with constant inertia.
Put \(h=\sqrt3\) and \(\lambda=1+1/h\). The action of rotating by a
third of a turn and cyclically permuting the outer labels fixes the
configuration and splits the complex shape space into two conjugate
eigenspaces \(E_+\) and \(E_-\). The coordinates on \(E_+\) are \((a,p)\).
On an outer position \(q_i\) their displacement is
\[
 a\begin{pmatrix}1&i\\i&-1\end{pmatrix}q_i+p(1,-i)^{\mathsf T},
\]
and the central displacement is \(-3p(1,-i)^{\mathsf T}\).
The two coordinates have common rotation operators \(-i\) and \(+i\),
respectively. Both have the same cyclic character \(e^{2\pi i/3}\).
The pairing of \(E_+\) with \(E_-\) is twice the real coordinate metric
\(G_0=\operatorname{diag}(3,12)\) for the inner product and twice
\[
 H_0=\begin{pmatrix}(9+3h)/2&18\\18&36+4h\end{pmatrix}
\]
for the Hessian of \(\mathcal U\). The entries follow from the fourth
derivative formula for the centered triangle.

Let \(K=G_0^{-1}H_0/\lambda\). A mode with exponent \(ie\) in \(E_+\)
has position vector \(u(e)=(K_{12},-e^2+2e-K_{11})^{\mathsf T}\), with
\[
 M(e)=\operatorname{diag}(-e^2+2e,-e^2-2e)-K,\qquad
 R(e)=\det M(e)=e^4+(3/2-h)e^2+(-5+2h)e-21+12h.
\]
The four roots \(e_i\) are simple. The twelve ordered nonzero differences
\(e_i-e_j\) are distinct and \(u(e_i)^{\mathsf T}H_0u(e_j)\ne0\) for
\(i\ne j\), as verified below. Since \(\mathcal U\) is cyclically
invariant, its quadratic term pairs only opposite cyclic characters.
For a real linearized solution, expand the \(E_+\) component in the four
modes with coefficients \(b_i\), and take the conjugate in \(E_-\).
The coefficient at frequency \(i(e_i-\overline{e_j})\) is a nonzero
multiple of \(b_i\overline{b_j}\) whenever \(e_i\ne\overline{e_j}\).
Distinct frequencies can be separated by the first twelve derivatives
of the quadratic potential, by the Vandermonde determinant. If those
derivatives vanish, taking \(i=j\) first removes every nonreal root's
coefficient. Then the mixed terms permit at most one real root's
coefficient to be nonzero. A surviving direction is therefore a
single real oscillation with exponent \(ie\), for \(e\) real and nonzero.

To test the cubic term, let \(X\) be differentiation along Newtonian
motion in the uniformly rotating frame with time \(\tau\). Set
\[
 P(s)=s\prod_{i\ne j}\bigl(s-i(e_i-e_j)\bigr).
\]
This is a real polynomial of degree thirteen. The observable
\(P(X)\mathcal U\) has zero constant, linear and quadratic terms at the
circular equilibrium. Its quadratic term vanishes by the frequency
calculation, since the linear shape equations decouple from scale and
rotation. On a surviving real oscillation with amplitude \(b\), its
cubic term is
\[
 2\operatorname{Re}\bigl(P(3ie)C(e)b^3\bigr).
\]
Only the pure cubes and their conjugates can occur by cyclic invariance.
The coefficient \(C(e)\) includes the second-order response of the
motion. On \(E_+\) the cubic of the normalized potential is
\[
 F_3(a,p)=\tfrac{-15+5h}{2}a^3-18a^2p-72ap^2-480p^3.
\]
This follows by expanding the six pair potentials. Starting with the
one-sided complex mode \(u(e)e^{ie\tau}\), the second-order force has
the opposite cyclic character and exponent \(2ie\). Its position
response \(w\) is therefore given by
\[
 M(-2e)w=(2\lambda G_0)^{-1}\nabla F_3(u(e)),
 \qquad C(e)=F_3(u(e))+2u(e)^{\mathsf T}H_0 w.
\]
The pairing \(2G_0\) gives the force on the opposite cyclic eigenspace.
The second term in \(C(e)\) is the cross term of the quadratic potential
between the first and second harmonics. This computation can use the
formal trajectory through order two in the amplitude, since the
potential has zero linear part and third-order corrections to the
trajectory contribute only at fourth order or higher. Since
\(P(X)\mathcal U\) also has zero quadratic part, its cubic term is
independent of the choice of second-order correction to the initial
state.

All required nonvanishing tests are certified modulo 337 with
\(h\mapsto292\). The quartic splits at the distinct roots
\((19,132,257,266)\). Their ordered differences are distinct and nonzero.
For each residue root, \(-2e\) misses the roots and \(3e\) misses zero and
the ordered differences. Thus \(M(-2e)\) is invertible and \(P(3ie)\ne0\)
in characteristic zero. The six off-diagonal Hessian pairings for
lexicographically ordered distinct root pairs reduce to
\((205,61,113,209,230,259)\). In the displayed root order the numerators
\(\det M(-2e)C(e)\) reduce to \((85,132,321,182)\). Each condition lifts
because the simple residue roots of \(h^2-3\) and of the quartic lift
in the 337-adic field. All four characteristic-zero quartic roots
therefore have distinct reductions in one embedding.

The first sixteen inertia derivatives force both \(P(X)\mathcal U\)
and \(XP(X)\mathcal U\) to vanish. Divide these two equations by the
cubed perturbation norm along a hypothetical sequence of nearby
nonrigid states. The limiting direction must be one of the single
oscillations identified by the quadratic equations. The two cubic
equations give the real parts of \(P(3ie)C(e)b^3\) and of the same
quantity multiplied by \(3ie\). Since \(e\) is real and nonzero, they
force \(b=0\), contradicting the nonzero limiting direction. This
completes the local result at the centered equilateral triangle.

\section{Central neighborhoods for masses close to equality}
\label{sec:near-equal-centrals}

For positive masses sufficiently close to $(1,1,1,1)$, all central
configurations have shape neighborhoods in which the first forty
inertia derivatives force a relative equilibrium. The orders six,
eleven and twelve still suffice on the continuations of the square,
collinear shape and concave kite, respectively. The mass and shape
neighborhoods here are qualitative.

\paragraph{Continuation of the central shapes.}
In a centered, rotation-fixed shape slice at fixed inertia, the
central shapes are the critical points of the normalized potential
$\mathcal U$. At equal masses, the square shape Hessian is positive
definite. The collinear and concave kite Hessians are invertible by
the quadratic rank certificates. A null vector $x$ of either
Hessian would give a stationary linearized solution $(x,0)$ on which
every quadratic generator vanishes. At the equilateral triangle
with a central body, invertibility follows from the nonzero
constant term of the cyclic quartic. The implicit function theorem
in the mass-dependent shape slices therefore continues all four
types, with the corresponding labelings, as isolated critical
points. The slices and their coordinates can be chosen smoothly
in the masses by centering in the mass inner product, normalizing
the inertia, and fixing the rotation locally.

These continuations contain all central configurations for masses
near equality. Indeed, assume $a\le m_i\le b$ with $a>0$, normalize
to $I=1$, and write $d$ for the shortest separation. The projection
used in Section~\ref{sec:angular-gap}, now with the mass inner product,
gives
\[
 -\sum_i m_i\phi_i\cdot F_i\ge a^2/d,\qquad
 \|\phi\|_m\le\sqrt b\,d,\qquad
 \|F\|_m\ge \frac{a^2}{\sqrt b\,d^2}.
\]
The first inequality uses the closest pair and nonnegative
contributions from every other pair. Yet a central force satisfies
$\|F\|_m=U\le6b^2/d$ at $I=1$. Thus $d\ge a^2/(6b^{5/2})$,
uniformly for masses in the given bounds. Any sequence of central
shapes with masses tending to equality has a collision-free limit
after a subsequence, and its limit is an equal-mass central shape.
Local uniqueness from the implicit function theorem then places
the sequence on the continued branches.

\paragraph{Uniform Taylor expansion on the continued branches.}
Consider a sequence of states with masses tending to equality and
shape tending to one of the equal-mass central shapes. Suppose the
states pass the indicated derivative test. After normalizing the
inertia, velocities are bounded by the virial condition. Any limiting
velocity is circular by the pointwise tests at that central shape,
using order four at the square and order nine at the other shapes.
We can take positive rotation by time reversal. Center local phase
coordinates at the continued circular equilibrium for each mass.
The radial coordinate and radial velocity are fixed,
and on the virial constraint the angular momentum deviation is
quadratic in the shape phase variables $\xi$. These are the
mass-weighted versions of the slice and estimate in
Section~\ref{sec:square-neighborhood}, whose constants can be taken
uniformly near each equal-mass equilibrium. In particular $\xi=0$
at a constrained state gives precisely circular motion.

Let $X_m$ denote differentiation in the rotating frame in time
scaled by the continued circular angular speed. The scaled shape
linearization, written $A_m$, acts on eight real phase coordinates.
It decouples from scale and rotation, since the mass force Hessian
and $J$ preserve the span of the equilibrium positions and their
rotation and preserve its orthogonal complement. The scale and
rotation invariance of $\mathcal U$ and its criticality imply that
its Hessian annihilates the two scale and rotation directions.
Each successive derivative of $\mathcal U$ has zero linear part
at the equilibrium. Its quadratic part is given by $A_m$ and the
smoothly varying shape Hessian. All positive derivatives through order
$N-2$ vanish if the first $N$ derivatives of $I$ vanish.
For the square, collinear shape and concave kite, dividing the
relevant equations by $\|\xi\|^2$ along a sequence of nonrigid states
would give a unit direction in the common zero set of the
equal-mass quadratic forms. The proved positivity or rank
certificates exclude that direction at the stated orders.

\paragraph{The continued triangle.}
Use the endomorphism $\mathcal L_m$ of the 36-dimensional space of
homogeneous quadratic forms in $\xi$, defined by
$\mathcal L_m f(\xi)=df(\xi)[A_m\xi]$. Set
\[
 \Psi_m(s)=s\det(s\,\mathrm{Id}-\mathcal L_m).
\]
This real polynomial varies smoothly in the masses. The observable
$\Psi_m(X_m)\mathcal U$ has zero constant and quadratic parts by
the factor $s$ and the Cayley--Hamilton identity. Its linear part
already vanishes. Consequently $\Psi_m(X_m)\mathcal U$ and
$X_m\Psi_m(X_m)\mathcal U$ both start at cubic order. They use positive
derivatives of $\mathcal U$ through order 38 and hence vanish on
states passing the inertia test through order forty.

At equal masses write $\Psi_*$ for this polynomial. The full
linear spectrum on shape phase space is $i e_j$ and $-i e_j$
for the four roots of the cyclic quartic of
Section~\ref{sec:central-neighborhoods}. The quadratic spectrum
consists of pair sums of these eight exponents, including
repeated indices. Thus the polynomial $P$ of the equal-mass proof
divides $\Psi_*$. The verifier \path{central_neighborhoods.py}
also checks that, modulo 337, none of the four triples $3e_j$
belongs to the pair sums of the eight signed residues. The
residue roots lift as in the cyclic calculation, so
$\Psi_*(3ie_j)\ne0$ in characteristic zero.

At a hypothetical sequence of nonrigid states near the continued
triangle, the first twelve potential derivative equations at
quadratic order constrain a limiting unit direction to a single
real oscillation of the equal-mass problem. Write it with exponent
$ie$ and nonzero amplitude $b$. On this oscillation the cubic
term of $\Psi_*(X_m)\mathcal U$ at equal masses is the term for
$P(X_m)\mathcal U$ acted on by the quotient polynomial evaluated
on the linear flow. Thus its value is
$2\operatorname{Re}(\Psi_*(3ie)C(e)b^3)$, with $C(e)$ from the
equal-mass calculation. The extra derivative multiplies the
complex amplitude by $3ie$. Divide the two vanishing
observables by $\|\xi\|^3$ and pass to the limit. Both resulting
real parts vanish. Since $e$ is nonzero and real and
$\Psi_*(3ie)C(e)\ne0$, this forces $b=0$, a contradiction.
The sequence argument proves an open mass and shape neighborhood
at each central type with the claimed order.

\section{A uniform normalized angular momentum gap}
\label{sec:angular-gap}

For four unit masses normalized to \(I=1\), let \(d\) be the shortest
pair distance and define \(\delta=1-L^2/(IU)\) on \(I''=0\). Write the
centered velocity as \(v=\omega Jq+\eta\), with
\(\omega=L/I\), \(\|\eta\|^2=U\delta\). The fourth inertia condition
implies the global inequality
\[
 1\le 6d+\sqrt{24\delta}.
\]
To prove it, project every position, measured from the midpoint of a
closest pair, onto the closed ball of radius \(d/2\). Write the projected
vectors as \(\phi_i\). Metric projection onto a ball is monotone, so
\((q_i-q_j)\cdot(\phi_i-\phi_j)\ge0\) for all pairs. The two points
of the closest pair are unchanged by this projection. Consequently
\(-\sum_i\phi_i\cdot f_i\ge1/d\) for the accelerations \(f_i\).
Since \(\sum_i|\phi_i|^2\le d^2\), it follows that \(\|f\|\ge d^{-2}\).

On \(I^{(4)}=0\), the pair Hessian of the potential gives
\(\|f\|^2=-D^2 U[v,v]\le\sum_{i<j}|v_i-v_j|^2/r_{ij}^3\), with
\(r_{ij}=|q_i-q_j|\) in this estimate. By the triangle inequality in
the pair norm and \(\sum_{i<j}|\eta_i-\eta_j|^2=4\|\eta\|^2\),
\[
 d^{-2}\le |\omega|\sqrt U+2d^{-3/2}\|\eta\|
 \le 6/d+\sqrt{24\delta}/d^2.
\]
Here \(U\le6/d\) and \(\omega^2\le U\) at \(I=1\). In particular
\(d\le1/12\) forces \(\delta\ge1/96\).

There is a single \(\delta_*>0\) such that every nonrigid equal-mass
state passing through order sixteen has \(\delta\ge\delta_*\).
Otherwise take a normalized sequence with \(\delta\to0\).
The distance estimate keeps it away from collision, and the virial
constraint bounds the velocities. A limit then has \(\eta=0\) and
passes the derivative tests. At that state \(I^{(4)}=0\) forces a
central configuration by the strictly positive pure spin coefficient
at every noncentral shape. The sequence eventually lies in one of the
proved central neighborhoods, where the same tests force circular
rotation. This is a contradiction. The gap statement applies in
particular to any hypothetical nonrigid constant-inertia orbit and
is invariant under common mass and length scaling.

The same force estimate bounds the denominator in the spin projection
of Section~\ref{sec:gram-flow} uniformly away from zero on the remaining
unit-inertia states. In fact \(\|f+Uq\|^2=\|f\|^2-U^2\) is at least
\(d^{-4}-36d^{-2}\). For \(d\le1/12\), this gives
\(\|f+Uq\|/U^2\ge\sqrt3/72\). For \(d\ge1/12\), shapes outside the
proved central neighborhoods form a compact set on which the same
ratio is positive.

For masses in a sufficiently small neighborhood of equality, there
is also a positive uniform lower bound on $\delta$ for nonrigid
states passing the first forty tests. With fixed bounds
$0<a\le m_i\le b$, the projection and pair norm estimates give, at
$I=1$,
\[
 \frac{a^2}{\sqrt b\,d^2}
 \le \|F\|_m
 \le U+\sqrt{\textstyle\sum_i m_i}\,d^{-3/2}\sqrt{U\delta}
 \le \frac{6b^2}{d}+\frac{\sqrt{24 b^3\delta}}{d^2}.
\]
The middle inequality follows on the fourth inertia condition
by the same Hessian argument, using
$\sum_{i<j} m_i m_j|\eta_i-\eta_j|^2=(\sum_i m_i)\|\eta\|_m^2$
for the centered residual velocity. If no such uniform bound
existed, take a sequence with masses tending to equality and
$\delta\to0$. The inequality bounds its shortest distance away
from zero. Its subsequential limit is pure rotation, which
forces a central configuration by the fourth condition. The
open neighborhoods of Section~\ref{sec:near-equal-centrals}
then force the sequence to be rigid, a contradiction.

\section{Trajectories with persistent spatial symmetry}
\label{sec:persistent-symmetry}

We first give a crossing bound that uses only the constant-inertia
hypothesis and positive masses. A constant-inertia solution is
complete in both time directions. Indeed \(U\) and \(T\) are constant,
the pair distances satisfy \(r_{ij}\ge m_i m_j/U\), and \(I,T\) bound
positions and velocities. Analyticity extends constant inertia from any
open time interval along the maximal collision-free solution.

\paragraph{A fixed half-plane cannot retain the same bodies.}
In the center of mass frame, let \(y_i\) be projection onto a fixed unit
normal. Suppose a nonempty group \(A\) satisfies \(y_i>0\) for \(i\in A\)
and \(y_j\le0\) for \(j\notin A\) throughout an interval. Write
\(B=\sum_{i\in A}m_i y_i>0\) and \(M=\sum_i m_i\). The center of mass
condition gives \(\sum_{j\notin A}m_jy_j=-B\). Internal forces cancel,
so with \(R\) an upper bound for all pair distances,
\[
 \ddot B=-\sum_{i\in A,\,j\notin A}\frac{m_i m_j(y_i-y_j)}{r_{ij}^3}
 \le -\frac{M}{R^3}B.
\]
For example, one may take \(R^2=I\max_{i<j}(m_i^{-1}+m_j^{-1})\).
Put \(\kappa=M/R^3\). The derivative of
\(\arctan(\dot B/(\sqrt\kappa B))\) is at most \(-\sqrt\kappa\).
Since the arctangent takes values in \((-\pi/2,\pi/2)\), such an interval
has length at most \(\pi\sqrt{R^3/M}\).

\paragraph{Reflection symmetry for arbitrary positive masses.}
Suppose a trajectory retains a mass-preserving reflection about a
possibly moving line over an interval. First let its label permutation
be fixed. The line passes through the center of
mass. Its angle \(\theta(t)\) can be chosen smoothly using the normal
through a reflected pair, or using a pair along the line if the bodies
are collinear. Write \(q_i=R_{\theta}x_i\) so the reflection acts in a
fixed line on the \(x_i\). The reflected pairs cancel the angular
momentum of the \(x_i,\dot x_i\) system. Hence \(L=I\dot\theta\), and
\(\omega=\dot\theta\) is constant when \(I\) is constant. The rotating
frame equations are
\[
 \ddot x_i+2\omega J\dot x_i-\omega^2 x_i
   =\frac{1}{m_i}\nabla_i U(x).
\]
Among these terms, only \(J\dot x_i\) changes sign under the combined
reflection and label permutation. Thus \(\omega\dot x_i=0\) for every
body. At \(\omega\ne0\) the shape is fixed in the rotating frame,
giving a relative equilibrium.

At \(\omega=0\) the reflection line is fixed. The phase state at any
interior instant is reflection-invariant, so uniqueness preserves the
same symmetry for the complete solution. Each off-axis body must stay
on its original side since reaching the axis would collide with its
reflected partner. This contradicts the half-plane crossing bound.
If all bodies lie on the fixed axis, the rightmost body stays rightmost
and has strictly negative axial acceleration bounded away from zero
by the upper distance bound \(R\). This contradicts bounded motion.
If the reflection permutation is initially allowed to vary, the
finitely many closed time sets specifying the permutation cover the
interval. One has nonempty interior, where the same argument applies.

\paragraph{Consequence for four equal masses.}
A nonidentity rotational symmetry of a four-body shape has order two,
three, or four. These are the antipodal parallelogram, centered equilateral
triangle, and square cases. A persistent symmetry of order two keeps
both opposite positions and opposite velocities antipodal, so
Section~\ref{sec:parallelogram-orbits} applies. The other two are central
configurations covered by Section~\ref{sec:equal-central}. Together
with the reflection argument this proves that a four-equal-mass
constant-inertia trajectory with persistent symmetry is rigid.

In fact a nonrigid candidate can have symmetric or collinear instants
only at isolated times. If such instants accumulate in a collision-free
interval, either the signed areas of all triangles of bodies vanish
identically, or a fixed nonidentity permutation preserves all six squared
pair distances identically. This follows from analyticity and finiteness
of the permutations. At a noncollinear point the permutation determines
a unique orthogonal symmetry and its orientation type is locally
constant. The preceding arguments then force rigid rotation.

\section{Rigidity under persistent rank loss}
\label{sec:persistent-rank-one}

\paragraph{Square classes for the positive potential.}
Let $F$ be a subfield of the meromorphic germs at a real time $t_0$
containing $\mathbb C$ and all the squared-distance germs $P_{ij}$.
Assume the $P_{ij}$ are regular and positive at $t_0$ and use their
positive analytic square roots. If the Newtonian potential of positive
masses is constant, every $P_{ij}$ is a square in $F$.

Group the $P_{ij}$ by their classes in $F^\times/F^{\times 2}$, and in
each class take one representative $P$. For that group the positive
analytic roots satisfy $\sqrt{P_{ij}}=s_{ij}\sqrt P$ with $s_{ij}\in F$,
choosing the sign of the square root of $P_{ij}/P$ to be positive at
$t_0$. The $s_{ij}$ are regular and nonzero there. The group's sum is
therefore $1/\sqrt P$ times an element of $F$ whose value at $t_0$ is
the strictly positive sum $\sum m_i m_j/s_{ij}(t_0)$.

Reciprocals of roots from distinct square classes are linearly
independent over $F$, counting $1$ as the representative for the
trivial class. Indeed, choose an independent basis of the classes
generated by the $P_{ij}$ and adjoin their roots in order. Inductively,
the root monomials form a basis of the extension so far, and its
automorphisms flip the signs of the generators independently. Any
square root of a base-field element in this extension is a simultaneous
eigenvector of the sign flips, since every automorphism must send that
root to itself or its negative. The monomials have distinct sign
characters, so the root is a scalar multiple of one monomial. Its square
class lies in the span of the generators already adjoined. The next
independent class therefore doubles the degree, and its root adds an
independent sign flip. This proves the induction and the independence
claim. The constant potential identity now forces every class to be
trivial, because each group coefficient is nonzero.

\paragraph{Constant potential for paths with finitely many frequencies.}
Suppose each Cartesian coordinate of each body is a finite sum of
exponentials $e^{i\omega t}$ with real frequencies $\omega$. If the
Newtonian potential is constant on a collision-free interval, then
every mutual distance is constant. This holds for any number of bodies.
Choose an integer basis $\Omega_1,\ldots,\Omega_d$ of the free abelian
group generated by the frequencies. If $d=0$ the paths are constant.
Otherwise set $Z_\ell=e^{i\Omega_\ell t}$. The squared distances are
evaluations of Laurent polynomials $P_{ij}(Z)$ obtained by summing
squares of the Cartesian coordinate differences. Distinct Laurent
monomials evaluate to distinct frequencies. These exponentials are
linearly independent by the Vandermonde determinant of their derivatives.
Thus evaluation embeds $F=\mathbb C(Z_1,\ldots,Z_d)$ into the field of
meromorphic germs. The square-class argument makes every $P_{ij}$ a
square in $F$. Consequently every distance is the evaluation of a Laurent polynomial
$D_{ij}$ with $D_{ij}^2=P_{ij}$. A square root in $F$ lies in the
Laurent ring because that ring is a unique factorization domain and
a reduced denominator of the root must be a unit. Choose the positive
branch at $t_0$. Reality of the evaluated distances and independence of
the exponentials imply that the coefficients of $Z^k$ and $Z^{-k}$ in
each $D_{ij}$ are complex conjugates. Choose $\rho\in\mathbb R^d$
so that different exponents in the support of each $D_{ij}$ have
different dot products with $\rho$. Along $Z_\ell=e^{s\rho_\ell}$,
every nonconstant $D_{ij}$ grows in modulus as $s\to+\infty$. Its unique
highest exponent in $s$ is positive by the symmetry of its support.
The rational identity $\sum_{i<j}m_i m_j/D_{ij}=U$ then gives $U$ as
the sum over the constant $D_{ij}$ alone. At $t_0$ every summand has
positive value. Hence all $D_{ij}$ must be constant, proving the claim.

\paragraph{Application to the four-body force.}
Let four arbitrary positive masses move in the plane with constant
inertia. Suppose on an open interval two fixed bodies have
accelerations $F_1=\lambda q_1$ and $F_2=\lambda q_2$ for a common
real scalar $\lambda$, in centered coordinates. Then the trajectory
is a relative equilibrium. The scalar is analytic there, as is seen
by taking the sum of the corresponding mass-weighted inner products
with $q_1$ and $q_2$ and dividing by $m_1|q_1|^2+m_2|q_2|^2>0$.

Set $\ell=q_3-q_4$, $r=|\ell|$ and $\beta=m_3^{-1}+m_4^{-1}$.
Total force and torque vanish, so the two remaining mass-weighted
residual forces are opposite and parallel to $\ell$. Write them as
\[
 m_3(F_3-\lambda q_3)=p\ell,
 \qquad m_4(F_4-\lambda q_4)=-p\ell.
\]
Euler's identity for the potential, differentiation of $U$, and the
relative equation give
\[
 -U=\lambda I+p r^2,
 \qquad 0=U'=\tfrac12\lambda I'+p\ell\cdot\dot\ell,
 \qquad \ddot\ell=(\lambda+\beta p)\ell .
\]
If $p$ vanishes throughout the interval, then $\lambda=-U/I<0$ is
constant and all four bodies satisfy the same linear oscillator
equation. Otherwise restrict to an open subinterval where $p\ne0$.
There $r$ is constant by the middle identity. The relative equation
conserves $\ell\wedge\dot\ell$, so $\ell$ rotates uniformly with some
constant angular speed $\omega$, with $\omega=0$ allowed. Hence
$\lambda+\beta p=-\omega^2$ on this subinterval. The two linear equations
for $\lambda,p$ have determinant $\beta I-r^2>0$. Indeed, the
contribution of bodies 3 and 4 to $I$ is $r^2/\beta$ plus the
nonnegative inertia of their center of mass, and bodies 1 and 2
contribute strictly positive inertia.

The linear equations for $q_1,q_2$ and $\ell$ with these constant
coefficients extend by analyticity to the complete trajectory, using
the completeness argument in Section~\ref{sec:persistent-symmetry}.
All positions stay bounded. If $\lambda>0$, the only two-sided bounded
solutions for $q_1,q_2$ would be identically zero, contradicting
collision avoidance. If $\lambda=0$ both positions are constant, and
if $\lambda<0$ they are harmonic. The positions of bodies 3 and 4
follow from $\ell$ and $m_3q_3+m_4q_4=-m_1q_1-m_2q_2$.
In every case the coordinates are finite sums of exponentials with
real frequencies. The constant potential result fixes all mutual
distances. Centering and the planar distances determine the positions
locally up to a common rotation on the continuous branch, with
constant angular speed by $L=I\dot\theta$. This also holds for a
collinear configuration by choosing an orientation from a pair of
distinct bodies. Therefore the orbit is a relative equilibrium.

For any given reference pair, the stationary-pair rows in
Section~\ref{sec:diameter-condition} are proportional precisely when the
other two bodies satisfy the common-scalar force relation above.
This equivalence also holds for unequal masses, since the same
positive mass factors multiply the position and force entries in
both rows. If a nonrigid constant-inertia orbit exists, the analytic
minors for each reference pair include a function that is not
identically zero. Its zero set has no accumulation in finite time.
The union over the six choices of pair is still locally discrete.
This conclusion allows isolated rank loss at a pair-distance extremum.

\section{Persistent affine dependence and distance motion}
\label{sec:affine-dependence}

Suppose a constant-inertia planar four-body trajectory of positive
masses has a fixed nonzero vector $\Delta$ with
$\sum_i\Delta_i=0$ and $\sum_i\Delta_i q_i=0$ on an open interval.
Then the motion is a relative equilibrium. We first show that any
nonrigid candidate forms a parallelogram whose opposite masses match
throughout the interval. Section~\ref{sec:opposite-mass-parallelogram}
excludes those motions as well.

\paragraph{An affine model of the motion.}
The persistent collinear case is covered by
Section~\ref{sec:persistent-symmetry}. Otherwise choose a noncollinear
subinterval and take the positions centered. In label space
$\mathbb R^4$, choose an orthonormal basis of the plane perpendicular
to $(\sqrt{m_i})_i$ and $(\Delta_i/\sqrt{m_i})_i$. Use the basis
vectors as the rows of a matrix and divide its $i$th column by
$\sqrt{m_i}$ to obtain a fixed point $p_i\in\mathbb R^2$. This gives
\[
 q_i=A p_i,\qquad \sum_i m_i p_i=0,\qquad
 \sum_i m_i p_i p_i^{\mathsf T}=\mathrm{Id}_2,\qquad
 G=A^{\mathsf T}A,\quad \operatorname{tr}G=I .
\]
Here $A$ is an invertible real matrix on the subinterval.
Let $d_{ij}=p_j-p_i$, $s_{ij}=d_{ij}^{\mathsf T}Gd_{ij}$, and
$c_{ij}=\Delta_i m_j-\Delta_j m_i$. Differentiating the fixed
relation twice and using Newton's equation gives
\[
 \sum_{i<j}c_{ij}d_{ij}s_{ij}^{-3/2}=0.                 \tag{A}
\]
The potential is constant by energy conservation and the virial
identity. If $G$ is constant, all pair distances are constant and
angular momentum gives uniform rotation. Assume henceforth that $G$
is nonconstant.

On every nontrivial affine line of positive definite matrices
with trace $I$, the potential is strictly convex as a function
of the line parameter. Its second derivative is
$\tfrac34\sum_{i<j}m_i m_j (s_{ij}')^2 s_{ij}^{-5/2}$.
The squared-distance map on symmetric matrices is injective.
In a noncollinear triangle, the two independent edge
vectors and their difference determine all entries of its
quadratic form. Thus a nonconstant trajectory $G(t)$ cannot
lie in an affine line.

\paragraph{Force cancellation at complex infinity.}
The two coordinates of the trace-$I$ plane satisfy an algebraic
curve equation. Indeed the potential minus its fixed value is
a nonzero element of the extension of the plane's rational
function field obtained by adjoining the square roots of the
six affine functions $s_{ij}$. It is nonzero by strict convexity.
Its field norm is a nonzero rational function, and clearing
denominators gives a polynomial vanishing on the motion.
Choose an irreducible complex curve factor containing the
nonconstant real analytic arc. Its function field embeds into
the meromorphic time germs by evaluation, since distinct
irreducible plane curves can meet at only finitely many points.
The square-class property of Section~\ref{sec:persistent-rank-one}
makes each $s_{ij}$ a square in this field. The potential and
(A) are therefore rational identities on the curve with the
branches specified by the positive real distances.

Take an unbounded complex sequence on the affine curve,
avoiding the finitely many exceptional points of those
functions. Such a sequence exists by projecting the irreducible
curve to a nonconstant coordinate and taking roots in the
other coordinate for arbitrarily large values of the first.
Pass to a subsequence on which each $s_{ij}$ either diverges
in modulus or has a finite limit. At least one pair stays
bounded, since otherwise all terms in the potential would
tend to zero. Take its direction for the first orthonormal
axis in the model plane. Its bounded distance square keeps
$G_{11}$ bounded, the trace bounds $G_{22}$, and consequently
$|G_{12}|\to\infty$. The bounded edges are precisely the edges
parallel to one of these two axes. In each direction their
distance squares divided by $|d_{ij}|^2$ are the same diagonal
entry of $G$. Their normalized square roots coincide as
functions because they agree on the positive real arc. A
diagonal entry for a bounded edge group cannot tend to zero,
since its positive total coefficient in the potential would
then give a pole, and the other diagonal entry differs from
its negative by the nonzero constant $I$. Thus the bounded
groups have finite nonzero limiting distances. Equation (A)
at the limit separates the two perpendicular directions.
For each bounded group of parallel edges it gives
\[
 \sum_{ij\ \mathrm{in\ the\ group}}
          c_{ij}\frac{d_{ij}}{|d_{ij}|^3}=0.            \tag{B}
\]
A group satisfying (B) has zero contribution to (A) at
every real shape of the affine model.

\paragraph{A group containing a collinear triple.}
If a bounded parallel group contains a collinear triple, its
three edges comprise the whole group, and the fourth entry
of $\Delta$ is zero. Write the real triple positions as
$q_i=q_0+\xi_i u$ and $q_4=q_0+v$ with $u,v$ independent.
The three $\xi_i$ are distinct. The internal terms of (A)
vanish by (B), so the cross terms force
$\sum_i\Delta_i s_{i4}^{-3/2}=\sum_i\xi_i\Delta_i s_{i4}^{-3/2}=0$.
The kernel of these two rows is the line of the three
entries of $\Delta$, all nonzero. Hence the three distances
to $q_4$ agree. Their squares are values of the strictly
quadratic polynomial $|v-\xi u|^2$ at three distinct
arguments, which cannot all agree.

\paragraph{A group of two disjoint parallel edges.}
Label the two edges $12,34$ and place them in the model on
different horizontal rows. Let the positive lengths be
$a,b$, with $p_1,p_3$ the right endpoints and $k=a/b$.
The affine relation is proportional to $(1,-1,-k,k)$.
Writing $M_A=m_1+m_2$ and $M_B=m_3+m_4$, condition (B) gives
$M_A=k^3M_B$. The whitening conditions on the $p_i$ make
each row's barycenter have horizontal coordinate zero.
Indeed the total first moment in $x$ and the mixed second
moment in $x,y$ make both row first moments vanish.
The horizontal coordinates are thus
$A_1,-A_2,B_1,-B_2$, with
\[
 A_1=a m_2/M_A,\quad A_2=a m_1/M_A,\qquad
 B_1=b m_4/M_B,\quad B_2=b m_3/M_B .
\]
Let $h$ be the difference of row heights. Orient the four
crossing edge vectors consistently between rows and write
them as $(t_{ij},h)$, where
\[
 (t_{13},t_{14},t_{23},t_{24})
 = (A_1-B_1,A_1+B_2,-A_2-B_1,B_2-A_2).
\]
The crossing force coefficients, in the same order, are
\[
 m_3+k m_1,\qquad m_4-k m_1,\qquad -m_3+k m_2,\qquad -m_4-k m_2 .
\]
A common reversal of the edge vectors has no effect on the
vanishing force equation.

Only $13$ and $24$ can be vertical. A single vertical edge
has nonzero force coefficient, contradicting (B) for that
perpendicular group. If both are vertical then $a=b$ and
$M_A=M_B$, and the row coordinates give $m_1=m_3$ and
$m_2=m_4$. Equation (B) on the vertical edges gives $m_1=m_2$.
This is an equal-mass parallelogram.

With no vertical edge, all four crossing distances diverge.
Their squares have respective leading terms $2h t_{ij}G_{12}$.
Divide their inverse cubes by one of them and pass to a
subsequence. Ratios for equal signs of $t$ tend to nonzero
real numbers, and ratios for opposite signs tend to nonzero
purely imaginary numbers. This follows by squaring the ratios
and using the leading terms. Since the internal group
cancels identically, the limiting crossing force equation
separates the positive and negative groups by real and
imaginary parts.

In a two-and-two split each group consists of two distinct
directions and includes $13$ or $24$, whose coefficients
are nonzero. Such a split cannot cancel. In a one-and-three
split the singleton is $14$ or $23$, so its coefficient must
vanish. If the other off-diagonal coefficient is nonzero,
the three remaining crossing vectors span two dimensions
because at least two with a common endpoint have distinct
horizontal components and the same vertical component.
Then (A) forces the three inverse cubes to lie on a fixed
line through the origin. In particular two nonparallel
crossing edges have a fixed positive ratio of squared
distances. The resulting relation is nontrivial on the trace plane.
Indeed, for nonparallel $d,e$ and $\lambda>0$, the affine function
$d^{\mathsf T}Gd-\lambda e^{\mathsf T}Ge$ could vanish identically
only if $dd^{\mathsf T}-\lambda ee^{\mathsf T}$ were a scalar matrix
with zero scalar, since $I>0$. This is impossible for nonparallel
edges. The ratio thus confines $G$ to a line, contradicting strict
convexity.
Consequently both off-diagonal coefficients vanish.
They give $m_4=k m_1$, $m_3=k m_2$. Together with
$M_A=k^3M_B$ this forces $k=1$. The equal parallel edges
give a parallelogram, and its opposite masses agree.

\paragraph{A group consisting of one edge.}
For a singleton, (B) gives $\Delta_i/m_i=\Delta_j/m_j$.
In the mass-normalized label model, the vector
$e_i/\sqrt{m_i}-e_j/\sqrt{m_j}$ already lies in the
two-dimensional label plane. It is orthogonal to the
opposite label-edge vector, hence also to the latter's
projection, the opposite model edge. The opposite edge
therefore belongs to the bounded perpendicular group.
If that group has several edges, the preceding two cases
apply. If it is a singleton as well, the ratios
$\Delta_i/m_i$ are constant within each of the two pairs.
The affine dependence and center-of-mass constraint then
make both pair barycenters zero.

Relabel these pairs $12,34$ and write the model points as
$a e_x,-b e_x,c e_y,-d e_y$ for positive $a,b,c,d$, with
$a/b=m_2/m_1$, $c/d=m_4/m_3$. Only crossing terms remain
in (A). After removing their common nonzero affine
multiplier, the two component equations are
\[
 \begin{split}
 m_3(k_{13}-k_{23})+m_4(k_{14}-k_{24})&=0,\\
 m_1(k_{13}-k_{14})+m_2(k_{23}-k_{24})&=0,
 \end{split}\qquad k_{ij}=s_{ij}^{-3/2}.
\]
At the chosen infinity the internal squares are bounded
and $|G_{12}|\to\infty$. Dividing by $k_{13}$, the ratios
for $14,23$ tend to purely imaginary numbers, while the
ratio for $24$ tends to a nonzero real number $\kappa$
of modulus $(ac/(bd))^{3/2}$. Taking real parts gives
$\kappa=m_3/m_4=m_1/m_2>0$. The modulus formula now
gives $\kappa=\kappa^{-3}$, so both pairs have equal
internal masses. The model and hence the motion is an
opposite-mass parallelogram. This exhausts the possible
parallel groups of four distinct noncollinear model points
and proves the stated reduction. The finite force and sign
identities can be replayed with \path{affine_dependence.py}.

\paragraph{Degree of the algebraic squared-distance closure.}
Let $V$ be the complex Zariski closure of the squared distances
of a nonrigid constant-inertia trajectory, and let $d=\dim V>0$.
The closure is irreducible because the trajectory is analytic.
Its function field embeds in the time germs. The square-class
property puts the positive distances in this field. Their closure
$V'$ in distance coordinates maps birationally to $V$ by squaring.
The projective map given by squaring all homogeneous coordinates
is finite and agrees with this map on the affine chart. A general
codimension-$d$ linear section of $V$ consists of $\deg V$ points
and avoids the exceptional images and infinity. Its preimage is
the intersection of $V'$ with $d$ quadrics and has the same points
counted with multiplicity. B\'ezout gives
$\deg V=2^d\deg V'$~\cite{gathmann}.

The lifted projective closure is preserved by conjugation, since
the real distance arc is Zariski dense in it. It lies in the
quadric
\[
 \sum_{i<j}m_i m_j r_{ij}^2=MI r_0^2,
\]
where $r_0$ is the homogenizing coordinate and $M$ is the total mass.
At infinity, $r_0=0$, this quadric has no real projective point.
Intersect $V'$ with that hyperplane and with $d-1$ generic real
hyperplanes. The resulting section has degree $\deg V'$ and consists
of conjugate pairs with equal multiplicities, so $\deg V'$ is even.

If $\deg V'=2$, its projective span has dimension at most $d+1$
by the degree bound in the linear span~\cite[Theorem 1.4]{minimal-degree}.
It cannot have dimension $d$, since the inertia quadric contains
no entire real affine line. Thus $V'$ is the section of the inertia
quadric by its real linear span. In the affine span the real section
is an ellipsoid of positive radius, since it contains the physical
distance arc. Choose a real two-plane through one physical point and
the ellipsoid center. On the resulting ellipse every distance has
the form $c+bZ+\overline b/Z$ with $Z=e^{i\theta}$. The potential
identity is then rational in $Z$. Taking $|Z|\to\infty$ makes every
nonconstant-distance term vanish. The constant terms cannot give
the full potential, since at the physical point the omitted terms
are positive. Thus $\deg V'\ge4$. In particular $\deg V$ is divisible
by $2^{d+1}$ and at least $2^{d+2}$. For $d=1$ this says that an
irreducible squared-distance curve has degree at least eight and
divisible by four.

\paragraph{Excluding degree sixteen in dimension two.}
\label{sec:d2-degree-bound}
For any positive masses, if the squared-distance closure of a
constant-inertia orbit is a surface, its degree is at least $24$.
It suffices to exclude degree four for the signed-distance
surface $S=V'$, since $\deg V=4\deg S$ and $\deg S$ is even.
The proof uses the inertia quadric and the constant positive
potential.

Write $r_0$ for the homogenizing coordinate, and retain the
affine signed distances $r_e$ on $r_0=1$. In its real affine
span the inertia quadric is an ellipsoid. Its radius is positive,
since the real physical orbit is Zariski dense in a surface.
Any real projective line would meet $r_0=0$ in a real point,
which is impossible on the inertia quadric. A smooth real conic
through a positive-distance point of $S$ is also impossible.
Such a conic is the section of the ellipsoid by its real affine
plane, so its real locus is an ellipse. On a complex
parametrization of the ellipse each $r_e$ has the form
$a_e+b_e Z+\overline b_e/Z$. Letting $|Z|$ tend to infinity in
the potential identity leaves only the terms for constant
distances. At a positive-distance point on the ellipse, every
omitted term is positive and at least one distance varies.
This gives a contradiction.

If $\deg S=4$, the bound for the degree in the projective span
gives span dimension at most five. A plane cannot carry a
surface of degree four. In a three-dimensional span the inertia
quadric has degree two and the same dimension as $S$, so that
span is impossible as well.

In a five-dimensional span, $S$ is a surface of minimal degree.
The classification of such surfaces gives a rational normal
scroll or a Veronese surface~\cite[Theorem 0.1]{minimal-degree}.
The quartic scroll has a unique line through a general point.
For the cone this is the line from the vertex. For the smooth
scrolls of types $(1,3)$ and $(2,2)$ it is the ruling. Indeed,
a line projecting with degree $k>0$ to the base of a scroll of
type $(a,b)$ would give a quotient of
$\mathcal O(ka)\oplus\mathcal O(kb)$ onto $\mathcal O(1)$.
The only possibility is $k=a=1$ on the $(1,3)$ scroll, giving its
single directrix line. At a general real physical point the
unique line is invariant under conjugation, contradicting the
inertia quadric. On the Veronese surface any two distinct
points lie on a unique conic, the image of the line joining
their preimages. For two real physical points that conic is
real, contradicting the ellipse argument.

It remains to take the span to be $\mathbb P^4$. In real
coordinates $[r_0:u]$ on the span its inertia quadric $Q$ has
equation $q(u)=c r_0^2$, with $q$ positive definite in the four
coordinates $u$ and $c>0$. The surface is cut on $Q$ by a quadric.
To see this, choose complex coordinates on $Q$ with equation
$ab+q_3(w)=0$, where $q_3$ has rank three. The chart $a\ne0$ is
affine three-space, and its complement $D$ is a reduced
irreducible hyperplane section. On this chart the surface
has a single irreducible equation. Homogenizing it with $a$
to degree $m$ gives a section with divisor $S+eD$ for some
$e\ge0$. The degree identity $4+2e=2m$ follows by intersecting
with two general hyperplanes. Since $(a)$ is prime in the
homogeneous coordinate ring of $Q$, divide out its $e$ powers
of $a$ to obtain a quadric cutting out $S$. Conjugation preserves
$S$, so the real or imaginary part of that quadric gives a real
quadric $F$ nonzero on $Q$ and vanishing on $S$. Its degree-four
intersection with $Q$ has $S$ as its only component, with
multiplicity one.

For each nonconstant distance write $r_e=a_e+\ell_e(u)$ on
$r_0=1$. Subtract the contributions of all constant distances
from $U$ to leave $U_*>0$. Clearing the variable denominators
in the remaining identity gives
\[
 U_*\prod_e (a_e r_0+\ell_e)
   = r_0\sum_e m_i m_j\prod_{f\ne e}(a_f r_0+\ell_f),
 \qquad e=ij.
\]
At $r_0=0$, every curve component of $S$ is therefore contained
in some $\ell_e=0$. On the smooth quadric surface $q=0$ at
infinity, each such plane section is a smooth irreducible conic,
because the restriction of $q$ to its real plane is definite.
The degree-four infinity section consists of two such conics
counted with multiplicity. Write their plane forms as $\ell_a$
and $\ell_b$, allowing repetition. The restrictions of $F$ and
$\ell_a\ell_b$ to $q=0$ have the same divisor, so they differ
by a nonzero scalar there. Rescaling and adding a multiple of
the inertia equation gives
\[
 F=\ell_a\ell_b+r_0(\ell_c+c_0r_0)
\]
for a linear form $\ell_c$ and a real constant $c_0$.

First take distinct conics. At the generic point of the
$\ell_a$ conic, the function $s=\ell_a/r_0$ extends with value
$-\ell_c/\ell_b$. Each distance with $\ell_e$ proportional to
$\ell_a$ has limiting value $a_e+k_e s$ with $k_e\ne0$.
Every other nonconstant distance has a pole there. If $s$
were nonconstant on the conic, the limiting potential would
give the rational identity
\[
 \sum_{\ell_e=k_e\ell_a}\frac{m_i m_j}{a_e+k_e s}=U_* .
\]
The left hand side tends to zero at infinity as a rational
function of $s$. Thus $s$ is constant on the conic and
$\ell_c$ belongs to the span of $\ell_a,\ell_b$, since the
conic spans its plane. At a positive real point of $S$, fix
the values of the two independent forms $\ell_a,\ell_b$.
The equation $F=0$ holds on the entire resulting affine
two-plane. Its section with the inertia ellipsoid is a
nondegenerate ellipse for some positive real point of $S$.
Indeed the zero-radius sections have their points in the
two-dimensional orthogonal complement of the plane directions
in the $q$ metric, whose intersection with the ellipsoid
has dimension one. The ellipse is contained in $S$, which
contradicts the potential identity.

For a double conic take $\ell_b=\ell_a$. If $\ell_c$ is nonzero
at the generic point of this conic, the equation
\[
 (\ell_a/r_0)^2=-(\ell_c+c_0r_0)/r_0
\]
gives a pole of $\ell_a/r_0$ on each branch over that point.
Distances with $\ell_e$ proportional to $\ell_a$ then diverge,
and the other nonconstant distances diverge because their
numerators are nonzero there. Taking the value of the potential
at this divisor would give $U_*=0$. Hence $\ell_c$ vanishes on
the conic and is proportional to $\ell_a$. Now $F$ factors over
$\mathbb C$ into linear forms in $\ell_a$ and $r_0$. The
irreducible surface would lie in a hyperplane of its span.
This excludes the last degree-four case.

\paragraph{Affine dimension of squared-distance motion.}
For any positive masses let $s$ be the affine dimension of the
squared-distance orbit, and retain $d$ for the dimension of its
complex Zariski closure. The determinant of the relative position
Gram matrix is a polynomial of degree at most three on this affine
span. If it vanishes identically, then near a noncollinear point
all the matrices in the span have two positive eigenvalues and
one zero eigenvalue. They share a kernel, because the midpoint of
two such matrices with different kernels would be positive definite.
The common kernel gives a fixed affine dependence and hence rigidity.
Persistent collinearity already implies rigidity.

Otherwise the determinant gives a nonzero cubic constraint in the
span, so $s\ge d+1$. If $s=d+1$, $V$ is a hypersurface component of
that constraint and has degree at most three, contrary to the degree
bound. Thus any nonrigid orbit must have $s\ge d+2$. The inertia
identity gives $s\le5$, so $d\le3$, and $d=3$ requires the full
affine inertia hyperplane. In particular an orbit with one fixed
pair distance has $d\le2$, and three fixed pair distances force
rigidity because they leave at most two affine dimensions. In an
affine three-dimensional span, an additional quadratic equation
that cuts the Gram surface properly gives degree at most six,
again too low to support a nonconstant squared-distance curve.

\paragraph{A finite-level reduction at equal masses.}
Take the common mass as the unit of mass. The third algebraic dimension is possible only at
finitely many algebraic values of the scale-invariant potential
$\sqrt I U$.
To see this, consider the normalized Cartesians of
Section~\ref{sec:generic-shape-exclusion} and adjoin the positive
normalized distances. Their complex Zariski closure is irreducible
and has dimension four. Indeed the open real Cartesian chart is
connected, the positive roots are analytic there, and the distance
coordinates are algebraic over the four Cartesians. All nonrigid
states satisfy the determinant equation $\Phi=0$ from that section.
Clearing the collision-free denominators gives an algebraic zero set
of dimension at most three, since the exact base makes $\Phi$ nonzero.
The chart closure is a component of the four-Cartesian distance-root
equations, whose projection to the Cartesians is finite. These equations
and the cleared determinant have rational coefficients, so their
components are defined over the algebraic numbers.

For any nonrigid orbit relabel the equal masses so the Cartesian
triple used in the chart is noncollinear on an open time interval.
On that interval its squared distances are algebraically equivalent
to the normalized data. The data are algebraic over the squared
distances, and the original scale is recovered from the fixed inertia.
Thus the orbit closure has dimension $d$ in this chart as well. If
$d=3$, it is a component of the zero set above. The rational function
$I(z)U(z)^2$ on that component takes the constant value $IU^2$ of
the orbit, since the orbit is dense in its closure. There are only
finitely many three-dimensional components, so this gives only
finitely many eligible values, all algebraic.

The finite velocity fibers through order 59 of
Section~\ref{sec:generic-shape-exclusion} also bound the dimension
of the lifted phase locus. Over the open chart with finite fibers,
take the projective velocity equations and add $\Phi=0$ on the base.
The resulting locus has dimension at most three. A nonrigid orbit
with $d=3$ is Zariski dense in a three-dimensional component of this
locus, because its projection already has dimension three. In the
unit-distance chart let $L_z(v)$ be the angular momentum form at
a centered velocity representative $v$. Homogenization and Newtonian
scaling give the two rational invariants on the phase locus
\[
 I(z)U(z)^2=IU^2,
 \qquad \frac{L_z(v)^4}{B(v)^2 I(z)}=\frac{L^4}{I}
\]
on the orbit. These rational functions must both be constant on its
component. Consequently only finitely many algebraic pairs of
$\sqrt I U$ and $L/I^{1/4}$ can occur for a dimension-three equal-mass
orbit.

\paragraph{A component test at rational potential levels.}
\label{sec:d3-level-component}
Put $r_{34}=1$ and write $x$ for the five remaining signed
distances. Let $G(x)$ be the planar Gram determinant formed from
their squares, with body $4$ as reference. For unit masses define
\[
 K(x)=\frac{1+\sum_e x_e^2}{4}
       \left(1+\sum_e x_e^{-1}\right)^2 .
\]
This is $IU^2$ in the unit-distance chart. A dimension-three
orbit at a fixed value $k$ has its signed-distance closure in
the locus $G=0$, $K=k$ where none of the distances is zero.

On the open set where the relative vectors of bodies $2,3$
from body $4$ span the plane, the normalized Cartesian chart
is a finite double cover, with the two choices related by
reflection. Over this cover, the homogenized velocity tests
through any fixed order define a closed incidence set with projective
velocity coordinates. Their projection to the signed-distance
open set is closed, by properness of projective projection
and of the finite cover. Therefore a dimension-three component
of the level cannot be the closure of such an orbit if it
contains even one point with no complex projective velocity
passing these tests. The order-seven rank certificate excludes
both choices of Cartesian realization at its skew base, since
reflection preserves the equations.

The file \path{dimension_three_level.py} replays the skew
certificate and the order-eight cocircular certificate, and
checks regularity on their potential levels.
At the skew base with five distances
$(1,17/28,39/28,25/28,17/28)$ it gives
\[
 k=\frac{3748672982777}{53847202500},\qquad
 \det\frac{\partial(G,K)}{\partial(r_{12},r_{13})}
 =-\frac{3241932712887}{137401124224}.
\]
At the cocircular base, after setting $r_{34}=1$, it gives
\[
 k=\frac{5663172303238057}{15847927680000},\qquad
 \det\frac{\partial(G,K)}{\partial(r_{12},r_{13})}
 =-\frac{134058509655771088}{346304821078125}.
\]
In particular each point lies on a unique smooth
dimension-three level component, and its component is excluded.

The component test can also be applied in the real shape level.
At a real noncollinear point in the chart, a critical point
of $K=IU^2$ is a central configuration. Indeed one may
rescale to $I=1$ and use the centered sphere modulo common
rotation. There $K=U^2$, and $U>0$. The gradient of $U$
already annihilates infinitesimal rotation. Thus criticality
is exactly the central configuration multiplier equation on
the sphere. Every nonrigid equal-mass orbit avoids these
critical points by the central-configuration certificates.

A connected component of the real regular level in the
positive signed-distance chart belongs to a single complex
irreducible component. At every point of that real level
the complex equations define a smooth germ, so the complex
component containing the point is locally constant there.
Consequently a certificate at one shape excludes a
dimension-three orbit on the entire connected regular real
component containing that shape. This argument also applies
across the noncollinear chart choices. The Gram determinant
defines a smooth hypersurface at rank two. Squaring the nonzero
signed distances is locally invertible, and fixing \(r_{34}=1\)
is a smooth scale section. The differential of \(K\) on this chart
is nonzero at every real regular shape. The closed projective
velocity incidence can be defined in each finite Cartesian cover by
choosing a spanning triple. The projections agree on overlaps by
invariance under orthogonal changes of frame.

\paragraph{Regular real potential levels for equal masses.}
\label{sec:equal-potential-levels}
Normalize to four unit masses and \(I=1\). The centered planar
unit sphere modulo rotations is \(\mathbb{CP}^{2}\). Removing the
six collision lines gives a smooth real four-dimensional manifold.
The positive potential \(U\) is proper there because it tends to
infinity at a collision. It is invariant under the label permutations
in \(S_4\). Its critical points are the central configurations.

The Morse indices of the four central types are zero for the square,
one for the concave kite, and two for the centered equilateral triangle
and the collinear configuration. These are the Newtonian indices of
Huangfu and Shen~\cite[Theorem 1.3]{huangfu-shen}. One can also verify
them directly using the shape Hessians above. The square Hessian
is positive definite. At the centered triangle the block \(H_0\)
in Section~\ref{sec:central-neighborhoods} has determinant
\(72(\sqrt3-2)<0\). Its positive and negative complex lines
each have real dimension two in the underlying real shape space.
For the collinear and kite configurations, the
\path{central_neighborhoods.py} verifier uses the isolated geometry
intervals of Section~\ref{sec:equal-central}. On the bases of two
shape directions and their quarter turns, the signs of the
diagonal pivots in the symmetric Hessian factorization are
\((+,+,-,-)\) for the collinear shape and \((+,+,+,-)\) for the kite.
The enclosed leading principal minors are all nonzero, which certifies
the stated indices and nondegeneracy. Thus all minima are among the
six labeled squares modulo rotation, on which \(S_4\) acts
transitively. Their common value \(U_\square=4\sqrt 2+2\) is
the global minimum.

For \(u>U_\square\), let the regular part of the \(U=u\) level
mean the level with its critical points removed. Its connected
components are permuted transitively by \(S_4\). To see this, start
just above the minimum, where the level consists of six spheres
permuted transitively. Between critical values, the levels are
equivariantly diffeomorphic by the gradient flow for an invariant
metric. At a critical value, crossing an index-\(\lambda\) point
removes a tubular neighborhood \(S^{\lambda-1}\times D^{4-\lambda}\)
from the incoming three-manifold and attaches
\(D^{\lambda}\times S^{3-\lambda}\) along its boundary at the cut.
For \(\lambda=1,2\), the attaching spheres have codimension at
least two. Removing those spheres or open tubular neighborhoods
does not disconnect an incoming component. Each new piece meets
the remainder of the incoming level, so the crossing gives an
equivariant surjection on connected components. For the regular
part of the critical level itself, gradient flow identifies it with
the incoming level minus the attaching spheres. These descriptions
hold with disjoint neighborhoods for all critical points sharing the
value. Transitivity follows at both regular and critical values.

Collinear shapes are the part of the fixed locus \(\mathbb{RP}^2\)
of conjugation in \(\mathbb{CP}^2\) outside the collision lines.
At a collinear regular point the invariant gradient is nonzero and
tangent to the fixed locus, using a conjugation-invariant metric.
Thus the collinear portion of the regular level is a closed embedded
one-dimensional submanifold there. Deleting a closed submanifold
of codimension two from a connected three-manifold leaves it
connected, since paths can be perturbed to miss it. The group
therefore still acts transitively on the components of the
regular noncollinear level.

\paragraph{Exclusion of algebraic dimension three.}
\label{sec:d3-exclusion}
Every \(u>U_\square\) is realized by a nonsquare rectangle at
unit inertia. For half sides in ratio \(t\in(0,1]\), its
normalized potential is
\[
  2\bigl(\sqrt{1+t^2}\,(1+t^{-1})+1\bigr).
\]
This tends to infinity as \(t\to0\) and equals \(U_\square\) at
\(t=1\). Nonsquare rectangles are regular noncollinear shapes by
the central-configuration classification~\cite{albouy-symmetry,albouy}.
Relabeling puts such a rectangle into each connected component of
the regular noncollinear level.

At each such rectangle there is no projective velocity passing
the homogeneous tests through order 59. A direction with nonzero
kinetic form would rescale over \(\mathbb C\) to \(B=1\), which is
excluded through order ten by Section~\ref{sec:rectangle-complex}.
A direction with zero kinetic form is excluded at every real
collision-free geometry by the order-59 argument of
Section~\ref{sec:generic-shape-exclusion}.

Now suppose a nonrigid equal-mass constant-inertia orbit has a
three-dimensional squared-distance closure. It has \(u>U_\square\)
and there is a noncollinear, noncentral point on the orbit. Indeed
persistent collinearity gives rigidity, and the noncollinear open
arc of a changing analytic shape cannot stay in the finite set of
central shapes. Its signed-distance closure also has dimension three,
since squaring the distances is finite. The same dimension holds
after fixing \(r_{34}=1\), because \(I\) is fixed and the lost
scale is algebraic over the ratios. At the chosen orbit point
the normalized closure is locally the unique complex
three-dimensional component of \(K=u^2\). By connectedness
the corresponding regular noncollinear real component lies
in this complex component. The closed projective velocity
projection contains the orbit closure on the noncollinear charts,
and hence contains that real component. Its rectangle, where
the projective velocity fiber is empty, gives a contradiction.
Thus every nonrigid equal-mass trajectory with constant inertia
has algebraic dimension one or two.

\paragraph{Stability for nearby masses at bounded normalized potential.}
\label{sec:d3-near-equal}
For each finite \(M>0\), there is a neighborhood of the unit mass
vector in which every nonrigid constant-inertia orbit with
\(\sqrt I U\le M\) has algebraic dimension at most two.

Suppose instead that positive mass vectors \(m^{(n)}\) tend to
\((1,1,1,1)\) and admit dimension-three orbits with normalized
potentials \(u_n\le M\). Normalize each orbit to unit inertia.
Every mutual distance is at least \(m_i^{(n)}m_j^{(n)}/M\) and
the positions are bounded. Choose a noncollinear shape on each orbit;
the space of collinear shapes has algebraic dimension two, so it
cannot contain the orbit. By compactness choose a subsequence of their
shapes \(P_n\) tending to \(P\), with \(u_n\to u=U(P)\) at equal
masses. The near-equal central-neighborhood results in
Section~\ref{sec:near-equal-centrals} exclude a central limit \(P\)
for a sequence of such nonrigid orbits. In particular
\(u>U_\square\).

Use the same projective shape coordinates for all masses by
representing the translation class of the positions, then centering
and normalizing the inertia for each mass vector. The potential
\(U_n\) on that shape manifold is smooth in the masses and the
collision-free shape. By the transitivity result for the regular
real level, there is a smooth path from \(P\) to a labeled
nonsquare rectangle \(R\) in the regular part of \(U=u\), even
if \(P\) is collinear. On a neighborhood of this compact path the
gradients of \(U_n\) stay nonzero for large \(n\). Flow each point
\(x\) of the path for time \(u_n-U_n(x)\) along
\(\nabla U_n/|\nabla U_n|^2\). This gives a nearby path at level
\(u_n\) with its endpoints converging to \(P,R\). The initial
endpoint and \(P_n\) can be joined in that regular level by the
local implicit function theorem at \(P\). Its final endpoint
\(R_n\) is noncollinear for large \(n\). As at equal masses,
deleting the collinear locus from a regular level preserves
connectivity, since the potential is reflection-invariant and
the collinear locus in that level has codimension two.
Consequently \(P_n,R_n\) are in the same regular noncollinear
component.

The signed-distance component test works for each fixed \(m^{(n)}\),
using the corresponding mass weights in the inertia and potential.
Dimension three at \(P_n\) therefore requires a projective velocity
through order 59 at \(R_n\). Choose a fixed noncollinear chart at
\(R\), and use the full centered velocity space, parametrized by
the velocities of three bodies. The fourth is determined by
centering, smoothly in the masses. The homogeneous equations depend
continuously on masses and shapes in this chart. Compactness of
complex projective velocity space gives a limiting direction at
\(R\) through order 59, which was just excluded. This proves the
bounded-potential assertion without requiring any uniform
collision separation for nearby unequal masses.

\paragraph{Conserved levels for the dimension-two branch.}
\label{sec:d2-levels}
For equal masses, a dimension-two orbit can use only a pair
\((K,J)=(IU^2,UL^2)\) on a finite union of algebraic curves and
points defined over \(\overline{\mathbb Q}\). There is a finite
set of qualifying pairs unless the two invariants are algebraically
dependent on a three-dimensional component of the order-59
velocity incidence that meets the regular real shape chart.

For this reduction take the projective incidence from the
finite-level argument above on the noncollinear charts and restrict
to the open set of shapes with no order-59 direction of \(B=0\).
This is a Zariski open set by projective projection. It contains
every collision-free real shape in the chart by the order-59 test.
On this open set the projection has finite fibers and the phase
components \(W\) have dimension at most three. Restrict also to
nonzero \(U\) and \(I\). The invariant map on the incidence is
\[
 F=(K,J)=\left(I(z)U(z)^2,\;
                  \frac{U(z)L_z(v)^2}{B(v)}\right).
\]
Indeed imposing \(B=1\) restores the normalized physical velocity.
Under Newtonian scaling by length \(\rho\), the potential
scales by \(\rho^{-1}\) and the squared angular momentum scales
by \(\rho\), leaving \(J\) unchanged.

The phase closure of a dimension-two orbit in a chart has
dimension two by the finite fibers. Let \(W\) be a component
of the incidence containing it. If \(\dim W=2\), the closure is
dense in \(W\), so \(F\) is constant there. If \(\dim W=3\)
and \(F\) has generic rank two, put together the singular
locus of \(W\) and the closure of the locus where \(dF\) on
the smooth part has rank at most one. This is an algebraic
subset of dimension at most two. A two-dimensional orbit
closure in a fixed \(F\) fiber must belong to this subset,
since at a smooth point of rank two the fiber is locally
one-dimensional. Thus it is dense in a two-dimensional
component of this subset on which \(F\) is constant. Both cases
give finitely many algebraic pairs.

In the remaining case \(F\) has rank at most one on a
three-dimensional \(W\). The closure of its image has dimension
at most one by the generic rank theorem in characteristic zero.
For a component \(W\) containing a physical orbit point,
\(K\) cannot be constant. Its projected shape closure at that
point would then fill the regular potential-level component,
contradicting the rectangle exclusion above. Therefore each of
these images is a curve with nonconstant \(K\). This reduces
the dimension-two conserved-level search to the rank-drop
components and to the three-dimensional phase components on
which \(J\) is algebraic over \(K\).

\paragraph{A Jacobian test for the dimension-two branch.}
\label{sec:d2-rank-test}
In the unit-distance chart let \(i_n\) denote the scaled
physical-time inertia derivatives of
Section~\ref{sec:diameter-condition}. Let \(Z_n\) be their
common zero set through order \(n\) on the signed reciprocal
graph. This graph is smooth of complex dimension ten since
each reciprocal \(r_e\) is nonzero and satisfies \(r_e^2s_e=1\),
where \(s_e\) is its squared separation. Use the four position
and six velocity coordinates as local coordinates on this graph.
The total Jacobian of
\[
 (i_1,\ldots,i_n,K,J)
\]
has rank at most eight on every dimension-two phase closure.
At a smooth point all rows annihilate its two-dimensional
tangent space, and the rank bound extends by polynomial minors
to its closure. On every three-dimensional phase component
with algebraically dependent \(K,J\), the inertia rows annihilate
its three-dimensional tangent space and the two remaining rows
have joint rank at most one there. The same bound follows.
For the projective velocity incidence this argument is applied
after the finite lift that restores the kinetic normalization
\(B=1\).

For elimination, replace \(dJ\) by the polynomial covector
\(\alpha=2U\,dA+A\,dU\), where \(A=4L_z\) is the scaled
angular momentum in the equal-mass chart. Since
\(dJ=A\alpha/16\), the rank bound with \(\alpha\) follows
on any component where \(A\) is generically nonzero and
extends to its zeros. Where \(A\) vanishes identically,
\(\alpha\) annihilates the component's tangent space.
This retains the angular momentum constraint at \(J=0\).

On the real noncentral locus of \(Z_n\) with \(J<K\), the five rows
\(di_1,di_2,di_3,dK,\alpha\) are independent.
The velocity parts of four of them are proportional to
the mass inner product covectors from \(q,v,F(q)\) and the
quarter-turn of \(q\), respectively. Here \(q,F(q)\) are
independent by noncentrality. Both \(v\) and the quarter-turn
are orthogonal to their span by \(i_1=i_3=0\) and rotation
invariance. The strict inequality \(J<K\) and \(i_2=0\)
make these two vectors independent. The remaining row
\(dK\) is purely in the position coordinates and nonzero by
noncentrality. On the five-dimensional common kernel of
these rows the rank of the remaining jet rows must be at
most three. At order seven this gives the five maximal
minors of a \(4\) by \(5\) matrix.

If the rank-at-most-eight locus inside \(Z_n\) has
complex dimension at most two in the open phase charts, it excludes
the dependent three-dimensional components, since those
would survive from order 59 into the test at any \(7\le n\le59\).
Every dimension-two orbit closure would then have to fill a
two-dimensional component of this determinantal locus on which
\(K,J\) are both constant. The exporter
\path{dimension_two_rank.py} forms the Jacobian using
\(\partial r_e=-r_e^3\partial s_e/2\) to compute the rank
on the reciprocal graph.

At the asymmetric and reversing equal-mass roots of
Section~\ref{sec:high-order-witnesses}, take the first seven
positive-order Taylor coefficients of \(4I(t)\) and append
\(dK,dJ\) to their Jacobian rows. The \(9\) by \(9\) minors
obtained by omitting coordinate \(10\) at the asymmetric root
and coordinate \(9\) at the reversing root have signs \(+,-\),
respectively. For the same columns, appending \(dK\) to the
first eight Taylor rows gives signs \(-,+\). The verifier
proves the root enclosures and evaluates these minors in
the full ten-coordinate chart at both roots.

At either root there is a unique smooth three-dimensional
germ of \(Z_7\), and \(K,J\) are independent on its irreducible
component. The second minor shows that \(i_8=0\) cuts that
component properly. It cannot contribute a three-dimensional
component at order 59. There is also a unique smooth
two-dimensional germ of \(Z_8\) at each root, and \(K\) is
nonconstant on its irreducible component, excluding that
component as a dimension-two orbit closure. Other components
of \(Z_7\) and \(Z_8\) require separate rank checks.

\paragraph{Relative periodicity in algebraic dimension one.}
For any positive masses, a nonrigid constant-inertia orbit with a
one-dimensional squared-distance closure is periodic up to common
rotation. Use the unit-distance phase chart of
Section~\ref{sec:diameter-condition}, retaining the geometry, the
scaled relative velocities, and the normalized reciprocal distances.
The Cartesians are algebraic over the original squared distances,
since the relative Gram matrix in the unit-separation frame determines
them up to reflection. The normalized reciprocals are algebraic as
well, so the geometric projection has algebraic dimension one. At each real
geometry the finite-fiber result of
Section~\ref{sec:generic-shape-exclusion} allows only finitely many
centered scaled velocities satisfying the first 59 inertia conditions.
The corresponding algebraic phase equations have finite fibers over
the open set containing the real chart, including after the kinetic
equation fixes the scale of each velocity direction. Hence the complex
closure of the normalized phase orbit is an irreducible curve.

The closure of the real normalized trajectory in phase space is
compact. The positive constant potential bounds all physical pair
distances away from zero, while the fixed inertia and kinetic energy
bound positions and velocities. The normalization by one pair distance
therefore preserves boundedness and collision avoidance. The real
closure is invariant under the reduced flow by continuous dependence.
It has no stationary states. A stationary reduced state on a
constant-inertia orbit gives fixed distances and uniform rotation.
Such a state has $L^2=IU$, whereas the conserved quantities of the
nonrigid orbit satisfy $L^2<IU$ by the angular momentum bound.

The ideal of the phase curve is preserved by the reduced vector
field. Indeed the derivative of each polynomial vanishing on the
orbit also vanishes there, and the orbit is Zariski dense in the
phase curve. For a finite generating set of the ideal, the generator
values along the local flow solve a homogeneous linear system. Thus
the flow and its inverse preserve the curve near physical points.
Its singular set is finite
and preserved by these local isomorphisms, so every singular point
in the real orbit closure would be stationary. Thus the real closure
lies in the smooth real locus of a curve, where the vector field is
nonzero. The flow through each of its points contains an open arc,
so the compact connected closure is a one-dimensional manifold
without boundary. It is a circle, and the nonvanishing flow on it
is periodic in the reduced time.

The reference distance is a positive periodic function of the
reduced shape, since its scale is recovered from the fixed inertia.
Converting the reduced period to physical time gives a fixed positive
time shift. The reference frame advances by the same rotation over
each such shift. Consequently the physical positions and velocities
repeat up to that common rotation.

\paragraph{A common period from individual distance periods.}
\label{sec:common-distance-period}
For any four positive masses, suppose that the squared distances
of a collision-free planar trajectory of constant inertia are
each constant or periodic. Then the trajectory is relatively
periodic, meaning that a common time shift acts by a fixed
rotation in the center-of-mass frame.

Write $s_e=r_e^2$ and $a_e=m_i m_j$ for $e=ij$.
Group the nonconstant $s_e$ by commensurability of their least
positive periods. The reciprocal length $s_e^{-1/2}$ has the
same periods as $s_e$. Each group has a common period, and
nonzero Fourier frequencies of different groups are disjoint.
Since $\sum_e a_e s_e$ and $\sum_e a_e s_e^{-1/2}$ are constant,
each sum is constant separately within every group. Indeed,
averaging either total sum against a nonzero complex exponential
over intervals of length tending to infinity isolates the
corresponding Fourier coefficient of one group, if present.
Fourier uniqueness then gives constancy of both sums in that group.

Every group has at least three edges. For one edge the linear
sum fixes its square. For two edges the linear sum restricts
their squares to an affine line, on whose positive interval
the reciprocal potential is strictly convex. Its level can
contain at most two points, so a continuous trajectory there
is constant. If there are distinct groups, the six edges
therefore form exactly two groups of three, with incommensurate
common periods. Density of the corresponding two periodic
phases implies that all combinations of the two groups' real
distance data occur in the orbit's closure.

For a group $G$ of three edges, its squared data lie in the
plane $\sum_{e\in G}a_e s_e=C_G$. The positive potential
level inside this plane is semialgebraic of dimension at most
one, since its analytic potential is strictly convex. Thus its
nonconstant analytic arc has an irreducible algebraic curve
closure. The reciprocal square-class argument in
Section~\ref{sec:persistent-rank-one} applies to the positive
potential of the group and puts all three distances in the
function field generated by their squares. Squaring thus doubles
the degree of its signed-distance curve. That signed-distance
degree is even by the conjugation argument for the inertia
quadric in Section~\ref{sec:affine-dependence}. The squared
curve has degree at least four in the plane.

All combinations of the two groups have relative Gram matrices
of rank at most two. Each $3$ by $3$ Gram determinant is cubic
in the squared distances. With one group held fixed on its arc,
it vanishes on the other group's curve of degree at least four,
so vanishes on that whole plane. Now hold any point of this
plane fixed and apply the same argument in the second plane.
The entire four-dimensional affine product would therefore
have singular Gram matrices. If the largest rank attained on
the real orbit is one, the same argument with $2$ by $2$
minors gives rank at most one throughout this product.

In either case, near a physical matrix of maximal rank the
matrices in this affine product are positive semidefinite of
that same rank. Their positive eigenvalues persist and rank
cannot increase. Midpoints show that they have a common kernel. The kernel of the sum of two positive semidefinite matrices
is the intersection of the kernels. Symmetric $3$ by $3$
matrices with one fixed kernel vector occupy at most three
dimensions. The linear map from squares to relative Gram
entries is invertible, contradicting the dimension four of
the affine product. There is consequently only one frequency
group, if any distances vary.

Let $T$ be a common period of the distances. In the unit
reference-pair frame, two configurations at times separated
by $T$ coincide up to reflection about the reference axis.
Near any noncollinear time this choice of reflection is fixed
by continuity and holds for all times by analyticity.
Consequently the frame coordinates have period $2T$.
For a collinear trajectory the frame coordinates already
have period $T$. The reference length is periodic as well.
Reconstruct the physical rotation from
$L=I\dot\theta+\sum_i m_i Q_i\wedge\dot Q_i$, where $Q_i$
are the centered coordinates in this moving reference frame.
The rightmost term is periodic, so the frame rotation
advances by the same angle in each interval of length $2T$.
This proves relative periodicity of the positions and velocities.

\paragraph{Compact phase surfaces in algebraic dimension two.}
\label{sec:d2-topology}
For any positive masses, a nonrigid constant-inertia orbit
with a two-dimensional squared-distance closure lifts to a
compact invariant real surface in the normalization of its
reduced phase closure. This surface is a torus or a Klein
bottle. If the phase closure has a physical singular point,
there is a dimension-one nonrigid orbit at the same \(K,J\).

Use the unit-distance chart, including collinear states,
as in the dimension-one argument. The phase closure \(Y\)
is an irreducible algebraic surface by the finite velocity
fibers, is preserved by conjugation, and is invariant under
the local complex reduced flow. Its ideal is preserved by
the vector field, because the derivative of each polynomial
vanishing on the orbit vanishes on the orbit as well. The
flow and its inverse preserve \(Y\) by uniqueness for the
linear system on the ideal generators.

The part of \(Y(\mathbb R)\) with positive reciprocals is
compact in this chart. There the reference distance is one,
so \(I(z)\) and \(U(z)\) have positive lower bounds.
Since \(K=I(z)U(z)^2\) is fixed, both are also bounded above.
Every distance is bounded above by the inertia identity and
below by its contribution to the potential. The virial
equation bounds the relative velocities. These bounds keep
limits inside the positive reciprocal graph. Stationary
reduced data and \(i_1=0\) would give pure rotation, for
which \(i_2=0\) forces \(J=K\), whereas this orbit has \(J<K\).

The finite analytic normalization of \(Y\) carries the local
flow and conjugation by uniqueness of normalization
~\cite[\S7]{demailly-normalization}. The flow lifts jointly
with time by applying this uniqueness to the local
isomorphism with the time parameter retained. The singular
set of the normal surface is discrete, so any point in
it would be fixed by the lifted local flow. Its projection
would be stationary. Consequently the conjugation-fixed
part of the normalization over the positive real locus
is a smooth compact real surface. The original orbit lies
in the smooth part of \(Y\), since otherwise invariance of
its singular locus would contradict Zariski density. It
therefore lifts to the fixed locus. The connected component
containing the lift has a nowhere-zero flow. Its Euler
characteristic is zero, so it is a torus or a Klein bottle.

Finally, the singular set of \(Y\) has dimension at most
one and is preserved by the flow. A positive real point
in that set gives a nonstationary orbit with one-dimensional
phase closure. The identity \(i_1=0\) allows the scale to be
reconstructed from fixed inertia along this trajectory.
Its squared-distance closure has dimension one by the finite
fibers. The values of \(K,J\) are the same as on \(Y\).

At equal masses Section~\ref{sec:d1-exclusion-all-degrees}
excludes this alternative. In fact every physical point of
$Y$ lies on a Zariski-dense trajectory in $Y$. Its local
orbit has dimension at least one since the reduced vector
field is nonzero, and the finite velocity projection
identifies its phase and squared-distance dimensions.
Dimension one has been excluded, so its Zariski closure
is all of the irreducible surface. Hence no proper
algebraic invariant subset of $Y$ meets its physical
locus.

\paragraph{A pair coordinate on the recurrent nonperiodic branch.}
\label{sec:recurrent-pair}
For any positive masses, suppose a nonrigid constant-inertia
orbit is recurrent in the reduced phase chart. If every pair's
squared distance and its physical time derivative are algebraically
dependent, the orbit is relatively periodic.

In fact, let $f(t)$ be any nonconstant squared distance with
an irreducible relation $P(f,\dot f)=0$. Choose a time $t_0$
when $\dot f(t_0)\ne0$ and $P_2(f(t_0),\dot f(t_0))\ne0$,
where $P_2$ differentiates in the rate variable. Such times
exist by irreducibility in characteristic zero and nonconstancy
of $f$. Nearby the relation determines an analytic scalar
equation $\dot f=g(f)$. Phase recurrence gives returns
arbitrarily close to the phase point at $t_0$, since
recurrence is invariant under a finite time shift.
A slight time shift at a sufficiently close return produces
an exact return to $f(t_0)$ on the same local branch,
using the nonzero rate and continuity of the flow.
Uniqueness for the scalar equation then gives the same
function $f$ near the two times, and analyticity extends
this period to all real time. If every pair is algebraically
dependent in this way, Section~\ref{sec:common-distance-period}
gives a common relative period. For any pair whose distance
is nonperiodic, its rate and acceleration are also algebraically
independent. Otherwise the same recurrence argument applied
to the rate gives a periodic rate. Boundedness of the distance
forces zero mean of that rate over a period, which would make
the distance periodic.

For four equal masses, a hypothetical nonrigid conserved pair
\((K,J)\) therefore has a relatively periodic representative or
a recurrent nonperiodic representative of algebraic dimension
two with one pair admitting independent distance and rate
coordinates. To see this, take a minimal nonempty compact
invariant subset of the normalized orbit closure. Each point
in that subset is recurrent. The representative has dimension two by
Section~\ref{sec:d1-exclusion-all-degrees}. A remaining recurrent nonperiodic
representative has some pair with algebraically independent
squared distance and rate. Relabel it as \(34\).
At unit physical inertia these two observables are
\(I(z)^{-1}\) and \(2\sigma I(z)^{-1/4}\). Thus
\(I(z),\sigma\) are algebraically independent on its phase
surface and have independent differentials on a dense
algebraic open subset.

\paragraph{A stationary section of the rank locus.}
\label{sec:d2-stationary-rank}
For four equal masses, finiteness of the dimension-two
conserved pairs would follow if the real semialgebraic set
\[
 Z_n(\mathbb R)\ \cap\
 \{\text{positive reciprocals},\ J<K,\ \sigma=0,\
       \operatorname{rank}(di_1,\ldots,di_n,dK,\alpha)\le8\}
\]
has dimension at most one for any \(n\ge7\). Here \(\sigma\)
is the reference-pair radial speed in the unit-distance chart.

For a dimension-two orbit choose a varying pair distance and
relabel it as \(34\). On the compact lifted surface just
constructed, let \(f=1/I(z)\), the reference squared distance
divided by the fixed physical inertia. It varies along the
lifted orbit. Let \(X\) be the lifted reduced vector field.
The equation \(i_1=0\) gives \(Xf=2\sigma f\).
If \(Xf\) takes both signs on this surface, its zero set is
infinite because a finite set cannot disconnect a connected
surface. If \(Xf\) has one sign, then \(f\) is monotone on
every lifted trajectory. A forward limit set is nonempty
and invariant by compactness. The function \(f\) is constant on
that limit set, so it contains a complete trajectory in
\(Xf=0\). The flow is nowhere zero, giving infinitely many
points in this case as well. The normalization has finite
fibers, so their phase projections give infinitely many
points in the displayed set at the orbit's particular \(K,J\).

The real dimension of a semialgebraic set equals the
dimension of its Zariski closure~\cite[Theorem 3.20]{coste-semialgebraic}.
Complexifying that closure preserves its dimension.
Under the asserted dimension bound it contains only finitely
many curve components. A fixed pair contributing infinitely
many points must be constant on one of those components.
This proves the criterion using one real stationary section.

At the reversing root, the reference distance has a strict
local maximum with nonzero curvature, and derivatives
through order eleven vanish. In particular the reduced
vector field is tangent to \(Z_8\) there, annihilates \(K\),
and has \(X\sigma\ne0\). The section \(\sigma=0\) of \(Z_8\)
therefore has a unique smooth curve germ at the root. The
nonzero differential of \(K\) on \(Z_8\) remains nonzero on
the section, since the complementary flow direction
annihilates it. The resulting irreducible stationary
curve has finite fibers of \(K\).

\paragraph{Dimension bound on symmetric and collinear states.}
\label{sec:d2-symmetry}
For four equal masses the real phase states passing order 59
whose shapes are collinear or have a spatial symmetry form
a semialgebraic set of dimension at most one. All centered
velocities are included. The four two-dimensional shape
charts needed for this claim have \(z_3=(1,0), z_4=(0,0)\).
The other two points in each chart range over
\[
\begin{array}{c|cc|l}
 &z_1&z_2&\text{parameter domain}\\ \hline
\text{collinear}&(x,0)&(y,0)&0<x<y<1\\
\text{reflection with two fixed bodies}&(x,y)&(x,-y)&y>0\\
\text{reflection with two swapped pairs}&(x,y)&(1-x,y)&x<1/2,\ y>0\\
\text{half turn}&(x,y)&(1-x,-y)&y>0
\end{array}
\]
Relabeling and reflection give these domains. The last two
charts use a swapped pair as the reference, and collinear
overlaps are covered by the first chart. Higher rotational
symmetries are the square and centered equilateral triangle,
whose normalized shapes are isolated.

The file \path{dimension_two_symmetry.py} checks the homogeneous
inertia conditions at one rational point of each chart. It uses
the full kernel of the first and third inertia rows and forms
the five kinetic-homogenized equations of orders four through
eight. The degree-eleven Macaulay matrices have 364 rows and
645 columns. Full row minors at the following values of
\((x,y)\) are nonzero modulo 101:
\[
\begin{array}{c|c|r}
 & (x,y) & \text{minor modulo }101\\ \hline
\text{collinear}&(1/5,3/5)&6\\
\text{reflection with two fixed bodies}&(2/7,15/28)&52\\
\text{reflection with two swapped pairs}&(2/7,15/28)&61\\
\text{half turn}&(9/25,12/25)&89
\end{array}
\]
For each chart continue the pivot, division-free kernel,
coefficient scalings and minor as in
Section~\ref{sec:generic-shape-exclusion}. The product of the
pivot and minor is analytic and nonzero at the rational base.
Each parameter domain is connected, so its complement of
nonvanishing has empty interior and has semialgebraic
dimension at most one. A passing shape must lie in that
complement. The order-59 velocity fibers there are finite,
also at pivot loss and on the collinear chart. This proves
the phase dimension bound.

It follows that only finitely many pairs \((K,J)\) can have
infinitely many such phase states at the same pair. Indeed the
complex Zariski closure has finitely many components of
dimension at most one, and a rational invariant pair constant
at infinitely many points of a component is constant on it.
Outside this finite set of pairs, a stationary section of a
dimension-two orbit containing infinitely many real points can
be restricted to asymmetric noncollinear states.

\paragraph{A quadratic transverse section at a nonzero pair rate.}
\label{sec:d2-transverse-rate}
A nonzero reference rate allows the use of the rank-two
velocity chart of Section~\ref{sec:pair-rate}. Let \(X=\mathcal D\),
\(B=(F_3-F_4)_x+\gamma^2+\sigma^2\), and write \(I=I(z)\)
in this paragraph. At unit physical inertia, \(\sigma^2/\sqrt I\)
is one quarter of the square of the physical squared-distance rate.
On the constant-inertia locus, \(XI=-2\sigma I\) and
\(X\sigma=B-\sigma^2/2\). Thus
\[
 X\left(\frac{\sigma^2+2\varepsilon}{\sqrt I}\right)
   =\frac{2\sigma}{\sqrt I}(B+\varepsilon).
\]
At \(\sigma>0\), the section for this perturbed score is simply
\(B=-\varepsilon\). Its velocity degree after kinetic homogenization
is two, the same as for the unperturbed section. In fact if
\(N=\sum_i|w_i-\bar w|^2\), then the form on the velocity
directions is
\[
 U(z)(\sigma^2+\gamma^2)+
      \bigl((F_3-F_4)_x+\varepsilon\bigr)N=0.
\]

For every nonrigid equal-mass orbit this section contains an
asymmetric, noncollinear point of an orbit with the same \(K,J\),
with \(\sigma>0\) and \(XB<0\), for all sufficiently small
positive \(\varepsilon\). Choose a pair attaining the maximum
absolute squared-distance rate on the compact orbit closure.
The maximum is positive. Reverse time if necessary to make
the maximizing rate positive. It is a strict local maximum
along the complete trajectory through that point. Indeed the
rate is analytic and, if constant on an interval, would be
a nonzero constant on the complete trajectory, making the
squared distance unbounded. Its first nonconstant Taylor term
therefore has even order and negative coefficient. Since the
physical acceleration has the sign of \(B\), there are times
on either side where \(B\) is positive and negative, respectively,
with \(\sigma>0\) throughout a short segment between them.
By continuous dependence, a nearby point of the original
orbit, or its time reversal, supplies a segment with the same
strict signs. The sign changes make \(B\) nonconstant on this
segment. The zeros of \(XB\) and the times of collinearity or
spatial symmetry are finite there, by analyticity and
Section~\ref{sec:persistent-symmetry}. Their \(B\) values exclude
only finitely many choices of \(-\varepsilon\); shrink the positive
parameter interval to avoid them. Between the two endpoint values,
a downcrossing of \(B=-\varepsilon\) then has \(XB<0\).

On a lifted dimension-two phase surface, the equation
\(B=-\varepsilon\) has a real curve germ at such a point by
transversality. The germ stays asymmetric and noncollinear upon
restriction to a sufficiently small neighborhood. It projects to
infinitely many phase states since normalization has finite fibers.

At a point of \(Z_8\), the vector field \(X\) annihilates
\(di_1,\ldots,di_7,dK,\alpha\) by the inertia recurrence
and angular momentum conservation. For the latter row one can use
\(XA=-\sigma A/2\) and \(XU=\sigma U\) on \(Z_8\), which
also give the assertion at \(A=0\). Thus where \(XB\ne0\), the
order-seven rank bound is equivalent to
\[
 \det D_\mathrm{rate}=0,\qquad
 D_\mathrm{rate}=
 \begin{pmatrix}
   di_1\\ \vdots\\ di_7\\ dK\\ \alpha\\ dB
 \end{pmatrix}.
\]
The last row increases the rank by one because its evaluation
on \(X\) is nonzero. The determinant is independent of
\(\varepsilon\). At the noncentral physical states described
in Section~\ref{sec:d2-rank-test}, it can also be evaluated as
one \(4\) by \(4\) determinant after eliminating the five
independent rows there and \(dB\).
The exporter \path{dimension_two_rank.py} constructs the
bordered matrix and \(XB\).

For \(n\ge8\), let \(S_n(\varepsilon)\) be the asymmetric,
noncollinear real locus in \(Z_n\) with positive reciprocals,
\(J<K\), \(\sigma>0\), \(XB<0\), \(B=-\varepsilon\), and
\(\det D_\mathrm{rate}=0\). A dimension bound of at most one
on \(S_n(\varepsilon)\) for all sufficiently small positive
\(\varepsilon\) would leave only finitely many dimension-two
conserved pairs. A bound of zero would exclude dimension two.
Indeed each dimension-two pair has a real curve in its fiber
in every sufficiently small positive-parameter slice. It
therefore has a fiber of dimension at least two in the total
state-and-parameter set. This set has dimension at most two
if its parameter fibers have dimension at most one, or dimension
at most one if they have dimension zero. The assertions follow
from the semialgebraic fiber dimension bound
~\cite[Theorem 4.1 and Corollary 4.2]{coste-semialgebraic}. Equivalently, the total
set for \(0<\varepsilon<\delta\) is the graph of \(\varepsilon=-B\)
over the same rank locus with \(-\delta<B<0\). One can therefore
seek the corresponding bound of two, or one, on a single
parameter-free real set.

There is also a finite-slice criterion. For any integer \(m_0\ge1\)
there is an integer \(m_1\ge m_0\) such that every nonrigid
equal-mass orbit has a strict crossing on at least one slice
with \(\varepsilon=2^{-m}\), \(m_0\le m\le m_1\), after relabeling
and possibly reversing time. Indeed the set of centered unit-inertia
nonrigid constant-inertia initial data is compact by uniform
collision separation and the angular momentum gap
(Sections~\ref{sec:equal-collision-separation}
and~\ref{sec:angular-gap}). Limits remain constant-inertia data
by continuous dependence and analyticity, and retain the gap.
For each initial state choose one such dyadic parameter using
the crossing argument. Its crossing persists for nearby initial
states at the same parameter by transversality and the strict
shape and rate inequalities. A finite subcover yields \(m_1\).
Thus the same dimension conclusions follow if the respective
bounds hold on the slices of such a covering family. This
argument gives no numerical upper bound for \(m_1\).

There is an asymmetric equal-mass state on the unperturbed
section \(B=0\) with inertia derivatives through order eight
zero. The reference pair has a positive rate strictly larger
in absolute value than the other five, and that rate has a
strict local maximum. The ninth inertia derivative is negative.
The interval verifier \path{dimension_two_rate_control.py}
encloses the root at \(z_{1,x}=69/100\) and checks the
nonzero bordered determinant with \(dB\) as the last row.
The root Jacobian for the first eight inertia equations and
\(B=0\) is invertible in the other nine coordinates. The implicit
function theorem continues the root analytically to
\(B=-\varepsilon\) with the fixed position coordinate, and the
bordered determinant remains nonzero there.

\paragraph{A varying rate on a physical-acceleration section.}
\label{sec:d2-observed-tangent}
For a recurrent nonperiodic orbit use a nonperiodic pair from
Section~\ref{sec:recurrent-pair}. At unit physical inertia,
the physical squared-distance acceleration is $2\sqrt K\,B/U(z)$.
Define the rate observable $R=\sigma^2 U(z)$ and the acceleration
observable $H=B/U(z)$. The first is $\sqrt K/4$ times the square
of the physical squared-distance rate. The two observables
are algebraically independent on the phase surface, since the
physical rate and acceleration are independent there. Their
differentials are independent on a nonempty algebraic open subset.

Use the maximum absolute rate of this pair on the compact orbit
closure, choosing its positive sign by time reversal if necessary.
The crossing argument of Section~\ref{sec:d2-transverse-rate}
applies to $H=-\varepsilon$, since $H$ has the sign of the physical
acceleration. In the finite segment of that argument, also discard
times when $dR,dH$ are dependent on the phase surface. These times
are discrete by analyticity and Zariski density of the orbit, so
they exclude only finitely many values of $-\varepsilon$ on the
segment. Thus for every sufficiently small positive $\varepsilon$
there is an asymmetric noncollinear crossing with positive
$\sigma$, $XH<0$, and independent $dR,dH$ on the surface.
The stationary curve at the fixed $(K,J)$ then has an interval
of values of $R$.

The section equation is $B+\varepsilon U(z)=0$, still quadratic
after kinetic homogenization. Its curve tangent $v$ can be
scaled to satisfy $dR(v)=1$. Its full set of linear equations is
\[
 di_1(v)=\cdots=di_{n-1}(v)=dK(v)=\alpha(v)
       =d(B+\varepsilon U)(v)=0,\qquad dR(v)=1 .
\]
The signed angular differential also vanishes when $J=0$,
since $A\sqrt U$ stays identically zero on that phase surface.
The option \texttt{--observed-pair} of \path{dimension_two_rank.py}
exports the equations with this acceleration section. For
$n\ge9$ the first equations imply both bordered rank conditions
with the new section differential. Finiteness of the $R$ values
at each fixed $(K,J)$ on all sufficiently small positive sections
would exclude this recurrent nonperiodic branch.

\paragraph{Two velocity coordinates at fixed rate and angular invariant.}
\label{sec:d2-observed-velocity}
On the observed section fix a positive value of $R$ and write
$w=\sigma u$, so $u_3-u_4=(1,\eta)$. At a fixed shape the first and
third inertia equations, the radial equation, and the angular
equation are affine linear in the centered $u$. The last equation is
\[
 A(u)=\pm 4\sqrt{J/R},
\]
with zero on the branch $J=0$. At a noncentral shape the position
and force rows are independent and both annihilate the quarter-turn
of the centered positions. The radial row annihilates it as well.
If the radial row belonged to the span of the first two rows,
it would evaluate to zero on $u$, contrary to its normalization
to one. These three rows are therefore independent. The angular
row has nonzero evaluation on the quarter-turn, giving four
independent affine constraints and two remaining velocity coordinates.

With $N(u)=\sum_i|u_i-\bar u|^2$ and $A_x=(F_3-F_4)_x$, the kinetic
and acceleration equations in these coordinates are
\[
 N(u)=\frac{U(z)^2}{R}=\frac{K}{R I(z)},\qquad
 R(1+\eta^2)+U(z)A_x+\varepsilon U(z)^2=0 .
\]
The first follows from the virial identity and
$\sigma^2=R/U(z)$, and the second by substituting this scale into
$B+\varepsilon U(z)=0$. Higher inertia jets in the $u$ chart use
force multiplier $U(z)/R$, by rescaling time. Thus at fixed shape,
rate, and conserved pair the high-order velocity equations need
only two affine variables. The relatively periodic trajectories
still require a separate exclusion.

At a real shape the acceleration equation determines
$\eta^2$, leaving at most two choices of $\eta$.
Adding the transverse row $u_{3y}-u_{4y}=\eta$ to
the four affine velocity constraints gives rank five
unless
\[
 (F_1,F_2)=c(q_1,q_2)+d(\mathcal J q_1,\mathcal J q_2)
 \quad\text{for some }c,d\in\mathbb R,
\]
where $q_i=z_i-\bar z$. Indeed the kernel of the two
reference-pair rows can be represented, modulo
translation, by velocities supported on bodies $1,2$.
The radial inertia and angular rows on that kernel
are $(q_1,q_2)$ and its quarter-turn, which are
independent since $q_1,q_2$ cannot both vanish.
The third inertia row is $(F_1,F_2)$. This proves
the rank criterion. At rank five each choice of
$\eta$ and the angular sign leaves an affine line
of velocities. The kinetic test is a quadratic on
that line with strictly positive leading coefficient.
Thus at fixed shape, $K,J,R,\varepsilon$, there are
at most four real velocities per angular sign at
rank five. All later equations can be imposed on
one scalar per sign choice, with the displayed
force relation identifying the remaining shapes.

\paragraph{Selecting the rank-five chart on every nonrigid orbit.}
\label{sec:d2-rank-five-selection}
The exceptional force relation can be avoided when choosing
the reference pair for the general quadratic rate section
$B=-\varepsilon$. This applies to relatively periodic
orbits as well as nonperiodic ones.

Use centered physical positions $q_i$ and accelerations $F_i$,
and identify each real vector with its complex coordinate.
For a reference pair $e$, denote its complementary pair
by $\{i,j\}$ and set $\Delta_e=q_iF_j-q_jF_i$ in these complex
coordinates. Both centered positions cannot be zero at once
at a collision-free shape. Thus $\Delta_e=0$ is exactly the
rank loss in the preceding force criterion.

At least three pair distances vary on a nonrigid orbit.
With at most two variable distances, their squared sum is fixed
by inertia and their reciprocal sum is fixed by potential.
With two variables the latter is a strictly convex function of
one squared distance on the interval where both are positive,
so a level consists of finitely many points. Analyticity and
continuity then force all distances to be constant.

Suppose every varying pair had $\Delta_e=0$ identically.
First assume none of the four centered positions vanishes
identically. Away from discrete times where a centered position
vanishes, draw the graph of complementary pairs of the varying
edges. It has at least three edges. A connected component has
at least three vertices, since a graph with every component
of size at most two has at most two edges. Within that component
the ratios $F_i/q_i$ agree. The centering identities
$\sum_i q_i=\sum_i F_i=0$ force the same ratio for the fourth
body if it was outside the component. If instead one body
lies at the center identically, its acceleration vanishes
identically. At least one distance incident to it must vary.
Otherwise the other three centered radii would be constant,
and their sum-to-zero relation would fix all mutual distances.
The complementary pair of such a varying center distance
gives equal ratios for two of the three noncentral bodies.
Centering again forces the same ratio on the third.

In either case all accelerations are a common complex scalar
times the positions at a generic time. Zero total torque
forces the scalar to be real, since the inertia is positive.
Thus the orbit passes through a central configuration, which
forces a relative equilibrium by Section~\ref{sec:equal-central}.
This contradiction shows that some varying pair has
$\Delta_e\ne0$ off a discrete set of times.

Apply the quadratic crossing argument of
Section~\ref{sec:d2-transverse-rate} to this selected pair.
Its positive maximum absolute rate on the compact orbit closure
gives a segment with acceleration of both signs and positive
rate. The segment can be chosen on the original orbit,
possibly reversing time. On it the zeros of $\Delta_e$ are
finite, as are the other bad times in the crossing argument.
Discard their section values and shrink the positive parameter
interval. For every sufficiently small positive $\varepsilon$
there is then a strict crossing of $B=-\varepsilon$ at rank five.
On a dimension-two phase surface a real curve germ of this
section remains in the rank-five locus. Thus the unrestricted
dimension test can be made with $\Delta_e\ne0$ throughout
the tested germ. With the chosen reference edge relabeled
as $34$, \path{dimension_two_generic_fiber.py} offers
\texttt{--rank-five} to impose the corresponding open
condition in the exact generic-fiber problem.

\paragraph{Exact elimination on the remaining velocity line.}
\label{sec:d2-quadratic-line}
At rank five fix the shape, the radial and transverse reference
velocities, and the signed angular momentum. Solving the first
and third inertia equations and the signed angular equation
leaves an affine velocity line. Parameterize it by $s$ in any
nonzero pivot chart. The kinetic equation is
\[
 Q(s)=a s^2+b s+c=0,\qquad a>0.
\]
The section equation itself uses only the shape and the two
reference velocities. Divide the other polynomial equality
tests, including higher inertia jets and any required rank
minors, by $Q$. Write their remainders as $A_i s+C_i$.
These equalities have a common real solution on the kinetic
line precisely when
\[
 \begin{gathered}
 b^2-4ac\ge0,\qquad A_i C_j-A_j C_i=0\quad\text{for all }i,j,\\
 a C_i^2-b A_i C_i+c A_i^2=0\quad\text{for all }i.
 \end{gathered}
\]
If one $A_i$ is nonzero, the first family of equalities
makes $s=-C_i/A_i$ satisfy all remainders, and the second
family imposes $Q(s)=0$. If all $A_i=0$, positivity of
$a$ forces all $C_i=0$ and the discriminant condition
supplies a real root of $Q$. This covers double roots and
does not require a nonzero pivot among the higher jets.

The transverse sign can also be retained. Reduce $XB$ to
$ds+e$ modulo $Q$. In a chart with $A_i\ne0$, the strict
sign is $A_i(eA_i-dC_i)<0$. When all remainders vanish, the
minimum of $ds+e$ over the real roots of $Q$ is
\[
 \frac{2ae-db-|d|\sqrt{b^2-4ac}}{2a}.
\]
It is negative if and only if $2ae-db<0$ or
$(2ae-db)^2<d^2(b^2-4ac)$. The other strict conditions of
the rate section depend only on the shape, reference rates,
and signed angular value. Thus the rank-five section can
be projected onto these variables by exact low-degree
tests in the line coefficients, with no real velocity
solutions lost. The line fibers have at most two points.
The dimension of the resulting real semialgebraic
projection still has to be bounded.

\paragraph{An eight-dimensional velocity algebra on the section.}
\label{sec:d2-velocity-algebra}
Work in the rank-five chart at positive reference radial speed
$\sigma$. Write $F_i$ for the Newtonian acceleration at unit
reference length and set $Q_i=4z_i-\sum_j z_j$. Translation of
the velocities sets $w_4=0$. Use orientation so that the
quarter-turn $\mathcal J$ satisfies
$(\mathcal J Q_i)\cdot w_i=Q_i\wedge w_i$. The three rows of
the complementary velocity system are the restrictions of
$(Q_i)_{i=1}^4$, $(F_i)_{i=1}^4$, and
$(\mathcal J Q_i)_{i=1}^4$ to bodies one and two. Denote
this $3$ by $4$ matrix by $C$. The equations are the vanishing
of $i_1$ and $i_3$ and the prescription of $A=4L_z$.
In fact, $i_1=2\sum_i Q_i\cdot w_i$ and
$i_3=8\sum_i F_i\cdot w_i$.

Divide all velocities by $\sigma$ and write
$g=\gamma/\sigma$ and $\ell=A/\sigma$. The reference velocity
becomes $(1,g)$ and time is multiplied by $\sigma$.
For the new complementary velocities use the particular
solution $C^{\mathsf T}(CC^{\mathsf T})^{-1}b$ and add $s n$,
where $b$ is the right-hand side determined by $(1,g,\ell)$
and $n_j=(-1)^{j-1}\det C_{\widehat j}$. By Cauchy--Binet,
$D=\det(CC^{\mathsf T})=n\cdot n>0$. The leading kinetic
coefficient of $s^2$ in the sum of squared pair velocities
is $4n\cdot n-|n_1+n_2|^2\ge 2D$, with $n_1,n_2$ denoting
the two planar body blocks of $n$ in this expression.
This parametrization covers the real rank-five chart with no
choice of a pivot. The same formulas work over the complex
shape locus where the displayed denominators are nonzero.

Fix the shape and the invariants $J=UL^2_z$, $R=U\sigma^2>0$,
and the section parameter $\varepsilon$. The two sign
equations in the rescaled velocities are
\[
 \ell^2=16J/R,\qquad
 g^2=-1-\bigl((F_3-F_4)_x+\varepsilon\bigr)U/R .
\]
The kinetic equation is monic in $s$ after dividing by
its leading coefficient. Its target sum of squared pair
velocities is $4U^2/R$. These three relations have leading
monomials $s^2,\ell^2,g^2$ in lexicographic order. Since
they are pairwise relatively prime, the quotient has basis
$s^a\ell^b g^c$ with $a,b,c\in\{0,1\}$. This applies even
when one of the squared signs vanishes or the kinetic equation
has a double root. The same monic reduction works with
the shape and the section parameters left as variables
after inverting the indicated denominators.

For each further equality take its multiplication matrix on
this quotient. The horizontal block of these matrices has
rank eight precisely when the equalities have no common
complex solution in the chart at the fixed data. Indeed, its
image is the generated ideal, and a proper ideal in a finite
algebra over $\mathbb C$ is contained in the kernel of a
character. Any physical passing data therefore satisfy all
maximal minors of this block. Real membership can be checked by
the two sign equations and the kinetic quadratic, then by the
remaining jet equalities and real inequalities. This retains
the transverse sign test even at repeated roots.

The verifier \path{dimension_two_velocity_algebra.py} computes
the inertia tests in this quotient by taking Taylor coefficients
of the Newtonian initial-value problem with gravitational factor
$U/R$. In particular the quotient is used on the initial
parameters. The computation does not differentiate the
kinetic and section relations as identities along a trajectory.
For a squared edge series $S$ and inverse cube series $T$, it
uses $S T'=-(3/2)S'T$, then sums the coefficients of $ST$
over the six edges to form the potential. The positive-order
potential jets give the inertia tests by Lagrange--Jacobi.
Independent physical-time Taylor expansion checks the time
rescaling, angular and kinetic normalizations, and potential
jets. The eight-row rank condition is a projected necessary
equation on the general section. Its global real dimension
has yet to be bounded.

\paragraph{Dimension bounds on four shape hypersurfaces.}
\label{sec:d2-shape-hypersurfaces}
For four equal masses, take the union of the shape hypersurfaces
with cocircular bodies, three collinear bodies, two equal distances
sharing an endpoint, or two equal distances on disjoint pairs.
The physical phase states in this union passing the first 59 inertia
tests form a semialgebraic set of dimension at most two.
Consequently their part of the quadratic section has dimension
at most one for all sufficiently small positive $\varepsilon$.
A dimension-two orbit staying in this union can occur at
only finitely many pairs $(K,J)$.

As in Section~\ref{sec:d2-symmetry}, it suffices to give
connected three-dimensional shape charts and one projective
exclusion on each, allowing finitely many relabelings and
reflection. For three collinear bodies, normalize the endpoints
of that triple to $(1,0),(0,0)$. The middle point is $(x,0)$
with $0<x<1$, and the fourth lies in the open upper half-plane.
The all-collinear overlap already has phase dimension at most
one. For cocircular shapes, use the unit circle with the first
angle fixed and the three other angles in increasing order
between zero and $2\pi$. This gives a connected analytic chart.
Its shape image is semialgebraic, using the circle equation and
cyclic order in place of angles.

For equal distances sharing an endpoint, put the two opposite
endpoints at $(1,0),(0,0)$. The common endpoint is on the
perpendicular bisector and the fourth body ranges over the plane,
with collisions removed. For equal distances on disjoint pairs,
fix one pair at $(1,0),(0,0)$ and write the second as $z,z+e$
with $z\in\mathbb R^2$ and $e$ a unit vector. In both parameter
spaces the removed collision sets have codimension two, so
the domains stay connected.

For the case of three collinear bodies, take
$z_1=(5/9,0)$ and $z_2=(0,4/3)$ in the unit chart $z_3=(1,0)$,
$z_4=(0,0)$. For the cocircular case, use the rational
cocircular shape of Section~\ref{sec:gram-flow}, normalized
to the same unit chart. Relabeling places the base in the
chosen cyclic order. The file \path{dimension_two_symmetry.py}
verifies the degree-eleven Macaulay matrices through order eight
at these two bases. Both have 364 rows and 645 columns. The
selected maximal minors are $81$ modulo $101$ and $65$ modulo
$103$, respectively. The reflection base with two fixed bodies
from Section~\ref{sec:d2-symmetry} already lies on the incident
equality chart, with $r_{13}=r_{23}$. The half-turn base lies on
the disjoint equality chart, with $r_{12}=r_{34}$.
Their earlier exclusion certificates therefore serve on
the two equal-distance charts.

Continue the corresponding cleared pivot and minor on each
connected chart. The product is real analytic and nonzero at
the base, so the passing shapes lie in a semialgebraic set with
empty interior and dimension at most two. The order-59 finite
velocity fibers keep the phase dimension at most two. The
map to $-B$ has fibers of dimension two over at most finitely
many real numbers, by the semialgebraic fiber dimension bound.
This proves the bound for all sufficiently small positive
parameters, including after imposing the rank equations.
Likewise the map to $(K,J)$ has fibers of dimension two at
only finitely many pairs. A dimension-two orbit staying in
the union contributes a fiber of dimension at least two.
Indeed its normalized phase arc has complex Zariski closure
of dimension two, and is contained in that semialgebraic fiber.
The dimension of the fiber agrees with the dimension of its
real Zariski closure.

\paragraph{Rank drop on the order-eight section.}
\label{sec:d2-rate-rank-drop}
For every \(0\le\varepsilon\le10^{-17}\), there is an asymmetric
point of the transverse section passing the first eight inertia
tests with invariant rank exactly eight at order seven. Its
reference rate is positive and strictly larger in absolute value
than the other five. These points fail the ninth inertia condition.

The verifier \path{dimension_two_rank_drop.py} uses \(w_{2,y}\)
as the free coordinate on the section, in an interval of radius
\(10^{-8}\) centered at \(-0.83486402704171281\). Uniform interval
contraction gives a unique analytic graph of the other nine
coordinates at every parameter in the stated range. The nine-row
minor of \(D_\mathrm{rate}\) obtained by dropping the angular row
and the free coordinate is invertible throughout. Here \(J>0\),
so the calculation uses \(dJ\) in place of \(\alpha\). The
Schur complements at the two endpoints have opposite strict
signs. Each fixed-parameter graph therefore contains at least
one rank-drop point. Its rank-drop points are isolated because
the analytic determinant is nonzero at the endpoints. Throughout
the box \(XB<0\) and \(i_9<0\).

One extra determinant uses the eighth jet differential and \(K\),
\[
 \det\begin{pmatrix} di_1\\ \vdots\\ di_8\\ dK\\ dB \end{pmatrix}=0.
\]
It is necessary on a dimension-two orbit because the rows
through \(dK\) annihilate the tangent plane at smooth phase points,
so adjoining \(dB\) can raise their rank to at most nine.
The determinant then vanishes on the whole phase closure.
The dimension criteria above apply to the smaller sections
obtained by imposing this equation as well.
At a regular point of the order-eight section the determinant
tests whether \(K\) is stationary on its curve.
The verifier checks it is nonzero throughout the same box,
excluding that rank-drop branch already using the order-eight
differentials. The Singular export supplies both determinants.

\paragraph{Generic-fibre test for the unrestricted slice.}
\label{sec:d2-generic-fibre}
There is an exact test using two coefficient fields in place
of a dimension calculation in the full phase ring. Remove
\(\varepsilon\) from the equations by retaining \(B\) as a
phase function, and work where \(B\ne0\) and \(XB\ne0\).
For a noncollinear shape, interchanging bodies one and two
if necessary gives \(z_{1,y}\ne0\), leaving the reference
pair unchanged. Impose the desired inertia and rank conditions
on this one open chart. The fibre exporter
\path{dimension_two_generic_fiber.py} also inverts the reference
rate, the inertia, the potential and the shape-motion term.
These factors are nonzero on the physical positive-parameter
slice.

Keep either \(z_{2,x}\) or \(z_{2,y}\) as an unknown and
treat the other three position coordinates as independent
transcendentals. The first inertia equation is linear in the
velocities. Its coefficient in \(w_{1,y}\) for the first choice,
or in \(w_{1,x}\) for the second choice, is already a nonzero
element of the coefficient field. A one-variable elimination
block puts that linear pivot first without expanding the
substitution in the higher derivatives.

A unit ideal over the rational function field implies that
the projected phase locus satisfies a nonzero polynomial
in the three parameter coordinates, obtained by clearing the
denominators of the unit identity and of the velocity substitution.
Two unit ideals suffice to bound the real dimension of the
position image by two. Indeed a smooth stratum of dimension
at least three has a three-coordinate projection with open
image. Among those coordinates are both coordinates of some body.
An interchange of bodies one and two, which preserves the
reference pair and the rank conditions, places that body first.
Thus one of the two tested projections would have open image. The order-59 velocity fibres are
finite there. This bounds the full real phase locus by two
dimensions for orders at least 59 and at least the order used
in the fibre tests. Applying the fibre dimension bound to
\(-B\) gives dimension at most one for all sufficiently small
positive-parameter slices. This procedure applies even if
only the order-eight equations were needed in the generic
tests.

Each bordered determinant can be imposed by introducing a
ten-coordinate vector of squared norm one in its right kernel.
For real matrices this is exactly the determinant equation.
If both determinants are imposed, the two kernel vectors can
be chosen independently, including where the common rows
have deficient rank. The characteristic-zero generic-fibre
calculations use the corresponding polynomial system with
these vectors as additional unknowns. Emptiness over the
function field suffices, since every real point of the rank
locus lifts. The calculation of the two unit identities
remains to be completed.

\section{Finite complex limits and local collision exclusions}
\label{sec:finite-complex-limits}

The collision calculations below apply to a local complex Newtonian
arc with fixed $I\ne0$, $U$, and $L$, satisfying $2T=U$ and having
bounded positions and signed distances with convergent Puiseux
expansions in $t-t_*$ at a finite time $t_*$. The calculation for a
phase curve in the next paragraph supplies these hypotheses at each
finite shape end. An arc already satisfying them can be used directly,
as in Section~\ref{sec:d2-transverse-divisor}. A
\emph{true coincidence} means that
both circular components of a limiting separation vanish. A squared
distance can also vanish for a nonzero complex separation because
the Euclidean square is extended bilinearly.

\paragraph{Local physical time.}
Use the smooth projective model of a one-dimensional reduced
phase closure and pass to finite local covers as needed.
At a branch where all squared distances are finite, at least one
has nonzero limit by the inertia identity. Use that pair to orient
the centered Cartesian positions $Q(\tau)$, where $\tau$ is a local
parameter. These positions are holomorphic after a finite cover.
Indeed each remaining position relative to the pair has circular
components whose sum and product are bounded, as follows from its
squared distances to the endpoints and the nonzero reference length.
Those components are algebraic and hence bounded meromorphic
functions after passing to a smooth model.

For a mass inner product extended bilinearly, write
$\langle P,R\rangle_m=\sum_i m_i P_i\cdot R_i$. Restoring the common
rotation angle $\theta$ gives
\[
 \begin{aligned}
 H(\tau)&=\langle Q_\tau,Q_\tau\rangle_m
                  -\langle JQ,Q_\tau\rangle_m^2/I,\\
 (dt/d\tau)^2&=H(\tau)/(U-L^2/I),\qquad
 d\theta=(L/I)\,dt-I^{-1}\langle JQ,Q_\tau\rangle_m\,d\tau .
 \end{aligned}
\]
These equations follow from angular momentum and the kinetic constraint.
The nonrigid orbit has $U-L^2/I>0$. Hence the time differential and the
rotation differential are holomorphic after a finite cover, and time
has a finite limit. The reconstructed positions and signed distances have
convergent Puiseux expansions in $t-t_*$. The Newton equations and
conservation laws hold in those expansions by continuation. Below
shift the limiting time $t_*$ to zero.

\paragraph{Regular physical time over nonvanishing distances.}
On a dimension-one phase closure of a nonrigid orbit, restrict
to points with finite nonzero signed distances. Choose a
reference pair with nonzero square and use physical scale,
with $I$ fixed. The signed shape reconstruction there is
finite in its reference frame, by the coordinate argument
above. The finite velocity projection of
Section~\ref{sec:complex-velocity-proper} then extends the
phase closure over these shapes without any velocity pole.
The parameters $U$ and $J=UL^2$ stay at their physical values.

This phase curve is smooth throughout the open chart. The
analytic reduced Newtonian flow preserves it, and would
preserve its discrete singular set. Each singular point
would therefore be stationary. In fact even the shape
projection of the reduced vector field is nonzero there.
If the centered positions were instantaneously fixed in the
frame of the reference pair, the physical velocity in that
frame would be a scalar multiple of the quarter-turn of the
positions. The equations $I=\mathrm{const}$ and $2T=U$
would then give $L^2=IU$ over $\mathbb C$, contradicting
the fixed nonrigid parameters $L^2<IU$. Thus the physical
time differential on the phase normalization is holomorphic
and nonvanishing at every point of this chart. Its zeros and
poles can occur only at shape infinity or at vanishing signed
distances. At finite shape, the time differential is
holomorphic also at the vanishing distances by the preceding
local time calculation.

\paragraph{A pair with bounded external force.}
Suppose a vanishing edge has relative vector $u$, pair mass sum $M_e$,
and bounded relative force from the other bodies. Then
$u''=-M_e u/r_e^3+O(1)$. Let $p,q\ge0$ be the orders of its circular
components and put $r_e\sim\beta t^{(p+q)/2}$ with $\beta\ne0$.
If the coincidence is true, take $0<p\le q$. The force on the first
component is singular, with exponent $p-3(p+q)/2$. If $p=1$ then
$q\ge1$, so the force exponent is at most $-2$, whereas the second
derivative after a linear leading term has exponent greater than $-1$.
For $p\ne1$ the first balance gives $p+q=4/3$. In the second component
$q=1$ is again impossible, because its leading force would have order
$-1$. The two nonzero leading second derivatives then give
$p(p-1)=q(q-1)=-M_e/\beta^3$. As $p+q=4/3$, this yields
\[
 p=q=2/3,\qquad r_e\sim\beta t^{2/3},\qquad \beta^3=9M_e/2.
\]
If the coincidence is nontrue, take $p=0,q>0$. The nonzero component
has a singular force of exponent $-3q/2$. A bounded Puiseux position
has no second derivative term of exponent at most $-2$, so $q<4/3$.
The vanishing component has force of exponent $-q/2$. For $q\ne1$ the
second derivative balance would give $q=4/3$. Therefore $q=1$ and
$r_e\sim\beta t^{1/2}$. No reality assumption on the limiting
positions or root branches is needed for these balances.

\paragraph{Exactly two vanishing distances.}
The potential pole must cancel. In particular the two lengths have
the same order and their leading coefficient ratio is minus the ratio
of their positive mass products. Thus the ratio of their leading
squared distances is positive real.

If the edges are disjoint, both pairs have bounded external forces.
One true and one nontrue coincidence have different distance orders,
so they cannot cancel. If both are true, the cubes of their leading
coefficients have positive real ratio by the pair balance above. This
contradicts the negative real ratio required by the potential.
Thus the disjoint case requires two nontrue coincidences, both with
distance order $1/2$.

If the edges meet, label them $12,13$. A true coincidence or two
nontrue coincidences in the same circular component would make the
third square $s_{23}$ vanish. The remaining case has opposite
components vanishing. Write $u=q_2-q_1$, $v=q_3-q_1$ with
$u^+\to A\ne0$, $v^-\to B\ne0$ and $u^-,v^+\to0$. Their vanishing
components have a common order $p>0$. If $k$ is the leading inverse
cube of $12$ including its power of $t$, the inverse cube of $13$
is asymptotic to $-\Gamma k$, with $\Gamma=(m_2/m_3)^3>0$.
The leading equations are
$(u^-)''\sim m_3\Gamma Bk$ and $(v^+)''\sim-m_2 Ak$.
If $p=1$ these would have force exponent $-3/2$, impossible after
a linear leading term. Otherwise $p-2=-3p/2$ yields $p=4/5$.
The ratio of leading squares would then be
$(B/A)(v^+/u^-)_0=-m_2/(m_3\Gamma)<0$, contradicting potential
cancellation. The same argument rules out two adjacent nontrue edges
of opposite circular types as the only vanishing edges of maximal
order, even if other edges vanish more slowly.

\paragraph{A triangle with three vanishing distances.}
Suppose exactly three edges vanish and at least one endpoint pair
truly coincides. They must form a triangle, since a zero involving
either member of a true pair also involves the other. If only one
coincidence is true, label it $12$. Use $u=q_2-q_1$, $v=q_3-q_1$
with $v^+\to B\ne0$. Put $p=\operatorname{ord}u^+$,
$q=\operatorname{ord}u^-$ and $r=\operatorname{ord}v^-$, all positive.
The squared orders of $12,13,23$ are $p+q,r,$ and
$\operatorname{ord}(v^--u^-)$. If $r<q$, or $r=q$ with no cancellation
in that difference, $12$ would give a lone leading pole. Otherwise
the largest order is attained by $12$ and one nontrue edge. Exchange
1 and 2 if necessary so this edge is $13$. Then $r=p+q>q$, and $23$
has squared order $q$.

The equations for $(u^-)''$ and $(v^-)''$ are both dominated by
the force from $12$ applied to $u^-$. Their common exponent is
$q-3r/2$. If $q\ne1$ the first equation yields $r=4/3$, and the
second then requires $r=q$, impossible. Thus $q=1$. The second
equation gives $r-2=1-3r/2$, so $r=6/5$ and $p=1/5$.
Write $u^+\sim A t^p$, $u^-\sim C t$, $v^-\sim D t^r$, and write
$k_0$ for the coefficient of the leading inverse cube of $12$.
With $\Gamma=(m_2/m_3)^3$ as above, the plus equation of $u$
and the minus equation of $v$ give
\[
 p(p-1)A=m_3\Gamma B k_0,\qquad
 r(r-1)D=-m_2 C k_0.
\]
The squared-distance coefficient ratio is thus
$BD/(AC)=(2/3)(m_3/m_2)^2$. The potential requires
$(m_3/m_2)^2$, a contradiction. This excludes exactly one true
coincidence in the vanishing triangle.

If all three bodies truly coincide, all three lengths must have
the same order. Otherwise the maximum squared order is attained
by two edges, say $12,13$. With distinct orders in one circular
component these two edges have opposite orderings in the two
components. If the orders agreed in that component, the third
edge could only have equal or higher squared order, which is
inconsistent with exactly two maximal edges and cancellation.
Thus, after choosing the components, $u^+$ has order $p$ strictly
below that of $v^+$, and $v^-$ has order $s$ strictly below that of
$u^-$. Then $(u^+)''$ and $(v^+)''$ are both dominated by nonzero
multiples of the force $k_{12}u^+$, so must have the same order.
This needs $p=1$, since the leading derivative of a smaller
nonlinear power cannot have the same order as that of the larger
power. Similarly $s=1$ from the two minus equations. But then
the squared order of $12$ exceeds two, so its force $k_{12}u^+$
has exponent below $-2$, impossible for the bounded position.
This proves equality of the three squared orders. In each circular
component the minimum of the three edge orders is attained at
least twice by the triangle relation. Equality of the squared
orders then forces all plus orders to be the same $p$, and all
minus orders the same $q$.

Assume the three colliding masses are equal to $m$. Let $x,y$ be
the leading plus and minus coefficient vectors in the triple center,
and write $r_e\sim\beta_e t^{(p+q)/2}$ on the three edges. Let $D$
be the centered acceleration matrix with weights $\beta_e^{-3}$.
If $p+q<4/3$, a component of order other than one has a leading
second derivative strictly more singular than every force term,
which is impossible. If $p+q>4/3$, the forces would be more
singular and must vanish at leading order, so $Dx=Dy=0$. The
matrix is nonzero on the two-dimensional centered label space,
so $x,y$ would be proportional there. In this case write
$\zeta=(x_3-x_1)/(x_2-x_1)$. Vanishing of the forces at bodies 1
and 2 gives $\zeta^2=\pm1$ and $(\zeta-1)^2=\pm1$, since a
leading distance is a common constant times the corresponding
scalar difference, up to sign. There is no such $\zeta$ with all
three differences nonzero. Hence $p+q=4/3$.

The leading equations are $Dx=p(p-1)x$, $Dy=q(q-1)y$. The
leading potential coefficient is zero, so the pair-force identity
gives $\langle x,Dy\rangle_m=0$. By symmetry and the fact that
at least one eigenvalue is nonzero, $\langle x,y\rangle_m=0$.
The inertia identity on the triple then gives $\sum_e\beta_e^2=0$,
while the potential gives $\sum_e\beta_e^{-1}=0$. These force
$\sum_e\beta_e=\sum_{e<f}\beta_e\beta_f=0$, so the three $\beta_e$
are a common factor times the three cube roots of unity. The
inverse cubes are therefore equal and $D$ is scalar on the
centered space. This gives $p=q=2/3$ and $\beta_e^3=27m/2$.
The leading triangle is complex collinear, since its Gram
determinant vanishes for these three squared distances. Thus a true
triple branch at equal masses would have null leading inertia and
specific cube-root phases. The exact coefficient
comparisons are checked in \path{finite_complex_limits.py}.

\paragraph{Excluding the true triple for four equal masses.}
We now exclude a true triple coincidence at a finite complex end
when the fourth mass also equals the first three. Let $u_i$ be the
positions relative to the triple center and $w$ the position of the
fourth body relative to that center. A true triple is separated from
the fourth body in squared distance, since otherwise the inertia would
vanish. Its exterior limiting square equals $4I/(3m)>0$. Use length
and time units such that $w(0)^2=1$ and the common gravitational mass
is $m=2/27$. Write $\tau=t^{1/3}$. The leading inner signed distances
are the three cube roots of unity times $\tau^2$ by the previous result.

Let $\omega^2+\omega+1=0$ and $\xi=(1,\omega,\omega^2)$. After
relabelling the triple and choosing complex orthogonal spatial axes,
the leading $u_i$ are $(\xi_i/(\omega-1),0)\tau^2$. Indeed the leading
line is nonisotropic because its pair squares are nonzero. Along its
unit direction the three cyclic differences have the same squares as
the three signed roots. The signs relating differences to roots must
all agree by the cyclic sum, and can be absorbed in the choice of unit
direction. Permuting labels gives the displayed order. Put $w(0)=(x,y)$,
$x^2+y^2=1$. Its first time derivative is $\Omega Jw(0)$ with
$\Omega=L/I$, by differentiating inertia at the limit and using angular
momentum. The internal inertia derivative and angular momentum both
tend to zero by $u_i=O(t^{2/3})$, $u_i'=O(t^{-1/3})$. The exterior signed
distances limit to $\varepsilon_i\in\{1,-1\}$. Cyclic relabelling and a
cube-root change of $\tau$ allow the four choices
$(+,+,+),(-,-,-),(+,+,-),(+,-,-)$.

The position series in $\tau$ obey an exact recurrence. The physical
second derivative of $c_k\tau^k$ is $k(k-3)c_k\tau^{k-6}/9$.
The internal force is $\tau^{-4}$ times the force evaluated on
$u_i/\tau^2$. Its leading inverse cubes in these scaled coordinates
are all one. Hence its linearization on centered coefficients is
$-3m(1_2-3P_\parallel)$ on each label mode, where $P_\parallel$ projects
onto the leading spatial line. Its two eigenvalues are $4/9$ and
$-2/9$. Beyond degree two the only root of the indicial equation
is $k=4$ in the parallel component. There are no noninteger degrees:
at a first such degree the recurrence would be homogeneous, with
invertible indicial matrix for $u$ or a nonzero second derivative
coefficient for $w$. Thus the free parallel coefficient at degree
four has entries $p\xi_i+q\xi_i^2$, and no further coefficients are
free. The exterior starts at degrees zero and three, with values
$(x,y)$ and $\Omega(-y,x)$.

The verifier \path{true_triple_puiseux.py} constructs the recurrence
over $\mathbb Q(\omega)$ with $y^2=1-x^2$. For a squared-distance series
with constant coefficient $s_0\ne0$, the coefficient of its signed
inverse cube is computed by
\[
 b_n=-\frac{1}{2n s_0}\sum_{j=1}^n(2n+j)s_j b_{n-j}.
\]
This follows from $s b'=-(3/2)s'b$ and accommodates either initial
sign. It is applied to the inner scaled distances and the unscaled
exterior ones. The exterior force on each internal body is its raw
force minus the triple average, and $w''$ is minus four times that
average. At each degree the two indicial divisors recover the
internal coefficient from the earlier ones. The inertia used in the
calculation is $m\sum_i u_i^2+(3m/4)w^2$.

Here are the polynomial eliminations, writing $I_k$ for its coefficient
at degree $k$, $\eta=2\omega+1$, and $S=\sum\varepsilon_i$. For all
sign choices
\[
 I_6=-\frac{2}{27}\left(-\frac34\Omega^2+(3+\eta)q+\frac{2S}{27}\right).
\]
For mixed signs, $I_8=4pq/63$ plus a nonzero multiple of $x$, and
$I_{11}$ is a nonzero multiple of $\Omega y$. If $q=0$, then $x=0$
and $\Omega\ne0$ by the first two equations, so $y=0$ is impossible.
Eliminate $q,p$ using $I_6,I_8$. In each of the branches $\Omega=0$
and $y=0,x=\pm1$, the numerators of $I_{10},I_{12}$ are univariate
and coprime over $\mathbb Q(\omega)$.

For uniform signs, $I_8=4pq/63$. In the branch $q=0$, $I_6$ fixes
a nonzero $\Omega^2$ and $I_{12},I_{15}$ require
$x(5x^2-3)=0$ and $\Omega y(5x^2-1)=0$. The former precludes
$y=0$, so the factors give a contradiction. In the branch $q\ne0$
we have $p=0$. Eliminate $q$ by $I_6$ and set $W=\Omega^2$ and
$z=x/\eta$. The coefficients $I_{12},I_{18}$ become rational
polynomials in $z,W$. Their specializations are coprime when
$W=0$ or $z=\pm1/\eta$, excluding $\Omega=0$ and $y=0$. In the
remaining branch, divide $I_{15}$ by $\Omega y$ and a nonzero
constant. The resulting equation is
\[
 513Wz-1575z^2-152\varepsilon_1 z-105=0.
\]
It excludes $z=0$ and determines $W$. On substituting that value,
the numerators of $I_{12},I_{18}$ are again coprime in $z$ over the
rationals. The verifier checks each coprimality by an exact
B\'ezout identity. Thus all four exterior sign choices are excluded.

\paragraph{Three nontrue zeros cannot form a path.}
With exactly three vanishing edges and no true coincidence, the
graph cannot be a star. Two of its edges at the center would have
the same vanishing circular component, giving another zero between
their endpoints. A path would have to alternate the vanishing
component. We now exclude that case for any positive masses.

Label the path $12,23,34$, set $u=q_2-q_1$, $v=q_3-q_2$,
$w=q_4-q_3$, and choose the nonzero limiting components
$A=u^+(0)$, $B=v^-(0)$, $C=w^+(0)$. Number the path edges $1,2,3$,
with pair mass products $P_i$ and inverse cubes $k_i$. The singular
parts of the relative accelerations are
\[
 \begin{aligned}
 u''&=-M_1 k_1 u+m_3 k_2 v+O(1),\\
 v''&=m_1 k_1 u-M_2 k_2 v+m_4 k_3 w+O(1),\\
 w''&=m_2 k_2 v-M_3 k_3 w+O(1),
 \end{aligned}
\]
where $M_i$ is the mass sum of the corresponding edge.
If all three squared orders agree at $p$, the $u^-$ equation
requires $p=4/5$, since the force $m_3 k_2 v^-$ has exponent
$-3p/2$. Write the leading signed distance coefficients as $\beta_i$
and $\Lambda(x)=x(x-1)$. The three vanishing components then give
\[
 \Lambda(p)\frac{\beta_1^2}{A}=m_3 B\beta_2^{-3},\qquad
 \Lambda(p)\frac{\beta_3^2}{C}=m_2 B\beta_2^{-3},\qquad
 \Lambda(p)\frac{\beta_2^2}{B}=m_1 A\beta_1^{-3}+m_4 C\beta_3^{-3}.
\]
Eliminating $A,C$ gives $P_2/\beta_2=P_1/\beta_1+P_3/\beta_3$,
contrary to cancellation of the leading potential. A unique maximal
order is impossible as well. If two edges have maximal order they
cannot be adjacent, by the opposite-type argument for double zeros.

Thus the two outer edges have squared order $p$ and the middle edge
has order $q<p$. Write $u^-\sim a t^p$, $w^-\sim c t^p$,
$v^+\sim b t^q$, and put $K_i=\beta_i^{-3}$ for the leading inverse
cube coefficients. The potential gives $P_1/\beta_1+P_3/\beta_3=0$.
Define the difference of relative squared-distance corrections
\[
 \Delta=\frac{s_{12}}{\beta_1^2 t^p}-\frac{s_{34}}{\beta_3^2 t^p}.
\]
Since the middle potential is the only other divergent term,
\[
 \Delta\sim D t^e,\qquad e=(p-q)/2,\qquad
 D=\frac{2P_2\beta_1}{P_1\beta_2}\ne0 .
\]
The plus equations of $u,w$ have leading forces at exponent
$-3p/2$, so $p<4/3$. Their first relative corrections have order
$h=2-3p/2$. With $K=-M_1K_1+M_3K_3\ne0$, their normalized
difference $\Delta_+=u^+/A-w^+/C$ is asymptotic to
$K t^h/\Lambda(h)$ whenever $h<1$, as in all cases below.

First take $p=1$. For $q<1/2$ the leading second derivative of
$v^+$ is more singular than all its forces. For $q>1/2$ its
leading forces from $12,34$ must instead cancel, so
$m_1 K_1 A+m_4 K_3 C=0$. Together with the leading potential
cancellation, this gives $a/m_3=c/m_2$. The middle force cancels
in $(u^-/a-w^-/c)''$, leaving $O(|t|^{-1/2})$. With its linear
term zero, $u^-/a-w^-/c=O(|t|^{3/2})$. The plus relative differences
are also of order at least $1/2$, so $\Delta=O(|t|^{1/2})$,
inconsistent with $e<1/4$.

At $p=1,q=1/2$, the $u^-,w^-$ corrections at order $t^{5/4}$
come from $m_3 k_2 v^-,m_2 k_2 v^-$, respectively. The plus
corrections enter later, so the coefficient of $\Delta$ at
$t^{1/4}$ is
\[
 \frac{K_2 B}{\Lambda(5/4)}\left(\frac{m_3}{a}-\frac{m_2}{c}\right)
 =\frac{\Lambda(1/2)}{\Lambda(5/4)}\frac{m_3\beta_1}{m_1\beta_2}
 =-\frac45\frac{m_3\beta_1}{m_1\beta_2} .
\]
The second equality uses $\Lambda(1/2)b=m_1 K_1 A+m_4 K_3 C$
from $v^+{}''$, the leading potential cancellation, and $Bb=\beta_2^2$.
This is incompatible with $D=2m_3\beta_1/(m_1\beta_2)$.

Now take $p\ne1$. The leading $u^-$ force must be the middle
one, since its derivative is more singular than the self term
at order $-p/2$. Thus $p=2-3q/2$, giving $4/5<p<4/3$.
Both minus equations give $\Lambda(p)a=m_3 K_2 B$ and
$\Lambda(p)c=m_2 K_2 B$, so again $a/m_3=c/m_2$. The difference
of their relative corrections is
\[
 \Delta_- =\frac{u^-/a-w^-/c}{t^p}
 =\ell t^{1-p}+\frac{K}{\Lambda(p+h)}t^h+o(|t|^h),
\]
obtained by canceling the middle force before integrating. Here
$\ell=0$ for $p>1$. The squared corrections are products of the
two normalized circular components, so to leading order their
difference is $\Delta_++\Delta_-$. More explicitly the error is
$o(|\Delta_+|+|\Delta_-|)$, since each normalized component tends to one.

If $p>1$, the coefficient at $t^h$ is
$K(1/\Lambda(h)+1/\Lambda(p+h))\ne0$, because the sum of the two
denominators is $(5p^2-12p+8)/2>0$. Thus $h=e$, $p=8/7$ and
$q=4/7$. If $p<1$, then $h>e$ and $h>1-p$, so $\ell$ must be
nonzero and $1-p=e$. This gives $p=10/11$, $q=8/11$.

In both remaining cases, the leading $v^+$ force from the two
outer edges cancels by $a/m_3=c/m_2$ and the potential ratio.
Its coefficient at exponent $-3p/2+e=q-2$ therefore comes from
the difference of the plus corrections minus $3\Delta/2$,
multiplied by $m_1 K_1 A$. The middle self term in $v^+$ is of
higher order. At $p=8/7$, the coefficient of $\Delta_+$ at $t^e$
is $3D/2$, since $\Lambda(h)=-10/49$ and
$\Lambda(p+h)=30/49$. The force coefficient is zero, contrary
to $\Lambda(q)b\ne0$. At $p=10/11$ the plus difference is of
higher order, so $\Lambda(q)b=-3m_1 K_1 A D/2=-3\Lambda(p)b$.
The last identity uses $\Lambda(p)a=m_3 K_2 B$ and the formula
for $D$. Both $\Lambda(q)$ and $\Lambda(p)$ are negative, so
this is impossible. This excludes the path with three zeros.

\paragraph{Nontrue triangles and cycles.}
Thus any three-edge zero graph is a triangle. If all three
separations are nonzero, they must have one common vanishing
circular component. The three orders there are equal, since
their minimum is attained at least twice by the triangle sum
and a unique larger order would give an uncanceled potential
pole. For equal masses in this triple, let $p$ be this common
squared order. Center the triple and write $x$ for the limiting
nonvanishing circular coordinates and $y$ for the leading order
$p$ coefficients of the vanishing coordinates. Write $D$ for
the leading acceleration matrix. If $p<4/3$, the vanishing
equations require $p=1$, because for $p\ne1$ their derivative
is more singular than the force of order $-p/2$. If $p>4/3$,
both $Dx$ and $Dy$ must vanish, the first by boundedness of the
position and the second by the exponent comparison. This gives
the impossible equal-mass zero-force shape already excluded above.
At $p=4/3$, boundedness still gives $Dx=0$, while $Dy=4y/9$.
Symmetry forces $\langle x,y\rangle_m=0$. The leading potential
is zero, so as in the true triple the three root coefficients
have equal cubes. Then $D$ is a nonzero scalar on the centered
space, contradicting $Dx=0$. Thus the nontrue triangle of equal
masses has distance order $1/2$.

An exactly four-edge zero graph that is a cycle must alternate
circular components. A true pair would add a diagonal zero because
its endpoints have the same vanishing separations to the other
bodies. The two nonzero diagonal squares of the cycle are
opposites: the four limiting positions have the two possible
coordinates in each circular component, with all four
combinations. For equal masses this gives zero total inertia,
which rules out this cycle at a finite end.

\section{Complex zeros on distance curves of small degree}
\label{sec:small-degree-curves}

Let $C$ be the normalization of the projective signed-distance curve
of a nonrigid orbit with algebraic dimension one. Thus each physical
distance $r_e$ is a meromorphic function on $C$, positive on the real
orbit. Denote the degree of the projective signed-distance curve by
$d_r$. Section~\ref{sec:affine-dependence} gives $d_r\ge4$ even and
squared-distance degree $2d_r$. We show that if $d_r\le6$, then either
at least three distances vanish at a finite point of $C$, or some
distance vanishes at infinity. The latter is impossible for $d_r=4$.

\paragraph{Divisors from double zeros.}
The pullback of the hyperplane at infinity is a real divisor of degree
$d_r$ with no real points, by the positive inertia quadric. It contains
all poles of the $r_e$. At each of its points some $r_e$ has a pole of
order equal to the divisor's multiplicity, since at least one of the
distance coordinates is nonzero in the projective image.
There must be at least two conjugate pairs of points in the divisor's
support. With just one pair, every nonconstant $r_e$ would have a pole
at both points by reality and compactness. At either point the potential
would then tend to the sum of its constant-distance terms. This is
strictly smaller than the potential at a real physical state.

Suppose there are no zeros at infinity and no finite point where three
or more distances vanish. A single zero is impossible by the constant
potential. By Section~\ref{sec:finite-complex-limits}, all finite zeros
therefore occur in complementary pairs of edges, with the same vanishing
orders within each pair. To apply that section at a point of $C$, take a
branch above it on the finite algebraic phase cover. Pullback multiplies
the two vanishing orders by the same local degree.
For each complementary pair $e,f$, the partial potential
\[
 C_{ef}=\frac{m_i m_j}{r_e}+\frac{m_k m_l}{r_f},
 \qquad e=ij,\quad f=kl,
\]
is holomorphic at all finite points, since its entire polar part at a
common zero must cancel in the full potential. It is holomorphic at
infinity as well by the assumption of no zeros there. Thus $C_{ef}$ is
constant and is strictly positive on the physical arc. Companion
distances are either both constant or both nonconstant. If nonconstant,
they have equal zero divisors and disjoint pole supports, since a
common pole would make $C_{ef}$ zero. Their pole divisors have equal
positive even degree. As both fit disjointly in the infinity divisor
of degree at most six, their degrees are both two. Consequently every
pole is simple and the infinity divisor has two or three conjugate
pairs in its support.

\paragraph{Positive inertia and simple pole pairs.}
Fix a pole pair $A$ that supports nonconstant distances. If $C$ has
positive genus, the meromorphic functions with poles bounded by $A$
form a space of dimension at most two, including the constants.
Indeed three independent functions including 1 would define a
nondegenerate map to a plane curve with pullback hyperplane degree
at most two. The image would have to be a conic and the map birational,
forcing genus zero. Therefore in positive genus all distances with
this pole pair are real affine functions of one such distance.
At either pole, their leading coefficients are real multiples of a
common nonzero coefficient. Their positive weighted squares cannot
cancel in the inertia identity, a contradiction.

It remains to consider genus zero. Since the real orbit contains a
smooth real point on $C$, take a real parameter identifying its real
locus with the real projective line. No distances have poles there.
They remain positive on this whole connected locus, since a first
zero reached from the positive arc would make the potential diverge
with all distances nonnegative. Thus each pole pair is represented
by a positive real quadratic in the parameter, with its two roots the
two conjugate poles. Use the same symbol for a pole pair and its
quadratic. Each nonconstant complementary pair can be written
\[
 r_e=c_e Q/A,\qquad r_f=c_f Q/B,
 \qquad C_{ef}Q=(m_i m_j/c_e)A+(m_k m_l/c_f)B ,
\]
with $A,B$ its pole pairs, $Q$ a positive real quadratic for the
shared zeros, and $c_e,c_f>0$. The last identity follows from the
constant partial potential. At an $A$ pole the leading term of
$r_e$ is a positive real multiple of $B/A$. Hence if every distance
with pole pair $A$ had its companion at the same pair $B$, their
weighted squares could not cancel. With two pole pairs this already
contradicts the inertia identity. With three pole pairs, each must
be linked to both other pairs by complementary distances. There
are only three complementary pairs of edges, so the links are
exactly $AB,AC,BC$, one of each.

At a root $a$ of $A$ there are then two distance poles and inertia
requires $B(a)/C(a)$ to be purely imaginary. Likewise $A(b)/C(b)$
is purely imaginary at a root $b$ of $B$. These two conditions cannot
hold for distinct positive quadratics. To see this, associate to
$P(z)=u z^2+v z+w$ the real vector $(u+w,u-w,v)$ and give these
vectors the bilinear form $\langle P,Q\rangle=t_Pt_Q-x_Px_Q-y_Py_Q$.
The square is $4uw-v^2>0$, and $t_P>0$. A real affine change sending
$a$ to $i$ makes $A$ a positive multiple of $z^2+1$. In that frame
$\Re(B(i)\overline{C(i)})=x_Bx_C+y_By_C$. Thus the first purely
imaginary ratio is equivalent to
\[
 \langle A,B\rangle\langle A,C\rangle
   =\langle A,A\rangle\langle B,C\rangle .
\]
This equality is invariant under the parameter change because the
quadratic determinant and its polarized form scale by the same
factor. Normalize all three vectors to unit square. The same
identity at $B$ gives $\langle A,B\rangle^2=1$ after eliminating
the positive products with $C$. However $\langle A,B\rangle>1$
for distinct positive unit quadratics, as is seen in the frame
of $A$ where the spatial part of $B$ is nonzero. This contradiction
excludes the three-pair case. The quadratic identities are checked
in \path{distance_curve_degree.py}.

\paragraph{No zeros at infinity in degree four.}
If $d_r=4$, the previously established lower bound on the support
makes the infinity divisor exactly two simple conjugate pairs.
Any distance vanishing at one infinity point vanishes also at
its conjugate. It can have poles only at the other pair, and those
poles are simple. Therefore all distances vanishing at this pair
have the same zero and pole divisors and are positive real scalar
multiples of one another, by evaluation on the real orbit. Their
inverse potential terms cannot cancel their common pole. Thus no
distance vanishes at infinity in degree four. In particular every
hypothetical squared-distance curve of degree eight must meet a
finite point with at least three vanishing distances. In degree
twelve a finite point of that type or a zero at infinity is necessary.

\paragraph{A real fiber from the finite potential terms.}
The following observation applies at a conjugate infinity pair
$A$ with no distance zeros there. Suppose the pole bound for
distances finite at $A$ is a divisor $B$ of degree two, disjoint
from $A$, on a normalization of positive genus. At least one
such distance $b$ is nonconstant. Otherwise the limiting
potential at $A$ would be only the fixed-distance terms.
Thus $L(B)$ is spanned by $1,b$, as three independent functions
with this pole bound would give a birational map to a conic.

Choose a physical point where $b=b_0$. Each nonconstant distance
finite at $A$ has the form $c_i(1+\sigma_i(b-b_0))$ with
$c_i>0$ and $\sigma_i$ real. Write $S(z)=\sum_i\mu_i/(1+\sigma_i z)$,
where $\mu_i>0$ are the pair mass products divided by $c_i$.
At either point of $A$, $S(b-b_0)$ is the potential minus its
fixed-distance terms, so it is real and strictly greater than
$S(0)$. The strict inequality holds because the distances
with poles at $A$ have positive reciprocal terms at the chosen
physical point. For any nonreal $z$ with $S(z)$ real, however,
the imaginary part gives $\sum_i\mu_i\sigma_i/|1+\sigma_i z|^2=0$,
and hence
\[
 S(0)-S(z)=|z|^2\sum_i\frac{\mu_i\sigma_i^2}{|1+\sigma_i z|^2}
 \ \ge0 .
\]
Thus $b$ is real at $A$, and since $b$ is a degree-two function
the two conjugate points are exactly its fiber. Consequently
$A\sim B$.

\section{Finite coincidences at arbitrary degree}
\label{sec:degree-eight-coincidence}

For four equal masses, a bounded finite-time Puiseux arc
satisfying the Newtonian and conservation equations of
Section~\ref{sec:finite-complex-limits} has one of two zero graphs
if any distance vanishes. It has two disjoint vanishing edges or three
vanishing edges forming a triangle. In both cases the limiting
separations on these edges are nonzero isotropic vectors and the
physical-time distance orders are all $1/2$. In particular the
finite coincidence required at squared-distance degree eight
has exactly three vanishing distances.

There must be at least two zeros by the potential identity.
Six zeros would give zero inertia. The two- and three-edge
possibilities follow from Section~\ref{sec:finite-complex-limits},
including the exclusion of the true triple. We exclude the
four- and five-edge graphs below without a degree bound.
The local orders in physical time are rational by the
Puiseux expansions of that section.

\paragraph{Four zeros with distinct limiting positions.}
There are two possible four-edge graphs. The cycle is already excluded
at equal masses by inertia. The other graph is a triangle $12,13,23$
and one attached edge $34$. If all limiting separations are nonzero,
the triangle has one common vanishing circular component, say minus,
while the attached edge has its plus component vanishing. Set
$u=q_2-q_1$, $v=q_3-q_1$, $w=q_4-q_3$ and put
$A=u^+(0)$, $B=v^+(0)$, $D=w^-(0)$, all nonzero. The leading plus
component of $v-u$ is $B-A\ne0$. Write $P_e$ for a pair mass product,
$\beta_e$ for its leading signed distance coefficient, and
$\Lambda(s)=s(s-1)$.

Suppose the three triangle orders are unequal. The minimum of their
squared orders occurs twice, so only the largest can match the
attached edge in the leading cancellation. It must be edge $12$,
since $13$ or $23$ would give adjacent maximal edges of opposite
types. Denote the maximal squared order by $r$ and the smaller
triangle order by $p<r$. The leading force of $12$ on $u^+$ has
exponent $-3r/2$, so boundedness gives $r<4/3$. The force on $u^-$
has leading order $-r/2$ from $12$, since the other triangle forces
have order $-p/2$. This gives $r=1$, since a nonlinear leading term
would require $r=4/3$. The $v^-$ equation is dominated by the force
of $34$ on body 3 and gives $p=1/2$.

Write $v^-\sim b t^{1/2}$ and $w^+\sim d t$. Then
$\Lambda(1/2)b=m_4D/\beta_{34}^3$ and $dD=\beta_{34}^2$.
The coefficient $d_1$ of $w^+$ at $t^{5/4}$ comes from the plus
forces of $13,23$ and obeys
\[
 \Lambda(5/4)d_1=m_1 B/\beta_{13}^3+m_2(B-A)/\beta_{23}^3
                 =\frac{m_1/\beta_{13}+m_2/\beta_{23}}{b}.
\]
At order $t^{-1/4}$ in the potential, the relative correction of
$s_{34}$ is $d_1/d$, and $s_{12}$ has no correction at this order
relative to its leading square. Indeed its plus component first
changes at order $t^{1/2}$ and its minus component has its first
correction to the linear term at $t^{3/2}$. Substitution of $d_1,d,b$
shows the potential coefficient is
\[
 \left(1-\frac{\Lambda(1/2)}{2\Lambda(5/4)}\right)
       \left(\frac{P_{13}}{\beta_{13}}+\frac{P_{23}}{\beta_{23}}\right)
 =\frac75\left(\frac{P_{13}}{\beta_{13}}+\frac{P_{23}}{\beta_{23}}\right).
\]
At equal masses its vanishing gives $\beta_{23}=-\beta_{13}$,
so $(B-A)b=Bb$ and $A=0$, impossible.

Now let all three triangle squared orders be $p$, with attached
squared order $q$. A unique largest order is impossible, so $q\le p$.
If $q=p$, the $v^-$ equation is dominated by the attached force,
requiring $p=4/5$. The $u^-$ equation has only suppressed triangle
forces of order $-p/2$, too small to match its second derivative.
Take $q<p$. For $p<4/3$ the $u^-$ equation requires $p=1$ by the
same comparison. The linear leading term of $v^-$ requires $q<2/3$,
since the attached force would otherwise have exponent at most
$-1$. The $w^+$ equation requires $q\ge1/2$, since its second
derivative cannot be more singular than the triangle forces at
order $-3/2$.

At $p=1,q=1/2$ write $v^-\sim b t$, $(v-u)^-\sim c t$ and
$w^+\sim d t^{1/2}$. The two minus corrections at $t^{5/4}$ are
both $\gamma=m_4D/\big(\Lambda(5/4)\beta_{34}^3\big)$, while
the edge $12$ has no relative correction at order $t^{1/4}$.
The plus equation of $w$ gives
$\Lambda(1/2)d=m_1 B/\beta_{13}^3+m_2(B-A)/\beta_{23}^3$.
Thus the order $t^{-1/4}$ potential coefficient is
\[
 \frac{P_{34}}{\beta_{34}}-\frac{\gamma}{2}
       \left(\frac{P_{13}}{\beta_{13} b}+\frac{P_{23}}{\beta_{23} c}\right)
 =\left(1-\frac{\Lambda(1/2)}{2\Lambda(5/4)}\right)
       \frac{P_{34}}{\beta_{34}}\ne0 .
\]
This is again impossible.

For $1/2<q<2/3$, keep the leading coefficients $b,c,d$ and
set $h=1-3q/2$. The first corrections to $v^-$ and $(v-u)^-$
are both $\gamma t^{1+h}$, where
$\Lambda(1+h)\gamma=m_4D/\beta_{34}^3$.
The $u^-$ component has no correction before $t^{3/2}$,
and the nonvanishing inner plus components have none before
$t^{1/2}$. For $j=1,2$ let
\[
 C_j=\frac{P_{13}}{\beta_{13}b^j}
           +\frac{P_{23}}{\beta_{23}c^j}.
\]
Since $q>1/2$, the leading $w^+$ force at $t^{-3/2}$
must cancel, giving $C_1=0$. Then $C_2\ne0$ because $b\ne c$.
The next force coefficient is $-3\gamma C_2/(2m_3)$ at exponent
$-3/2+h$. It must match the leading derivative of $w^+$,
so $q=3/5$ and $\Lambda(q)d=-3\gamma C_2/(2m_3)$.
Now $-q/2=-1/2+2h$. At this order the potential correction
linear in the next minus coefficient vanishes by $C_1=0$
because $v^-$ and $(v-u)^-$ still have the same correction.
The remaining coefficient, using $dD=\beta_{34}^2$, is
\[
 \frac{P_{34}}{\beta_{34}}+\frac{3}{8}\gamma^2 C_2
    =\left(1-\frac{\Lambda(q)}{4\Lambda(1+h)}\right)
       \frac{P_{34}}{\beta_{34}} .
\]
It is nonzero since $\Lambda(q)<0<\Lambda(1+h)$.
This excludes the uniform triangle with $p<4/3$.

If $p\ge4/3$, the leading triangle force on its nonvanishing circular
coordinates $x$ must vanish by boundedness, so ${\cal D}x=0$ for
the leading acceleration matrix ${\cal D}$ in the triple center.
The vanishing coordinates have force contributions of orders
$-p/2$ from that matrix and $-3q/2$ from the attached edge.
For $q>p/3$ the latter is too singular and has no cancellation.
For $q<p/3$ the same argument as for an isolated nontrue triangle
with $p\ge4/3$ applies: at equality $p=4/3$ symmetry and the potential
make the inverse cubes equal, and above it both leading chiral vectors
must be force-free. Both are impossible at equal masses. Thus
$q/p=1/3$. Let $z_i$ be the three leading signed reciprocal coefficients
for the triangle, indexed by cyclic edges. They sum to zero.
The leading plus equation $\mathcal D x=0$ makes the three
oriented edge forces equal. Thus the cyclic differences of
$x$ are proportional to $z_i^{-3}$. Those of the leading
minus vector $y$ are proportional to $z_i$, since the leading
squared distances are products of the plus and minus differences.

If $p>4/3$, the leading minus forces must cancel in the triple
center. Pair this cancellation with $x$ using the bilinear
mass inner product. The leading internal matrix is symmetric
and kills $x$, so the nonzero force from the attached edge
requires $x_3=0$ in triple-centered coordinates. Then
$x_1=-x_2\ne0$. Equality of the three oriented forces gives
$z_{13}^3=z_{23}^3=-2z_{12}^3$. If the first two roots are
equal, their sum with $z_{12}$ can vanish only if their
cubes are $-z_{12}^3/8$. If they are distinct, $z_{12}$
would be the third root of that same cube. Both are
inconsistent with the force relation.

Take $p=4/3$ and $q=4/9$. Denote the leading coefficient of
$w^+$ by $d$, so $w^+\sim d t^q$ and $dD=\beta_{34}^2$.
Put $P=P_{34}/\beta_{34}$. Let $Z$ be the vector from the
triple center to body $4$, $\mu$ the reduced mass of these
two clusters, and $X,Y$ the triple-centered plus and minus
position vectors. Here $X\to x$ and $Y\sim t^p y$. The
exterior forces give $Z^-=D+O(t)$ and
\[
 \mu Z^-\dot Z^+
   =C-\frac{P}{1-q/2}t^{1-q/2}+o(t^{1-q/2})
\]
for a constant $C$. Indeed the only singular term in
$\mu\ddot Z^+$ is $-P_{34}w^+/r_{34}^3$. Multiplication
after integration uses $Z^-\to D$. The other exterior
distances are nonzero at the limit.

Constancy of $I$ and $L$ makes
$\sum_i m_i q_i^- \dot q_i^+$ constant. By the center
decomposition this is
$\mu Z^-\dot Z^++\langle Y,\dot X\rangle_m$.
The third component of $X$ is $Z^+-w^+$, so it has no
nonconstant terms of order below $q$. If $X$ had a first
nonconstant term $t^h\xi_0$ with $0<h<q$, its coefficient
would satisfy $(\xi_0)_3=0$. The constant identity would
force $\langle y,\xi_0\rangle_m=0$ at order $p+h-1<1-q/2$.
Since $y_1-y_2\ne0$ and $\xi_0$ is centered, this would
give $\xi_0=0$. Hence $X=x+t^q\xi+o(t^q)$, with
$\xi_3=-d$, and comparison at $p+q-1=1-q/2$ gives
\begin{equation}
 q\,\langle y,\xi\rangle_m=\frac{P}{1-q/2}.
 \label{eq:attached-triangle-chiral}
\end{equation}

All relative terms of $t^{-p}Y$ below order $q$ are
scalar multiples of $y$. Otherwise consider its first
nonproportional term at order $h<q$, with coefficient
$\eta_0$. The earlier proportional terms multiply all
three leading edge forces by the same scalar and their
acceleration is zero. At relative order $h$ the
nonproportional term multiplies each oriented leading
force by $-3(\eta_0)_e/(2y_e)$, where subscripts $e$
denote oriented differences. The resulting centered
acceleration must still vanish, because $X$ has no term
before order $q$. Equality of these three force
coefficients gives $(\eta_0)_e/y_e$ constant in $e$,
a contradiction.

We can therefore write $t^{-p}Y=f(t)y+t^q\eta+o(t^q)$
with $f(0)=1$ and all lower terms in the common scalar
$f$. At relative order $q$ set
$\delta_e=\xi_e/x_e+\eta_e/y_e$. Terms from the common
scalar leave the leading potential cancellation and
$\mathcal D x=0$ intact. The potential coefficient at
$-q/2=-p/2+q$ thus gives
\[
 -\frac12\sum_{e\ {\rm in\ triangle}}P_e z_e\delta_e=-P.
\]
Write $\mathcal D_q$ for the correction to the leading
internal acceleration matrix from multiplying its edge
weights by $-3\delta_e/2$. The last identity and the
force pairing give
$\langle y,\mathcal D_q x\rangle_m=3P$.
The leading minus equation is
\[
 \Lambda(p)y=\mathcal D y+\frac{m_4D}{\beta_{34}^3}e_3^0 ,
\]
where $e_3^0$ is the triple-centered projection of the
third coordinate vector. The plus equation at order
$q-2$ gives $\Lambda(q)\xi=\mathcal D\xi+\mathcal D_q x$.
Taking its inner product with $y$, symmetry and
$\xi_3=-d$ yield
\[
 (\Lambda(q)-\Lambda(p))\langle y,\xi\rangle_m
 =-\frac{m_3m_4D}{\beta_{34}^3}\xi_3+3P=4P .
\]
But $\Lambda(q)-\Lambda(p)=-2q(1-q/2)$, so \eqref{eq:attached-triangle-chiral}
makes the left hand side $-2P$. This excludes the last case of
four zeros with distinct limiting positions.

\paragraph{Four zeros with a true pair.}
In the same triangle and attached-edge graph a true coincidence
can only be $12$. A true coincidence involving $3$ would also
connect its partner to $4$, adding an edge. Choose the circular
components as above, now with $u$ vanishing in both. Let
$a,b>0$ be the orders of $u^+,u^-$ and set $r=a+b$. The smaller
of the squared orders of $13,23$ is at most $b<r$, by subtraction.
If the maximum order exceeded $r$, its cancellation would need
one of $13,23$ and the attached edge $34$, adjacent nontrue
edges of opposite types. This is excluded by the double-maximum
argument in Section~\ref{sec:finite-complex-limits}. Thus the
maximum is $r$, attained also by $34$ or by one of $13,23$.
In either case a nonvanishing component at body 3 or 4 has a
noncanceled force of order $-3r/2$, giving $r<4/3$.

The dominant force in the minus equation of $u$ is its true
pair force at order $b-3r/2$. The two triangle forces have their
minus components suppressed and cannot have order below $-r/2$.
Hence $b=1$, since matching a nonlinear derivative would give
$r=4/3$. If one nontrue triangle edge has squared order $r$, label
it $13$. Its force fixes the plus order $a=2-3r/2$. Thus $r=6/5$
and the other triangle edge $23$ has order $b=1$.
In the $v^-$ equation the derivative and the force from $12$
have order $r-2=-4/5$. The only force that could match or
dominate that from $12$ is the attached edge $34$. If its
squared order is $q$, then $q>8/15$ makes its force uniquely
more singular, impossible. If $q=8/15$, the leading
force on $w^+$ comes from the nonzero plus separation of
the maximal edge $13$ acting on body $3$. The other forces
have higher orders, so $q=2-3r/2=1/5$, a contradiction.
Thus $12$ dominates the $v^-$ equation and $34$ does
not take part in the leading
potential cancellation. The leading $u^+$ and $v^-$ equations
therefore give the same squared coefficient ratio $2/3$
for $13$ and $12$ as in the isolated equal-mass triangle
with a true pair. The potential requires this ratio to be one.
If only $34$ matches $12$, the minus orders of $13,23$ are both
$2-3r/2<1/2$ from the attached force. Their plus forces on $u$
have exponents greater than $-3/4$. The true self force there
has exponent $a-3r/2=-1-r/2$, so it dominates. The plus equation
then requires $r=4/3$, a contradiction. This completes the
four-edge exclusion.

\paragraph{Five zeros.}
A circular component cannot be equal for all four bodies, since
that would give zero inertia. Its equality classes give at most
three edges. A three-edge class is a triple, and it meets every
two-edge matching, so five zeros require two distinct triples,
one for each circular component, with one shared edge. Thus
there is a true pair $12$, and $13,23$ have one type of vanishing
component while $14,24$ have the other. Only $34$ is nonzero.
Use $u=q_2-q_1$, $v=q_3-q_1$, $w=q_4-q_1$ with $v^+(0)$ and
$w^-(0)$ nonzero. Let $a,b$ be the orders of $u^+,u^-$ and $r$
the maximal squared order among the five edges. At most one edge
in each nontrue group can have order $r$, since the differences
in those groups have orders $b$ and $a$, both less than $a+b$.

If $r>a+b$, both nontrue groups must have one maximum. They cannot
be adjacent by the opposite-type argument, so label them $13,24$.
Their nonvanishing forces give $r<4/3$ and force the earliest
nonlinear terms of both $u^+,u^-$ to have order $h=2-3r/2$.
If $h\ge1$ the condition $r>a+b$ is impossible. Otherwise
$a=b=h$ and $r>1$. In the equation of $v^-$, of order $r$, the
true edge contributes at exponent $-2h$. The other possible
exponents are at least the minimum of $-r/2,-3h/2,-h/2$, since
the nonmaximal nontrue edges have squared order $h$. But
$r-2$ is below all of these exponents and below $-2h$, because
$1<r<4/3$ and $h=2-3r/2$. This contradicts the leading derivative.

Now let $r=a+b$. If both nontrue groups have a maximal edge,
their nonvanishing forces again give $a=b=2-3r/2$ and $r<4/3$,
so $r=1$ and $a=b=1/2$. One maximum is $13$. If the other is
$14$, the minus equation of $v$ has a dominant force of order
$-3/2$ from $14$. If it is $24$, that equation instead has
dominant order $-1$ from the true force on $q_1$, since $14$
then has squared order $1/2$. Both contradict the linear
leading term of $v^-$. Thus only one nontrue edge is maximal.

Label that edge $13$ by choosing the types and labels. The plus
equation of $u$ gives $a=2-3r/2$, so $r<4/3$, and $23$ has
squared order $b=r-a$. If $b=1$, then $r=6/5$.
In the $v^-$ equation the derivative and the true force again
have order $-4/5$, and only $14$ could interfere. Its squared
order cannot exceed $8/15$ by the dominant force comparison.
At equality the plus force of edge $13$ on body $1$ is the
unique leading force in $(w^+)''$, giving $q=2-3r/2=1/5$.
This contradicts equality, so the $u^+,v^-$ balances give
the same forbidden $2/3$ ratio.

If $b\ne1$, the minus derivative of $u$ has a nonzero
term of order $b-2$, more singular than the true force at
$b-3r/2$ and the suppressed minus forces from $13,23$.
It needs a force from $14,24$. If $q$ is the larger of their
squared orders, then
\[
 \frac qr\ \ge\ \frac{2-b}{3r/2}
    =\frac{5-4b/r}{3}>\frac ar .
\]
The other edge in this group has order $a$, so the inequality
for $q$ is equality by the unique force at $-3q/2=b-2$.
If this force came from $14$, it would also occur in the $v^-$
equation, where it would dominate both the derivative and
the true force at order $r-2$. Hence $24$ has order $q$
and $14$ has order $a$. The latter gives a force of order
$-3a/2>r-2$ because $b>0$ implies $r>4/5$. Thus $v^-$
has only the true force at order $r-2$.

Write the leading coefficients of $u^+,u^-,v^-,v^+$ as $A,C,E,B$.
Using the opposite signs of $\beta_{12}$ and $\beta_{13}$ from
potential cancellation at equal masses, the leading equations are
\[
 \Lambda(a)A=m B/\beta_{12}^3,\qquad
 \Lambda(r)E=-m C/\beta_{12}^3 .
\]
In particular $r\ne1$, since the true force is nonzero.
The ratio of the leading squares is
$BE/(AC)=-\Lambda(a)/\Lambda(r)$. The potential requires one,
so $\Lambda(a)+\Lambda(r)=0$. Substitution of $a=2-3r/2$
gives $13r^2-22r+8=0$, whose roots are irrational.
The order of the nonmaximal edge $14$ equals $a$, so $a/r$
is a ratio of two rational Puiseux orders.
Since $a/r=2/r-3/2$, this makes $r$
rational, a contradiction. This finishes the five-edge exclusion.
The coefficient and order checks are reproduced by
\path{degree_eight_coincidence.py}.

\section{Simple zeros and the leading triangle at degree eight}
\label{sec:simple-finite-zeros}

\paragraph{Analyticity in the square root of time.}
Consider an end consisting of two disjoint nontrue pairs as in
Section~\ref{sec:finite-complex-limits}, or of a nontrue triangle
with common physical-time distance order $1/2$. Set $\tau=\sqrt t$.
In each group of vanishing edges, center the positions and write
the two internal circular components as $X(\tau)$ and $\tau^2Y(\tau)$,
choosing the order of the components separately for each group.
Write $Z(\tau)$ for the group centers and any isolated body.
These functions have finite limits and convergent Puiseux expansions.
The leading edge differences of both $X$ and $Y$ are nonzero
within each group. The scaled internal force is analytic in $X,Y$,
using the chosen signs of the nonzero roots of their edge products.
In the $X$ equation the original force has a factor $\tau^{-3}$,
and in the $\tau^2Y$ equation it has a factor $\tau^{-1}$.
The exterior forces are analytic in $\tau,X,Y,Z$ because their
distances have nonzero limits. Only these exterior forces act
on the centers.

The second derivative in physical time sends $\tau^h$ to
$h(h-2)\tau^{h-4}/4$. If any of $X,Y,Z$ had a noninteger power,
let $h>0$ be the first such exponent among them. In an $X$ or
$Z$ equation the derivative at $\tau^{h-4}$ cannot be balanced,
since the first possible noninteger force exponent is at least
$h-3$. In a $\tau^2Y$ equation the derivative at $\tau^{h-2}$
cannot be balanced, since the first possible noninteger force
exponent is at least $h-1$. The derivative coefficients are
nonzero in both cases. Thus all positions and signed distances
are analytic in $\tau$. Each vanishing distance has leading term
$\beta_e\tau$, with $\beta_e\ne0$. On the signed-distance
normalization this is a simple zero. Indeed all rational functions
of the signed distances are meromorphic in $\tau$, so a local
uniformizer of the normalization pulls back with positive integer
order. That order times the vanishing order of $r_e$ is one.

For a disjoint pair of edges with equal masses, leading cancellation
gives $\beta_f=-\beta_e$. If $M_e$ is the mass sum of one pair,
its relative force at leading order gives
\[
 r_e=\beta_e\tau+\frac{4M_e}{3\beta_e^2}\tau^2+O(\tau^3).
\]
The two contributions to the relative squared-length correction
are $4M_e/\beta_e^3$ from $X$ and $-4M_e/(3\beta_e^3)$ from $Y$.
Thus $r_e+r_f$ has a zero of exactly order two at the common end.
In particular every finite zero of a signed-distance curve for
four equal masses is simple, by the all-degree classification in
Section~\ref{sec:degree-eight-coincidence}.

\paragraph{The physical time quadratic differential.}
\label{sec:time-quadratic-differential}
Let $C$ be the smooth projective signed-distance curve of
a hypothetical dimension-one nonrigid orbit of four equal
masses. At a generic point of $C$, reconstruction in the
reference-pair frame requires at most a quadratic extension
of its function field. The longitudinal coordinates are
determined by distances to the pair's endpoints. Those
distances give a square for each transverse coordinate.
The remaining pair distance gives their product, so the
choices differ by reflection.

Using centered frame positions $Q$, define the meromorphic
quadratic differential
\[
 \Theta=\frac{\langle dQ,dQ\rangle_m
                  -\langle \mathcal JQ,dQ\rangle_m^2/I}
                {U-L^2/I}
\]
where $\mathcal J$ is the quarter-turn. Reflection reverses
the sign of $\langle \mathcal JQ,dQ\rangle_m$ and preserves
the numerator, so $\Theta$ is defined on $C$. It pulls back
to $(dt)^2$ by Section~\ref{sec:finite-complex-limits}.
Once the frame is chosen, $dt$ and the signed physical angular
momentum determine the velocities by the rotation formula.
Thus the compactified phase curve at fixed signed $L$ is a
cover of $C$ of degree at most four. Its function field is
obtained by adjoining the shape and time square roots.

Over a finite collision-free shape the phase parameter $t$
is a local uniformizer by regularity of the reduced flow
and the finite velocity projection. If any squared
distance has nonzero physical derivative, projection to
$C$ is unramified there and $\Theta$ has order zero.
If all squared-distance derivatives vanish, the shape
must be collinear. At a noncollinear shape the
reference-pair reconstruction is locally determined by
the distances, so vanishing rates would make the reduced
shape velocity zero, which is impossible at $L^2<IU$.
At a collinear shape put the bodies on the horizontal axis
and shift the physical time to zero. All horizontal velocity
components vanish by centering and the zero distance rates.
Reflection in the horizontal axis with time reversal therefore
fixes the initial data and preserves the signed distance
branches. By uniqueness, all the distances are even in $t$.
In the moving reference-pair frame the reference length
and longitudinal coordinates have zero first derivatives.
The reduced shape velocity is nonzero, so at least one
transverse coordinate has nonzero first derivative. Its square
is a regular expression in the squared distances and has
order exactly two in $t$. Thus the phase map has ramification
index exactly two, and $\Theta$ has a simple pole on $C$.

At a finite point where any distance vanishes, the preceding
analyticity in $\tau=\sqrt{t-t_*}$ makes all phase coordinates
meromorphic in $\tau$. A vanishing distance has order one
in $\tau$, so the phase map is unramified there and $\tau$
is a local parameter on $C$. It follows that $\Theta$ has
a double zero. Consequently, if $N_0$ counts the finite
collision points of $C$ and $N_{\rm tr}$ counts the
finite collision-free points with the transverse collinear
ramification just described, one has
\[
 4g(C)-4
 =2N_0-N_{\rm tr}
   +\sum_{P\ {\rm at\ shape\ infinity}}\operatorname{ord}_P\Theta .
\]
The counts are on the normalization, so distinct branches
with the same distance data are counted separately.

At a point $P$ at shape infinity let $k_P$ be the largest
vanishing order of a signed distance, with $k_P=0$ if no
distance vanishes. Then
\[
 \operatorname{ord}_P\Theta\le 3k_P-2.
\]
Pass to a local parameter $\tau$ on the phase normalization
with ramification index $e$ over $P$. Let $dt=t'(\tau)d\tau$,
of order $\ell$. The order of the pulled-back quadratic
differential is $2\ell=e\operatorname{ord}_P\Theta+2(e-1)$.
If $\ell\le-1$, this already gives the asserted bound.
Suppose instead that $\ell\ge0$. Write the inertial equations
as $\ddot q=D(\tau)q$ in centered coordinates, where the
matrix $D$ has pole order at most $3e k_P$ by the inverse
cubes of the signed distances. Along a ray to the puncture,
variation of the inertial solution gives
\[
 q(\tau)=q(\delta)+(t(\tau)-t(\delta))\dot q(\delta)
       +\int_\delta^\tau
           (t(\tau)-t(s))t'(s)D(s)q(s)\,ds .
\]
For $0<\tau\le s\le\delta$, the matrix kernel in the integral
has norm bounded by a fixed multiple of $s^{2\ell+1-3e k_P}$.
If $2\ell-3e k_P>-2$ this bound is integrable, with integral
less than $1/2$ after shortening the ray. Taking the supremum
on each interval from $\tau$ to $\delta$ then bounds $q$ on
the ray. Every squared distance would stay bounded, contrary
to the choice of $P$. Thus $2\ell\le 3e k_P-2$, proving
the bound on $\Theta$.

In particular the physical time differential has a pole over
each infinity point supporting no distance zero. The divisor
identity and the bound yield the all-degree inequality
\[
 2N_0+3\sum_{P\ {\rm at\ shape\ infinity}} k_P
 \ \ge\ 4g(C)-4+N_{\rm tr}+2N_\infty ,
\]
where $N_\infty$ counts the infinity points of $C$.

\paragraph{Reciprocal coefficients at a nontrue triangle.}
Let the masses of the three bodies be equal to $m$. Orient the
triangle edges cyclically as $12,23,31$, and denote the limiting
edge differences of $X,Y$ by $x_i,y_i$ for $i=1,2,3$. Define
\[
 \beta_i^2=x_i y_i,\qquad z_i=1/\beta_i,\qquad
 k_i=z_i^3,\qquad q=\sum_{i<j}z_i z_j,\qquad s=z_1z_2z_3 .
\]
The constant potential requires $\sum_i z_i=0$, and the two
edge difference vectors satisfy $\sum_i x_i=\sum_i y_i=0$.
Let $D$ be the linear map on cyclic edge differences obtained by
taking differences of the leading internal accelerations, so
\[
 (Dx)_i=m\bigl(-2k_i x_i+k_jx_j+k_\ell x_\ell\bigr),
 \qquad (i,j,\ell)\ \text{cyclic}.
\]
The first $\tau$ coefficients of the two edge difference vectors
are $-4Dx$ and $4Dy/3$. The next force coefficient in the $X$
equation, at $\tau^{-2}$, must vanish. A $\tau^2$ term of $X$
has zero second derivative in physical time. The exterior force
is bounded and gives no contribution at this order.

For edge $i$, the first correction to the term $k_i x_i$ is
\[
 2 k_i\frac{y_i(Dx)_i-x_i(Dy)_i}{x_i y_i}\,x_i
   =\frac{2m k_i(k_j-k_\ell)}{y_i}
          (y_i x_j-x_i y_j).
\]
Here the wedge on the right is the same for all three cyclic
choices. Vanishing of the coefficient of the acceleration of
each body makes the three oriented edge terms equal. If $x$ and
$y$ are independent, the wedge is nonzero. Either the cubes
$k_i$ all agree, giving $q=0$, or all are distinct, because
just one equality would make one edge term zero and another
nonzero. In the distinct case, $y_i$ is proportional to
$k_i(k_j-k_\ell)$. Hence $\sum_i x_i=0$ gives
\[
 \sum_{i=1}^3\frac{1}{z_i^5(k_j-k_\ell)}=0 .
\]
Clearing the nonzero denominators and using $\sum_i z_i=0$
gives $q^2(q^6+8q^3s^2+9s^4)=0$.
If $x,y$ are proportional, the three edge products $\beta_i^2$
obey the degenerate triangle identity
$2\sum_i\beta_i^4-(\sum_i\beta_i^2)^2=0$. Multiplying by $s^4$
and using $\sum_i z_i=0$ gives $q(q^3+8s^2)=0$. Thus in all
cases the leading coefficients are restricted by
\[
 \frac{q^3}{s^2}\ \in\ \{0,-8,-4+\sqrt7,-4-\sqrt7\}.
\]
If the three $\beta_i$ are real up to a common nonzero scale,
the cubic with roots $z_i$ has nonnegative real discriminant
after this scaling. Its discriminant is $-4q^3-27s^2$, so only
$q^3/s^2=-8$ is possible. At a real point of the signed-distance
normalization this condition applies, using a real uniformizer.

\paragraph{Excluding the cubic-root triangle profile.}
\label{sec:cubic-root-finite-triangle}
In the case $q=0$ of the preceding leading profile,
normalize the three leading signed lengths to
$(1,\omega,\omega^2)$ by Newtonian scaling and relabeling,
where $\omega^2+\omega+1=0$. A complex rotation makes the
first cyclic difference of $X(0)$ equal to one. If the
second is $u$, the third is $-1-u$. The cyclic sum of the
differences of $Y(0)$ then gives
$(u-\omega)^2=0$, since their products with the differences
of $X(0)$ are $(1,\omega^2,\omega)$. Thus $X(0)=Y(0)=x$
in the triple center, with cyclic differences
$(1,\omega,\omega^2)$ and $\langle x,x\rangle=0$.

Write $W$ for the exterior position relative to the
triple center, $W^+(0)=a$, $W^-(0)=b$, and
$V=\dot W(0)$. Let $k_i$ be the three limiting signed
reciprocals of the exterior distances. Then
$k_i^2(a-x_i)b=1$. Put
\[
 \Xi=\sum_i x_i k_i^3,\qquad A=\langle x,X_2\rangle ,
\]
where $X_2$ is the coefficient of $\tau^2$ in the
internal plus vector. We use unit masses and the
bilinear pairing in the triple center.

The leading internal acceleration matrix is minus
three times the identity on centered vectors. Hence
$X_1=12x$ and $Y_1=-4x$. In the second coefficient of
$Y$, the internal terms are proportional to $x$, and
the exterior contribution is one half of the
triple-centered limiting minus force. It follows
that $\langle x,Y_2\rangle=b\Xi/2$.
The first two exterior coefficients beyond its
limiting position are the $\tau^2$ coefficient $V$
and the $\tau^4$ coefficient determined by half of
its limiting acceleration. The limiting interior
angular momentum is zero since $\langle x,x\rangle=0$,
and the first inertia equation gives $W(0)\cdot V=0$.
Thus $\mu V^+V^-=L^2/I$ with $\mu=3/4$.

The potential's constant term is $U=\sum_i k_i$.
The internal part has no constant term since the
first relative corrections are equal on all three
edges and the leading reciprocal coefficients sum
to zero. For its coefficient of $\tau$, the only
nonuniform terms come from $X_2,Y_2$. The cyclic
edge pairing $\sum_e x_e D_e=3\langle x,D\rangle$
for a centered vector $D$ gives this coefficient as
$-3(A+b\Xi/2)/2$. The exterior part adds $6b\Xi$
from $X_1=12x$. Therefore
\[
 0=[\tau]U=-\tfrac32 A+\tfrac{21}{4}b\Xi .
\]
The internal inertia coefficient of $\tau^4$ is
$A+b\Xi/2$. The exterior term contributes
$\mu V^+V^- -ab\sum_i k_i^3+b\Xi/2$ by its limiting
acceleration. Since $ab\sum_i k_i^3=U+b\Xi$, the
coefficient of $\tau^4$ in the full inertia gives
\[
 A=\tfrac72 b\Xi,\qquad
 \frac{L^2}{I}=U-\tfrac72 b\Xi .
\]
In particular $b\Xi\ne0$ at a nonrigid physical
conserved pair, since $L^2/(IU)<1$ and this ratio
is invariant under the complex normalization.

Set $\kappa_i=\sqrt b\,k_i$ and
$\lambda_i=\sqrt a\,\kappa_i$, using common choices of
the square roots. The preceding identities give
\[
 \lambda_i^2=\frac{a}{a-x_i},\qquad
 K=\tfrac34\Big(\sum_i\lambda_i\Big)^2,\qquad
 \frac{\sum_i\lambda_i^3}{\sum_i\lambda_i}
 =1+\tfrac27\Big(1-\frac{J}{K}\Big).
\]
The last equality uses
$a\kappa_i^3-\kappa_i=x_i\kappa_i^3$.
For the physical equal-mass orbit,
$\sum_e r_e^2=4I$ and convexity of the reciprocal
square root give $U\ge3\sqrt{6/I}$. Hence $K\ge54$.
These invariants retain their physical values under
the complex Newtonian scaling. In particular
$|\sum_i\lambda_i|\ge\sqrt{72}>8$, whereas the last
ratio in the display belongs to $(1,9/7]$.

The three centered $x_i$ have a common modulus
$\rho>0$ and pair separations $\sqrt3\rho$, since
their cyclic differences are the three cube roots
of unity. Choose $i$ maximizing $r=|\lambda_i|$.
Then $r>8/3>2$, and
$|a-x_i|=|a|/r^2<|a|/4$. This gives
$|a|<4\rho/3$ and $|a-x_i|<\rho/3$.
For $j\ne i$ one has
$|a-x_j|>\sqrt3\rho-\rho/3>4\rho/3$,
so $|\lambda_j|<1$. Therefore $r>6$ and
\[
 \left|\frac{\sum_j\lambda_j^3}{\sum_j\lambda_j}\right|
 \ \ge\ \frac{r^3-2}{r+2}\ >\ 2,
\]
contrary to the physical angular momentum range.
This excludes the profile $q=0$ in every curve degree.
The exact coefficient recurrence is checked in
\path{finite_triangle_jets.py}.

\paragraph{First regular coefficients at a triangular end.}
Let $x=X(0)$ and $y=Y(0)$ be the triple-centered circular
columns, and let $D$ now denote the leading acceleration
matrix on the centered body coordinates, using the inverse
cubes of the leading lengths as edge weights. Define
$B=\langle x,y\rangle$, with the unit-mass bilinear
pairing. Let $W_0$ and $V$ be the limiting exterior
center separation and its velocity, $\mu=3/4$, and
$k_i$ the limiting signed exterior reciprocals. Then
\[
 \begin{aligned}
 I&=\mu W_0^2, &
 \mu W_0\cdot V&=-B/2,\\
 L&=\mu W_0\wedge V+{\rm i}B/2, &
 U&=\sum_i k_i-\tfrac43\langle Dx,Dy\rangle .
 \end{aligned}
\]
The first two formulas use the constant and linear
physical-time coefficients of inertia. The internal
angular momentum tends to $\mathrm i B/2$ since the
inner columns are $X$ and $\tau^2Y$. For the potential,
the first relative corrections to the squared lengths
are $-4(Dx)_e/x_e+4(Dy)_e/(3y_e)$, with subscript $e$
denoting an edge difference. Pairing these terms with
the leading reciprocals uses the identity
$\sum_e\beta_e^{-3}u_e v_e=-\langle u,Dv\rangle$.
This gives the stated finite interior potential.
In particular the exterior velocity is determined
by $W_0,L,B$, and its kinetic form is
\[
 \mu V^2=\frac{L^2-{\rm i}BL}{I}.
\]
This follows by adding the squares of the radial and
angular pairings with $W_0$.

Write $W_0^+=a$ and $W_0^-=b$. The exterior velocity is
fixed by
\[
 \mu b V^+={\rm i}L,\qquad
 \mu a V^-=-B-{\rm i}L .
\]
For each surviving profile the two free coordinates in
the $\tau^2$ coefficient $X_2$ are also determined by
the exterior data and $L$. The coefficient of $\tau^4$
in inertia depends on $X_2$ through
$\langle y,X_2\rangle$. The coefficient of $\tau$ in
the potential depends on it through
$\tfrac12\langle Dy,X_2\rangle$. The latter follows
from the same pair-force identity, since the
$\tau^2$ term of $Y$ is independent of $X_2$.
The verifier shows $y,Dy$ are independent on all
three profiles under consideration. Thus these two conservation
conditions fix $X_2$. The later coefficients are
necessary equations in the exterior position,
its three signed reciprocals, and $L$.

At a fixed conserved pair $(K,J)$ the remaining seed data
are algebraic over the single exterior coordinate $a$.
Indeed, set $C=-4\langle Dx,Dy\rangle/3$, which the verifier
checks is nonzero for the surviving profiles. Choose
$h^2=b$ and write $\kappa_i=h k_i$. Then
\[
 \kappa_i^2(a-x_i)=1,\qquad
 K=\mu a\Big(C h+\sum_i\kappa_i\Big)^2,\qquad
 J=\Big(C+\frac{\sum_i\kappa_i}{h}\Big)L^2 .
\]
At any fixed $a$ the first equations give finitely many
choices of the $\kappa_i$. The second then determines
$h$ up to a finite choice, and the last determines $L$
up to sign. The higher coefficients have to exclude
these remaining one-parameter families.

The remaining leading profiles and their Newtonian
coefficient recurrences can be generated in exact
arithmetic with \path{finite_triangle_jets.py}. For
the independent columns, taking the leading
reciprocals to be $1,z,-1-z$ gives the degree-twelve
polynomial
\[
 \big((1+z+z^2)^3-4z^2(1+z)^2\big)^2
       -7z^4(1+z)^4=0 .
\]
The first force resonance determines the relative
minus edge differences from their inverse-cube
weights. Normalizing the first edge difference to
one then fixes both columns by their edge products.
The verifier checks the resonance over the exact
number field, including both values $-4\pm\sqrt7$.

\paragraph{A uniform exterior conic chart.}
Use the notation of the seed reduction above, and write the
three exterior signed lengths as $(hu,hv,h)$ with $h\ne0$.
The leading distance equations give
\[
 (a-x_1)b=h^2u^2,\qquad (a-x_2)b=h^2v^2,\qquad
 (a-x_3)b=h^2.
\]
The complex inertia is nonzero, hence $a,b\ne0$. The
three $x_j$ are pairwise distinct because the leading
products of the circular edge differences are nonzero.
With $c=(x_3-x_1)/(x_3-x_2)$ the lengths therefore obey
$u^2-1=c(v^2-1)$, where $c\ne0,1$. In particular $u\ne1$,
since otherwise $(x_3-x_1)b=0$. Set $q=(v-1)/(u-1)$
and solve the conic by this slope. The result is
\[
 u=\frac{2cq-cq^2-1}{1-cq^2},\qquad
 v=\frac{1+cq^2-2q}{1-cq^2},\qquad
 b=h^2\,\frac{u^2-1}{x_3-x_1},\qquad
 a=x_3+\frac{h^2}{b}.
\]
The slope denominator cannot vanish at an admissible point.
If $cq^2=1$, the equation for $u$ requires $cq=1$,
which together give $c=1$. Thus this rational chart
covers every finite seed, including both signed
angular-momentum choices and zero angular momentum.

With $w={\rm i}L$, substitute the two exterior velocity
formulas and solve the two linear equations for the
$\tau^2$ plus coefficient. Write $F_j(q,h,w)$ for the
resulting numerator of $[\tau^j]U$. The script
\path{finite_triangle_elimination.py} generates these
polynomials and a boundary polynomial $S(q,h)=hS_0(q)$.
Its zeros come from zero exterior lengths, $a b=0$,
or denominators of the chart and seed substitution.
All these factors are nonzero at a finite end. We use
$F_2,F_3,F_4,F_5$ as necessary conditions, with no specialization
of $K$ or $J$.

\paragraph{The golden-ratio profile is impossible.}
Work over $\mathbb Q(\varphi)$, with $\varphi^2-\varphi-1=0$.
For $j=3,4,5$ form
\[
 G_j=\operatorname{Res}_w(F_2,F_j)\quad
 \text{with every factor supported on }S\text{ removed}.
\]
A finite seed makes all three $G_j$ zero. This implication
holds even if a specialized leading coefficient vanishes.
The Sylvester matrix then still has the root evaluation
vector in its kernel. Eliminating $h$ in the pairs
$(G_3,G_4)$ and $(G_3,G_5)$ gives univariate polynomials
$R_{34},R_{35}$ in $q$. Here are the exact degree and
divisibility checks, replayed by
\path{finite_triangle_golden_audit.py}.
The $(q,h)$ degrees of $G_3,G_4,G_5$
are $(122,8),(192,14),(214,14)$.
The degrees of $R_{34}$ and $R_{35}$ are $3220$ and $3396$.
Both divide exactly by the common boundary product
\[
 D=\prod_{i=1}^{8} S_i^{e_i},\qquad
 (e_1,\ldots,e_8)=(24,24,136,16,136,144,136,5),
\]
in the following factor order for $S_0$.
\[
 \begin{split}
 &q,\quad q-1,\quad q-\varphi,\quad q-\varphi+1,
 \quad q+\varphi-2,\quad q^2-\varphi+1,\\
 &q^2+(2-2\varphi)q+\varphi-1,\qquad
 q^4-\tfrac43\varphi q^3+
        (\tfrac{10}3-\tfrac23\varphi)q^2-\tfrac43q+2-\varphi .
 \end{split}
\]
After the exact divisions, reduction at the prime over $89$
with $\varphi\mapsto 10$ preserves both quotient degrees
$2304,2480$ and gives gcd one. In detail, clear scalar
denominators in the $G_j$ first, so the two scale resultants
are integral over $\mathbb Z[\varphi]$. The product $D$
is monic and its only denominators are powers of three.
Hence the exact quotients are integral in the local ring
at this prime. Their leading coefficients are units by the
degree checks. The Sylvester determinant of the two
quotients therefore reduces to a nonzero determinant modulo
$89$ and is nonzero over $\mathbb Q(\varphi)$. An admissible
$q$ has $D(q)\ne0$, so the two scale resultants cannot
both vanish there. This rules out $q^3/s^2=-8$ in the
leading reciprocal profile of a triangular end. In this
last profile label, $q$ denotes the second symmetric
coefficient of the reciprocal roots rather than the
exterior conic slope.

\paragraph{The independent-column profiles are impossible.}
The polynomial defining the normalized reciprocal root is
\[
 P(A)=A^{12}+6A^{11}+13A^{10}+10A^9-5A^8-14A^7
       -13A^6-14A^5-5A^4+10A^3+13A^2+6A+1 .
\]
It is irreducible over $\mathbb Q$, as checked by the
exact profile builder. Every root from either independent-column
case defines an embedding of $\mathbb Q[A]/(P)$, and the two
leading columns are rational expressions in that root.
An exclusion over this field consequently covers both
profiles and their label choices.

Use the same $F_2,\ldots,F_5$ and the same successive
resultants. The exact angular eliminants have $(q,h)$
degrees $(122,8),(192,14),(216,14)$. The
\path{finite_triangle_independent_audit.py} replay checks
the two scale resultants of degrees $3220,3412$. Here
each scale determinant is reconstructed in the integral
basis $1,A,\ldots,A^{11}$ after clearing scalar denominators.
For an element of $\mathbb Z[A,q]/(P)$, use the sum of the
absolute values of its integral coefficients as norm.
With
\[
 M=\max_{0\le j\le22}\|A^j\bmod P\|_1
\]
a product of $r$ entries has norm at most $M^{r-1}$
times the product of their norms. Each Sylvester determinant
has $r=22$ rows. Its coefficient height is therefore
bounded by $22!M^{21}\|G_3\|_1^{14}\|G_j\|_1^8$ for
$j=4,5$. The two bounds are checked using integer arithmetic.

The replay uses distinct primes at which $P$ splits
into twelve distinct roots. Evaluation at those roots
is invertible by the Vandermonde matrix. At each root,
the scale determinant is evaluated and interpolated
at $4096$ distinct slope values in the prime field.
This exceeds the two bounds $3244,3436$ on its degree
in $q$. When the degree in $h$ drops at a sample the
replay evaluates the full Sylvester matrix with its
original size. The prime product is larger than twice
each exact height bound, which fixes all the integral
coefficients uniquely. The replay also tests the
reconstructed polynomials at fresh slope specializations.

The two scale resultants divide exactly by a common
boundary product of degree $916$. The pairs of degree
and exponent for its factors are
\[
 (1,24),(1,24),(1,16),(2,144),(2,136),(2,136),(4,5).
\]
The factors are verified to multiply, before taking
these powers, to the nonvanishing polynomial $S_0$.
To perform the exact divisions with integral monic
factors, the replay rescales the slope by the integer
$9$. This change of variable is invertible. After
division the quotient degrees are $2304,2496$.
Reduction at $113$ with $A\mapsto100$ preserves both
degrees and gives gcd one. As in the golden case the
degree-preserving check proves characteristic-zero
coprimality, and all factors removed are nonzero at
an admissible slope. This excludes both independent
leading configurations.

\subsection{Local finite-time collision exclusion}
\label{sec:local-finite-collision}
Let a four-unit-mass arc satisfy the finite-time hypotheses
of Section~\ref{sec:finite-complex-limits} and the physical
bounds $K\ge54$ and $0\le J<K$. If any signed length vanishes,
the only possible graph is a complementary pair of nontrue
zeros. Indeed Section~\ref{sec:degree-eight-coincidence}
leaves this pair or a nontrue triangle. The four profile
exclusions above use only the local Puiseux equations at
that triangle and the stated invariant bounds.

\paragraph{Exclusion of dimension one in every degree.}
\label{sec:d1-exclusion-all-degrees}
Suppose four equal positive masses have a nonrigid
collision-free planar Newtonian orbit of constant
inertia and with one-dimensional squared-distance
closure. Section~\ref{sec:finite-multiple-zero-reduced-infinity}
forces a finite triangular point on the normalized signed-distance
curve. Section~\ref{sec:finite-complex-limits} supplies
the finite-time Puiseux hypotheses. The local exclusion
in Section~\ref{sec:local-finite-collision} rules out the triangle.
Thus every nonrigid equal-mass orbit has algebraic
dimension exactly two, by Section~\ref{sec:d3-exclusion}.
In particular its reduced phase surface has no physical
singular point by Section~\ref{sec:d2-topology}. This
conclusion applies to both the periodic and aperiodic
dimension-two branches.

\section{Exclusion of algebraic dimension two}
\label{sec:d2-exclusion}

\subsection{Finite transverse divisors on a phase surface.}
\label{sec:d2-transverse-divisor}
The local exclusions also constrain a complex phase surface
at a divisor reached transversely in finite physical time.
At a smooth point on a local model of the surface, write
the divisor as $z=0$ and the physical-time lifted vector
field as $z^{-m}Y$, where $m\ge0$ and $Y$ is holomorphic
and transverse to $z=0$. Suppose the six signed distances
are holomorphic there, at least one vanishes, and at least
one is nonzero. Use a nonzero reference separation and,
if needed, ramify the transverse arc to make the circular
coordinates single-valued. For $z=u^e$ the order of the
time differential changes from $m$ to $e(m+1)-1$,
so finite physical time persists. The moving frame gives
holomorphic centered coordinates $Q_i$. Their longitudinal components
follow from the squared distances, and the transverse
components have finite squares. A holomorphic branch on
the chosen cover consequently stays bounded.

An integral curve of $Y$ through the divisor is
holomorphic and parametrized locally by $z$. Physical time
on it satisfies $dt=z^m dz/Y(z)$, so $t-t_*$ has order
$m+1$. In reconstructing the inertial positions the rotation
angle satisfies
\[
 d\theta=\frac{L}{I}\,dt-\frac1I\sum_i Q_i\wedge dQ_i .
\]
The right-hand side is holomorphic along this curve.
Consequently its physical positions are bounded and admit
convergent Puiseux expansions in $t-t_*$. The conserved
pair is the physical one of the parent orbit, with $K\ge54$
and $0\le J<K$. The local finite-time exclusion in
Section~\supportref{sec:local-finite-collision} therefore
leaves only a pair of disjoint nontrue zeros. Its two signed lengths
vanish to the same order $(m+1)/2$ in $z$, so $m$ is
odd. With unit masses, if $\beta$ is the first length
coefficient in $\sqrt{t-t_*}$, constancy of potential
gives leading coefficients $\beta,-\beta$ for the pair.
The second length coefficients recorded above give
\[
 \lim\left(\frac1{r_e}+\frac1{r_f}\right)
     =-\frac{16}{3\beta^4}.
\]
This follows by dividing the term $16(t-t_*)/(3\beta^2)$
in the sum of the lengths by their leading product
$-\beta^2(t-t_*)$. In particular the regular exterior
contribution to the potential fixes $\beta^4$ at such
points.

On a birational model of the reduced phase field, the vanishing
orders are both one and $m=1$. To see this, use a nonzero reference
edge to compute the reduced coordinates along the transverse arc.
The analyticity argument of Section~\supportref{sec:simple-finite-zeros}
makes the inertial positions and signed distances analytic in
$\tau=\sqrt{t-t_*}$. Its local proof uses the Newtonian equations
for the two pairs and their centers. Thus the velocities are
meromorphic in $\tau$, and the reduced state coordinates are
meromorphic as well, using the reference edge's nonzero limit.
Every rational function of the reduced phase field is then
meromorphic in $\tau$ along a generic transverse arc on which
its denominator is not identically zero. Choose such an arc
at a generic point of the divisor for a rational uniformizer
of its valuation. Its restriction has order one in $z$ and
positive integer order in $\tau$. Since $\tau$ has order
$(m+1)/2$ in $z$, this forces $(m+1)/2=1$. This order statement
uses a birational model, so the uniformizer belongs to the
phase field before any additional ramified cover. These
arguments apply to transverse divisors with the displayed
finite physical-time integral.

\ifresearchnotes
\subsection{Disjoint binary limits at a fixed conserved pair.}
\label{sec:d2-binary-norms}
There is a proper real algebraic subset of the $(K,J)$ plane
containing the conserved pairs of all physical phase surfaces
that have a finite transverse divisor of the preceding kind.
The same two computations apply to the two possible circular
orientations of the binary zeros.

To prove this, normalize the physical inertia to one and write
the two centered binary differences as $d_1,d_2$ in circular
coordinates. Their nonvanishing components start at $h,k$,
respectively. Their other components start with
$\beta^2\tau^2/h,\beta^2\tau^2/k$, where the signed lengths
start with $\beta\tau,-\beta\tau$ and $\tau=\sqrt{t-t_*}$.
Let $W$ be the difference between the two pair centers. Since
\[
 I=W^+W^-+\tfrac12(d_1^+d_1^-+d_2^+d_2^-)=1,
\]
a constant complex rotation makes $W(0)=(1,1)$. Label the
first large component plus and put $\ell=2\mathrm iL$. If
$W=(1,1)+(v_+,v_-)\tau^2+O(\tau^4)$, inertia and angular
momentum give
\[
 v_++v_-=-\beta^2,\qquad
 v_+-v_-=\ell+\begin{cases}\beta^2&\text{same axis},\\0&\text{opposite axes}.\end{cases}
\]
The center accelerations are holomorphic in $\tau$ because
the internal forces cancel in each pair. For the second
coefficients of the two large components write $hc,kd$.
The coefficient of $\tau^4$ in inertia has coefficients
$\beta^2/2,\beta^2/2$ in $(c,d)$, and the coefficient of
$\tau$ in the total potential has coefficients
$-1/(2\beta),1/(2\beta)$. These two linear equations uniquely
determine $(c,d)$. The constant potential equation is
\[
 \beta^4=\frac{16}{3(\sum_{i=1}^4 p_i-U)},
\]
where $p_1,\ldots,p_4$ are the four signed exterior reciprocals
in endpoint sign order $(--,-+,+-,++)$.

The coefficient recursion in
\path{dimension_two_binary_boundary.py} derives the next
potential coefficients $P_2,P_3$ in time $\tau$ after solving
for $c,d$. To specify the recursion, write the exterior
separation as $W+s d_1/2-t d_2/2$, for the two signs $s,t$.
The inverse-cube series of this separation uses its assigned
initial reciprocal. It contributes to the two relative
accelerations and the center difference acceleration with
weights $-s,t,-1$, respectively. Internally each relative
acceleration is $-2d_j/r_j^3$. Divide each small component
by $\tau^2$ before expanding. The second physical-time
derivative sends $\tau^j$ to $j(j-2)\tau^{j-4}/4$. These rules also
determine the expansions to every higher order. In the
large components the only positive-order resonance is at
$j=2$, which was fixed by $c,d$. In the divided small
components the positive-order coefficient is $j(j+2)/4$.
In the centers the only free coefficient after the initial
position is the prescribed $\tau^2$ velocity. Hence the
specified endpoint data determine at most one analytic
phase germ, up to the finite coordinate choices.

For the same-axis case write the exterior signed lengths
as $(a,c,d,b)$ with $a^2+b^2=c^2+d^2=2$. Then
$h=d^2-a^2$ and $k=a^2-c^2$. For opposite axes choose
$a^2+b^2=c^2+d^2=2$ and put the signed exterior lengths
in the form $(ac,ad,bc,\eta bd)$, $\eta\in\{1,-1\}$.
Indeed the squared lengths separate into the product of
two nonzero circular factors. The signs of $a,b,c,d$ can
match the first three signed lengths, leaving the sign
$\eta$ on the fourth. In this case $h=b^2-a^2$ and
$k=c^2-d^2$. Parameterize each conic by
\[
 (a,b)=\left(\frac{1+2x-x^2}{1+x^2},
             \frac{1-2x-x^2}{1+x^2}\right)
\]
and the same formula in $y$ for $(c,d)$. One also uses the
negated pair for each conic in the same-axis case to cover
the finite point omitted by the first map. In the opposite
axis case the omitted point has $h=0$ or $k=0$.

The verifier \path{dimension_two_binary_norms.py} works over
$\mathbb Q[x,y,U,\ell]$. Each $\beta^jP_j$ for $j=2,3$ has even
powers of $\beta$. With $q=\beta^2$ reduce it to a linear
polynomial in $q$ using the equation for $q^2$. Take its
quadratic norm and clear the denominators in the conic
charts. The exact polynomial divisions remove factors only
from the conic denominators, the four nonzero exterior
lengths, $h,k$, and $\sum p_i-U$. All these factors are
nonzero in the local model. The resulting two polynomials
are necessary equalities for every endpoint in the chart.

The exact degrees in either slope are $(84,106)$ for all
four choices of same-axis conic maps, and $(60,72)$ and
$(64,76)$ for the two opposite-axis signs. For each pair in
each slope the verifier specializes the other slope to $3$,
$U$ to $8$, and $\ell$ to $3$. The images modulo $101$
have those same degrees and have greatest common divisor
one. Thus the exact resultants specialized at the other
slope $3$ are nonzero polynomials in $U,\ell$. Outside the
zero set of their product, each fixed-invariant endpoint
locus is finite. Any curve would have a nonconstant
projection on one slope and force the corresponding
resultant to vanish identically in that slope's parameters.
The condition can be expressed by a nonzero polynomial in
$K,J$: take the products over both signs of $\ell$ and of
$U$, using $\ell^2=-4J/U$ and $U^2=K$ and clearing powers
of $U$. This gives the stated proper algebraic subset.

A transverse open part of a divisor is locally filled by
distinct transverse flow germs. Finitely many endpoint
data give at most finitely many such germs by the recursion.
The passage from a phase germ to its lift on a birational
model is unique on the open set where the birational
identification holds. Thus outside the exceptional subset
no divisor of this kind can occur, even when its image in
the distance variables could contract to a point. The
argument does not require a physical orbit to reach the
divisor in real time. The existence of a divisor of this
kind for an arbitrary hypothetical surface, and the
exceptional invariant pairs are outside the scope of this
transverse calculation. The proof below uses a tangential
divisor forced at every physical conserved pair.

\fi

\subsection{Continuation of divided coefficients.}
\label{sec:d2-coefficient-continuation}
In a tangential flow box take $D=\partial_\xi$ and $D(z)=0$.
Let $q=\sum_{j\ge0}z^j q_j(\xi)$ be the vector of position
components after division by their known powers of $z$.
Suppose the equations through order $N$ have the form
\[
 \partial_\xi^2q=F(z,\xi,q)+O(z^{N+1}),
\]
where the force coefficients of $F$ are holomorphic near the
continued leading solution $q_0$ on the chosen branches of
the nonzero leading lengths. In particular any omitted
exterior terms must enter strictly above order $N$.
For $1\le j\le N$ the coefficient equation is
\[
 q_j''=\partial_qF(0,\xi,q_0)\,q_j+f_j(\xi),
\]
where $f_j$ depends on coefficients of lower order. This
follows by Taylor expansion since each $q_j$ with $j>0$
first occurs at $z^j$. These linear equations continue the
coefficients along any path on which $q_0$, the force
coefficients, and the internal length branches are regular.
When the forces start at positive order, the matrix term
vanishes and each step is two integrations of a known source.
The identity theorem carries identities of the germs along
every common continuation. In particular a potential
identity holds on a punctured neighborhood of a target
where its exterior term has a pole, while the continued
interior coefficients are holomorphic at the target.

The first exterior reciprocal coefficient after removing
its known power of $z$ depends only on the leading exterior
square. When two such reciprocals have opposite signs and
their squares agree through order $e-1$, their order-$e$
sum is, up to sign, the order-$e$ difference of the squares
times $-1/(2P_0^{3/2})$, with $P_0$ their common leading
square. This is the derivative of $P^{-1/2}$ at $P_0$.
Thus a common position correction does not enter that
first difference.

\subsection{Noncontracted finite binary divisors are transverse.}
\label{sec:d2-tangent-binaries}
Suppose that at a generic point of an algebraic divisor on a
phase surface the distances are finite, the only zeros are
two disjoint nontrue binary distances, and the signed-distance
image of the divisor is a curve. Then the physical-time vector
field, with its pole removed, is transverse at a generic point.
The hypothesis on the image means that at least one limiting
exterior distance varies. This statement holds at every
physical conserved pair.

Use a smooth model and suppose that the pole-removed field is
tangent. At a generic point it is holomorphic and nonzero.
A holomorphic flow box has a local coordinate $z$ with the
divisor at $z=0$ and $z$ constant along that field. The physical
derivative has the form $X=z^{-m}D$, where $D=a(z,w)\partial_w$
and $a(0,w)\ne0$. The field $X$ must have a pole: if it were
holomorphic, reconstruction of the rotation using $I=1$
would give bounded inertial derivatives of the bounded shape,
while the unique binary force in a nonvanishing circular
component diverges. Thus $m>0$. The rotation reconstructed
for $D$ has holomorphic coefficients, since its angular
equation is $D\theta=z^mL-\sum_i Q_i\wedge DQ_i$ in the
moving frame. Solving in the flow box gives holomorphic
inertial circular components. Here one can choose a nonzero
exterior reference edge throughout a neighborhood.

The signed binary distances are $z^n b_1,z^n b_2$ for an
integer $n>0$. In fact the potential poles must cancel, so
the orders agree and $b_2=-b_1$ on the divisor. Write
$\beta=b_1(0,w)\ne0$ and $S_j=b_j^2$. For each binary the
large relative circular component is holomorphic and
nonzero at $z=0$. Divide the small component by $z^{2n}$.
Denote the resulting two holomorphic components by $H_j,G_j$,
so $H_jG_j=S_j$.

Since $D(z)=0$, the inertial equations for $D^2$ are Newton's
equations multiplied by $z^{2m}$. The common internal force
multiplier for $H_j,G_j$ is
\[
 A_j=-2z^{\delta}b_j^{-3},\qquad \delta=2m-3n.
\]
The errors from exterior forces have order at least
$2m-2n=\delta+n$, even in the divided small component.
The large equation first gives $\delta\ge0$, because its
nonzero large component could not otherwise balance the
unique divergent internal term. The center separation $W$
has $D^2W=O(z^{2m})$. At $z=0$, in a time coordinate $\xi$
for $D|_{z=0}$, its components are affine and have product
one by inertia. They are both constant. A constant rotation
normalizes them to $(1,1)$. Let $h,k$ be the limiting large
components at that rotation. They are algebraic functions
on the normalization of the divisor, up to passing to a
finite cover. Indeed their values are the ratios of the
large components to the corresponding component of $W$ in
any algebraic reference frame. They cannot both be constant,
as all four finite exterior distances are fixed by their
values and their local signs.

For a product of two functions satisfying $D^2 f=A_j f$,
$D^2 g=A_j g$, the third derivative of the product is
$4A_jD(fg)+2(DA_j)fg$. With the exterior-force errors above
and $S_j=b_j^2$, this gives
\[
 D^3 S_j=A_j D S_j+O(z^{\delta+n}).
\]
The identity uses $DA_j=-(3/2)A_j DS_j/S_j$ and remains
valid to the indicated order because $D$ preserves powers
of $z$. The potential equation gives $S_1-S_2=O(z^n)$.
Consequently, writing $B=S_1(0,w)=S_2(0,w)=\beta^2$,
\[
 D^3(S_1-S_2)=-4z^{\delta}\beta^{-3}\partial_\xi B
                   +O(z^{\delta+1}).
\]
In particular $\delta<n$ would give $\partial_\xi B=0$.

If $\delta=0$, at the divisor each pair of large and divided
small components has the common nonzero product $B$ and
satisfies the oscillator equations with respective
multipliers $-2\beta^{-3}$ and $2\beta^{-3}$. For a pair
$(h,B/h)$ with constant $B$, adding their second logarithmic
derivative identities gives $(\partial_\xi\log h)^2=-2\beta^{-3}$.
The other pair gives $(\partial_\xi\log k)^2=2\beta^{-3}$.
Thus $dk/k=\pm\mathrm i\,dh/h$. These meromorphic forms
extend on the complete normalization of a finite cover of
the divisor. Each nonconstant meromorphic function has a
zero or pole, where the residue of its logarithmic derivative
is a nonzero integer. An imaginary ratio of these residues
is impossible. This eliminates $\delta=0$.

If $\delta>0$, all four limiting large and divided small
components are affine in $\xi$. Their common product $B$ is
a polynomial of degree at most two. A constant nonzero
product of affine factors makes all the factors constant.
Since $h,k$ cannot both be constant, this eliminates
$0<\delta<n$. For $\delta\ge n$, let $U_{\rm ext}$ be the
limiting exterior potential. The potential equation gives
\[
 \left.z^{-n}(S_1-S_2)\right|_{z=0}=-2\beta^3(U-U_{\rm ext}).
\]
Its third $\xi$ derivative is $-4\beta^{-3}\partial_\xi B$
if $\delta=n$ and zero if $\delta>n$. In either case the
right-hand side is holomorphic on every local branch at
each finite $\xi$ with $B(\xi)\ne0$. In particular an
uncanceled pole of $U_{\rm ext}$ at such a point is impossible.
These are identities in the chosen flow-box coordinate.
At least one of $h,k$ is nonconstant affine in $\xi$ and
is algebraic on the divisor in the frame of $W$.
Solving for $\xi$ makes it algebraic there as well. The
divided product $B$ is polynomial in this gauge and the
limiting exterior lengths are square roots of polynomials.

For the same-axis orientation the exterior squares are the
four linear functions $1\pm(h+k)/2,1\pm(h-k)/2$. If both
$h+k$ and $h-k$ vary, the two preimages of $\{2,-2\}$ for
each cannot all lie among the at most two roots of $B$.
Equality of those pairs of preimages would give
$h+k=\pm(h-k)$, making one large component identically zero.
If one of $h+k,h-k$ is constant $c\ne0$, the roots of $h,k$
are distinct, and $B$ is proportional to $hk$. The variable
sum or difference takes the values $\pm c$ at those roots,
whereas $c\ne\pm2$ since no exterior square is identically
zero. If the constant is zero, the common root of $h,k$
is a root of $B$ and the variable sum or difference is
zero there, leaving at most one other root of $B$.
In all cases some exterior square vanishes at a finite
point with $B\ne0$. Two distinct exterior squares can vanish
at the same point only if $h=0$ or $k=0$, where $B=0$.
Thus the reciprocal pole at the chosen point is uncanceled.

For opposite axes, the exterior squares are
$(1\pm h/2)(1\pm k/2)$. If $h,k$ both vary and have distinct
roots, $B$ is proportional to $hk$, and at least one of the
two points $h=\pm2$ is not a root of $B$. If $h,k$ have a
common root, at most one of those two points can be the
additional root of $B$. If just one large component varies,
$B$ is proportional to it, so either value $\pm2$ of that
component is permitted for this argument. At the chosen
point neither large component vanishes. If both a plus and
a minus circular factor vanish, the only exterior product
having two zero factors gives the strongest reciprocal pole.
If only one factor vanishes, the two leading reciprocal
coefficients cannot cancel: the two nonzero factors from
the other component have distinct values. All opposite-axis
cases give an uncanceled pole away from $B=0$, again a
contradiction. Therefore a finite disjoint nontrue binary
divisor with a curve as its distance image is transverse.

\subsection{A tangential disjoint binary divisor with one true pair.}
\label{sec:d2-tangent-mixed}
Suppose exactly two disjoint distances vanish at a finite
tangential divisor, one at a true coincidence and one at a
nontrue coincidence, and its distance image is a curve.
We show this is impossible by comparing the first nonzero
exterior potential after cancellation of its limit.

The force and product identities of
Section~\ref{sec:d2-tangent-binaries} apply with the following
change to the true pair. Divide its two circular components
by their respective orders, say $z^a$ and $z^{2n-a}$ with
$0<a<2n$. Their divided product is again $S_j$, and the
exterior-force errors have order at least $\delta+n$.
The inertial center difference at the divisor is still
constant with product one. After setting it to $(1,1)$,
the nonvanishing component $h$ of the nontrue pair varies,
since the exterior squared distances are $1\pm h/2$,
each occurring twice. The divided products have the same
third derivative comparison as before. For $\delta=0$,
$B$ and $\beta$ are constant in the flow box. The leading
divided components of either pair are then algebraic on a
finite cover of the divisor. To see this for a divided
component of order $a$, take its $n$th power and divide by
the $a$th power of the leading signed length coefficient.
This ratio is unchanged under a change of local defining
function, so it can be computed with a rational uniformizer
and the algebraic frame normalized by the limiting center
components. Since $\beta$ is constant, the divided component
itself is algebraic after a finite extension. The conflicting
logarithmic residues again eliminate $\delta=0$. For
$0<\delta<n$ the constant product of affine limits conflicts
with the variation of $h$. Thus $\delta\ge n$ and all divided
leading components are affine, with $B$ a nonconstant
polynomial of degree at most two divisible by $h$.

In this case the limiting exterior potential has the form
\[
 U_{\rm ext}=\frac{c_+}{\sqrt{1+h/2}}+\frac{c_-}{\sqrt{1-h/2}},
 \qquad c_+,c_-\in\{0,2,-2\}.
\]
The third derivative identity for $-2\beta^3(U-U_{\rm ext})$
has its right-hand side in the field generated by $\xi$ and
$\sqrt B$. The square classes of $1+h/2$ and $1-h/2$ are
independent over that field. Indeed their simple roots are
distinct, and if $B$ is not a square its square class cannot
be a product of these classes: it has a simple root at
$h=0$. Flipping the two exterior square roots independently
therefore forces each active term
$B^{3/2}/\sqrt{1\pm h/2}$ to have third derivative zero.
Such a term would be a polynomial in $\xi$ of degree at
most two. Its square has odd order at $h=0$ when that root
of $B$ is simple. If that root is double, the square has
a simple pole at the relevant exterior root. Both are
impossible for the square of a polynomial. Hence $c_+=c_-=0$.

With $U_{\rm ext}=0$, multiply the third derivative equation
by $\beta^3$ and divide by $\partial_\xi B$. It becomes
\[
 -\tfrac38(\partial_\xi B)^2+\tfrac94 B\partial_\xi^2 B
 =\begin{cases}2/U&\delta=n,\\0&\delta>n.\end{cases}
\]
A quadratic $B$ makes the left side quadratic with leading
coefficient three times the square of its leading coefficient.
Since $B$ varies, it must be affine with nonzero slope. The
zero right-hand side is impossible, so $\delta=n$ and the
pole order is $m=2n$, with $(\partial_\xi B)^2=-16/(3U)$.

To test this candidate, write $e=\min(a,2n-a)$ for the
smaller true-pair component order. Then $0<e\le n$.
At the divisor the signed exterior inverse cubes cancel
pairwise on each nontrue body, since the two true bodies
coincide. The forces on that body from the true pair are
therefore $O(z^e)$, as the position differences of the
true bodies have order at least $e$. For the nontrue
divided small component this improves the exterior error
to $O(z^{2n+e})$, using $2m=4n$. For the true pair both
divided exterior errors already have this order, since
its larger component order is $2n-e$. As a result,
\[
 D^3(S_1-S_2)=-2z^n\bigl(b_1^{-3}D S_1-b_2^{-3}D S_2\bigr)
                  +O(z^{2n+e}).
\]
To obtain the coefficient of $z^{n+e}$ on the right,
only the divided component coefficients through order $e$
are needed. At orders below $n$ these are affine in
$\xi$. At order $n$ their second derivatives are given
by the leading internal force coefficients. Those are
holomorphic near both points $h=\pm2$, because the
nonconstant affine $B$ is proportional to $h$ and is
nonzero there. Thus every needed coefficient admits a
holomorphic continuation in a neighborhood of either
point by the coefficient argument in
Section~\ref{sec:d2-coefficient-continuation}.

In the potential equation
\[
 S_1-S_2=z^n(U-U_{\rm ext}(z,\xi))\,b_1b_2(b_1-b_2)
\]
the exterior contribution has order at least $e$.
Its order-$e$ coefficient must have holomorphic third
derivative near both points $h=\pm2$: at order $n+e$
the multiplier of that coefficient is $-2\beta^3$,
holomorphic and nonzero there, and all other terms use
the just-analyzed coefficients of $b_1,b_2$.
Equivalently any pole of the order-$e$ coefficient,
also after multiplying by $\beta^3$, is impossible.

Take the nontrue large component to be plus. The leading
separation of either nontrue body from the true pair's
center is $(D_s,1)$ with $D_s=1+s h/2$, $s=\pm1$.
The order-$e$ part of the true pair's circular difference
has components $A,C$, at least one nonzero. Its two
opposite exterior reciprocals for this nontrue body have
order-$e$ sum given by a nonzero constant multiple of
$(A+D_s C)/D_s^{3/2}$. This follows by expanding the
inverse square root at the two separation vectors
obtained by adding and subtracting half of the true
pair difference. If $A$ is present it is nonzero at
$D_s=0$, since the two leading divided true components
have product $B\ne0$ there. Thus the sum has a pole of
order $3/2$ in $D_s$. If only $C$ is present the pole
has order $1/2$. The other nontrue body has $D_{-s}=2$
there and gives no pole. This contradicts the product
equation at order $n+e$ and excludes the mixed profile.

\subsection{Adjacent binary zeros on a tangential divisor.}
\label{sec:d2-tangent-adjacent}
Suppose the only two vanishing lengths at a finite tangential
divisor meet at body one and its distance image is a curve.
The coincidences are nontrue and of opposite circular types:
a true coincidence or the same type would make the third
length vanish as well. We show that this divisor is impossible.
Use the same tangential flow box and
write the large components of $q_2-q_1$ and $q_3-q_1$ as $h,k$
at the divisor. Their small components have order $2n$,
where the signed lengths have common order $n$ and opposite
leading coefficients. Put $\delta=2m-3n$ as before.

The force from the other vanishing edge appears in the small
component equation at order $\delta$ after multiplying the
Newtonian equations by $z^{2m}$. Its coefficient is nonzero,
since it uses the large component of that edge. There is no
other force at that order in the small equation. The small
component and its $D$ derivatives are divisible by $z^{2n}$,
so $\delta\ge2n$. All limiting inertial positions are affine
in leading fast time $\xi$, since every undivided force has
positive order after the multiplication. In particular $h,k$
are affine. At $\delta=2n$ the two divided small components
have limiting equations
\[
 (B/h)''=k B^{-3/2},\qquad (B/k)''=-h B^{-3/2},
\]
where $B$ is their common divided squared length, the signed
branch in $B^{-3/2}$ is determined by the first edge, and
primes are $\xi$ derivatives. These equations follow from
the shared body's force with opposite signs of the inverse
cubes. Write $H=h'/h$, $G=k'/k$, and $S=H+G$. Proportional
$h,k$ would make the left sides proportional compatibly
with $B$ and the right sides proportional with opposite
sign. Otherwise $W_0=k'h-h'k\ne0$. Addition and subtraction
of the two equations after multiplication by $h,k$ give
\[
 B''-SB'+(H^2+G^2)B=0,\qquad
 B'-SB=F B^{-3/2},\qquad F=(hk)^2/W_0.
\]
Differentiate the second identity and substitute the first.
Using $S'=-(H^2+G^2)$ and $F'=2SF$ gives $B'/B=4S/3$.
Substitution back requires $F=S B^{5/2}/3$. At a simple
root of $hk$, the orders of the two sides are $2$ and
$7/3$, respectively. The root exists for two nonproportional
affine functions, including when one is constant. This
contradiction gives $\delta>2n$.

Now both divided small components have affine limits, and
$B$ is a polynomial of degree at most two. Put
$j=\delta-2n>0$ and $T=hk$. The leading $z^j$ terms of
the divided small accelerations are $kB^{-3/2},-hB^{-3/2}$.
The large-component accelerations have higher order.
Differentiate the two products of large and divided small
components three times and subtract. The order $j$
coefficient of the result is
\[
 4 T' B^{-3/2}-3T B^{-5/2} B'.
\]
Since the two products differ by $O(z^n)$ by constant
potential, $j<n$ would give $B^3$ proportional to $T^4$.
The multiplicity of a finite root of a nonconstant product
$T$ of affine factors is one or two, both incompatible
with that identity. Thus $h,k$ are constant in this range.
The triple has limiting inertia $-hk/3$. Its center
separation from body four is affine in $\xi$ and has
constant circular product by total inertia. If that product
were nonzero, both affine components would be constant,
contradicting variation of the limiting exterior distances.
Therefore for $0<j<n$ the separation has zero square and the
remaining triple length has limiting square $3$.

In fact $0<j<n$ cannot occur. The relation $B^3\propto T^4$
makes $B$ constant once $h,k$ are constant. Take the flow
box coordinate so that $D=\partial_\xi$ throughout it, with
$D(z)=0$. The two undivided large components have affine
coefficients in $z$ through order $n$, since their scaled
accelerations are $O(z^\delta)$. The divided small equations
have right-hand sides at order $z^j$ times analytic functions
of these four components, with exterior-force contributions
only at order $\delta+n>n$. Through order $n$ their
coefficients are therefore polynomial in $\xi$ by induction.
At each step the contribution from their right-hand sides
uses only lower-order coefficients and powers of the
constant nonzero leading root of $B$. The order-$n$ term of
their product difference is polynomial in $\xi$, so the
potential equation makes $U_{\rm ext}$ polynomial too.
But body four moves along a null line relative to the
fixed limiting triple. With the triple at $(0,0),(h,0),(0,k)$,
one possible orientation has the fourth body's minus
coordinate fixed at $k/3$ and its plus coordinate varying.
At plus coordinate $h$ the edge to body two has an isolated
zero, giving an uncanceled reciprocal pole. At plus
coordinate zero the edges to bodies one and three vanish,
with respective nonzero minus factors $k/3,-2k/3$.
These factors are distinct, so their signed reciprocal
coefficients do not cancel. The other orientation is
obtained by exchanging the circular axes and the two
noncentral triple bodies. Thus $U_{\rm ext}$ has poles at
two distinct points, contradicting polynomiality.

It remains to take $j\ge n$. Now
$(-2\beta^3(U-U_{\rm ext}))'''$ equals the displayed
leading coefficient if $j=n$, and zero otherwise. The
right-hand side lies in $\mathbb C(\xi,\sqrt B)$ and has
no pole at any finite point outside the roots of $B$.
Hence no uncanceled exterior reciprocal pole can occur
there. If $h,k$ are both constant, $B=h(B/h)$ is affine
at most, and the same null line calculation gives two
uncanceled poles, at least one outside its roots.

For the remaining cases write body four relative to body
one as $(x,y)$. The four exterior squares and the inertia
equation are
\[
 -hk,\quad xy,\quad (x-h)y,\quad x(y-k),\qquad
 3xy-hy-kx-hk=4 .
\]
The functions $h,k,x,y$ are affine and the four indicated
squares are nonzero generically. Every root of a nonconstant
function among $x,y,x-h,y-k$ must be a root of $B$. In fact,
at an $x$ root where $B\ne0$, also $h,k\ne0$. The two
exterior squares with the common $x$ factor have distinct
other factors $y,y-k$. Their reciprocal terms therefore
have an uncanceled pole, with a unique double zero if one
other factor is zero. The same holds at a $y$ root. At an
$x-h$ root where $B\ne0$, inertia gives $2h(y-k)=4$.
The only zero square is then $(x-h)y$ unless $y=0$, in
which case this edge has the unique double zero. The
$y-k$ root follows by exchanging axes and bodies two and
three. This proves the root constraint.

Take one of $h,k$ nonconstant, say $h$. Its root is a root
of $B$. If $B$ had only one distinct root, $x$ and $x-h$
would each be constant or vanish at that root. They agree
there and at least one varies, forcing $x=0$ there.
This makes inertia zero at the root of $h$, a contradiction.
Thus $B$ has two distinct roots. Normalize them to $0,1$
in an affine parameter $t$ and write $h=a t$ with $a\ne0$.
The root condition and inertia at $t=0$ force
$x=a$ or $x=a(t-1)$: $x$ cannot vanish at zero, and both
$x$ and $x-a t$ must be constant or have root zero or one.
The following are the three possibilities for $k$.

\begin{itemize}
\item For $k=b(t-1)$, the same condition at $t=1$ gives
  $y=-b$ or $y=b t$. Substituting these with the two
  values of $x$ into inertia leaves only
  $(x,y)=(a(t-1),b t)$, with $ab=-4$. The exterior
  squares are proportional to $t(t-1),t(t-1),t,t-1$.
\item For $k=b t$, the condition at $t=0$ gives
  $y=b$ or $y=b(t-1)$. The left side of the inertia
  equation divided by $ab$ is, in the four cases,
  $3-2t-t^2$, $-2t^2+3t-3$ twice, and $3-4t$.
  None is constant.
\item For $k=b$ constant, $y$ is constant, $bt$, or
  $b(1-t)$. The quadratic term of inertia forces $y$
  constant. When $x=a(t-1)$ the linear term would require
  $y=b$, making an exterior square identically zero. Thus
  $(x,y)=(a,-b)$ with $ab=-1$. The exterior squares are
  $t,1,1-t,2$.
\end{itemize}

In each surviving shape, $B$ is proportional to $t(t-1)$.
After multiplying $U_{\rm ext}$ by $\beta^3$, the terms
from the squares proportional to $t,t-1$ are nonzero
multiples of $t(t-1)^{3/2}$ and $t^{3/2}(t-1)$. Their
third derivatives, whether taken in $t$ or the affine
parameter $\xi$, are nonzero and lie in the two distinct
square-root classes $\sqrt{t-1}$ and $\sqrt t$ over
$\mathbb C(t)$. Every other term has third derivative
in either the rational class or the $\sqrt{t(t-1)}$
class. The required right-hand side lies in
$\mathbb C(t,\sqrt{t(t-1)})$. Independence of the four
classes gives the final contradiction. Thus adjacent
nontrue binary zeros cannot support a tangential divisor
with varying limiting distances.

In particular, a finite divisor whose image is a curve with
exactly two zero lengths must have disjoint nontrue collisions
and be transverse.
\ifresearchnotes
Its conserved pair lies in the exceptional algebraic subset above.
\fi
Two disjoint true coincidences would
fix all four exterior squares by the total inertia, so the
image would be a point. This leaves the contracted divisors,
higher coincident sets, and the boundary at shape infinity
to analyze.

\subsection{A tangential distance-zero divisor is necessary.}
\label{sec:d2-forced-tangency}
Every hypothetical dimension-two orbit has a tangential
distance-zero divisor whose projective signed-distance image
is a curve. At that divisor either the shape is finite with
at least three vanishing lengths, or the shape is infinite
with three maximal poles or four maximal poles and adjacent zeros.

Take the projective closure of the signed-distance surface
in the coordinates $[1:r_{12}:r_{13}:\cdots:r_{34}]$ of the
physical signed lengths. Normalize it in the reduced phase
field with these lengths adjoined. This is a finite extension
of the signed-distance field because the two closures have
dimension two. The resulting normal projective surface maps
finitely to the distance closure~\cite[Proposition~10.162.16]{stacks-normalization}.
In particular every prime
divisor maps to a curve, and its generic point is smooth.
This permits working on the generic open part of its prime
divisors, before introducing any exceptional divisors by
resolution.

First suppose the pole-removed field is transverse at a
generic point of a divisor. Its holomorphic integral arc
has the local divisor parameter $z$ as a coordinate.
Writing $X=z^{-m}Y$ gives a physical time differential of
order $m$ on the arc. If the shape is finite and $m<0$,
the physical-time shape velocities tend to zero. To see
this, use a reference pair of nonzero limiting length.
The reduced position coordinates are regular along the arc
after a finite cover, and their derivatives in physical time
tend to zero. In fact under $z=u^e$ the order of the time
differential is $e(m+1)-1\le-1$ in $u$, so the derivative
of a holomorphic position tends to zero. The inertial
rotation speed then tends to $L/I$ by angular momentum.
The limiting doubled kinetic energy is $L^2/I$, using
the fixed nonzero inertia. The virial equation requires
$U=L^2/I$, contrary to the strict $J<K$ of the parent
physical orbit. Hence a transverse finite collision is
in the finite-time case of Section~\ref{sec:d2-transverse-divisor}
and must consist of two complementary nontrue zeros.

At shape infinity the signed distances and the moving
frame on the transverse arc have the Laurent orders used
in Section~\supportref{sec:equal-mass-infinity-zeros}, passing to a
local finite cover if needed. In detail, its time differential
has $k=-m$ in the notation $dt/dz=Tz^{-k}(1+o(1))$.
The two-, three-, and four-pole arguments in that section
only use the local Newtonian equations, the three conserved
quantities and these orders. The shape limits used there
follow from the planar Gram equation and the leading
inertia coefficient. Those arguments thus apply to this
arc and exclude a simultaneous distance zero. No counting
of points on a distance curve is used in this local step.

Consider the three complementary potentials
$C_j=1/r_j+1/b_j$. A pole of $C_j$ requires a zero of at
least one of its two distances. A single vanishing length
is impossible because its reciprocal would be the only
pole in the potential. If the only two zeros are
complementary, their group's $C_j$ is the total potential
minus the other four regular reciprocals. Thus such a
pattern supplies no pole of any $C_j$, at finite shape
or at infinity. We will show that some $C_j$ does have a
divisorial pole. Otherwise normality extends each $C_j$
regularly across the surface, and projectivity makes it
constant. Evaluation on the physical arc makes all three
constants positive.

Set $s_j=r_j+b_j$. Then $r_jb_j=s_j/C_j$ and the $s_j$
satisfy the affine quadric equation
\[
 \sum_{j=1}^3 (s_j-C_j^{-1})^2=4I+\sum_{j=1}^3 C_j^{-2}.
\]
This quadric is smooth and irreducible. Each distance is
quadratic over the sum coordinates, since each pair is
the set of roots of $t^2-s_jt+s_j/C_j$. The signed-distance
closure has dimension two, so its sum coordinates are
Zariski dense in the quadric. In the planar Gram determinant
the double transpositions change the signs of two of the
three complementary differences $r_j^2-b_j^2$, leaving
all sums of squares unchanged. As in the cubic determinant
argument of Section~\supportref{sec:finite-multiple-zero-reduced-infinity},
the only monomial odd in these differences is their product,
with nonzero coefficient. The even terms are rational in
the $s_j$. Thus the Gram equation makes $\prod_j(r_j-b_j)$
rational in the $s_j$, using $r_j^2-b_j^2=s_j(r_j-b_j)$.
In particular
\[
 \prod_{j=1}^3 s_j(s_j-4/C_j)
\]
would be a square in the quadric's function field.

The section $s_1=0$ of the quadric is the smooth irreducible
affine conic given by the other two shifted squares with
sum $4I+C_2^{-2}+C_3^{-2}>0$. It is a reduced divisor and
neither $s_2$ nor $s_3$ is constant there. The displayed
product therefore has order exactly one along it, which
contradicts its being a square. Choose a prime divisor
where some $C_j$ has a pole. The local transverse
exclusions show it must be tangential, because finite
complementary double zeros yield regular partial potentials.
At finite shape its distance image is a curve. The only
two-zero pattern still capable of giving a pole of $C_j$
is adjacent, and the adjacent tangential exclusion above
rules it out. Thus at least three distances vanish. At
infinite shape at least two distances have maximal pole
order by inertia, and at least two others vanish by potential. In the case
of two maximal poles, only their two coordinates survive
in the projective distance image. Their ratio must be
$\pm\mathrm i$ by the leading inertia equation. This gives
a finite set of projective distance images, incompatible
with a divisor of the finite model. Thus there are three
or four maximal poles. With four, the two zeros must be
adjacent by the partial-potential selection.

\subsection{Four maximal poles with complementary zeros.}
\label{sec:d2-tangent-four-poles}
An infinite tangential divisor with a curve as its projective
distance image cannot have four maximal pole lengths and
two complementary zero lengths. Normalize inertia to one.
Use $n$ for the maximal pole order and $s$ for the common
zero order, which agrees on the two vanishing signed edges
by potential. Write $X=z^{-m}D$ in the tangential flow box.
The separation $W$ between the binary centers has square
tending to one, by the inertia decomposition. Use a moving
circular frame in which its two components are equal and
have nonzero limits, using a local algebraic choice.

Let $d_1,d_2$ be the binary differences. Their projections
onto $W$ have order at least $-2n$ by taking differences of
the four crossing squares. The product of the two circular
components of either $d_j$ has order $2s$, so at most one
component has a pole. In the frame of $W$, the projection
onto $W$ is a unit times the sum of the two components.
Consequently every position has pole order at most $2n$.
The crossing forces on the center separation and on each
relative coordinate are $O(z^n)$ before the acceleration
is multiplied by $z^{2m}$, since the crossing inverse
cubes have order $3n$.

The rotation rate $D\theta$ in this frame is meromorphic by
angular momentum. If it had a pole of order $q>0$, its square
would dominate the acceleration divided by a nonzero frame
coordinate: the other terms from $D$ preserve orders in
$z$. Apply this to a binary component having a pole. Its
internal force dominates the crossing force after division
by that component. The balance would give
$-2q=2m-3s$. But for $W$ the crossing force ratio has order
at least $2m+n>-2q$, contradicting the same angular leading
term. Thus $D\theta$ is holomorphic. The internal force on
a polar binary component then gives $\delta=2m-3s\ge0$.
Integrating the holomorphic rotation equation for $D$
gives an inertial frame with the same circular orders.
The leading components of $W$ are affine in its fast time
$\xi$, because $2m+n>0$, and have product one. As before
they are constant and can be set to $(1,1)$.

There are two possible leading configurations compatible
with a curve in the projective distance boundary. In the
first, both binaries have poles in the same circular
component and both orders are $-2n$. If their leading
coefficients are $h,k$, the four leading crossing squares
are proportional to the four signed sums $\pm h\pm k$.
The projective image requires a varying ratio $h/k$.
In the second, one binary has a polar plus component of
order $-2n$ with coefficient $h$, and the other has a
finite nonzero minus component with value $k$. The four
crossing squares then have leading coefficients proportional
to $\pm h(1\pm k/2)$, and $k$ must vary. These possibilities
follow by expanding $W\pm d_1/2\pm d_2/2$ in the two
circular components. With opposite polar types the leading
squares would be the four signed copies of one product.
Unequal same-type poles would have only the larger pole
contributing. A bounded companion of the same type or
with both components zero likewise leaves only one leading
coefficient up to sign. In these omitted cases the leading
signed distance ratios have only finitely many values and
the projective image cannot be a curve. Signs and circular
axes may be exchanged in either surviving configuration.

Divide each circular component by its own leading power
of $z$. The binary products $S_j=b_j^2$ use the signed
lengths $z^s b_j$, with $b_2=-b_1$ at the divisor and
$B=b_1(0,\xi)^2=\beta^2$. The internal multipliers of the
divided components are $-2z^\delta b_j^{-3}$. In both
surviving configurations, the crossing force in the polar
axis is $O(z^n)$ and in the other axis is $O(z^{3n})$.
After dividing by the component powers and multiplying by
$z^{2m}$ the errors are $O(z^{\delta+n+s})$. For example
the small component of a polar binary has order $2n+2s$
in the nonpolar axis, giving order $2m+3n-(2n+2s)=\delta+n+s$.
In the second configuration the small component of the
bounded binary has order $2s$ in the polar axis, giving
the same error bound.

We can therefore use the disjoint-binary identity
\[
 D^3(S_1-S_2)=-2z^\delta(b_1^{-3}D S_1-b_2^{-3}D S_2)
                      +O(z^{\delta+n+s}).
\]
The potential sets $S_1-S_2=O(z^s)$. At $\delta=0$
this gives constant $B$, and the leading normalized
components in the two binaries have logarithmic derivatives
in ratio $\pm\mathrm i$, as in
Section~\ref{sec:d2-tangent-binaries}. These components
are algebraic along a finite cover once $\beta$ is constant.
For a component of order $a$, also allowing negative $a$,
the $s$th power of its leading coefficient divided by
$\beta^a$ is independent of the choice of defining
function, and is computed using a rational uniformizer
and the algebraic frame of $W$. Integer logarithmic
residues give the same contradiction as before. For
$0<\delta<s$ the identity gives constant $B$ and constant
affine factors in both binaries. Their projective distance
ratios cannot vary. Thus $\delta\ge s$, both divided
component pairs have affine limits, and $B$ is nonconstant
of degree at most two.

The exterior potential has order at least $n$, so its
limit is zero. At order $s$ the product comparison and
potential equation give
\[
 -\tfrac38 (B')^2+\tfrac94 BB''
 =\begin{cases}2/U&\delta=s,\\0&\delta>s,\end{cases}
\]
after multiplying by $\beta^3$ and dividing by $B'$.
As in the mixed finite case the quadratic coefficient
forces $B$ affine, with $\delta=s$ and nonzero slope.
Each leading divided component is either a constant
or proportional to $B$. In the same-axis pole case,
varying $h/k$ means one of $h,k$ is constant and the
other is proportional to $B$. In the other case $k$
is proportional to $B$ because it varies.

Now compare order $s+n$ in the product identity. Its
right-hand side uses only the divided components through
order $n$. The scaled crossing force has order at least
$n+2s$, and the internal force series starts at order $s$.
Section~\ref{sec:d2-coefficient-continuation} therefore
continues these coefficients at every finite point off the
root of $B$. The same holds for the coefficients of $b_j$ through
order $n$. But in the potential equation the order-$n$
exterior potential contributes to order $s+n$ of
$S_1-S_2$, multiplied by $-2\beta^3$. Hence this first
exterior coefficient cannot have a pole at $B\ne0$.

In the same-axis case, where one leading large component
is constant and the other proportional to $B$, a signed
sum $h\pm k$ vanishes at a finite point off the root of
$B$. There are two crossing leading squares with this
factor, with opposite coefficients; their signed
reciprocals cannot cancel because their ratio is
$\pm\mathrm i$. The other two have nonzero leading squares
there. In the bounded-companion case, use one of the
points $k=\pm2$, where $B$ and $h$ are nonzero. The two
crossing leading squares with the vanishing factor again
have opposite coefficients and uncanceled reciprocal
terms, while the other factor is nonzero. This contradicts
the product comparison in both configurations.

\subsection{Four maximal poles with adjacent zeros.}
\label{sec:d2-tangent-four-adjacent}
The other four-pole case has zeros $12,13$ of common
order $s$ and four poles of order $n$. We again rule out
a curve in the projective distance boundary. Rescale the
centered frame positions by $z^n$. The leading planar
configuration has opposite nontrue zeros at $12,13$,
since their third edge has a maximal pole. It has rank two
and scaled inertia zero. Body four has a nonzero leading
position: otherwise the remaining triple would be centered
and have nonzero leading inertia from the lone nonzero
scaled square of its three edges. A frame from a maximal
pole edge has holomorphic rescaled coordinates on a local
cover.

Write $h,k$ for the leading large relative components of
edges $12,13$ in the rescaled system, with $h$ of plus type.
The other two components have order $r=2s+2n$ in this
system. The scaled-time rotation rate is meromorphic.
A pole of order $q>0$ in that rate would make its square
the leading acceleration ratio on each component with
nonzero leading position. The large relative component
of edge $12$ has a nonzero internal force of relative
order $\delta=2m-3s$, giving $-2q=\delta$. But body four
has force ratio of order at least $2m+3n>\delta$,
contradicting its equation in a nonzero leading component.
The rotation rate is therefore holomorphic and can be
integrated in the flow box to use inertial coordinates.
At the small component of edge $12$, the unsuppressed
force from edge $13$ has order $\delta$, so $\delta\ge r$.
In particular all the leading rescaled inertial positions
are affine in fast time $\xi$.

Divide the small components by $z^r$ and retain the large
components. Their products are again the squares $S_j=b_j^2$
of the divided signed lengths, with common limit $B=\beta^2$
and opposite signed leading coefficients. At $\delta=r$
the equations for the divided small components are exactly
$(B/h)''=k B^{-3/2}$ and $(B/k)''=-h B^{-3/2}$.
The contradiction at a simple zero of $hk$ in
Section~\ref{sec:d2-tangent-adjacent} uses only these
equations and affine $h,k$, so $j=\delta-r>0$.
Now both divided small components have affine limits and
$B$ is a polynomial of degree at most two. With $T=hk$,
the leading order $j$ comparison is the same adjacent
product identity,
\[
 \left.z^{-j}D^3(S_1-S_2)\right|_{z=0}
    =4T' B^{-3/2}-3T B^{-5/2}B'.
\]
The leading inertia equation, with $(x,y)$ the rescaled
position of body four relative to body one, is now
\[
 3xy-hy-kx-hk=0,\qquad (3x-h)(3y-k)=4hk .
\]
The four leading pole squares are $-hk,xy,(x-h)y,x(y-k)$.
If $j<s$, potential gives $B^3\propto T^4$ as in the
finite adjacent calculation, making $h,k,B$ constant.
The last inertia identity then forces $x,y$ constant,
since the product of the two affine factors is nonzero.
This would make the projective image a point.

For $j\ge s$ a curve in the image requires at least one
of $h,k$ to vary by the same inertia identity. Thus $B$
is nonconstant, since it is an affine product divisible
by both. The exterior potential tends to zero, so at
order $s$ the third derivative of $-2U B^{3/2}$ equals the
displayed comparison if $j=s$ and zero if $j>s$. A
nonconstant polynomial $B$ of degree at most two cannot
have $B^{3/2}$ quadratic, by its degree at infinity or
its order at a simple root. Hence $j=s$. Multiplication
by $B^{5/2}$ gives
\[
 -2 U B\left(-\tfrac38(B')^3+\tfrac94 BB'B''\right)
     =4T' B-3T B'.
\]
If $B$ is quadratic, the left side has degree five with
nonzero leading coefficient and the right side has degree
at most three. Hence $B$ is affine. An affine factor of
$B$ is constant or proportional to $B$, so $T$ is a
nonzero multiple of $B$ or $B^2$. The same equation
has degree one on the left and excludes $T\propto B^2$.
We may therefore choose labels and axes so that $h$ varies
and is proportional to $B$, while $k$ is constant.

The affine factors in $(3x-h)(3y-k)=4hk$ now have one
constant and one proportional to $h$. If $3x-h$ is
proportional to $h$, then $x$ is proportional to $h$ and
$y$ is constant, making the four leading pole squares
proportional to $h$. Their signed projective ratios are
constant. The only remaining possibility is
\[
 3x-h=c,\qquad 3y-k=4hk/c,\qquad c\ne0
\]
with constant $c$.

Compare order $s+n$ in the product equation. The divided small force
starts at order $j=s$, with the two cross terms from
the singular edges. Its coefficients through order $s+n$
use only the divided position coefficients through order
$n$. The large accelerations and the internal self terms
of the divided small components start at order
$\delta=3s+2n>s+n$. Contributions from the four polar
edges are also higher: dividing by $z^r$ gives order at
least $2m+3n-r=j+3s+3n$. Thus through order $n$ the
position coefficients are holomorphic near finite points
with $B\ne0$ by Section~\ref{sec:d2-coefficient-continuation}.
The order-$n$ exterior potential must consequently have
no pole there.

At the finite point $h=-c$ we have $x=0$, $y=-k$,
and $y-k=-2k$. The leading squares $xy$ and $x(y-k)$
vanish with the common linear factor $x$ and distinct
nonzero other factors, so their signed reciprocal poles
cannot cancel. The other two squares are nonzero. Since
$B$ is nonzero there, this contradicts the order-$s+n$
comparison. This finishes the infinite tangential cases
with four maximal poles.

\subsection{The critical fast system at a star of poles.}
\label{sec:d2-tangent-star}
The remaining infinite tangential case has three maximal
pole lengths of order $n$. Their support is a star by the
leading Gram and inertia equations in
Section~\supportref{sec:three-maximal-poles}. Its opposite triangle has
three zeros of a common order $s$. On a divisor with a curve
as its projective distance image, the pole order of the
physical-time field must satisfy $2m=3s$. The leading
divided internal triangle then solves a three-body system
in fast time with zero total signed potential and zero
doubled kinetic energy.

To see the common zero order, rescale the frame positions
by $z^n$. In the leading star geometry the triangle shares
one circular coordinate. The other centered coordinate
column has three nonzero entries, proportional to the
three leading star squares. Its entries are generically
distinct. Two equal entries, with the centered column
summing to zero, would fix all the leading signed star
ratios up to finitely many choices. Since potential gives
at least two zeros of maximal order $s$, their small
circular differences are $O(z^{2s+n})$ in the original
frame. Those two edges connect the triangle, so the third
small difference has the same bound. Its distance also
vanishes to order at least $s$, hence exactly $s$.

Let $W$ separate the triangle center from body four,
and let $X_i$ be the centered triangle coordinates. The
inertia decomposition with exterior reduced mass $3/4$
gives $W^+W^-\to4/3$ at unit inertia. Choose a frame with
$W^+=W^-$ a unit. Since the internal squares vanish to
order $2s$, the centered squares $X_i^+X_i^-$ have order
at least $2s$. Also the crossing squares give
$W\cdot X_i=O(z^{-2n})$. At most one component of each
$X_i$ can have a pole and its order is at most $2n$.
Poles of both circular types on different vertices would
create a pole on an internal edge. Take the polar type
to be plus. A plus pole of maximal order in the triangle
has two incident internal edges with small minus
differences; if a second vertex has its same leading
plus value, the edges from them to the third have these
small differences instead. Centering gives the same
bound for all three minus coordinates. Since all three
crossing edges have pole order $n$, the precise frame
orders are at least $-2n$ in plus and $2s+2n$ in minus,
with nonzero leading plus entries. The crossing forces
on the triangle and on $W$ have component orders at
least $n,3n$ in plus and minus, respectively.

The scaled rotation satisfies $D\theta=z^m L/I+O(z^{2s})$
because the centered triangle wedge form has order at
least $2s$ and the frame center wedge is zero. If this
rotation had a pole, it would require $m<0$, $L\ne0$, and
its square would dominate the acceleration ratio on $W$
at order $2m$. The scaled force ratio on $W$ has order
at least $2m+n$, a contradiction. Moreover $m<s$ would
give $U=L^2/I$ by the kinetic equation. The internal
scaled kinetic term is $O(z^{2s})$ and the frame center
radial rate is $O(z^{2s})$. At order $2m$ only the center
rotation term can contribute, with limit $L^2/I$ after
division by $z^{2m}$. This contradicts $J<K$. Thus $m\ge s$
and the rotation may be integrated holomorphically in
fast time. In inertial coordinates the leading $W$ stays
constant by its scaled force equation and nonzero
constant leading square.

Write $X_i^+=z^{-2n}P_i$, $X_i^-=z^{2s+2n}M_i$ in the
inertial frame, and let $b_{ij}=r_{ij}/z^s$ denote the
interior signed lengths. The leading edge products are
$\beta_{ij}^2=(P_i-P_j)(M_i-M_j)|_{z=0}$, with
$\beta_{ij}=b_{ij}|_{z=0}\ne0$. Both divided internal
equations have a common force matrix scaled by
$z^\delta$ for $\delta=2m-3s$: the matrix is the centered
Newtonian matrix with weights $b_{ij}^{-3}$. The exterior
errors have order at least $\delta+n+s$. At $\delta<0$,
this matrix at the divisor would annihilate both centered
columns. It is nonzero on their two-dimensional centered
space, so the columns would be proportional. Then each
signed length is a signed multiple of the corresponding
one-dimensional difference. Put the first two scalar
positions at $0,1$ by translation and scale and the third
at $u$. Vanishing of the forces at the first two bodies
would give $u^2=\pm1$ and $(u-1)^2=\pm1$, impossible with
distinct positions. Hence $\delta\ge0$.

If $\delta>0$, both leading centered columns are affine in
$\xi$. Each $\beta_{ij}^2$ is a nonzero polynomial of
degree at most two. The identity $\sum 1/\beta_{ij}=0$
forces the three squares into one square class in
$\mathbb C(\xi)$. Indeed distinct classes are independent
as characters in the multiquadratic field they generate,
and a single term in its class cannot vanish. Take the
common square-free polynomial representative $F$. If
$\deg F=1$ or $2$, each square is a nonzero constant
multiple of $F$. With $F$ linear, each oriented plus
edge difference is a constant or a multiple of $F$.
With $F$ quadratic, each is proportional to one of its
two distinct linear factors. The cyclic sum of the three
differences is zero, so they cannot mix the two linearly
independent possibilities. Their ratios are then fixed.
If $F$ is constant, each edge product is a square of an
affine polynomial or a nonzero constant. Its two affine
coordinate differences are proportional. Thus each signed
$\beta_{ij}$ is a constant multiple of the corresponding
plus difference. If their ratios varied, no two of the
three cyclic differences would be proportional, since
their sum is zero. A zero of a nonconstant difference
would then be an uncanceled pole of the reciprocal sum.
This is impossible. In all cases $\delta>0$ would fix the
centered plus ratios and thus the projective distance
image. Hence $\delta=0$.

At the critical order the leading divided Newtonian
system has kinetic product $\sum_i P_i'M_i'=0$ and signed
potential $\sum_{i<j}1/\beta_{ij}=0$, where primes are
fast-time derivatives at the divisor. The potential
equation gives the second identity. For the first, the
scaled kinetic target has order $2m=3s$, the center kinetic
term has order at least $3s$ by the angular and radial
bounds, and the internal term has coefficient $\sum_i
P_i'M_i'$ at order $2s$. The divided system and its varying
centered plus ratios are the remaining infinite boundary
case to test.

\subsection{Exclusion of the critical star system.}
\label{sec:d2-critical-star}
For a centered planar Newtonian triple of unit masses with
zero doubled kinetic energy and zero signed potential,
the three nonzero signed lengths must have constant ratios.
Here the coordinates may be complex, and the signs may be
chosen by analytic continuation. This excludes the critical
system at a three-pole tangential divisor.

Indeed let $Q$ be the triple's inertia and $L_0$ its angular
momentum. The Lagrange--Jacobi identity makes $Q$ affine in
fast time $\xi$, and $L_0$ is constant. If $Q\equiv0$, the
three squares sum to zero and the three reciprocals sum to
zero. Their first and second elementary symmetric sums
are then zero, so the ratios are constant cube-root phases.
Otherwise work where $Q\ne0$. Label the three signed lengths
as $a,a\lambda,-a\lambda/(1+\lambda)$ by the potential
equation. Suppose $\lambda$ is nonconstant. In a circular
frame rotate the first relative vector to $(a,a)$ and
write the second relative vector from the same body as
$(aX,aY)$. The shape equations are
\[
 XY=\lambda^2,\qquad
 X+Y=1+\lambda^2-\frac{\lambda^2}{(1+\lambda)^2},\qquad
 Q=a^2 G(\lambda),\quad
 G(\lambda)=\frac{1+\lambda^2+\lambda^2/(1+\lambda)^2}{3}.
\]
The two choices of $X,Y$ exchange the circular axes.

Center the position with circular relative vectors $(1,1)$
and $(X,Y)$ and divide its two columns by $\sqrt G$.
Call the resulting columns $Z^+,Z^-$, so their product
sum is one. Set
\[
 A=\frac{Z^-\cdot\partial_\lambda Z^+
               -Z^+\cdot\partial_\lambda Z^-}{2\mathrm i},
 \qquad g=\partial_\lambda Z^+\cdot\partial_\lambda Z^--A^2 .
\]
Using inertial columns $\sqrt Q\, e^{\pm\mathrm i\theta}Z^\pm$,
the angular momentum is $Q(\dot\theta+A\dot\lambda)$,
where dots denote fast-time derivatives. The doubled
kinetic product is
\[
 \frac{\dot Q^2}{4Q}+\frac{L_0^2}{Q}+Q g\dot\lambda^2 .
\]
These formulas follow by differentiating the columns,
using $Z^+\cdot Z^-=1$ for the scale terms and completing
the square in $\dot\theta$ for the rotation terms.

Near $\lambda=0$, on the branch with $X\to1,Y\to0$,
$X=1-\lambda^2+O(\lambda^3)$ and
$Y=\lambda^2+O(\lambda^3)$. One has
$g=-12\lambda^2+O(\lambda^3)$. For this leading coefficient,
use the coefficient of $\lambda^2$ in the unnormalized
centered positions. It is the centered variation induced
by $(\Delta X,\Delta Y)=(-1,1)$, whose squared norm is
$-2/3$ and whose angular pairing with the limiting position
is zero. The limiting inertia is $1/3$ and its first
variation is $2/3$, so the squared norm of the normalized
variation is $-3$. Multiplication by $(2\lambda)^2$ yields
the claimed coefficient. Reflection gives the same $g$.

As $g$ is nonzero as a function, the constant
$C=\dot Q^2/4+L_0^2$ cannot vanish on a branch with
varying $\lambda$. The zero kinetic equation can then be
written with a local signed square root as
\[
 \frac{d\xi}{d\lambda}=Q\frac{\sqrt g}{\sqrt{-C}},\qquad
 \frac{d\log Q}{d\lambda}=\dot Q\frac{\sqrt g}{\sqrt{-C}},
 \qquad
 \frac{d\theta}{d\lambda}=L_0\frac{\sqrt g}{\sqrt{-C}}-A .
\]
The shape functions are algebraic in $\lambda$. These
identities continue the local solution along paths avoiding
their finite branch and pole set. By uniqueness of analytic
continuation the Newtonian equations hold on the continued
germ. At $\lambda=0$ the expressions for $d\log Q/d\lambda$
and $d\theta/d\lambda$ are holomorphic, so $Q$ and $a$
have finite nonzero limits and $\theta$ is holomorphic.
The time differential has a simple zero in $\lambda$.

Consider the minus component of the second relative vector.
It is $a e^{-\mathrm i\theta}Y$, of order two in $\lambda$.
Its first fast-time derivative is therefore holomorphic,
and its second derivative is $O(\lambda^{-1})$, since
$d\lambda/d\xi$ has just a simple pole. But the third
edge $23$ has signed length of order one and its minus
separation has a nonzero limit. It supplies an uncanceled
term of order $\lambda^{-3}$ in the same relative
acceleration. The edge $13$ force is suppressed by its
small minus component, and edge $12$ has nonzero limiting
length. This is a contradiction and shows that $\lambda$
cannot vary.

In the star system, constant signed-length ratios make
$X,Y$ constant by their two shape equations. Thus the
centered plus ratios are constant too, contradicting the
curve in the projective distance boundary. This eliminates
the three-pole case. The necessary tangential divisor of
Section~\ref{sec:d2-forced-tangency} must therefore be
finite, have a curve as its distance image, and have at
least three zero lengths.

\subsection{The finite collision graphs still required.}
\label{sec:d2-tangent-finite-graphs}
For such a divisor, partition the four bodies by equality
of each of the two limiting circular coordinates. Write
$b_+,b_-$ for the numbers of blocks. The centered coordinate
columns have dimensions $b_+-1,b_--1$. Nonzero fixed
inertia cuts their product by one equation, and complex
rotation removes a further dimension. The rotation action
is free here because both circular columns are nonzero.
Consequently the signed-distance stratum has dimension at
most $b_++b_--4$. The signs of the limiting nonzero lengths
make only finite choices and do not change this count.
A curve requires $b_++b_-\ge5$.

There are now only four equality patterns, up to labels
and exchange of circular axes. A partition into two blocks
and an unrestricted other axis can give three zeros only
by a triple on the first axis. That makes a nontrue
triangle. Two partitions into three blocks have at most two
zero edges in total. The remaining block counts are two
and three. The two-block partition may have a triple,
and the other partition then has either an edge of the
triple or an attached edge. These give a triangle with one
true coincidence, or a nontrue triangle with a fourth
nontrue zero on an attached edge. If the two-block
partition consists of two pairs, the other edge must join
different pairs to give at least three zeros. This gives
a path of three nontrue zero edges, with the outside two
edges of the same circular type.

Every other higher-zero pattern has block counts $(2,2)$
and hence zero-dimensional finite distance image. Two
different matchings give a cycle. A matching and a triple
give an attached triangle with one true edge. Two triples
give a true triple if they agree, and five zero edges
with one true edge if they differ. Identical matchings
give only two zeros, both true, also with point image.

\subsection{An isolated nontrue triangle cannot be tangential.}
\label{sec:d2-tangent-finite-triangle}
Consider the first graph in
Section~\ref{sec:d2-tangent-finite-graphs}. All three
interior distances vanish to one common order $s$.
Indeed their two largest vanishing orders must agree by
potential, and their large circular differences are all
nonzero. The two corresponding small differences have
order $2s$ and connect the triple, which forces the same
order on the third. Write the centered triple columns
as $P,z^{2s}M$, and use the frame of the outer separation
$W$ with $W^+W^-\to4/3$. Its rotation rate and the virial
condition give $m\ge s$ by the same angular calculation
as for the star, now with no shape poles. In inertial fast
time the leading $W$ is constant, since its force has
scaled order $2m>0$. Choose its two components equal at
the limit and write their common nonzero value as $w$.

The two divided triple equations have common internal
force factor $z^\delta$ with $\delta=2m-3s$, and exterior
errors of orders at least $\delta+3s,\delta+s$ in the
large and divided small columns. The leading force
kernel argument of Section~\ref{sec:d2-tangent-star}
rules out $\delta<0$. For $\delta>0$ the leading columns
are affine. The square-class argument in that section
gives constant ratios of the leading divided signed
lengths and of both columns. Thus write the leading
columns as $h p,k q$ for constant centered columns $p,q$
and affine scalars $h,k$. The nonconstant finite shape
requires $h$ varying because the limiting exterior
squares are $w(w+h p_i)$, with a choice of orientation
of $W$. The three $p_i$ are distinct and at least two
are nonzero. Choose a finite point where one factor
$w+h p_i$ vanishes and $hk\ne0$. This is possible since
the targets for $h$ are distinct and nonzero, and $k$
has at most one root.

The exterior errors have order greater than $s$, while
the internal factor $z^\delta$ makes each acceleration
coefficient depend only on earlier coefficients. The
leading divided lengths are nonzero at the chosen point,
so Section~\ref{sec:d2-coefficient-continuation} continues
the divided internal coefficients through order $s$
holomorphically there.
The coefficient at order $s$ of the sum of the
three divided reciprocals is consequently holomorphic.
But that coefficient is $U-U_{\rm ext}$, where
$U_{\rm ext}$ is the limiting exterior potential, which
has an uncanceled pole at the selected point. This
excludes $\delta>0$.

It remains to take $\delta=0$. As in the star case the
leading divided triple has zero kinetic and zero signed
potential. Its signed-length ratios are constant by
Section~\ref{sec:d2-critical-star}. The two column ratios
are then constant by the quadratic shape equations
there. Write the columns as $h p,k q$ with constant
centered $p,q$ and put $B=hk$. The three leading signed
lengths are $\sqrt B$ times constants $c_{ij}$. The
leading Newtonian matrix is $B^{-3/2}$ times a constant
symmetric matrix with weights $c_{ij}^{-3}$. Both $p,q$
are eigenvectors. If $p\cdot q\ne0$, zero signed
potential gives zero for their matrix pairing, so both
eigenvalues are zero. This is impossible by the earlier
force kernel argument. Therefore $p\cdot q=0$, the
three $c_{ij}^2$ sum to zero and the three reciprocals
sum to zero. The $c_{ij}$ are cube-root phases of one
nonzero constant. Their Gram determinant is zero, so
$p,q$ are proportional. In particular $p$ is a nonzero
centered null column. Up to scale and permutation its
entries are the cube roots of unity, which are
nonzero and distinct. The constant internal matrix is
scalar on the centered space. For a nonzero constant
$\Lambda$ the leading scalars satisfy
\[
 h''=\Lambda B^{-3/2}h,\qquad k''=\Lambda B^{-3/2}k .
\]
The exterior squares are still $w(w+h p_i)$.

We need a regular continuation point where one exterior
square has a simple zero and the divided internal
lengths are nonzero. The equations for $h,k$ provide
such a point. They give constants
$\omega=h k'-h'k$ and $C=h'k'+2\Lambda B^{-1/2}$.
With $u=\sqrt B$ and $v=B'$, one has
\[
 v^2=4C u^2-8\Lambda u+\omega^2,
 \qquad d\xi=\frac{2u}{v}\,du,\qquad
 d\log h=\frac{du}{u}-\frac{\omega\,du}{u v}.
\]
If $u$ is constant, $h,k$ are reciprocal exponentials
with nonzero logarithmic derivative. Thus $h$ attains
any nonzero target at regular finite time. If $u$ varies,
use the complete normalization of the conic containing
the germ. The last differential is logarithmic with
integer residues, so $h$ is meromorphic on this rational
curve. For clarity, when $\omega\ne0$ at $u=0$ the two
residues are $0,2$ at $v=\omega,-\omega$, respectively.
At infinity the second summand is regular and $h$ has
the poles of $u$. At a double root $u_0\ne0$ of the
quadratic, on either line component $v=a(u-u_0)$ and
the residue of the second summand with its displayed
minus sign is $-\omega/(a u_0)=\pm1$. Thus $h$ has a
zero or pole there. At a simple root of the quadratic
$du/v$ is regular and nonzero. When $\omega=0$ the
last differential is $du/u$, giving $h$ proportional
to $u$. These exhaust the conic cases because
$\Lambda\ne0$. On the complete rational curve a
meromorphic differential with only simple poles and
integer residues is the logarithmic derivative of a
rational function, by taking a product of powers of
linear factors in a rational parameter. This justifies
the claimed continuation of $h$ and $k=u^2/h$.

Among finite nonzero targets for $h$, at most one can be
lost by excluding $u=0$ and at most one by excluding
critical points with $h'=0$. For the first assertion,
only the residue-zero point above $u=0$ can have such a
value. For the second, at $u\ne0$ a critical point
requires $v=\omega$, which implies either $u=0$ or
$C u=2\Lambda$ and gives at most one remaining point
on the chosen component. The time differential is
regular and nonzero at the other finite nonzero $u$,
except at a double root where $h$ is already zero or
infinite. The nonconstant meromorphic $h$ attains all
values on the complete rational curve. Thus at least
one of the three distinct nonzero values $-w/p_i$
is attained at regular time with $u\ne0$, $h'\ne0$.
The local continuation can be taken from the initial
germ along paths avoiding the other singular points.
Its exterior potential has an uncanceled square-root
pole at the selected point.

At this point the internal divided equations' leading
positions, lengths, and their linearizations are
holomorphic. The coefficients in $z$ of order less
than $s$ satisfy linear inhomogeneous equations in
fast time with holomorphic coefficients and sources
from earlier orders, since the exterior terms do not
enter yet. Section~\ref{sec:d2-coefficient-continuation}
continues them holomorphically there. At
order $s$ the exterior force enters the divided small
column with at worst a pole of order $3/2$ in fast
time, because just one exterior square has a simple
zero. The position coefficients at that order stay
bounded. Indeed the variation-of-constants kernel
from an acceleration source to position has a factor
$\xi-\eta$ at the source time $\eta$, with the remaining
kernel holomorphic. Along a radial path to the singular
point the integral is bounded by the integrability
of the exponent $-1/2$. All leading divided lengths
are nonzero there, so the coefficient at order $s$ of
their reciprocal sum is bounded as well. The potential
equation makes it equal to $U-U_{\rm ext}$, which has
the uncanceled pole. This contradiction excludes the
critical isolated nontrue triangle.

\subsection{A triangle with one true coincidence cannot be tangential.}
\label{sec:d2-tangent-true-triangle}
In the second graph of Section~\ref{sec:d2-tangent-finite-graphs},
take $12$ as the true pair. All three bodies share the
limiting minus coordinate. Their two nontrue lengths
cannot have equal order, since then the true length
would have strictly greater order, giving the sole
largest potential pole. If the orders differ, the true
minus difference has the smaller of the two nontrue
squared orders. The true length is larger in order
than that smaller length and must tie the other one.
Thus use common order $s$ for $12,13$, smaller order
$t$ for $23$, and $a=2(s-t)>0$ for the true plus order.
The signed leading coefficients of lengths $12,13$
are $\beta,-\beta$.

Work again in the tangential flow box. The leading
force of the nontrue $13$ in the relative $12$ plus
equation shows that $m>0$; otherwise the bounded
shape and reconstructed rotation would have bounded
inertial acceleration. Hence the scaled rotation is
holomorphic and we use inertial coordinates. Write
the relative separations of body two and body three
from body one as
\[
 (z^a A,z^{2t}B),\qquad (h,z^{2s}C),
\]
using $A,B,C,h$ for the divided functions and for their
limits when evaluated at the divisor. Put $\delta=2m-3s$.
In the true plus equation the unsuppressed force from
$13$ has order $\delta$, requiring $\delta\ge a$. In
the nontrue minus equation the force from the true
pair has order $\delta+2t$, giving the same inequality.
These comparisons use the two maximal inverse cubes;
the inverse cube of $23$ is weaker by $3(s-t)$.
Since $\delta>0$, the leading undivided positions are
affine in fast time. The outer center separation has
nonzero constant limiting square, so its two leading
components are constant and may be taken equal to $w$.
The varying distance image requires $h$ nonconstant.

At $\delta=a$, $h,B$ are affine and the two other
divided acceleration equations are $A''=h\beta^{-3}$,
$C''=-B\beta^{-3}$. The products have the same limit
$E=AB=hC=\beta^2$. These are precisely the incompatible
critical adjacent equations for $(E/B,E/h)$ with affine
large factors $B,h$ in Section~\ref{sec:d2-tangent-adjacent}.
Hence $j=\delta-a>0$. Now all four divided leading
functions are affine, and $E$ is of degree at most two.
With $T=hB$, the leading coefficient of order $j$ in
$D^3(S_1-S_2)$, for the divided squares of $12,13$, is
\[
 4T'E^{-3/2}-3TE^{-5/2}E'.
\]
It follows from the same two product derivatives,
since the leading divided cross accelerations are
$h\beta^{-3},-B\beta^{-3}$ and the two larger divided
components have higher-order accelerations. The third
edge has divided square tending to $-T$, by subtracting
the two relative separations. Its force contributes
only at orders greater than $j$ after division.

The potential comparison differs from the adjacent
binary case because the third length also vanishes.
Writing $\ell=s-t$, the difference $S_1-S_2$ starts
at order $\ell$, with coefficient $2E^{3/2}/\sqrt{-T}$
on the signed branches. If $j<\ell$, the third
derivative comparison gives $E^3\propto T^4$. This
is impossible since $T=hB$ varies and its finite root
multiplicities are one or two. At $j=\ell$ the equation
is
\[
 2(E^{3/2}/\sqrt{-T})'''=4T'E^{-3/2}-3TE^{-5/2}E'.
\]
If $T$ is not a square, the two sides are in distinct
square-root classes over $\mathbb C(\xi)$ and both
would have to vanish, again impossible. If $T$ is a
square, it is proportional to $h^2$. At the root of
$h$, a simple zero of $E$ would give order $-5/2$ on
the left and at least $-1/2$ on the right. A double
zero would make $E$ proportional to $T$, with zero
left side and nonzero right side. Hence $j>\ell$.
Now $(E^{3/2}/\sqrt{-T})'''=0$, so $E$ and $T$ have
the same square class. Since both are products of
affine functions and $E$ is divisible by both $h,B$,
it follows that $E$ is proportional to $T$. Indeed
if $h,B$ have distinct roots, both appear in $E$;
if they have the same root, $E$ must be a square
with that double root; if $B$ is constant, both
polynomials must have the single simple root of $h$.

Consider the first exterior coefficient in the potential
equation. Away from roots of $E$ and $T$, all the needed
divided internal position coefficients through order $s$
are holomorphic in fast time. The internal acceleration
terms have positive powers of $z$ after division, so this
follows from Section~\ref{sec:d2-coefficient-continuation}. The
exterior terms cannot yet enter. In fact their orders in
the four divided equations are at least $2m-a$,
$2m-2t$, $2m$, and $2m-2s$, each greater than $s$.
Consequently the coefficient of order zero of the
potential from the three interior edges is holomorphic
away from $E T=0$.

The limiting exterior squares are $w(w-h/3)$ twice
and $w(w+2h/3)$ once. Their zeros occur at the two
distinct values $h=3w,-3w/2$, both nonzero. The first
two reciprocal limits either cancel each other or
give an uncanceled pole at $3w$. At most one of the
two target values can be a root of $B$. The sole
remaining possibility is therefore that the true-pair
exterior reciprocals cancel, and $B$ has its root at
$h=-3w/2$, the target for the third body.

Now use the other target $h=3w$, where $ET\ne0$. Put
$e=\min(a,2t)>0$. The exterior-force orders in the
divided equations are all greater than $s+e$: for
the smallest one, $2m-2s=j+a+s$, this follows from
$e\le a$ and $j>0$; also $2m-a=j+3s$ and
$2m-2t=j+s+4(s-t)$. Thus divided internal coefficients
through order $s+e$ are holomorphic at this target.
The center separation coefficients through order $e$
are also holomorphic, since their acceleration starts
at $2m>e$. These suffice for all interior potential
terms at order $e$, including the third length of
order $t<s$.

At order $e$ the opposite exterior reciprocals of the
true bodies have an uncanceled pole. Their common
separation from body four limits to $(D,w)$ with
$D=w-h/3$ a simple zero. The two first true-pair
separation coefficients at order $e$ are the entries
present from $(A,B)$, whose product is nonzero at
the target. Expanding the opposite reciprocals as in
Section~\ref{sec:d2-coefficient-continuation}, their
order-$e$ term is proportional to
$(w A_e+D B_e)/(D w)^{3/2}$, with the missing entry
set to zero. It has order $-3/2$ if $A_e$ is present
and order $-1/2$ otherwise. The exterior term from
body three is holomorphic here. The order-$e$
potential condition contradicts this pole. This
excludes the triangle with a true pair.

\subsection{The critical system for a path of three zeros.}
\label{sec:d2-tangent-path}
Label the path by its two complementary end edges $12,34$
and middle edge $13$. The end edges have the same circular
type. Write their large minus differences as $p,k$ and
the middle large plus difference as $h$, taking relative
vectors $q_2-q_1,q_4-q_3,q_3-q_1$, respectively. At the
divisor, inertia is $h(k-p)/2=1$. We show that all three
zero lengths have one common order $s$, and the tangential
pole order has $2m=5s$.

At least one end edge has maximal zero order $s$. Its
leaf body's nonzero force of that order implies $m>0$,
since a holomorphic physical field at finite shape gives
bounded inertial accelerations. The flow box rotation is
then holomorphic. The same force gives $\delta=2m-3s\ge0$
when using inertial fast time. If $\delta>0$, all leading
undivided positions are affine there. Inertia then implies
$h$ and $k-p$ are both nonzero constants. As the limiting
distance image varies, $p,k$ are nonconstant affine functions
with equal slopes and distinct roots.

First take the middle edge and one end edge of order $s$,
say $13,12$, with $34$ of smaller order $t$. The critical
adjacent comparison gives $\delta\ge2s$ from the two small
equations and excludes equality by the critical oscillator
identity of Section~\ref{sec:d2-tangent-adjacent}. The force
from the smaller edge is of strictly higher order for these
comparisons. Put $j=\delta-2s>0$, $\ell=s-t$, and let $B$
be the common leading divided squared length of the maximal
edges. It is the product of two affine functions for each
edge. Since $h$ is constant and $p$ varies, $B$ is affine
and proportional to $p$. Let $R$ be the leading divided
square of the smaller edge. Its divided small component
has affine limit, since even the middle edge force on it
has order $\delta-2t>0$. Thus $R$ is $k$ times an affine
polynomial. The leading $z^j$ product-difference derivative
is a nonzero constant multiple of $B' B^{-3/2}$, from the
adjacent comparison with $T=hp$ proportional to $B$.
Potential makes the difference start at order $\ell$
with leading coefficient a nonzero constant multiple of
$B^{3/2}/\sqrt R$.

If $j<\ell$ the nonzero derivative is impossible. If
$j=\ell$, the third derivative of $B^{3/2}/\sqrt R$ must
equal the specified multiple of $B' B^{-3/2}$. When $R$
is not a square the two square-root classes differ. When
$R$ is a square it is proportional to $k^2$, so the left
side has a pole at the root of $k$ where the right side
is holomorphic. Both cases fail. If $j>\ell$, the third
derivative of $B^{3/2}/\sqrt R$ must vanish, so $B,R$ have
the same square class. But the polynomial $R$ of degree
at most two is divisible by $k$, whose root differs from
the single root of $B\propto p$. It cannot have both an
even multiplicity at the root of $k$ and the required odd
multiplicity at the root of $p$. This excludes this
assignment of orders.

Next take both end edges of maximal order $s$, and the
middle of smaller order $t$. The two maximal signed
coefficients are $\beta,-\beta$. The middle small minus
equation has leading order $\delta$ force proportional
to $-(p+k)\beta^{-3}$. At $\delta=0$ it would require
$k=-p$, while the large equations $p''=-2p\beta^{-3}$,
$k''=2k\beta^{-3}$ are incompatible with that identity.
Hence $\delta>0$, $p+k$ is nonconstant, and the middle
small order gives $\delta\ge2t$. Put $j=\delta-2t\ge0$ and
$\ell=s-t>0$. The divided end small equations have their
leading self terms at order $\delta$ and the force from
the middle edge at order $\delta+3\ell-2s=j+\ell$.
Both orders are positive, so their limits are affine.
The common leading divided end square $B$ is therefore
proportional to $pk$, with two simple roots. Again let
$R$ be the divided middle square. If $j>0$ its limiting
small component is affine, so $R$ has degree at most one.

For $j>0$, the order-$\ell$ comparison of the end product
difference involves only the self terms if $\delta\le\ell$,
since $j+\ell>\ell$. If $\delta<\ell$, the derivative
at order $\delta$ is $-4\beta^{-3}B'$ by the disjoint
product equation, contradicting the order-$\ell$ potential
cancellation. If $\delta=\ell$, the third derivative of
$B^{3/2}/\sqrt R$ must be a nonzero constant multiple of
$B'B^{-3/2}$. A nonconstant $R$ is linear, putting the
two sides in distinct square classes. For constant $R$,
the equality would make $-3(B')^2/8+9BB''/4$ constant,
impossible for quadratic $B$ with nonzero leading term.
If $\delta>\ell$, the two product-derivative sources both
have higher order, so $B^{3/2}/\sqrt R$ must be polynomial
of degree at most two. It requires equal square classes
of $B,R$, impossible with two simple roots of $B$ and
degree at most one of $R$. Thus $j>0$ is excluded.

At $j=0$, the divided middle equation gives
$R''$ proportional to $(p+k)B^{-3/2}$ with nonzero constant.
Since $B\propto pk$ and $p',k'$ are equal and nonzero,
integration gives $R'=c_1+c_2/\sqrt B$ with $c_2\ne0$.
But $R$ is algebraic along the divisor. Indeed $R^s/B^t$
is the leading ratio independent of the choice of local
defining function. It is computed by a rational
uniformizer, and $B$ is algebraic since it is proportional
to $pk$. The variables $p,k$ themselves are algebraic in
the limiting frame, since $h,k-p$ are constant. Therefore
$R$ is algebraic in the nonconstant affine parameter $p$.
At infinity $c_2\,d\xi/\sqrt B$ has nonzero logarithmic
residue, including after a finite cover, while $c_1\,d\xi$
is exact. The differential of an algebraic function cannot
have such a residue. This excludes the two end maxima.

Finally let all three zero orders be $s$. The middle
force in either end small component implies $\delta\ge2s$.
If $\delta>2s$, all three divided small components are
affine, so the three divided squares have degree at most
two, and the middle square has degree at most one since
$h$ is constant. Their reciprocal cancellation requires
one common square class. If its square-free degree is
one, both end products must be proportional to the same
linear polynomial, impossible since they contain the
distinct factors $p,k$. Degree two is impossible for
the middle square. For the constant class, the end
squares are proportional to $p^2,k^2$ and the middle
square constant. The reciprocal sum has uncanceled
poles at the distinct roots of $p,k$. Thus $\delta=2s$,
giving the claimed critical order.

In this last case, write the leading divided small
components of $12,34,13$ as $a,c,d$, respectively. The
remaining leading equations are
\[
\begin{aligned}
 a''=-h\beta_{13}^{-3},\qquad c''=h\beta_{13}^{-3},\qquad
 d''=k\beta_{34}^{-3}-p\beta_{12}^{-3},\\
 \beta_{12}^2=pa,\qquad \beta_{34}^2=kc,\qquad
 \beta_{13}^2=hd,\qquad \sum\beta_{ij}^{-1}=0.
\end{aligned}
\]
Here $a+c$ is affine, $h$ and $k-p$ are fixed nonzero
constants, and $p,k$ are nonconstant affine functions
with equal slopes.

\subsection{Exclusion of the critical path system.}
\label{sec:d2-critical-path}
Use $p$ as an affine time parameter and put $k=p+b$,
$b\ne0$. Let $\kappa=(dp/d\xi)^2\ne0$, so that each
second fast-time derivative is $\kappa$ times the second
$p$ derivative. Put $\mathcal A=a+c$, an affine
polynomial in $p$. We first take $\mathcal A\not\equiv0$.
The ratio $a/(a+c)$ is algebraic on a finite cover of the
divisor: the two leading divided plus components have
the same order, so their ratio can be computed with an
algebraic frame and a rational uniformizer. The leading
finite $p$ is algebraic and nonconstant there, using the
constant $h$ to normalize the axes. Hence $a,c$ are
algebraic in $p$, and so are all three signed lengths
and $d$, by the leading equations. Their germs continue
to Puiseux branches over $p=\infty$.

Call the growth exponent of a nonzero function the
leading exponent of $p$ on this branch. If one of $a,c$
has exponent $r>1$, both do and their leading coefficients
are opposite, by the affine sum. The leading ratio
$\eta=\beta_{34}/\beta_{12}$ then satisfies $\eta^2=-1$.
Their reciprocals have nonzero sum at leading order,
so $\beta_{13}^2$ has exponent $1+r$. Comparing $a''$
with $-h\beta_{13}^{-3}$ gives $r-2=-3(1+r)/2$, or
$r=1/5$, a contradiction. Thus their exponents are at
most one. If both have exponent one, $\beta_{13}^2$
has exponent at least two, including greater exponent
if the leading end reciprocals cancel. Its second
derivative divided by $h$ has exponent at least zero,
but the right side of the equation for $d''$ is
$O(p^{-2})$. This excludes two exponents equal to one.

If the two exponents are different, let $r$ be the
smaller one, and take $c\sim C_0 p^r$ for the smaller
end component, exchanging the pairs if necessary.
Then $r<1$ and the corresponding end length
$\beta_{34}$ has the same exponent as $\beta_{13}$,
with opposite leading coefficients by potential.
If $r=0$, the bounded Puiseux series for $c$ has second
derivative $o(p^{-2})$, whereas the force has order
$p^{-3/2}$. Otherwise the $c''$ balance again gives
$r=1/5$. Write $\beta_0$ for the leading coefficient
of $\beta_{34}$. In the two leading force equations
for $c''$ and $d''$ one obtains
\[
 \kappa C_0 r(r-1)=-h\beta_0^{-3},\qquad
 \kappa C_0 r(r+1)/h=\beta_0^{-3}.
\]
The signs reverse together if $a$ has the smaller
exponent. Both cases require $r(r+1)=-r(r-1)$,
which fails for $r=1/5$.

It remains that $\mathcal A$ is a nonzero constant
and the two exponents are equal. If both are
$0<r<1$, their leading coefficients are opposite and
$\eta=\pm\mathrm i$ as above. Put
$\rho=\beta_{13}/\beta_{12}$ at leading order. Then
$\rho=-\eta/(1+\eta)$ and $\rho^{-1}=\eta-1$.
The $a''$ equation forces $r=1/5$. The leading $d''$
coefficient after cancelling the cube of the end
coefficient is $-\rho^{-1}(r+1)/(r-1)$, whereas the
force gives $\eta^{-3}-1$. The first is $3(\eta-1)/2$
and the second is $\eta-1$, a contradiction.

When the two exponents are zero the end components
have finite nonzero limits. If the two leading end
reciprocals do not cancel, again $a''$ is forced at
order $p^{-3/2}$, impossible for a bounded Puiseux
series. Thus $a,c$ have the same limit $A_0$, and
$\beta_{12},\beta_{34}$ have opposite leading
coefficients $\beta_0,-\beta_0$ with $\beta_0^2=A_0$.
Now $\beta_{13}^2$ has growth exponent greater than
one. By the equation for $d''$ it has exponent $3/2$:
the two end terms sum to $-2\beta_0^{-3}p^{-1/2}$
at leading order. The $a''$ equation then makes the
first correction to $a$ be $\alpha p^{-1/4}$ with
$\alpha\ne0$, and that to $c$ is its negative. The
constant shift $b$ in $k$ has lower order. Expanding
the reciprocal sum gives the leading coefficient
$\gamma=\beta_0^3/\alpha$ of $\beta_{13}$. The equations
for $a''$ and $d''$ give, respectively,
\[
 \frac5{16}\kappa\alpha=-h\gamma^{-3},\qquad
 \frac34\kappa\gamma^2/h=-2\beta_0^{-3}.
\]
But the first makes the second left-hand side equal
to $-12/(5\beta_0^3)$, a contradiction. The two
exponents cannot both be negative when their sum is
the nonzero constant $\mathcal A$. This exhausts
the algebraic case.

Finally suppose $\mathcal A\equiv0$. Then $c=-a$,
and the exact length ratios satisfy
\[
 \eta^2=-k/p,\qquad \rho=-\eta/(1+\eta),
 \qquad d=f a,\quad f=p\rho^2/h.
\]
Eliminating the common reciprocal cube in the equations
for $a''$ and $d''$ gives $d''=S a''$, where
$S=-(k\eta^{-3}-p)\rho^3/h$. Thus in the $p$ variable
$a$ satisfies the linear differential equation
\[
 (f-S)\partial_p^2 a+2(\partial_p f)\partial_p a
                      +(\partial_p^2 f)a=0 .
\]
At infinity $\eta\to\pm\mathrm i$. Its leading values
give $S\sim-f$, with $f$ asymptotic to a nonzero
multiple of $p$. The coefficients have convergent
expansions in $1/p$. After division the equation is
$a_{pp}+(p^{-1}+O(p^{-2}))a_p+O(p^{-3})a=0$.
Its regular singular point at infinity has repeated
indicial exponent zero. Along a ray there,
$a=O(1+\log|p|)$ and $a_{pp}=O(|p|^{-2}(1+\log|p|))$
by the Frobenius solutions. The germ can be continued
along a path avoiding the singular points of the
linear equation and the algebraic coefficients.
The squared Newtonian equation
\[
 (a_{pp})^2 (p a)^3 = \frac{h^2}{\kappa^2\rho^6}
\]
persists by analytic continuation. The left side
tends to zero along the ray, while the right side
has a nonzero limit. This excludes the last path
case.

\subsection{Orders at an attached nontrue triangle.}
\label{sec:d2-tangent-attached}
It remains to treat the graph with the nontrue triangle
$123$ and an attached nontrue zero $14$ of the opposite
circular type. Write the large plus differences of $12,13$
as $p,q$ and the large minus difference of $14$ as $w$,
using relative vectors from body one. At the divisor the
triangle's minus coordinates agree and the plus coordinate
of body four equals body one's. If the center separation
$W$ from the triple to body four has constant limiting
components, then $w=W^-$ is constant and $p+q=-3W^+$ is a
nonzero constant, by $W^+W^-=4/3$ at unit inertia. The
shape varies just when $p/q$ does. We use this observation
after establishing constancy of $W$ in each case.

There are three order patterns. If at least two triangle
edges have maximal order $s$, all three do: their large
differences are nonzero, and the two corresponding small
differences of order $2s$ connect the triple. The attached
edge then has that order or a smaller one. Otherwise the
attached edge and one triangle edge have common order $s$,
and the other two triangle edges have a common smaller
order $t$. This follows because the minimum of the three
triangle small-difference orders must be attained twice.

First suppose the triangle orders are $s$ and the attached
order is $t<s$. Use the center-aligned frame from the
isolated triangle. Rotation and the virial condition again
give $m\ge s$: the internal scaled kinetic term and the
radial center term contribute nothing after division by
$z^{2m}$ if $m<s$, even if the rate $D\theta=z^m L/I+O(z^{2s})$
has a pole. The center rotation term would give $U=L^2/I$.
Thus we may integrate the holomorphic rotation in the
flow box and use inertial axes. The attached plus force
has physical scaled order $2m-t>0$. Its minus force must
have positive scaled order as well. It acts on body one
but on neither body two nor body three. In the relative
minus equations the internal triangle forces have scaled
order at least $2m-s\ge s>0$, and the left sides have
positive order. Hence the attached minus order $2m-3t$
must be positive. The two limiting center components are
then affine and have constant nonzero product, so are
constant. In particular $p+q$ is a nonzero constant and
$p/q$ varies.

Put $\delta=2m-3s$. The divided triangle system has
internal force order $\delta$. The attached force in the
large plus column has order $\delta+3s-t$, and in the
divided small minus column has order $\delta+s-3t$.
The leading triangle reciprocals sum to zero. We will
use the following algebraic consequence if the leading
internal plus force on body one vanishes. Let $u,v$ be
the leading signed divided reciprocals of edges $12,13$,
put $f=v/u$, and use $-u-v$ as the reciprocal of edge
$23$. Vanishing of the force gives $p u^3+q v^3=0$,
so $p/q=-f^3$. The oriented divided small differences
sum consistently only if
\[
 \frac1{q f^2}-\frac1p=\frac1{(q-p)(1+f)^2}.
\]
Substituting the force ratio gives
$(1+f)^3(1+f^3)=f^3$. Thus $f$ and $p/q$ are constant,
contradicting the varying shape.

If $\delta<0$, the large triangle equation forces its
leading internal force to vanish, including at body one,
so the algebraic argument applies. With $\delta=0$, a
negative order $s-3t$ of the divided attached force is
impossible. If $s-3t>0$, the leading divided triangle
is the zero-potential, zero-kinetic system already
classified in Section~\ref{sec:d2-critical-star}. The
kinetic condition follows at order $2s$ as in that
section, since $2m=3s$ and the center kinetic term has
order at least $3s$. Constant signed-length ratios make
the large column ratios constant, so $p/q$ would be
constant. If $s=3t$, the small plus order $2t$ of edge
$14$ forces the order-zero internal plus force at body
one to vanish, giving the algebraic contradiction.
If $\delta>0$, a negative order $\delta+s-3t$ is again
impossible. A positive order makes the two leading
divided columns affine. Their zero reciprocal sum gives
constant ratios by the square-class argument for the
star. In the remaining case $\delta+s-3t=0$, we have
$\delta=3t-s<2t$. The small plus equation of $14$ again
forces the leading body-one internal plus force to
vanish. This excludes all smaller attached orders.

Next suppose $14$ and precisely one triangle edge have
the maximal order $s$, and the other two orders are
$t<s$. The maximal attached force on body four requires
$m>0$ and $\delta\ge0$ as in the binary cases. Its
unsuppressed minus force in the triangle small equations
gives $\delta\ge2t$ and thus $\delta>0$. Consequently
all limiting undivided positions are affine in inertial
fast time, with both center separation components
constant by inertia. Now $w$ and $p+q$ are constants,
and $p,q$ vary affinely with opposite slopes. The three
affine factors $p,q,q-p$ have distinct roots.

If the maximal triangle edge is incident to body one,
take it to be $12$. The maximal pair $12,14$ is adjacent
of opposite types, and the critical adjacent comparison
gives $\delta>2s$. With $j=\delta-2s$ and $\ell=s-t$,
write $B$ for its common leading divided squared length.
It is affine and proportional to $p$, since both maximal
divided small components are affine and $w$ is constant.
The smaller divided minus differences for $13,23$ have
the same affine leading coefficient $C$. Equality follows
from the greater minus order on $12$, and the affine
claim follows from $\delta>2s>2t$. Their squared lengths
are $q C,(q-p)C$. At leading order $j$ the third derivative
of the maximal product difference is a nonzero constant
multiple of $B'B^{-3/2}$ by the adjacent comparison.
Potential requires that difference to start at order
$\ell$ with coefficient a nonzero constant times
\[
 \frac{B^{3/2}}{\sqrt{q C}}+\frac{B^{3/2}}{\sqrt{(q-p)C}},
\]
where each root has its assigned sign. The sum is
nonzero because the two terms have different square
classes. Hence $j\ge\ell$. At order $\ell$, one of those
distinct classes differs from the class of $\sqrt B$
as well as the other term. Its third derivative must
vanish. This would make $q C$ or $(q-p)C$ have the
same square class as $B$. Each has degree at most two
and contains a linear factor with root distinct from
that of $B\propto p$. It cannot have even multiplicity
at its own root and odd multiplicity at the root of $p$.
This is impossible.

If the maximal triangle edge is $23$, the maxima are
complementary. Put $j=\delta-2t\ge0$, $\ell=s-t$, and
again let $B$ be their common divided squared length.
The maximal divided small components are affine at the
divisor. In $23$ the attached force is absent, and its
weaker internal forces have divided minus order at
least $\delta+\ell>0$. In the attached small plus
equation the weaker forces have order $j+\ell>0$.
The maximal self terms have order $\delta>0$. Hence
$B$ is affine and proportional to $q-p$. The two
smaller divided squares are $p C,q C$, since the
smaller minus differences agree at their leading order.
The maximal product difference thus starts at order
$\ell$ with coefficient $2 B^{3/2} C^{-1/2}P$, where
$P$ is the sum of the two signed reciprocals of $\sqrt p$
and $\sqrt q$, and the maximal first coefficient for
$14$ is $\beta=\sqrt B$.

For $j>0$, $C$ is affine. The maximal product difference
has nonzero self derivative at order $\delta$ and all
weaker derivative sources above order $\ell$. Thus
$\delta\ge\ell$ is necessary. The equation at order
$\ell$ is then impossible by the two distinct square
classes of the weaker terms, as in the preceding
incident case, using the three distinct roots of
$p,q,q-p$.

At $j=0$, the divided smaller minus acceleration has
the nonzero leading attached force, so
$C''$ is a nonzero constant times $B^{-3/2}$. Integrating
with affine $B$ gives $C=c_0+c_1\xi+c_2\sqrt B$ with
$c_2\ne0$. The self derivative below order $\ell$ would
still be impossible, so $\delta\ge\ell$. At order
$\ell$, the only weaker correction to the maximal
product derivative is from the attached small plus
equation, with force $-C^{-3/2}P$. The attached large
factor is $w$, while the weaker terms in $23$ start
at order $\delta+\ell$. Thus the comparison reads
\[
 2(B^{3/2}C^{-1/2}P)'''=-w(C^{-3/2}P)'
   +\begin{cases}-4 B^{-3/2}B'&\delta=\ell,\\
                 0&\delta>\ell.\end{cases}
\]
Continue the algebraic identity to a branch over the
root of $p$, where $B\ne0$ and $C\ne0$. Such a branch
exists because the two values of $\sqrt B$ are distinct
there and $c_2\ne0$; adjoining the remaining roots gives
a finite cover of the $\sqrt B$ curve. There $P$ has a
pole of order $1/2$. The left side has pole order $7/2$
and the right side has order at most $3/2$. This excludes
the case with just one maximal triangle edge.

It remains that all four lengths have order $s$. The
unsuppressed attached minus force requires $\delta\ge2s$
in the divided triangle small equations. If $\delta>2s$
all divided leading small components are affine. Write
$A,B$ for the divided small differences of $12,13$.
The leading divided squares of the triangle are then
$p A,q B,(q-p)(B-A)$, and the attached square is affine,
since $w$ is constant. In their four-term reciprocal
cancellation either all terms have the same square
class, or they cancel in two pairs with equal squares.
The first possibility is impossible. A common class of
degree two is incompatible with the affine attached
square. For degree one the triangle products would all
be proportional to one linear factor, contrary to the
distinct roots of $p,q,q-p$. In the constant class the
three triangle squares are proportional to the squares
of these distinct factors. Their reciprocals have
uncanceled poles. In the pairing possibility the
attached square pairs with one affine triangle square,
whose corresponding divided small factor is constant.
The other two triangle squares must be proportional
to the product of their distinct large factors and
must be equal to each other. Thus their small factors
are equal multiples of the two exchanged large factors.
The cyclic small-difference relation makes the small
factor of the first triangle edge a nonzero multiple
of its large affine factor, contradicting constancy.
This proves $\delta=2s$ and reduces to the critical
four-edge system.

\subsection{Exclusion of the critical attached triangle.}
\label{sec:d2-critical-attached}
Take all four orders equal to $s$ and $\delta=2s$.
Write $A,B$ for the divided small differences of $12,13$
and $Z$ for the divided small plus component of $14$.
The leading fast-time equations are
\[
 A''=B''=-w\beta_{14}^{-3},\qquad
 Z''=-p\beta_{12}^{-3}-q\beta_{13}^{-3},
\]
since the only unsuppressed force in the small triangle
differences is the attached minus force on body one, and
the attached small plus force is from the triangle at
that body. The four divided squares are
\[
 \beta_{12}^2=pA,\qquad \beta_{13}^2=qB,\qquad
 \beta_{23}^2=(q-p)(B-A),\qquad \beta_{14}^2=wZ,
 \qquad \sum \beta_{ij}^{-1}=0.
\]
Use $p$ as the affine time coordinate. Then $q=p_0-p$
with $p_0\ne0$, and fast-time second derivatives are
$\kappa\partial_p^2$ with $\kappa=(dp/d\xi)^2\ne0$.
The difference $V=B-A$ is a nonzero affine polynomial,
since the leading length of $23$ is nonzero. The ratios
of the two divided differences to $V$ are algebraic
on the divisor, using a rational defining function and
the limiting frame. Since $p$ is nonconstant algebraic,
$A,B$ are algebraic in $p$, and so are the four signed
lengths and $Z$ by potential. Use any continued Puiseux
branch at $p=\infty$. In what follows $q\sim-p$ and
$q-p\sim-2p$.

Let $d$ be the degree of $V$, either zero or one. The
largest growth exponent of $A,B$ is at least $d$. If
it is some $r>d$, both components have that exponent
with the same leading coefficient. The leading ratio
$\eta=\beta_{13}/\beta_{12}$ is then $\pm\mathrm i$.
The end reciprocals decay more rapidly than the
$23$ reciprocal, so the leading coefficient of the
attached reciprocal is opposite that of $23$, and
the growth exponent of $\beta_{14}^2$ is $d+1$.
If $r\ne1$, the $A''$ equation gives
$r-2=-3(d+1)/2$. Only $d=0,r=1/2$ satisfies $r>d$.
If $r=1>d$, then also $d=0$. In that case the leading
terms of the two end reciprocals at order $p^{-1}$
have nonzero sum. The $23$ reciprocal has order
$p^{-1/2}$ with its next correction of relative order
at most $p^{-1}$. Thus $\beta_{14}^2$ has leading
linear term and a nonzero correction of order
$p^{1/2}$. This gives $Z''$ at order $p^{-3/2}$,
while its prescribed force is $O(p^{-2})$.

For $d=0,r=1/2$, write the leading terms of $\beta_{12}$
and $\beta_{23}$ as $\beta_0 p^{3/4}$ and
$\sigma_0 p^{1/2}$, respectively. The attached reciprocal
is opposite the $23$ reciprocal at leading order, and
the two end terms together give the first correction,
of order $p^{-3/4}$ with nonzero coefficient. Squaring
the reciprocal's inverse, one obtains
\[
 wZ=\sigma_0^2 p-
    \frac{2\sigma_0^3(1+\eta^{-1})}{\beta_0}p^{3/4}
    +o(p^{3/4}).
\]
The $A''$ force at order $p^{-3/2}$ gives
$-\kappa\beta_0^2/4=w\sigma_0^{-3}$. The displayed
coefficient then gives for $Z''$ at order $p^{-5/4}$
the constant $-3(1+\eta^{-1})/(2\beta_0^3)$.
The actual force gives $-(1-\eta^{-3})/\beta_0^3$.
Since $1+\eta^{-1}=1-\eta^{-3}\ne0$, these constants
differ. This disposes of growth exponent greater
than $d$.

Suppose the maximum exponent is $d$ and the two
exponents differ. The smaller one, say $r<d$, gives
the end length that dominates the reciprocal sum.
The attached length has the same exponent as that
end length and its leading coefficient is opposite.
If $r=0$, the corresponding bounded component cannot
have the required acceleration of order $p^{-3/2}$.
Otherwise balancing its equation gives $r=1/5$.
Comparing with the attached acceleration gives a
contradiction exactly at the two leading coefficients.
For example if the smaller component is
$A\sim C_0 p^r$ and its leading end signed coefficient
is $\beta_0$, the equations require
\[
 \kappa C_0 r(r-1)=w\beta_0^{-3},\qquad
 \kappa C_0 r(r+1)/w=-\beta_0^{-3}.
\]
For the smaller $B$ the sign of the leading factor
$q\sim-p$ reverses the second equation on both sides.
In either case $r(r+1)=-r(r-1)$ fails for $r=1/5$.

There remain two equal exponents $d$. If $d=1$, the
three triangle squares all have exponent two. The
attached square has exponent at least two, even when
some leading triangle reciprocals cancel. Hence
$Z''$ has exponent at least zero, contradicting the
$O(p^{-2})$ prescribed force. If $d=0$, write
$A_0,B_0$ for the nonzero finite limits. The leading
triangle reciprocals must cancel, since otherwise
the attached force on $A$ has order $p^{-3/2}$,
impossible for bounded Puiseux $A$. Write $\beta_0$
for the leading coefficient of $\beta_{12}$ and
$\eta\beta_0$ for that of $\beta_{13}$. The leading
ratio for $23$ forced by the triangle potential is
$-\eta/(1+\eta)$. Its square from the geometric
products is $2(1+\eta^2)$. In particular
$\eta^{-3}\ne1$: substituting $\eta=1$ or a primitive
cube root into $\eta^2/(1+\eta)^2=2(1+\eta^2)$ fails.

The leading $Z''$ force is therefore
$-(1-\eta^{-3})\beta_0^{-3}p^{-1/2}$ with nonzero
coefficient. The attached squared length has exponent
greater than one by the leading cancellation, so this
forces exponent $3/2$. The $A''$ equation gives first
correction $\alpha p^{-1/4}$ with $\alpha\ne0$ in $A$.
The correction in $B$ is the same, since $B-A$ is
constant. The $23$ inverse length has no correction
at this relative order. Using $B_0=-\eta^2 A_0$ and
$A_0=\beta_0^2$, the expanded reciprocal sum gives
the leading coefficient $\gamma$ of $\beta_{14}$ as
\[
 \gamma=\frac{2\beta_0^3}{\alpha(1-\eta^{-3})}.
\]
But the two force equations at the next order require
\[
 \frac5{16}\kappa\alpha=-w\gamma^{-3},\qquad
 \frac34\kappa\gamma^2/w=-(1-\eta^{-3})\beta_0^{-3}.
\]
The first makes the second left-hand side
$-12/(5\alpha\gamma)=-6(1-\eta^{-3})/(5\beta_0^3)$,
contradicting the second. This exhausts the critical
attached triangle and eliminates the last finite
tangential graph.

\ifresearchnotes
\begin{theorem}[Four equal planar masses]
\label{thm:equal-planar-four}
Every collision-free planar Newtonian solution with four
equal positive masses and constant moment of inertia
about the center of mass is a relative equilibrium.
\end{theorem}
\fi

\begin{proof}[Proof of Theorem~\ref{thm:equal-planar-four}]
Scale the common mass to one. For a nonrigid solution
the algebraic phase dimension is positive. Dimensions
three and one are excluded by Sections~\ref{sec:d3-exclusion}
and~\ref{sec:d1-exclusion-all-degrees}. In dimension two
Section~\ref{sec:d2-forced-tangency} forces a tangential
distance-zero divisor with a curve as its projective
distance image. The infinite cases are excluded in
Sections~\ref{sec:d2-tangent-four-adjacent} through
\ref{sec:d2-critical-star}. In the finite case
Section~\ref{sec:d2-tangent-finite-graphs} leaves four
graphs. The isolated nontrue triangle and the triangle
with a true pair are excluded in
Sections~\ref{sec:d2-tangent-finite-triangle} and
\ref{sec:d2-tangent-true-triangle}. The path and attached
triangle are excluded in Sections~\ref{sec:d2-tangent-path}
through~\ref{sec:d2-critical-attached}. Thus all pair
distances are constant. Their planar realization evolves
by a rotation about the center of mass, and conservation
of angular momentum makes its angular velocity constant.
This is a relative equilibrium.
\end{proof}

\section{Further geometry of the complex distance curves}

\paragraph{Linear independence of the three distances.}
For either value $-4\pm\sqrt7$, scale the $z_i$
so that their product and the coefficient $q$ are real.
The discriminant is negative, so we can label the roots as
one real root $z_1$ and a nonreal conjugate pair $z_2,z_3$.
Up to an overall factor the only real linear relation of the
three complex leading coefficients $\beta_i$ has coefficients
\[
 \left(\frac{z_1^2}{|z_2|^2},\,1,\,1\right).
\]
Indeed the imaginary parts require equal coefficients on the
conjugate pair, and $z_2+z_3=-z_1$. This relation has positive
coefficients, so the three signed distances, positive on the
physical arc, have no real linear dependence.

At $q^3/s^2=-8$, the roots of the cubic give, after rescaling
and relabeling, $\beta=(1,-\varphi,-\varphi^2)$ with
$\varphi=(1+\sqrt5)/2$. Here $x,y$ must be proportional, and their
cyclic vectors are multiples of $(1,\varphi,-\varphi^2)$. The
first correction to $\beta$ in $r/\tau$ is proportional to the
vector with entries $\beta_i(Dx)_i/x_i$. The cross product of
this vector with $\beta$, after normalizing $m$ and the common
root scale to one, is a nonzero multiple of $(1,-1,1)$.
A real linear relation of the three distances would therefore
give $r_1-r_2+r_3=0$. On the positive physical arc this requires
the three bodies to be collinear, so the two circular edge
vectors would be proportional identically under continuation.
Writing $y=cx$ at the end, the first correction to $Y-cX$ is
$16c Dx/3$. The vector $Dx$ is independent of $x$ for this
golden-ratio profile, so the two edge vectors become independent
at the first correction. This contradicts the triangle equality.
The algebraic coefficient checks in these paragraphs are
reproduced by \path{finite_complex_limits.py}.

\paragraph{Consequences for the projective quartic.}
At signed-distance degree four, a nonreal triangular point $P$
on the normalization cannot have the golden-ratio profile.
Otherwise the leading coefficients at $P$ are all real up to
scale, giving two independent real combinations of the three
distances vanishing to order at least two there. The same two
combinations vanish to order at least two at $\overline{P}$.
Their poles are bounded by the infinity divisor of degree four.
Any two nonzero functions with these zeros and pole bounds
have identical divisors and are proportional, which contradicts
the linear independence just proved. For each of the other
profiles the positive linear combination above has exactly the
double zero divisor $2P+2\overline{P}$ and the full pole divisor
at infinity.

The projective span of the signed-distance quartic is real.
Its dimension is at least three, since the positive inertia
quadric cuts any real plane containing the physical arc in a
conic, and at most four by the degree bound in the linear
span~\cite{minimal-degree}. If the span is four-dimensional,
the curve is a rational normal quartic. This follows from
the minimal-degree theorem, or by projecting from three
generic points of the curve to obtain a degree-one map to
the projective line. Its real locus is connected, and all
distances stay positive there by the same first-zero argument
as in Section~\ref{sec:small-degree-curves}. All triangular ends
are therefore nonreal and have one of the three profiles with
negative cubic discriminant.

If the projective span is three-dimensional, the three
independent triangle-distance hyperplanes meet at a single
real point, so every triangular end maps to a real point of
the projective image. The restricted inertia quadric is
smooth, since its quadratic part is positive definite on the
real affine span and the real intersection contains a curve.
On this quadric the quartic has bidegree $(2,2)$: the two
rulings are exchanged by conjugation because the real quadric
has no real lines. Its arithmetic genus is one by adjunction.
In the smooth case every triangular point is consequently real
and has the golden-ratio profile. In the singular case its
normalization is rational. Its real locus is again connected
and positive. Any triangular end must lie over a real singular
point with conjugate branches. The arithmetic genus allows
at most one such point.

\section{Excluding rational normalization at degree eight}
\label{sec:rational-quartic-exclusion}

For four equal masses, a hypothetical squared-distance curve of
degree eight has signed-distance normalization of genus one.
We exclude rational normalization by combining its finite zero
divisors with the potential and inertia identities.

\paragraph{Positive quadratics for the zero and pole pairs.}
If the normalization is rational, its smooth real locus is connected
and all signed distances are positive there. The zeros are therefore
nonreal, occur in conjugate pairs, and are simple by
Section~\ref{sec:simple-finite-zeros}. Represent each such pair by
a positive real quadratic in a real parameter. Write $A,B$ for
the two pole pairs. Every distance is positive constant or has
pole divisor $A$, $B$ or $A+B$, with all poles simple. Its numerator
is a positive constant times the product of the quadratics for
its zero pairs. In formulas with quadratics we use multiplication
$AB$ for the polynomial of the two pairs together. We put the common
mass equal to one, so the potential is $\sum_e 1/r_e$.

If all the zero quadratics lie in the real span of $A,B$, the
inertia identity fails. At an $A$ root, every pole term in a
distance is a real multiple of the pole term in $B/A$. This follows
by replacing each zero factor by its real multiple of $B$ there,
and canceling the remaining $B$ factor in any denominator $AB$.
At least one of these pole terms is nonzero, so the positive
weighted sum of their squares cannot vanish.

We use one elementary factorization repeatedly. For distinct
positive quadratics $P,R$, the expression
\[
 (\gamma_1P+\gamma_2R)(\delta_1P+\delta_2R)+\eta PR,
 \qquad
 \gamma_i,\delta_i\ge0,\quad\eta>0,
\]
is a product of two positive quadratics in the span of $P,R$.
Indeed, in the form $aP^2+bPR+cR^2$ one has $b>2\sqrt{ac}$,
and factoring this binary quadratic gives linear factors with
nonnegative coefficients. The factors as polynomials in the
real parameter are irreducible real quadratics because they are
positive and have degree two. Hence any factorization of the
expression into two real quadratics has both factors in this span.

\paragraph{Counting triangular ends.}
Use the three groups of complementary edges of $K_4$.
Every double zero pair belongs to one group and contributes
one zero pair to each of its two distances. Every triangle pair
contributes one zero pair to exactly one distance in each group.
Write $N$ for the total number of triangular conjugate pairs,
counting separate pairs even if their triangles have the same
labels. The forced coincidence theorem gives $N\ge1$.
In every group the two distances have at most four zero pairs
between them, so $N\le4$. For $N=4$ there are no double zero pairs
and all six distances have both pole pairs. The potential would
tend to zero at infinity, which excludes this count.

\paragraph{One triangular pair.}
Let $Q$ be the quadratic of the triangular pair. In any
complementary group let $r_e$ be the distance vanishing there
and $r_f$ its companion. If $r_f$ is constant, then
$r_e=cQ/H$ with $H=A$ or $B$, and the nonconstant part of the
group's inverse-distance sum is $H/(cQ)$. Otherwise the group
has one double zero pair $D$, since $r_e$ already has $Q$.
With $H,J$ the two distinct pole quadratics, write
\[
 r_e=cQD/(HJ),\qquad r_f=dD/H,\qquad c,d>0.
\]
The numerator $J/c+Q/d$ of the inverse-distance sum after taking
out $H/(QD)$ must be proportional to $D$ to cancel its pole.
The constant of proportionality is positive. Thus the group
contributes a positive multiple of $H/Q$, and $D$ belongs to
the span of $J,Q$. Summing the three groups shows that $Q$ is
in the span of $A,B$, since the potential minus any fixed-distance
terms is positive. All the other zero quadratics are then in
this span too, contradicting inertia.

\paragraph{Two triangular pairs.}
Write $Q,R$ for the two triangular pairs. They have distinct
triangles. Otherwise all three companions of the repeated
triangle are constant, because the triangle edges have exhausted
their zero counts. Two fixed distances already force rigidity.
The distinct triangles share one edge, whose distance is
$cQR/(AB)$, and its companion is constant. In each of the two
other groups, one edge vanishes at $Q$ and the other at $R$.
If the group has no double zero pair, its inverse-distance sum
is a sum of positive multiples of $H_i/Q$ and $J_i/R$ with
$H_i,J_i$ each one of $A,B$. If it has a double zero pair $D$,
both distances have poles at $A$ and $B$, and are of the form
$aQD/(AB)$ and $bRD/(AB)$. Cancellation at $D$ makes
$R/a+Q/b$ proportional to $D$, and the group contributes a positive
multiple of $AB/(QR)$.

Let $U_*$ be the positive potential after the fixed-distance term
is removed. The total inverse-distance identity has the form
\[
 U_* Q R=c_0 AB+R H+Q J,\qquad c_0>0,
\]
where $H,J$ are nonnegative real combinations of $A,B$.
Consequently
\[
 (U_*Q-H)(U_*R-J)=HJ+c_0U_*AB .
\]
The factorization above puts both factors in the span of $A,B$.
Thus $Q,R$ and any double zero quadratic $D$ are in that span,
contradicting inertia.

\paragraph{Three triangular pairs.}
There can be no double zero pair when $N=3$. The three triangles
have distinct labels. If two repeated a triangle, the third would
have to use the companion of each of its edges to avoid three
zero pairs on one edge. Those companions form a star.
Write $Q_1,Q_2,Q_3$ for the pairs. In each complementary group
the distance with one zero pair is of the form $d_i Q_i/H_i$
with $H_i$ either $A$ or $B$. Its companion has the other two
zero pairs and both pole pairs. With positive $\ell_i,\nu_i$,
the potential identity is therefore
\[
 U Q_1Q_2Q_3
  = AB\sum_i\ell_i Q_i+\sum_i\nu_i H_i\!\!\prod_{j\ne i}Q_j .
\]
At least one $H_i$ must be $A$ and one must be $B$, or the
potential would tend to zero at a root of the common $H_i$.
Relabel so $H_1=H_2=A$ and $H_3=B$. Evaluating at the two $A$
roots gives $UQ_3-\nu_3 B=\alpha A$ for a real constant $\alpha$.
Substitution and division by $A$ yield
\[
 \alpha Q_1Q_2
   =(\ell_1 B+\nu_2 Q_3)Q_1
    +(\ell_2 B+\nu_1 Q_3)Q_2+\ell_3 BQ_3 .
\]
In particular $\alpha>0$ by positivity at real parameters. Now
\[
 \begin{aligned}
 &(\alpha Q_1-\ell_2 B-\nu_1 Q_3)
  (\alpha Q_2-\ell_1 B-\nu_2 Q_3)\\
 &\qquad=(\ell_2 B+\nu_1 Q_3)(\ell_1 B+\nu_2 Q_3)
          +\alpha\ell_3 BQ_3 .
 \end{aligned}
\]
The factorization puts $Q_1,Q_2$ in the span of $B,Q_3$ and
hence in the span of $A,B$. Again inertia makes this impossible.

This exhausts rational normalization. The signed-distance quartic
must therefore be a smooth curve of bidegree $(2,2)$ on the
inertia quadric in a three-dimensional span. Every triangular
end is real and has the golden-ratio leading profile. These
real points lie on a different component of the real locus
from the strictly positive physical arc. The count and product
identities are checked in \path{degree_eight_coincidence.py}.

\section{Excluding the elliptic quartic at degree eight}
\label{sec:elliptic-quartic-exclusion}

For four equal masses, a nonrigid constant-inertia orbit whose
squared distances have one-dimensional algebraic closure must
have squared-distance degree at least twelve. It remains to
exclude the smooth genus-one signed-distance quartic from
Section~\ref{sec:rational-quartic-exclusion}.

\paragraph{Real fibers of the degree-two distances.}
As before set the common mass to one. The infinity divisor is
$A+B$ with $A,B$ distinct conjugate pairs, and no distance
vanishes at infinity. There is a distance with pole divisor
$A$ and one with pole divisor $B$. Otherwise at one pole pair
all nonconstant distances would have poles, and the potential
would tend to the sum of its fixed-distance terms, which is
strictly below its value on the physical arc. The real triangular
points of Section~\ref{sec:rational-quartic-exclusion} lie off the
positive component. Harnack's inequality allows at most two
components in genus one~\cite[Corollary 2.3]{huisman}, so there
are exactly two. The component of the positive physical arc
has no zeros, and the other contains all triangular points.

Let $b$ be a real distance with pole divisor $B$. Each real
component has a compact interval as its image under $b$, since
there are no real poles. The intervals of the two components
are disjoint. Indeed, a real value attained regularly on one
component has at least two preimages there, by the even number
of transverse crossings of a level on a circle. A critical point
already gives a preimage of multiplicity two. Thus any value
attained on a component uses the full degree of $b$. This
argument applies to every real degree-two function with
nonreal poles. Its real deck involution preserves each component.

At a point of $A$, all finite distances have poles bounded by $B$.
The real-fiber argument in Section~\ref{sec:small-degree-curves}
therefore gives $A\sim B$.

\paragraph{Counting the real triangular points.}
For a fixed triangle, the three independent distance hyperplanes
in the projective span meet in a single point. The curve is
smooth, so there is at most one point per triangle. The total
number $N$ of triangles is positive and at most four, and it
is even. To see the parity, count the real zeros of both members
of any complementary group of edges. Each distance has an even
number because its real zeros are simple and occur on a circle
with no poles. Each real double zero contributes two or zero
to the group, and every triangle contributes one. Thus $N=2$
or $N=4$.

\paragraph{Two triangles.}
The triangles meet in one edge and miss its complementary
edge. In this group the first distance has two more zeros
than the companion, since all other zeros in the group must
be shared doubles. Their degrees as functions are consequently
$(2,0)$ or $(4,2)$, and the group contributes at most one
distance of degree two. Each of the other groups has one edge
at each triangle, so the two members have the same degree.
Since the degrees are zero, two or four and both pole pairs
must occur alone, at least one of these groups consists of
two degree-two distances. If $P,Q$ are the two triangular
points and $D$ the remaining zero of either member of this
group, their zero divisors are $P+D$ and $Q+D$. The zeros at
$D$ are common to both by the disjoint-double classification.
The equivalence $A\sim B$ gives $P\sim Q$ whether the polar
divisors agree or differ. Distinct points of a genus-one curve
are not linearly equivalent, since a function with one simple
pole would have degree one. This is a contradiction.

\paragraph{Four triangles.}
Each distance vanishes at two real triangular points. Choose
a real degree-two function $f$ with divisor $B-A$, and write $\iota$
for its deck involution. The fibers of every distance with
pole divisor $A$ or $B$ are the same as those of $f$, since
those spaces of functions are the real spans of $(1,f)$ and
$(1,1/f)$ respectively.

At any triangle, at most one of its distances has degree two.
Otherwise two adjacent distances would vanish again at the
other point in the same fiber of $f$. That point is distinct
because the zeros are simple, and the adjacent zeros would
force a repetition of the same triangle. There are at least
two degree-two distances, one for each pole pair. Each belongs
to two triangles, so there are exactly two, and their edges
are complementary. The other four distances have both pole
pairs. They form two complementary pairs, denoted $(a,b)$ and
$(c,d)$, with the letters now denoting their signed-distance
functions. In each pair the two members have two distinct
triangular zeros apiece and share a divisor of two simple
double zeros. The double-zero divisors of the two groups
are disjoint by the exclusion of four simultaneous zeros.

The two degree-two distances divide the four triangles into
two fibers of $f$, with two points in each fiber. Label
$(a,b)$ and $(c,d)$ so that in the first fiber the two vanishing
degree-four distances are $a,c$ at one point and $b,d$ at
the other. In the second fiber the choices are $a,d$ and
$b,c$, since the same two adjacent edges cannot occur together
in two different triangles. Put
\[
 H_1=1/a+1/b,\qquad H_2=1/c+1/d .
\]
The inverse-distance poles cancel at each shared double zero.
Each $H_j$ has four simple poles at the four triangles and
vanishes at all four points of $A+B$. Thus the $H_j$ are
proportional and are positive on the physical component.
Their divisors are invariant under $\iota$. Because $\iota$
preserves the physical component, $H_j\circ\iota/H_j$ is a
positive constant. Since $\iota^2$ is the identity, this
constant is one.

The real space of functions with poles bounded by $A+B$ has
dimension four by Riemann--Roch. Its $\iota$-invariant subspace
has basis $1,f,1/f$. Indeed these are precisely the rational
functions of $f$ with at most simple poles at $0,\infty$,
and these two fibers are unramified. Choose a nonzero real
anti-invariant function $g$ spanning the remaining dimension
and write $r=u_r+v_r g$ for each distance $r$, with $u_r$
invariant and $v_r$ real. For $a,b,c,d$ the coefficients
$v_r$ are nonzero, since each such distance vanishes at
exactly one point in each triangle fiber. The two degree-two
distances have zero $v_r$.

The anti-invariant part of $ab=(a+b)/H_1$ gives
\[
 v_a u_b+v_b u_a=(v_a+v_b)/H_1.
\]
Equivalently
$H_1 b-1=-(v_b/v_a)(H_1(a\circ\iota)-1)$.
Both parenthesized distance expressions are positive on the
physical component by positivity of the distances and
$H_1\circ\iota=H_1$. Thus $v_b/v_a<0$. Likewise $v_d/v_c<0$.
The anti-invariant part of the inertia identity is
$\sum_r v_r u_r=0$. At the point of the first triangle fiber
where $a,c$ vanish, the other two vanish at its $\iota$-mate.
Substituting their invariant parts at the common $f$ value gives
\[
 -v_a^2+v_b^2-v_c^2+v_d^2=0 .
\]
Here $g\ne0$, because the point in a two-point fiber is not one
of its zeros. More explicitly, Riemann--Hurwitz gives four
ramification points for $f$. The anti-invariant $g$ vanishes
at every one of them, and its pole bound of degree four
implies these are all its zeros and all are simple. At the
point of the second fiber where $a,d$ vanish, the same
substitution gives $-v_a^2+v_b^2+v_c^2-v_d^2=0$. Hence
$v_b=-v_a$ and $v_d=-v_c$. The anti-invariant pair identities
then give $u_b=u_a$ and $u_d=u_c$.

At a shared zero of $a,b$, both $u_a$ and $g$ vanish. Thus
the two double points of this pair are ramification points.
The two double points of $c,d$ are the other ramification
points. Each invariant function $u_a,u_c$ has exactly two
simple zeros as a rational function of $f$, at the two
distinct branch values of its pair. Both values are nonzero
and finite. Since the only poles allowed in the $f$ line
are simple poles at $0$ and $\infty$, both pole orders are
attained. On the curve this gives
\[
 g^2=\Gamma u_a u_c
\]
for a real constant $\Gamma>0$: the divisors agree, and
$u_a=(a+b)/2$, $u_c=(c+d)/2$ are positive on the physical
component where $g$ is real. The inverse sums become
\[
 H_1=\frac{2}{u_a-v_a^2\Gamma u_c},\qquad
 H_2=\frac{2}{u_c-v_c^2\Gamma u_a}.
\]
Since $u_a,u_c$ have different zeros they are linearly
independent. Proportionality of the denominators would require
a negative proportionality constant by comparison of the
$u_a$ coefficients. This contradicts positivity of both
inverse sums on the physical component.

This rules out the elliptic quartic and completes the
degree-eight exclusion. The case counts and polynomial
identities are checked in \path{degree_eight_coincidence.py}.

\section{Zeros at infinity and repeated pole pairs at degree twelve}
\label{sec:degree-twelve-infinity}

For any positive masses, suppose a squared-distance orbit closure
of degree twelve has a zero of a signed distance at infinity.
Let $D_\infty$ be the infinity divisor on its signed-distance
normalization, of degree six. This zero must lie over a simple
point of $D_\infty$ and must itself be simple. The normalization
has genus at most two. In positive genus, each conjugate infinity
pair supporting such a zero is a fiber of a real degree-two map,
and $D_\infty$ is linearly equivalent to three times that fiber.
The same genus bound holds whenever the infinity divisor has
a repeated pair. Every squared-distance orbit closure of
degree twelve must have a finite point with at least three
vanishing distances.

\paragraph{Simplicity of the zeros.}
Let $A=P+\overline P$ be a conjugate pair at infinity. If $A$
occurs in $D_\infty$ with multiplicity $j$, a signed distance
vanishing there to order at least $k$ belongs to
$L(D_\infty-(j+k)A)$. Its full pole divisor at these two points
has been removed, while its zero divisor contains $kA$.
The degree of the resulting bound is $6-2(j+k)$. When $j+k\ge3$,
the space has dimension at most one, so all such distances
are positive real multiples of one another by evaluation on
the physical arc. They cannot cancel the leading reciprocal
poles if $k$ is the largest vanishing order there. Thus $j=k=1$
at every infinity pair with a signed-distance zero.

\paragraph{The degree-two map.}
Suppose the normalization has positive genus. The distances
vanishing at $A$ belong to $L(D_\infty-2A)$, a space bounded
by a divisor of degree two. At least two are independent,
since their reciprocals must cancel at $P$. There can be at
most two independent functions in this space. Three would
give a map to a nondegenerate plane curve with hyperplane
pullback of degree at most two. The image would be a conic
and the map would have degree one, forcing genus zero.

Take two independent vanishing distances $r_0,r_1$ and set
$x=r_1/r_0$. The poles of $x$ are bounded by the effective
degree-two divisor $\operatorname{div}(r_0)+D_\infty-2A$.
The curve has positive genus, so $x$ has degree exactly two
and attains that pole bound. All vanishing distances divided
by $r_0$ are real affine functions of $x$. At a fixed point
on the physical arc, say $x=x_0$, these ratios are positive,
so write them as $c_i(1+\sigma_i(x-x_0))$, with $c_i>0$ and
$\sigma_i$ real. At $P$ their values are finite and nonzero
by simplicity. Multiplying the potential by $r_0$ and taking
the limit gives, with $\mu_i>0$ the pair mass products
divided by $c_i$,
\[
 \sum_i\frac{\mu_i}{1+\sigma_i(x(P)-x_0)}=0 .
\]
If $z=x(P)-x_0$ were nonreal, the imaginary part would give
$\sum_i\mu_i\sigma_i/|1+\sigma_i z|^2=0$. The real part
would then be $\sum_i\mu_i/|1+\sigma_i z|^2>0$, a
contradiction. Thus $x(P)$ is real. Since the two points
$P,\overline P$ are distinct and have the same value of $x$,
their sum $A$ is a fiber. Equating the zero and pole
divisors of $x-x(P)$ gives $A\sim D_\infty-2A$ and hence
$D_\infty\sim 3A$.

\paragraph{Genus and the remaining pole pairs.}
Set $f=1/(x-x(P))$, with pole divisor $A$, and let $\iota$
be its deck involution. As $D_\infty\sim3A$, multiply all
signed-distance coordinates including the constant $1$ by
one meromorphic function $\gamma$ with divisor $D_\infty-3A$.
Their products with $\gamma$ belong to $L(3A)$. If every
member of this space were invariant under $\iota$, then
the coordinate ratios would also be invariant, contrary to
the fact that the signed distances generate the function
field of their normalization. An anti-invariant part is
therefore nonzero. It has pole degree at most six, but must
vanish at all $2g+2$ ramification points of the double cover,
none of which lies in $A$. This follows from Riemann--Hurwitz
and the sign under the involution. Consequently $g\le2$.

In genus two, $L(2A)$ has no nonzero anti-invariant part by
the same count, since six ramification zeros exceed its
pole bound of four. The function $\gamma$ itself belongs
to $L(2A)$, its divisor being $(D_\infty-A)-2A$. Thus it is
a polynomial of degree two in $f$, and $D_\infty-A$
consists of two fibers counted with multiplicity. Also
the invariant part of $L(3A)$ consists of the polynomials
of degree at most three in $f$, and its anti-invariant part
has dimension one by Riemann--Roch. Thus the projective
span of the signed-distance curve has dimension at most
four in this case.

\paragraph{A repeated pole pair.}
If the infinity divisor is not reduced, it has the form
$D_\infty=2A+B$ for two distinct conjugate pairs. There are
no distance zeros at $A$, by the simplicity result above.
All distances finite at $A$ have pole bound $B$ of degree two.
In positive genus the real-fiber argument therefore gives
$A\sim B$. Thus $D_\infty\sim3B$, and $B$ is the pole divisor
of a real degree-two function. The same ramification count
then gives genus at most two.

\paragraph{Positive genus forces a finite coincidence of at least three distances.}
Suppose no finite point has three or more vanishing distances.
The small-degree argument forces a zero at infinity. All finite
zeros are complementary double zeros, with the two orders equal.
If a distance has degree six, it has the full pole divisor and
all six zeros finite. Its companion has the same zero and pole
divisors, so they are positive multiples, contrary to cancellation.
If a distance has degree four and no zeros at infinity, its
companion also has four finite zeros and no zeros at infinity.
Their partial potential is holomorphic on the projective curve,
so it is a positive constant. Their pole supports must then be
disjoint, which would require pole degree eight. Thus every
degree-four distance vanishes at an infinity pair $A$ and has
pole divisor $D_\infty-A$. It cannot vanish at any other infinity
pair. Its two finite zeros form a divisor of class
$D_\infty-2A\sim A$ in positive genus.

Suppose the genus is positive. For every infinity pair $A$
supporting a zero, $D_\infty\sim3A$ and $A$ is a fiber of a
real degree-two map $f$. If any other infinity pair is equivalent
to $A$, then all infinity pairs are equivalent to $A$, since
there are at most three pairs and their divisor sum is $D_\infty$.
In that case they are all fibers of $f$. Every degree-two
distance, with poles on one pair, is a rational function of
$f$ by the dimension of the space with that pole bound. A
degree-four distance vanishes at one fiber, say $J$, and has
poles at the other two fibers $H,K$ counted with multiplicity.
Divide it by a rational function of $f$ with divisor $J-H$.
The quotient has poles bounded by $K$, so it is also rational
in $f$. Thus all distances would generate only a subfield
of the curve's function field. This is impossible.

Consequently no infinity pair supporting a zero can be
equivalent to any different pair. No degree-two distance can
vanish at infinity either, since its zero and pole divisors
would be two equivalent pairs. Choose a degree-four distance
$r$ that vanishes at an infinity pair $A$. Its companion $b$
shares exactly its two finite zeros, whose divisor has class
$A$. The companion cannot have degree four, because its own
infinity zero pair would have to be equivalent to $A$. It
would then be $A$ itself, making their zero and pole divisors
identical and precluding cancellation at the shared finite zeros.
Therefore $b$ has degree two with pole divisor $A$.

Let $\mu,\nu$ be the mass products of $r,b$. The partial
potential $H=\mu/r+\nu/b$ has poles only at $A$, where it has
simple poles. Hence $H=c b+d$ for real constants $c\ne0,d$,
and
\[
 r=\frac{\mu b}{c b^2+d b-\nu}.
\]
The denominator is negative at the scalar value $b=0$ and
positive at any physical value of $b$ because it equals
$\mu b/r$ there. Its two roots are real and distinct.
Neither is zero. Their fibers on the curve are exactly the
pole divisor $D_\infty-A$ of $r$. Since all points there are
nonreal, each real fiber consists of a conjugate pair.
Both pairs are then equivalent to $A$, a contradiction.
Thus the degree-twelve branch with no finite coincidence of
three or more distances has rational normalization.

\paragraph{A rational curve needs at least two zero pairs at infinity.}
Suppose the normalization is rational, the finite zeros are
all complementary double zeros, and only one infinity pair
$A$ supports a distance zero. As before, use the same letter
for a pair and its positive quadratic in a real parameter
$z$. Then the infinity divisor has polynomial $ABC$, with
$B=C$ allowed for a repeated pair. All distances are positive
on the entire real locus. It is connected, there are no real
poles, and a first zero reached from the positive arc would
make the potential diverge. Thus the finite zero pairs are
nonreal and are represented by positive quadratics too.

Each complementary pair of distances contributes a partial
potential whose poles are bounded by $A$. For a group with
only degree-two distances and constants, the contribution
is constant if its zeros are finite, by cancellation. In
the other case the nonconstant distances have zeros $A$ and
poles at one of $B,C$. Its partial potential is a constant
plus nonnegative multiples of $B/A,C/A$. If a group has a
degree-four distance, write it as $aAD/(BC)$ with $D$ the
common finite zero quadratic. The companion cannot have
degree four, as then it would have the same divisors and
the two distances would be positive multiples. Thus the
companion is $bD/H$ for $H$ one of $A,B,C$. The contribution
is $K/A$, where
\[
 D K=\frac{\mu}{a} B C+\frac{\nu}{b}A H,
 \qquad a,b,\mu,\nu>0 .
\]
Here $\mu,\nu$ are the two mass products. The factor $D$
divides the right side by cancellation at the common finite
zero pair, and $K$ is a positive real quadratic. If $H=B$
or $C$, the other factor on the right is a positive linear
combination of $A$ and the remaining pole quadratic. Since
$D$ has no infinity point, $K$ is a positive multiple of $H$.

Normalize $A=z^2+1$. Real orthogonal changes of the two
homogeneous variables preserve $A$ and rotate both complex
values $B(i),C(i)$ by the same phase. Suppose first that
these two nonzero values are not on opposite rays. Choose
the phase so both real parts are positive and their product
is positive real. In the case $H=A$, we claim every quadratic
factor $K$ of $BC+\ell A^2$ for $\ell>0$ then has
$\operatorname{Re}K(i)>0$ when it is positive on the real line.
To see this, for $P=B,C$ write $P(z)=p_2 z^2+p_1 z+p_0$,
$t_P=p_0+p_2>0$, and $\delta_P=p_0-p_2>0$. On the unit
circle, with $z=e^{i\theta}$,
\[
 P(z)/z=t_P\cos\theta+p_1-i\delta_P\sin\theta .
\]
The condition that $B(i)C(i)$ is real cancels the constant term
in the imaginary part of $BC/z^2$, giving
\[
 \operatorname{Im}(BC/z^2)
   =-(\delta_B t_C+\delta_C t_B)\sin\theta\cos\theta .
\]
Since $A(z)^2/z^2=4\cos^2\theta$ is real there, the polynomial
$BC+\ell A^2$ can have a unit-circle root only at $\pm1$ or
$\pm i$. It is positive at $\pm1$, and $BC$ is nonzero at
$\pm i$, where $A=0$. At $\ell=0$ all roots have modulus
greater than one, since for both quadratics the ratio of
constant to leading coefficient is greater than one.
The roots cannot cross the unit circle as $\ell$ increases,
so both roots of $K$ have modulus greater than one. Thus its
constant coefficient exceeds its leading coefficient,
proving the claim. It also covers $B=C$.

Consequently all terms with potential poles at $A$ have
strictly positive real part in their numerator at $i$.
Constant terms give no numerator there. At least one group
contains a distance vanishing at $A$ and contributes such
a term. Thus the total potential cannot be constant.

Finally, if $B(i),C(i)$ are on opposite rays, choose the
common phase so they are real with opposite signs. The
quadratics $B,C$ and $A$ are all even in $z$. For $H=A$ the
even quartic $BC+\ell A^2$ is negative at $i$, positive at
$0$, and positive at $iy$ for sufficiently large real $y$.
It therefore has two pairs of distinct purely imaginary
roots, and its real quadratic factors $D,K$ are even. When
$H=B$ or $C$, $D$ was already a linear combination of even
quadratics. For a complementary pair of degree-two distances
with finite zeros, its common quadratic is a positive
combination of the two pole quadratics, because its partial
potential is constant. It is even as well. We conclude that
all signed distances are even, and hence cannot generate the
rational curve's function field. This excludes the last
case with just one infinity zero pair.

\paragraph{Three zero pairs at infinity are impossible.}
Keep the assumption of only complementary double zeros at finite
points. If $A,B,C$ all support zeros at infinity, each supports
at least two distances to cancel the potential. Every distance
can vanish at at most one infinity pair, so all six distances
vanish at infinity, two at each pair. A distance of degree four
has two finite zeros in addition. Its complementary distance
shares those finite zeros and also vanishes at infinity, so it
also has degree four. The two infinity zero pairs of these
distances must differ, since otherwise the full divisors would
agree. Denote their common finite zero quadratic by $D$.

For a distance vanishing at $A$, write its reciprocal potential
term as $BC/(A Q)$, with $Q$ a positive real quadratic.
For a degree-four distance, $Q$ is a positive multiple of its
finite zero quadratic. For a degree-two distance, $Q$ is a
positive multiple of $B$ or $C$, according to its pole pair.
Cancellation of the two terms vanishing at $A$ thus requires
$A$ to be a positive linear combination of their two quadratics
$Q$. Also, for two complementary degree-four distances whose
infinity zeros are at $A,B$, their combined partial potential is
of the form
\[
 \frac{C}{AB D}(a B^2+b A^2),\qquad a,b>0 .
\]
At a root of $D$, cancellation requires $A/B$ to be purely
imaginary. All pole quadratics and the other finite zero
quadratics are nonzero there.

Consider the multigraph on $A,B,C$ with one edge between the
two infinity zero pairs of each pair of degree-four distances.
Its degree at each vertex is at most two. If there are no
edges, cancellation at both $A$ and $B$ gives
$A=aB+bC$ and $B=cA+dC$ with positive coefficients: using
only one other pole would make the zero pair coincide with it.
Eliminating $B$ would make $A$ proportional to $C$.

With one edge $AB$ and finite zero quadratic $D$, both
distances at $C$ have degree two, so $C$ is a positive
combination of $A,B$. At a root of $D$, cancellation at $A$
gives $A$ proportional there to either $B$ or $C$, with
positive real coefficient. In both cases $A/B$ is real:
if $A=\lambda C$ there, substitute the combination for $C$
and use $B\ne0$. This contradicts the required imaginary
ratio at $D$.

With two edges, parallel edges between $A,B$ would make
both $A$ and $B$ positive combinations of the same two finite
zero quadratics. At a root of either of those quadratics
$A/B$ would be real. Otherwise the graph is a path $A,B,C$.
Let $D,E$ label its edges $AB,BC$. Cancellation at the
middle vertex gives $B=pD+qE$, with $p,q>0$. The relations at
the endpoints have the forms $A=rD+sH$ and $C=tE+uJ$, with
$H=B$ or $C$, $J=A$ or $B$, and positive coefficients.
The imaginary ratio at $D$ rules out $H=B$, and the one at
$E$ rules out $J=B$. Thus $H=C$, $J=A$. At a root of $D$ we
then have $(1-su)A=st E$ and $B=qE$, making $A/B$ real
again.

With three edges the graph is a triangle. Label its finite
zero quadratics $D,E,F$ on $AB,AC,BC$ respectively. Then $A$
is a positive combination of $D,E$, $B$ of $D,F$, and $C$
of $E,F$. Thus cancellation at a root of $D$ makes $E/F$
purely imaginary there. Likewise cancellation at a root of
$E$ makes $D/F$ purely imaginary there. These are the two
incompatible conditions on distinct positive quadratics in
Section~\ref{sec:small-degree-curves}. This eliminates all
cases with three infinity zero pairs.

\paragraph{A necessary pairing with two zero pairs at infinity.}
Let $A,B$ be the two infinity zero pairs and $C$ the remaining
pole pair. At least one complementary pair consists of a
distance of degree four vanishing at $A$ or $B$, and a distance
of degree two with poles at that same pair. To prove this, assume
there is no such pairing. A complementary pair with both
distances of degree four has one zero pair $A$ and the other
$B$. Its partial potential is $C K/(AB)$, with
$D K=aB^2+bA^2$, where $D$ is the common finite zero
quadratic, $K$ positive, and $a,b>0$. A pair with just one
degree-four member, say vanishing at $A$, contributes a
positive multiple of $B/A$ or $C/A$. Indeed, the companion
then has poles at $B$ or $C$, so the factorization used in
the single-pair proof applies. There is a symmetric statement
for a zero at $B$. Degree-two distances vanishing at infinity
also contribute positive multiples of these pole ratios.
Pairs of degree-two distances with finite zeros have constant
partial potential.

After subtracting the constant terms, the potential identity
has the form
\[
 U_* AB=C L+\alpha B^2+\beta A^2,\qquad
 \alpha,\beta\ge0 ,
\]
where $L$ is a sum of positive quadratics from the pairs of
degree-four distances and a nonnegative combination of $A,B$.
The remaining potential $U_*$ is positive on the real arc.
If $L=0$, the identity is impossible because $A/B$ is
nonconstant. Otherwise $C L$ is positive on the real line.
Thus $U_*^2-4\alpha\beta>0$: for $\alpha,\beta>0$ this
follows from $U_* AB>\alpha B^2+\beta A^2$ on that line,
and otherwise it follows from $U_*>0$. The binary quadratic
$U_* AB-\alpha B^2-\beta A^2$ factors into real linear
combinations of $A,B$. Since $C,L$ are irreducible real
quadratics, both belong to the span of $A,B$.

Choose real homogeneous coordinates and positive rescalings
so $A=z^2+1$ and $B=z^2+b_0$ with $b_0>1$. This is possible
by simultaneous diagonalization of the positive forms.
Then $C$ and $L$ are even. If there is no pair of degree-four
distances, all the distance numerators are also even: the
finite zero quadratics in the other pairs are combinations
of their pole and infinity zero quadratics. The signed
distances would then generate only the subfield fixed by
$z\mapsto-z$. If there is a pair of degree-four distances,
its factorization $D K=a B^2+b A^2$ has no imaginary-axis
roots because the right side is a positive sum of two real
squares there. The two real quadratic factors are exchanged
by $z\mapsto-z$. In particular their common ratio of constant
to leading coefficient is
\[
 \sqrt{\frac{a b_0^2+b}{a+b}}\ \in\ (1,b_0).
\]
Thus $\operatorname{Re}K(i)>0$ and
$\operatorname{Re}K(i\sqrt{b_0})<0$. These signs also hold
strictly for $L$, because it contains at least one such
$K$ and the additional nonnegative combinations of $A,B$
have real parts of the same respective weak signs.
Now the potential identity at a root of $A$ forces $C(i)<0$,
and the one at a root of $B$ forces $C(i\sqrt{b_0})>0$.
This is impossible for an even positive quadratic, whose
value at $iy$ decreases with $y^2$. The necessary pairing
follows.

\paragraph{The remaining complementary edge patterns.}
Continue with two infinity zero pairs $A,B$ and the
remaining pole pair $C$. Call a group of complementary
edges \emph{matched at $A$} if its degree-four distance
vanishes at $A$ and its degree-two distance has poles at
$A$. Use the analogous description at $B$. At least one
group is matched, as just proved. At most two are matched,
because each contributes just one infinity zero and there
are at least four such zeros among the six distances.

Suppose first that there is no group with both distances of
degree four, and that all matched groups are at $A$. Every
pole of the partial potentials at $B$ now comes from a
positive multiple of $A/B$ or $C/B$. Canceling there forces
$B$ to be a positive combination of $A,C$. At a root of $A$,
the two values $B,C$ thus lie on the same ray. As in the
single-pair proof, choose the phase of their evaluations
so both are positive real. The matched groups at $A$ have
partial potentials $K/A$ with positive quadratic factors
$K$ of positive multiples of $BC+\ell A^2$, $\ell>0$.
All these factors have strictly positive real part at that
root, by the same unit-circle argument. The other residues
at $A$ come from positive multiples of $B/A,C/A$, so
cancellation is impossible.

If there is no group with both distances of degree four
but there is a matched group at each of $A,B$, the third
group must consist of two degree-two distances with zeros
at $A,B$, respectively. Otherwise the required four infinity
zeros would be unavailable. Let $D,E$ be the finite zero
quadratics of the matched groups at $A,B$. Cancellation
at $A$ gives $A=uD+vH$, with $u,v>0$ and $H=B$ or $C$,
by combining the two distances with zero at $A$. At a
root of $D$ the ratio $A/H$ is real. The matched group's
finite cancellation gives $BC+\ell A^2=0$ there, for some
$\ell>0$, so the values of $A,B,C$ at that root all belong
to the same real one-dimensional subspace of $\mathbb C$.
Evaluation at a nonreal point maps the real space of
quadratics onto $\mathbb C$, so $A,B,C$ are linearly
dependent. The relation for $A$ also puts $D$ in their
span, and the analogous cancellation at $B$ puts $E$
there. Then all the distance ratios are even in a common
real coordinate after simultaneous diagonalization of
$A,B$. This cannot generate the rational function field.
Hence there is at least one group with both degrees four.

There cannot be two such groups. In that case the third
group is matched, say at $A$. The only partial potentials
with poles at $B$ would have numerators $C K_1,C K_2$ over
$AB$, where each $K_i$ is a positive quadratic factor of
$a_i B^2+b_i A^2$ with $a_i,b_i>0$. At a root of $B$ both
$K_i$ have strictly negative real part in the coordinates
used above, so $C(K_1+K_2)$ cannot vanish. Thus there is
exactly one group whose two distances have degree four.
Let $F$ be its finite zero quadratic. The group has one
distance vanishing at $A$ and one at $B$. At a root of
$F$, the ratio $A/B$ is purely imaginary.

If there are two matched groups, their matching must be
at distinct infinity pairs to provide two zeros at each.
It remains to consider one matched group, which we take
to be at $A$, with finite zero quadratic $D$. If the
third group has a degree-four member, it must vanish at $B$
to supply the second zero there. Its degree-two companion
has poles at $A$ or $C$, since this group is unmatched.
In this case the only distances with poles at $B$ are the
two degree-four distances vanishing at $A$. The same
statement holds if the third group contains only degree-two
distances or constants and all its nonconstant distances
vanish at $B$. The inertia identity at $B$ then forces
$D/F$ to be purely imaginary at its root, by the positive
weights of those two poles. There are only two distances
vanishing at $A$, so $A$ is a positive combination of
$D,F$. At a root of $F$, the imaginary ratio $A/B$ implies
that $D/B$ is also imaginary. The two imaginary ratios
at $B$ and $F$ violate the quadratic obstruction in
Section~\ref{sec:small-degree-curves}.

The only other possibility with just one matched group is two
degree-two distances vanishing at $A,B$, respectively.
The distance vanishing at $B$ cannot have poles at $C$.
If it did, cancellation at $B$ with the degree-four
distance from the group labeled $F$ would make $B$ a
positive combination of $F,A$. At a root of $F$ this
would make $A/B$ real. Thus this degree-two distance has
poles at $A$, and the other has poles at $H=B$ or $C$.
Cancellation at $B$ now makes $B$ a positive combination
of $F,C$.

Normalize $F=z^2+1$, $C=z^2+c$ with $c>1$ by simultaneous
diagonalization and positive rescaling. The relation for $B$
allows us to take $B=z^2+b$ with $1<b<c$. The ratio $A/B$
is purely imaginary at a root of $F$, so $A/C$ is too.
This makes the even part of $A$ proportional to $F$.
At a root of $B$, the two degree-four distances with zero
at $A$ have leading pole terms proportional to $D,F$ times
a common factor. If $H=B$, the degree-two distance with
zero at $A$ also has a pole there, with leading coefficient
proportional to $C$ times that factor. But $C/F$ is real
there by the relation for $B$. Hence in either case inertia
makes $D/F$ purely imaginary at the root of $B$.
This makes the even part of $D$ proportional to $B$.
After positive rescaling and, if necessary, reversing $z$,
write
\[
 A=F+a z,\qquad D=B+d z,\qquad a>0,\quad d\ne0 .
\]

The two reciprocal terms of the distances vanishing at $B$
combine to a positive multiple of $A/F$: before cancellation
their sum is $A(\beta C+\chi F)/(BF)$ with $\beta,\chi>0$,
and the numerator factor in parentheses is proportional to
$B$. The potential therefore has the form
\[
 U=p\frac{A}{F}+q\frac{A}{D}
       +r\frac{BC}{AD}+s\frac{BC}{AF}+t\frac{H}{A},
 \qquad p,q,r,s,t>0 .
\]
At the real parameter value $z=\infty$ all the displayed
ratios equal one, so $U>p+q$. At a root of $D$ the canceled
pole gives $A^2+\ell BC=0$ with $\ell=r/q>0$. Set
$\Delta=b-1$ and $E=c-b$. Reduction modulo $D$ uses
$B=-dz$, $A=-\Delta+(a-d)z$, $C=E-dz$. The constant
coefficient of the remainder first gives
$(a-d)^2+\ell d^2=\Delta^2/b$. The linear coefficient
then gives
\[
 2\Delta(d-a)=d(\ell E+\Delta^2/b).
\]

At $z=i\sqrt b$, a root of $B$, let
$x=A/F=1-i\alpha$ and $y=D/F=-i\delta$, where
$\alpha=a\sqrt b/\Delta>0$ and $\delta=d\sqrt b/\Delta$.
The potential there is $U=p x+q x/y-\kappa/x$ with
$\kappa=0$ if $H=B$ and $\kappa=t E/\Delta$ if $H=C$.
Let $T=\kappa/(1+\alpha^2)\ge0$. The imaginary part gives
$q/\delta=(p+T)\alpha$, so $\delta>0$. The real part gives
\[
 U-p-q=(p+T)\alpha(\alpha-\delta)-T .
\]
As $U>p+q$, this implies $a>d>0$, contrary to the linear
coefficient at $D$. This excludes the sole matched group.

\paragraph{Planar geometry excludes the two matched groups.}
It remains to exclude the case with one group of two
degree-four distances and matched groups at both $A$ and $B$.
Let $F$ be the common finite zero quadratic of the first
group, and $D,E$ those of the groups matched at $A,B$.
These three finite zero pairs are distinct, as otherwise
four distances would vanish at a finite point. Cancellation
between the two distances vanishing at $A$ expresses $A$
as a positive combination of $D,F$. The analogous conclusion
at $B$ expresses $B$ as a positive combination of $E,F$.
Rescale the quadratics positively so
\[
 A=D+F,\qquad B=E+F .
\]
Let $p_e>0$ denote the mass product of an edge. For the two
distances vanishing at $A$, the weighted reciprocals $p_e/r_e$
have the forms $a BC/(A D)$ and $a BC/(A F)$, with the same
coefficient $a>0$ by the cancellation. The corresponding
terms for $B$ are $b AC/(B E)$ and $b AC/(B F)$, with
$b>0$. The degree-two companions from the matched groups
give terms $u A/D$ and $v B/E$, with $u,v>0$. Thus finite
potential cancellation gives
\[
 \begin{array}{ll}
 a E^2+b D^2=0 & \text{at a root of }F,\\
 a B C+u F^2=0 & \text{at a root of }D,\\
 b A C+v F^2=0 & \text{at a root of }E .
 \end{array}
\]
In particular $D/E$ is purely imaginary at a root of $F$.
Also $E/F$ is nonreal at a root of $D$, and $D/F$ is
nonreal at a root of $E$. To see the latter claims, take
real homogeneous coordinates making $D,E$ even by
simultaneous diagonalization. The even polynomial
$a E^2+b D^2$ has no roots on the imaginary axis,
because $D,E$ are real there and have no common root.
Its positive real factor $F$ therefore has a nonzero
linear coefficient. At the purely imaginary roots of
$D,E$, its imaginary part is nonzero, proving both claims.

Now consider a finite root of $F$. The two vanishing
distances are on complementary edges, say $12,34$, and
both have nonzero limiting separation vectors of zero
bilinear square by Section~\ref{sec:finite-complex-limits}.
If their vanishing circular components are opposite,
then the cross squared-distance matrix of rows $1,2$
and columns $3,4$ has determinant zero. Indeed one
circular-coordinate factor of its entries depends only
on the row, and the other depends only on the column.
It follows that the ratio of the signed-distance products
in the two other complementary groups is $1$ or $-1$.
But these two groups are matched at $A,B$. At $F=0$,
where $A=D$ and $B=E$, their degree-four distances
are positive real multiples of
\[
 \frac{D^2}{a E C},\qquad \frac{E^2}{b D C},
\]
respectively, and their degree-two distances are positive
real constants there. The ratio of the two products is
therefore a positive real multiple of $(D/E)^3$,
which is purely imaginary. So the vanishing components
of $12,34$ are the same.

With the same vanishing circular component, their limiting
separation vectors have zero bilinear dot product. Expanding
this dot product shows
$s_{13}+s_{24}=s_{14}+s_{23}$ for the squared distances.
The difference of the squares of the two degree-four distances
is a strictly positive real multiple of $(E/C)^2$: the
first degree-four distance divided by $E/C$ is nonzero
real, and the second divided by $E/C$ is nonzero purely
imaginary, since $D/E$ is purely imaginary. The other
two distances are real at this point, so the identity
forces $(E/C)^2$ to be real. Thus $C$ is aligned in complex
phase with $E$ or $D$ at the root of $F$. Because $C,D,E,F$
are real quadratics, this gives either
$C\in\operatorname{span}_{\mathbb R}(E,F)$ or
$C\in\operatorname{span}_{\mathbb R}(D,F)$.

If $C$ is in the span of $D,F$, it is a nonzero real
multiple of $F$ at a root of $D$. The cancellation
$a B C+u F^2=0$ then makes $B/F$ real there, and hence
$E/F$ real since $B=E+F$. This contradicts the nonreal
ratio proved above. If $C$ is in the span of $E,F$, the
same argument at $E$ makes $D/F$ real. This excludes the
last rational case and proves the forced finite coincidence
at degree twelve for all positive masses. For four equal
masses that coincidence has exactly three vanishing
distances forming a nontrue triangle, by
Section~\ref{sec:degree-eight-coincidence}.

\section{The genus bound at degree twelve for four equal masses}
\label{sec:degree-twelve-genus}

For four equal masses, a squared-distance orbit closure of
degree twelve has signed-distance normalization of genus at
most two. We prove this using the forced triangular end from
Section~\ref{sec:degree-twelve-infinity} and the hyperplanes of
the six distances.

\paragraph{The space curve at higher genus.}
Suppose the genus $g$ is at least three. The degree-six infinity
divisor $D_\infty$ has $h^0(D_\infty)\le4$. This is
Riemann--Roch for a nonspecial divisor and Clifford's inequality
for a special divisor~\cite[Theorems 18.13 and 18.20]{cutkosky}.
In particular the signed-distance image spans at most a projective
three-space. A real line or plane cannot contain this sextic in
the inertia quadric: the restriction to such a plane is a nonzero
quadric and the image would have degree at most two. Thus the
span is a three-space. The restricted inertia quadric is smooth
and has no real lines, as in the quartic case. It follows that
the two rulings are conjugate, and the real sextic has bidegree
$(3,3)$. Its arithmetic genus is four. The curve is smooth if
$g=4$, and if $g=3$ then it has one singular point of
$\delta$-invariant one, over which there are at most two
normalization points. In the latter case the singular point
is real by conjugation and is finite because the infinity conic
has no real points.

Either ruling gives a degree-three map from the normalization
to a projective line. Consequently this normalization has no
degree-two map. Otherwise the degree-two and degree-three maps
together would give a birational map to their product, since
the generic map degree divides both two and three. The image
would have bidegree $(2,3)$ up to order and arithmetic genus
two, contrary to $g\ge3$. In particular every nonconstant
distance has pole degree at least four, since its poles occur
in conjugate pairs.

\paragraph{The number of triangular ends.}
At each triangular end the three vanishing distance forms
are linearly independent by Section~\ref{sec:simple-finite-zeros}.
Their hyperplanes meet in a single projective point in the
three-dimensional span. Thus each of the four triangle labels
occurs at most once in the image, and there are at most five
triangular points on the normalization, allowing the additional
point above a singularity. Also $D_\infty$ is reduced with
three conjugate pairs, and no distance vanishes there, by
Section~\ref{sec:degree-twelve-infinity} and $g\ge3$.

The number of real triangular points is even. For any pair of
complementary edges, both signed distances are real without
real poles. Their zeros are simple, so each has an even
number of zeros on every real component. The two distances
together count each real triangular point once, and each real
complementary double zero either twice or zero times. The
nonreal triangular points come in conjugate pairs, so the
total number is even. There is at least one triangular end,
and hence there are two or four. Every complementary partial
potential has exactly one simple pole at each triangular
point and no others: any finite double zero cancels within
the group, and there are no zeros at infinity. If there
were only two triangular points, such a partial potential
would be a degree-two function, already excluded.

\paragraph{Four triangular ends lead to a contradiction.}
First suppose two of the four points have the same triangle
label. They must lie over the unique singular image, leaving
two more distinct labels. The counts indexed by the missing
body are therefore $(2,1,1,0)$ up to permutation. Some edge
then vanishes at just one of the triangular points, and its
companion vanishes at the other three. Their common double
zeros lie on the intersection of their two distance
hyperplanes. These hyperplanes are distinct, as their
triangular zeros differ. The resulting real line meets the
inertia quadric at no more than two points. All such points
lie in the smooth locus of the image, because the single
singular point is triangular. The first distance has at most
three zeros, all simple, contradicting its pole degree of
at least four.

Thus the four labels are distinct. Every distance then has
two triangular zeros. The common finite double zeros of a
complementary pair again lie on a line meeting the inertia
quadric at at most two image points. There are at most
three points of the normalization above these, allowing
one extra singular branch. Since the pole degree is even
and all finite zeros are simple, the number of common
double zeros is even. It must be two, as each distance has
degree at least four. Therefore every distance has degree
four. Its pole divisor omits exactly one of the three
conjugate infinity pairs.

Complementary distances omit different pairs. If they
omitted the same pair, their pole divisors would agree.
Subtracting their common double zeros from the linearly
equivalent zero divisors would make their two distinct
degree-two triangular divisors linearly equivalent. Their
ratio would give a degree-two map, which is impossible.

On the other hand, restrict each homogeneous distance form
to the plane at infinity. Its zero line is the unique line
through the omitted conjugate pair, since the normalization
is an isomorphism at all infinity points here. The restriction
is nonzero because the distance is nonconstant. The six
restrictions therefore have just three possible directions,
one for each omitted pair. At any finite triangular point
the restrictions of the three vanishing forms remain
independent: a relation at infinity would give a combination
equal to a multiple of the homogenizing form, and evaluating
at that finite triangular point makes the multiple zero.
Each triangle consequently uses each omitted pair exactly
once. This is a proper coloring of the edges of $K_4$ by
their three omitted pairs, since any two adjacent edges
belong to a triangle. Each color must then consist of two
complementary edges. This contradicts their distinct
omissions and excludes both genera three and four.

\section{Two triangular points at degree twelve}
\label{sec:degree-twelve-repeated-triangle}

Suppose the masses are equal, the squared-distance degree
is twelve, all distance zeros are finite, and there are
exactly two triangular points on the signed-distance
normalization. Then the normalization is rational and
its infinity divisor has three distinct conjugate pairs.

\paragraph{The three partial potentials.}
Write $T=P+Q$ for the two distinct triangular points and
set the common mass to one. Each partial potential
$H=1/r+1/b$ of complementary distances has exactly
two simple poles, at $P,Q$, because each triangle
contains just one of the two edges and at a complementary
double zero the entire polar part cancels inside the group.
In positive genus take a real degree-two function $x$
with pole divisor $T$, for example one of the partial
potentials. All the partial potentials are real affine
functions of $x$ since $L(T)$ has dimension two.

When a distance $r$ vanishes at both points, its companion
$b$ vanishes at neither of them. All other zeros of $r,b$
are on the same finite double-zero divisor, with their
orders equal. Thus the degrees of $r,b$ as functions differ
by two. The degree possibilities for $(r,b)$ are $(2,0)$
and $(4,2)$. The only other possibility, $(6,4)$, gives
at least four zeros of $H$ counted with multiplicity
at common poles, since $r$ would have the full pole
divisor $D_\infty$. This exceeds the pole degree of $H$.

\paragraph{Genus two.}
On a genus-two normalization any degree-two function is
rational in $x$. Otherwise the two functions would give
a birational map to a curve of bidegree $(2,2)$ in a
product of projective lines, whose arithmetic genus is one.
Thus if the triangle labels agree, all companions of the
three triangle edges are rational in $x$, because their
degrees are at most two. The partial potentials are rational
in $x$ as well, so the remaining three distances are also.
This contradicts generation of the normalization's function
field.

If the labels differ, the triangles have one common edge.
In its complementary group, denote the distance of that
edge by $r_0$ and its companion by $b_0$. They are both
rational in $x$ for the same reason as above. In each of
the other two groups, one distance vanishes at $P$ and
the other at $Q$. Neither distance is rational in $x$,
since $P,Q$ are a fiber. Their pole degrees are therefore
at least four. The minimum of their two pole divisors is
bounded by the zero divisor of their partial potential,
which has degree two. Their maximum pole divisor is bounded
by $D_\infty$, of degree six. Since the degrees of the
minimum and maximum sum to the total pole degree of the
two distances, both distances have degree four, the
minimum has degree two, and the maximum is $D_\infty$.
The degree-two intersection divisor $J$ is a conjugate
pair, and it is the zero divisor of the partial potential.
Thus it is a fiber of $x$.

The two polar divisors in such a group have the forms
$J+A$ and $J+B$, where $A,B$ are disjoint conjugate
pairs and $D_\infty=J+A+B$. Neither $A$ nor $B$ can be
a fiber of $x$. If $A$ were a fiber, for example,
the distance with pole divisor $J+A$ would be invariant
under the involution of the degree-two map. Indeed, its
anti-invariant part has poles bounded by those two fibers
and must vanish at the six ramification points, which lie
outside the two nonreal pairs. A bound of degree four
rules out a nonzero such part. In particular neither
$A$ nor $B$ equals $J$. The three pairs of $D_\infty$
are distinct, and $J$ is the only one that is a fiber
of $x$. Both groups that split the two triangular points
therefore have intersection divisor $J$.

Let $f$ be the reciprocal of one of the two corresponding
partial potentials. It has zeros $T$, poles $J$, and
is positive on the physical arc. The two partial potentials
vanishing at $J$ are positive real multiples of $1/f$,
so the partial potential of $r_0,b_0$ is
$H_0=U-\Lambda/f$ for $\Lambda>0$.
If $b_0$ is constant, $r_0$ has degree two and its poles
must be $J$, the sole infinity pair that is a fiber of $f$.
Then $H_0$ has value $1/b_0$ at $J$, but also $U$.
This is impossible, because all the other reciprocal
terms are positive on the physical arc. Hence $b_0$
has degree two, with pole divisor $J$. Write
$b_0=u f+v$ with $u\ne0$ and $v\ne0$ real, the latter
since $b_0$ is nonzero on $T$. Then
\[
 r_0=\frac{f(u f+v)}{(U f-\Lambda)(u f+v)-f}.
\]
The denominator is a real quadratic in the scalar $f$,
positive at a physical value since $f,b_0,r_0$ are positive
there. If it had no real root, it would be positive
on the entire real line. Its values at $0$ and at $-v/u$
are $-\Lambda v$ and $v/u$, respectively. Positivity
of both would give $v<0$ and $u<0$, contradicting
$b_0>0$ at physical values of $f>0$. Thus the denominator
has a real root at which the numerator is nonzero,
since their only possible common scalar roots would be
$0$ and $-v/u$, where the denominator is nonzero.
The fiber of that real root is a polar fiber of $r_0$,
disjoint from $J$. There are no real points at infinity,
so the fiber must consist of two distinct nonreal
conjugate points. This would be a second infinity pair
equivalent to $T$, a contradiction. Genus two is excluded
for both triangle label patterns.

\paragraph{The elliptic curve with a repeated triangle label.}
Assume genus one and that the labels agree.
In each complementary edge group, let $r$ be the distance
vanishing at both points and $b$ its companion. The
leading pole coefficients of the
three partial potentials at either triangular point are
in the same fixed real ratios, since they are affine
functions of $x$. Thus the three vanishing distances
have the golden-ratio profile at both points, with the
same assignment of the three edges after accounting for
a common scale. By the first correction calculated in
Section~\ref{sec:simple-finite-zeros}, the same real linear
combination $r_1-r_2+r_3$ then vanishes to order at least
three at both points, where the indices use the profile
$(1,-\varphi,-\varphi^2)$. This combination is nonzero by
the independence of the three distances. Its pole bound
has degree six, which the six vanishing orders exhaust.
Therefore
\[
 D_\infty\sim 3T .
\]

At least one companion $b$ is not rational in $x$, or all
the distances would be rational in $x$. Let $A$ be its
pole divisor, a conjugate pair, and $R$ the divisor of
poles of its corresponding $r$. The two pole supports
are disjoint. Otherwise $r$ would have poles at both
points of $A$, so $H=1/r+1/b$ would vanish on $A$.
This would make $A$ a fiber of $x$ and $b$, with poles
bounded by $A$, would be rational in $x$. Since their
degrees are two and four, disjointness gives $R+A=D_\infty$.
The common double zeros cancel in the difference of
their zero divisors. Thus $R\sim T+A$ and
\[
 2(A-T)\sim0,\qquad A\not\sim T .
\]

In fact no conjugate infinity pair $J$ can be equivalent
to $T$. If it were, $J$ would be a fiber of $x$ and would
belong to $R$, since $A$ is inequivalent to $T$. At its
two points $H=1/b$. The partial potential $H$ takes
the same real value on both points of this fiber, so
$b$ also takes the same finite real value. It follows
that $J$ is a fiber of $b$, giving $J\sim A$, a
contradiction. Now every companion is nonconstant and
noninvariant. Indeed, an invariant degree-two companion
would have a pole pair equivalent to $T$. If a companion
were constant, its corresponding $r$ would be rational
in $x$ of degree two and would also have such a pole pair.
Thus every group gives the same divisor conditions above,
with some conjugate pole pair $A$ for its companion.

The nonzero classes $A-T$ from the three groups belong
to the identity component of the real elliptic group
of degree-zero divisor classes. To see this, take a real
origin $O$ and identify the curve with its degree-zero
divisor classes~\cite[Theorem 18.19]{cutkosky}. A conjugate
pair minus $2O$ belongs to the identity component, because
the map $Z\mapsto [Z+\overline Z-2O]$ is continuous on
the connected complex curve and sends $O$ to the identity.
This handles $T$ if $P,Q$ are conjugate. If $P,Q$ are
real, they lie on the same real component. In fact each
component has an even number of real triangular points:
count the zeros of any two complementary distances, as
in Section~\ref{sec:degree-twelve-genus}. The sum of two
points in the same component, after subtracting $2O$,
lies in the identity component, since the real elliptic
group has at most two components~\cite{huisman}. This
proves the claim in either case.

The real identity component is a circle group and has
just one nonzero element of order two. Thus all three
companions have linearly equivalent pole pairs of the
same class $A$. If two of those pole pairs were distinct,
the remaining conjugate pair in $D_\infty$ would have
class $3T-2A\sim T$, which was excluded above. Therefore
all the companions have the same pole pair $A$, and the
other three distances have poles everywhere in
$D_\infty-A$. At each pair in that remainder the finite
distances are the companions, with pole bound $A$ of
degree two. The real-fiber argument in
Section~\ref{sec:small-degree-curves} gives that every
such pair is equivalent to $A$. Hence $D_\infty\sim3A$,
which contradicts $D_\infty\sim3T$ because $A-T$ has
order two. This excludes genus one and proves the claim.

\paragraph{The elliptic curve with distinct triangle labels.}
Suppose the labels differ. The two triangular points are
real, since conjugation preserves the triangle label.
Write $r_0,b_0$ for the common edge distance and its
companion. As before their
degrees are $(2,0)$ or $(4,2)$. The other two groups split
the triangular zeros, so each consists of distances of
equal degree. They cannot both have degree six within
a group, since their partial potential would have zeros
throughout $D_\infty$, of degree six, but only two poles.
Thus the degrees within each split group are $2$ or $4$.
Assume both split groups consist of degree-two distances.

Write their pole pairs as $A_i,B_i$ for $i=1,2$, with
the corresponding distances vanishing at $P$ and $Q$
respectively. Their shared finite double zero is a single
point $E_i$. Hence the divisor classes satisfy
\[
 A_i\sim P+E_i,\qquad B_i\sim Q+E_i .
\]
In particular $A_i,B_i$ are distinct and inequivalent.
Neither pair is equivalent to $T$: a degree-two function
with poles in a fiber of $x$ would be rational in $x$ and
could not vanish at only one of $P,Q$. Also the two
sources $A_1,A_2$ in the assignments $A_i\mapsto B_i$
have distinct classes, and likewise the two targets.
In fact equality of either class would make $E_1,E_2$
linearly equivalent. Distinct degree-one divisors cannot
be equivalent in positive genus, while $E_1=E_2$ would
give four distances vanishing at one finite point.

If $b_0$ is constant, there are just five nonconstant
distances, all with simple poles at one infinity pair.
Then $D_\infty$ is reduced. The inertia identity would
require at least two poles in every one of its three
pairs, which is impossible. So $b_0$ has degree two
and $r_0$ has degree four. Let $J,R$ be their respective
pole divisors. If their supports met, their partial
potential would vanish at $J$, making $J\sim T$.
Since their zero divisors differ by $T$, we also have
$R-J\sim T$. The two conjugate pairs in $R$ would
therefore both have class $T$, counting repetition.
Together with the two distinct pairs of any split group
they would use at least eight degrees of $D_\infty$,
which has degree six. Thus $R,J$ have disjoint supports
and $D_\infty=R+J\sim T+2J$.

The infinity divisor is reduced in this case too. A
repeated pair could only lie in $R$ and $r_0$ would be
the only distance with a double pole there, contrary to
the inertia identity. The group $r_0,b_0$ thus contributes
exactly one pole at each of the three conjugate pairs.
Every pair must also be used by a split group, or its
single pole would again contradict inertia. The two
assignments $A_i\mapsto B_i$ with distinct sources
and distinct targets therefore form a directed path
$A\mapsto B\mapsto C$ using all three pairs. The
relations of their classes give $A-B\sim B-C$ and
thus $D_\infty\sim3B$. If $J=B$, comparison with
$D_\infty\sim T+2J$ would give $B\sim T$, excluded
for a split-group pole pair.

So $J$ is one endpoint of the path. The only two
distances with poles there are $b_0$ and the degree-two
distance from the split group at that endpoint. Both
belong to the same two-dimensional real space $L(J)$
with constants. Hence their leading coefficients at a
pole are real multiples of one another. Their positive
weighted squares cannot cancel in the inertia identity,
the required contradiction. At least one split group
must therefore have two degree-four distances.

\subsection{Three maximal poles must form a star}
\label{sec:three-maximal-poles}
We will use a leading Gram constraint at infinity. At a
pole point choose a local parameter and multiply every
squared distance by its power $2n$, where $n$ is the
largest signed-distance pole order at the point. The
resulting leading squares satisfy the homogeneous planar
Gram determinant and have sum zero by the equal-mass
inertia identity. Their nonzero entries are exactly the
distances of maximal pole order.

If exactly three of these entries are nonzero, their
edges must form a star. For a triangle of nonzero
entries, the Gram matrix relative to the fourth body
has zero diagonal and three nonzero off-diagonal entries,
so its determinant does not vanish. If the nonzero edges
form a path, so do the complementary zero edges. Label
the zero path $12,23,34$ and set $x=s_{13}$, $y=s_{24}$,
$z=s_{14}$ for the nonzero leading squares. The Gram
determinant relative to body $4$ is
$-xy(x+y-z)/4$, so $x+y=z$. Their sum cannot be zero
because it equals $2z$. These exhaust the alternatives
to a star. In particular exactly three maximal poles
cannot include two complementary edges.

\paragraph{The two split groups must both have degree-four distances.}
Suppose one split group has degree-four distances and the
other has degree-two distances. For the first group, the
minimum pole divisor is bounded by the zero divisor of
its degree-two partial potential, and the maximum is bounded
by $D_\infty$. Their degrees sum to eight. Thus the minimum
is a conjugate pair $J$ and the maximum is $D_\infty$.
The partial potential vanishes at $J$, making $J$ a fiber
of $x$. The degree-two split distances have poles at
two distinct pairs inequivalent to $T$, as shown by the
divisor argument above. Thus the infinity divisor consists
of $J$ and those two pairs, all simple, and $J$ is the
only one equivalent to $T$.

If $b_0$ is constant, $r_0$ has degree two and pole pair
$J$ because its zeros are $T$. If $b_0$ has degree two,
then it cannot share poles with $r_0$. Indeed the overlap
argument above requires two pairs equivalent to $T$ in
the pole divisor of $r_0$, counted with multiplicity.
Here there is only one. Thus $r_0,b_0$ have disjoint
poles filling $D_\infty$. In either case their group
contributes exactly one pole at $J$. The high-degree
split group contributes two there, and the other split
group contributes none. These three maximal poles contain
a complementary pair, which is impossible. So both split
groups consist of degree-four distances.

\paragraph{The remaining infinity divisors for genus one.}
For each split group let $J_i$ be the minimum of its two
pole divisors, a conjugate pair equivalent to $T$ by the
same degree argument. Its maximum is $D_\infty$.
Also the two pole divisor classes within the group
differ by $P-Q$ or $Q-P$, since the shared double
zeros cancel and the two triangular zeros are distinct.
In particular the two residual pairs once $J_i$ is
removed cannot have the same class.

If $D_\infty$ had a repeated pair, write it $2A+B$.
In each split group the poles would be $2A$ and $A+B$,
so $J_i=A\sim T$ and $B\not\sim T$. The partial potential
$H_0$ of the common group has value $U$ at $A$, since
both other partial potentials vanish there. If $b_0$
is constant then $r_0$ would have poles at $A$, giving
$H_0(A)=1/b_0<U$. Otherwise $b_0$ and $r_0$ cannot
share a pole pair: it would be a fiber of $x$, hence $A$,
where $H_0$ is nonzero. With disjoint poles $b_0$ has
poles $B$ and $r_0$ poles $2A$. Then $H_0(A)=U$
gives $b_0(A)=1/U$ at both points of $A$, implying
$B\sim A$, again impossible. Thus $D_\infty$ is reduced.

Exactly two of its three pairs are equivalent to $T$.
There cannot be three because the two residual pairs in
any split group have distinct classes. Suppose there
were just one, $J$. Both split groups would then have
common pole pair $J$, with $H_0(J)=U$ again. The case
$b_0$ constant is excluded as above. If $b_0$ is
nonconstant and shares poles with $r_0$, its pole pair
would be $J$, where $H_0$ cannot vanish. With disjoint
poles, if $b_0$ had a pair other than $J$ then $r_0$
would have poles at $J$, giving $b_0(J)=1/U$ and making
its pole pair equivalent to $J$. Hence $b_0$ would have
poles at $J$. The two split partial potentials both
vanish at $J$, so the substitution $f=1/H_1$ gives
$H_0=U-\Lambda/f$ with $\Lambda>0$, and
$b_0=u f+v$. The same real-root argument as in the
genus-two case forces a second polar pair equivalent
to $J$, contradicting its uniqueness.

If $b_0$ is nonconstant, it necessarily shares its pole
pair with $r_0$. Otherwise, writing $J_0$ for the pole
pair of $b_0$, we would have $D_\infty\sim T+2J_0$.
But with two pairs equivalent to $T$ and one residual
pair $K$ this would force $K\sim T$, whether $J_0$
is one of the two equivalent pairs or is $K$. So the
common group shares a pole pair, and that pair and
the other pole pair of $r_0$ are the two equivalent
to $T$, using the zero divisor of $H_0$ and the
divisor relation for $r_0,b_0$.

Finally, if $b_0$ is constant, the split groups must
share the same pair $J_i=J$. If they had different
common pole pairs, the three split-group poles at each
of those pairs would include a complementary pair.
The remaining distance $r_0$ has just one pole pair
and could not raise both counts to four. The pole
pair $J'$ of $r_0$ is therefore the other fiber pair,
since $H_0(J)=U$ excludes poles of $r_0$ there.
At $J'$ there are exactly three poles: $r_0$ and one
distance from each split group. By the leading Gram
constraint they form a star. Label the common edge
$12$ and the star center $1$. The two split-group poles
at $J'$ are then $13,14$, so their companions $24,23$
are the two poles at the residual pair $K$. At a point
of $K$ the leading squares of $24,23$ are opposite
by the inertia identity. In the planar Gram determinant
relative to body $1$, the coefficient at the leading
order of the square of either pole gives
\[
 s_{34}=2(s_{13}+s_{14})
\quad\text{at }K .
\]
Indeed the only entries with poles are the two
off-diagonal entries for $2,3$ and $2,4$,
with opposite leading coefficients. The determinant
coefficient is proportional to
$-(s_{13}+s_{14}+2G_{34})=s_{34}-2(s_{13}+s_{14})$.
Both split potentials vanish at $J$, so write them
$1/f,\lambda/f$ with $\lambda>0$. At $K$ their
finite distances $13,14$ are $f$ and $f/\lambda$,
in one order or the other. Hence the Gram relation
gives $b_0^2=2(1+\lambda^{-2})f(K)^2$.
Because $b_0$ is positive constant, $f(K)^2$ is
positive real and $f(K)$ is real. Both conjugate
points of $K$ would be a fiber, contradicting
$K\not\sim T$. Thus $b_0$ cannot be constant.

\paragraph{Exterior values and derivatives at the two triangles.}
In the remaining elliptic case both split groups consist
of degree-four distances. The common group $r_0,b_0$ has
degrees four and two, with a shared pole pair $J_0$ at
which $H_0$ vanishes. Set $f=1/H_0$. This real degree-two
function has zeros $T$, poles $J_0$, and is positive on
the physical real component. All three partial potentials
are of the form $\lambda_g/f+\mu_g$, where $g$ indexes
the three complementary groups and $\lambda_g\ne0$.
Thus the leading coefficients of the three vanishing
distances in the local parameter $f$ are $1/\lambda_g$
at both $P$ and $Q$. Their common ratio profile is the
golden-ratio one by Section~\ref{sec:simple-finite-zeros}.
Let $\iota$ denote the involution of $f$, which exchanges
$P$ and $Q$.

At each triangle index the three remaining bodies by
the complementary groups of their edges to the fourth
body. Call $S_g$ the exterior squared distances in this
order. Their sum at the end is the fixed sum of all six
squared distances. The differences $S_j-S_k$ are
proportional to the differences of the nonvanishing
circular coordinates of the three bodies, since their
other circular coordinates agree at the end. The two
leading circular vectors of a golden-ratio triangle are
proportional. Consequently the three exterior square
differences have magnitudes in the ratio $1:\varphi:\varphi^2$,
with the difference indexed by the opposite complementary
group at each vertex. The three entries are real at
$P,Q$. This fixes their centered vector up to a real
scale, including reversal: the largest difference is the
sum of the other two and determines which entry is in
the middle. None of the centered entries is zero, since
the three entries are distinct and their successive gaps
are unequal. The exterior square for the common group
is $b_0^2$, and $b_0=u f+v$ has the same nonzero value $v$
at both ends. Hence the common sum and this one exterior
square fix the entire vector, giving $S(P)=S(Q)$.

Their first derivatives in $f$ also agree. To see this,
write the nonvanishing circular positions in the triple
center as $X_i(\tau)$, the vanishing ones as $\tau^2Y_i(\tau)$,
and the exterior body's relative coordinates as $W^\pm$,
with $\tau=\sqrt t$ as in Section~\ref{sec:simple-finite-zeros}.
The relative center force is bounded, so $W^\pm$ have no
term linear in $\tau$. The first correction of $X$ is
$-4D X(0)$, with $D$ the leading body acceleration matrix
on the triple. Since $S_g=(W^+-X_g)(W^--\tau^2Y_g)$ and
$D$ kills constants, the $\tau$ derivative of $S$ is
$-4D S$. After ordering by complementary groups, the two
matrices $D$ are proportional to the same matrix because
their signed leading distance ratios agree. Converting to
the local parameter $f$ therefore makes both exterior
derivative vectors multiples of the same vector. The
common group has derivative $2uv\ne0$ at each point,
so these multiples agree.

For a split group let $a$ vanish at $P$ and $b$ at $Q$.
The ratio $w=a/b$ has a simple zero at $P$ and a simple
pole at $Q$, with no other real zeros or poles, since
all common double zeros cancel. The two real triangular
points lie on the same real component, by the parity of
the number on each component. On an arc joining them,
the signs of $w$ and $f$ are each constant away from
the ends. Near $P$ one has $w/f\to1/(\lambda_g b(P))$,
and near $Q$ one has $f w\to\lambda_g a(Q)$.
These limits have the same sign, so $b(P)$ and $a(Q)$
have the same sign. They have equal squares by the
exterior calculation, and hence equal values. Their
first derivatives in $f$ are equal too, from the
equality of their square derivatives and nonzero values.

It follows that the norm of $w$ under $\iota$ satisfies
\[
 w(w\circ\iota)=1+O(f^2)\qquad\text{at }f=0 .
\]
Indeed, near $P$ put $\widetilde b=a\circ\iota$ for the
finite companion value on the other branch and
$\widetilde a=b\circ\iota$ for its vanishing distance.
Then $\widetilde b/b=1+O(f^2)$. Also
\[
 \frac{a}{\widetilde a}
   =\frac{H_g-1/\widetilde b}{H_g-1/b}=1+O(f^2),
\]
using their common finite value and the simple pole of
$H_g$. The norm is the product of these two ratios.

\paragraph{The pole fiber of each norm.}
Write $K$ for the sole infinity pair inequivalent to
$T$. One point of $K$ has value $z=f(K)$ and the other
$\overline z$, with $z$ nonreal because $K$ is not a
fiber. In each split group the two polar divisors share
their pair $J_i$ equivalent to $T$. Their residual pairs
are $K$ and the other pair equivalent to $T$, whose
$f$ value we call $s_i$. Hence the divisor of $w$
consists of $P-Q$ and the difference of these two
residual pairs, with one order or the other. Taking
its norm removes $P-Q$ and gives, on the $f$ line, a
nonzero constant times
\[
 \left(\frac{(f-z)(f-\overline z)}{(f-s_i)^2}\right)^{\pm1},
\]
with the denominator omitted if $s_i=\infty$. Its
logarithmic derivative at $f=0$ vanishes by the first-jet
identity. Therefore
\[
 \frac1z+\frac1{\overline z}=\frac{2}{s_i},
\]
using $1/s_i=0$ at infinity. If $J_1,J_2$ were distinct,
the two residual real fiber values $s_i$ would differ,
which is impossible. Thus the split groups share a
single common pair $J$.

The two split partial potentials vanish at $J$, so
$H_0(J)=U$ and $J\ne J_0$. Therefore the residual
real fiber pair of both groups is $J_0$, where
$f=\infty$. The relation just obtained makes $z$
purely imaginary.

\paragraph{The order-two translation.}
The split partial potentials are now positive multiples
of their sum $U-1/f$, since both vanish at $J$. Also
$r_0=f b_0/(b_0-f)$, and its pole at $J$ with $f=1/U$
gives $b_0-f=(u-1)(f-1/U)$. In particular
\[
 r_0 (U-1/f)=\frac{U b_0}{u-1}.
\]
At $K$ there are exactly two leading poles, one from
each split group, hence they are adjacent. If they
belong to the same triangle at $P$ or at $Q$, their
endpoints away from the center are the endpoints of
the common edge. The adjacent-pole Gram relation would
then give $r_0^2=2(H_1^{-2}+H_2^{-2})$ at $K$.
Multiplying by $(U-1/f)^2$ makes $b_0(K)^2$ positive
real by the preceding identity and positive proportionality.
Thus $b_0(K)$, and hence $f(K)$, is real, a contradiction.
So the poles at $K$ belong to different triangles.
Subtracting the pole divisor class relations of the two
split groups now gives $K-T\sim P-Q\sim Q-P$.
The class $\Delta=P-Q$ is nonzero and has order two.

Use the elliptic group law with real origin $O$ and
write $t_0$ for the class $T-2O$. The involution of
$f$ maps a point $X$ to $t_0-X$ in this group.
Translation by $\Delta$ commutes with it and interchanges
$P,Q$, so it induces a real projective involution $M$
on the $f$ line fixing $0$. The induced involution
is nontrivial: translation by a nonzero point has no
fixed points and cannot equal the ramified deck
involution. Since $P,Q$ lie on the same real component,
$\Delta$ belongs to the real identity component,
and translation preserves the physical component.
The image of that component under $f$ is a compact
interval of positive values. By continuity $M$ has
a fixed point $\eta>0$ there. A nontrivial real projective
involution fixing $0$ and $\eta$ is
\[
 M(w)=\frac{\eta w}{2w-\eta}.
\]
If $X$ is a point of $K$, its conjugate satisfies
$X+\overline X=t_0+\Delta$ in the group since
$K-T\sim\Delta$. It follows that $\iota(X)$ is the
translate of $\overline X$ by $\Delta$. Hence
$z=M(\overline z)$, or $2|z|^2=\eta(z+\overline z)$.
This contradicts the nonzero purely imaginary value
of $z$. The last elliptic case is excluded, proving
rationality when exactly two triangular points occur
and all distance zeros are finite.

\paragraph{A repeated pole pair in genus zero.}
On the rational normalization all signed distances are
positive on the connected real locus, so the two triangular
points form one nonreal conjugate pair and have the same
label. Write $Q$ for its positive quadratic in a real
parameter. If $D_\infty$ is not reduced, it is $A+2B$ for
two distinct conjugate pairs. We also use $A,B$ for their
positive quadratics.

As above, in each complementary group the triangle edge
distance $r_i$ and its companion $b_i$ have degrees $(2,0)$
or $(4,2)$. At least two distances must have double poles
at $B$ to cancel the leading inertia coefficient. Only the
three triangle distances are eligible, and they cannot all
have double poles by the leading Gram constraint on three
maximal poles. Label the two double-pole triangle edges
$12,13$ and the remaining edge $23$. Their companions
are respectively $34,24,14$.

For the double-pole distances $r_1,r_2$, the leading squares
at $B$ are opposite. The same adjacent-pole Gram calculation
as above, at the highest order involving these two leading
squares and one squared simple pole, gives
\[
 [r_3^2]_{-2}=2\bigl([b_1^2]_{-2}+[b_2^2]_{-2}\bigr)
 \quad\text{at }B ,
\]
where the subscripts denote Laurent coefficients in a
common local parameter, and $r_3,b_1,b_2$ have at most
simple poles there. Indeed the squared double poles
give the order $-4$ terms in the two Gram entries,
and the coefficient of order $-10$ compares these
with entries of order $-2$ in their complementary
block. All other cubic products have order greater
than $-10$.

If a companion $b_i$ of a double-pole distance has poles
at $B$, its leading coefficient is a positive real multiple
of that of $Q/B$. To see this, write $r_i=cQD_i/B^2$ and
$b_i=dD_i/B$ with $c,d>0$ and the common finite zero
quadratic $D_i$. At their common zero the potential
cancels, so $D_i$ is a positive combination of $B,Q$
from $B/c+Q/d$. Thus the two possible simple-pole
contributions on the right of the Gram relation are
on the same complex ray after squaring.

If $r_3$ has no pole at $B$, the Gram relation therefore
forces both $b_1,b_2$ to have poles at $A$. Then $r_3$
would have degree two with pole pair $A$, and $b_3$
would be constant. At $A$ the three maximal poles
$23,34,24$ would form a triangle, which is impossible.
Thus $r_3$ has poles at $B$ and at least one of $b_1,b_2$
does too. If $r_3$ had degree two with poles only at $B$,
there would be at most one pole at $A$, precluding
cancellation in inertia. Therefore $r_3$ has poles at
$A,B$ and $b_3$ has degree two.

If $b_3$ has poles at $A$, then $b_1,b_2$ both have poles
at $B$. Otherwise there would be three maximal poles
at $A$, including the complementary edges of $r_3,b_3$.
If $b_3$ has poles at $B$, exactly one of $b_1,b_2$
has poles at $A$, as needed to provide a second pole
there.

Whenever a group shares a pole pair $H$, its partial
potential is a positive multiple of $H/Q$ and its
common finite zero quadratic is in the span of $Q$
and the other pole factor of the triangle distance.
In fact if $r=cQD/(HJ)$ and $b=dD/H$, cancellation
at $D$ makes $D$ proportional to $J/c+Q/d$ and
gives the indicated partial potential. In the case
where $b_3$ has poles at $A$, all three groups share
a pole pair. The sum gives $Q$ in the span of
$A,B$, and then all the $D_i$ are in that span.

In the case where $b_3$ has poles at $B$, there is
one group with disjoint poles. It has $r$ with poles
$2B$, $b$ with poles $A$, and a partial potential $K/Q$,
where its common finite zero quadratic $D$ satisfies
$DK=B^2/c+AQ/d$ for $c,d>0$. The other two groups
contribute positive multiples of $B/Q$, so
$UQ=K+\kappa B$ with $\kappa>0$. At a root of $K$,
substituting $Q=\kappa B/U$ in the product identity
gives $B/c+\kappa A/(Ud)=0$, since $B$ cannot vanish
there without also making $Q$ vanish. Thus $K$ is
proportional to a real combination of $A,B$, and
so is $Q$.

In both cases choose homogeneous real coordinates
making $A,B$ even by simultaneous diagonalization.
Then $Q$ and the shared-pole common zero quadratics
are even. The disjoint group's $D$, when present,
is even as well from its product identity with $K$.
All distance functions would descend through $z\mapsto-z$
in this coordinate, contradicting generation of the
normalization's function field. This excludes a repeated
pole pair in the rational case.

\paragraph{A disjoint polar support is necessary in genus zero.}
Now write the reduced infinity divisor as $A+B+C$.
If a companion is constant, the other two groups have
degrees $(4,2)$, while the group with the constant has
degrees $(2,0)$. There are seven simple pole incidences
among the six distances. Inertia requires at least two
at each of the three pairs, so exactly one pair has
three. Its pole edges form a star. Since the constant
companion is absent, this star consists of the degree-two
triangle distance, one degree-four triangle distance,
and the companion of the other degree-four distance.
That other degree-four distance has poles at both
remaining infinity pairs, disjoint from its companion.
The first degree-four distance has poles at the star
pair and one of the remaining pairs, so its companion
must pole at the third pair to supply a second pole
there. It too has disjoint polar support from its companion.

If every companion is nonconstant, suppose all three
groups share poles. Each group then contributes two
poles at its shared pair $H$ and one at the other pole
pair $J$ of its degree-four distance. If the three
shared pairs are different, no pair can receive exactly
one additional pole, since that would give three poles
including a complementary pair. But the three additional
poles cannot all occur at the same pair, since one group
has its shared pair there.

If two groups have shared pair $A$ and the third has
shared pair $B$, there must be at least two additional
poles at $C$, which is no group's shared pair. There
cannot be three there, as the pole edges would be the
triangle. The third additional pole must go to $A$,
since adding it to $B$ would give three poles including
a complementary pair. Thus the two groups sharing $A$
both have other pole pair $C$. For each of these groups
the common finite zero quadratic is a positive combination
of $C,Q$, as in the preceding shared-pole calculation.
Their degree-four distances then have leading coefficients
at $C$ equal to positive real multiples of the same
coefficient of $Q^2/(AC)$. These are the only two poles
there, so their squares cannot cancel in inertia. Finally,
if all groups share $A$, there are too few additional
poles to give two at each of the other two pairs.
This proves that at least one complementary group has
disjoint polar supports.

\paragraph{A single disjoint group forces the same companion poles.}
Suppose just one group has disjoint polar supports.
Then all the companions are nonconstant, since the
constant-companion case has two disjoint groups. The
disjoint group supplies one pole at every infinity
pair. If the other two groups shared poles at different
pairs, each of these pairs would have two poles from
one shared group and one from the disjoint group.
Each would require a further pole to avoid a triple
of poles containing complementary edges. There are
just two additional poles available, one from each
shared group, so the third pair would have only the
pole from the disjoint group. This violates inertia.
Thus both shared groups have the same shared pair.

Suppose this pair is different from the pair of the
disjoint group's degree-two companion. Label the
shared pair $B$ and the disjoint companion's pair $A$,
with $C$ the remaining pair. The degree-four distance
of the disjoint group has poles $B,C$. The degree-four
members of the two shared groups have other pole pairs
$A,C$ respectively, since both pairs need a second
pole. Write their triangle distances as $r_1,r_2$ and
the disjoint triangle distance as $r_3$. The corresponding
partial potentials have the forms
\[
 H_1=\frac{\kappa_1 B}{Q},\qquad
 H_2=\frac{\kappa_2 B}{Q},\qquad
 H_3=\frac{K_3}{Q},\qquad
 K_3=UQ-(\kappa_1+\kappa_2)B ,
 \quad \kappa_1,\kappa_2>0 .
\]
The three leading inverse distances at either point of
$Q$ therefore have real ratios, with the third of
opposite sign to the first two. The golden-ratio result
in Section~\ref{sec:simple-finite-zeros} applies. Put
$a_i=1/\kappa_i$ for $i=1,2$, $k=\kappa_1+\kappa_2$,
and $a_3=1/k$. With $\epsilon=\operatorname{sgn}(a_2-a_1)$,
the profile gives $|a_2-a_1|=a_3$ and the combination
\[
 \ell=r_3+\epsilon(r_2-r_1)
\]
vanishes to order at least three at both points of $Q$,
by the first correction of the golden-ratio profile.
It is nonzero, with poles bounded by the degree-six
infinity divisor, and is positive on the real locus by
the triangle inequality and the absence of real zeros.
Thus $\ell=h Q^3/(ABC)$ for some $h>0$.

The ratios of the two distances in each shared group
give
\[
 r_1=\frac{Q}{B}\left(a_1+\frac{LQ}{A}\right),\qquad
 r_2=\frac{Q}{B}\left(a_2+\frac{MQ}{C}\right),
 \qquad L,M>0 .
\]
In the disjoint group write $r_3=QW/(BC)$ and its
companion as $W/(\nu A)$, with $W$ a positive real
quadratic and $\nu>0$. Then
\[
 W K_3=BC+\nu A Q .
\]
At $B$ there are five poles. The only finite distance
is $W/(\nu A)$, so its reciprocal tends to $U$ there.
Consequently $W-\nu A/U$ vanishes at the two roots
of $B$ and equals a real multiple $\chi B$. Using
$K_3=UQ-kB$ in the product identity then gives
\[
 \chi K_3=C+\nu k A/U,\qquad
 W+\frac{C}{k}=\frac{\chi U}{k}Q .
\]
In particular $\chi>0$ since $A,C,K_3$ are positive.

Multiply the identity for $\ell$ by $ABC/Q$. The terms
of degree four give
\[
 A W+\frac{AC}{k}
    +\epsilon Q(MA-LC)=h Q^2 .
\]
After the preceding substitution and division by $Q$
this is a linear relation among $A,C,Q$ with nonzero
coefficient on $C$. Since $C=\chi(UQ-kB)-\nu k A/U$,
it forces $A,B,Q$ to lie in a two-dimensional real
span. Choose homogeneous real coordinates diagonalizing
$A,B$. Then $C,Q,W$ are even in the resulting affine
coordinate, and the displayed formulas make all the
distances even, including the companions by their
partial potentials. This contradicts generation of the
rational function field. Hence in the single-disjoint
case all three companions have the same pole pair.

\paragraph{The single disjoint group is impossible.}
Let $A$ be the common pole pair of the companions,
so the shared groups have degree-four pole divisors
$A+B,A+C$ and the disjoint group has poles $B+C$.
The two other pole factors must be $B$ and $C$ since
each of these pairs needs a second pole. As before,
their partial potentials are $\kappa_1 A/Q,\kappa_2 A/Q$
and $E/Q$, with $E=UQ-kA$ positive and $k=\kappa_1+\kappa_2$.
The leading inverse-distance ratios are real at the
triangle. Relabel the shared groups so $a_2>a_1$ for
$a_i=1/\kappa_i$. The golden-ratio profile gives
$a_2-a_1=1/k$ and
\[
 r_3-r_1+r_2=hQ^3/(ABC),\qquad h>0 .
\]
The distances have the forms
\[
 r_1=\frac{Q}{A}\left(a_1+\frac{LQ}{B}\right),\qquad
 r_2=\frac{Q}{A}\left(a_2+\frac{MQ}{C}\right),\qquad
 r_3=\frac{QW}{BC},
 \qquad WE=BC+\nu A Q ,
\]
with $L,M,\nu>0$. The last identity comes from the
disjoint companion $W/(\nu A)$.

Multiplying the golden-ratio combination by $ABC/Q$
and eliminating $BC$ gives
\[
 W=\frac{\nu}{U}A+v C-w B+d_0 Q,
 \qquad v=\frac{kL}{U},\quad w=\frac{kM}{U},\quad
 d_0=\frac{kh}{U}.
\]
Consequently
\[
 (B-vE)(C+wE)=d_0 Q E-\frac{\nu k}{U}A^2-vw E^2 .
\]
Choose real homogeneous coordinates in which $A,Q$ are
even. The right side is then even. If $C$ is even,
$B$ must also be even, and then the distance functions
are all even by the formulas above and the partial
potentials. Thus $C$ is not even. The positive quadratic
$C+wE$ is irreducible over the reals and distinct from
its reflection under $z\mapsto-z$. Hence the other
factor is a nonzero real multiple of that reflection.
At a root of the even positive quadratic $E$, this
multiple is negative: the product $BC$ there is
$-\nu k A^2/U<0$, and the reflected value of $C$
is its complex conjugate. Thus
\[
 B+\rho C(-z)=\theta E,\qquad \rho,\theta>0,
\]
where $\theta>0$ follows from positivity on the real
line. Scale $C$ by $\rho$ in the following calculation,
which preserves all root locations and complex phases.

The two poles at a root of $B$ are $r_1,r_3$. Their
leading ratio is a positive multiple of $CE/A^2$,
using $WE=\nu A Q$ there. Likewise at a root of $C$
the two poles $r_2,r_3$ have leading ratio a positive
multiple of $BE/A^2$. By inertia both ratios are purely
imaginary. We show that the relation between $B,C,E$
above makes these two conditions incompatible.

Rescale the variable and $E$ so $E=z^2+1$, still with
$A$ even. Set $y=(z^2-1)/E$ and $x=z/E$, so
$y^2+4x^2=1$. For real coefficients $b,g,d,\xi,t$
we have
\[
 \frac{C}{E}=g+d y+\xi x,\qquad
 \frac{B}{E}=b-d y+\xi x,\qquad
 \frac{A}{E}=\alpha(1+t y),\quad \alpha>0 .
\]
Here $\xi\ne0$ and, writing $\kappa=\xi^2/4>0$,
positive definiteness of $B,C$ gives
$b,g>\sqrt{d^2+\kappa}$. At a root of $C$ the value
of $y$ satisfies $(g+d y)^2=\kappa(1-y^2)$, and at a
root of $B$ it satisfies $(b-d y)^2=\kappa(1-y^2)$.
Both values of $y$ are nonreal, since a real $y$
would make the nonreal root $z$ purely imaginary,
impossible when $\xi\ne0$. Set $S=d^2+\kappa$. The
respective pairs $(S\operatorname{Re}y,S|y|^2)$ are
\[
 (-gd,g^2-\kappa),\qquad (bd,b^2-\kappa).
\]
At these two points the inertia conditions ask for
$(g-b+2dy)/(1+t y)^2$ to have zero real part, up to
an overall sign. With either pair $(m,n)$ just
displayed, clearing the nonzero denominator gives
the quadratic in $t$
\[
 (g-b)\bigl(S^2+2tmS+t^2(2m^2-nS)\bigr)
      +2d\bigl(mS+2tnS+t^2 n m\bigr)=0 .
\]
The resultant of the two quadratics is
\[
 (b+g)^2 S^3
 \bigl[d^2(b+g)^2+\kappa(b-g)^2-4d^2\kappa\bigr]^3 .
\]
The bracket is positive if $d\ne0$, since $b+g>2\sqrt{S}$.
If $d=0$ it is positive unless $b=g$, in which case
$B,C$ would be proportional. Hence the resultant is
nonzero. This excludes the last possibility with just
one disjoint group. The resultant and the preceding
polynomial identities are checked in
\path{distance_curve_degree.py}.

\section{Newtonian constraints at a simple star of poles}
\label{sec:simple-star-poles}

Consider a point on the signed-distance normalization
where exactly three distances have simple poles, they
form a star, and the other three distances have finite
nonzero limits. For arbitrary positive masses label
the star center $4$, choose a local parameter $z$, and
write $r_{i4}=a_i/z+O(1)$, $i=1,2,3$. Then
\[
 \sum_{i=1}^3\frac{m_i m_4}{a_i}=0.
\]
Also the three bodies whose mutual distances have finite
limits have a limiting complex central configuration
after a common circular rescaling of their relative
coordinates. In the equal-mass case the $a_i$ are
proportional to the three distinct cube-root phases.
For unit masses, the three bounded signed distances
all tend to $3/U$ and $UL^2=9$.

\paragraph{The Laurent frame and the time differential.}
The leading squared-distance vector, obtained by
multiplying by $z^2$, satisfies the planar Gram
determinant. Its relative Gram matrix has rank two.
If the rank were at most one, the leading planar
configuration would lie on a nonisotropic line, since
some leading square is nonzero. The three zero
squares in the triangle would then identify all
three vertices, and the inertia identity would give
a positive mass multiple of one nonzero leading
star square equal to zero.

Orient using a star edge of nonzero leading square.
In the rescaled configuration the along-edge coordinates
are holomorphic functions of the scaled squares and
the rescaled reference length. At least one perpendicular
coordinate has nonzero square at $z=0$ by rank two;
choose its local holomorphic square root and recover
the other perpendicular coordinates by Gram products.
Undoing the scale gives centered coordinates
$Q(z)=Q_{-1}/z+O(1)$ in the moving frame, meromorphic
in $z$. The inertia identity gives
$\langle Q_{-1},Q_{-1}\rangle_m=0$.
Use the time and angle differentials of
Section~\ref{sec:finite-complex-limits}, and put
$\mathcal A=\langle JQ,Q_z\rangle_m$.
By skew symmetry $\mathcal A$ has pole order at most
two. Also $\langle Q_z,Q_z\rangle_m$ has pole order
at most two: its quartic term vanishes by inertia,
and $Q_z$ has no simple-pole term.

If $\mathcal A$ had a double pole, $dt/dz$ would
have a double pole from
\[
 (dt/dz)^2
  =\frac{\langle Q_z,Q_z\rangle_m-\mathcal A^2/I}{U-L^2/I}.
\]
The angular velocity would tend to
$(L\pm i\sqrt{IU-L^2})/I\ne0$. In the moving-frame
acceleration of body $4$, the term
$-\dot\theta^2 Q_4$ then has a nonzero simple pole:
$Q_{4,-1}\ne0$ since the leading triangle shares one
circular coordinate, different from that of body $4$,
and the positions are centered. All terms involving
time derivatives of $Q_4$ or angular acceleration
have lower order, because $dz/dt=O(z^2)$. Yet the
moving-frame force on body $4$ is $O(z^2)$, since
all its distances diverge. This is impossible.

Now both $dt/dz$ and $d\theta/dz$ have at most simple
poles. If $dt/dz$ has no term of order $z^{-1}$, its
absolute integral to the end is finite on a local
ray, after taking a square-root branch if needed.
The Newton equations in the inertial frame are a
linear system in the position and velocity vectors
with coefficient matrix bounded along this ray,
because all signed inverse cubes are bounded.
The norm of position and velocity along the continued
solution is then bounded by the integral estimate for
a linear system along a path of finite time length.
This contradicts the divergent distances. Thus for
some $T\ne0$ and some $\Theta$,
\[
 dt/dz=T/z+O(1),\qquad d\theta/dz=\Theta/z+O(1).
\]
The rotation factors on the circular components are
$z^{\pm i\Theta}$ times holomorphic units.

\paragraph{The exterior motion and the relative triangle.}
In any circular component where $Q_{4,-1}$ is nonzero,
the leading inertial position of body $4$ has power
$-1\pm i\Theta$ of $z$. In its acceleration the
coefficient is multiplied by $(-1\pm i\Theta)^2/T^2$.
But the force in the moving frame is $O(z^2)$,
so that exponent must vanish. Interchange the circular
components if necessary so it vanishes in the minus
component. Thus the minus rotation factor has power $1$
and the plus factor has power $-1$. The plus component
of $Q_{4,-1}$ must be zero, since its exponent would
otherwise be $-2$. Consequently all inertial minus
coordinates are bounded and the plus coordinates have
poles of order at most two. The exterior plus
coordinate has at most a simple pole initially,
but its acceleration is $O(z)$, which excludes that
pole as well.

Let $W$ be the exterior position relative to the center
of the triple, and let $q_i$ now denote positions in the
triple center, for $i=1,2,3$. Set
$\mu=m_4(m_1+m_2+m_3)/(m_1+m_2+m_3+m_4)$.
The exterior force identity is
\[
 \mu \ddot W = \sum_{i=1}^3
       m_i m_4 (q_i-W)/r_{i4}^3 .
\]
It gives $W^-=w_0+O(z^3)$ with $w_0\ne0$, and
$W^+=W_0^++W_1^+z+O(z^2)$. Indeed in the exterior
minus equation the force is $O(z^3)$, so neither
the linear nor quadratic term can occur. Write
$p_i$ for the coefficient of $z^{-2}$ in $q_i^+$.
The three leading star squares satisfy $a_i^2=-w_0 p_i$.
Also the $p_i$ cannot all coincide because they are
centered and the star squares are nonzero. For a pair
with distinct $p_i,p_j$, boundedness of its squared
distance gives $q_i^- - q_j^-=O(z^2)$. If two $p_i$
coincide, applying this bound along the two edges to
the third yields the same bound for the coincident
pair. Its plus difference would be only $O(z^{-1})$,
making its square tend to zero, contrary to the
hypothesis. Thus the $p_i$ are distinct, and in the
triple center
\[
 q_i^+=z^{-2}X_i(z),\qquad q_i^-=z^2Y_i(z)
\]
with $X_i,Y_i$ holomorphic. The circular products
of the relative differences are unchanged by these
rescalings.

Since $d/dt=(z/T+O(z^2))d/dz$, the leading internal
accelerations in both components have multiplier
$4/T^2$. The exterior forces are higher order in
both equations, $O(z)$ and $O(z^3)$ respectively,
including the subtraction of the triple center force.
Thus the centered coordinates $(X_i(0),Y_i(0))$ have
Newtonian accelerations equal to $4/T^2$ times themselves
with the three limiting signed distances. This is the
claimed complex central configuration.

\paragraph{The reciprocal sum of the leading pole coefficients.}
Put $S=\sum_i m_i m_4/a_i$. The order $z$ term of the
exterior plus equation is
\[
 \frac{\mu W_1^+}{T^2}
   =\sum_i \frac{m_i m_4 p_i}{a_i^3}
   =-\frac{S}{w_0}.
\]
In the decomposition $I=I_{\rm tri}+\mu W^+W^-$,
the exterior derivative in $z$ at zero is therefore
$-T^2S$. This gives $I_{\rm tri}'(0)=T^2 S$.
In the rescaled triple coordinates the potential has
gradient $4/T^2$ times the mass-weighted position at
the limit, giving
$U_{\rm tri}'(0)=(2/T^2)I_{\rm tri}'(0)=2S$.
But the exterior potential is $Sz+O(z^2)$, and
the total potential is constant. Thus $3S=0$.

\paragraph{The equal-mass phases.}
For equal masses, $\sum a_i^2=\sum a_i^{-1}=0$.
The three reciprocals have first and second elementary
symmetric functions zero: in the formula for
$\sum a_i^2$ their second elementary symmetric
function is squared, since their sum is zero.
Hence the $a_i$ have the three distinct cube-root
phases. In particular $\sum_i p_i^2=0$. If the
rescaled limiting central configuration were collinear,
its centered minus vector would be proportional to
its plus vector $(p_i)$, and its inertia would be zero.
Euler homogeneity and the force multiplier $4/T^2$
would give zero internal potential, contradicting
the limit $U>0$. Thus the two centered circular vectors
are independent. The equal-mass internal acceleration
matrix is scalar on their two-dimensional centered
space and kills constants. Its three off-diagonal
inverse cubes must be equal.

The angular momentum gives a further restriction on
these cubes. In unit masses the triple's limiting
angular momentum equals $(2i/T)I_{\rm tri}(0)$:
the two circular exponents are $-2,2$ and the
exterior relative motion contributes zero in the limit.
Euler homogeneity gives $U=-(4/T^2)I_{\rm tri}(0)$,
so $L^2=U I_{\rm tri}(0)$. In particular
$U^2 I_{\rm tri}(0)=UL^2$ is real. The three bounded
reciprocals have equal cubes and sum to $U>0$.
If they are distinct their sum is zero. If two are
equal and the third differs by a nonreal cube root
$\omega$, the repeated reciprocal is $U/(2+\omega)$.
Then
\[
 U^2 I_{\rm tri}(0)
    =\frac{(2+\omega)^3}{3}=\pm i\sqrt3 ,
\]
using $I_{\rm tri}(0)=\sum_{\rm tri} r_{ij}(0)^2/3$.
This is impossible. Thus the reciprocals all equal
$U/3$, and $UL^2=9$ follows.

\section{Applying the star calculation to degree twelve}
\label{sec:degree-twelve-star}

Return to the equal-mass rational branch of
Section~\ref{sec:degree-twelve-repeated-triangle}, with one
conjugate pair of finite triangular points, no distance
zeros at infinity, and three distinct pole pairs. Denote
the triangle's positive quadratic by $Q$, and use $K_i/Q$
for the three complementary partial potentials, including
any constant terms in their numerators. Each $K_i$ is a
positive real quadratic, with $\sum_i K_i=UQ$. At the
roots of $Q$ their leading coefficients give the three
inverse-distance ratios of the finite triangle. In
particular they are distinct, by all four profiles of
Section~\ref{sec:simple-finite-zeros}. Therefore no two
$K_i$ are identical.

\paragraph{Three disjoint groups are impossible.}
If all groups have disjoint polar supports, each group
has degrees $(4,2)$ and contributes one pole at each
infinity pair. Each pair therefore has three poles
forming a star. At any such pair the limiting partial
potentials are the reciprocals of the three finite
distances, so they all equal $U/3$ by the star theorem.
The quadratics $K_i-UQ/3$ would then vanish at three
distinct conjugate pairs, making each $K_i/Q$
constant. This contradicts their poles at the finite
triangular points.

\paragraph{A constant companion is impossible.}
If one companion is constant, the other two groups
have disjoint polar supports by the earlier pole count.
Label the triangle distances $r_1,r_2,r_3$, with $r_3$
of degree two and its companion constant $b_3=k_0>0$.
Relabel the other groups and pole pairs so that the
unique star of poles is at $A$, with poles of
$r_1,r_3,b_2$. The pole supports then give
\[
 \begin{aligned}
 &r_1=\frac{QW_1}{AB},\quad b_1=\frac{W_1}{\nu_1 C},
 \qquad
 r_2=\frac{QW_2}{BC},\quad b_2=\frac{W_2}{\nu_2 A},\\
 &r_3=\frac{Q}{\alpha A},\quad b_3=k_0,\qquad
 W_1 K_1=AB+\nu_1 C Q,\quad W_2 K_2=BC+\nu_2 A Q ,
 \end{aligned}
\]
where all scalar coefficients and the real quadratics
$W_1,W_2$ are positive, and
$K_3=Q/k_0+\alpha A$.

At $A$ the finite distances are $b_1,r_2,b_3$ and
they all tend to $3/U$ by the star theorem. Thus
$U=3/k_0$, the ratios $K_i/Q$ all have value $1/k_0$
at $A$, and the $K_i$ lie in the span of $Q,A$.
At $Q$ the leading
inverse coefficients consequently have real ratios.
The golden-ratio relation gives
\[
 \epsilon_1 r_1+\epsilon_2 r_2+\epsilon_3 r_3
      =hQ^3/(ABC),\qquad \epsilon_i\in\{1,-1\},\quad h\ne0 .
\]

At $A$ the leading ratio of $r_1$ to $r_3$ is a
positive multiple of $C/B$, since the product identity
gives $W_1=\nu_1 k_0 C$ at its root. The leading
ratio of $b_2$ to $r_3$ has phase $BC/Q^2$ there
by the second product identity. The three leading
star distances have distinct cube-root phases. These
two ratios therefore have opposite cube-root phases,
so their product, a positive multiple of $C^2/Q^2$,
is positive real. This makes $C/Q$ real at $A$ and
hence $C$ is in the real span of $A,Q$. Choose real
coordinates in which $A,Q,C,K_1,K_2$ are all even.

Multiply the golden-ratio relation by $ABC K_1K_2/Q$
and use the two product identities. Its only term
that can contain an odd part in $z$ is
\[
 B C\bigl(\epsilon_1 A K_2+\epsilon_2 A K_1
                +\epsilon_3 K_1K_2/\alpha\bigr).
\]
The factor in parentheses is nonzero, since at a root
of $A$ its last term is nonzero. Thus $B$ is even.
The product identities then make $W_1,W_2$ even, so
all distances are invariant under $z\mapsto -z$.
They cannot generate the rational function field.
This rules out a constant companion.

\paragraph{Two disjoint groups are impossible.}
It remains that two groups have disjoint polar supports
and all six distances are nonconstant. Use $r_3,b_3$ for
the shared-pole group, with poles $A+B$ for $r_3$ and
$B$ for $b_3$. Each of the two disjoint groups contributes
one pole at every infinity pair. Thus $A$ is the unique
pair with three poles, forming a star. In addition to
$r_3$, one of the other two poles must be a triangle
edge and one a companion: three triangle edges do not
form a star, and the two companions alone are incident
to the exterior body, which is not an endpoint of $r_3$.
Label these other poles as $r_1,b_2$. Then $b_2$ has
poles $A$ and $r_2$ has poles $B+C$. Write $R$ for the
other pole pair of $r_1$ and $P$ for the pole pair of
$b_1$. Thus either $(P,R)=(B,C)$ or $(C,B)$.

The partial potential of the shared group is $kB/Q$,
and the ratio $r_3/b_3$ is $tQ/A$, with $k,t>0$.
The distances at issue have the forms
\[
 \begin{aligned}
 r_3&=\frac{Q}{kB}\left(1+\frac{tQ}{A}\right),\\
 r_1&=\frac{QW_1}{AR},\qquad W_1K_1=AR+\nu_1 P Q,\\
 b_2&=\frac{W_2}{\nu_2 A},\qquad W_2K_2=BC+\nu_2 A Q ,
 \end{aligned}
\]
with positive scalar coefficients. At a point of $A$
write $h_i=K_i/Q$ for the finite limiting partial
potentials, so $h_3=kB/Q$. The leading ratio $r_1/r_3$
is a positive multiple of $PB/(RK_1)$, and the leading
ratio $b_2/r_3$ a positive multiple of $B^2 C/(Q^2 K_2)$,
by the two product identities at $A$. These ratios must
be the two opposite cube-root phases by the star theorem.

The star theorem gives $h_i=U/3$ for all three.
The pair $(P,R)=(C,B)$ is impossible: the quotient
of the second pole ratio by the first is then a
positive multiple of $h_3^2 h_1/h_2$, whereas two
distinct cube-root phases have nonreal quotient.
In the case $(P,R)=(B,C)$,
all $K_i-UQ/3$ are multiples of $A$ and $K_3=kB$,
so $A,B,Q,K_i$ can all be made even by real simultaneous
diagonalization of $A,Q$. At the roots of $Q$ the three
inverse-distance ratios are real, hence golden. Thus
$\sum_i\epsilon_i r_i=hQ^3/(ABC)$ with
$\epsilon_i\in\{1,-1\}$ and $h\ne0$. Multiply by
$ABC K_1K_2/Q$. Since $r_2=QW_2/(BC)$, the product
identities above show that the only possibly odd term
is
\[
 C\left(\epsilon_1 AB K_2+\epsilon_2 AB K_1+
                 \epsilon_3 (A+tQ)K_1K_2/k\right).
\]
The coefficient of $C$ is nonzero: at a root of $A$
only the last term survives, and $Q,K_1,K_2$ are all
nonzero there. Therefore $C$ is also even. Then so
are $W_1,W_2$ and all distances, contradicting
generation of the rational function field.

This excludes the rational branch with one conjugate
triangle pair and no zeros at infinity. Along with
Section~\ref{sec:degree-twelve-repeated-triangle},
it excludes every equal-mass degree-twelve curve with
exactly two triangular points when all distance zeros
are finite. The total number of triangular points is
even in this setting: each real component has even
triangle count by the complementary-group parity
argument, and the nonreal points occur in conjugate
pairs. There is at least one triangular point by
Section~\ref{sec:degree-twelve-infinity}. Thus if no
distance vanishes at infinity, at least four finite
triangular points are necessary.

\section{How many distances can diverge at an infinity point}
\label{sec:count-poles-infinity}

Suppose no signed distance vanishes at a point over
infinity on a one-dimensional orbit closure. For any
positive masses, at most four distances can have the
maximum pole order there. If exactly four distances
have that order, the other two edges must be
complementary.

\paragraph{Estimates at a body incident only to maximal poles.}
Let $z$ be a local parameter on the signed-distance
normalization and $n\ge1$ the maximum pole order.
Orient by a reference edge with pole order $n$.
The rescaled moving-frame positions $z^n Q$ are
bounded and holomorphic in a local square-root
parameter. In fact the along-edge coordinates are
holomorphic in $z$ from the scaled Gram entries and
nonzero scaled reference length. For the perpendicular
coordinates one can take a square root of a nonzero
Gram entry and recover all others by products. If
the leading configuration has rank two, such an entry
is a unit and no ramification is needed. If it has
rank one, the perpendicular coordinates of $z^n Q$
are $O(z^{1/2})$. Accordingly
\[
 \langle Q_z,Q_z\rangle_m=O(z^{-2n-1}).
\]
In the rank-two case the coefficient of order
$-2n-2$ vanishes by the leading inertia identity.
In rank one that coefficient vanishes in the
along-edge coordinates and the squared perpendicular
derivatives already have order at least $-2n-1$.

Suppose there is a body $i$ with all its incident
distances of pole order $n$, and a circular component
of its centered position has a nonzero leading
coefficient at $z^{-n}$. In the moving frame the
force on that component divided by the component
itself is $O(z^{3n})$. This follows from the
$O(z^{-n})$ bound for the position differences.
Use the time and angle differentials with
$\mathcal A=\langle JQ,Q_z\rangle_m$.
If the pole order of $\mathcal A$ exceeded $n+1/2$,
its square would dominate $\langle Q_z,Q_z\rangle_m$,
so $dt/dz$ would have that same pole order and the
angular speed would tend to
$(L\pm i\sqrt{IU-L^2})/I\ne0$.
All time derivatives of the normalized Laurent factor
of the position would be lower order in its acceleration.
In particular the acceleration divided by the inertial
coordinate would have a nonzero limit
$-\dot\theta_\infty^{\,2}$, contrary to its force ratio.
Thus the pole order of $dt/dz$ is at most $n+1/2$.
It is at least one by the finite-time integral estimate
in Section~\ref{sec:simple-star-poles}, which applies
because all signed inverse cubes are bounded.

Write $dt/dz=Tz^{-k}(1+o(1))$, with
$1\le k\le n+1/2$, $T\ne0$. For the nonzero leading
component, let $\delta_i^\pm$ be the time logarithmic
derivative of $Q_i^\pm$. Its leading term is
$-n z^{k-1}/T$. The logarithmic derivative of the
inertial position is
$\delta_i^\pm\pm i\dot\theta$. If $\dot\theta$
had order less than $k-1$, its square in the
acceleration ratio would dominate its time derivative
and every term involving $\delta_i^\pm$. Its order
would also be strictly below that of the force
ratio $O(z^{3n})$. Thus
$\dot\theta=O(z^{k-1})$ and we can write
\[
 \delta_i^\pm\pm i\dot\theta
    =c_\pm z^{k-1}+o(z^{k-1}).
\]
The constants are common to all eligible bodies for
each sign because both $n$ and $\dot\theta$ are common.
The sum of the two sign coefficients, when both exist,
is $-2n/T$. In the acceleration divided by this
position component the coefficient at order $2k-2$
is $c_\pm^2+(k-1)c_\pm/T$. It must vanish because
$2k-2<3n$. Hence
\[
 T c_\pm\in\{0,-(k-1)\}.
\]
The estimates hold for Puiseux expansions of the
differentials, so vanishing of a displayed coefficient
simply raises its order.

\paragraph{Excluding the two pole patterns.}
If five or six distances have order $n$, there are
two bodies each incident only to order-$n$ poles.
Their mutual leading square is nonzero, so among
these bodies there is a nonzero leading plus component
and a nonzero leading minus component. The two
coefficient conditions would give
$T(c_++c_-)=-2n$, while each term is zero or
$-(k-1)$ with $k-1<n$. This is impossible.

Now suppose four distances have maximal pole order
and the other two edges are adjacent, say $12,23$.
At least one distance is finite, since if all diverged
the potential would tend to zero. Label the finite
edge $23$. In the leading rescaled shape both
$12,23$ have zero squares and $13$ has a nonzero
square.
Thus the two zero squares arise from opposite
vanishing circular components: a true coincidence
or two vanishing components of the same type would
also make $13$ zero. Body $4$ is incident only to
maximal poles and has a nonzero leading centered
position. Otherwise the leading triple would itself
be centered, with inertia proportional to its
nonzero sole leading square $s_{13}$. This would
contradict the zero leading total inertia.

Consequently the estimates above apply and in
particular the angular speed is bounded. Choose
the circular signs so the leading plus difference
of edge $12$ vanishes. Its moving-frame relative
plus coordinate is $o(z^{-n})$. Its acceleration
in that frame, including rotation terms, is also
$o(z^{-n})$, since $d/dt$ is $O(z^k)d/dz$ with
$k\ge1$ and the angular speed and acceleration are
bounded. But the force from the finite edge $23$
on body $2$ has a nonzero plus coefficient at
order $-n$, since its leading minus difference
vanishes instead. The edge $12$ has only a lower
order plus force, even if it has a pole of lower
order, and all other forces are lower because
their distances diverge. Thus the relative
equation for edge $12$ is impossible.

\paragraph{Counting the triangular points at degree twelve.}
For four equal masses at squared-distance degree
twelve, assume all distance zeros are finite.
If $D_\infty$ is reduced, it consists of three
conjugate pairs, each supporting at most four simple
poles. Thus the sum of the six pole degrees is at
most $24$. If $D_\infty=A+2B$, at $A$ there are
at most four simple poles, and at $B$ there are
at most four double poles and at most one other
simple pole when there are four double poles,
since at least one distance is bounded. The sum of
the pole degrees is at most $26$. Each triangular point
contributes three to the total zero degree, so in
either case the number of such points is at most
eight and is even by the complementary-group parity
argument. It is at least four by
Section~\ref{sec:degree-twelve-star}. Hence the
number is four, six or eight.

If there are eight such points and $D_\infty$ is
reduced, equality in the degree count forces four
poles at every infinity pair and no double-zero
points. At each infinity pair the two finite
distances are complementary. Thus each complementary
edge group's two distances have identical polar
supports. Their zero counts sum to eight, one at
each triangle across the group, so both distances
have degree four. Each of the four triangle labels
occurs exactly twice: if $n_i$ counts omissions of
body $i$, an edge $ij$ vanishes at $8-n_i-n_j$
triangular points, here equal to four for every
edge.

\paragraph{Eight triangular points with a repeated infinity pair.}
For $D_\infty=2A+B$, a complementary group must
have combined pole degree at least eight to supply
one zero at each triangle. Count orders once per
conjugate pair, so the group needs total order at
least four. If there are four double poles at $A$,
they form a cycle, leaving one complementary group
with total order at most one there, since at least one
distance is bounded. That group acquires at most
two more at $B$, a contradiction. Otherwise the
total order at $A$ is at most eight, and at $B$ it
is at most four. Eight triangles exhaust their sum,
so there are three double poles at $A$ and four
simple poles at $B$. The double poles form a star,
giving one double pole in each group. The group
bounded at $B$ can then have total order at most
three, again a contradiction.

\paragraph{Six triangular points on a rational curve with simple poles.}
In this case the six points form three conjugate pairs.
Each complementary group accounts for one zero at each
triangular pair and two more zeros for each shared
double-zero pair, counting in conjugate pairs. Thus the
total number of pole incidences over the three infinity
pairs is $9+2D$, where $D$ is the total number of
conjugate double-zero pairs. The bound of four poles at
each infinity pair gives $D\le1$. Each infinity pair
has at least two poles to cancel leading inertia.

If $D=0$, the pole counts must be $(2,3,4)$ or $(3,3,3)$.
In the latter case each infinity pair is a star with
one pole from each complementary group. If no distance
is constant, the two distances in each group account
for one and two pole pairs, respectively. Since there
are no double-zero pairs, each triangle label occurs
at most once: a repeated label among three triangles
would leave a constant edge. The three larger-degree
edges therefore form a star, centered at the body
omitted by none of the triangles. In a star of poles
there are either zero or two of their three smaller-degree
companions. Since each companion has just one pole pair,
the three stars cannot account for their odd total of
three poles. If one distance is constant, the triangle
labels have multiplicities $(2,1,0,0)$ up to permutation:
$(3,0,0,0)$ would give three constant distances, which
already forces rigidity. Label the repeated omission $1$
and the single omission $2$. The edge $34$ then has
three pole pairs, so all stars contain it and are centered
at $3$ or $4$. But edges $13$ and $14$ each have just
one pole pair and are present in every star centered at
$3$ and $4$, respectively. This accounts for at most
two stars. Thus $(3,3,3)$ is excluded in both cases.

If $D=1$, the counts are $(3,4,4)$. In either surviving
pattern there is exactly one star. At four-pole points
each complementary group contributes zero or two poles.
In the $(2,3,4)$ case the two-pole point must be a
single complementary group as well: the total incidence
in each group is odd, and the star already contributes
one in every group. Therefore every group has identical
pole supports for its two members away from the star.
The member pole at the star has one more pole pair,
and therefore one more triangular zero pair, than its
companion. Their triangular counts are two and one,
so the triangle labels are distinct. The three edges
with two triangular zero pairs form a star, namely
the three poles at the unique three-pole infinity point.

\section{Limits with four simple poles and two bounded binaries}
\label{sec:degree-twelve-four-poles}

Let the four masses be one. Suppose exactly four signed
distances have simple poles at an infinity point, and
the other two have finite nonzero limits. Their edges
are complementary by Section~\ref{sec:count-poles-infinity}.
In a frame oriented by a diverging distance, scale the
positions by a local parameter $z$. If the two pair
centers have different leading positions in this scaled
frame, then $UL^2=1+\beta+5\beta^2/8$ for $\beta=4^{1/3}$.
If their leading positions agree,
the signed pole coefficients within each complementary
group of cross distances are opposites.

\paragraph{Time and the two relative pairs.}
Write $u=q_2-q_1$, $v=q_4-q_3$, and $W$ for the center
of $34$ relative to that of $12$. In these Jacobi variables
the inertia is $(u^+u^-+v^+v^-)/2+W^+W^-$. In the
leading scaled configuration the two finite-edge squares
are zero and the four other squares nonzero. Its Gram
matrix has rank two: a rank-one configuration would
identify the endpoints of each bounded pair, so the four
leading squares would coincide and could not sum to zero.
The moving-frame coordinates are therefore Laurent series
with integer powers and at most simple poles, by the same
Gram reconstruction as in Section~\ref{sec:simple-star-poles}.
The squared frame derivative has pole order at most two
by leading inertia, and $\mathcal A=\langle JQ,Q_z\rangle_m$
has at most a double pole.

If the leading Laurent vector of $W$ is nonzero, its
force comes only from the four diverging distances.
A double pole of $\mathcal A$ would give a nonzero
limiting angular speed with $dz/dt=O(z^2)$, as in the
star proof. In the moving-frame equation for $W$ the
term $-\dot\theta^2 W$ would then have an uncanceled
simple pole, contrary to the $O(z^2)$ force. If the
leading vector of $W$ is zero, its frame position is
holomorphic and also contributes no double pole to
$\mathcal A$. The other contributions to $\mathcal A$
are angular forms of $u,v$, each a constant multiple
of the finite squared length times a difference of
circular logarithmic derivatives. They have at most
simple poles. So in either case $dt/dz$ has at most
a simple pole, and it must have one by the finite-time
integral estimate, because none of the distances vanishes.
Write
\[
 dt/dz=T/z+O(1),\qquad d\theta/dz=\Theta/z+O(1),\quad T\ne0.
\]

\paragraph{Different leading centers.}
Suppose the scaled leading $W$ is nonzero. Its leading
square is zero by inertia, so choose the circular signs
with nonzero leading minus component. Its weak external
force requires its leading inertial exponent
$-1-i\Theta$ to be zero, as for the exterior body in
the star proof. Thus the boost makes $W^-$ bounded
with nonzero value $w_0$ and $W^+$ at most a simple
pole. The inertial centroid force is $O(z)$ in plus
and $O(z^3)$ in minus. The simple pole of $W^+$ is
therefore excluded and $W^-=w_0+O(z^3)$.

Neither pair can have a nonzero leading minus component
in the scaled frame. Such a component would remain
finite nonzero in the inertial frame, so its other
component would also have a finite nonzero limit by
the bounded length. The inertial acceleration would
tend to zero in both components, whereas the internal
binary force has nonzero limit and the crossing forces
are $O(z)$ and $O(z^3)$.
Thus each pair's inertial circular components have
powers $z^{-n_j},z^{n_j}$ times holomorphic units,
where $n_j=2$ if the scaled plus component is nonzero
and $n_j=1$ otherwise. In the latter case both moving
frame components are units because their product is a
nonzero limiting square. At least one pair has $n_j=2$:
if neither did, the leading plus differences of all
four cross edges would vanish. The leading binary
equations give $n_j^2/T^2=-2/r_j(0)^3$ for the two
bounded signed distances.

Both indices cannot be two. To see this, put
$S=\sum_{\rm cross}1/a_{ij}$ with
$a_{ij}=\lim z r_{ij}$ for the four poles. The
first coefficient of the exterior inertia $W^+W^-$
is $-T^2S$, by the center equation
\(\ddot W=\sum_{\rm cross}(q_i-q_j)/r_{ij}^3\)
with $i\in\{1,2\}$, $j\in\{3,4\}$. In fact the
leading plus difference in each summand, times
$-w_0$, is $a_{ij}^2$. The coefficient of $z$ of
the exterior plus acceleration is therefore $-S/w_0$.
Thus the sum of the internal inertia derivatives is
$T^2S$. If both indices are two the binary potential
derivatives sum to $2S$, using their common central
configuration multiplier $4/T^2$. Constancy of the
total potential then gives $3S=0$.

With two nonzero scaled plus differences, say $p,q$,
the four leading cross squares are proportional to
$-p+q,-p-q,p+q,p-q$. In particular
$a_{24}=\epsilon i a_{13}$ and
$a_{23}=\eta i a_{14}$ for $\epsilon,\eta\in\{1,-1\}$.
The equation $S=0$ would give
$a_{14}/a_{13}=-(1-\eta i)/(1-\epsilon i)$, whose
square is $1$ or $-1$. Thus the first two cross
squares agree or are opposite, forcing $p=0$ or $q=0$,
a contradiction. Hence one index is one and the
other is two.

Let $r_s,r_\ell$ denote the respective finite signed
limits, and put $\beta=r_s/r_\ell$, so $\beta^3=4$.
The exterior contribution to $L$ tends to zero and
the two binary contributions are their inertias times
$i/T$ and $2i/T$. Using $T^2=-2 r_\ell^3$ and
$U=1/r_s+1/r_\ell$ gives
\[
 UL^2=\frac{(\beta+1)(\beta^2+2)^2}{8\beta}
     =1+\beta+\frac58\beta^2 ,
\]
where the last identity uses $\beta^3=4$.
The nonreal two choices for $\beta$ give nonreal
values because $4^{1/3}<8/5$. Reality of $U,L$
therefore gives $\beta=4^{1/3}$ and $UL^2<21/5$.
The leading cross squares depend only on the sign
of the endpoint in the binary with index two,
since only that binary has nonzero scaled internal
motion and $W^-$ has nonzero limit. Interchanging
both endpoints with their complementary partners
reverses that sign. Thus within each complementary
cross group the leading signed pole ratio is $i$
or $-i$.

\paragraph{Identical leading centers.}
Now suppose the leading Laurent vector of $W$ is zero.
The leading internal differences of the two pairs
must be nonzero null vectors of opposite circular
types. Otherwise every leading cross square would
be zero. Choose signs so in the moving frame $u^+$
and $v^-$ have simple poles, with leading coefficients
$p,q$ respectively. Then $u^-$ and $v^+$ have simple
zeros by the finite nonzero squares.
The four leading cross squares have the form
$a_{ij}^2=-\sigma_i\delta_j p q/4$, where $\sigma_i$
and $\delta_j$ run through $(-1,1)$ on the two pairs.

In the inertial frame the large components have powers
$z^{-n_1}$ and $z^{-n_2}$ where
$n_1=1-i\Theta$, $n_2=1+i\Theta$. The other powers
are their opposites. Dividing by the corresponding
components, the external relative accelerations at
order $z$ vanish in both large components. In each
small component their coefficient is $-2S/r_j^2$.
For example the leading moving-frame force in the
small component of $u$ is
\[
 \frac q2 z^2\sum_{i,j}\frac{\sigma_i\delta_j}{a_{ij}^3}
   =-\frac{2S}{p} z^2 ,
\]
and division by the leading small component
$r_1^2 z/p$ gives the claim. The other follows by
exchanging the two pairs. The powers and the nonzero
binary force limits give $n_j^2/T^2=-2/r_j^3$.

We first note that the order $z$ coefficient of
$W^+W^-$ is zero. The moving-frame center separation
is holomorphic. If both its components vanish at
zero this is immediate. If one does not vanish, its
leading inertial exponent $\pm i\Theta$ must be zero
from the crossing force, which is $O(z^2)$ in the
moving frame. With $\Theta=0$ the inertial $W$ is
holomorphic and the same force requires both order
$z$ coefficients to vanish. Thus the two internal
inertia derivatives satisfy $I_1'+I_2'=0$ at the end.

For either binary let $n=n_j$ and $\xi$ be the relative
order $z$ coefficient of its squared length. Let $P_1$
and $Q_1$ be the relative order $z$ coefficients
in its large and small components after the factors
$z^{-n}$ and $z^n$, so $\xi=P_1+Q_1$.
Write $d/dt=(z/T)(1+\gamma z+O(z^2))d/dz$.
The order $z$ equations, after the leading binary
force is subtracted and the equations are multiplied
by $T^2$, are
\[
 \begin{aligned}
 (1-2n)P_1+\gamma n(2n-1)+\tfrac32 n^2\xi&=0,\\
 (1+2n)Q_1+\gamma n(2n+1)+\tfrac32 n^2\xi
     &=-2T^2 S/r_j^2.
 \end{aligned}
\]
The factor $3/2$ comes from the variation of
$(r_j^2)^{-3/2}$. Eliminating $P_1,Q_1$ and using
$I_j'=r_j^2\xi/2$ gives
\[
 (n_j^2-1) I_j'=-(2n_j-1)T^2 S.
\]
Since $I_1'+I_2'=0$ and $n_1+n_2=2$, the two
equations imply
\[
 \bigl((2n_1-1)(n_2^2-1)+(2n_2-1)(n_1^2-1)\bigr)S
   =-6(n_1-1)^2S=0 .
\]
If $n_1=1$, its own equation already gives $S=0$.
Therefore $S=0$ in every case. For the four leading
cross squares, the two members of each complementary
group have equal squares, and the two groups have
opposite squares. The two sums of signed reciprocals
within the groups are real multiples of phases that
differ by $i$. Their sum can vanish only if both do.
This proves opposite signed pole coefficients within
each group.

\paragraph{Excluding six triangular points on the rational simple-pole branch.}
Consider the two remaining pole patterns from
Section~\ref{sec:count-poles-infinity} for a rational
normalization with six finite triangular points and
no distance zeros at infinity. In both, call the star
pair $B$ and let $Q_i$ be the single triangular zero
pair of the smaller-degree member $b_i$ of group $i$,
for $i=1,2,3$. Its companion $r_i$ vanishes on the
other two triangle pairs. At $B$ all $r_i$ have poles
and $b_i$ have value $3/U$, with $UL^2=9$ by the
star theorem.

With pole counts $(2,3,4)$ the shared pairs of the
three groups away from $B$ are $A,C,C$ up to labels.
There are no finite double zeros. Thus $b_i$ is a
positive multiple of $Q_i/P_i$, with $(P_1,P_2,P_3)=(A,C,C)$,
and $r_i$ a positive multiple of $Q_jQ_k/(BP_i)$ with
$j,k\ne i$. At $B$ the $Q_i$ values are positive
multiples of the corresponding $P_i$ values, since
all $b_i(B)=3/U$. The leading coefficients of $r_2$
and $r_3$ at $B$ are then real positive multiples of
the same coefficient of $A/B$. This contradicts the
distinct cube-root phases at a star.

For $(3,4,4)$, one group has a common double-zero
pair $D$. Label it $1$ and use $A,C$ for the two
four-pole points. Group $1$ has its shared polar
supports at both $A,C$, and groups $2,3$ have
shared poles at $A$ and $C$, respectively. Thus,
up to positive constants, the distances are
\[
 \begin{array}{lll}
 r_1=DQ_2Q_3/(ABC),& r_2=Q_1Q_3/(AB),&
 r_3=Q_1Q_2/(BC),\\
 b_1=DQ_1/(AC),& b_2=Q_2/A,& b_3=Q_3/C .
 \end{array}
\]
The equality of the bounded values at $B$ implies
$Q_2\in\operatorname{span}_{\mathbb R}(A,B)$ and
$Q_3\in\operatorname{span}_{\mathbb R}(C,B)$, with
nonzero coefficients on $A$ and $C$ respectively.
At the four-pole point $A$ the centers must have
identical scaled leading positions, because the
other case gives $UL^2<21/5$ instead of $9$.
Thus the leading signed ratios $r_1/b_1$ and
$r_2/b_2$ there are both $-1$. Their product is
a positive multiple of $(Q_3/B)^2$ at $A$, so
$Q_3/B$ and hence $C/B$ are real there. This puts
$C$ in the real span of $A,B$. In a coordinate
where those two are even, so are $C,Q_2,Q_3$.
The leading ratio $r_1/b_1$ at the purely imaginary
root of $A$ is a real multiple of $Q_2Q_3/(BQ_1)$.
Since its value is $-1$, $Q_1$ is real at that
root and therefore even too. Finally the partial
potentials of groups $2,3$ are even, so the one
for group $1$ is even by constancy of $U$. Its
numerator after taking out $1/D$ is even and
nonzero, forcing $D$ even. Hence all distances
are even, contrary to generation of the rational
normalization's function field. This excludes
six triangular points on the stated branch.

\paragraph{Invariants when both types of four-pole point occur.}
Put $J=UL^2$ and $K=U^2 I$. Suppose the signed-distance curve
has a simple four-pole point of each type, with finite
nonzero limits for both complementary bounded distances.
At the point with different leading centers,
$J=1+\beta+5\beta^2/8$ with $\beta=4^{1/3}$. In particular
$4<J<21/5$, using $19/12<\beta<8/5$. At the point
with identical leading centers, the exterior
contribution to the limiting angular
momentum is zero. If $\Theta\ne0$, both moving-frame
components of $W$ vanish at zero by the center equation.
The angular form of $W$ in physical time then vanishes
in the limit, since $\dot\theta$ is bounded and
$(dz/dt)W_z=O(z)$. If $\Theta=0$, the frame and inertial center
separations are holomorphic and the inertial time
derivative vanishes at zero.

Let $r_1,r_2$ be the bounded signed limiting distances
at this point and set $v_j=i n_j r_j^2/(2T)$.
The two large components have opposite circular
signs, so the limiting angular momentum is
$v_1-v_2$, up to an overall sign. The binary
equations give $v_j^2=r_j/2$, hence
\[
 (2L^2-r_1-r_2)^2=4r_1r_2.
\]
For $\Theta=0$ we have $n_1=n_2=1$ and
$r_1^3=r_2^3$. If the distances agree, $L=0$.
Otherwise put $\eta=r_2/r_1$, a nonreal cube
root of unity. Using $U=r_1^{-1}+r_2^{-1}$
and $T^2=-r_1^3/2$ gives
\[
 J=\frac{(1+\eta^{-1})(1-\eta^2)^2}{2}=\frac32 .
\]
Both values contradict $J>4$. Thus $\Theta\ne0$ and
the exterior inertia also vanishes in the limit,
giving $I=(r_1^2+r_2^2)/2$. With
$p=U(r_1+r_2)=U^2 r_1r_2$, the two invariant
equations become
\[
 K=\frac{p^2-2p}{2},\qquad (2J-p)^2=4p .
\]
On the real physical arc, $\sum_{i<j}r_{ij}^2=4I$.
The harmonic mean of the six distances is at most
their quadratic mean, giving $K\ge54$. The two
values of $p$ are $(\sqrt{1+2J}\pm1)^2$. The smaller
one is below $5$ since $J<21/5$, and would give
$K<25/2$. Thus the only possible pair of invariants
is
\[
 J=1+\beta+\frac58\beta^2,\qquad
 K=\frac{p^2-2p}{2},\qquad
 p=(\sqrt{1+2J}+1)^2 .
\]
In particular $4<p<17$ and $K<145$. The values
$Ur_1,Ur_2$ are the distinct positive real roots of
$w^2-pw+p$, since their sum and product both equal
$p>4$.

\paragraph{Six triangular points in positive genus.}
Assume all distance zeros are finite and the infinity
divisor is reduced. Let $d_j$ count the finite complementary
double-zero points in group $j$, including real points.
At six triangular points the sum of the two pole degrees
in this group is $6+2d_j$, since each triangle has one
edge in the group. Thus this group contributes $3+d_j$
poles across one representative of each of the three
conjugate infinity pairs. There are at least two and at
most four poles at each pair. The possible sorted counts
are
\[
 (2,3,4),\quad(3,3,3),\quad(2,4,4),\quad
 (3,3,4),\quad(3,4,4),\quad(4,4,4).
\]
At a three-pole pair the poles form a star, with one edge
in each complementary group. At a four-pole pair the
poles consist of both members of each of two groups.

For $(3,3,4)$, the group omitted at the four-pole pair
gets only two poles, fewer than three. For $(4,4,4)$,
each group has an even number of poles, so $d_j$ is
odd. Since $\sum_j d_j=12-9=3$, each $d_j=1$ and
both members of every group have degree four. Every
edge would then occur in three triangles. With $n_i$
the number of triangles omitting body $i$, this would
give $6-n_i-n_j=3$ for every edge $ij$, requiring
$n_i=3/2$ for all $i$.

For $(3,3,3)$, there are no double zeros and the two
pole degrees of every group sum to six. If each group
contains a constant distance there are already two
fixed distances, which force rigidity. Otherwise some
distance has degree two and is bounded at two stars.
The star limit gives value $3/U$ at both conjugate
pairs, exceeding the degree of that distance.

For $(2,3,4)$, the total number in each group is three.
The star contributes one in each group and the four-pole
pair contributes two in each of two groups. Those two
groups therefore have identical polar supports with one
pole member at the star. Their products have the same
pole divisor and the same zero divisor, the six
triangular points. The products are positive multiples
of each other by positivity on the physical arc.
The bounded member of each group tends to $3/U$ at
the star, so the ratio of the two leading pole coefficients
there is positive real, contrary to the star phases.

For $(3,4,4)$, the star gives $UL^2=9$, so the two
four-pole pairs must have identical leading centers.
The counts $3+d_j$ are all odd, since each group
gets one pole at the star and zero or two at each
four-pole pair. Hence each $d_j$ is even. Their sum
is two, so two of the groups have $d_j=0$ and one
four-pole pair each. Their group sums have poles only
at the star pair, since the leading pole coefficients
cancel at the four-pole pairs. Their leading ratio at
the star is a nonreal cube-root phase. In positive
genus the real functions with poles bounded by this
degree-two pair span a space of dimension at most
two, including the constants. Two functions with
such poles have real leading ratio. This contradiction
excludes the pattern.

\paragraph{Six triangular points with pole counts $(2,4,4)$.}
Label the two-pole pair $A$ and the four-pole pairs
$B,C$. There is one double-zero point $P$. The two
groups without a double zero have odd counts, so
each supplies one pole at $A$ and two at one other
pair. The group with the double zero has four poles
across the three pairs, two each at $B,C$. Denote its
distances by $r_*,b_*$. Write $(r_B,b_B)$ for the
group that has poles at $B$, with $r_B$ also polar
at $A$ and $b_B$ of degree two. Define $(r_C,b_C)$
analogously. The groups $(r_B,b_B)$ and $(r_C,b_C)$
are bounded at $C$ and $B$, respectively.

If both $B$ and $C$ have identical leading centers,
the sums $r_B+b_B$ and $r_C+b_C$ have poles only
at $A$. There the inertia identity gives leading
ratio $i$ or $-i$ between the two poles. As above,
the positive-genus bound on $L(A)$ instead gives a
real ratio.

If exactly one of $B,C$ has identical leading centers,
say $C$, the mixed invariant calculation gives
$W=O(z)$ in the moving frame at $C$. The difference
of the squares of the two polar distances $r_*,b_*$
is bounded, because it is the scalar product of $W$
with a linear combination of the internal differences,
which have at most simple poles. Their difference
has a simple pole, so their sum vanishes at $C$.
It also vanishes to order at least two at $P$:
it is the product $r_*b_*$ times the partial potential,
which is holomorphic at the double zero. But that sum
has a pole divisor of degree two, at $B$ alone. It
cannot have these four zeros counted with multiplicity.

It remains to consider different leading centers at
both $B$ and $C$. Let $\alpha_B,\delta_B$ be the
values of $r_B,b_B$ at the conjugate points of $C$,
and let $\alpha_C,\delta_C$ denote the values of
$r_C,b_C$ at $B$. These values are real and positive
by the different-center limits. Then $f=b_B-\delta_B$
has divisor $C-B$, and $b_C=\delta_C+\mu/f$ for some
nonzero real $\mu$. The function
\[
 F=\frac{r_B-\alpha_B}{f}
\]
has simple poles at $A$ alone: the numerator vanishes
at $C$ and its poles at $B$ cancel those of $f$.
At the two points of $B$, $F$ takes the distinct values
$i,-i$, from the leading coefficients of the polar
group. Thus $F$ is not rational in $f$, which has a
pole at both points of $B$. Similarly the ratio
$(r_C-\alpha_C)/(b_C-\delta_C)$ has poles at $A$
alone. It equals $aF+b$ for real constants $a\ne0,b$,
by the dimension bound on $L(A)$.

Both products $r_B b_B$ and $r_C b_C$ have zero
divisor the six triangular points. Their pole divisors
are $A+2B$ and $A+2C$, respectively. Hence their
ratio is $k f^2$ for a nonzero constant $k$ and
\[
 (\alpha_B+fF)(\delta_B+f)
 =k f^2\bigl(\alpha_C+\mu(aF+b)/f\bigr)
          (\delta_C+\mu/f).
\]
Since $F$ is not rational in $f$, its two
coefficients must agree as polynomials in $f$.
On the left the coefficient is $f(\delta_B+f)$,
whereas on the right it is $k\mu a(\delta_C f+\mu)$.
They have different degrees. This rules out the
last six-triangle pattern in positive genus.

\paragraph{Eight triangular points with simple poles.}
Suppose a degree-twelve squared-distance curve has
eight triangular points, all distance zeros finite,
and reduced infinity divisor. The pole count from
Section~\ref{sec:count-poles-infinity} gives four poles
at each point at infinity. Each complementary group
has two members of degree four with the same pole
divisor. Thus the group is finite at exactly one
conjugate infinity pair. Write $h$ for the sum of
the two signed distances within a group. At an
infinity point with identical leading centers where
the group has poles, those poles cancel in $h$.
Complex conjugation preserves this cancellation
and the type of each four-pole point.

Write the groups as $(r_j,b_j)$, with sums $h_j$.
The function
\[
 \sum_j h_j^2-4I=2\sum_j r_jb_j
\]
is positive on the physical arc and vanishes at each
of the eight triangular points, since one distance
in each group vanishes there. The group sums are
holomorphic at every point where the leading centers
agree. If at most one conjugate infinity pair has
different leading centers, the function has at most
four poles counted with multiplicity, a contradiction.
Consequently at least two of the three infinity
pairs have different leading centers.

\paragraph{Genus on the eight-triangle branch.}
Suppose the normalization has positive genus. Label
the infinity pairs $A,B,C$ and choose $A$ to have
different leading centers. Its bounded group has
distances $r,b$ with limiting values $\alpha,\delta$,
both positive real by the different-center formula.
They have pole divisor $B+C$. The real functions
$r-\alpha,b-\delta$ belong to $L(B+C-A)$ and are
independent, since their leading ratio is $i$ or $-i$
at any different-center point of $B$ or $C$.
The pole bound as sections is two, and a degree-one
map would make the normalization rational. Thus
their ratio $f_A$ gives a degree-two map. Its fibers
are linearly equivalent to $B+C-A$, since attaining
degree two leaves no common zero divisor in these
two sections.

If all three pairs have different leading centers,
the four points of $B+C$ exhaust the two fibers of
$f_A$ over $i,-i$. Thus $B+C\sim2(B+C-A)$, giving
$A+B+C\sim3A$. Permuting the pairs also gives
$A+B+C\sim3B$. Let $\mathcal T$ be the sum of the
eight triangular points. The product in the group
bounded at $A$ has divisor $\mathcal T-2(B+C)$.
Each triangle contains exactly one edge from the
group, and the degree count uses all its zeros.
The product in the group bounded at $B$ similarly
has divisor $\mathcal T-2(A+C)$. Comparing gives
$2(A-B)\sim0$, which together with $3(A-B)\sim0$
gives $A\sim B$. Since $A\sim B+C-A$, this makes
$B$ a fiber of $f_A$: in positive genus the complete
linear system of a degree-two fiber is its pencil,
by Riemann--Roch in genus one and Clifford's theorem
in higher genus. But the two points of $B$ take
distinct values $i,-i$ under $f_A$.

\paragraph{Exactly two pairs with different leading centers.}
Suppose exactly two infinity pairs, $A,B$, have different
leading centers. At $C$ both moving-frame components of
$W$ are $O(z)$ by the mixed invariant calculation. The
difference of the squared distances in either polar
complementary group at $C$ is, up to sign, $2W\cdot(u+v)$
or $2W\cdot(u-v)$. This is bounded since $u,v$ have at
most simple poles. The difference of the signed distances
has a simple pole because their leading coefficients are
opposites. Dividing the difference of squares by this
difference shows that the sum vanishes at both points of $C$.

The group sum bounded at $A$ thus has zero divisor $C$
and pole divisor $B$, the latter because the leading
ratios at $B$ are $\pm i$. Likewise the group sum bounded
at $B$ has zero divisor $C$ and pole divisor $A$. Hence
$A\sim B\sim C$. In positive genus this makes $B$ a fiber
of $f_A$: its class is $B+C-A$, whose degree-two linear
system is exactly the fiber pencil. But the two points of
$B$ take distinct values $i,-i$ under $f_A$. With the
preceding exclusion for three such pairs, this
finishes positive genus.

\paragraph{Rational normalization on the eight-triangle branch.}
Suppose the normalization is rational. Write $A,B,C$
also for the positive real quadratics representing the
three conjugate infinity pairs, and let $\Pi$ be the
product of the four real quadratics of the triangular
pairs. For a pair $P$ among $A,B,C$ use $r_P,b_P$ for its
bounded complementary group and $h_P=r_P+b_P$. If $Q,R$
are the two other pairs, then
\[
 r_P b_P=\frac{\kappa_P\Pi}{Q^2R^2},\qquad
 h_P=\frac{S_P}{QR}.
\]
Indeed, the product vanishes once at each triangular
point, since a triangle contains one edge from each
group, and the degree count uses all its zeros.
Here $\kappa_P>0$ follows from physical positivity,
and $S_P$ is a real quartic in homogeneous coordinates.
The bounded distances at their own infinity pair have
distinct positive real values. For different leading
centers this follows from their ratio $4^{1/3}$ after
ordering. For identical leading centers it follows
from the mixed invariant calculation.

If exactly two pairs, $A,B$, have different leading
centers, the preceding vanishing at $C$ gives $h_A$ a
positive multiple of $C/B$ and $h_B$ a positive multiple
of $C/A$. Since $h_A$ is real at the roots of $A$, the
ratio $C/B$ is real there, so $C$ lies in the real span
of $A,B$. Simultaneous real diagonalization makes
$A,B,C$ even in an affine coordinate, as well as
$h_A,h_B$. Write $h_C=K_0/(AB)$ and use subscripts
$e,o$ for the even and odd parts. In the potential
identity $U=\sum_P h_P/(r_Pb_P)$, multiply by $\Pi$
and take the odd part to obtain
\[
 U\Pi_o=AB(K_0)_o/\kappa_C.
\]
In the inertia identity $\sum_P h_P^2-4I=2\sum_P r_P b_P$,
multiply by $(ABC)^2$ and take the odd part to obtain
\[
 C^2(K_0)_e(K_0)_o
 =\Pi_o(\kappa_A A^2+\kappa_B B^2+\kappa_C C^2).
\]
If $(K_0)_o$ is nonzero, substitute the potential
identity and divide by $(K_0)_o$. At a root of $C$, the
left side vanishes, while the right side is
$AB(\kappa_A A^2+\kappa_B B^2)/(U\kappa_C)$.
This is nonzero because $A,B$ are real and nonzero
at the imaginary roots of $C$. Thus $(K_0)_o$ and
$\Pi_o$ both vanish.

If all three pairs have different leading centers,
the four leading squares at a root of $A$ are two
copies of each of a pair of opposite values, with
one of each in both polar groups. The two leading
products have ratio $1$ or $-1$. The product formulas
then make $B/C$ either real or purely imaginary at
the root of $A$, and the same holds cyclically.
These ratios cannot all be purely imaginary. Choose
coordinates with $A=z^2+1$ and $B$ even. If $B/C$
is purely imaginary at $i$, then $C=c(z^2+1)+d z$
for real $c>0,d\ne0$. At a root $i y$ of $B$ we have
$y^2\ne1$, and $C/A$ there has real part $c$. Hence
some ratio is real, putting the three quadratics in
a two-dimensional real span. They can all be made even.

At a root of $P$, the finite product $r_P b_P$ is
positive real, so $\Pi$ is positive real there because
the other quadratics have real nonzero values. Using
$P$ as local parameter, each of the other two groups
therefore has positive real leading product. Within
each polar group the leading ratio is $i$ or $-i$.
A positive product and this ratio make the two leading
coefficients conjugates, with real sum. It follows that
$S_Q$ takes real values at the four imaginary roots
of its two pole factors. Its odd part vanishes there
and has degree at most three, so $S_Q$ is even. This
holds for all three sums, and $U\Pi=\sum_P S_PQR/\kappa_P$,
with $Q,R$ the pairs other than $P$ in each summand,
makes $\Pi$ even as well.

In both cases every complementary group has even
sum and product. Reflection $z\mapsto-z$ must either
fix the two distances of a group or interchange them,
since they are the two roots of the quadratic
determined by that sum and product. At the pair where
the group is bounded, reflection exchanges conjugate
parameter values. Each distance has the same real
value at those conjugate points, and the two values
are distinct. Reflection therefore fixes all six
distances, contradicting generation of the rational
normalization's function field.

This excludes eight triangular points for every genus
under the stated assumptions. The six-triangle analyses
above exclude six points as well. Thus for four equal
masses, all distance zeros finite, and reduced infinity
divisor, the degree-twelve case requires exactly four
triangular points.

\section{Four triangles with finite zeros and simple poles}
\label{sec:four-triangle-poles}

For four equal masses at degree twelve, assume all
distance zeros are finite and the infinity divisor is
reduced. The four triangular points must be real,
one for each omitted body, which excludes rational
normalization. The remaining pole patterns then
exclude positive genus as well.

\paragraph{Two simple poles must be complementary.}
Suppose only $r_{12}$ and $r_{13}$ have simple poles
at an infinity point, with all other distances finite
and nonzero. Multiply the squared distances by $z^2$
for a local parameter $z$. The limiting squares on
$12,13$ are nonzero and opposite by inertia. All
other limiting squares vanish. A planar complex
configuration realizing these leading squares has
bodies $2,3,4$ sharing one circular coordinate.
Indeed their mutual squares are zero, and bodies $2$
and $3$ are distinct because their squared distances
from body $1$ differ. Choose their shared coordinate
to be the minus coordinate. Body $1$ has different
minus coordinate and shares its plus coordinate with
body $4$. The opposite nonzero squares place the plus
coordinates of $2,3$ symmetrically about that of $1$.
Centering gives leading plus and minus vectors
\[
 P=(0,p,-p,0),\qquad M=(-3w,w,w,w),\qquad pw\ne0.
\]
The limiting configuration has rank two, so the
moving-frame reconstruction of
Section~\ref{sec:simple-star-poles} is Laurent in $z$.
Write $Q^+=P/z+P_0+O(z)$ and $Q^-=M/z+M_0+O(z)$.
The finite edges of the triangle $234$ imply that
$(M_0)_2=(M_0)_3=(M_0)_4$, hence $P\cdot M_0=0$.
The coefficient of $z^{-1}$ in the inertia gives
$P_0\cdot M=0$ as well. Therefore the angular form
$\langle JQ,Q_z\rangle_m$ has no double pole.
The squared frame derivative has pole order at most
two as in Section~\ref{sec:simple-star-poles}. The
time differential has at most a simple pole, and the
bounded inverse-cube continuation argument from that
section excludes finite time. Thus $dt/dz=T/z+O(1)$
and $d\theta/dz=\Theta/z+O(1)$, with $T\ne0$.

In the minus component each leading inertial
coordinate has exponent $-1-i\Theta$. Its acceleration
has leading coefficient obtained by multiplying
$M_i$ by $(-1-i\Theta)^2/T^2$, after removing the
common rotation factor. At bodies $2,3$ the only
finite-edge forces come from $234$ and have zero
minus coefficient at order $z^{-1}$, because $M$
is constant there. Their equations force the multiplier
to vanish since $w\ne0$. At body $1$, the finite
edge $14$ gives the nonzero coefficient $4w/r_{14}(0)^3$.
This contradicts its equation.

\paragraph{The bounded distances at two complementary poles.}
Label the two poles $12,34$. In the leading scaled
configuration, the positions of $1,2$ differ in
both circular coordinates. Each of $3,4$ is null
separated from both of them, and the two possibilities
must be distinct since $34$ has nonzero leading
square. The centered leading coordinate vectors are
therefore
\[
 P=(p,-p,p,-p),\qquad M=(w,-w,-w,w),\qquad pw\ne0,
\]
up to exchanging $3,4$. With the same Laurent
notation as above, finiteness of $14,23$ gives
$(M_0)_1=(M_0)_4$ and $(M_0)_2=(M_0)_3$, so
$P\cdot M_0=0$. Finiteness of $13,24$ similarly
gives $P_0\cdot M=0$. Once again the time and
rotation differentials have at most simple poles,
with $dt/dz=T/z+O(1)$ and $T\ne0$.

In the plus coordinate, the leading acceleration
after removing the rotation factor multiplies each
$P_i$ by $(-1+i\Theta)^2/T^2$. For body $1$ the only
finite-edge force with nonzero leading plus
coefficient is from $14$, giving the multiplier
$-2/r_{14}(0)^3$. For body $2$ it is from $23$,
giving $-2/r_{23}(0)^3$. Thus $r_{14}(0)^3=r_{23}(0)^3$.
The minus equations give $r_{13}(0)^3=r_{24}(0)^3$.
If a bounded group has constant sum $h>0$, with
$\eta$ the ratio of its limiting signed distances,
its limiting partial potential is
\[
 \frac{(1+\eta)^2}{\eta h}\in\{4/h,1/h\},\qquad
 \eta^3=1 .
\]
In particular the two bounded groups cannot both
have constant sums $h_1,h_2$. At the pole pair this
would give $U\le4/h_1+4/h_2$. On the physical arc
these groups contribute at least $4/h_1+4/h_2$ to $U$
by positivity, and the polar group contributes
strictly more than zero.

\paragraph{The number of stars.}
At a two- or four-pole pair, the poles occur in
complete complementary groups by the preceding
calculation and Section~\ref{sec:count-poles-infinity}.
At a three-pole pair they form a star. Within each
group, the difference of the two pole degrees equals
the difference of their triangular zero counts,
because the other zeros are shared.

If there is exactly one star pair, the three star
edges each have three triangular zeros and their
companions have one each. Label the star center $4$
and let $n_i$ count triangles omitting body $i$.
For each edge $ij$ outside the star, $4-n_i-n_j=1$.
The three such equations give $n_1=n_2=n_3=3/2$,
a contradiction. If there are three stars, the two
pole degrees in each group sum to six. If both are
positive, one distance has degree two and equals
$3/U$ at the two other star pairs. A degree-two
function cannot take this value at four distinct
points, so each group contains a constant distance.
Two constant distances already force rigidity.

\paragraph{Two stars and a third pair with two poles.}
Let the stars be $A,B$ and the third pair $C$.
Any group whose same member has a pole at both
stars is finite at $C$. Otherwise the companion would
have pole divisor $C$, of degree two, and would equal
$3/U$ at both star pairs. Thus the two stars have
distinct centers, since otherwise $C$ would have no
poles. Name the centers $3$ at $A$ and $4$ at $B$.
The common star edge is $34$, and $r_{12}=3/U$.
Each of the other groups has equal pole degrees for
its two members. The four triangles all contain $34$
and omit bodies $1,2$ twice each. Let $S,T$ be the
degree-two divisors of triangles omitting bodies $1,2$,
respectively, whether or not the points are conjugate.

Label the group absent at $C$ by $13,24$. Put $d=3/U$
and $f=r_{13}-d$. It has divisor $B-A$, since $r_{13}$
is bounded with value $d$ at $B$ and has exactly the
two simple poles at $A$. Likewise $r_{24}-d$ is a
nonzero real multiple of $1/f$. The product $r_{13}r_{24}$
has divisor $S+T-A-B$, equal to that of $r_{34}$,
so $r_{34}$ is a constant multiple of the product.
These four distances thus belong to $\mathbb C(f)$.

Let $r=r_{23}$, $b=r_{14}$, and $g=rb$. Their partial
potential $H=1/r+1/b$ and sum of squares $K=r^2+b^2$
belong to $\mathbb C(f)$ by constancy of potential and
inertia. Then $(Hg)^2-2g=K$. The map $f$ has degree
two, with involution $\iota$. If $g$ is not invariant,
the quadratic gives $g+g\circ\iota=2/H^2$.
At the two conjugate points of $A$ the leading ratios
$r/f$ are the two nonreal cube-root phases by the star
calculation. The bounded member $b$ has value $d$
there. Because $\iota$ exchanges the two simple
poles of $f$, $(g+g\circ\iota)/f$ tends to $-d$ at $A$.
But $H$ tends to $1/d$ there, so $2/(fH^2)$ tends to
zero. Hence $g$ is invariant and so is $r+b=Hg$.
The involution must fix the two distances individually,
since only $r$ has a pole at $A$. All distances are
then invariant, contrary to generation of the function
field of the normalization.

\paragraph{Two stars and a third pair with four poles.}
Both split groups have poles at $C$. Each distance
in these groups has degree four and two triangular
zeros, so each group has two shared double-zero
points. At a star $UL^2=9$, so the four-pole pair
has identical leading centers. Also $\Theta\ne0$
there since $\Theta=0$ would give $UL^2=0$ or $3/2$.
As in the mixed eight-triangle calculation, the
center separation is $O(z)$ in the moving frame
and the two polar group sums vanish at $C$.
Each group sum also vanishes to order at least two
at both shared double zeros, since
$r+b=rb(1/r+1/b)$ and the partial potential is
holomorphic at such a point. This gives at least
six zeros, but the pole divisor of either sum is
$A+B$, of degree four. This excludes two stars.

\paragraph{Four real triangle points.}
With no stars the members of every group have equal
pole degrees. Each edge therefore has two triangular
zeros, so $4-n_i-n_j=2$ for every edge $ij$. This
gives $n_i=1$ for every body. Conjugation preserves
the triangle label, so all four points are real.
The rational normalization has connected real locus
and no real poles. From the positive physical arc,
a first zero anywhere along the real locus would
make the potential diverge. Hence rational
normalization is impossible. In positive genus the
four triangle points must lie outside the real
component of the physical arc.

\paragraph{Two-pole pairs in the absence of stars.}
Let $k_j$ count the polar pairs of group $j$. If
$k_j=1$, both distances are in the real space of
functions with poles bounded by their degree-two
pole divisor. In positive genus this space has
dimension two, including the constants, so the
leading pole ratio is real. That pair cannot have
two poles, where inertia would give a ratio of $i$
or $-i$. Nor can it have four poles with different
leading centers, where the same nonreal ratios occur.
It must have four poles with identical leading centers.
The group sum is then constant by pole cancellation.

For pole counts $(2,2,2)$ all groups have $k_j=1$,
which is impossible at two-pole pairs. For counts
$(2,2,4)$ the $k_j$ are $1,1,2$ in some order.
The two groups with $k_j=1$ have constant sums and
are bounded at either two-pole pair, a contradiction
to the bounded-distance calculation.

For counts $(2,4,4)$ the $k_j$ are $1,1,3$ or $1,2,2$.
In the first case the two groups with $k_j=1$ have
constant sums and are bounded at the two-pole pair.
In the second case the group with $k_j=1$ is polar
at a four-pole pair with identical leading centers.
If the other four-pole pair had different leading
centers, the mixed invariant calculation would give
$W=O(z)$ at the first pair. The difference of
squares argument in Section~\ref{sec:degree-twelve-four-poles}
would then make the constant sum of the degree-two
group vanish there, contrary to physical positivity.
Thus both four-pole pairs have identical leading
centers. The two groups bounded at the two-pole
pair are the degree-two group and the group polar
at both four-pole pairs. In each case both bounded
groups have constant sums, which is impossible.

\paragraph{Three four-pole pairs.}
The $k_j$ are now $1,2,3$ or $2,2,2$. If the
leading centers agree at all pairs, each sum $h_j$
is constant. Then $\sum_j h_j^2-4I$ is constant
and vanishes at every triangle, although it is
strictly positive on the physical arc. Thus at
least one pair has different leading centers.
In the $1,2,3$ case the group with $k_j=1$ has
identical leading centers at its sole polar pair,
as above. The center separation $W=O(z)$ again
forces this group's constant sum to vanish.

Thus each group has $k_j=2$ and is bounded at
exactly one pair. If only one pair has different
leading centers, the group bounded there has
constant sum by cancellation at the other two
pairs. The mixed invariant calculation makes that
sum vanish at its polar pairs, a contradiction.
If exactly two pairs have different leading
centers, the fiber contradiction for $f_A$ in
Section~\ref{sec:degree-twelve-four-poles} applies
unchanged: it uses only the group pole divisors
and the limits at the three pairs.

Suppose all three pairs have different leading
centers. For the group with bounded values
$\alpha,\delta$ at pair $A$, put $X=r-\alpha$,
$Y=b-\delta$ and $f_A=X/Y$. As above $f_A$ is a
degree-two map whose fiber class is $B+C-A$.
The four points of $B+C$ exhaust its two fibers
over $i,-i$, so $B+C\sim2A$ and the fiber class
is $A$. Similarly there is a map $f_B$ whose
fiber class is $B$, with $3A\sim3B$ and $A\not\sim B$.
The classes are distinct because the two points
of $B$ take different values under $f_A$. In
genus at least two both maps would have the same
fibers, since otherwise they give a birational
image of bidegree $(2,2)$ and arithmetic genus one.

In genus one $X^2+Y^2$ belongs to $L(B+C-A)$:
the double poles cancel at $B,C$, and $X,Y$
vanish at $A$. Since $X,Y$ span this space,
$X^2+Y^2=aX+bY$ for constants $a,b$. Substituting
$X=f_A Y$ expresses both $Y$ and $X$ rationally in
$f_A$. Hence the involution of $f_A$ preserves the
triangular points. They are precisely the zeros
of exactly one member of the group, since all
other zeros are shared double zeros. The involution
of $f_B$ likewise preserves them. On the elliptic
curve with a chosen origin these involutions act
by $P\mapsto a_0-P$ and $P\mapsto b_0-P$, where
$a_0,b_0$ are the respective sums of the points
in $A,B$. Their composition translates by the
nonzero three-torsion point $a_0-b_0$. Its orbits
have size three, so it cannot preserve the four
triangular points.

This exhausts positive genus. Thus for four equal
masses any degree-twelve distance curve of a
hypothetical nonrigid constant-inertia orbit must
have a distance zero at infinity or a nonreduced
infinity divisor.

\section{Excluding distance zeros at shape infinity}
\label{sec:equal-mass-infinity-zeros}

For four equal masses, every distance zero on a hypothetical
signed-distance curve occurs at finite shape, at any algebraic
degree. The exclusion below is local to a punctured analytic arc
with meromorphic signed lengths and physical time differential,
and with the fixed physical values of $I,U,L$. For a distance
curve these data are supplied by its phase normalization.
They are also available on a transverse arc of a phase surface.
We take the masses to be one. At shape infinity
let $n$ be the largest pole order and $s$ the largest
vanishing order. If $s>0$, at least two distances have
order $s$ by the potential and at least two have maximal
poles by inertia. Thus there are two, three, or four maximal
pole edges. Write $a_{ij}=\lim r_{ij}/z^s$ on the edges of
order $s$, using a local parameter $z$.

\paragraph{Two maximal poles.}
The leading scaled shapes are the adjacent and complementary
shapes reconstructed in Section~\ref{sec:four-triangle-poles}.
That leading geometry uses only the limit of the squared
distances scaled by $z^{2n}$. Both shapes have rank two, so
the frame positions are Laurent. The remaining edges may
have smaller poles.

For complementary maximal poles $12,34$, the leading plus
force from order-$s$ zeros comes only from $14,23$ and the
minus force only from $13,24$. At least one of these four
terms is nonzero at order $-n-3s$. Each body has at most
one such contribution in each circular component, and the
leading vectors have nonzero entries at all bodies.
For adjacent maximal poles $12,13$ the leading vectors are
$P=(0,p,-p,0)$ and $M=(-3w,w,w,w)$. The only possible
order-$(-n-3s)$ minus force is from $14$, in which case it
is nonzero. Otherwise the order-$s$ edges are in $234$.
Two such edges give a nonzero leading plus force at a leaf.
If all three gave zero leading force, the equations at
$2,3$ would give
$a_{24}^{-3}=a_{34}^{-3}=-2a_{23}^{-3}$.
The ratios $u=a_{23}/a_{24}$ and $v=a_{23}/a_{34}$
would satisfy $u^3=v^3=-2$ and $u+v=-1$ by the
potential. The cube of $u+v$ is $-16$ when $u=v$
and $2$ when they differ, a contradiction.
In either maximal-pole support, some force coefficient at
order $-n-3s$ is therefore nonzero.

Write $dt/dz=Tz^{-k}(1+o(1))$ with $T\ne0$. The angular
differential has at most a simple pole in both supports.
Otherwise the angular speed would have order $a<k-1$,
so its square would dominate all other terms in the
inertial acceleration of every nonzero leading circular
component. After removing the rotation, these accelerations
would have the same order $-n+2a$ and a common nonzero
multiplier on their leading components. All other
acceleration components would have higher order. The
nonzero force at $-n-3s$ requires $2a=-3s$. At adjacent
poles this is impossible in the minus equations of
bodies $2,3$, whose force coefficients at that order
are zero but whose leading minus components are nonzero.
At complementary poles it requires all four nonmaximal
edges to vanish at order $s$, to supply a leading force
in each sign at each body. Then all small circular
differences are $O(z^{2s+n})$. The centered frame
vectors are multiples of $P,M$ up to $O(z^{2s+n})$,
with $P\cdot M=0$. Hence the angular form is
$O(z^{2s-1})$. The angular speed is
$L/I+O(z^{k-1+2s})$, which cannot have the negative
order $a=-3s/2<k-1$ found above.

Thus write $d\theta/dz=\Theta/z+o(z^{-1})$. With
$\lambda_\pm=-n\pm{\rm i}\Theta$, the leading
acceleration of each circular vector at order
$2k-n-2$ is its coefficient times
$\lambda_\pm(\lambda_\pm+k-1)/T^2$. Comparison with
the nonzero force at $-n-3s$ gives $k=1-3s/2$.
A smaller $k$ would require both multipliers to
vanish, even though $\lambda_++\lambda_-=-2n$ and
the roots are then $0,1-k$. A larger $k$ could
not supply the leading force.

At complementary poles, the leading force must
match at both edges of any sign that receives one.
The two edges in each matching therefore have
equal coefficient cubes. If only one matching
vanishes at order $s$, potential cancellation
instead requires opposite coefficients. If both
matchings do, the angular form is $O(z^{2s-1})$
as above, and $k<1$ now gives $\Theta=0$.
The two acceleration multipliers agree and all
four $a_{ij}$ have the same cube. Their reciprocals
cannot sum to zero, since the three cube-root phases
would have to occur with equal multiplicity.

At adjacent poles, the minus equations at $2,3$
force the common multiplier to vanish, so $14$
cannot have maximal vanishing order. The plus
equation at $4$ requires $24,34$ either both to
have order $s$ with equal coefficient cubes or
neither to have order $s$. At least two distances
have order $s$, so both do. If $23$ has smaller
order, potential cancellation requires opposite
coefficients. If all three have order $s$, the
small minus differences and the leading plus
vector $P$ give
\[
 a_{23}^2=2(a_{24}^2+a_{34}^2).
\]
If $a_{24}=a_{34}$, the potential gives
$a_{23}=-a_{24}/2$, contrary to this identity.
Otherwise the three coefficients have the distinct
cube-root phases of one cube, by the potential and
$a_{24}^3=a_{34}^3$. Their squares sum to zero,
again contradicting the identity. This excludes
two maximal poles.

\paragraph{Angular estimates at three or four maximal poles.}
The arguments for these two supports work at any maximum
pole order $n$. The leading scaled shape has rank two,
so the frame positions are Laurent with leading order
$-n$. The leading inertia coefficient vanishes, giving
$\langle Q_z,Q_z\rangle_m=O(z^{-2n-1})$.
In each support below there is a weakly forced coordinate
with a leading order $-m$, $0\le m\le n$, and with force
divided by that coordinate of order at least $2n+m$.
It will be a body coordinate or a cluster separation
coordinate, according to the support.

The angular form cannot have pole order greater than
$n+1/2$. Otherwise its square would dominate the
squared frame derivative and produce a time pole of
that same order with nonzero limiting angular speed. Indeed if
$A=\langle \mathcal J Q,Q_z\rangle_m$, the kinetic identity would give
$(A/(dt/dz))^2\to L^2-IU$. The angular speed could tend to zero
only if $A/(dt/dz)\to L$, which would require $IU=0$.
The leading acceleration divided by the weakly forced
coordinate would be nonzero in the limit, contrary to
its force ratio. Thus $dt/dz=Tz^{-k}(1+o(1))$ with
$k\le n+1/2$ and $T\ne0$. The logarithmic derivative
of the frame coordinate in physical time is
$O(z^{k-1})$. If the angular speed had order smaller
than $k-1$, its square would dominate every other term
in the inertial acceleration ratio. This order would
be smaller than $2k-2\le2n-1$, again contradicting
the force ratio. Therefore the angular differential
has at most a simple pole, and
$d\theta/dz=\Theta/z+o(z^{-1})$.
The leading acceleration multipliers on the two
circular vectors at order $2k-n-2$ are
\[
 \frac{\lambda_\pm(\lambda_\pm+k-1)}{T^2},
 \qquad \lambda_\pm=-n\pm {\rm i}\Theta .
\]
If a force at order $-n-3s$ is nonzero, comparison
forces $k=1-3s/2$. A smaller $k$ would require both
leading multipliers to be zero even though their
exponents sum to $-2n$ and their roots are then
$0,1-k$.

\paragraph{Four maximal poles.}
The two nonmaximal edges must both vanish to the same
order $s$, with opposite leading coefficients by the
potential. If adjacent, their leading differences are
nonzero null vectors of opposite circular types. The
edge between their other endpoints has a maximal pole.
The remaining body has nonzero leading position, since
otherwise the centered leading triple would have nonzero
inertia from the sole maximal pole of that triple.
This leading shape has rank two. The remaining body's
force has order at least $2n$, so it provides the weak
coordinate above with $m=n$. Each leading circular
force is nonzero at order $-n-3s$, giving $k=1-3s/2$.
Both forces vanish on the remaining body, so its
leading position would have to vanish, a contradiction.

If the zero edges are complementary, let $W$ be the
binary center separation. Its square tends to a
nonzero constant by inertia, so its circular coordinates
have orders $m,-m$ for some $0\le m\le n$, after choosing
the signs. At least one binary relative vector is nonzero
at leading order $-n$. Otherwise the four maximal
pole squares would all agree. The leading scaled shape
has rank two, since in a collinear nonisotropic shape
a null separation is zero and the leading binary
relative vectors would both vanish. The crossing forces
on $W$ and on each binary are $O(z^{2n})$. In particular
$W^-$ gives the weak coordinate above. At least one
internal force at order $-n-3s$ is nonzero, so again
$k=1-3s/2$.

The weak crossing force also makes the leading
inertial exponents of $W^+,W^-$ belong to
$\{0,3s/2\}$. They sum to zero, so both vanish.
If $m<n$, the leading binary relative vectors
are nonzero null vectors of opposite circular types.
Otherwise their leading crossing squares would
vanish, since the center separation is lower order.
The two inertial binary exponents are then $-n+m$
and $-n-m$. Their multipliers $g(e)=e(e-3s/2)$
are both positive, whereas the opposite signed
zero coefficients require opposite multipliers.

If $m=n$, the rotation factors in the plus and minus
coordinates have orders $-n,n$. A leading minus
relative vector would have inertial exponent zero,
incompatible with its nonzero leading self force.
Thus the nonzero leading relative vectors are plus.
If both are nonzero, their multipliers agree, again
incompatible with opposite zero coefficients.
If only one is nonzero, the frame orders $b_\pm$ of
the other binary's circular coordinates are greater
than $-n$ and sum to $2s$. Consequently their
self force orders $b_\pm-3s$ are strictly below the
crossing force order $2n$. The inertial exponents
$e_\pm=b_\pm\mp n$ therefore have equal multipliers
$g(e_\pm)$, and their sum is $2s\ne3s/2$. It follows
that $e_+=e_-=s$. The two binary multipliers are now
$g(-2n)=4n^2+3ns$ and $g(s)=-s^2/2$. Opposite
coefficients require $(s/n-3)^2=17$, impossible for
the integer orders $s,n$. This excludes four maximal
poles with any distance zero.

\paragraph{Three maximal poles.}
The leading planar Gram condition gives a star by
Section~\ref{sec:degree-twelve-repeated-triangle}.
The internal leading triangle shares one circular
coordinate and has at least two distinct leading
positions. Otherwise all three star squares would
agree. Its outer body and triple center have nonzero
null leading separation $W$. Choose its nonzero
leading component to be minus. The centered internal
leading plus coordinates $x_1,x_2,x_3$ are nonzero
because all three star edges have maximal poles.
This leading shape has rank two. The crossing force
on $W$ is $O(z^{2n})$, so it supplies the weak coordinate
above with $m=n$.

If exactly two internal edges vanish at the largest
order $s$ and both have nonzero leading plus differences,
their small minus differences are $O(z^{2s+n})$.
Then the third distance also vanishes to order at least
$s$. If just one has nonzero leading plus difference,
its force at order $-n-3s$ forces $k=1-3s/2$.
But the third body's nonzero leading plus coordinate
receives no force at that order, contradicting
the common plus multiplier. Both leading plus
differences cannot be zero because they connect all
three bodies. Therefore all three distances vanish at
order $s$. The $x_i$ are distinct, since if two agreed
the two small minus differences to the third vertex
would make their mutual distance vanish to order
greater than $s$.

Now $W^+W^-$ tends to a nonzero constant, so in the
frame the two components have orders $n,-n$.
The internal circular orders are $-n,2s+n$.
The bound on the angular differential gives exterior
and interior doubled kinetic terms of orders at least
$2k-2$ and $2s+2k-2$, respectively. If $k>1$,
both tend to zero, contradicting $U\ne0$.
Thus $k\le1$ and the star calculation below applies
for arbitrary $n$ and $s$.

\paragraph{The leading coefficients at the star.}
\label{par:infinity-zero-star}
The following argument works when the three star
poles have order $n$, the opposite zeros have order
$s$, and $k\le1$ with at most a simple angular
differential.
For any $k\le1$, the product $W^+W^-$ has a
nonzero limit by inertia, since the three internal
squared lengths vanish. The two inertial exponents
of $W$ are therefore opposite. Its weak force
requires each exponent to be either zero or $1-k$,
so both are zero. In fact its frame force is
$O(z^{2n})$ and its frame components have orders
$n,-n$, giving force ratios of strictly positive
order. Thus the rotation multiplies the plus and
minus components by $z^{-n}$ and $z^n$ times local
units. The crossing forces on inertial $W^+,W^-$
are respectively $O(z^n)$ and $O(z^{3n})$.

Suppose first that the force of order $-n-3s$ does not
vanish on the centered internal plus vector. Then
$k=1-3s/2$ by comparing leading force and
acceleration. A smaller $k$ would make both leading
multipliers vanish, although their exponents sum
to $-2n$ and their roots are $0,1-k\ge0$.
With $t-t_0$ of order $z^{3s/2}$,
integrating the exterior force gives
a constant and a term linear in $t-t_0$ in each
component, with remainders $O(z^{3s+n})$ and
$O(z^{3s+3n})$ respectively. Constancy of inertia
removes the linear term in their product because
it would have order $3s/2<2s$. The product then has
no term of order $2s$, so the internal inertia
requires $\sum a_{ij}^2=0$.
The potential gives $\sum 1/a_{ij}=0$, so the
second elementary symmetric function of the
three $a_{ij}$ is zero. Their squares sum to zero,
so their first elementary symmetric function is
zero too. Thus the three coefficients have the
same cube. The resulting leading force matrix is
scalar on the centered triangle. The inertial
internal plus and minus vectors have respective
orders $-2n$ and $2s+2n$: the leading plus differences
are nonzero, and their products with the minus
differences have order $2s$. The external force
orders in these two equations are at least $n$ and
$3n$, whereas the internal orders are $-2n-3s$ and
$2n-s$. The two leading acceleration multipliers
would therefore coincide. Yet for exponents
$-2n,2s+2n$ the multipliers $e(e-3s/2)$ differ by
$s(s+2n)\ne0$.

Consequently the force of order $-n-3s$ vanishes and
the weighted Laplacian on the centered subspace
has determinant zero. With $u,v,w$ the leading
reciprocals, its determinant is
$3(u^3v^3+u^3w^3+v^3w^3)$. Since $u+v+w=0$,
the force cancellation requires
$\sigma_2^3=-3\sigma_3^2$, where $\sigma_2,\sigma_3$
are the second and third elementary symmetric
functions. This is impossible if $u,v,w$ are real
after common scaling: after an overall sign and
a permutation, $u,v>0$ and $w=-(u+v)$, so the sum
of the products of their cubes is strictly negative.
Since the leading force vanishes, we also have
$k>1-3s/2$: at or below that order both leading
acceleration multipliers would have to vanish,
contrary to $\lambda_++\lambda_-=-2n$.

\paragraph{Angular momentum excludes the star.}
\label{par:infinity-zero-angular}
Continue with three star poles of order $n$, three
opposite zeros of order $s$, and the time and angular
orders just established. In the inertial frame the
internal circular coordinates have leading orders
$-2n$ and $2s+2n$. Write their inertia as
$I_{\rm tri}=Bz^{2s}+o(z^{2s})$. Here $B\ne0$.
Otherwise $\sum a_{ij}^2=0$ and $\sum 1/a_{ij}=0$
would make the three leading coefficients the
cube-root phases of one common cube. The leading
acceleration matrix would be a nonzero scalar on
the centered triangle, contrary to force cancellation.

If $k=1$, the exterior inertial coordinates have
finite nonzero limits with decaying velocities in
logarithmic time. The internal kinetic term tends
to zero as well, since its circular velocity
orders add to $2s$. This would give $U=0$.
Thus $k<1$. Put $\lambda=1-k>0$ and
$\tau=t-t_0=T_0 z^\lambda(1+o(1))$, with $T_0\ne0$.
The exterior force in the inertial frame is
$O(z^n)$, so its separation $W$ and velocity satisfy
\[
 W=W_0+V\tau+O(z^{2\lambda+n}),\qquad
 \dot W=V+O(z^{\lambda+n}).
\]
With exterior reduced mass $\mu=3/4$, one has
$\mu W_0^2=I\ne0$. The lower-order comparison
$\lambda<3s/2$ from the force cancellation
implies $W_0\cdot V=0$ by the linear term of
$I=\mu W^2+I_{\rm tri}$.

If $\lambda<s$, the quadratic term of $I$ also gives
$V^2=0$, so $V=0$. The internal kinetic term is
$O(z^{2s-2\lambda})$ and the exterior kinetic term
tends to zero, again giving $U=0$. If $\lambda>s$,
the nonzero $Bz^{2s}$ cannot cancel any exterior
term. Therefore $\lambda=s$.

Use inertial circular coordinates $X^+,X^-$ centered
in the triangle. Its internal angular momentum is
\[
 \frac{{\rm i}}{2}\sum_{j=1}^3
       (X_j^+\dot X_j^--X_j^-\dot X_j^+)
 ={\rm i}\frac{s+2n}{sT_0}Bz^s+o(z^s).
\]
Indeed the two terms differentiate the same leading
inertia product with the exponents $2s+2n$ and $-2n$,
respectively. The exterior angular momentum is
$\mu W_0\wedge V+O(z^{s+n})$, since the contribution
of $V\tau\wedge V$ vanishes. Constancy of the total
angular momentum contradicts the nonzero internal
coefficient at order $s$. This excludes the last
maximal-pole support and proves the all-degree claim.
At squared-distance degree twelve,
Section~\ref{sec:four-triangle-poles} then excludes
a reduced infinity divisor.

\paragraph{Two adjacent double poles.}
\label{par:adjacent-double-poles}
Suppose $12,13$ have double poles, the other
distances have at most simple poles and no zeros,
and some body has only polar incident distances.
The leading shape is the adjacent two-pole
shape of Section~\ref{sec:four-triangle-poles},
now at order two. The frame circular vectors are
$Pz^{-2}+P_1z^{-1}+O(1)$ and
$Mz^{-2}+M_1z^{-1}+O(1)$, where
$P=(0,p,-p,0)$ and $M=(-3w,w,w,w)$.
The squares on $234$ are $O(z^{-2})$, and their
leading plus differences are nonzero. Hence the
$M_1$ entries on $234$ agree, giving
$P\cdot M_1=0$. The inertia coefficient of
order $-3$ gives $P_1\cdot M=0$. The squared
frame derivative is thus $O(z^{-4})$ and the
angular form is $O(z^{-3})$.

The body with only polar incident distances has a
nonzero leading minus component. Its force divided
by that component is $O(z^3)$. An angular triple
pole would give nonzero limiting angular speed
and an uncanceled leading acceleration at that
body. Thus the time differential has pole order
$k\le2$, and $k\ge1$ by the bounded inverse-cube
continuation estimate. The logarithmic derivative
comparison in Section~\ref{sec:count-poles-infinity},
using $O(z^3)$ and $2k-2\le2$, bounds the angular
speed by $O(z^{k-1})$.

In particular $14$ cannot be bounded. Its minus
force would occur at order $-2$ and would require
$2k-4\le-2$, hence $k=1$. At this order the minus
accelerations in the rotating frame are all the
same multiple of the entries of $M$. The force is
zero at this order on bodies $2,3$, but nonzero on
$1,4$, contrary to their nonzero entries in $M$.
Also body $4$ has no leading plus component, so
its plus acceleration has order at least
$2k-3\ge-1$. Only $24,34$ can contribute to its
plus force at order $-2$. Thus either both of
these distances are polar, or both are bounded
and have equal cubes in the limit.

\section{Six triangles on the rational curve with a repeated infinity pair}
\label{sec:rational-six-repeated}

Assume equal unit masses, rational normalization,
$D_\infty=2A+B$, and six finite triangular points.
All zeros are finite. On the connected real locus
there are no real zeros, since a first zero from
the positive arc would make the potential diverge.
In each complementary group, count each conjugate
pair once. Its total pole order over $A,B$ is
$3+2d$, where $d$ counts its finite double-zero
pairs. There is at least one bounded distance at
$A$, by positivity of the constant potential.
At $B$ the poles form a complementary pair,
a star, or a cycle.

\paragraph{Reducing the double-pole supports.}
If there are four double poles at $A$, they form a
cycle. The group outside the cycle has total order
at most one at $A$, and needs two poles at $B$.
Thus $B$ contributes zero or two in each group.
The two groups in the cycle then give even total
orders, impossible.

If there are three double poles at $A$, they form
a star, contributing order two in each group. If
$B$ is not a star, each companion must have a
simple pole at $A$ by parity, leaving no bounded
distance. If $B$ is a star, no companion has a
simple pole at $A$. Equal star centers would leave
three constant distances, contrary to rigidity
with two fixed distances. For distinct centers,
name them $3$ at $A$ and $4$ at $B$. The degree-six
distance $34$ vanishes at every triangle, since
no group has a shared double zero. Their labels
are therefore $134$ or $234$. But edges $13,14$
both vanish exactly on the $134$ triangles and
have degrees four and two, respectively.

Two complementary double poles at $A$ are also
impossible. Their group contributes four there,
requiring one pole at $B$ by parity. This makes
$B$ a star, and the other groups each require two
simple poles at $A$, again leaving no bounded
distance. Thus the double poles are adjacent;
name them $12,13$. Let $x,y$ be the simple-pole
orders of their companions at $A$ and let $h$
count the simple poles in the remaining group
$14,23$. If $B$ is a star, parity gives $x=y=0$,
$h=2$, since the remaining group's total order
is at least three. Otherwise $x=y=1$, $h=1$,
and both $14,23$ have poles at $B$.

\paragraph{The simple star.}
At $A$ the distances $24,34$ are bounded and have
equal limiting cubes by the adjacent double-pole
calculation, since body $1$ has only polar edges.
Their reciprocal sum is $U$. If the star at $B$
is centered at $1$, both distances are constant,
which forces rigidity. If it is at $2$ or $3$,
one is constant with value $3/U$ by the simple-star
theorem. The reciprocal sum gives value $3/(2U)$
for the other at $A$, impossible. Hence the star
is centered at $4$. There are no shared double
zeros, as each group has total pole order three.
The triangular pairs are those omitting $2,3,4$,
one of each, by the degrees of the six distances.
Write $T_i$ for their real quadratics and use
the same convention for $A,B$. The ratios
$r_{12}/r_{13}$ and $r_{24}/r_{34}$ are positive
multiples of $T_3/T_2$. The first has imaginary
nonzero limit at $A$ by leading inertia and the
second has a cube-root limit. This is impossible.

\paragraph{The remaining supports.}
Now $24,34$ have simple poles at $A$. Exactly
one of $14,23$ is bounded there. A body with
only polar incident distances exists, since
only one edge is bounded. The adjacent
double-pole calculation forces $14$ to be polar,
so $r_{23}=1/U$ at $A$ by the potential.
If $B$ has four poles, interchange $2,3$ so its
extra group is $13,24$. This group then has one
shared double-zero pair $D$; every other group
has none. In each case the three triangular pairs
again omit $2,3,4$ once each: the three edges at
$1$ have two triangular pairs each and the other
edges have one each. With all scalar coefficients
positive the distances are
\[
\begin{array}{lll}
 r_{12}=aT_3T_4/A^2,& r_{13}=b\chi T_2T_4/A^2,
   & r_{14}=cT_2T_3/(AB),\\
 r_{34}=dT_2/A,&r_{24}=e\chi T_3/A,
   & r_{23}=fT_4/B ,
\end{array}
\]
where $\chi=1$ for two poles at $B$ and
$\chi=D/B$ for four. The real value of $r_{23}$
at $A$ puts $T_4$ in the real span of $A,B$.
At a root of $B$ write $x=T_2/A$, $y=T_3/A$,
and $s=T_4/A$. All are nonzero and $s$ is real.

\paragraph{Two poles at the simple pair.}
The bounded groups have equal cubes within each
pair by the two-complementary-pole calculation.
Thus $\eta=asy/(dx)$ and $\xi=bsx/(ey)$ are cube
roots of unity. Their product $ab s^2/(de)$ is
positive real, so $\xi=\eta^{-1}$. The potential
at $B$ gives
\[
 U=\frac{1+\eta^{-1}}{dx}+\frac{1+\eta}{ey},
 \qquad
 Ux=(1+\eta^{-1})\left(\frac1d+\frac{as}{de}\right).
\]
Since $y=d\eta x/(as)$, the product $xy$ is real.
But the leading pole ratio $r_{14}/r_{23}$
is a real nonzero multiple of $xy/s$ and must be
$i$ or $-i$ by inertia.

\paragraph{Four poles at the simple pair.}
The leading ratios $r_{14}/r_{23}$ and $r_{13}/r_{24}$
at $B$ are positive multiples of $xy/s$ and $xs/y$.
If the binary centers differ at leading order, the
bounded ratio $r_{12}/r_{34}=asy/(dx)$ is real by
the four-pole calculation. Then $xs/y$ is real,
contrary to the leading ratio $\pm i$.

If the leading centers agree, both polar ratios
are $-1$. Their product is a positive multiple of
$x^2$, making $x$ real. The second ratio then
makes $y$ real. Thus all $T_i$ lie in the real
span of $A,B$. In the simultaneous real diagonal
coordinates of these positive quadratics, all
distances except possibly $r_{13},r_{24}$ are
even. The reciprocal sum of the latter is a
nonzero even function divided by $\chi$.
Constancy of the potential therefore makes
$\chi$ even also. At the conjugate imaginary
roots of $A$ the leading ratio $r_{12}/r_{13}$
is then real, contradicting inertia.

\section{Excluding genus two with a repeated infinity pair}
\label{sec:repeated-infinity-genus-two}

For four equal masses at degree twelve, the
signed-distance normalization cannot have genus
two and infinity divisor $2A+B$, with $A,B$
distinct conjugate pairs. The involution of a
degree-two map forces four common polar edges at
the two infinity pairs. The triangular zero count
then forces the other two distances to have poles
at $A$ as well, where the potential cannot vanish.

\paragraph{The distances that change under the involution.}
The real-fiber argument in
Section~\ref{sec:degree-twelve-infinity} makes $A,B$
fibers of a real degree-two map $f$, with involution
$\iota$. Its six ramification points are finite,
since each of $A,B$ contains two distinct points.
Any nonzero function in $L(2A+B)$ that changes sign
under $\iota$ vanishes at all six ramification
points. Its pole bound has degree six. Thus its pole
divisor is exactly $2A+B$, its zeros are exactly
the six ramification points, and any two such
functions are proportional.

At least one signed distance changes under $\iota$,
since they generate the normalization's function
field. Choose a real nonzero sign-changing function
$g$ in this space by taking the corresponding part
of that distance. Write every signed distance as
$a_e+c_e g$, with $a_e$ real and invariant, and
$c_e$ a real scalar. Use a local parameter pulled
back from the real base at either of the pairs
$A,B$. In this parameter the leading coefficients
of $g$ at conjugate points are both conjugate and
opposite, hence purely imaginary and nonzero.
The leading coefficient of the invariant part at
the same order is real. It follows that each
distance with $c_e\ne0$ has the full pole divisor.
Write $E$ for its set of edges.

There are at most four poles at $B$. If no
distance vanishes there this follows from
Section~\ref{sec:count-poles-infinity}. If there is
a zero, at least two distances vanish to cancel
the reciprocal pole in the potential. At $A$ no
distance vanishes by
Section~\ref{sec:degree-twelve-infinity}, so at
most four distances have double poles there.

\paragraph{Excluding one or two changing distances.}
If only one distance changes under $\iota$, its
reciprocal is invariant by constancy of the
potential, a contradiction. Suppose exactly two
distances change, and write them as $r=a+c g$ and
$b=\widetilde a+d g$, with $c,d\ne0$. The part of
the inertia that changes sign gives
$c a+d\widetilde a=0$. Put $u=c/d$ and $G=g^2$.
The sign-changing part of the potential gives
\[
 \frac{c}{a^2-c^2G}
 +\frac{d}{u^2a^2-d^2G}=0 .
\]
Clearing the denominators gives
\[
 (u+1)\bigl((u^2-u+1)a^2-u d^2G\bigr)=0.
\]
If $u\ne-1$, this would make $G$ a square in the
complex invariant field, since $u$ is real and
nonzero. But $G=g^2$ is nonsquare in that field,
as any of its two square roots is $g$ or $-g$.
Hence $u=-1$, $\widetilde a=a$, and $\iota$
interchanges the two distances while fixing the
others.

A finite triangular point cannot contain exactly
one of the two changing edges. Its image under
$\iota$ would have a three-edge zero set obtained
by replacing just one edge of a triangle, which
does not give a triangle. If the edges are
complementary this already rules out every finite
triangle. If they are adjacent, a triangle
containing both would require $g=0$ and a zero of
an invariant distance at the same point. This is
impossible because $g$ vanishes only at ramification
points, where invariant functions have even zero
order, while all finite distance zeros are simple.
Consequently neither changing distance has a
triangular zero. Each has six finite zeros, all
of which must be shared with its complementary
distance. That companion must have degree six
and the same full pole divisor. Equal zero and
pole divisors make the distances proportional.
The companions are invariant because the changing
edges are adjacent. This is a contradiction.

\paragraph{Three changing distances cannot form a star.}
Suppose $E$ is a star of three edges. Their
complementary edges, the other three distances,
are invariant. The three changing distances
contribute eighteen finite zeros. At most one
invariant distance has double poles at $A$, and
at most one invariant distance has poles at $B$.
Their total pole degree and hence their total
finite zero count is at most ten.

Each complementary double zero contributes
equally to the two sets. A triangle contains
either two changing edges and one invariant edge,
or three invariant edges. Thus there are at least
eight triangles containing two changing edges.
At any such point $P$, $g(P)\ne0$ because the
invariant distance vanishing there has a simple
zero. At $\iota(P)$ the two changing distances
that vanished at $P$ are nonzero, while the same
invariant distance is still zero. Only the third
changing distance can supply another zero.
Therefore $\iota(P)$ is a complementary double
zero. Distinct triangles give distinct such
points. There would be at least forty finite
distance zeros counted by incidences, three per
triangle and two per double zero. The full pole
degree across the six distances is at most
$2(4\cdot2+2+4)=28$, a contradiction.

\paragraph{The remaining pole counts.}
There are at least three changing distances.
Exactly three maximal poles at either pair
would form a star by the leading Gram argument
in Section~\ref{sec:degree-twelve-repeated-triangle}.
Because all changing distances have the full
pole divisor, this would make $E$ the excluded
three-edge star. Thus there are four double
poles at $A$ and four simple poles at $B$.
There are no zeros at infinity by
Section~\ref{sec:equal-mass-infinity-zeros}. The
four double-pole edges at $A$ and the four
simple-pole edges at $B$ each form a cycle by
Section~\ref{sec:count-poles-infinity}. They share
at least the three edges in $E$. Three edges of
a four-cycle on four vertices determine its
fourth edge, so the two cycles coincide.

The remaining group is bounded at $B$ and has
at most simple poles at $A$. Its two members
have combined degree at most four. Each finite
triangle contains one edge of this group, and
there are at least four finite triangles by
Section~\ref{sec:degree-twelve-star}. Hence there
are exactly four, both bounded distances have
degree two, and neither has a shared double
zero. Their pole divisors are both $A$. All
six distances therefore diverge at $A$, and
the potential tends to zero there, contrary
to its positive constant value. This excludes
genus two at degree twelve.

\section{Excluding adjacent double poles and rational normalization}
\label{sec:rational-repeated-exclusion}

For four equal masses, a degree-twelve curve with
infinity divisor $2A+B$ cannot have exactly two
double poles on adjacent edges at $A$. Consequently
the normalization cannot be rational. We take the
masses to be one and use the absence of distance
zeros at infinity from
Section~\ref{sec:equal-mass-infinity-zeros}.

\paragraph{The finite edges at an adjacent pair of double poles.}
Let the double poles be $12,13$. As in
Section~\ref{sec:four-triangle-poles}, in a leading
Laurent frame the circular vectors are
$P/z^2,M/z^2$, with $P=(0,p,-p,0)$ and
$M=(-3w,w,w,w)$, where $pw\ne0$.
Both the coefficient of $z^{-4}$ and that of
$z^{-3}$ in the inertia vanish. These identities
also remove the $z^{-6}$ and $z^{-5}$ terms of
$\langle Q_z,Q_z\rangle_m$, so its pole order
is at most four.

If the frame angular form had pole order greater
than two, the time differential would have that
same pole order and the angular velocity would
have a nonzero limit by the energy and angular
momentum equations. The rotation term would give
the only contribution to the minus acceleration
of body $2$ at order $z^{-2}$. Yet no finite
edge gives a minus force at this order on that
body, since its only possible finite neighbors
are in $234$, where the entries of $M$ agree.
This contradiction bounds the time pole order
$k$ by two. It is at least one by continuation
with bounded inverse cubes.

The angular speed is bounded. Otherwise its
square would dominate the acceleration divided
by $Q_2^-$, since logarithmic derivatives of
$Q_2^-$ in time have order at least $k-1$.
The same comparison gives zero limiting angular
speed if $k>1$, since the force ratio tends to
zero there. At order $z^{-2}$ the minus
acceleration in the frame is a common scalar
times $M_i$, including when this scalar is zero.
The equation at body $2$ makes it zero.
If $14$ were finite, its minus force on body
$1$ would have a nonzero coefficient at that
order. Thus $14$ has a simple pole.

At least one edge of $234$ is finite, because
the potential has a nonzero limit. Body $4$
has no leading plus coordinate. If just one of
$24,34$ were finite, body $4$ would receive
a nonzero leading plus force at order $z^{-2}$
with no matching acceleration. If both are
finite, their minus differences are $O(z^2)$
because their leading plus differences are
nonzero at order $z^{-2}$. Then $23$ is finite
as well. The finite edges are therefore either
just $23$ or the full triangle $234$.

In both cases the coefficient of order $z^{-2}$
of the plus force on the triple $234$ is nonzero.
For one finite edge this follows directly from
its nonzero leading plus difference. For the
full triangle, let $Y$ be the limit of the
centered minus vector of the triple divided by
$z^2$. It exists because all internal plus
differences have nonzero leading coefficients.
Pairing $Y$ with the leading plus force vector
gives $-\sum_{ij\subset234}1/r_{ij}(0)=-U$,
by the squared-length identity on each edge.
If $k>1$, the angular speed would tend to
zero, and all frame acceleration terms would
be of higher order. Thus $k=1$. Write
$dt/dz=T/z+O(1)$ and $d\theta/dz=\Theta/z+O(1)$.
Vanishing of the leading minus multiplier gives
$(-2-i\Theta)^2=0$, so the inertial rotation
factors have leading powers $z^{-2}$ in plus
and $z^2$ in minus.

\paragraph{A finite triangle is impossible.}
If $234$ is finite, the inertial minus differences
within that triangle are $O(z^4)$, and so are
their time accelerations and internal forces.
But edge $14$, with a simple pole and nonzero
limiting inertial minus difference, exerts a
nonzero force at order $z^3$ on body $4$.
The two double-pole edges to body $1$ give
higher-order minus forces. This contradicts
the relative minus equation for $4$ and $2$.

\paragraph{A single finite edge gives $UL^2=1/2$.}
Let $r=r_{23}(0)$ be the finite limiting length.
Then $U=1/r$. The inertial relative coordinates
of this pair have powers $z^{-4},z^4$. The
leading plus equation gives $16/T^2=-2/r^3$.
Thus the limiting angular momentum of the
internal pair is $(4i/T)(r^2/2)$, up to sign.

To check the exterior contribution, replace
the pair by its center of mass. This gives
three exterior coordinates with weights $1,2,1$.
Their plus forces are $O(z^{-1})$ and their
minus forces are $O(z^3)$, since all exterior
distances have at least simple poles, the
inertial plus positions have poles of order
at most four and the minus positions are
bounded. Their plus positions thus have at
most simple poles, with coefficients $a_i$,
and their minus positions have expansions
$w_i+O(z^3)$. The exterior inertia is bounded,
so its pole coefficient $\sum_i m_i a_iw_i$
vanishes. This removes the only terms in the
exterior angular momentum that could have a
nonzero limit. Consequently $L^2=r/2$ and
$UL^2=1/2$.

\paragraph{The value $UL^2=1/2$ is impossible at the simple pair.}
Write $J=UL^2$ and $K=U^2I$. The physical
distances satisfy $K\ge54$ by the harmonic
and quadratic mean inequality.
At a simple star $J=9$ by
Section~\ref{sec:simple-star-poles}. At four
simple poles with different leading centers,
$J>4$. With identical leading centers and
$\Theta=0$ it is $0$ or $3/2$. For identical
leading centers and $\Theta\ne0$, the identities of
Section~\ref{sec:degree-twelve-four-poles} give
$K=(v^2-2v)/2$ and $(2J-v)^2=4v$ for the
normalized sum $v$ of the two bounded distances.
If $J=1/2$, both possible values
$v=(\sqrt2\pm1)^2$ give $K<54$.

For two complementary simple poles use the
notation of Section~\ref{sec:four-triangle-poles}
with $12,34$ polar, and put $n_\pm=1\mp i\Theta$.
The two bounded groups $14,23$ and $13,24$
have partial potentials $U_+,U_-$, whose sum
is $U$. Denote half their sums of squares by
$S_+,S_-$, respectively. The finite-distance
conditions make $P_0$ proportional to $P$
and $M_0$ proportional to $M$. In the next
Laurent coefficients, the bounded squares give
$P\cdot M_1=S_+$ and $P_1\cdot M=S_-$.
Expanding inertia and angular momentum gives
\[
 I=S_++S_-,\qquad L=\frac{i}{T}(n_+ S_+-n_- S_-).
\]
In particular the terms involving $P_0,M_0$
have zero dot product. If $r_\pm$ is either
limiting distance in the corresponding group,
then $n_\pm^2/T^2=-2/r_\pm^3$ by the two-pole
force equations, and $S_\pm=U_\pm r_\pm^3/2$
since the two distances in the group have equal
cubes. Thus $c_\pm=U_\pm^2S_\pm$ is $4$ if
the two distances agree and $-1/2$ otherwise.

Put $x=U_+/U$, so $1-x=U_-/U$. Both
partial potentials are nonzero by the cube
relation. Squaring the angular momentum
identity after eliminating the individual
signs, and applying the inertia identity,
gives
\[
\begin{aligned}
 (Jx(1-x)-c_+(1-x)-c_-x)^2&=4c_+c_- x(1-x),\\
 Kx^2(1-x)^2&=c_+(1-x)^2+c_-x^2 .
\end{aligned}
\]
For $J=1/2$, eliminating $x$ gives the following
necessary factors in $K$, up to exchanging groups.
The calculation is checked in \path{distance_curve_degree.py}.
\[
\begin{array}{c|l}
 (c_+,c_-) & \text{Polynomial that must vanish}\\ \hline
 (4,4)& 256K^2-9760K-287\\
 (4,-1/2)&(2K-1)(16K^2+1496K-23)\\
 (-1/2,-1/2)&2K-1
\end{array}
\]
Each polynomial is positive for $K\ge54$.
This excludes the remaining simple-pole pattern
and hence the case of adjacent double poles.

\paragraph{Rational normalization.}
On the rational normalization there are no real
distance zeros. Let $t=2$ or $3$ be the number
of conjugate pairs of triangular points. In
every complementary group the sum of pole orders
counting one point per conjugate pair is $t+2d$,
where $d$ counts the shared double-zero pairs.
At the simple pair $B$ the parity is the same
in each group, so the number of simple poles
at $A$ has the same parity in each group too.
If it were odd, there would be exactly three
simple poles at $A$. With at least two double
poles and at least one finite distance this
would leave exactly two double poles. They
are complementary, so their group would have
no simple pole. Thus the simple poles at $A$
occur in complete complementary groups.

If the double poles at $A$ are two complementary
edges or a cycle of four, both members of each
group have the same pole order at $A$. A finite
distance there gives a full group bounded at
$A$, and that group's total pole order is at
most two, so $t=2$. Then the poles at $B$ are
also in complete groups. The two distances
in each group have equal degrees and equal
triangular zero counts. Each edge thus has
two triangular zeros and each body is omitted
once among the four triangles, impossible for
nonreal conjugate pairs.

The other possibility is a star of three
double poles at $A$. Each group contains one
double pole, so there are no simple poles
there. If $t=2$, the poles at $B$ are in
complete groups. In each group the triangular
zero count of the star edge exceeds its
companion's by two pairs, so every triangle
would contain all three edges of a star.
If $t=3$, the poles at $B$ form a star.
Any edge common to the stars lies in every
triangle by the same difference calculation.
If the centers agree this is already impossible.
Otherwise the two remaining edges of the double
star each occur at two triangular pairs, yet
no triangle containing the common edge can
contain both. Three pairs cannot supply these
four occurrences. This excludes the rational
normalization in all cases.

\section{Excluding genus one at degree twelve}
\label{sec:elliptic-degree-twelve-exclusion}
\label{sec:elliptic-repeated-exclusion}

For four equal masses, a nonrigid constant-inertia
orbit with one-dimensional squared-distance closure
must have degree at least sixteen. The remaining
degree-twelve case has genus one and infinity
divisor $2A+B$, with all distance zeros finite and
four or six finite triangles. The two infinity pairs
are fibers of the same real degree-two map by
Section~\ref{sec:degree-twelve-infinity}. In particular
the functions with poles bounded by $B$ are the
real affine functions of one degree-two distance
with that pole divisor. They take real values at $A$,
and any two nonconstant such functions have real
leading pole ratio at $B$.

\paragraph{Time and rotation at the double poles.}
At $A$ there are two, three or four double poles.
Two adjacent double poles have been excluded.
The remaining leading shapes are the two
complementary poles, the star, and the cycle, all
of rank two. In the cycle case, rank one would
collapse the endpoints of both nonmaximal edges,
so all four nonzero leading squares would be equal
and would violate leading inertia. For the other
cases rank two follows from the corresponding
simple-pole leading shapes.

In a Laurent frame, write the leading positions
as $P/z^2,M/z^2$ in circular coordinates. The
coefficients of $z^{-4}$ and $z^{-3}$ in the inertia
vanish. Therefore the squared frame derivative is
$O(z^{-4})$, as in the adjacent double-pole
calculation. Suppose a component with nonzero leading
coefficient has frame force divided by its coordinate
of order at least three. This holds for every such
component of a body whose three incident distances
diverge. An angular form of pole order greater than
two would give nonzero limiting angular speed and a
nonzero acceleration ratio in this component,
contrary to its force. Consequently the time pole
order $k$ is at most two and at least one, the latter
by bounded inverse-cube continuation. The logarithmic
derivative argument of
Section~\ref{sec:count-poles-infinity} bounds the angular
speed by $O(z^{k-1})$: an earlier order would give
a squared angular term below order $2k-2\le2$.
Thus $dt/dz$ has leading term $Tz^{-k}$, and
$d\theta/dz=\Theta/z+o(z^{-1})$. The leading
inertial acceleration divided by a component with
leading frame order $-2$ has coefficient
$\lambda_\pm(\lambda_\pm+k-1)/T^2$ at order $2k-2$,
where $\lambda_\pm=-2\pm i\Theta$.
For a component with force ratio of order at least
three we must have $\lambda_\pm\in\{0,1-k\}$.
There cannot be such components of both signs, since
$\lambda_++\lambda_-=-4$ and $1\le k\le2$.

\paragraph{Two complementary double poles.}
Name the double poles $12,34$. The leading shape is the
rectangle of Section~\ref{sec:four-triangle-poles}:
$P=(p,-p,p,-p)$, $M=(w,-w,-w,w)$ with $pw\ne0$.
The four other distances are finite or have simple
poles, and at least one is finite. If all four are
finite, the small circular differences on $14,23$
and $13,24$ are $O(z^2)$. By centering the frame
circular vectors are scalar multiples of $P,M$
up to $O(z^2)$. Since $P\cdot M=0$, the angular form
is $O(z^{-1})$ and the squared frame derivative is
$O(z^{-2})$, giving $k=1$.

Otherwise choose a nonmaximal pole and the circular
direction in which its leading difference is nonzero.
At either endpoint it is the only lower-order edge
with leading difference in that direction. The other
lower-order edge, if finite, has a difference
$O(z^2)$ in that component by its bounded square.
Thus the force ratio at this leading coordinate is
$O(z^3)$, and the preceding estimates apply. A finite
lower-order edge has a nonzero leading force of order
$-2$ in its direction, with no other edge contributing
to that coefficient on the same body. This gives
$k=1$. In each of the two complementary groups
$14,23$ and $13,24$ the order $-2$ force-to-position
coefficient in the corresponding circular direction
is either zero, for a polar edge, or $-2/r^3$ for
the finite limiting length $r$. The acceleration
coefficient is common to all four bodies for that
direction. Thus each group is either fully polar or
fully finite, and in a finite group the limiting
lengths have equal cubes. The cube relation also holds
when all four distances are finite, by the same
$k=1$ force comparison.

Every finite group at $A$ must have both its poles at
$B$: it needs at least four zeros because every
triangle contributes one. Its distances have degree
two and the same pole divisor $B$. If $B$ has just
two poles, their leading ratio there would be
$\pm i$, contrary to the real ratio of degree-two
functions with a common pole divisor. Thus $B$ has
four poles, and the finite group at $A$ has real
leading ratio at $B$. The leading binary centers at
$B$ must agree by the four-pole calculation, so the
group sum is constant, say $h>0$. This applies to
both groups if all four distances are finite at $A$.
The limits of each such group at $A$ are real and,
having equal cubes, both equal $h/2$. The potential
at $A$ is therefore the sum of $4/h$ over these
groups. On the positive arc each group contributes
at least $4/h$, and every group with poles at $A$
contributes strictly more than zero. This is
impossible.

\paragraph{Four double poles.}
The two nonmaximal edges are complementary, and at
least one is finite. If one has a simple pole, name
the finite edge $12$ and the polar edge $34$. Bodies
$3,4$ have only polar incident distances. They cannot
both have zero leading positions, since centering
would make the other two positions opposite and all
four leading cross squares equal. Choose the circular
sign with a nonzero weak-force leading coordinate to
be minus. Both weak bodies have zero leading plus
coordinates by the preceding incompatibility of weak
components of opposite signs. The finite pair's
leading plus difference is nonzero: otherwise
centering would also make both of its leading plus
coordinates zero, contrary to the four nonzero
leading squares.

The relative plus force within the finite pair thus
has a nonzero term of order $-2$, forcing $k=1$.
The weak minus component then gives $\lambda_-=0$,
so the plus rotation has power $-2$. In the simple
pair $34$, the frame relative plus coordinate has
order $-1$ or zero, since the relative minus order
is at least $-2$ and their product has order $-2$.
Its inertial plus coordinate therefore has pole
order two or three. Its internal force divided by
that coordinate is $O(z^3)$. The external force in
the moving frame is $O(z^4)$ from the four double
poles, so its ratio to the relative plus coordinate
also tends to zero. This contradicts the nonzero
acceleration ratio of a pole under logarithmic time.

If both nonmaximal edges are finite, they must both
have simple poles at $B$, of degree two, to account
for at least four triangles. There are exactly four
triangles. As before their real pole ratio at $B$
requires four poles there with identical leading
binary centers. One of the groups with double poles
at $A$ then has both simple poles at $B$. Its two
members have degree six and together account for
four triangular zeros, hence share four double-zero
points. Their sum has poles only at $A$, of degree
at most four, by cancellation at $B$. At each
double-zero point the sum vanishes to order at
least two: it is the product of the two distances
times their bounded partial potential. This gives at
least eight zeros and at most four poles. The sum
cannot vanish identically because it is positive on
the physical arc.

\paragraph{Three double poles.}
The double poles form a star. Each of its companions
at $A$ is finite or has a simple pole, with at least
one finite. Write $s_j=0$ or $1$ for these orders in
the three groups. There cannot be two simple poles
among the companions: then just one edge is finite,
and the other two bodies have only polar incident
distances. Their mutual edge is a double pole, so
their leading positions include nonzero coordinates
of both circular signs. This contradicts the
weak-force estimate. Thus $\sum_j s_j\le1$.

Put $s=\sum_j s_j$ and let $N$ be the number of
triangular points. In each group the difference of
the pole degrees of its star edge and companion
equals the difference in their triangular zero counts,
since every other zero is shared. The contributions
at $A$ to the sum of these three differences are
$2(6-s)$. At $B$ the contribution is zero for complete
complementary groups, and at least $-2$ for a star,
since two stars have a common edge. Thus the number
of triangular incidences on the three edges of the
double star is at least $3N/2+5-s$. For $N=4$ or
$6$ and $s\le1$, this exceeds $2N$. A triangle
can contain at most two edges of a star.
This completes the genus-one exclusion.

\section{Finite triangular zeros at arbitrary degree}
\label{sec:finite-multiple-zero-reduced-infinity}

For four equal masses, the signed-distance curve of a
hypothetical dimension-one nonrigid orbit must contain
a finite point with three vanishing distances. All
distance zeros are finite by
Section~\ref{sec:equal-mass-infinity-zeros}. We show that
the alternative of only complementary double zeros
would force a square that the planar Gram identity
excludes. Take the masses to be one.

\paragraph{The three complementary distance sums.}
By assumption every finite zero is paired
with just its complementary distance. These are
the only possible finite zeros if fewer than three
distances vanish together, by
Section~\ref{sec:finite-complex-limits}. Let $r_j,b_j$
be the distances in complementary group $j$.
Its partial potential $C_j=1/r_j+1/b_j$ is constant,
as it has no poles at finite points or at infinity.
It is positive on the physical arc. Two distances in
the same group cannot have a common pole, since $C_j$
could not then be positive.

\paragraph{The polar supports at infinity.}
At each infinity point there are at least two
maximal poles by inertia and at most three poles
in total, one per group. Write $n$ for the maximal pole
order. If three poles have this order, they form a
star by the leading Gram condition. Otherwise there
are two maximal poles, which must be adjacent since
complementary edges cannot both diverge. Label them
$12,13$. Their rank-two leading frame gives the
circular vectors $P=(0,p,-p,0)$ and $M=(-3w,w,w,w)$
at order $-n$, as in the adjacent two-pole calculation.
In body $2$ the leading minus force ratio tends to
zero, since its only potentially finite neighbors
have the same leading minus coefficient. The time
pole order $k$ is at least one by bounded inverse-cube
continuation. The angular velocity has no pole:
its square would dominate the acceleration ratio,
as all logarithmic time derivatives of the frame
coordinate are bounded. If $k>1$, this same weak
equation forces zero limiting angular speed.
At order $-n$ the minus acceleration coefficients
are a common scalar times $M$, by the leading
exponents for $k=1$ and the zero limiting speed
for $k>1$. The equation at body $2$ makes this
scalar zero. The edge $14$ therefore cannot be
finite, since it would exert a nonzero leading
minus force at body $1$. Hence at every infinity
point the polar edges form a star, with orders
$n,n,m$ for some $1\le m\le n$.
There is at least one such place, since some distance is
nonconstant on the projective curve. At any such place the
star has one edge from each complementary group. Thus each
group contains a nonconstant distance and its companion is
nonconstant by the constant partial potential identity.

\paragraph{Logarithmic time at every star.}
At a star of poles of orders $n,n,m$, label the center
$4$ and write $W$ for its separation from the triple
center. In the leading Laurent frame the internal
triangle shares one circular coordinate, and $W$ has
a nonzero null leading term at order $-n$ by inertia.
Take it to be minus. Denote the triple-centered
leading plus vector by $x$. It is nonzero. Each
bounded triangle length tends to the positive number
$1/C_j$ of its complementary group, because the
companion diverges. The internal force matrix at the
limit is a real symmetric negative definite map on
the real centered label plane. Its complexification
has zero kernel there, so its force on $x$ is nonzero.

The force divided by the leading minus component of
$W$ tends to zero, since only polar edges act on it.
All time poles at infinity have order $k\ge1$ by
Section~\ref{sec:time-quadratic-differential}. The same
weak minus equation makes the angular speed bounded
and forces it to tend to zero if $k>1$. In the latter
case all accelerations in the rotating frame would
be $o(z^{-n})$, including the terms from rotation.
This contradicts the nonzero leading internal plus
force, so $k=1$. The leading inertial exponent of
$W^-$ is zero by its weak force. Thus the rotation
factors have powers $-n,n$ in the plus and minus
coordinates, respectively. Choose the local
parameter $z$ so that $dt/dz=T/z$ exactly, with
$T\ne0$, by absorbing the regular part of the time
integral into a nonzero local factor of $z$.

The triple's leading plus coordinates are distinct.
Edges with nonzero leading plus difference have
frame minus differences $O(z^n)$ by boundedness of
their lengths, and those edges connect the triple.
If two plus coefficients agreed, their distance
would then tend to zero. Consequently the inertial
triple coordinates in its center have the forms
$q_i^+=z^{-2n}X_i(z)$, $q_i^-=z^{2n}Y_i(z)$ with
holomorphic $X_i,Y_i$. The three limiting pair
squares are those of the centered vectors
$X(0),Y(0)$. Here $X(0)=x$ up to a nonzero common
factor. The exterior acceleration of $W^-$ is
$O(z^{3m})$, so $W^-=w_0+O(z^{3m})$, with $w_0\ne0$.
In logarithmic time the homogeneous solutions of the
second-derivative equation are a constant and $\log z$.
The leading inertial exponent zero already gives a bounded
Laurent branch for $W^-$, so there is no logarithmic term.
The exterior product $W^+W^-$ stays bounded by
inertia, so $W^+$ is bounded as well.

\paragraph{All partial potentials agree.}
Let $S_m$ be the sum of the leading signed reciprocals
of the star distances of pole order $m$.
In the inertial frame the exterior plus equation is
\[
 \mu\ddot W^+ =
 \sum_i\frac{q_i^+-W^+}{r_{i4}^3}
 =\sum_i\frac{1}{r_{i4}(q_i^--W^-)},
 \qquad \mu=\tfrac34 .
\]
Its coefficient of $z^m$ is $-S_m/w_0$. Thus the
coefficient of the exterior inertia $\mu W^+W^-$ at
order $m$ is $-T^2S_m/m^2$, and the triangle inertia
has the opposite coefficient.

If $m<n$, then $S_m=1/a$ for the unique smaller pole,
with leading coefficient $a\ne0$. Its bounded
complement in a group with partial potential $C_j$
has length $1/C_j+z^m/(a C_j^2)+o(z^m)$, while the
other two bounded lengths have higher-order corrections.
The triangle inertia is one third of the sum of those
three squares. Its coefficient is $2S_m/(3C_j^3)$.
Equating the two expressions gives
$T^2=2m^2/(3C_j^3)>0$. But the leading plus equation
makes $X(0)$ an eigenvector of the negative definite
internal force matrix with eigenvalue $4n^2/T^2>0$.
The exterior inertial plus force is $O(z^m)$ and
does not contribute at order $-2n$. This is impossible,
so all three poles have order $n$.

Now the exterior inertial minus force is $O(z^{3n})$,
above the leading internal order $2n$. Both leading
triangle equations therefore have the multiplier
$4n^2/T^2$ on $X(0)$ and $Y(0)$. They form a complex
central configuration with positive limiting signed
lengths. If the two centered vectors are independent,
the force matrix is scalar on the centered plane.
Its three off-diagonal inverse cubes are then equal,
so the three lengths are equal.

If the two vectors are dependent, the limiting
triangle is collinear. Since all its squared distances
are positive, one can take the coordinates on the
line to be real. In fact $Y(0)=cX(0)$ with $c\ne0$,
and the centered coordinates $\sqrt c X_i(0)$ have
real pair differences. Let the two successive gaps
in their real order be $a,b>0$, with common central
force multiplier $\lambda<0$. The difference of the
two adjacent acceleration differences is both
$\lambda(a-b)$ and $3(b^{-2}-a^{-2})$. These have
opposite signs unless $a=b$. Then the middle body
has centered coordinate zero. This is impossible
because each maximal star pole requires a nonzero
centered leading plus coordinate in the triple.
Thus the lengths are equal, and the three partial
potentials all equal $C=U/3$.

\paragraph{Cancellation of the principal parts.}
At every infinity point the limiting bounded length
is $r_0=1/C$, and each difference from $r_0$ is
$O(z^n)$. The internal force multiplier is
$4n^2/T^2=-3/r_0^3$. Use the exterior inertia
calculation with $m=n$. Its opposite, the triangle
inertia coefficient, is $T^2S_n/n^2$. The triangle
potential coefficient is $-3/(2r_0^3)$ times that
inertia coefficient, by expansion at the common
length. It is therefore $2S_n$. The exterior
potential contributes $S_n$, so constancy of the
total potential gives $S_n=0$.

Leading inertia and $S_n=0$ give the three
distinct cube-root phases of the leading signed
lengths $a_i$, as at the simple star. Their sum
is zero. In the adapted parameter, the relative
internal plus force matrix on the centered triple
is $(-3/r_0^3)\mathrm{Id}+O(z^n)$,
with additional crossing forces of order $z^n$.
For $1\le j<n$, its coefficient for a term
$z^{-2n+j}$ in $q_i^+$ must vanish, since
$(-2n+j)^2\ne (2n)^2$ and $dt/dz=T/z$ exactly.
Also $q_i^-=O(z^{2n})$ and $W^-=w_0+O(z^{3n})$.
Hence $r_{i4}^2=a_i^2z^{-2n}(1+O(z^n))$, so
$r_{i4}=a_i z^{-n}+O(1)$. The sum of all the
principal parts vanishes. This proves that
$C\sum_j(r_j+b_j)$ is constant.

\paragraph{The conic of group sums.}

Set $z_j=C(r_j+b_j)$, so $C^2r_jb_j=z_j$.
The potential and inertia identities give
\[
 z_1+z_2+z_3=S,\qquad z_1^2+z_2^2+z_3^2=Q
\]
for real constants $S,Q$. Positivity and
$1/r_j+1/b_j=C$ imply $z_j\ge4$ on the real
physical arc, and $S>12$ since the sums have
poles. Also $Q>S^2/3$: equality on the real
arc would force all three sums constant.
Hence the equations define a smooth conic, in which
the nonconstant group sums are Zariski dense.
At its points at infinity
all three coordinates have poles, since a
nonzero isotropic vector of zero coordinate sum
cannot have a zero entry. In particular each
$z_j$ has degree two on the conic.

\paragraph{The square forced by the planar Gram identity.}
Define $\delta_j=C(r_j-b_j)$. Its square is
$z_j(z_j-4)$. Let $e_j=r_j^2-b_j^2$ be the
difference of squares in the same group, so
$e_j=z_j\delta_j/C^2$. In the determinant of
the planar Gram matrix, use the three group
sums of squares and the three differences $e_j$
as variables. A double transposition of the
four bodies changes the signs of exactly two
differences and leaves the sums of squares
unchanged. Thus every monomial in the
determinant is even in all the differences
or odd in all three. The determinant is cubic,
and the coefficient of $e_1e_2e_3$ is $1/8$,
with group representatives $12,13,14$.
The other terms are rational functions of the
$z_j$, since the sums of squares and $e_j^2$
are in their field. Vanishing of the
determinant makes $\delta_1\delta_2\delta_3$
a rational function on the conic. Consequently
$\prod_j z_j(z_j-4)$ is a square in its
function field.

Choose a physical point with all three $z_j>4$.
Equality $z_j=4$ means $r_j=b_j$ and cannot
persist, as two equal distances with constant
partial potential would be fixed. At that point
put $u_j=z_j-4>0$. Then $\sum u_j=S-12$ and
$\sum u_j^2<(\sum u_j)^2$, so
\[
 Q<(S-8)^2+32.
\]
No point on the conic can have two coordinates
in $\{0,4\}$: its squared sum would then be
$S^2$, $16+(S-4)^2$, or $32+(S-8)^2$.
The last is smallest for $S>12$. Thus the
finite zeros of $z_j(z_j-4)$ are disjoint from
the zeros of the other two factors.

For either level $z_j=c$, the other coordinates
have sum $S-c$ and squared sum $Q-c^2$.
The two points at that level are distinct unless
$2(Q-c^2)=(S-c)^2$. This equality cannot hold
at both $c=0$ and $c=4$, since their discriminants
differ by $8S-48\ne0$. Thus $z_j(z_j-4)$ has a
simple zero where the other two factors are
nonzero. The product has odd order there, so it
cannot be a square on the conic. This contradicts
the Gram identity and proves that a finite triangle
is necessary in any degree. In fact the number of
triangular points on the normalization is even.
In each complementary group a triangle gives one
zero and a double-zero point gives two. The total
zero degree of the group is even because its poles
are nonreal and paired by conjugation.

\section{Counting triangles at degree sixteen with a reduced infinity divisor}
\label{sec:degree-sixteen-simple-counts}

For four equal masses at squared-distance degree
sixteen with a reduced infinity divisor, there must be
four, six, or eight finite triangular points.
Eight triangular points require every infinity
pair to have two or four poles. Four stars of
poles require exactly four triangular points.

\paragraph{Zeros of complementary sums at four-pole pairs.}
The following count applies in any degree if all
zeros are finite and the infinity divisor is
reduced, for unit masses. Let $t,s,f$ count the
conjugate infinity pairs with two, three, and
four poles, respectively. The leading force and
Gram conditions make each support a complementary
pair, a star, or a cycle, respectively. Suppose
$s>0$. A star then gives $UL^2=9$ by
Section~\ref{sec:simple-star-poles}. At each
four-pole pair the scaled binary centers must
therefore agree, since otherwise $UL^2<21/5$.
The rotation coefficient $\Theta$ there is
nonzero, since the identical-center case with
$\Theta=0$ has $UL^2$ equal to zero or $3/2$.
By the weak center equation the center separation
is $O(z)$ in the moving frame. As in the
mixed four-pole calculation of
Section~\ref{sec:degree-twelve-four-poles}, each
of the two polar complementary sums vanishes
at that pair.

Each complementary sum has poles at the $s$
stars and at most at the two-pole pairs where
that group is polar. Each two-pole pair
contributes to only one such group. None of
the sums is identically zero, by positivity on
the real arc. Counting zeros and poles across
all three sums, with one representative per
conjugate pair, gives
\[
 2f\le 3s+t .
\]

\paragraph{The possible numbers of triangular points.}
Now assume squared-distance degree sixteen. There
are four infinity pairs, with at most four simple
poles each, so the total pole degree is at most
thirty-two. There is at least one finite triangle
by Section~\ref{sec:finite-multiple-zero-reduced-infinity}.
Each finite distance zero is simple, and there
are only complementary double zeros and triangles
by Section~\ref{sec:degree-eight-coincidence}.
Counting zeros in each complementary group shows
that the number $N$ of triangles is even: each
triangle contributes one zero, each double zero
of the group contributes two, and the pole degrees
are even. Thus $2\le N\le10$.

\paragraph{Excluding two triangular points.}
If $N=2$, the partial potential $H_j=1/r_j+1/b_j$
in each complementary group has simple poles
at exactly the two triangular points. Shared
double-zero points contribute no pole to $H_j$
by constancy of the full potential.
At every infinity pair where both members of
a group have poles, that group's $H_j$ has a
zero at each conjugate point. Each $H_j$ can
support at most one such pair, so $t+2f\le3$.
At a star, all three $H_j$ have value $U/3$
by the finite limits in
Section~\ref{sec:simple-star-poles}.
Each $H_j-U/3$ still has pole degree two and
has zeros at every star pair, so $s\le1$.
Since $t+s+f=4$, these inequalities force
$s=1$, $t=3$, and $f=0$.

The three two-pole pairs then belong to three
distinct complementary groups. In each group
the member polar at the star has degree four
and its companion has degree two. The triangle
zero counts must differ by two, since all
double zeros are shared. Hence both triangles
contain the polar member of each group at the
star. These three edges form a star and cannot
constitute a triangle.

\paragraph{Excluding ten triangular points.}
If $N=10$, the total pole degree is
$30+2D$, where $D$ is the number of double-zero
points, so $D=0$ or $1$. For $D=0$ the pole
counts across the four infinity pairs must be
$(3,4,4,4)$. This violates $2f\le3s+t$.
For $D=1$ all four pairs have four poles, so
the two members of every complementary pair
have identical pole divisors. Their total
pole degree is then a multiple of four. In
each group the total zero degree is $10+2d_j$,
where $d_j$ counts double-zero points for that
group. Thus each $d_j$ is odd, which is
impossible with $\sum_j d_j=1$.

\paragraph{Eight triangular points cannot coexist with a star.}
For $N=8$ the pole incidences at representatives
of the infinity pairs total $12+D$.
In each complementary group that count is $4+d_j$,
with parity equal to the number $s$ of star pairs.
If $s$ is odd then every $d_j$ is odd, so $D\ge3$.
The only odd-star pattern with at least fifteen
pole incidences is $(3,4,4,4)$, which has already
been ruled out by $2f\le3s+t$. Hence $s$ is even.

If $s=2$, the other two pairs must have pole
counts $(2,4)$ or $(4,4)$. In the second case
$D=2$ and exactly one complementary group has
two double-zero points, since each $d_j$ is
even. Its pole count is six, so it is polar
at both four-pole pairs. Its pair sum has
pole divisor of degree four at the stars and
vanishes at the four points of the four-pole
pairs. It also vanishes to order at least two
at each shared double zero, since
$r+b=rb(1/r+1/b)$ and the partial potential
is regular there. This exceeds its pole degree.

If the other pairs have counts $(2,4)$, then
$D=0$ and every group is polar at exactly one
nonstar pair. The two stars share an edge,
whose companion is bounded with value $3/U$
at both star pairs. The companion has only
two poles, at the nonstar pair, so this value
cannot occur at four points.

If $s=4$, then $D=0$. The two distances in
each group have a product with zero divisor
equal to the eight triangular points and pole
divisor equal to the full infinity divisor.
The three products are therefore proportional
with positive real ratios. At each star the
bounded member of each group has value $3/U$,
so the ratios of the leading polar coefficients
are positive real. This contradicts the
distinct cube-root phases at a star.

\paragraph{Four stars.}
If every infinity pair is a star, let $c_i$
count the stars centered at body $i$ and $n_i$
count triangles omitting it. For each edge
$ij$ the pole degree is $2(c_i+c_j)$ and the
number of triangular zeros is $N-n_i-n_j$.
The difference between this pole degree and
the corresponding one for the complementary
edge equals the difference of triangular
zero counts, since the double zeros are shared.
Using $\sum_i c_i=4$, this gives
$n_i+n_j+2(c_i+c_j)=(N+8)/2$ for every edge.
Therefore $n_i+2c_i=(N+8)/4$ for each body.
Since eight triangles have been excluded in
the presence of a star, integrality forces
$N=4$. Then $c_i=1$ and $n_i=1$ for every
body, since $\sum_i c_i=4$ and each $c_i$
is at most one. In particular the four
triangular points are real, each having a
distinct label.

\section{Bounds on the orders of distance zeros at infinity}
\label{sec:extremal-infinity-zero-orders}

For arbitrary positive masses, suppose an irreducible
signed-distance curve has infinity divisor of degree
$2d$. At a conjugate pair $A$ of multiplicity $j$,
if any distance vanishes and $k$ is the largest
vanishing order, then $j+k\le d-1$. In the extremal
case $j+k=d-1$, a positive-genus normalization has
a real degree-two map whose fiber $A$ satisfies
$D_\infty\sim d A$. In particular its genus is at
most $d-1$.

Indeed, the distances vanishing to order $k$ lie
in $L(D_\infty-(j+k)A)$. If that divisor has
nonpositive degree, its space has dimension at most
one. Then all these distances are positive multiples
of one, by evaluation on the physical arc, and their
leading reciprocals cannot cancel. Thus the divisor
has positive degree, giving the bound on $j+k$.

If $j+k=d-1$, that divisor has degree two. In
positive genus its space has dimension at most two,
and the leading cancellation requires two independent
distances. Their quotient gives a real degree-two
function $x$: its pole bound has degree two, and
a degree-one function would force genus zero.
Dividing every maximal-order vanishing distance by
one of these two expresses it as a real affine function
of $x$. The positive coefficients in the reciprocal
cancellation force $x$ to take a real value at $A$
by the imaginary-part argument of
Section~\ref{sec:degree-twelve-infinity}. Hence $A$
is a fiber, and the pole bound of $x$ is exhausted.
Equating the degree-two divisor classes gives
$D_\infty-(j+k)A\sim A$, as claimed.

For the genus bound, multiply all distance coordinates
and the constant coordinate by a meromorphic function
with divisor $D_\infty-d A$. The resulting functions
belong to $L(d A)$. At least one has a nonzero part
that changes sign under the involution of the
degree-two map, since otherwise all coordinate ratios
would be invariant and could not generate the
normalization's function field. That part has pole
degree at most $2d$ and vanishes at the $2g+2$
ramification points, all outside the unramified
fiber $A$. Thus $g\le d-1$.

In particular at squared-distance degree sixteen
($d=4$), zeros have order at most two at simple
infinity pairs, at most one at double pairs, and
cannot occur at triple pairs. A double zero at a
simple pair or a simple zero at a double pair
forces genus at most three. A triple infinity pair
also forces this genus bound: if $D_\infty=3A+B$,
the finite distances at $A$ have pole bound $B$.
In positive genus the real-fiber argument from
Section~\ref{sec:small-degree-curves} gives $A\sim B$.
The same ramification count using $L(4B)$ then applies.

\section{Two fixed distances between disjoint pairs}
\label{sec:fixed-disjoint-pairs}

For any four positive masses, a constant-inertia orbit with two fixed
distances between disjoint pairs is a relative equilibrium. Label the
pairs $12,34$. Let $u=q_1-q_2$, $v=q_3-q_4$ and $w$ be the difference
of their centers of mass, directed from the second to the first.
Write $M_A=m_1+m_2$, $M_B=m_3+m_4$, and
\[
 \mu_1=\frac{m_1m_2}{M_A},\qquad
 \mu_2=\frac{m_3m_4}{M_B},\qquad
 \mu_0=\frac{M_A M_B}{M_A+M_B} .
\]
The inertia and twice the kinetic energy are the quadratic forms with
these weights in $(u,v,w)$ and $(\dot u,\dot v,\dot w)$, respectively.
The virial and energy identities make the potential and kinetic
energy constant.
Thus $a=|u|$, $b=|v|$, $c=|w|$ are fixed. If $c=0$, the coincident
pair centers give a fixed affine dependence, so
Section~\ref{sec:affine-dependence} applies. Now take $c>0$.

\paragraph{The algebraic curve of the relative angles.}
Let $\theta_u,\theta_v,\theta_w$ be the rod directions on the real
orbit. Set $\eta_1=\theta_u-\theta_w$, $\eta_2=\theta_v-\theta_w$ and
$X=e^{i\eta_1}$, $Y=e^{i\eta_2}$. For a crossing pair $i\in\{1,2\}$,
$j\in\{3,4\}$, define
\[
 \alpha_1=\frac{m_2}{M_A},\quad \alpha_2=-\frac{m_1}{M_A},\qquad
 \beta_3=-\frac{m_4}{M_B},\quad \beta_4=\frac{m_3}{M_B},\qquad
 d_{ij}^{\pm}=c+\alpha_i a X^{\pm1}+\beta_j b Y^{\pm1}.
\]
The two circular components of $q_i-q_j$ in the frame of $w$ are
$d_{ij}^{\pm}$ and the squares are $s_{ij}=d_{ij}^+d_{ij}^-$.
Write $U_\times=\sum_{i,j}m_i m_j/\sqrt{s_{ij}}$ for the crossing
potential, which is positive and constant, and $k_{ij}=s_{ij}^{-3/2}$
for the inverse cubes on the branches from the real orbit.

Assume the shape is nonconstant. By the square-class property,
the crossing distances and inverse cubes are in $\mathbb C(X,Y)$,
understood as the field generated by the two time germs. If $X,Y$
were algebraically independent, the crossing potential identity would
hold on the full complex torus as a rational identity. Letting $X$
tend to infinity at generic fixed $Y$ makes all four squared distances
diverge, contradicting $U_\times>0$. Therefore the angle arc is dense
in an irreducible algebraic curve in the torus.

Put $I_1=\mu_1a^2$, $I_2=\mu_2b^2$, $I_0=\mu_0c^2$, and $I=I_0+I_1+I_2$.
The angular momentum fixes $\dot\theta_w=(L-I_1\dot\eta_1-I_2\dot\eta_2)/I$.
Eliminating $\dot\theta_w$ gives the positive definite relative kinetic
matrix
\[
 H=\operatorname{diag}(I_1,I_2)-I^{-1}(I_1,I_2)^{\mathsf T}(I_1,I_2),
 \qquad Q=2T-L^2/I=\dot\eta^{\mathsf T}H\dot\eta>0.
\]
The tangential equations are $H\ddot\eta=\nabla_\eta U_\times$. This
follows by varying the two angles at fixed rod lengths in the
Lagrangian and eliminating the common angle at fixed $L$. The term
linear in $\dot\eta$ has constant coefficients and drops out.

On the smooth projective model of the angle curve, choose a point
where at least one of $X,Y$ has a pole. Such a point exists for a
nonconstant meromorphic function on a compact curve. With local
parameter $\tau$ write $X=x_0\tau^p(1+O(\tau))$ and
$Y=y_0\tau^q(1+O(\tau))$ for nonzero $x_0,y_0$ and integers $p,q$
that are not both zero. The angular equations and the radial
Newton equations in the frame of $w$ extend meromorphically, if
necessary on a double cover. Indeed the relative angular derivatives
are determined by the rational differentials $-i\,dX/X,-i\,dY/Y$ and
by a square root of the speed equation. Their time derivatives, the
common angular velocity, and the forces are then meromorphic too.
Near the chosen point the speed equation gives
\[
 \frac{\dot\tau}{\tau}\longrightarrow
 \pm i\sqrt{\frac{Q}{(p,q)H(p,q)^{\mathsf T}}} .
\]
This follows from the leading relative angular derivatives in
$\tau$, which are $-i(p,q)/\tau$. Thus all three angular velocities
have finite real limits and their time derivatives tend to zero.
In particular the two components of a rod's acceleration divided
by the corresponding rod components both tend to minus the square
of its limiting angular speed.

\paragraph{Unequal orders and a single divergent angle.}
At least one $s_{ij}$ has a finite limit at the chosen point, since
otherwise $U_\times$ tends to zero. If $p,q$ are nonzero and of
opposite signs, each of the two circular components diverges with a
single leading term, so all $s_{ij}$ diverge. If $p,q$ have the
same sign but unequal magnitudes, one component always diverges
and the other tends to $c$, again impossible.

If one order is zero, interchange the rods and reverse the two
circular components as needed so $X\to\infty$ and $Y\to y_0\ne0$.
Only one column $j$ can have $c+\beta_j b/y_0=0$. In that column,
boundedness of one squared distance bounds $X(c+\beta_j b/Y)$,
so both squares in the column have finite limits. If the limit of
this expression is $B$, the two squares have limits
$\alpha_i a(B+\alpha_i a)$. At most one vanishes. That would give
a single divergent potential term, which is impossible. The bounded
crossing forces have $d_{ij}^-\to0$, while the other forces have
$k_{ij}\to0$ and bounded $d_{ij}^-$. The minus component of
$\ddot w$ divided by $w^-$ therefore tends to zero. The corresponding
component of $\ddot v$ divided by $v^-$ tends to $-M_B/b^3$ from the
internal pair force. These limits contradict the common limiting
angular speed of $v$ and $w$, since $q=0$ implies $\dot\eta_2\to0$.

\paragraph{Equal divergence orders.}
The remaining case, after choosing the components, is that $X,Y$
both tend to infinity at the same order. Then $d_{ij}^-\to c$,
and at most two entries $d_{ij}^+$ can cancel their leading term.
If two cancel, the entries are in disjoint rows and columns. Label
them $13,24$. The two cancellations require, for $\lambda=m_1/m_2$,
\[
 \alpha_2=-\lambda\alpha_1,\qquad \beta_4=-\lambda\beta_3,
 \qquad m_3/m_4=\lambda .
\]
The two candidate bounded plus components are then $c+D,c-\lambda D$
with $D=\alpha_1 a X+\beta_3 b Y$. Since at least one crossing square
is bounded, $D$ is bounded in the two-entry case and both squares
have finite limits. They cannot both vanish because their sum with
weights $\lambda,1$ is $(1+\lambda)c^2$ at the limit. In all cases
therefore, a vanishing square would give a single divergent potential
term. Every bounded square has a finite nonzero limit.

The first angular force is
\[
 \partial_{\eta_1} U_\times
 =-\frac{ia}{2}\sum_{i,j} m_i m_j\alpha_i k_{ij}
                     (X d_{ij}^- -X^{-1}d_{ij}^+).
\]
It stays bounded. After division by $X$, a single bounded edge
would leave one nonzero limiting term. Hence there are two bounded
edges $13,24$. Denote their limiting inverse cubes by $k_1,k_2$.
The angular force limit after division by $X$ gives $k_2=\lambda k_1$.
The radial equation for $w$ in its minus component gives the square
of its limiting angular speed as
$\mu_0^{-1}(m_1m_3 k_1+m_2m_4 k_2)$. Together with the real angular
speed, $k_2=\lambda k_1$ and nonzero limits, this gives $k_1,k_2>0$.
The two limiting squares have positive real cubes. Since their
combination with weights $\lambda,1$ is positive real, both squares
must themselves be positive real. Otherwise a single nonreal cube
root would leave an imaginary part, or two nonreal cube roots would
both have negative real parts.

Write $D_0$ for the limit of $D$. In a neighborhood of $D_0$ define
the bounded part of the limiting potential by
\[
 F(D)=\frac{m_1m_3}{\sqrt{c(c+D)}}
      +\frac{m_2m_4}{\sqrt{c(c-\lambda D)}} ,
\]
with positive roots at $D_0$, as required by $k_1,k_2>0$.
It has $F'(D_0)=0$ and $F''(D_0)>0$. The exact first angular force
divided by $ia\alpha_1 X$ equals $F'(D)+O(|X|^{-1})$.
In fact $d_{ij}^-=c+O(|X|^{-1})$ and the unbounded inverse cubes are
$O(|X|^{-3/2})$. The boundedness of the angular force gives
$F'(D)=O(|X|^{-1})$, so $D-D_0=O(|X|^{-1})$ by the nonzero second
derivative. The bounded crossing potential therefore differs from
$F(D_0)$ by $O(|X|^{-1})$.

The two unbounded squares have leading terms
$\pm c a(\alpha_1-\alpha_2)X$ and their inverse roots have leading
coefficients with purely imaginary nonzero ratio. Their real
positive mass factors therefore leave a nonzero term of order
$|X|^{-1/2}$ in the crossing potential, which the bounded part
cannot cancel. This contradicts constancy of $U_\times$ and completes
the proof. The identities in the rod reduction and the force balances
are checked exactly in \path{fixed_disjoint_pairs.py}.

\section{Two fixed distances with a common endpoint}
\label{sec:fixed-adjacent-pairs}

Suppose that $|q_2-q_1|=a$ and $|q_3-q_1|=b$ are fixed on a planar
constant-inertia trajectory of four positive masses. The trajectory
is a relative equilibrium. Together with
Section~\ref{sec:fixed-disjoint-pairs}, this settles the case of any
two fixed pair distances.

\paragraph{Complex shape coordinates.}
Set $u=q_2-q_1$, $v=q_3-q_1$, $M_T=m_1+m_2+m_3$,
$\mu=M_Tm_4/(M_T+m_4)$, $\alpha=m_2/M_T$, and $\beta=m_3/M_T$.
Let $w$ be the vector from the center of mass of the triple to $q_4$.
In the frame aligned with $u$, use circular components with
$u^\pm=a$, $v^\pm=bX^{\pm1}$ and $w^+=Y$. Thus $X$ is the exponential
of $i$ times the angle from $u$ to $v$. In these coordinates,
\[
 \begin{aligned}
 s_{23}&=a^2+b^2-ab(X+X^{-1}),\\
 w^+w^-&=P(X)=P_0+K(X+X^{-1}),\qquad
 K=\gamma\alpha\beta ab,\quad \gamma=M_T/\mu>1.
 \end{aligned}
\]
The second identity follows by subtracting the triple's internal
inertia from the fixed total inertia and dividing by $\mu$.
If $X$ is constant, $s_{23}$ is constant and the three-distance result
already forces rigidity. Otherwise $P(X)$ is nonconstant and $Y$
is nonzero as a germ. Write
\[
 \begin{aligned}
 d_j^+&=Y+\alpha_j a+\beta_j bX,&
 d_j^-&=P(X)/Y+\alpha_j a+\beta_j b/X,\\
 (\alpha_1,\alpha_2,\alpha_3)&=(\alpha,\alpha-1,\alpha),&
 (\beta_1,\beta_2,\beta_3)&=(\beta,\beta,\beta-1).
 \end{aligned}
\]
These are the components of $q_4-q_j$, with $s_{j4}=d_j^+d_j^-$.
The four variable distances have a fixed positive potential sum
after subtracting the two fixed contributions. The square-class
property puts the four roots and inverse cubes in the field generated
by $X,Y$. If $X,Y$ were algebraically independent, the remaining
potential identity would hold on the full complex coordinate plane.
Taking $|X|\to\infty$ with $Y$ of order $X^2$ makes all four squares
diverge and the sum tend to zero, a contradiction. Thus the shape
arc is algebraic. Choose a pole of $X$ on the smooth projective
model of its curve and work in a local parameter there.

Write $Y\sim C X^\eta$, where $C\ne0$ and $\eta$ is rational.
At least one crossing square is bounded, since $s_{23}$ diverges
and the variable potential is positive and constant. If $\eta>1$,
each $d_j^+$ grows with $Y$ and $d_j^-$ has nonzero limit
$\alpha_j a$. If $\eta<1$, each $d_j^+$ grows with $X$ and each
$d_j^-$ grows with $P(X)/Y$. So $\eta=1$. Put
\[
 p_j=C+\beta_j b,\qquad h_j=K/C+\alpha_j a .
\]
These are the limits of $d_j^+/X$ and $d_j^-$. A bounded square
requires $p_j=0$ or $h_j=0$, so the possibilities are
\[
 \begin{array}{c|c|c}
 C & p_j=0 & h_j=0\\ \hline
 -\beta b & 1,2 & \\
 -\gamma\beta b & &1,3\\
 (1-\beta)b & 3 & \\
 \gamma\alpha\beta b/(1-\alpha)& &2
 \end{array}
\]
The two positive rows coincide precisely when $m_1m_4=m_2m_3$.

In the first row, boundedness of either entry makes $Y+\beta bX$
bounded, and the resulting two limiting plus components differ
by $a$. In the second row, boundedness of either entry makes
$X(P(X)/Y+\alpha a)$ bounded, and the resulting two scaled minus
components differ by $b$. In each row the bounded entries thus
cannot both tend to zero. A single vanishing square is impossible
in any row, since its inverse root would give an uncanceled pole
of the potential. The only possible simultaneous vanishing occurs
in the coincident positive rows.

\paragraph{No pole of the angular velocities.}
For the two fixed rods let $\omega_u,\omega_v$ be their physical
angular velocities. Write $A_u^\pm=u''{}^\pm/u^\pm$ and
$A_v^\pm=v''{}^\pm/v^\pm$, using the same rotating frame for both
numerators and denominators. With $k=s_{23}^{-3/2}$ and
$k_j=s_{j4}^{-3/2}$, Newton's equations give
\begin{align*}
 a A_u^\pm={}&-(m_1+m_2)/a^2
     +m_3\big((bX^{\pm1}-a)k-X^{\pm1}/b^2\big)
     +m_4(d_2^\pm k_2-d_1^\pm k_1),\\
 bX^{\pm1} A_v^\pm={}&-(m_1+m_3)X^{\pm1}/b^2
     +m_2\big((a-bX^{\pm1})k-1/a^2\big)
     +m_4(d_3^\pm k_3-d_1^\pm k_1).
\end{align*}
Since the rods have constant lengths,
$A_u^\pm=-\omega_u^2\pm i\dot\omega_u$ and
$A_v^\pm=-\omega_v^2\pm i\dot\omega_v$.
The radial sums make the angular speeds algebraic, so we may take
their physical branches on a finite cover of the curve. All the
equations continue there with the time derivative specified by
$\dot X/X=i(\omega_v-\omega_u)$.

Here is a useful consequence at the pole. If an angular speed
has a pole, take $d>0$ to be the largest pole exponent in powers
of $X$ and write $\omega_u=c_u X^d+o(|X|^d)$,
$\omega_v=c_v X^d+o(|X|^d)$, with at least one nonzero coefficient.
If $A_u^-$ and $A_v^+$ are both $o(|X|^{2d})$, the leading
coefficients of the angular equations give
\[
 d(c_v-c_u)=c_u\quad(c_u\ne0),\qquad
 d(c_v-c_u)=-c_v\quad(c_v\ne0).
\]
Indeed differentiation of the local Puiseux expansions uses
$\dot X=iX(\omega_v-\omega_u)$. If both coefficients are nonzero,
they are negatives of one another and $d=-1/2$. If only one is
nonzero then $d=-1$. Both contradict $d>0$.

At the coincident positive rows, write $Y=CX+B$. Boundedness of
$s_{34}$ forces $B$ bounded since $d_3^-=a+o(1)$ and
$d_3^+=B+\alpha a$. Boundedness of $s_{24}$ has the same consequence
since $d_2^+\sim bX$ and
\[
 P(X)/Y-(1-\alpha)a
 =\frac{P_0-(1-\alpha)aB+K/X}{CX+B}.
\]
Thus both squares are bounded. If both vanish, their inverse roots
must diverge with the same pole order by the potential identity,
so $k_2,k_3$ have the same pole order. The two large acceleration
ratios are then
$A_u^+\sim m_4 bX k_2/a$ and $A_v^-\sim m_4 aX k_3/b$.
The opposite ratios $A_u^-,A_v^+$ have lower orders since
$d_2^-=o(1)$ and $d_3^+=o(1)$. The radial sums would give angular
poles of the same order and the preceding contradiction applies.
Hence no crossing square vanishes at this pole. All inverse cubes
are bounded, so $A_u^-,A_v^+=O(1)$. The same angular argument
shows both angular velocities are bounded. Their derivatives are
also bounded, by the time derivation and their Puiseux expansions.

\paragraph{The limiting force and potential.}
Since $A_u^+,A_v^-=O(1)$, divide the plus $u$ equation by $X$,
and take the limit of the undivided minus $v$ force. The identities
are
\[
 m_4(p_2 k_2^0-p_1 k_1^0)=m_3/b^2,
 \qquad m_4(h_3 k_3^0-h_1 k_1^0)=m_2/a^2,
\]
where $k_j^0$ is zero whenever the square diverges. The first
negative row has no contribution to the first equation, and the
second negative row has none to the second. For the positive rows,
the first requires entry 2 and the second requires entry 3.
Thus only coincident positive rows could remain. In that case
$p_2=b$, $h_3=a$, and the two inverse cube limits are
$k_2^0=m_3/(m_4 b^3)$ and $k_3^0=m_2/(m_4 a^3)$.

Because $B$ is bounded, $d_2^+/X=b+O(|X|^{-1})$ and
$d_3^-=a+O(|X|^{-1})$. The two force equations used above, with
their bounded left sides after division or rescaling, now yield
$k_2=k_2^0+O(|X|^{-1})$ and $k_3=k_3^0+O(|X|^{-1})$. Here the two
divergent squares $s_{14},s_{23}$ have leading terms $abX,-abX$,
so their inverse cubes are $O(|X|^{-3/2})$. The bounded-distance
potential terms differ from their limits by $O(|X|^{-1})$ as well.
But the two divergent squares give inverse roots with leading
coefficients in a nonzero purely imaginary ratio. Their positive
mass factors give a nonzero term of order $|X|^{-1/2}$ in the
potential. This contradicts constancy and proves rigidity. The
coordinate and force identities are verified in \path{fixed_adjacent_pairs.py}.

\section{Two fixed distances from the center of mass}
\label{sec:fixed-center-radii}

For four positive masses, a planar constant-inertia orbit is rigid if
two bodies remain at fixed distances from the center of mass. Center
the positions and write $a=|q_1|$, $b=|q_2|$. A zero radius gives a
fixed affine dependence, already excluded for nonrigid motion in
Section~\ref{sec:affine-dependence}. Assume $a,b>0$.

\paragraph{The complex shape and its possible ends.}
Use circular components in the frame of $q_1$, so that
$q_1^\pm=a$, $q_2^\pm=bX^{\pm1}$ with $X$ the exponential of $i$
times the relative angle. Put $M_B=m_3+m_4$, $u=q_3-q_4$, and
$u^+=Y$. The center constraint and the inertia identity give
\[
 \begin{aligned}
 q_j&=-\frac{m_1 q_1+m_2q_2}{M_B}+\alpha_j u\quad(j=3,4),
 & (\alpha_3,\alpha_4)&=(m_4/M_B,-m_3/M_B),\\
 u^+u^-&=P(X)=P_0-K(X+X^{-1}), & K&=\frac{m_1m_2}{m_3m_4}ab,
 \end{aligned}
\]
where $P_0$ is constant. Indeed the inertia of bodies 3 and 4 is
the inertia of their center of mass plus $(m_3m_4/M_B)|u|^2$.
If $X$ is constant then both $|q_1-q_2|$ and $|u|$ are fixed,
and Section~\ref{sec:fixed-disjoint-pairs} applies. Otherwise $Y$
is a nonzero germ and $u^-=P(X)/Y$. All squared distances belong
to the germ field generated by $X,Y$, so their positive roots
also belong to it by the square-class property. If the generators
were independent, the constant potential would be a rational
identity on the full complex coordinate plane. Taking $Y$ of
order $X^2$ and letting $|X|\to\infty$ makes all distances diverge
in modulus and the potential tend to zero. Thus the shape arc is
algebraic. Work at a pole of $X$ on a smooth projective model.

The squares $s_{12},s_{34}$ grow like $-abX,-KX$ at the pole.
At least one crossing square is bounded, since $U$ is
positive and constant. For $i=1,2$ and $j=3,4$, let
$d_{ij}=q_j-q_i$. Then
\[
 d_{ij}^\pm=\alpha_j u^\pm-A_i a-B_i bX^{\pm1},
 \quad A_i=m_1/M_B+\mathbf 1_{i=1},\quad B_i=m_2/M_B+\mathbf 1_{i=2}.
\]
If $Y$ grows faster than $X$, every plus component grows with
$Y$ and each minus component has a nonzero limit. If $Y$ grows
more slowly than $X$, all plus components grow with $X$ and all
minus components grow with $P(X)/Y$. Thus $Y/X\to C\ne0$. A bounded
square requires a zero in one of the two leading components
\[
 d_{ij}^+/X\longrightarrow \alpha_j C-B_i b,\qquad
 d_{ij}^-\longrightarrow -\alpha_j K/C-A_i a .
\]
All choices for $C$ are real. Interchange 3 and 4 if necessary
so that $C>0$. The plus cancellation is then in column 3 and the
minus cancellation in column 4. They coincide at rows $i,k$ only
if $B_i A_k=-\alpha_3\alpha_4 K/(ab)=B_1 A_2$, so $i=1,k=2$.
Thus there are three possible values of $C$. At the smaller value
only $14$ can stay bounded by a minus cancellation. At the larger
value only $23$ can stay bounded by a plus cancellation. At the
common value $C_*=B_1 b/\alpha_3$ the candidates are $13,24$.

A single vanishing squared distance is impossible by the constant
potential. At $C=C_*$ write $Y=C_*X+B_0$ with $B_0=o(|X|)$,
and put $\lambda=m_1/m_3$ and $\mu=m_2/m_4$. Boundedness of either
candidate bounds $B_0$, since $d_{13}^+=\alpha_3 B_0-A_1 a$,
$d_{13}^-\to-(1+\lambda)a$, and
\[
 d_{24}^-=\alpha_4\frac{P_0+(K/C_*)B_0-K/X}{C_*X+B_0}-\frac{B_2 b}{X},
 \qquad d_{24}^+/X\longrightarrow -(1+\mu)b.
\]
Thus both squares are bounded. If both vanished then
$q_3^+\to a$, $q_3^-\to-\lambda a$ and
$q_4^+/X\to-\mu b$, $Xq_4^-\to b$. The last two bodies would
contribute $-m_1 a^2-m_2 b^2$ to the limiting inertia, giving
$I=0$. Therefore every bounded square has a nonzero limit.

\paragraph{Angular speed limits.}
For bodies 1 and 2 put $A_i^\pm=q_i''{}^\pm/q_i^\pm$ in the
rotating frame and let $\omega_i$ be their physical angular speeds.
The same circular acceleration identities as for two fixed adjacent
distances hold, with
\[
 A_i^\pm=-\omega_i^2\pm i\dot\omega_i,qquad
 \dot X/X=i(\omega_2-\omega_1).
\]
The radial sums make the angular speeds algebraic, so these
identities extend on their finite cover as before. All inverse
cubes are bounded at the pole, and $A_1^-,A_2^+$ are bounded
because the minus components stay bounded and the plus components
are $O(|X|)$. The pole argument of
Section~\ref{sec:fixed-adjacent-pairs} shows that both angular
speeds stay bounded. Their time derivatives tend to zero from
the Puiseux expansions and the equation for $\dot X$.

A lone bounded edge $14$ would give a growing force in $A_1^+$
with a nonzero coefficient. A lone bounded edge $23$ would do
so in $A_2^-$. Thus $C=C_*$. The two component
ratios $A_1^\pm$ must have the same limit, and their forces come
only from $13$ there. Hence $d_{13}^+\to-(1+\lambda)a$ as well.
Likewise the matching ratios at body 2 require
$Xd_{24}^-\to-(1+\mu)b$. Thus the two remaining limiting radii
have squares $\lambda^2 a^2,\mu^2 b^2$, and
\[
 I=m_1(1+\lambda)a^2+m_2(1+\mu)b^2,
 \qquad P_0=\lambda^2 a^2+\mu^2 b^2 .
\]
The second equality follows by subtracting the center-of-mass
inertia of the pair $34$ from the total inertia in these coordinates.

\paragraph{First correction and the phase of the divergent roots.}
Write $q_3=-\lambda q_1+\zeta$, $q_4=-\mu q_2-\nu\zeta$ with
$\nu=m_3/m_4$, and put $\delta=\zeta^+$. Then $\delta\to0$ and
the inertia relation gives
\[
 \zeta^- = \frac{(\lambda a-\mu b/X)\delta}
                       {\mu b X-\lambda a+(1+\nu)\delta}.
\]
Put $H_1=1+\lambda$, $H_2=1+\mu$. The two bounded squares have
expansions
\[
 s_{13}=H_1^2 a^2-H_1 a\delta+O(|\delta/X|),\qquad
 s_{24}=H_2^2 b^2+H_2\nu\lambda a\delta/\mu+O(|\delta/X|).
\]
Let $K_1,K_2$ be the nonzero limiting inverse cubes of $13,24$,
and let $W_1,W_2$ be the angular speed limits. Then
$W_1^2=m_3 H_1 K_1$ and $W_2^2=m_4 H_2 K_2$. Both are nonzero
real numbers because the two limiting squares are positive real.
Moreover the angular momentum tends to
\[
 L=m_1 H_1 a^2 W_1+m_2 H_2 b^2 W_2.
\]
Indeed the plus and minus corrections $\zeta^+,\zeta^-$ are
$O(|\delta|),O(|\delta/X|)$, as are their derivatives in a fixed
frame after extracting the common rotation. The cross terms in
angular momentum therefore vanish, leaving the two limiting pairs.
Since $L$ is real, the $W_i$ cannot have one real and the other
purely imaginary. Their ratio $t=W_2/W_1$ is real and nonzero.

Choose a common branch of $X^{-1/2}$. The four divergent squares
$s_{12},s_{34},s_{14},s_{23}$ grow with leading coefficients
$-ab,-\lambda\mu ab,\mu ab,\lambda ab$ times $X$. Accordingly
their inverse cube coefficients at order $X^{-3/2}$ are nonzero
purely imaginary $T_{12},T_{34}$ and nonzero real $T_{14},T_{23}$.
Put
\[
 D_1=T_{12}-T_{14},\qquad D_2=T_{12}-T_{23},\qquad
 D_*=T_{12}+T_{34}-T_{14}-T_{23}.
\]
The divergent terms of the potential have leading coefficient
$-m_1m_2abD_*$ at order $X^{-1/2}$. If $D_*$ vanished, cancellation
of its imaginary and real parts would require $\lambda\mu=1$
and $\lambda=\mu$, respectively, from the magnitudes of the four
coefficients. But for $\lambda=\mu=1$ the squares $s_{12},s_{34}$
agree identically by the formula for $P(X)$ and so have the same
positive root on the physical orbit. Then $T_{34}=T_{12}$ and the
imaginary part of $D_*$ cannot vanish. Thus $D_*\ne0$.

The bounded terms change by $O(|\delta|)$, so constancy requires
$\delta\sim Z X^{-e}$ with $Z\ne0$ and $0<e\le1/2$. We give the
coefficient calculation explicitly. Let
\[
 R_1=m_3 K_1 Z/a,\quad R_2=m_4\nu\lambda aK_2 Z/(\mu b^2),\qquad
 P_1=(m_2 b/a)D_1,\quad P_2=(m_1 a/b)D_2 .
\]
At order $X^{-e}$ the $\delta$ corrections to $\omega_i^2$ and
$A_i^+-A_i^-$ are respectively
\[
 (R_1,-R_2)\quad\text{and}\quad(R_1,R_2).
\]
The divergent-edge corrections at order $X^{-1/2}$ to those same
quantities are $(-P_1/2,-P_2/2)$ and $(P_1,-P_2)$.
For example the plus force ratio at body 1 from the bounded edge
is $m_3(-H_1+\delta/a)s_{13}^{-3/2}$ and its minus ratio is
$-m_3H_1s_{13}^{-3/2}+O(|\delta/X|)$. The divergent plus force
contributes $(m_2 b/a)(T_{12}-T_{14})X^{-1/2}$. At body 2 the
bounded minus ratio is $m_4(-H_2-\nu X\zeta^-/b)s_{24}^{-3/2}$,
while the divergent minus force contributes
$(m_1 a/b)(T_{12}-T_{23})X^{-1/2}$. These yield the stated
coefficients using the two bounded squares.

Put $\Omega=W_2-W_1$. For an angular speed coefficient $w_i$ at
order $X^{-e}$, the coefficient of $2i\dot\omega_i$ at that order
is $2e\Omega w_i$. If $e<1/2$, dividing the two angular equations
by the nonzero $R_i$ gives $e\Omega=W_1$ and $-e\Omega=W_2$.
They imply $e=-1/2$, impossible. Thus $e=1/2$. Including the
divergent terms gives the angular balances
$2(W_2-3W_1)R_1=(W_2+3W_1)P_1$ and
$2(3W_2-W_1)R_2=(3W_2+W_1)P_2$. In the potential, the derivative
of the bounded part with respect to $\delta$ is
$m_1 a(W_1^2-W_2^2)/2$. Put $S=W_1^2 Z/(m_2 b)$. The two
angular balances exclude $t=-3,-1/3$ and the three equations become
\[
 D_1=\frac{2(t-3)S}{H_1(t+3)},\qquad
 D_2=\frac{2t^2(3t-1)S}{H_2(3t+1)},\qquad
 D_*=\frac{1-t^2}{2}S.
\]
Thus $t^2\ne1$. The first two equations give a real ratio $D_1/D_2$.
Their equal nonzero imaginary parts force $D_1=D_2$, so $T_{14}=T_{23}$
and $\lambda=\mu$. The ratio $D_*/D_1$ is also real. Comparing real
parts shows this ratio is two, since those parts are $-2T_{14}$ and
$-T_{14}$. The imaginary parts now give $T_{34}=T_{12}$, so
$\lambda\mu=1$. Hence $\lambda=\mu=1$ and $H_1=H_2=2$.
Using $D_*=D_1+D_2$ gives
\[
 1-t^2=\frac{2(t-3)}{t+3}+\frac{2t^2(3t-1)}{3t+1},
 \qquad (t^2-1)(9t^2+26t+9)=0.
\]
Since $t^2\ne1$, $9t^2+26t+9=0$. The equality $D_1=D_2$ also
requires $3t^4+8t^3-6t^2+8t+3=0$, coprime to the quadratic.
This contradiction proves the result. The limiting coefficients
and the final polynomial identities are checked in
\path{fixed_center_radii.py}.

\section{A fixed center-of-mass radius and an incident pair distance}
\label{sec:fixed-incident-center}

For arbitrary positive masses, suppose a planar constant-inertia
orbit has $|q_1|=a$ fixed in centered coordinates and $|q_2-q_1|=b$
fixed. It is a relative equilibrium. As in the preceding section,
a zero radius gives a fixed affine dependence. Assume $a,b>0$.

Put $v=q_2-q_1$, and in the frame of $q_1$ use $q_1^\pm=a$,
$v^\pm=bX^{\pm1}$. Write $u=q_3-q_4$, $Y=u^+$,
$M_A=m_1+m_2$, $M_B=m_3+m_4$, $M=M_A+M_B$, and
$\alpha_3=m_4/M_B$, $\alpha_4=-m_3/M_B$. The center constraint
gives $q_j=-(M_Aq_1+m_2 v)/M_B+\alpha_j u$ for $j=3,4$.
The inertia identity now gives
\[
 \begin{aligned}
 u^+u^-&=P(X)=P_0-K(X+X^{-1}), & K&=\frac{m_2 M}{m_3m_4}ab,\\
 P_0&=\frac{M_B}{m_3m_4}
   \left(I-\frac{M_A M}{M_B}a^2-\frac{m_2(m_2+M_B)}{M_B}b^2\right).
 \end{aligned}
\]
If $X$ is constant, the radius of $q_2=q_1+v$ is also fixed and
Section~\ref{sec:fixed-center-radii} applies. Otherwise $u^-=P(X)/Y$,
and the germ field generated by $X,Y$ contains all the squared
distances. It also contains the positive roots by the square-class
property. The potential after subtracting the fixed $12$ contribution
is positive and constant. If $X,Y$ were algebraically independent,
letting $Y$ grow as $X^2$ would make every remaining squared distance
diverge, contradicting that constant. Thus the shape arc lies on an
algebraic curve. Choose a pole of $X$ on its smooth projective model.

Define $d_{ij}=q_j-q_i$ for the crossing edges $i=1,2$, $j=3,4$,
and use the constants
\[
 A=M/M_B,\qquad B_1=m_2/M_B,\quad B_2=1+B_1,
 \qquad d_{ij}^\pm=\alpha_j u^\pm-Aa-B_i b X^{\pm1}.
\]
At least one crossing square is bounded because $s_{34}=P(X)$
diverges. If $Y$ grows faster than $X$, the plus components grow
with $Y$ and the minus components tend to $-Aa$. If it grows
more slowly, the plus components grow with $X$ and the minus
components with $P(X)/Y$. Thus $Y/X\to C\ne0$. The candidate
bounded squares require $\alpha_j C-B_i b=0$ or
$-\alpha_j K/C-Aa=0$. As all such $C$ are real, exchange 3 and 4
if necessary so $C>0$. The plus cancellations are then in column
3, and the minus cancellations in column 4. The value
\[
 C_* = B_1 b/\alpha_3 = -\alpha_4 K/(Aa) = m_2 b/m_4
\]
allows the three bounded candidates $13,14,24$. At the only other
value, $B_2 b/\alpha_3$, there is just the candidate $23$.

At $C=C_*$, write $Y=C_*X+D$, with $D=o(|X|)$. We have
\[
 \begin{aligned}
 d_{13}^+&=\alpha_3 D-Aa,& d_{13}^-&\longrightarrow -Ma/m_3,\\
 d_{i4}^+/X&\longrightarrow -C_*-(i-1)b,
 &d_{i4}^-&=\alpha_4\frac{P_0+(K/C_*)D-K/X}{C_*X+D}-\frac{B_i b}{X}.
 \end{aligned}
\]
Consequently a bound on any candidate bounds $D$ and all three
squares. The two edges $14,24$ cannot both vanish, since the
limits of their scaled minus components differ by $b$. If some
squares vanish, there must be at least two by the constant potential.
Thus $13$ vanishes along with $14$ or $24$. The limit of $D$ is then
$Ma/m_4$. Substitution into the limit of $Xd_{i4}^-$ gives
$I=-Ma^2+m_2 b^2$ for a zero of $14$ and $I=-Ma^2$ for a zero of
$24$. The latter is impossible. At the other value of $C$, the
single bounded square cannot vanish either.

Use the two angular velocities of $q_1$ and $v$ and their component
acceleration ratios $A_1^\pm$ and $A_v^\pm$, respectively. These
are the same angular identities as in
Section~\ref{sec:fixed-adjacent-pairs}. The Newtonian force components
are algebraic, and the radial sums therefore put the angular
velocities on a finite cover of the shape curve. If $13,14$ both
vanish, their inverse cubes have the same pole order, since their
inverse roots must cancel to leading order in the potential. In
this case the plus acceleration of $q_1$ is dominated by edge $14$,
and the minus relative acceleration of $v$ by edge $13$ in the
force on $q_1$. Writing $k_{ij}=s_{ij}^{-3/2}$, the resulting ratios
are asymptotic to
\[
 A_1^+\sim -m_4(C_*/a)Xk_{14},\qquad
 A_v^-\sim M(a/b)Xk_{13}.
\]
The opposite ratios $A_1^-,A_v^+$ have lower order. Thus the angular
velocities would have poles of the same positive order from the
radial sums. The angular pole contradiction in
Section~\ref{sec:fixed-adjacent-pairs} applies, ruling out these zeros.

All remaining inverse cubes are bounded. Therefore $A_1^-$ and
$A_v^+$ are bounded, which by the same angular argument bounds both
angular velocities and all four acceleration ratios. At the larger
$C$, only $23$ remains bounded. The plus force on $q_1$ then has
the uncanceled leading term $m_2 X/b^2$ from the fixed edge $12$,
contradicting bounded $A_1^+$. At $C=C_*$ the minus acceleration of
$v= q_2-q_1$ instead tends to $Ma k_{13}^0\ne0$, where $k_{13}^0$
is the limiting inverse cube. Indeed the fixed edge contributes
$O(|X|^{-1})$, the edges to body 4 have vanishing minus components,
and $s_{23}$ diverges. Only $13$ gives a nonzero limit. Since
$v^-=b/X$, this contradicts bounded $A_v^-$. This proves the
claim. The inertia and force identities are checked in
\path{fixed_incident_center.py}.

\section{A fixed center-of-mass radius and a disjoint pair distance}
\label{sec:fixed-disjoint-center}

For arbitrary positive masses, suppose a planar constant-inertia orbit
has $|q_1|=a$ fixed in centered coordinates and $|q_3-q_4|=b$ fixed.
It is a relative equilibrium. Together with the preceding fixed-distance
theorems, this proves rigidity whenever any two distinct separations
among the four bodies and their center of mass stay fixed.

\paragraph{Three fixed Jacobi lengths.}
Assume $a>0$, since a body fixed at the center gives a fixed affine
dependence. Let $V=m_3+m_4$, $N=m_2+V$, and $M=m_1+N$. Write
$u=q_3-q_4$, let $Q_{34}$ be the pair center, and put $w=q_2-Q_{34}$.
Then
\[
 Q_{34}=-\frac{m_1}{N}q_1-\frac{m_2}{N}w,
 \qquad q_j=Q_{34}+\alpha_j u,\quad
 (\alpha_3,\alpha_4)=(m_4/V,-m_3/V).
\]
The inertia and kinetic energy split in $q_1,u,w$ with positive weights
$m_1M/N$, $m_3m_4/V$, $m_2 V/N$, respectively. Thus $c=|w|$ is fixed.
If $c=0$, then $q_2=Q_{34}$ gives a fixed affine dependence. Take
$c>0$ and use the circular components in the frame of $w$,
\[
 w^\pm=c,\qquad q_1^\pm=aX^{\pm1},\qquad u^\pm=bY^{\pm1}.
\]
The ratios $X,Y$ are exponentials of the two relative angles. If $X$
is constant then $s_{12}$ is fixed and Section~\ref{sec:fixed-incident-center}
applies. If $Y$ is constant then $s_{23},s_{24}$ are fixed, also giving
rigidity. Suppose both are nonconstant. With $A=M/N$, $B=m_2/N$ and
$C=V/N=1-B$, the circular components of the five variable edges are
\[
 d_{12}^\pm=-AaX^{\pm1}+Cc,
 \quad d_{1j}^\pm=-AaX^{\pm1}-Bc+\alpha_j bY^{\pm1},
 \quad d_{2j}^\pm=-c+\alpha_j bY^{\pm1}\quad(j=3,4),
\]
where $d_{ij}=q_j-q_i$. Their crossing products are the squared
distances. The square-class property gives all positive distances as
rational functions of $X,Y$ on the shape arc. If the two generators
were independent, taking $X$ of order $Y^2$ at complex infinity would make all
five variable terms tend to zero, contradicting their constant positive
sum. Therefore the shape arc is on an algebraic curve.

The inertia weights times $a^2,b^2,c^2$ are positive rotational
inertias $J_1,J_u,J_w$ of three fixed-length rods. Eliminating the
common angular speed using $L$ gives a constant positive definite
kinetic form in the derivatives of the two relative angles, with
constant positive squared speed on a nonrigid orbit. As in
Section~\ref{sec:fixed-disjoint-pairs}, on a smooth projective model
the angular equations continue on a finite cover of the curve.
At any end where $X$ or $Y$ has a pole, the relative angular speeds
have limits proportional to the two integer orders of $X,Y$ at the
end, with a nonzero real proportion. In particular all three
physical angular speeds have real finite limits and their derivatives
tend to zero. The logarithmic derivative of a coordinate with nonzero
order has a nonzero limit. These facts follow by inserting the two
logarithmic differentials into the constant kinetic form, whose leading
term is minus a positive number times the inverse square of the local
parameter.

\paragraph{Ends where both angle coordinates have nonzero orders.}
If the orders are of opposite signs, the two circular components of
each edge $1j$ diverge, as do the other variable squares. If the orders
have the same sign but are unequal, the growing component of each edge
$1j$ has one dominant term and the other tends to $-Bc\ne0$. Again
all five diverge. Equal nonzero orders reduce by interchanging the
components to $X,Y\to\infty$ with the same order. Then at most one
edge $1j$ can remain bounded, since $\alpha_3,\alpha_4$ have opposite
signs. Such an edge must exist and its square cannot vanish, since
the other four terms tend to zero. Its minus component tends to $-Bc$,
giving a nonzero limiting minus force on $q_1$, while $q_1^-=a/X$.
The quotient by $q_1^-$ would diverge, contradicting bounded angular
speed and acceleration. Hence the two coordinates cannot both have
nonzero orders at an end.

\paragraph{An end where only $Y$ has nonzero order.}
Take $Y\to\infty$ with $X\to X_0\ne0$ and put
$h=-Aa/X_0-Bc$. The minus components of $d_{13},d_{14}$ tend to $h$.
If $h=0$, then $X_0=-Aa/(Bc)$, $d_{12}^-\to c$, and $d_{12}^+$ has
a positive limit. The two crossing squares $s_{13},s_{14}$ either
both diverge or both stay bounded. Indeed their plus components grow
like $\alpha_j bY$ and their scaled minus components differ by $b$.
If bounded, at most one can vanish, which would contradict constancy
of potential. Thus the inverse cubes of both are bounded and their
minus forces vanish. The $23,24$ minus forces also vanish by divergence
of those squares. Writing $k_{12}^0\ne0$ for the inverse cube limit of
$12$, the limiting minus equation of $q_1$ gives $\omega_1^2=M k_{12}^0$,
since $q_1^-\to-m_2 c/M$. The minus equation of $w=q_2-Q_{34}$ gives
$\omega_w^2=m_1 k_{12}^0$. This is impossible because $X$ has order zero,
so the limiting angular speeds coincide.

Now take $h\ne0$. All edges except $12,34$ diverge and $s_{12}$
has a nonzero limit. The limiting angular speeds of $q_1,w$ coincide
at a real value $\Omega\ne0$, since otherwise the finite nonzero
force from $12$ could not act on $q_1$. Both components of the force
on the pair center $Q_{34}$ tend to zero, with orders $O(|Y|^{-1/2})$
in the plus and $O(|Y|^{-3/2})$ in the minus component. Their kinematic
limits are $-\Omega^2 Q_{34}^\pm$, so the limits of both center
components vanish. This forces $X_0=-1$ and $m_1 a=m_2 c$.

Put $\delta=X+1$ and choose a branch of $Y^{-1/2}$. The bounded
term from $12$ changes quadratically in $\delta$, with nonzero
coefficient, because
$s_{12}=A^2a^2+C^2c^2-ACac(X+X^{-1})$.
If the leading $Y^{-1/2}$ coefficient of the other four terms were
nonzero, then $\delta$ would have order $Y^{-1/4}$. The two components
of $Q_{34}$ are both proportional to $\delta$ to first order in the
frame of $w$. At that order their physical acceleration multipliers
would be $-(\Omega\mp(\omega_u-\Omega)/4)^2$. The center forces are
of higher order and so both multipliers would vanish, contradicting
$\Omega\ne0$. Thus the leading crossing potential cancels.

Let $\lambda=m_1/m_2$ and $\mu=m_3/m_4$. Using $c=\lambda a$, the
leading squares $s_{13},s_{14},s_{23},s_{24}$ after extracting $Y$
are proportional to $1,-\mu,-\lambda,\lambda\mu$ with a positive
real factor. The real and imaginary parts of the leading potential
must each cancel. Comparing magnitudes in the two groups gives
$\lambda\mu=1$ and $\lambda=\mu$, respectively. Hence the masses are
$m,m,n,n$ in the order $1,2,3,4$, and $a=c$. Put $p=m/(m+2n)$.
In this case the limit of the inverse cube of $12$ is $(2a)^{-3}$,
since $\Omega$ is real and the limiting equation of $q_1$ gives
$\Omega^2=2m k_{12}^0$. Thus $\Omega^2=m/(4a^3)$.

At $\delta=0$ the four crossing squares pair as $s_{13}=s_{24}$
and $s_{14}=s_{23}$. The root branches of each matching pair have
opposite signs near this complex end, as required by their leading
cancellation. Write $\gamma_{13},\gamma_{14}$ for the leading inverse
root coefficients of $13,14$, and $\gamma=\gamma_{13}+\gamma_{14}\ne0$
because one is real and the other purely imaginary. The crossing
potential vanishes at $\delta=0$ on these branches and has linear
coefficient in $\delta$ equal to
$-mn(1+p)\gamma Y^{-1/2}/2+O(|Y|^{-3/2})$.
For this coefficient, the scaled squares $s_{13}/Y,s_{14}/Y$
have relative derivative $1+p$ at the end, while $s_{23}/Y,s_{24}/Y$
have zero limiting derivative, as $d_{2j}^\pm$ is independent of $X$.
Meanwhile $s_{12}=4a^2+a^2(1-p^2)\delta^2+O(|\delta|^3)$.
Since $X$ is nonconstant, dividing the potential change by $\delta$
shows that
\[
 \delta\sim ZY^{-1/2},\qquad Z=-\frac{8an\gamma}{m(1-p)} .
\]
The center's minus force is still $O(|Y|^{-3/2})$, so its minus
kinematic coefficient at $Y^{-1/2}$ gives
$\Omega+(\omega_u-\Omega)/2=0$. Thus $\omega_u=-\Omega$ at the limit.
Its plus component in the frame of $w$ is $-pa\delta$. The physical
acceleration coefficient is then $4pa\Omega^2 Z$. The leading plus
force on $Q_{34}$ is $-m\gamma/a$ at that same order. Indeed the four
inverse cube coefficients obey $T_{24}=-T_{13}$ and $T_{23}=-T_{14}$,
so the weighted plus force coefficient is $-mb(T_{13}-T_{14})/2$,
and $\gamma=(ab/2)(T_{13}-T_{14})$. Equating the acceleration and
force gives $Z=-a\gamma/p$. This contradicts the potential value of
$Z$, since $8n/[m(1-p)]=4/p$. This excludes every end of this type.

\paragraph{An end where only $X$ has nonzero order.}
Take $X\to\infty$ with $Y\to Y_0\ne0$. The squares $s_{23},s_{24}$
have finite limits and cannot both vanish. In fact the two possible
vanishing components at each edge require $Y_0=c/(\alpha_j b)$ or
$Y_0=\alpha_j b/c$. Both edges cannot satisfy these conditions,
since $\alpha_3,\alpha_4$ are distinct and $\alpha_3\alpha_4<0$.

The square of $12$ diverges and at most one edge $1j$, $j=3,4$,
can stay bounded or diverge more slowly than $X$, since that requires
$-Bc+\alpha_j b/Y_0=0$. If such an edge is bounded with nonzero
limit, the plus acceleration of $u=q_3-q_4$ diverges due to its force
from body 1. All other inverse cubes are bounded because no single
square can vanish. If the exceptional edge vanishes then one of
$23,24$ must also vanish with the same order by potential cancellation.
Its force has a bounded separation vector, whereas the plus separation
of the vanishing edge $1j$ grows as $X$. Thus the latter still dominates
the acceleration of $u$, which must be bounded because $Y$ has order
zero. This excludes both bounded cases.

If the exceptional edge diverges at order $X^d$, $0<d<1$, then the
plus acceleration ratio of $q_1$ is $O(|X|^{-3d/2})$, and its limiting
angular speed is zero. Since $\dot X/X$ has nonzero limit, the identity
$A_1^+=-\omega_1^2+i\dot\omega_1$ forces $\omega_1=O(|X|^{-3d/2})$
by the leading nonzero term of its Puiseux expansion. The minus ratio
must have the same bound. In reality that exceptional edge gives a
nonzero minus ratio at order $X^{-d/2}$, which dominates all other
terms. This contradiction shows that all three squares $s_{1j}$,
$j=2,3,4$, diverge linearly in $X$. The same plus-ratio estimate then gives
$\omega_1=O(|X|^{-3/2})$. Its minus ratio at order $X^{-1/2}$ must vanish.

Write $z_j=q_j+(m_1/N)q_1$ for the positions in the center of the
triple. With $Y\to Y_0$, these have fixed finite limits in the frame
of $w$ and each $z_j^-$ has nonzero limit. The coefficient of $X$ in
$s_{1j}$ tends to $-Aa z_j^-$. Thus the vanishing minus ratio just
proved is equivalent to vanishing of the coefficient of $X^{-1/2}$
in the external potential $\sum_{j=2}^4 m_1m_j/\sqrt{s_{1j}}$.
The internal squares of the triple all have nonzero finite limits,
since a lone zero would give a potential pole. The external forces
on this triple tend to zero, so its limiting shape in its own center
is a complex central configuration with real angular speed
$\Omega=\omega_u=\omega_w\ne0$. Here $Y$ has zero order, while
$\dot X/X\to-i\Omega$. If the triple is collinear, $Y_0=\pm1$ and
the three nonzero $z_j^-$ are real of mixed signs because their
weighted sum is zero. The inverse roots in the external potential
split into real and imaginary phase groups, one of which is a
singleton. Thus their leading sum cannot vanish.

For a noncollinear central triple, independence of the two edge
directions at each body makes the three inverse cubes equal to
$\Omega^2/N=b^{-3}$. Therefore each of $s_{23},s_{24}$ is $b^2$
times a cube root of unity. If either square is nonreal, both are
conjugate and $m_3=m_4=n$ by reality of the internal inertia. But
then that inertia would be $(n^2-m_2n)b^2/(m_2+2n)<nb^2/2$,
below the contribution of the pair $34$ alone. Thus the limiting
triangle is a real equilateral shape with positive internal roots.

\paragraph{The equilateral limit and its next term.}
Vanishing of the leading external potential at a real equilateral
triple forces all three of its masses to agree. Here is the exact
elimination. Let $r,s,1$ be the three masses after dividing by the
third, and $\omega$ a primitive cube root of unity. Set
$z_j=(r+s+1)\omega^{j-1}-(r+s\omega+\omega^2)$ for $j=1,2,3$.
Up to a common factor these are the limiting centered minus components.
Write $m_j'=(r,s,1)_j$ and $f_j=(m_j')^2/z_j$. A zero sum of the
three inverse roots weighted by the masses requires
$\sum f_j^2-2\sum_{i<j}f_i f_j=0$, by two squarings.
After clearing denominators, reduce by $\omega^2+\omega+1$ and
divide the two coefficients by $9(r+s+1)$. The resultant in $s$ is
\[
 82944 r^{10}(r-1)^7(r+1)^2(r^2-r+1)^4 P(r)\,r^6P(1/r),
 \qquad P(r)=r^6+r^5+4r^4+6r^3+9r^2+9r+6 .
\]
It forces $r=1$ for positive masses. At $r=1$ the coefficient
conditions reduce to $(s-1)P(s)=0$, so $s=1$. The verifier below
reconstructs these polynomials over the rationals.

The three equal cluster masses have centered components $z_j^-$
of equal modulus in the three cube-root directions. Therefore the
leading inverse cube coefficients of the external edges, obtained
after extracting $X^{-3/2}$, have the same square. Their signs must
all agree, since the leading inverse root coefficients sum to zero
and are the corresponding inverse cubes times the three leading
squares in cube-root directions. Denote the common nonzero inverse
cube coefficient by $T$.

Put $\epsilon=X^{-1/2}$ on the chosen branch. The external potential
is $\epsilon F(Y)+\epsilon^3 G(Y)+O(|\epsilon|^5)$, analytic in $Y$
near $Y_0$. We have $F(Y_0)=F'(Y_0)=0$. The first identity is the
leading cancellation. For the second, differentiation of the
leading squared distances uses the same inverse cube $T$ on each
edge and the weighted sum of the $z_j^-$ vanishes identically.
Let $\psi$ be the relative angle of $u,w$ and $\chi$ that of $q_1,w$,
using local logarithms. The internal potential $U_{234}(\psi)$ has
positive second derivative at the equilateral shape with fixed
$b,c$. It is strictly convex as a function of $\cos\psi$, with
its minimum there by equality of the inverse cubes, and
$\sin\psi_0\ne0$. The angular equations give
\[
 \ddot\psi=(J_u^{-1}+J_w^{-1})\partial_\psi(U_{234}+U_{\rm ext})
                 +J_w^{-1}\partial_\chi U_{\rm ext} .
\]
The external terms are $O(|\epsilon|\,|\psi-\psi_0|+|\epsilon|^3)$
by the two zero coefficients of $F$. If $\psi-\psi_0$ had leading
order $X^{-e}$ with $0<e<3/2$, its second time derivative would have
multiplier $-e^2\Omega^2$ at that order. The angular equation would
require a strictly positive multiplier. Thus
$\psi-\psi_0=O(|X|^{-3/2})$.

At the limiting equilateral triple, $z_j^+z_j^-=b^2/3$ for all three
bodies. The external squares are
\[
 s_{1j}=-Aa z_j^-X+A^2a^2+z_j^+z_j^--Aa z_j^+/X .
\]
The coefficient $G(Y_0)$ is therefore
$-m_1 N T(A^2a^2+b^2/3)/2\ne0$. The internal potential changes
only at order $|X|^{-3}$, as the equilateral value is stationary
in $\psi$. It cannot cancel this external term at order $X^{-3/2}$.
The contradiction excludes the last type of end and proves rigidity.
The Jacobi identities, singular limits, and equilateral elimination
are verified in \path{fixed_disjoint_center.py}.

\section{Exclusion of isolated binary collision limits}
\label{sec:isolated-binary}

Fix four positive masses. Consider any sequence of centered
constant-inertia solutions with \(I=1\), evaluated at a time set to zero
in each solution. A limit of these configurations cannot have exactly
one coincident pair and two other distinct bodies. This is a statement
about whole solutions and their limits across different energies.

\paragraph{A time interval for separated clusters.}
Partition the masses into fixed clusters with centers \(Q_A\) and
total masses \(M_A\). The decomposition of inertia is
\[
 I=I_{\rm out}+I_{\rm in},\qquad
 I_{\rm out}=\sum_A M_A|Q_A|^2,\qquad
 I_{\rm in}=\sum_A\sum_{i\in A}m_i|q_i-Q_A|^2.
\]
Suppose the gaps between bodies in different clusters are at least
\(D>0\) at time zero, and \(I_{\rm in}(0)\to0\) along the sequence.
Reverse time if needed so that \(I_{\rm out}'(0)\ge0\). There is a fixed
time interval \([-T,T]\) on which the gaps stay at least \(D/2\), and the
cluster center velocities on that interval are uniformly bounded.

Indeed, use the mass norm \(\|Q\|_M^2=\sum_A M_A|Q_A|^2\). Up to the
first time a gap reaches \(D/2\), the internal forces cancel in each
center's acceleration, so \(\|\ddot Q\|_M\le A_0\) for a fixed \(A_0\).
Then \(\|Q(t)-Q(0)-t\dot Q(0)\|_M\le A_0t^2/2\). Because
\(\|Q(t)\|_M\le1\) and \(\langle Q(0),\dot Q(0)\rangle_M\ge0\), this
gives, with \(B(t)=I_{\rm in}(0)+A_0t^2+A_0^2t^4/4\),
\[
 t^2\|\dot Q(0)\|_M^2\le B(t),\qquad I_{\rm in}(t)\le B(t).
\]
For the second inequality, compare \(\|Q(0)+t\dot Q(0)\|_M^2\) with
\(\|Q(t)\|_M^2+A_0t^2+A_0^2t^4/4\). Consequently each body moves by
at most \((2\sqrt{B(t)}+\sqrt{I_{\rm in}(0)}+A_0t^2/2)/\sqrt{m_{\min}}\)
from its initial position. Choose \(T>0\) small enough that this is
strictly below \(D/4\) on \([0,T]\) for all sufficiently large elements
of the sequence. A gap cannot reach \(D/2\) before \(T\). The estimate
at \(T\) bounds \(\dot Q(0)\), and integration of the center
accelerations bounds their velocities throughout the interval.
For negative time, the bounded initial center velocities and
accelerations give \(\|Q(t)-Q(0)\|_M=O(|t|)\) up to the first gap
threshold. In turn \(I_{\rm in}(t)\le I_{\rm in}(0)+2\|Q(t)-Q(0)\|_M\),
since both center norms are at most one. The same first-exit argument
then applies on the negative side after shortening \(T\).

\paragraph{The fast motion of an isolated pair.}
Suppose the limit consists of the pair \(1,2\) and two separated
singletons. Apply the interval estimate to these three clusters. Put
\[
 a=m_1+m_2,\qquad k=m_1m_2,\qquad \nu=k/a,\qquad
 x=q_1-q_2,\qquad r=|x|.
\]
The moment of inertia and potential split as
\[
 I=\|Q\|_M^2+\nu r^2,\qquad U=k/r+W(Q,x).
\]
The function \(W\) is the potential of the pairs joining different
clusters. Each solution has constant \(U\). Since the crossing
distances are bounded below, \(W\) stays bounded, and \(U\to\infty\)
implies \(r\to0\) uniformly on \([0,T]\).
The expansion in the binary displacement is
\[
 W(Q,x)=W_0(Q)+W_2(Q,x)+O(|x|^3),\qquad
 W_2(Q,x)=\frac{\nu}{2}x^{\mathsf T}\mathcal H(Q)x.
\]
Here \(W_0\) is the Newtonian potential of the three cluster centers
with masses \((a,m_3,m_4)\). The absence of a linear term follows from
the mass center of the binary. The matrix \(\mathcal H(Q)\) is the
Hessian of the exterior potential per unit mass at that center.
Thus the center accelerations are \(\nabla_M W_0+O(r^2)\).
The uniform velocity bounds and the lower bound on the gaps give a
subsequence for which the centers converge in \(C^2\) on \([0,T]\) to
a three-body Newtonian solution \(Q_*\), with inertia one.

Fix \(t_0\) in the open interval. Write \(d=r(t_0)\) for each member of
the sequence and set \(t=t_0+d^{3/2}\tau\), \(X_d(\tau)=x(t)/d\).
Constancy of \(U\) and boundedness of \(W\) imply \(|X_d|\to 1\) on
bounded \(\tau\) intervals. The relative equation gives
\(X_d''=-aX_d/|X_d|^3+O(d^3)\), where these derivatives are in \(\tau\).
The scaled initial velocities are bounded by \(2T_{\rm kin}=U\), with
\(T_{\rm kin}\) the kinetic energy. After a subsequence, the binary
therefore converges in \(C^2\) on bounded fast-time intervals to a unit
circle \(X_*\) with angular speed of magnitude \(\sqrt a\).

\paragraph{A necessary condition on the exterior Hessian.}
The homogeneity degrees in \(Q\) of \(W_0\) and \(W_2\) are \(-1\)
and \(-3\), respectively. Put \(S=\|\dot Q\|_M^2-W_0(Q)\). The outer
inertia satisfies \(I_{\rm out}''=2S-6W_2+O(r^3)\), with derivatives
in physical time. From \(r^2=k^2/(U-W)^2\) one obtains
\[
 (r^2)''=\frac{2r^3}{k}W''+\frac{6r^4}{k^2}(W')^2.
\]
On the fast interval the slow part \(S\) equals an affine function of
\(\tau\) up to \(o(d^2)\). In fact,
\(S'=\langle\dot Q,\nabla_M W_0\rangle_M+O(d^2)\), and the displayed
leading term has uniformly bounded time derivative, so the error
after subtracting the affine approximation is
\(O(d^3+d^{7/2})\) for bounded \(\tau\).
Also \(W'=O(1)\), since the exterior derivative in \(x\) is \(O(r)\)
and the binary speed is \(O(d^{-1/2})\). In fast time the second
derivative of \(W_0(Q)\) is \(O(d^3)\), and the Taylor remainder in
\(W\) is \(O(d^3)\) in \(C^2\) on the same interval. Hence, writing
\(Y(\tau)=W_2(Q_*(t_0),X_*(\tau))\), one has
\(W_2(Q,x)/d^2\to Y\) and \(dW''\to Y''\), where \(Y''\) is in fast
time. The equation \(I''=0\), divided by \(d^2\), now says that
\(-6Y+(2/a)Y''\) is a limit of affine functions and is itself affine.

On the limiting circle, the nonconstant part of \(Y\) is a sinusoid at
twice the binary frequency. Its coefficient in \(-6Y+(2/a)Y''\) is
\(-14\) times its coefficient in \(Y\). Thus it must vanish, giving
\(\mathcal H(Q_*(t_0))\) proportional to the identity. This applies at
every interior time of the limiting outer solution.

Let \(R_3,R_4\) be vectors from the binary center to the singletons, and
\(e_j=R_j/|R_j|\). The two terms of the exterior Hessian are
\(m_j|R_j|^{-3}(3e_je_j^{\mathsf T}-1_2)\) for \(j=3,4\).
Their traceless parts cancel precisely when
\(m_3/|R_3|^3=m_4/|R_4|^3\) and \(e_3\perp e_4\). The outer triangle
therefore has a right angle at the binary center and has a fixed
side ratio on the interval. Its fixed inertia fixes the scale. Angular
momentum then gives uniform rotation, so the limiting outer solution
must be a relative equilibrium. A noncollinear three-body central
configuration has equal pair distances. This follows by subtracting
two central force equations and taking the component perpendicular
to that pair, which equates the other two reciprocal cubes.
The right angle contradicts this requirement, proving the exclusion.

For four masses at normalized inertia, the other possible collision
limits have two coincident pairs or a coincident triple and a separate
body. The isolated binary exclusion leaves those two cases at the
collision boundary.

\section{Two binary limits on comparable scales}
\label{sec:two-binary-limits}

Keep the four masses fixed and positive. Suppose a sequence of
unit-inertia constant-inertia solutions approaches a configuration
of two coincident pairs with separated centers. Write \(M_j,\nu_j,k_j\)
for the total mass, reduced mass and product of the masses in pair
\(j=1,2\), so \(k_j=M_j\nu_j\). Let \(x_j\) be its separation vector.
If \(d=|x_1(0)|\to0\) and \(|x_2(0)|/d\to c\in(0,\infty)\), then
\[
 c=(M_2/M_1)^{1/3}.
\]
In particular comparable shrinking binaries must have equal limiting
sizes for four equal masses.

\paragraph{The two fast circles.}
Use the separated-cluster estimate of Section~\ref{sec:isolated-binary}
on a fixed two-sided interval. On the fast scale \(t=d^{3/2}\tau\),
put \(X_j=x_j/d\) and \(s_j=|X_j|^2\). On bounded fast intervals, the
\(X_j\) and their time derivatives are bounded, since \(U=O(1/d)\) and
\(2T_{\rm kin}=U\). The scaled radii are also bounded below since each
\(k_j/|x_j|\le U\). Away from the crossing collisions the relative
equations tend to the decoupled Kepler equations
\(X_j''=-M_jX_j/|X_j|^3\) in fast time. Pass to a subsequence of scaled
initial velocities and directions, giving limiting solutions on every
bounded fast interval in both time directions. The convergence also
holds in \(C^3\), by the smooth scaled equations and the positive lower
bounds on the radii.

Write \(J_d=d^{-2}(1-I_{\rm out})=\nu_1s_1+\nu_2s_2\) and
\(V_d=k_1s_1^{-1/2}+k_2s_2^{-1/2}=d(U-W)\), where \(W\) is the potential
between the two binary clusters. Since \(I_{\rm out}''\) is bounded in
physical time, the second fast derivative of \(J_d\) is \(O(d)\).
Its limit is affine and nonnegative for all real \(\tau\), hence
constant. The limit of \(V_d\) is constant because \(W\) is bounded.
On a fixed level of the linear expression \(\nu_1s_1+\nu_2s_2\), the
expression for \(V_d\) is strictly convex on the positive segment.
A joint level therefore has at most two points. Continuity fixes both
limiting radii, so each limiting solution is circular. Write
\(s_{1,*}=1,s_{2,*}=c^2\) and \(\Omega_j^2=M_j s_{j,*}^{-3/2}\) for their
squared frequencies.

\paragraph{The first fast harmonics of the radial equations.}
Let \(Q\) denote the two centers. Expand the crossing potential as
\[
 W=W_0(Q)+W_2(Q,x_1,x_2)+O\bigl((|x_1|+|x_2|)^3\bigr),\qquad
 W_2=\sum_j\frac{\nu_j}{2}x_j^{\mathsf T}\mathcal H_j(Q)x_j.
\]
Here \(W_0\) is the center-pair potential and \(\mathcal H_j\) is the
exterior Hessian for pair \(j\) due to the other center. There are no
linear or mixed quadratic terms because each internal displacement
has mass-weighted sum zero in its cluster. Let \(Y_j(\tau)\) be the
corresponding quadratic term with the limiting center positions at
time zero and the limiting circle of \(X_j\). Set \(Y=Y_1+Y_2\).
Each \(Y_j\) is a constant plus a nonzero sinusoid at frequency
\(2\Omega_j\). The nonzero amplitude follows from the distinct radial
and transverse eigenvalues of a single exterior center's Hessian.

Suppose \(\Omega_1\ne\Omega_2\). We isolate the sinusoidal terms at size
\(d^3\) in \(J_d,V_d\) and the two squared radii. In fast time, primes
in the rest of this proof denote \(d/d\tau\). The same outer virial
calculation as in Section~\ref{sec:isolated-binary} gives
\(J_d''=-2d S+6d^3Y+o(d^3)\), where
\(S=\|\dot Q\|_M^2-W_0(Q)\) with \(\dot Q\) in physical time. On a
fixed fast interval, \(S=S(0)+d^{3/2}\tau S_1+O(d^3)\) in \(C^1\)
for bounded \(S_1\). This uses the bounded physical velocities and
accelerations of the centers and their \(O(d^2)\) force correction
there. Integrating twice gives
\[
 J_d=P_d+d^3 J_1+o(d^3),\qquad V_d=R_d-d^3Y+o(d^3),\qquad J_1''=6Y,
\]
with polynomial \(P_d,R_d\) of degrees at most three and one. The
expansions hold in \(C^3\). For the second one, use the affine physical
time approximation to \(W_0(Q)\) and the convergence of the scaled
quadratic terms. Three physical derivatives of \(W_0(Q)\) are bounded
on the fast interval, since the derivative of the center force
correction is \(O(d^{1/2})\) there. In scaled time the cubic remainder
of the crossing potential is \(O(d^3)\) in \(C^3\) by smoothness and the
scaled equations, and it is multiplied by \(d\) in \(V_d\).

In the polynomial approximation, \(P_d(\tau)-P_d(0)=O(d^{1/2})\) in
\(C^3\). To see this for the linear coefficient, \(I_{\rm out}(0)=1-O(d^2)\),
\(I_{\rm out}\le1\), and its physical second derivative is uniformly
bounded on the two-sided interval. Evaluating at physical times
\(\pm d\) gives \(I_{\rm out}'(0)=O(d)\) in physical time and hence
\(J_d'(0)=O(d^{1/2})\) in fast time. The nonconstant coefficients of
\(R_d\) are \(O(d^{5/2})\).

The map from \((s_1,s_2)\) to \((J_d,V_d)\) has Jacobian rows
\((\nu_1,\nu_2)\) and \(-\tfrac12(\nu_1\Omega_1^2,\nu_2\Omega_2^2)\)
at the limit. The distinct frequencies give a smooth inverse. Apply
it to the polynomial parts \((P_d,R_d)\) and to the order-\(d^3\)
corrections. The smooth inverse of the polynomial parts can itself be
approximated by a polynomial in \(\tau\) of bounded degree with
\(O(d^{7/2})\) error in \(C^3\), by taking its degree-six Taylor
polynomial at \((P_d(0),R_d(0))\). Thus each squared radius is a
bounded-degree polynomial in \(\tau\) plus \(d^3\) times a correction
with the frequencies of \(Y\), up to \(o(d^3)\) in \(C^3\). Let
\(b_{j,\alpha}\) denote the coefficient of \(e^{i\alpha\tau}\) in this
correction at a nonzero frequency \(\alpha\). The \(V_d\) identity gives
\[
 \tfrac12\sum_j \nu_j\Omega_j^2 b_{j,\alpha}=Y_\alpha.
\]

For the individual relative equation write
\(X_j''=-M_jX_j/|X_j|^3+g_j\), with
\(g_j=d^3\mathcal H_j(Q)X_j+o(d^3)\) in \(C^1\). Differentiation of
\(s_j''\), using the internal energy derivative
\(E_j'=\nu_j X_j'\cdot g_j\), yields
\[
 s_j'''+M_js_j^{-3/2}s_j'
   =4X_j'\cdot g_j+2(X_j\cdot g_j)'
   =\frac{8d^3}{\nu_j}Y_j'+o(d^3).
\]
In \(s_j^{-3/2}s_j'\), the slow composition is the derivative of
\(-2s_j^{-1/2}\) applied to the smooth inverse of \((P_d,R_d)\).
The same Taylor truncation approximates that part by a polynomial
with \(o(d^3)\) error. The derivative of the slow squared radius is
\(O(d^{1/2})\), so the harmonic term is obtained by freezing the
coefficient \(M_js_j^{-3/2}\) at \(\Omega_j^2\).
The limiting harmonic identities follow by dividing by \(d^3\) and
working modulo polynomials of bounded degree on the fixed interval.
That finite-dimensional subspace is closed, and distinct nonzero
exponentials are linearly independent modulo it. This gives
\[
 (\Omega_j^2-\alpha^2)b_{j,\alpha}=(8/\nu_j)(Y_j)_\alpha.
\]

Choose \(\alpha\) twice the larger frequency and write \(f\) for the
index of the faster binary. The other pair has no forcing at \(\alpha\)
and is off resonance, so its \(b_{j,\alpha}\) vanishes. Then the
potential identity gives \(b_{f,\alpha}=2Y_\alpha/(\nu_f\Omega_f^2)\),
where \(Y_\alpha=(Y_f)_\alpha\ne0\). Its radial identity would give
\(-6Y_\alpha/\nu_f=8Y_\alpha/\nu_f\), a contradiction. Therefore the
two limiting frequencies coincide, proving the claimed scale ratio.

\section{Two binary limits with separated scales}
\label{sec:binary-hierarchy}

The two-pair collision limit of Section~\ref{sec:two-binary-limits}
cannot have \(d/e\to0\), where \(d=|x_1(0)|\), \(e=|x_2(0)|\) and
both lengths tend to zero. Keep the previous mass notation. We show
this by replacing the tight pair with its center while retaining the
Newtonian internal motion of the larger pair.

\paragraph{Bounds on the larger binary.}
The separated-cluster estimate applies on a fixed two-sided physical
interval. There \(I_{\rm out}''\) is bounded, \(I_{\rm out}\le1\), and
\(1-I_{\rm out}(0)=O(e^2)\). Evaluating at times \(\pm e\) gives
\(I_{\rm out}'(0)=O(e)\). On \(|t|\le e^{3/2}\), it follows that
\(I_{\rm in}(t)=I_{\rm in}(0)+O(e^{5/2})\). While \(|x_2|\ge e/2\), the
bounded crossing potential and \(U\sim k_1/d\) give \(|x_1|=O(d)\).
Consequently \(|x_2|^2=e^2+O(e^{5/2}+d^2)\), and a first-exit argument
gives this estimate on the entire interval. In its own fast time
\(\sigma=t/e^{3/2}\), the normalized larger binary \(x_2/e\) is
bounded in position and acceleration. This bounds its scaled
velocity on a smaller interval about zero, so \(\dot x_2=O(e^{-1/2})\).
In the tight time \(\tau=t/d^{3/2}\), constancy of \(U\) gives
\(|x_1|/d\to1\) on every bounded interval. Its scaled equation tends
to Kepler motion as before. After a subsequence \(x_1/d\) tends to a
unit circle of angular speed \(\sqrt{M_1}\) in magnitude.

\paragraph{Comparison with the three-body solution.}
Write \(Q\) for the two pair centers and \(y=x_2\). Let \(U_B(Q,y)\)
be the potential with the tight pair replaced by a point of mass
\(M_1\) at its center. Use the exact three-body solution with these
initial positions and velocities as background, denoted by superscript
\(0\). The full potential is \(k_1/|x_1|+U_B+W_2+O(|x_1|^3)\), where
\(W_2=(\nu_1/2)x_1^{\mathsf T}\mathcal H(Q,y)x_1\) is the tide due to
the two exterior bodies. This expansion is uniform away from crossing
collisions, and \(W_2\) has degree \(-3\) in \((Q,y)\).

In time \(\tau\), the differences \(Q-Q^0\) and \((y-y^0)/e\) are
\(O(d^5)\) in \(C^2\) on any fixed interval. For this estimate, use
\(Q,y/e\) as the position variables. Their acceleration equations
have bounded Lipschitz constants there. In the scaled equation for
\(y/e\) the Kepler force is multiplied by \((d/e)^3\). Crossing forces
carry a factor \(d^3\), and in the relative equation their difference
divided by \(e\) is smooth through \(e=0\), by taking a difference of
the same exterior field at the two members of the larger pair.
The perturbation in each crossing force from the tight pair is
\(O(d^2)\), including the scaled relative force. Its first-order term
vanishes by mass centering. The two solutions start with identical
data, so the scaled acceleration discrepancy \(O(d^5)\) and the
bounded Lipschitz constants give the stated estimate by integration.

It follows that \(U_B-U_B^0=O(d^5/e)=o(d^2)\) in \(C^2\) in tight time.
In physical time the differences of the center velocities are
\(O(d^{7/2})\), and the larger relative velocity differs by
\(O(e d^{7/2})\). Define
\(S_B=\|\dot Q\|_M^2+\nu_2|\dot y|^2-U_B\). These bounds give
\(S_B-S_B^0=o(d^2)\). The inertia of the background coordinates in the
full solution has second physical derivative \(2S_B-6W_2+O(d^3)\), by
the degree of \(W_2\) in those coordinates.

Define \(\widehat r=k_1/(U-U_B^0)\) using the full constant \(U\).
On bounded tight-time intervals, \(\widehat r/d\to1\) in \(C^2\), since
\(dU\to k_1\) and \(dU_B^0=O(d/e)\) in \(C^2\). Let
\(Y(\tau)=\lim W_2/d^2\). This limit in \(C^2\) uses the limiting tight
circle and the Hessian from the separated exterior center of mass
\(M_2\). Expanding \(|x_1|^2=k_1^2/(U-U_B-W_2-O(d^3))^2\) about
\(\widehat r^2\) gives
\[
 \frac{|x_1|^2-\widehat r^2}{d^5}\ \longrightarrow\ \frac{2}{k_1}Y
 \quad\text{in } C^2\text{ in tight time}.
\]
Consequently \(I''=0\) in physical time gives, on any fixed tight-time
interval,
\[
 \frac{B_{d,e}(d^{3/2}\tau)}{d^2}\ \longrightarrow\
  6Y-\frac{2}{M_1}Y'',\qquad
 B_{d,e}=2 S_B^0+\nu_1\frac{d^2}{dt^2}(\widehat r^2),
\]
where \(Y''\) denotes the tight-time derivative. The limit on the
right contains a nonzero sinusoid at twice the tight binary frequency,
since the exterior Hessian from a single center is anisotropic.

\paragraph{A polynomial limit for the background.}
The background in time \(\sigma=t/e^{3/2}\) is an autonomous polynomial
system after adjoining reciprocal distances. Use coordinates \(Q^0\),
physical center velocities \(P^0=\dot Q^0\), and scaled relative
coordinates \((y^0/e,\sqrt e\,\dot y^0)\). Adjoin the reciprocal \(b\)
of the scaled larger radius, the two crossing reciprocal distances,
and \(w=\widehat r/d\), together with constant parameters
\(\sqrt e,d,d/e,dU\). The center equations have a factor \(e^{3/2}\)
in this time variable. In the scaled relative acceleration the
internal Kepler term is polynomial in \(y^0/e,b\), and the exterior
force carries a factor \(e^2\). Derivatives of reciprocal distances
are obtained by the chain rule, and
\(w'=(w^2/k_1)\, (dU_B^0)'\), where \(dU_B^0\) is polynomial in
these coordinates. Thus all rates are polynomial, with absolutely
bounded coordinates on the tight-time interval. If \(D\) denotes their
polynomial derivative operator, then
\[
 F=e^3 B_{d,e}
   =2e^3(\|P^0\|_M^2-W^0)
     +2e^2(\nu_2|\sqrt e\,\dot y^0|^2-k_2 b)
     +\nu_1 d^2 D^2(w^2)
\]
is a polynomial, with \(W^0\) the crossing potential of the background.

The ascending chain of ideals generated by \(F,DF,\ldots\) gives a
fixed order \(N\) and polynomial coefficients \(A_j\) such that
\(D^N F=\sum_{j<N} A_j D^j F\). In tight time put
\(f(\tau)=B_{d,e}(d^{3/2}\tau)/d^2\). Its derivatives satisfy
\[
 f^{(N)}=\sum_{j<N}(d/e)^{3(N-j)/2} A_j f^{(j)}.
\]
The
coefficients tend uniformly to zero. A uniformly convergent sequence
of solutions of these equations has a polynomial limit of degree
less than \(N\). Indeed the corresponding companion systems converge
uniformly to that for \(f^{(N)}=0\), so their fundamental matrices
converge. If the vectors of initial derivatives were unbounded,
normalizing by their norms would give a nonzero limiting polynomial
from a convergent subsequence of unit initial vectors, whereas the
normalized functions would converge to zero by the assumed boundedness.
Hence the initial vectors are bounded and every limit solves
\(f^{(N)}=0\).

Applied to the limit with the nonzero sinusoid, this is a contradiction.
Thus two-pair limits with separated scales are excluded, and the
comparable ratio of Section~\ref{sec:two-binary-limits} is necessary
for any two-pair collision limit.

\section{Triple collision limits}
\label{sec:triple-collision-limits}

Suppose instead that a normalized sequence at fixed positive masses
approaches a coincident triple and a separated singleton. A hierarchy
inside the triple is impossible. After rescaling by an internal length,
every subsequential fast limit of the triple is a three-body relative
equilibrium.

\paragraph{Exclusion of an internal hierarchy.}
If the pair distances in the triple are on separated scales, one pair
is tight and the other two distances are asymptotically equal by the
triangle inequality. Write \(x\) for the tight relative position and
\(y\) for the position of its center relative to the third body. Set
\(d=|x(0)|\), \(e=|y(0)|\) and suppose \(d/e\to0\). Denote the product,
total and reduced mass of the tight pair by \(k_1,M_1,\nu_1\). The
reduced mass for \(y\) is that of \((M_1,m_3)\), denoted by \(\nu_B\).
Use \(Q\) for the centers of the triple and singleton, so the internal
inertia is \(\nu_1|x|^2+\nu_B|y|^2\).

The separated-cluster estimate gives a two-sided interval with bounded
center velocities and accelerations. As in the two-binary hierarchy,
\(I_{\rm out}'(0)=O(e)\) in physical time and the internal inertia varies
by \(O(e^{5/2})\) on \(|t|\le e^{3/2}\). While \(|y|\ge e/2\) and
\(|x|\le e/4\), all potential terms other than \(k_1/|x|\) are \(O(e^{-1})\).
Since \(U\sim k_1/d\), it follows that \(|x|=O(d)\) and
\(|y|^2=e^2+O(e^{5/2}+d^2)\). A first-exit argument gives these bounds
on the whole interval. The scaled acceleration of \(y/e\) in time
\(\sigma=t/e^{3/2}\) is bounded, so \(\dot y=O(e^{-1/2})\) on a smaller
interval. In tight time \(\tau=t/d^{3/2}\), \(|x|/d\to1\), and the
exterior force correction to the scaled Kepler equation is
\(O((d/e)^3)\), since the nearest exterior body is at distance
comparable to \(e\). Thus the tight pair tends to a unit Kepler circle.

\paragraph{The fast harmonic and the slower solution.}
Let \(U_B(Q,y)\) be the three-body potential with the tight pair replaced
by its center and let superscript \(0\) denote this background Newtonian
solution from the same initial \(Q,y,\dot Q,\dot y\). Write
\(c=d/e\) and \(\epsilon=d^2/e^3\). The full potential is
\[
 U=k_1/|x|+U_B+W_2+O(\epsilon c),\qquad
 W_2=(\nu_1/2)x^{\mathsf T}\mathcal H(Q,y)x.
\]
Both the remainder estimate and its first two tight-time derivatives
are uniform on bounded intervals. This follows by Taylor expansion in
\(x/e\) for the near exterior body and in \(x\) for the far singleton.
In tight time \(W_2/\epsilon\) tends in \(C^2\) to a function \(Y(\tau)\)
given by the exterior Hessian of the near body on the limiting circle.
It has a nonzero second harmonic. The near direction \(y/e\) is frozen
in tight time and the far Hessian contribution vanishes at this scale.

Here are the background comparison estimates on a fixed tight-time
interval. In the scaled relative equation for \(y/e\), replacing the
tight pair by its center changes the acceleration by \(O(c^5)\). In
physical time the near quadrupole force is \(O(d^2/e^4)\), which is
multiplied by \(d^3/e\) in this equation. The scaled Kepler term has
coefficient \(c^3\), so its Lipschitz constant stays bounded. In the
center equation the direct change from collapsing the tight pair is
\(O(d^5)\) in tight time. The center equation has Lipschitz coefficient
\(O(d^3 e^2)\) with respect to \(y/e\), since the far force averaged in
the triple has no linear term in its internal displacement. From zero
initial differences, integration gives
\[
 (y-y^0)/e=O(c^5),\qquad Q-Q^0=O(d^5+d^3e^2c^5)=O(d^5)
\]
in \(C^2\) in tight time. For the first estimate one may first bound both
differences by \(O(c^5)\) using the combined Lipschitz bound and then
apply the smaller center coefficient for the second estimate.
Consequently \(U_B-U_B^0=O(c^5/e)+O(d^5)=o(\epsilon)\) in \(C^2\).
For \(S_B=\|\dot Q\|_M^2+\nu_B|\dot y|^2-U_B\), the near kinetic
difference is \(O(c^{7/2}/e)\) and the center kinetic difference is
\(O(d^{7/2})\). Thus \(S_B-S_B^0=o(\epsilon)\) as well.

The homogeneity computation for the background part of the inertia
gives its second physical derivative \(2S_B-6W_2+o(\epsilon)\).
For the remainder, Euler's identity in all coordinates reduces its
background radial derivative to its total degree and its derivative
in the tight displacement, preserving the displayed remainder order.
Define \(\widehat r=k_1/(U-U_B^0)\). Then \(\widehat r/d\to1\) in
\(C^2\) in tight time and the potential identity gives
\[(|x|^2-\widehat r^2)/(d^3\epsilon)\ \longrightarrow\ 2Y/k_1
\quad\text{in }C^2.\]
Using \(I''=0\) gives the limit \(6Y-(2/M_1)Y''\) for
\(B_{d,e}(d^{3/2}\tau)/\epsilon\), where
\(B_{d,e}=2S_B^0+\nu_1(d^2/dt^2)(\widehat r^2)\) and \(Y''\) is in
tight time. The background is again a three-body hierarchy with one
internal distance on scale \(e\), so the polynomial construction of
Section~\ref{sec:binary-hierarchy} applies with the two inner masses
\(M_1,m_3\). The polynomial observable is \(e^3 B_{d,e}\). Its derivative
ideal forces every bounded limit on the shrinking time scale to be a
polynomial even after multiplication by a sequence of constants, here
\(1/(e^3\epsilon)\). The nonzero second harmonic in the computed limit
contradicts this. Hence there is no internal hierarchy.

\paragraph{The remaining comparable triple.}
Scale the three internal positions by the shortest internal distance
\(d\), center them, and use time \(t/d^{3/2}\). The comparable-size
assumption bounds the initial scaled positions, and \(U=O(d^{-1})\)
bounds the scaled velocities. The internal distances stay uniformly
positive in the scaled variables on bounded fast intervals by
\(m_i m_j/|q_i-q_j|\le U\). Exterior acceleration differences vanish
in the scaled equations. Pass to a subsequence of initial states and
obtain an isolated three-body solution on every bounded fast interval.
Its inertia is the limit of \(I_{\rm in}/d^2\). The second fast
derivative of that expression is \(-d I_{\rm out}''\), which tends to
zero. The limit is affine and nonnegative on the entire real line,
so is constant. Moeckel's three-body theorem~\cite{moeckel} now gives
a relative equilibrium. Thus the remaining triple limits have an
equilateral or collinear central configuration on the fast scale.

\paragraph{Angular momentum at the collision boundary.}
For either of the two remaining cluster partitions, all initial
internal distances are comparable to the shortest distance \(d\).
The initial internal angular momentum is \(O(\sqrt d)\) by the bound
\(I_{\rm in}=O(d^2)\) and \(2T_{\rm kin}=U=O(d^{-1})\). On the fixed
two-sided interval, internal distances tend uniformly to zero.
Otherwise there would be a limiting configuration at a sequence of
times on that interval with a positive internal distance. The crossing
gaps stay bounded below, and \(U\to\infty\) ensures some pair shrinks.
For either partition this would give exactly one coincident pair and
two distinct singletons, which Section~\ref{sec:isolated-binary}
excludes. The center motions therefore converge along subsequences
to Newtonian two-body motion at inertia one, hence to circular
rotation. If the two cluster masses are \(M_A,M_B\), their limiting
separation is \((M_AM_B/(M_A+M_B))^{-1/2}\). Their angular momentum gives
the necessary limit
\[
 |L|^2\ \longrightarrow\ M_AM_B\sqrt{\frac{M_AM_B}{M_A+M_B}}.
\]
For four unit masses the only limits for \(|L|\) are \(2\) and
\(\sqrt{3\sqrt3/2}\). Consequently, on any closed set of angular
momenta whose absolute values omit neighborhoods of both values,
the potential of constant-inertia solutions at unit inertia is
uniformly bounded.

\section{Exclusion of an equilateral triple limit}
\label{sec:equilateral-triple-limit}

In the comparable triple limit of Section~\ref{sec:triple-collision-limits},
suppose the three internal masses are equal. Use units in which they
are one. The fourth mass may be any positive number. An equilateral
fast limit is impossible. The proof uses the expanding and contracting
linear shape directions of the inner triangle and its cubic exterior
potential term.

\paragraph{Control of the shape perturbation.}
Set \(r=\sqrt{I_{\rm in}}\), \(d=r(0)\), and use \(\tau=t/d^{3/2}\) for
the inner triple. On the fixed two-sided physical interval with
separated cluster centers, the three internal distances are uniformly
of order \(d\). To see this, they tend to zero uniformly by the isolated
binary exclusion. The constant \(U\) is of order \(d^{-1}\) and bounds
each internal distance below by a constant times \(d\). At each instant
some internal pair has distance at most a constant times \(d\), since
the exterior potential is bounded. If any other distance were larger
by an unbounded factor at some sequence of times, this would be an
internal hierarchy, excluded in Section~\ref{sec:triple-collision-limits}.

Translate to the inner center and divide the positions by \(d\). The
scaled phase trajectories approach the set of circular three-body
central configurations uniformly on the physical interval. Otherwise,
take a sequence of times where they stay away from that set. The fast
limit at those times must be a relative equilibrium by the comparable
triple argument. The scaled potential has the same limit at every
time, fixing the scale of each limiting central type. At that scale
the equilateral and collinear circles, with the two spin signs and
the finitely many labelings, form disjoint compact rotation classes
after identifying classes that coincide. A continuous path uniformly
approaching their union and starting near an equilateral circle must
stay near that class. Thus, if the initial limiting fast motion is
equilateral, the scaled state stays uniformly close to this circle's
rotation class over a fast interval of length of order \(d^{-3/2}\).

For the unit-inertia equilateral triple write \(\kappa=\sqrt I U=3\).
On the two shape directions the Hessian of the restricted potential
is \(3\kappa/2\) times the identity in an orthonormal basis. In fact
the two directions are the planar traceless extension and shear of
the triangle. In either direction the pair Hessian gives \(\kappa/2\)
times the identity, and the inertia constraint adds \(\kappa\).
The rotation of the two directions acts by the usual planar \(J_2\).
Thus the reduced linearization has the equation
\[
 z''+2\omega J_2 z'=\tfrac32\kappa z,\qquad \omega^2=\kappa,
\]
whose exponents have nonzero real parts, \(\pm\sqrt{\kappa/2}\).

Use the local rotation quotient and inertia normalization for the
inner triple, with shape displacement and velocity collected in \(Z\).
For the isolated triple the shape subsystem vanishes at \(Z=0\) for
all scale, scale velocity and angular momentum parameters, because
the equilateral shape is preserved by its homographic motions. The
exterior force on the scaled inner coordinates has size \(O(d^3)\),
as the common acceleration cancels. The shape equation on the long
fast interval therefore has the form
\[
 Z'=(A+E_d(\tau))Z+F_d(\tau),\qquad
 \sup\|E_d\|\to0,\qquad \sup\|F_d\|=O(d^3),
\]
with \(A\) the equilateral matrix above. This follows by expanding
the smooth shape subsystem at zero shape displacement and velocity,
uniformly as the remaining phase variables approach the circular values.

Split the solution into the subspaces with positive and negative
real parts for \(A\). Variation of constants, from the two opposite
ends, bounds \(\|Z(\tau)\|\) by a constant times the sum of the decaying
endpoint terms and a convolution with \(e^{-\gamma|\tau-s|}\) of
\(\sup\|E_d\|\,\|Z(s)\|+O(d^3)\), for some \(\gamma>0\).
On an interval \([-T_d,T_d]\), divide this bound by
\(d^3+e^{-\gamma(\tau+T_d)/2}+e^{-\gamma(T_d-\tau)/2}\) and take the
supremum. The convolution of that denominator is bounded by a fixed
multiple of it. Since \(\sup\|E_d\|\to0\), the resulting term can be
absorbed. This gives \(Z=O(d^3)\) on bounded fast intervals about zero,
as \(T_d\) grows like \(d^{-3/2}\). The equation also gives the same
bound for the second shape position derivative there. The scale-invariant
inner potential is critical at the equilateral shape, so
\(r U_{\rm in}=\kappa+O(d^6)\) in \(C^2\) in fast time.

\paragraph{The cubic potential of the exterior body.}
Let \(Q\) be the two cluster centers and let \(W_j\) be the degree-\(j\)
term of the exterior potential in the inner displacements, with
\(W_0\) the center-pair potential. The linear term vanishes. The quadratic
term has the form \(W_2=\alpha(Q)r^2+O(d^5)\) in \(C^2\) in fast time.
Indeed the equal-mass inertia tensor of the equilateral shape is
isotropic, and the shape displacement is \(O(d^3)\). The comparison
\(r/d=(\kappa+O(d^6))/(dU-dW)\), where \(W\) is the exterior potential,
gives \(r/d=1+O(d^{5/2})\) in \(C^2\) on bounded fast intervals. Here
\(W-W_0=O(d^2)\) in \(C^2\) and the change in \(W_0\) is \(O(d^{3/2})\)
in the same norm, by bounded center velocities and accelerations.
Hence \(W_2=W_2(0)+o(d^3)\) in \(C^2\) in fast time.

The scaled cubic term \(W_3/d^3\) instead tends to a nonzero sinusoid
\(Y\) of frequency \(3\sqrt\kappa\). In the cubic pair expansion the
terms containing the squared norm of an inner displacement and its
projection on the exterior direction sum to zero, because the radii
are equal and the displacements sum to zero. The remaining sum is a
nonzero multiple of the sum of the cubed projections. For three equally
spaced directions this is a nonzero multiple of \(\cos(3\theta)\),
where \(\theta\) is the rotation angle of the inner triangle. The
Taylor remainder is \(O(d^4)\) in \(C^2\) in the fast variable.

Use the exact two-body center motion \(Q^0\) from the same initial
center data. By the cancellation of the first exterior moment,
the force difference from using point clusters is \(O(d^2)\) on bounded
fast intervals. Thus \(Q-Q^0=O(d^5)\) in \(C^2\) in fast time, and
the physical velocity difference is \(O(d^{7/2})\). The quantity
\(S=\|\dot Q\|_M^2-W_0(Q)\) therefore equals its two-body background
value up to \(o(d^3)\). That background can be replaced by its quadratic
Taylor polynomial in physical time, because its first three
derivatives are uniformly bounded. This is also a polynomial in
the fast time.

Set \(\widehat r=\kappa/(U-W_0(Q^0)-W_2(0))\). The potential identity
and the preceding estimates give
\[
 (r^2-\widehat r^2)/d^6\ \longrightarrow\ 2Y/\kappa
 \quad\text{in }C^2\text{ in fast time}.
\]
The physical second derivative of \(\widehat r^2\) divided by \(d^3\)
has an asymptotically constant value on this interval, by the
smooth two-body background and the radial chain rule of
Section~\ref{sec:isolated-binary}. The center inertia equation is
\(I_{\rm out}''=2S-6W_2-8W_3+O(d^4)\), using the respective degrees
\(-1,-3,-4\) in the centers. In \(I''=I_{\rm out}''+(r^2)''=0\),
divide by \(d^3\) and work modulo polynomials of degree two in fast time.
The limiting nonpolynomial part is \(-8Y+(2/\kappa)Y''=-26Y\).
It cannot vanish, proving the exclusion.

\section{Exclusion of a collinear equal-mass triple limit}
\label{sec:collinear-triple-limit}

The other fast limit of an equal-mass triple is the rotating collinear
configuration. Its quadratic exterior tide has a nonzero second
harmonic. The squared shape perturbation is initially unknown in size,
but the conserved quantities control it and the linearized shape
frequencies cannot supply that harmonic.

Use three unit inner masses and the unit-inertia collinear positions
\((-1/\sqrt2,0),(0,0),(1/\sqrt2,0)\). Put
\(\kappa=\sqrt I U=5/\sqrt2\), and as before let \(r=\sqrt{I_{\rm in}}\),
\(d=r(0)\), and \(\tau=t/d^{3/2}\). The inner normalized phase approaches
the collinear circle on every bounded fast interval. In the two shape
directions, horizontal and vertical with body coefficients
\((1,-2,1)/\sqrt6\), the shape Hessian is
\(H=\kappa\operatorname{diag}(29/5,-7/5)\). This follows by evaluating
the pair Hessian on the symmetric body coefficients and adding the
inertia multiplier \(\kappa\). Use the positive circular rotation
by time reversal. In time \(\sqrt\kappa\,\tau\) the exponents \(s\) of
the shape linearization satisfy
\[
 s^4-\tfrac25 s^2-\tfrac{203}{25}=0.
\]
Their squares are \((1\pm2\sqrt{51})/5\), one positive and one negative.
A mode has position vector proportional to \((2s,s^2-29/5)\). Its
quadratic self-pairing under \(H/\kappa\) equals
\[
 \tfrac{116}{5}s^2-\tfrac75(s^2-29/5)^2.
\]
It is nonzero at all four exponents. Its remainder modulo the quadratic
for \(u=s^2\) is \(972u/25-7308/125\), which has no common root with
that quadratic. The script \path{cluster_harmonics.py} checks these
identities.

For any nonzero shape phase direction, the quadratic potential on
its linearized trajectory is not a polynomial in \(\tau\). Indeed
for each of the four simple exponents, twice that exponent is a
unique pair sum, with coefficient given by the self-pairing times
the squared mode amplitude. If the potential were polynomial,
all four amplitudes would vanish. Moreover the only nonzero purely
imaginary pair sums are twice the two purely imaginary exponents.
They differ from \(\pm 2i\sqrt\kappa\) in time \(\tau\), since the
negative root for \(s^2\) differs from \(-1\).

\paragraph{An expansion of the normalized inner potential.}
Write \(Q\) for the two cluster centers, \(W\) for the exterior
potential, \(W_0(Q)\) for its monopole term and \(W_2\) for its quadratic
term. On a fixed fast interval, \(W_2/d^2\) tends to a function \(Y\)
given by the rotating line in the exterior Hessian. This has a
nonzero harmonic at \(2\sqrt\kappa\) because the Hessian has distinct
transverse and radial eigenvalues. Define
\[
 J_d=r^2/d^2,\qquad V_d=d(U-W),\qquad
 \mathcal U_{\rm in}=r U_{\rm in}=\sqrt{J_d}\,V_d.
\]
The outer inertia equation and the affine approximation to the slow
center motion, as in Section~\ref{sec:two-binary-limits}, give
\[
 J_d=P_d+d^3 J_1+o(d^3),\qquad
 V_d=R_d-d^3Y+o(d^3),\qquad J_1''=6Y
\]
on the fixed fast interval. Here \(P_d,R_d\) are polynomials of degrees
at most three and one respectively, \(P_d(0)=1\), \(R_d(0)\to\kappa\),
and their variations there are \(O(d^{1/2})\). Explicitly,
\(J_d''=-d I_{\rm out}''\) in fast time, and
\(I_{\rm out}''=2S-6W_2+O(d^3)\) in physical time, where
\(S=\|\dot Q\|_M^2-W_0\) is affine up to \(O(d^3)\) on the fast
interval. The bound \(I_{\rm out}'(0)=O(d)\) in physical time follows
from \(I_{\rm out}(0)=1-d^2\), bounded \(I_{\rm out}''\), and the upper
bound \(I_{\rm out}\le1\) at times \(\pm d\). This gives the stated
order \(O(d^{1/2})\) for the linear term of \(P_d\) in fast time.

Expanding \(\sqrt{P_d}\,R_d\) to degree six in the variations of
\(P_d,R_d\) leaves \(o(d^3)\) error and gives a polynomial of bounded
degree in \(\tau\). Thus, modulo polynomials of bounded degree,
\(\mathcal U_{\rm in}\) has leading size \(d^3\), with correction
\((\kappa/2)J_1-Y\). Its coefficient at \(\alpha=2\sqrt\kappa\) is
\[
 -\left(1+\frac{3\kappa}{\alpha^2}\right)Y_\alpha
 =-\tfrac74 Y_\alpha\ne0.
\]

\paragraph{Comparison with the inner shape dynamics.}
Let \(Z\) be the shape displacement and velocity in the rotation
quotient. On any fixed fast interval its equation is
\(Z'=(A+E_d)Z+O(d^3)\) with \(E_d\to0\) uniformly. As in the
equilateral argument, the shape subsystem vanishes at the collinear
shape and zero shape velocity for all radial and angular data of the
unforced triple. The forcing is the exterior tide. Put
\(a_d=\|Z(0)\|\). If \(a_d/d^{3/2}\) were unbounded on a subsequence,
\(Z/a_d\) would approach a nonzero linearized shape trajectory. Since
\(\mathcal U_{\rm in}\) is critical in shape at the collinear configuration,
\((\mathcal U_{\rm in}-\kappa)/a_d^2\) would converge to the quadratic
potential along that trajectory. The previous expansion makes that
limit a polynomial, since \(d^3/a_d^2\to0\). This contradicts the
nonzero self-pairings. Therefore \(a_d=O(d^{3/2})\).

Now rescale by \(d^{3/2}\) and pass to a subsequence. The limit of
\(Z/d^{3/2}\) is a linear shape trajectory, allowing the zero trajectory.
The limit of \((\mathcal U_{\rm in}-\kappa)/d^3\) is its quadratic
potential \(z^{\mathsf T}Hz/2\). The earlier
expansion requires its coefficient at \(2\sqrt\kappa\) to equal
\(-7Y_\alpha/4\) modulo polynomials. The quadratic potential has no such
frequency, which is a contradiction. In both comparisons the space
of polynomials of the fixed degree bound is closed in the uniform norm,
so passing to the limit after subtracting the polynomial part is valid.

For four equal masses this eliminates the triple collision limit
altogether. At unit inertia, every sequence of constant-inertia
solutions approaching collision must have a two-pair limit with equal
limiting binary lengths, and its angular momentum must satisfy
\(|L|\to 2\).

\paragraph{The first angular momentum correction.}
For four unit masses, write \(\epsilon_o=\pm1\) for the limiting outer
spin and \(\epsilon_1,\epsilon_2=\pm1\) for the spins of the two fast
binary limits. Along a subsequence with these signs,
\[
 \sqrt U\,(L-2\epsilon_o)\ \longrightarrow\ \epsilon_1+\epsilon_2.
\]
Indeed let \(d\) be the first binary's initial length. Both binary
lengths are uniformly \(O(d)\) on the fixed physical interval of the
cluster estimate. At every instant at least one length is \(O(d)\)
because \(U\) is of order \(1/d\). The isolated and separated-scale
exclusions then bound the other one as well, by considering a
subsequence of any instant where the bound fails. The outer relative
radius \(R\) satisfies \(|R|=1+O(d^2)\) by constant inertia. Its torque
is \(O(d^2)\) since the first mass moments of each pair cancel. Hence
the outer angular momentum differs from its initial value by
\(O(d^2)\). The radial acceleration on the fixed interval is
\(L_{\rm out}(0)^2-4+O(d^2)\), by the outer two-body force with its
\(O(d^2)\) correction. A symmetric second difference of \(|R|\) at
fixed physical times gives \(L_{\rm out}(0)^2=4+O(d^2)\), so
\(L_{\rm out}(0)=2\epsilon_o+O(d^2)\).
The two internal angular momenta divided by \(\sqrt d\) tend to
\(\epsilon_1/\sqrt2\) and \(\epsilon_2/\sqrt2\), since the limiting
binary radii are one and the limiting speeds are \(\sqrt2\).
Using \(dU\to2\) gives the displayed correction. In particular a
collision sequence at fixed \(|L|=2\) must have opposite internal
spins.

\section{Exclusion of the equal-frequency two-binary limit}
\label{sec:resonant-binary-limit}

For four equal masses there is no two-binary collision limit. Use unit
masses. Sections~\ref{sec:two-binary-limits} and \ref{sec:binary-hierarchy}
leave only two shrinking pairs with equal limiting sizes. Write their
relative positions as \(x_i\), put \(d=|x_1(0)|\), and use the fast time
\(\tau=t/d^{3/2}\), with \(X_i=x_i/d\) and \(s_i=|X_i|^2\). Along a
subsequence the fast motion tends to two unit circles of frequency
\(\omega=\sqrt2\), allowing either spin sign for each. The center
separation tends to a nonzero constant vector on fixed fast intervals.
The proof bounds the eccentricities at the tidal scale and then uses
two higher exterior harmonics.

\paragraph{The eccentricity bound.}
Let \(A_i\) and \(e_i\) be the dimensionless semimajor axis and eccentricity
vector of the isolated Kepler orbit with the scaled initial data of
binary \(i\). Then \(A_i\to1\) and \(e_i\to0\). We claim
\(\max_i|e_i|=O(d^{3/2})\). Put
\[
 J=(s_1+s_2)/2,\qquad V=s_1^{-1/2}+s_2^{-1/2}=d(U-W),\qquad
 \mathcal V=\sqrt J\,V.
\]
Here \(W\) is the exterior crossing potential. The expansions of
\(J_d,V_d\) through order \(d^3\) in
Section~\ref{sec:two-binary-limits} hold before any use of the inverse
map for the squared radii. In particular both \(J\) and \(\mathcal V\)
are polynomials of bounded degree in \(\tau\) up to \(O(d^3)\) on a fixed
fast interval. For \(\mathcal V\), use the degree-six Taylor expansion
of the square root of the polynomial part of \(J\), since that part
varies by \(O(d^{1/2})\).

If \(E=\max_i|e_i|\) were much larger than \(d^{3/2}\) along a
subsequence, the comparison to the two isolated Kepler orbits gives
\[
 s_i=A_i^2-2 A_i^2 e_i\cdot u_i(\tau)+O(E^2+d^3),
\]
where \(u_i(\tau)\) is the unit circular direction of angular speed
\(\pm\sqrt{2/A_i^3}\) starting in the direction of \(X_i(0)\). This
follows from the Kepler radius formula, since the true longitude
differs from the circular longitude by \(O(E)\) on fixed fast
intervals, and the exterior force in scaled coordinates is \(O(d^3)\).
After division by \(E\), the two leading sinusoids must cancel in
\(J\), because their sum would otherwise be a nonconstant sinusoid
in the closed space of polynomials of bounded degree. At least one
sinusoid has nonzero amplitude in the limit, so their difference
has nonzero amplitude.

Write \(u=(s_1-s_2)/2\), \(m=(A_1^2-A_2^2)/2\), and
\(j_0=(A_1^2+A_2^2)/2\). Then \((u-m)/E\) tends to a nonzero first
harmonic, and \(J-j_0=O(E)\). The exact expression for \(\mathcal V\) is
\[
 \mathcal V=f(u/J),\qquad f(z)=(1+z)^{-1/2}+(1-z)^{-1/2}.
\]
If \(m/E\) is bounded, a subsequence of \((\mathcal V-2)/E^2\) tends to
\(3/4\) times the square of a constant plus a nonzero first harmonic.
Its second harmonic is nonzero. If \(|m|/E\to\infty\), subtract
\(f(m/j_0)\) and divide by \(mE\). Since \(f'(z)=3z/2+O(z^3)\), the
limit is a nonzero first harmonic. In both cases the polynomial
approximation to \(\mathcal V\) gives a polynomial limit, because
the normalization is large compared with \(d^3\). This contradiction
establishes the eccentricity bound.

\paragraph{Taylor orders and harmonics.}
Set \(\varepsilon=\sqrt d\). We use the Taylor expansion of the fast
flow in \(\varepsilon\) on a fixed fast interval. Its parameters are
the initial directions, the spin signs, the axes \(A_i\), the vectors
\(e_i/\varepsilon^3\), and the initial center positions and physical
velocities. All are bounded in compact sets with \(A_i\to1\). The
initial Kepler data are analytic in the eccentricity vector near a
circle. Explicitly, if \(u_i\) is the initial unit direction and
\(h_i\) the signed specific angular momentum, then
\[
 |X_i(0)|=\frac{A_i(1-|e_i|^2)}{1+e_i\cdot u_i},\qquad
 h_i=\pm\sqrt{2 A_i(1-|e_i|^2)}.
\]
The transverse speed is \(h_i/|X_i(0)|\) and the radial speed is
\(-2(e_i\cdot J_2u_i)/h_i\), where \(J_2\) is right-angle rotation.
Thus the expansion can treat \(A_i\) and the scaled eccentricities
as independent bounded parameters.

Here are the frequency bounds for the Taylor coefficients. Write
\(\omega_i=\sqrt{2/A_i^3}\) and rotate the coordinates of each \(X_i\)
at its reference circular rate \(\pm\omega_i\). In these frames the
order-zero inner positions are constant, and the autonomous linear
Kepler equations at a circle have exponents \(0,0,\pm i\omega_i\).
For example their characteristic polynomial is
\(s^2(s^2+\omega_i^2)\), from the diagonal centrifugal and force
linearization with entries \((3\omega_i^2,0)\) and the Coriolis term.
The order-zero center positions and physical velocities are constant
in fast time as well. An index \(m=(m_1,m_2)\in\mathbb Z^2\) means a
term with exponential \(e^{i(m_1\omega_1+m_2\omega_2)\tau}\), times a
polynomial in \(\tau\). Its length is \(|m_1|+|m_2|\).

The crossing potential has only even degrees in the displacements
of the equal binary pairs. Its degree-\(2k\) term, written
\(d^{2k} W_{2k}(Q,X_1,X_2)\), produces a term of order
\(\varepsilon^{4k+2}\) in the rotating inner acceleration and order
\(\varepsilon^{4k+3}\) in the fast derivative of the physical center
velocity. Its explicit index length is at most \(2k\). In the inner
equation there are \(2k-1\) position factors and one inverse rotation
on the force, giving this bound. In the center equation there are
\(2k\) position factors and the monopole term has weight
\(\varepsilon^3\) with index zero. Center position derivatives carry
another factor \(\varepsilon^3\). All these expansions are analytic
uniformly on bounded fast intervals, since the reference scaled
binary distances and the center gap are positive. Taylor remainders
through order fourteen can be taken uniform in \(C^2\).

The recursive Taylor equations now give the following bounds for
the rotating inner coordinates and the center variables.
\begin{itemize}
\item A positive-order term has order at least three. A term of
index length one has order at least three. A term of index length
\(h\ge2\) has order at least \(2h+2\).
\item For \(h=4\) or \(6\), a term of length \(h\) at order \(2h+2\)
can come only from the direct inner force of the exterior term
\(W_h\) evaluated on the reference circles. Its component whose
frequency tends to \(\pm h\omega\) is a pure exponential with bounded
coefficient. The center variables have no terms in this group.
\end{itemize}
To verify the bounds, solve the linear equations for each Taylor
coefficient using the lower orders as forcing. The solution preserves
the forcing indices and adds only the homogeneous indices of length
zero or one, with polynomial factors in time at a resonance. Initial
eccentricities enter at order three. Analytic products add orders and
their index lengths can only add or decrease. Each positive-order
factor with positive index length uses at least twice that length
plus one order, with the smaller margin of one possible only for
length one at order three. Thus a product with total length at
least three has a larger margin than two, since two factors of
margin one can only reach length two. An index-zero correction
also increases order. The explicit tidal terms above have margin
at least two in the inner equation and three in the velocity
equation for the centers. Any positive-order correction to such
a term increases the margin, unless it has smaller resulting
index length, which increases it further. This proves the bounds
by induction. For the selected component of the direct inner term,
its limiting frequency has magnitude greater than \(\omega\), so it
is uniformly separated from the homogeneous Kepler frequencies.
The coefficient of that exponential is therefore bounded and
converges on a subsequence of the parameters.

When taking limits, lower frequency terms can have coefficients
that depend on the two frequencies approaching one another.
Their separation from a higher frequency still holds. Indeed any
such collection of exponential polynomials with bounded polynomial
degrees is killed by a fixed-order constant-coefficient operator
whose roots are the finitely many frequencies used, with sufficiently
large multiplicities. These operators converge as \(\omega_i\to\omega\).
The companion-system argument of Section~\ref{sec:binary-hierarchy}
then shows that a uniform limit of the lower collections has only
their limiting frequencies, allowing polynomial factors. This also
applies after multiplying the collections by arbitrary constants.

\paragraph{The fourth and sixth harmonics.}
Take \(h=4\) or \(6\) and divide the exact identities by
\(\varepsilon^{2h+2}=d^{h+1}\). In the limit retain the frequencies
\(\pm h\omega\). By the bounds just proved, these come from order
\(2h+2\) and indices of length \(h\) with \(|m_1+m_2|=h\). All other
terms have lower limiting frequencies, or vanish from the Taylor
remainder. The lower terms cannot contribute by the preceding
operator argument. Write \(Y_h\) for this harmonic of \(W_h\) on the
limiting circles, and \(J_h\) for the corresponding harmonic of the
selected Taylor coefficient of \(J\).

The identity \(J''=-d I_{\rm out}''\) gives
\[
 J_h''=2(h+1)Y_h.
\]
Indeed the degree-\(h\) term of the exterior potential has center
homogeneity \(-(h+1)\). The term \(-2d(\|\dot Q\|_M^2-W_0)\) in
\(J''\) has no contribution at this order and frequency, because
the center variables carry the higher orders above. Lower exterior
terms with corrections cannot reach the selected order and index.
The same reasoning in \(V=d(U-W)\) gives the harmonic \(-Y_h\).

Now compare the two expressions for \(\mathcal V\). In
\(\sqrt J\,d(U-W)\), the high harmonic is \(J_h-Y_h\), from
linearization at \((J,V)=(1,2)\). In
\(\sqrt{(s_1+s_2)/2}(s_1^{-1/2}+s_2^{-1/2})\), it is zero because
the gradient in the squared radii vanishes at \((1,1)\). In both
cases analytic products of positive-order corrections cannot
contribute to a term of length \(h\) at this order by the bounds
above. Thus \(J_h=Y_h\), and \(Y_h''=-(h\omega)^2Y_h\) implies
\(Y_h=0\). This proves that both the fourth and sixth exterior
harmonics must vanish.

Choose the limiting center separation as horizontal. For the two
unit circles, write the positive-frequency vectors as
\((a,\pm ia)\) and \((b,\pm ib)\), with \(|a|=|b|\ne0\). The highest
harmonic of the degree-\(h\) potential is the homogeneous multipole
evaluated on these two vectors. Sum over the four choices of signs
of their relative displacements. If spins agree, their complex
bilinear squared norms and pairing vanish. The fourth harmonic
is then a nonzero constant times \(a^4+6a^2b^2+b^4\). It cannot
vanish since \(a^2/b^2\) has modulus one.

If spins are opposite, the sum vector's bilinear squared norm is
\(4ab\) and its horizontal component is \(a+b\). Substituting these
into the homogeneous Legendre terms and retaining the even powers
in each displacement gives, up to nonzero constants,
\[
 Y_4\ \propto\ 35a^4+18a^2b^2+35b^4,\qquad
 Y_6\ \propto\ (a^2+b^2)(11a^4-6a^2b^2+11b^4),
\]
where the expressions denote the positive-frequency coefficients.
The direct multipole computations are checked in
\path{cluster_harmonics.py}. For \(\zeta=a^2/b^2\), the first
polynomial vanishes only if \(\zeta+\zeta^{-1}=-18/35\); the second
vanishes only if \(\zeta=-1\) or \(\zeta+\zeta^{-1}=6/11\).
They cannot both vanish. This completes the exclusion.

\paragraph{Uniform collision separation for equal masses.}
\label{sec:equal-collision-separation}
Every sequence of centered configurations with unit inertia has a
convergent subsequence. If its shortest distances on constant-inertia
solutions tended to zero, the limit would have exactly one coincident
pair, two coincident pairs, or a coincident triple. These three limits
have all been excluded for equal masses. Thus the shortest distance
has a uniform positive lower bound on the set of equal-mass constant
inertia states at unit inertia. The same bounds give a uniform upper
bound for \(U\), and hence for the velocities. This reduces the remaining
equal-mass trajectory problem to a compact region separated from
collisions.

\section{Polynomial flow for the remaining configurations}
\label{sec:gram-flow}

Let \(X,V\) have columns \(q_b-q_4,v_b-v_4\) for \(b=1,2,3\). Use the
Gram blocks \(G=X^{\mathsf T}X\), \(C=X^{\mathsf T}V\), and
\(K=V^{\mathsf T}V\). Set \(e_{ij}=e_i-e_j\) for the coordinate basis
\(e_1,e_2,e_3\) and \(e_4=0\), so \(q_i-q_j=Xe_{ij}\). Adjoin one variable
\(r_{ij}=1/|q_i-q_j|\) per pair. Define the matrix \(A\) by
\[
 A_{\cdot b} = \sum_{i<j} r_{ij}^3 e_{ij}
 \left[m_i(\delta_{jb}-\delta_{j4})-m_j\delta_{ib}\right],
 \qquad b=1,2,3.
\]
The Newtonian equation for the relative columns is \(\dot V=XA\). Thus
the shape and velocity products satisfy the polynomial equations
\[
 \begin{split}
 \dot G &= C+C^{\mathsf T},\qquad \dot C=K+GA,\\
 \dot K &= A^{\mathsf T}C+C^{\mathsf T}A,\qquad
 \dot r_{ij}=-r_{ij}^3 e_{ij}^{\mathsf T}C e_{ij}.
 \end{split}
\]
Require \(r_{ij}>0\), \(r_{ij}^2 e_{ij}^{\mathsf T}G e_{ij}=1\), and
\[
 \Gamma=\begin{pmatrix}G&C\\C^{\mathsf T}&K\end{pmatrix}\succeq0,
 \qquad \operatorname{rank}\Gamma\le2.
\]
The Gram factorization gives exactly real planar positions and
velocities modulo a common orthogonal transformation. The rank and
positivity constraints can be imposed by the \(3\times3\) minors and
the principal minors of sizes one and two. If
\(B=\left(\begin{smallmatrix}0&A\\1_3&0\end{smallmatrix}\right)\), then
\(\dot\Gamma=B^{\mathsf T}\Gamma+\Gamma B\), which preserves rank and
positive semidefiniteness by congruence. The reciprocal-distance
constraints are invariant under the displayed polynomial flow as well.

For \(M=\sum_i m_i\), put
\(W=M\operatorname{diag}(m_1,m_2,m_3)-mm^{\mathsf T}\) with
\(m=(m_1,m_2,m_3)^{\mathsf T}\). Centering gives
\(MI=\operatorname{tr}(WG)\) and \(2MT=\operatorname{tr}(WK)\). The
two-dimensional scalar product identity for cross products gives
\[
 M^2 L^2=\operatorname{tr}(GWKW)-\operatorname{tr}(CWCW).
\]
Writing \(D\) for the derivative along the polynomial vector field, the
virial identity on the physical constraints gives
\[
 D^2(MI)=2\bigl(\operatorname{tr}(WK)-MU\bigr),\qquad
 D^n(MI)=2M D^{n-2}U\quad(n\ge3),\qquad
 U=\sum_{i<j}m_i m_j r_{ij}.
\]
The verifier \path{gram_flow.py} checks these identities and conservation
of energy and \(L^2\) with symbolic masses. It also reproduces every
coefficient of the saved inertia equations at the equal-mass skew base
through order seven, at an unequal-mass example through order eight,
and at the equal-mass central triangle through order eight.

\paragraph{A smaller chart for noncollinear states.}
If the first two relative positions are independent, take them as the
columns of a moving basis \(S\). Write \(X=SP\) and \(V=SQ\), where
\(P=(1_2,\alpha)\) and \(Q=(\beta_1,\beta_2,\beta_3)\). Let
\(g=S^{\mathsf T}S\) and \(E=(\beta_1,\beta_2)\). The equations become
\[
 \dot g=E^{\mathsf T}g+gE,\qquad
 \dot\alpha=\beta_3-E\alpha,\qquad
 \dot Q=PA-EQ.
\]
The reciprocal equations use \(C=P^{\mathsf T}gQ\). This chart needs
17 state variables, comprising three coefficients of \(g\), two of
\(\alpha\), six of \(Q\), and six reciprocals. The inequalities
\(g_{11}>0\) and \(\det g>0\) give exactly the physical planar Gram
matrices in the chart. Permuting which relative positions form the
basis covers all noncollinear configurations. The full Gram system also
covers collinear states. The verifier checks that the chart reproduces
the full Gram vector field by polynomial substitution with symbolic masses.

\paragraph{Eliminating the common rotation.}
At a noncentral configuration the first and third derivative constraints
give a four-dimensional velocity kernel. It contains \(Jq\), the
infinitesimal common rotation, because \(I,U\) are rotation-invariant.
Write \(v=\omega Jq+\eta\) with \(\eta\) mass-orthogonal to \(Jq\).
The shape velocity \(\eta\) has three coordinates. Let \(f_i=\ddot q_i\)
and \(\|v\|_m^2=\sum_i m_i|v_i|^2\). Using the kinetic energy substitution
of the projective test, the homogeneous form for \(I^{(4)}/2\) is
\[
 H_4(v)=D_q^2U[v,v]+\frac{\|v\|_m^2}{U}\|f\|_m^2.
\]
Rotation invariance and homogeneity give \(D_q^2U[Jq,Jq]=-U\).
Therefore \(H_4=A\omega^2+2B(\eta)\omega+C(\eta)\), where
\[
 A=\frac I U\,\big\| f+(U/I)q\big\|_m^2>0
\]
at every noncentral configuration. This follows from
\(\langle q,f\rangle_m=-U\). In particular any nonzero solution of
the homogeneous equations has \(\eta\ne0\).

Divide each of \(H_5,H_6,H_7\) by \(H_4\) in the spin variable, leaving
the linear remainders \(P_j(\eta)\omega+Q_j(\eta)\). The division uses
only powers of the strictly positive \(A\) as denominators. The six
projected equations are
\[
 \begin{split}
 P_iQ_j-P_jQ_i&=0,\qquad 5\le i<j\le7,\\
 A Q_j^2-2B P_j Q_j+C P_j^2&=0,\qquad 5\le j\le7.
 \end{split}
\]
If some \(P_j\ne0\), these equations are equivalent to a common root
with \(\omega=-Q_j/P_j\). If every \(P_j=0\), they force all \(Q_j=0\).
In that case a complex spin always exists, and a real spin exists
precisely if \(B^2-AC\ge0\). The projected shape direction is thus on
\(\mathbb{RP}^2\), with the real discriminant test in the last case.

At the original skew base, the asymmetric co-circular equal-mass
example, and the same asymmetric shape with masses \((1,2,3,4)\),
the degree-12 homogeneous matrices for these equations have 91 rows
and 113 columns. The exact full row minors are respectively \(93,17,35\)
modulo 101. The verifier \path{spin_projection.py} reconstructs the
underlying derivatives and spin coefficients. This gives order-seven
exclusion at all three examples and a smaller projective problem for
the exceptional shapes.

\paragraph{Finite derivative conditions.}
Scaling sets \(I=1\) on a constant-inertia orbit. The unresolved
algebraic feasibility problem is then to impose the Gram and distance
conditions, \(D^j I=0\) through a finite order, and
\( (MI)(2MT)-M^2L^2>0\). On \(I''=0\) the last expression is
\(M^2(IU-L^2)\), the shape-motion term. A real exclusion for this system
would force rigid rotation for the masses covered by that exclusion.

For four equal masses it suffices to exclude states whose positions are
noncollinear and have no spatial symmetry. Any nonrigid trajectory has
such a state by Section~\ref{sec:persistent-symmetry}. Noncollinearity is
the strict positivity of the sum of the principal \(2\times2\) minors
of \(G\). For symmetry, write \(s_{ij}=e_{ij}^{\mathsf T}G e_{ij}\) and
require strict positivity of
\[
 A_\sigma=\sum_{i<j}(s_{ij}-s_{\sigma(i)\sigma(j)})^2
\]
for every nonidentity label permutation \(\sigma\). It suffices to use
permutations of prime order, because any nonidentity subgroup of the
permutation group contains such an element. Inverse permutations give
the same sum. Thus nine order-two and four order-three tests suffice.
The Singular export supplies these polynomial inequalities alongside the
physical constraints.

There is a finite set of derivatives sufficient to characterize
constant inertia. Adjoin \(MI-M\) and successive derivatives of \(MI\)
to the ideal of Gram rank and reciprocal equations. The ascending
chain of ideals stabilizes in the polynomial ring, even with the masses
retained as variables. Once the next derivative is in the current
ideal, differentiation preserves the ideal. The Gram-minor equations
have this property by the block congruence equation, and the reciprocal
equations are invariant. At such a stabilization order the physical
real zero set is invariant under the flow. This gives a finite exact
test in principle, with the stabilization order and real exclusion
still to be determined in the unrestricted problem.

\section{A unit-distance chart and an orbit extremum condition}
\label{sec:diameter-condition}

Use the separation \(\rho=|q_3-q_4|>0\) as the length unit and let \(R\)
send \(e_x\) to \((q_3-q_4)/\rho\). Define the dimensionless positions and
velocities by \(z_i=R^{\mathsf T}(q_i-q_4)/\rho\) and
\(w_i=\rho^{1/2}R^{\mathsf T}(v_i-v_4)\). Thus \(z_3=e_x\) and
\(z_4=w_4=0\). Write \(w_3=(\sigma,\gamma)\) and use the time variable
\(d\tau=\rho^{-3/2}dt\). Then \(\rho^{-1}d\rho/d\tau=\sigma\), and the
angle of \(R\) has derivative \(\gamma\) in \(\tau\). With \(F_i(z)\) the
Newtonian acceleration at the normalized positions, the chart satisfies
\[
 \frac{dz_i}{d\tau}=w_i-\sigma z_i-\gamma Jz_i,\qquad
 \frac{dw_i}{d\tau}=F_i(z)-F_4(z)+\tfrac12\sigma w_i-\gamma Jw_i.
\]
Adjoin the five remaining reciprocal distances \(r_{ij}\) with
\(r_{ij}^2|z_i-z_j|^2=1\) and \(r_{ij}>0\). Their rates are
\(\sigma r_{ij}-r_{ij}^3(z_i-z_j)\cdot(w_i-w_j)\), which preserve the
distance equations. There are ten phase coordinates and five reciprocal
distances. The chart includes collinear states.

Write \(i_n(z,w)\) for the physical-time inertia derivative evaluated
with initial data \((z,w)\), using the center of mass to define inertia.
Newtonian scaling gives \(I^{(n)}=\rho^{2-3n/2}i_n\) at the original
state. For the derivative \(\mathcal D\) along the chart flow, this yields
\[
 i_{n+1}=\mathcal D i_n+(2-3n/2)\sigma i_n.
\]
The file \path{normalized_flow.py} checks the flow identities with
symbolic masses and exports the equal-mass equations. The export uses
the potential derivative recurrence for orders three and above.

\paragraph{The diameter on an orbit closure.}
On a constant-inertia orbit, the complete centered phase trajectory
has compact invariant closure. The bounds in
Section~\ref{sec:persistent-symmetry} keep its closure collision-free.
The quantity \(IU-L^2\) is constant and positive for a nonrigid orbit.
Indeed equality would give a pure rotation velocity, and the fourth
derivative condition would force a central configuration by the
strictly positive spin coefficient at every noncentral shape. The
virial constraint then gives the circular speed and uniqueness gives
the relative equilibrium. In particular every state in the closure
of a nonrigid orbit has a positive shape-motion term.

Choose a phase state and a pair attaining the largest of the six
distances over the entire closure. Label the pair \(3,4\). The complete
trajectory through that state stays in the closure, so that pair's
distance has zero first derivative and nonpositive second derivative.
In the normalized chart these conditions give
\[
 \sigma=0,\qquad |z_i-z_j|^2\le 1\ (i<j),\qquad
 (F_3-F_4)_x+\gamma^2\le 0.
\]
The last expression is \(\rho^2\,d^2\rho/dt^2\). This selects a
feasibility problem with nine free phase coordinates, five positive
reciprocals, and the inertia derivative constraints. In the equal-mass
case a single choice of reference pair suffices by relabeling. With
fixed unequal masses one must allow every reference pair. The diameter
state can have spatial symmetry, so the strict asymmetry inequalities
of the preceding section are unnecessary for this test.

\paragraph{Two shape velocity coordinates on the regular branch.}
Use unit masses in the unit-distance chart and set \(\sigma=0\). Write
the relative velocity as \(w_i=\gamma Jz_i+\eta_i\), where
\(\eta_3=\eta_4=0\). This is a gauge for the shape velocity and does
not require mass orthogonality to common rotation. The first and
third inertia constraints annihilate the common rotation. On the
four components of \((\eta_1,\eta_2)\), their rows, up to factors of
two, are
\[
 (z_1-\bar z,z_2-\bar z),\qquad (F_1,F_2),
\]
where \(\bar z\) is the center of mass and the \(F_i\) are the
accelerations. The first row is nonzero because bodies 1 and 2 are
distinct. When the rows are independent, any nonzero two-column
minor gives a complete chart with two free shape velocity coordinates
\((a,b)\) and the spin \(\gamma\). If the rows are dependent, there
are three free shape velocity coordinates. The rank-one branch
can occur only at isolated times on a nonrigid candidate orbit by
Section~\ref{sec:persistent-rank-one}. A single diameter extremum can
still lie on this branch.

At fixed geometry put \(K=\sum_i|w_i-\bar w|^2\) and
\(g=K/U\). Use the Taylor coefficients of the potential for the
equation \(q''=gF(q)\), holding \(g\) constant during the Taylor
expansion. Since \(g\) is quadratic in the initial velocities, the
coefficient of order \(n-2\) is a homogeneous form of degree
\(n-2\) in velocity. These forms are equivalent to the higher
inertia constraints in real projective velocity directions.
Indeed, each nonzero real direction has \(K>0\) and can be rescaled
to \(K=U\), where \(g=1\) and the virial equation holds. The diameter
curvature bound in these homogeneous variables is
\[
 U\gamma^2+(F_3-F_4)_x K\le0.
\]

At a noncentral configuration the homogeneous fourth equation has
the form \(A\gamma^2+M(a,b)\gamma+C(a,b)\), with \(A>0\) by the
spin coefficient calculation of Section~\ref{sec:gram-flow}. The
gauge changes only the mixed and shape coefficients. A nonzero
admissible direction has \((a,b)\ne(0,0)\). Thus on the regular
branch the entire real velocity search reduces to a single
projective slope and the two possible roots for spin. Alternatively
one can reduce the higher forms modulo the fourth equation and
test the resulting binary polynomial relations, including the
real discriminant and curvature checks. In the rank-one branch the
same argument with three shape coordinates gives a projective plane.

As an exact check on the regular chart, the order-eleven reversing
witness of Section~\ref{sec:high-order-witnesses} has a whole shape
box in which order twelve excludes \emph{every} velocity with
stationary reference pair, even if the perturbed shape loses its
reflection symmetry. The box has radius \(10^{-10}\) in the four
coordinates of the other two bodies, centered at the rational
coordinates of the recorded witness box. The rank-two pivot is
strictly nonzero throughout. The script \path{diameter_velocity.py}
constructs the homogeneous potential forms and compares them with
the independent Cartesian inertia recurrence. It verifies both
charts \(b=1, |a|\le1\) and \(a=1, |b|\le1\) by Arb subdivision.
On each slope interval it encloses both roots of the fourth equation,
or excludes real roots by the discriminant. For each possible root
it rules out at least one of the even orders six, eight, ten and
twelve. The proof processes 833 and 53 intervals in the two charts.

\paragraph{Rank loss on two real shape strata.}
First consider a kite with the diameter pair fixed pointwise by
reflection, so the other positions are \((x,y),(x,-y)\), where
\(0<x<1\) and \(0<y\le1/2\). The first and third rows both vanish
on the reflection-odd velocity subspace. Their determinant on the
two even velocity components, up to a positive factor, is
\[
 G(x)-G(1-x)-(2x-1)/(4y^3),\qquad
 G(v)=\frac{2v+1}{(v^2+y^2)^{3/2}}.
\]
Here \(G'\) has the sign of \(2y^2-4v^2-3v\). Hence \(G\) is
strictly decreasing on \([1/2,1]\) and has no interior minimum on
\([0,1/2]\). Also \(G(0)>G(1/2)\) since \(y\le1/2\). For
\(x>1/2\) the determinant is strictly negative, and reflection
about the perpendicular bisector gives the other sign for
\(x<1/2\). The only losses of rank in this kite family are at
\(x=1/2\), giving rhombi covered by the earlier certificates. At all
other kites in this chart the two constraints force reflection-odd
velocity. The solution through the state is invariant under
reflection with time reversal, so all odd inertia derivatives
vanish at this instant.

For a collinear diameter state rescale the middle gap to one and
write the ordered positions as \(0,p,p+1,p+1+q\), with \(p,q>0\).
A length scaling acts on the two constraint rows by nonzero row
factors and preserves their rank. The velocity pivot is the determinant
\[
 D=(p-q-2)F_b-(p-q+2)F_a,
 \quad F_a=-p^{-2}+1+(1+q)^{-2},\quad
 F_b=-(1+p)^{-2}-1+q^{-2}.
\]
It vanishes when \(p=q\), by reflection. Otherwise assume \(p>q\)
by reversing the labels and put \(h=p-q>0\). The polynomial
\(-D p^2q^2(p+1)^2(q+1)^2/(p-q)\) has degree eight in \(q\).
Its coefficients of degrees zero and one are
\(-h(h-2)(h+1)^2\) and \(-2(h-2)(h+1)(h^2+3h+1)\), while the
higher coefficients are strictly positive for \(h>0\), as checked
in \path{diameter_velocity.py}. For \(h\le2\) it has no positive
root. For \(h>2\) Descartes' rule and its opposite signs at zero
and at large \(q\) give exactly one positive root. This root is
below one because when \(q\ge1\), \(F_b<0\) and \(F_a>0\) give
\(D<0\). Thus the collinear rank losses consist of the symmetric
family and two exchanged branches with outer gap difference
strictly greater than twice the middle gap. The rank-two collinear
states require only transverse velocities, again yielding a time
reversal condition at the selected instant.

\paragraph{The noncollinear rank-one equations.}
For a noncollinear shape let \(\Delta\) be a nonzero affine dependence
vector, with \(\sum_i\Delta_i=0\) and \(\sum_i\Delta_i z_i=0\).
The rank-one condition is equivalent to
\[
 |z_i-z_j|^{-3}=\mu+\nu\Delta_i\Delta_j,
 \qquad \{i,j\}\ne\{3,4\},
\]
for some real \(\mu,\nu\). To see this, center the shape and write
\(F_i=\lambda z_i\) for \(i=1,2\). The two residual forces for bodies
3 and 4 sum to zero and lie along their separation, since the total
torque is zero. Changing just the edge weight \(|z_3-z_4|^{-3}\) in
the force Laplacian therefore makes the two centered coordinate
columns eigenvectors with the same eigenvalue. The symmetric
Laplacian is then a scalar on the centered space plus a multiple
of \(\Delta\Delta^{\mathsf T}\). Reading its off-diagonal entries gives
the equations. The converse follows by assigning the modified edge
weight the same expression and applying this Laplacian to the two
coordinate columns. No sign assumption on the modified edge weight
is required. One may eliminate \(\mu,\nu\) by the three-column minors
of the five rows \((1,\Delta_i\Delta_j,|z_i-z_j|^{-3})\). The first two
columns are independent. If a component of \(\Delta\) vanishes, some
retained product is zero and another is nonzero, since a dependence
supported only on bodies 3 and 4 is impossible. If all components
are nonzero, equality of the five retained products would make all
four components equal, contrary to their zero sum.

In this branch, a noncollinear diameter shape cannot have three
collinear bodies. If \(\Delta_1=0\) or \(\Delta_2=0\), the three distances
from that body to the other three would all equal \(\mu^{-1/3}\).
The other three are collinear and distinct, which is impossible
for three points on a circle. Suppose instead that \(\Delta_3=0\),
allowing an exchange of 3 and 4. Thus bodies 1, 2 and 4 lie on a line
through \(z_4=0\), and body 3 lies off that line. Orient the line so
the coordinates of the first two bodies are \(0<t_1<t_2\). They have
the same sign because their distances to body 3 are at most one,
and the intersection of its unit disk with this line has 0 as an
endpoint. The equations for edges 13 and 23 give a common distance
\(s\) to body 3 and \(s^2=1-t_1t_2\), by equating the two squared
distances and using \(|z_3|=1\).

The affine dependence gives \(\Delta_2/\Delta_4=t_1/(t_2-t_1)\).
Consequently the equations for edges 12 and 14 give
\[
 (t_2-t_1)^{-2}-\mu(t_2-t_1)=t_1^{-2}-\mu t_1.
\]
Since \(\mu=s^{-3}>0\), the function on the two sides is strictly
decreasing. Thus \(t_2=2t_1\). Now \(\Delta_2=\Delta_4=-\Delta_1/2\).
The equations for edges 12 and 24 give \(\mu=5/(12t_1^3)\), hence
\(s=(12/5)^{1/3}t_1\). But \(1=s^2+2t_1^2\) then gives \(t_1>1/2\),
since \((12/5)^{2/3}<2\). This violates \(t_2\le1\). As all four
components of \(\Delta\) are therefore nonzero, the remaining
noncollinear rank-one diameter shapes have no collinear triple.

Write \(w_{ij}=|z_i-z_j|^{-3}\). The cross edges satisfy
\((w_{13}-\mu)(w_{24}-\mu)=(w_{14}-\mu)(w_{23}-\mu)\).
If \(w_{13}+w_{24}-w_{14}-w_{23}\ne0\), this fixes
\[
 \mu=\frac{w_{13}w_{24}-w_{14}w_{23}}{w_{13}+w_{24}-w_{14}-w_{23}}.
\]
The remaining rank-one conditions are obtained by equating the five
ratios \((w_{ij}-\mu)/(\Delta_i\Delta_j)\). If the denominator in the
expression for \(\mu\) vanishes, the cross relation forces equality
of the unordered pairs \(\{w_{13},w_{24}\}\) and \(\{w_{14},w_{23}\}\).
The shape then has a reflection, either across the reference segment
or across its perpendicular bisector. In particular the cross-edge
formula applies at every asymmetric rank-one diameter shape.

\paragraph{The sign of the affine-dependence multiplier.}
Suppose \(\nu\ge0\). The weighted squared-distance sum
\(\sum_j\Delta_j|z_i-z_j|^2\) is independent of \(i\) by affine
dependence. Subtract the sums for 1 and 2. The term
\((\Delta_2-\Delta_1)|z_1-z_2|^2\) has sign opposite to
\(\Delta_1-\Delta_2\). Each cross term
\[
 \Delta_j\bigl[(\mu+\nu\Delta_1\Delta_j)^{-2/3}
                 -(\mu+\nu\Delta_2\Delta_j)^{-2/3}\bigr],\qquad j=3,4,
\]
has the same weak sign, because the power is decreasing on the
positive half-line. Hence the difference can vanish only if
\(\Delta_1=\Delta_2\). Subtracting the sums for 3 and 4 gives
\(\Delta_3=\Delta_4\) by the same argument, using the actual positive
distance \(|z_3-z_4|\) in the first term. The zero sum then gives
\(\Delta_1=-\Delta_3\). The two pair midpoints coincide and all
four cross lengths agree, so the shape is a rhombus. The sign
\(\nu\ge0\) gives \(|z_1-z_2|\le |z_1-z_3|\), which is equivalent to
\(|z_1-z_2|^2\le1/3\) since the reference diagonal has length one.
Conversely those rhombi satisfy the positional equations with
\(\nu\ge0\). The pointwise rhombus theorem therefore excludes this
entire sign branch as a source of nonrigid trajectories.

On the remaining branch \(\nu<0\), one retained edge joins two
components of \(\Delta\) with the same sign. Its positive force
weight implies \(\mu>0\). Put
\(A_i=\sqrt{-\nu/\mu}\,\Delta_i\) and \(m=\mu^{2/3}\). The scaled
squared-distance matrix has diagonal zero and entries
\[
 B_{ij}=(1-A_i A_j)^{-2/3}\quad (ij\ne34),\qquad B_{34}=m,
\]
with \(1-A_i A_j>0\) for the retained edges. The affine equations
are \(A_i\ne0\), \(\sum_i A_i=0\), and \(BA\) constant across its
four entries.
When \(A_3\ne A_4\), subtracting the last two entries fixes
\(m\) in terms of \(A\); the remaining two differences are equations
in the three independent \(A_i\). To recover a physical shape require
\(m>0\), \(B_{ij}\le m\) on the retained edges, and the doubly centered
Gram matrix \(-PBP/2\), \(P=1_4-\mathbf1\mathbf1^{\mathsf T}/4\),
to be positive semidefinite of rank two. Here \(1_4\) is the identity
matrix. These conditions are sufficient as well. The Gram matrix
reconstructs the squared distances of the hollow matrix \(B\) and
has \(A\) in its kernel. Scaling by \(m\) gives unit reference distance
and the prescribed force weights. This gives a position-only chart
for the asymmetric rank-one branch in terms of the normalized
affine dependence.

The fourth derivative has a reduced form on this branch. Define
\(\epsilon=1-\mu-\nu\Delta_3\Delta_4\), the difference of the
physical and modified reference weights, and \(\kappa=4\mu+2\epsilon\).
For the centered positions the physical force Laplacian is
\(4\mu P-\nu\Delta\Delta^{\mathsf T}+\epsilon ee^{\mathsf T}\), where
\(e=(0,0,1,-1)^{\mathsf T}\). It gives
\(U=4\mu I+\epsilon\), \((F_3-F_4)_x=-\kappa\), and
\(\sum_i|F_i|^2-4\mu U=\epsilon\kappa\).
Writing a difference as \(z_{ij}=z_i-z_j\) or \(\eta_{ij}=\eta_i-\eta_j\),
the homogeneous fourth equation, in the normalization of
Section~\ref{sec:gram-flow}, is
\[
 3\sum_{i<j}\frac{(z_{ij}\cdot\eta_{ij})^2}{|z_{ij}|^5}
 +\nu\Big|\sum_i \Delta_i\eta_i\Big|^2
 +\epsilon\bigl(\kappa K/U-\gamma^2\bigr)=0.
\]
Indeed the negative term in the pairwise Hessian is the velocity
Laplacian form. The radial pair terms and the affine-dependence
term annihilate common rotation. The diameter curvature says
\(\kappa K/U-\gamma^2\ge0\), so the first two terms must sum to a
quantity whose product with \(\epsilon\) is nonpositive. The coefficient
of \(\gamma^2\) itself reduces to \(\epsilon^2(2I-1)/U\). It is strictly
positive at a noncentral shape, since \(\epsilon=0\) would make the
shape central and the distinct other two bodies give \(I>1/2\).

\paragraph{An exact asymmetric rank-one arc and its velocity exclusion.}
Asymmetry occurs on the remaining branch. In the unit-distance chart
take \(z_{1,x}=0.31\) and look for \((z_{1,y},z_{2,x},z_{2,y},\lambda)\)
near \((0.4076408193,0.7722660261,0.5146915256,-15.9545411941)\).
The four equations are \(F_i=\lambda(z_i-\bar z)\), \(i=1,2\).
The script \path{diameter_rank_one.py} verifies an analytic solution
arc for \(|z_{1,x}-0.31|\le10^{-7}\). It uses an affine predictor
from the inverse of the midpoint Jacobian and a correction box
of radius \(5\times10^{-8}\). A constant approximate inverse gives
a contraction with norm less than \(0.006\) and relative center
displacement less than \(0.014\), uniformly in the parameter.
Thus it maps each correction box into its interior. The Jacobian
in the four unknowns is invertible there, so the unique roots form
a real analytic arc. The interval checks certify six distinct
distances, no collinear triple, and a strictly longest reference
edge. In particular this is a genuinely asymmetric rank-one arc.

In fact order seven excludes all stationary-reference velocities in
the shape enclosure used for this arc. The verifier imposes just
the first linear inertia constraint and retains three shape velocity
coordinates. It uses the fourth equation to enclose both spins on
each of the three real projective charts, taking one shape coordinate
to be one and the two other coordinates to lie in \([-1,1]\).
The spin coefficient is strictly positive throughout the enclosure,
and on each box the discriminant or a derivative of order five,
six or seven excludes every real candidate. Since the third constraint
was unnecessary for this test, it also covers nearby rank-two shapes
within the enclosure. This excludes the recorded arc and establishes
that asymmetry alone does not remove the rank-one geometry.

\paragraph{Taylor coefficient equations of bounded degree.}
The derivative feasibility system can also be written without
expanding the higher Lie derivatives. Let \(q_{i,n}\) be the ordinary
Taylor coefficients of the relative positions with respect to body four
in physical time at the normalized initial state, and set
\(S_{ij,n}=[t^n]|q_i-q_j|^2\), \(r_{ij,n}=[t^n]|q_i-q_j|^{-1}\).
Use auxiliary series for the square and cube of the reciprocal,
with \(C_{ij,n}=[t^n](|q_i-q_j|^{-1})^3\) obtained by two quadratic
convolutions. Then the reciprocal equation is triangular and quadratic.
For \(n\ge1\) it is
\[
 2n r_{ij,n}+\sum_{k=1}^{n}kS_{ij,k}C_{ij,n-k}=0.
\]
Newton's equation obtains \(q_{i,n+2}\) by the convolution of
\(q_i-q_j\) with the same inverse cube coefficients and by
subtracting the acceleration of body four. Each higher position
coefficient is uniquely determined from earlier coefficients.
The initial constraints are \(S_{ij,0}r_{ij,0}^2=1\) and
\(r_{ij,0}>0\). The diameter chart sets the reference pair's
initial distance to one and its radial velocity to zero directly.

The inertia equations use the first and second conditions as before,
followed by \(\sum_{i<j}r_{ij,n}=0\) through \(n=N-2\). The curvature
inequality is \(S_{34,2}\le0\). At unit reference distance and zero
radial speed, the coefficient \(S_{34,2}\) equals the physical radial
acceleration. Thus the lifted system is equivalent to the original
order-\(N\) real diameter feasibility problem. It uses quadratic
auxiliary definitions and cubic initial distance equations. The
script \path{diameter_taylor.py} exports the declarations and compares
the derivatives and inequalities with an independent Cartesian Taylor
calculation. This representation keeps the high-order equations
small at the cost of auxiliary variables.

\paragraph{Isolation and tangency.}
Fix the masses. At a nonrigid constant-inertia state the normalized
position derivative is nonzero. If it were zero then \(i_1=0\) would
force \(\sigma=0\), leaving a pure rotation velocity. Hence a genuine
nonrigid trajectory cannot pass through an isolated zero of a finite
inertia system in the ten-dimensional chart. In particular the
Jacobian of \((i_1,\ldots,i_{10})\) is singular along every such
trajectory. At a nonrigid state with \(i_1=\cdots=i_{10}=0\) and with
the first nine rows independent, the Jacobian is singular exactly when
\(i_{11}=0\). The first nine rows annihilate the nonzero flow vector
by the derivative recurrence, and the tenth applied to it equals
\(i_{11}\).

\paragraph{An extremum with nonzero pair rate.}
\label{sec:pair-rate}
There is a second orbit selection that avoids rank loss for equal
masses. On the compact invariant closure of a hypothetical nonrigid
constant-inertia orbit, maximize the absolute value of
$(|q_i-q_j|^2)'$ over the states and over the six pairs. Some pair
must change distance, so this maximum is positive. Choose the
positive sign, using the compact closure of the time-reversed orbit
if needed, and take the maximizing pair to be $3,4$. Its signed
squared-distance rate has a maximum at this state on the complete
trajectory through it. Thus its squared distance has zero second
derivative and nonpositive third derivative.

In the unit-distance chart define the dimensionless pair rates
$P_{ij}=(z_i-z_j)\cdot(w_i-w_j)$. The physical rates are
$2\rho^{1/2}P_{ij}$, so the comparisons at the selected state use
the same scale for every pair. Define
\[
 B=(F_3-F_4)_x+\gamma^2+\sigma^2,\qquad
 C=\mathcal D B-\sigma B .
\]
The physical second and third derivatives of the reference squared
distance are $2\rho^{-1}B$ and $2\rho^{-5/2}C$, respectively.
The second formula follows by differentiating the first and using
$\rho^{-1}d\rho/d\tau=\sigma$. The necessary conditions are
\[
 \sigma>0,\qquad -\sigma\le P_{ij}\le\sigma\quad(i<j),
 \qquad B=0,\qquad C\le0 .
\]
The file \path{normalized_flow.py} exports these polynomials and
checks the formulas against independent Cartesian Taylor data.

The rank of the two velocity rows can be tested for any $\sigma$,
since fixing the reference radial speed only changes their right
hand sides. If the rows are dependent, the forces satisfy the
common-scalar relation of Section~\ref{sec:persistent-rank-one} at
this state. The instantaneous residual identity from that section
gives $U'-\lambda I'/2=p\,\ell\cdot\dot\ell$. Since $I'=U'=0$ and
$\ell\cdot\dot\ell\ne0$, one has $p=0$. This makes the shape central.
For equal masses, all central configurations are already excluded
on a nonrigid orbit by Section~\ref{sec:equal-central}. Hence the
selected state has rank two. For arbitrary positive masses, the
same argument gives rank two at every noncentral selected state.
For masses sufficiently close to equality, the central
neighborhood result in Section~\ref{sec:near-equal-centrals}
also guarantees rank two at the selection.

For the homogeneous velocity search one can fix $\sigma=1$. The
linear first and third inertia conditions then leave two affine
shape velocity coordinates and the free spin $\gamma$. In this gauge
the pair comparisons are linear in the two affine coordinates and
independent of $\gamma$, since common rotation contributes zero
to each $P_{ij}$.
With $K$ the mass-weighted squared centered velocity, the homogeneous
form of $B=0$ is
\[
 U(1+\gamma^2)+(F_3-F_4)_x K=0.
\]
It follows by multiplying the force term by $K/U$ before rescaling
to the physical virial condition. The fourth inertia condition
supplies a second quadratic in the spin, with a positive quadratic
coefficient at a noncentral shape. Thus the test can use two free
affine velocity coordinates with at most two spin roots at each
point. The selected reference pair need not be a longest pair,
so the unit upper bounds on the other distances used in the diameter
test do not apply here.

\paragraph{An order-six determinant at the rate extremum.}
The single equality $B=0$ gives a smaller generic exclusion test.
After the first and third inertia constraints, use the four homogeneous
velocity variables of the cleared linear kernel. Take the homogenized
reference acceleration and inertia orders four, five and six. The four
forms have degrees $2,2,3,4$. At the rational skew geometry of
Section~\ref{sec:gram-flow}, the degree-eight multiplication matrix
has 165 rows and 259 columns. With equal masses and with masses
$(1,2,3,4)$ its selected integer minors are $94$ and $45$ modulo 101.
The verifier \path{pair_rate_generic.py} constructs both matrices from
the Cartesian Taylor recurrence and checks their full row rank.

For the continuation use the same fixed kernel pivot, column scalings
and selected matrix columns as at the equal-mass base. Keep the
coefficient multipliers fixed at their values for that base. The
cleared velocity kernel and all coefficients of the four forms are
real analytic on the positive-mass, collision-free unit-distance chart.
The positive potential in $K/U$ is the only additional denominator
in homogenizing the derivative equations. The fixed pivot times the
fixed minor is nonzero at the base and hence on an open dense set of
the connected chart. There the four forms have no common projective
zero, so the inertia conditions through order six and $B=0$ exclude
every real velocity with positive reference rate. This also gives
an open dense exclusion in the shapes for each mass vector at which
the same pivot and minor are nonzero at the fixed skew shape.
Those values at the fixed shape are rational functions of the masses
with no pole for positive masses. Thus this latter conclusion holds
outside a proper algebraic mass set and for every sufficiently
near-equal mass vector. A trajectory could still attain its rate
maximum on the exceptional shape set.

\paragraph{A position-only bound for the rate extremum.}
Use centered normalized positions $x_i=z_i-\bar z$ and the mass inner
product $\langle u,v\rangle_m=\sum_i m_i u_i\cdot v_i$. Let $I,U$ be
evaluated at the normalized shape. At a noncentral shape put
\[
 F_\perp=F+(U/I)x,\qquad H_\perp=\|F_\perp\|_m^2>0,\qquad A=F_3-F_4.
\]
Euler's identity makes $F_\perp$ orthogonal to $x$. The first and
third inertia constraints put the centered velocity in the subspace
orthogonal to both vectors. Let $\Pi$ be the orthogonal projection onto
this subspace of centered velocities, and let $E v=v_3-v_4$.
The adjoint $E^*$ has entries $a/m_3$ and $-a/m_4$ at bodies 3 and 4
when applied to a vector $a\in\mathbb R^2$, with zero entries elsewhere.
Thus $EE^*=\beta\,\mathrm{Id}_2$ with $\beta=m_3^{-1}+m_4^{-1}$, so
\[
 Q=E\Pi E^*=\beta\,\mathrm{Id}_2-\frac{e_xe_x^{\mathsf T}}{I}
      -\frac{(A+Ue_x/I)(A+Ue_x/I)^{\mathsf T}}{H_\perp}.
\]
The upper bound on $|E v|^2$ at $\|v\|_m^2=U$ is
$U\lambda_{\max}(Q)$, the squared operator norm of $E\Pi$ times $U$.
The rate equation $B=0$ requires $|E v|^2=-A_x$. Consequently
\[
 0<-A_x\le U\lambda_{\max}(Q)
\]
is necessary at the rate extremum. For an explicit equal-mass box,
start at $z_1=(1/5,3/10)$ and $z_2=(4/5,-1/5)$. Vary the four
coordinates independently by at most $10^{-4}$. The script
\path{diameter_velocity.py} proves positive definiteness of
$(-A_x/U)\,\mathrm{Id}_2-Q$ throughout this box by its leading
principal minor and determinant. The box satisfies
$0<-A_x/U<\beta$, so the unprojected relative speed bound alone
allows it. The linear rate comparison test below also allows this
reference pair throughout the box.

\paragraph{A position-only bound from comparing pair rates.}
For any affine dependence $\Delta$, the identity
$\sum_{i<j}\Delta_i\Delta_j P_{ij}=0$ follows by expansion, using
$\sum_i\Delta_i=0$ and $\sum_i\Delta_i z_i=0$. The first and third
inertia constraints also give
$\sum_{i<j}m_i m_j P_{ij}=0$ and
$\sum_{i<j}m_i m_j |z_i-z_j|^{-3}P_{ij}=0$.
For any real $\mu,\nu$ define the residuals
\[
 \varepsilon_{ij}=m_i m_j\bigl(|z_i-z_j|^{-3}-\mu\bigr)
                     -\nu\Delta_i\Delta_j .
\]
Then $\sum_{i<j}\varepsilon_{ij}P_{ij}=0$. If $P_{34}=\sigma>0$
and $|P_{ij}|\le\sigma$ for every pair, division by $\sigma$
gives the necessary inequality
\[
 |\varepsilon_{34}|\le\sum_{\{i,j\}\ne\{3,4\},\, i<j}|\varepsilon_{ij}|.
\]
At a noncollinear, noncentral, equal-mass rank-one shape, choose
the two multipliers of the rank-one equations. With unit masses
they give zero residual on the five other edges and a nonzero
residual on the reference edge. Thus the strict reverse inequality
also holds in a neighborhood of the shape, by choosing $\Delta$
continuously there. The file \path{diameter_rank_one.py} proves
$|\varepsilon_{34}|>4$ and $\sum_{ij\ne34}|\varepsilon_{ij}|<10^{-3}$
throughout the enclosure of the asymmetric arc above. It computes
the affine dependence from the signed triangle areas and the
multipliers from edges 12 and 13. This excludes the reference pair
throughout that enclosure using the linear rate conditions alone.

At a noncollinear shape the linear rate comparison test can be solved
exactly in positions. The linear map from centered velocities to the
six rates has rank five. To see this, put the centered positions and
velocities in $2\times4$ matrices $X,V$. Vanishing pair rates imply
$X^{\mathsf T}V+V^{\mathsf T}X=0$ by double centering with the mass
weights. If $Xa=0$,
this implies $X^{\mathsf T}Va=0$ and hence $Va=0$ by rank two of $X$.
It follows that $V=\Omega X$ with $\Omega$ skew, so the kernel consists
of common rotations. Thus the single affine identity is sufficient
for a rate vector to come from a velocity. Put
\[
 c_{ij}=\bigl(m_i m_j,\ m_i m_j |z_i-z_j|^{-3},\
                  \Delta_i\Delta_j\bigr)^{\mathsf T}.
\]
After fixing $P_{34}=1$, the linear conditions hold for some velocity
if and only if $-c_{34}$ belongs to the convex polytope
$\sum_{ij\ne34}[-c_{ij},c_{ij}]$ of allowable sums.

If the five retained columns span three dimensions, membership
requires at most ten determinant inequalities. In a supporting
plane with normal $a$, a contributing segment is free precisely
when $a\cdot c_{ij}=0$; the other segments contribute endpoints.
Thus each facet normal is perpendicular to two independent
retained columns $c_p,c_q$. In these directions the supporting
plane inequalities are
\[
 |\det(c_p,c_q,c_{34})|
    \le \sum_{ij\ne34} |\det(c_p,c_q,c_{ij})|.
\]
Together they are sufficient since they include all facets.
The verifier checks that the five retained columns span three
dimensions and all ten inequalities hold strictly in the explicit
box where the projected speed bound fails.

\paragraph{Full velocity exclusions around two high-order witnesses.}
Use two of the five retained pair rates as the two affine velocity
coordinates. The comparison inequalities restrict them to $[-1,1]^2$
after setting $P_{34}=1$. At a nonzero three-column pivot of the
linear comparison equations, the other three rates are affine
functions of those coordinates. With $w=v+\gamma Jz$,
$v_3=e_x$ and $v_4=0$, the axial velocity is
$v_{i,x}=P_{i4}-P_{i3}-z_{i,x}+1$. If both off-reference bodies
are off the reference line, the transverse velocities follow
from $P_{i4}=z_i\cdot v_i$. If one is on the line, the other
body's transverse velocity follows from the same equation,
and $P_{12}$ gives their transverse difference since
$z_{1,y}-z_{2,y}\ne0$. This covers every noncollinear shape
of the regular rate chart.

The file \path{pair_rate_velocity.py} implements this chart with
interval arithmetic. It excludes every velocity for either equal-mass
witness shape of Section~\ref{sec:high-order-witnesses} and all shapes
obtained by varying the four free position coordinates by at most
$10^{-8}$ about its rational box center. The calculation tries all
six choices of reference pair, using order six in each chart. It
bisects the free-rate square, encloses both roots of the fourth
derivative spin quadratic, and checks the reference acceleration,
jerk and remaining inertia conditions. For a homogeneous velocity
$w$, the reference half-jerk is $K/U$ times
\[
 3(w_3-w_4)\cdot A+e_x\cdot D(F_3-F_4)[w],
\]
so its sign is tested by a linear form in the chart. The verifier
checks the rate lift and all derivative formulas against the
independent Cartesian recurrence in each of the twelve charts.
The exclusions cover all velocities at the selected extremum,
including velocities other than the two recorded witnesses.

\paragraph{Restrictions when several rates attain the maximum.}
Write $r_{ij}=|z_i-z_j|$, $B_{ij}=\mathcal D P_{ij}+\sigma P_{ij}/2$
and $C_{ij}=\mathcal D B_{ij}-\sigma B_{ij}$. The physical acceleration
and jerk of the squared distance are $2\rho^{-1}B_{ij}$ and
$2\rho^{-5/2}C_{ij}$. At the selected orbit extremum every pair
with $|P_{ij}|=\sigma$ also attains its extremum. Each such pair
satisfies $B_{ij}=0$ and $P_{ij}C_{ij}\le0$. The exporter
\path{normalized_flow.py} gives all these derivatives and checks
them against independent Cartesian Taylor data for all six pairs.

The second and fourth inertia constraints give
\[
 \sum_{i<j}m_i m_j B_{ij}=0,\qquad
 \sum_{i<j}m_i m_j r_{ij}^{-3}B_{ij}
      =3\sum_{i<j}m_i m_j r_{ij}^{-5}P_{ij}^2>0.
\]
The first relation follows from the pair formula for $I$ and the
second from differentiating the positive potential twice. At least
two accelerations $B_{ij}$ must therefore be nonzero, so at most
four pairs can tie. With four ties the remaining two distances
must differ. The shorter one has positive $B_{ij}$, and the
longer one has negative $B_{ij}$, by the two displayed relations.

If the rate comparison bound for $\varepsilon_{ij}$ above is
saturated, every retained edge with $\varepsilon_{ij}\ne0$ must
tie, by equality in the triangle bound. Thus
$\sum_{i<j}\varepsilon_{ij}B_{ij}=0$. The affine identity for
accelerations is
\[
 \sum_{i<j}\Delta_i\Delta_j B_{ij}
       =-\left|\sum_i\Delta_i w_i\right|^2 .
\]
Indeed $B_{ij}=|w_i-w_j|^2+(z_i-z_j)\cdot(F_i-F_j)$, and
the force term cancels by $\sum_i\Delta_i z_i=0$ and
$\sum_i\Delta_i=0$. The two inertia identities therefore give
\[
 -\nu\left|\sum_i\Delta_i w_i\right|^2
       =3\sum_{i<j}m_i m_j r_{ij}^{-5}P_{ij}^2>0 .
\]
Hence saturation needs a negative $\nu$ and nonzero affine velocity
$\sum_i\Delta_i w_i$. In particular the rate comparison inequality
is strict whenever the multiplier $\nu$ is nonnegative.

\paragraph{Exclusion of all symmetric collinear shapes at the rate extremum.}
For four unit masses write the positions along the line as
$(-1,-s,s,1)$, $0<s<1$. At a noncentral shape the position and force
rows span the centered axial subspace odd under label reversal.
Thus the first and third inertia conditions force the axial
velocities to have the form $(c,-c,-c,c)$. A positive maximum
absolute pair rate requires $c\ne0$. The fastest pairs are exactly
$13$ and $24$, with opposite rates of equal magnitude. Their
axial speeds have equal squares and their force contributions
to the squared-distance acceleration agree.

Write the transverse velocities as $(d+p,-d+q,-d-q,d-p)$.
The two tied acceleration equations force
$(2d+p+q)^2=(-2d+p+q)^2$, hence $d(p+q)=0$. Put
\[
 \alpha(s)=\frac{(1+s)(1+s^{-2})/4+2/(1+s)}{U},
\]
where $U$ is the potential of these positions. The numerator
is the negative force contraction with the reference separation
for either of the tied pairs. In homogeneous velocities the common
acceleration equation equates the squared relative velocity to
$\alpha K$, where $K$ is the squared centered velocity. Let $G_n$
denote the potential Taylor coefficient of order $n$ using
effective gravity $K/U$. At physical velocities these are the
inertia conditions of order $n+2$, by the Lagrange--Jacobi identity.

When $d=0$, put $r=p+q$, $t=p-q$. The acceleration equation is
$(1-\alpha)(4c^2+r^2)-\alpha t^2=0$. The reflection across the
vertical axis with reversed labels and time reversal leaves
this state invariant. The odd potential coefficients vanish.
For $\alpha<1$, the acceleration equation gives
$4(1-\alpha)c^2=\alpha t^2-(1-\alpha)r^2$ and $t\ne0$.
Substituting for $c^2$ in $G_2,G_4,G_6$ gives binary forms in
$r,t$ of degrees two, four and six, with coefficients rational
in $s$. The file \path{symmetric_collinear_rate.py} reconstructs
them and clears denominators, whose only roots in $0<s<1$ occur
at $\alpha=1$. With $t=1$, the two resultants of the quadratic
against the quartic and sextic have degrees 98 and 146 in $s$.
Their greatest common divisor, up to a constant, is
\[
 s^8(s-1)^6(s+1)^8
 \bigl(s^4-2s^3+8s^2+2s-1\bigr)^4
 \bigl(s^7+6s^5-s^4+25s^3+2s^2-1\bigr)^2 .
\]
The quartic vanishes at $\alpha=1$, and the last factor
is the central-configuration equation from
Section~\ref{sec:equal-central}. Thus this branch has no
noncentral solution for $\alpha<1$ through inertia order eight.

When $p+q=0$, use $r=d$, $t=p$. The acceleration equation is
$(1-\alpha)(c^2+r^2)-\alpha t^2=0$. The exact cubic coefficient
is $G_3=-48crt/(1-s)^4$. For $\alpha<1$ the acceleration
equation and $c\ne0$ force $t\ne0$, so $G_3=0$ gives $r=0$
and returns to the $d=0$ branch. In either branch $\alpha>1$
is impossible from the acceleration equation. At $\alpha=1$
one has $t=0$ in both branches. The verifier isolates the
single quartic root in $0<s<1$. On $t=0$, write
$G_2=a_2 c^2+b_2 r^2$ and
$G_4=a_4 c^4+b_4 c^2r^2+c_4 r^4$. Exact polynomial sign tests
on the isolating interval give $b_2\ne0$ and
$a_4 b_2^2-b_4 a_2b_2+c_4 a_2^2>0$ for both branches.
After solving $G_2=0$, this makes $G_4$ positive for $c\ne0$.
The central shape is excluded separately by its pointwise
rigidity theorem. This completes the entire symmetric collinear
stratum for the rate-extremum selection.

\paragraph{A smaller determinant for general collinear shapes.}
At any noncentral collinear geometry, the first and third inertia
tests leave one axial velocity parameter $c$ and three transverse
parameters $y$. A positive reference rate requires $c\ne0$.
Reflection in the line negates $y$ and preserves the four forms
of degrees $2,2,3,4$ used above. The cubic is therefore divisible
by $c$. After dividing it by $c$, all four forms are even in $c$.

The coefficient of $c^2$ in the fourth inertia form is positive
when the form is taken with its physical sign. At $y=0$, the
velocity is axial, so the pair Hessian contribution to $U''$ is
$2\sum_{i<j}m_i m_j |w_i-w_j|^2/r_{ij}^3$ and the force contribution
is $(K/U)\|F\|_m^2$. Thus one can solve this form for $c^2$ as a
quadratic in $y$. Substitution in the reference acceleration,
the divided cubic and the sixth inertia form gives two conics
and a quartic in the three homogeneous transverse coordinates.
The axial-square formula and $c\ne0$ require $y\ne0$.

At the ordered collinear base $(0,1,3,7)$ with equal masses,
\path{pair_rate_generic.py} verifies full row rank of a degree-six
matrix with 28 rows and 36 columns separately for each reference
pair. In pair order $12,13,14,23,24,34$, the six selected minors
are $27,45,11,46,19,35$ modulo 101. Their continuation uses rational
coefficients in the two gap ratios on the connected ordered
collinear chart. For each pair the selected minors and the cleared
velocity pivots therefore exclude the corresponding rate extremum
off a proper algebraic set. Taking the union of all six exceptional
sets still gives a proper algebraic subset of the collinear chart.
The symmetric collinear proof above covers that full family,
including its exceptional points for these smaller matrices.
The same determinant exclusions on an open dense collinear set
hold for mass vectors sufficiently close to equality, by
nonvanishing at the fixed base for all six pairs.

\paragraph{Exclusion when two consecutive collinear gaps agree.}
For equal masses, every ordered collinear shape with two
consecutive equal gaps can be written as $(0,1,2,2+s)$ with $s>0$,
up to a similarity and reversal of the order. The script
\path{equispaced_collinear_rate.py} excludes every velocity
through inertia order seven at the rate extremum on this family.
It uses all six possible reference pairs, so the conclusion
also covers changes of the maximizing pair along the family.

The axial velocity direction is the cofactor vector of the
three rows of total axial momentum, axial position and
axial force. After clearing distance denominators its entries
have constant polynomial greatest common divisor, so this
direction is nonzero for every $s>0$. Use one axial parameter
$c$ and three centered transverse parameters. As above, the
positive reference rate requires $c\ne0$, and the coefficient
of $c^2$ in the fourth inertia form is positive. Use the form
to eliminate $c^2$ and divide the two odd forms by $c$. The
reference acceleration and inertia orders five, six and seven
then give transverse forms of degrees $2,2,4,4$. Denominators
are supported on the distance factors $s,s+1,s+2$, the potential
numerator and the positive axial coefficient numerator.
They are nonzero on the whole positive interval.

For each reference pair, form the degree-five multiplication
matrix of size 21 by 26. A common nonzero transverse solution
forces every 21-row minor to vanish. One selected integer
minor for each pair is reconstructed by exact interpolation,
using the sum of the column degrees as a determinant degree
bound. The six degrees of the reconstructed determinants
are $797,797,810,797,797,810$ in pair order $12,13,14,23,24,34$.
After removing factors supported on the known nonzero
denominators, two irreducible factors remain for each pair.

For each remaining factor $f(s)$ the verifier takes a prime
and a residue root of $f$ and checks full row rank of the
degree-six multiplication matrix of size 28 by 42 there.
The rank check proves that the selected degree-six minor
is not divisible by $f$ over the rationals. Indeed, after
clearing rational scalars that are units at the chosen prime,
Gauss's lemma would transport any divisibility by the primitive
$f$ to the residue field. Since $f$ is irreducible, this
minor is nonzero at every characteristic-zero root of $f$.
This excludes every remaining determinant root for positive
$s$ and completes the family. Together with the symmetric
collinear result, this excludes every collinear shape with a repeated
gap length between consecutive bodies at the rate extremum.

\paragraph{Uniform regularity for the equal-mass selection.}
Normalize to unit inertia and consider the set of states on all
hypothetical nonrigid constant-inertia trajectories. It is bounded
and uniformly separated from collisions by
Section~\ref{sec:resonant-binary-limit}. It is also closed. At a
limit state all the inertia derivatives still vanish, so analyticity
gives constant inertia. The gap in Section~\ref{sec:angular-gap}
keeps the limiting angular momentum strictly below the rigid
value. Thus, if nonempty, this set is compact and invariant.

On this set the function
\[
 (q,v)\ \longmapsto\
 \max_{\substack{|t|\le1\\i<j}}\left|\frac{d}{dt}|q_i(t)-q_j(t)|^2\right|
\]
is continuous by continuous dependence of the flow. It is positive
at every state since constant distances on a time interval force a
relative equilibrium. Therefore it has a positive uniform lower
bound. The selected maximum over an orbit closure is at least this
large. All separations are bounded above and below at unit inertia,
so the corresponding normalized $\sigma$ is bounded uniformly away
from zero. The normalized two-row minors are continuous in phase
space. The sum of their squares is positive on the compact set of
candidate states and reference pairs with $\sigma$ above that lower
bound, by the rank argument for any state with nonzero $\sigma$.
It too is bounded uniformly away from zero. Thus the equal-mass
selection admits a finite collection of regular velocity charts
with controlled divisions by $\sigma$ and a rank-two pivot. These
compactness bounds are qualitative.

The selected states themselves, with a fixed reference pair, form
a closed subset of the compact candidate phase space. Indeed their
all-time pair-rate bound is an intersection of closed inequalities,
one for each time and pair, by continuous dependence of the complete
flow. The symmetric collinear exclusion therefore separates the
selected shapes uniformly from that closed geometric stratum at
unit inertia.

\paragraph{A weighted selection away from all spatial symmetries.}
One can retain the fastest-pair comparisons and require a
noncollinear, asymmetric shape at the selection. Let $J=MI$ in
physical coordinates. Let $a_0$ be the sum of the four squared
triangle determinants and let $a_1,\ldots,a_{13}$ be the
sums of squared distance differences for the prime-order
permutations of Section~\ref{sec:gram-flow}. Each $a_j$ is
homogeneous of degree four in positions. At a shape with all
$a_j>0$, set
\[
 d=1+\epsilon J^2\sum_{j=0}^{13}a_j^{-1},
 \qquad W=d^{-1},\qquad \epsilon=103/2^{20}.
\]
Extend $W$ by zero where any $a_j=0$. This is a continuous,
scale-invariant weight. Indeed $W\le a_j/(\epsilon J^2)$ in
the positive domain for every $j$. The collection of factors
is preserved by relabeling, so the same weight applies to every
reference pair.

For a hypothetical nonrigid equal-mass orbit, maximize the absolute
value of $W(q)(|q_i-q_j|^2)'/2$ over its compact closure and the six
pairs. This maximum is positive. By
Section~\ref{sec:persistent-symmetry} there is an interval with
asymmetric, noncollinear shape, and constancy of every distance
on that interval would force a relative equilibrium.
At the selected point $W>0$, so the shape is asymmetric and
noncollinear. Choose the positive sign and label the reference
pair $3,4$. The same-time pair comparisons are still
$|P_{ij}|\le\sigma$. The instantaneous rank-two argument still
applies since $\sigma>0$.

In the unit-distance chart evaluate $d$ using the normalized
shape, so that $J$ in its formula is the scaled inertia. With
$B_{ij}$ as above, define
\[
 L_{ij}=d B_{ij}-P_{ij}\mathcal D d .
\]
The physical derivative of the signed weighted rate is
$\rho^{-1}L_{ij}/d^2$. At the selected point $L_{34}=0$,
and for every tied pair $L_{ij}=0$ and
$P_{ij}\mathcal D L_{ij}\le0$. The latter follows by
differentiating at the zero of $L_{ij}$, where the derivative
of the scaling factor drops out. At fixed geometry the weighted
stationarity condition is still a homogeneous quadratic in the
velocity after the kinetic substitution, since $\mathcal D d$
is linear in velocity.

The restrictions on ties extend to this weight. Put
$\widehat B_{ij}=L_{ij}/d=B_{ij}-P_{ij}\mathcal Dd/d$.
Replacing $B$ by $\widehat B$ in the two inertia sums and the
affine acceleration identity leaves their right hand sides
unchanged. This follows from the first and third inertia
equations and the affine identity for $P$. At a tied pair
$\widehat B_{ij}=0$. Thus at most four pairs can tie. With
four ties, the shorter of the two untied distances has
positive $\widehat B$ and the longer has negative
$\widehat B$. Saturation of the affine rate comparison again
requires a negative affine-dependence multiplier.

The order-six determinant also works for this selection.
At the rational asymmetric cocircular base of
Section~\ref{sec:gram-flow}, the same 165 by 259 matrix with
$L_{34}$ in place of $B_{34}$ has selected minors $75$ and $29$
modulo 103, for equal masses and masses $(1,2,3,4)$ respectively.
The file \path{pair_rate_generic.py} verifies these ranks using
the exact shape factors and Cartesian jets. To continue the
minor on the shape chart, multiply the weighted form by a
fixed power of the product of the fourteen factors to clear its
denominators. The resulting analytic minor has a nonzero
base value. Thus the weighted selection retains the open dense
order-six exclusion on the positive domain, with an exceptional
analytic locus still to be analyzed. For the exact polynomial
search, the option \texttt{--weighted-rate} of
\path{normalized_flow.py} uses fourteen reciprocals of the
shape factors as auxiliary variables. Their defining equations
are invariant under $\mathcal D(a_j^{-1})=-a_j^{-2}\mathcal D a_j$.

On the compact equal-mass candidate set, the maximum absolute
weighted pair rate over $[-1,1]$ is positive for
the same analyticity reason, and continuous in its initial state.
It therefore has a positive uniform lower bound. Ordinary rates
are uniformly bounded above, so $W$ at the selection is bounded
below. Consequently every $a_j$ there is bounded away from
zero at unit inertia. This gives uniform separation from the
collinear and symmetric sets for the weighted selection.
There is also a uniformly regular two-rate chart. The six
columns $c_{ij}$ span three dimensions since $I'$ and $U'$
are independent on the noncollinear velocity space modulo the
affine rate identity. The reference column lies in the span of
the other five by the rate equations and $\sigma>0$. Thus some
retained three-column minor is nonzero at every selected state.
The weighted selected states form a compact set by the same
all-time comparison argument as for the unweighted selection.
The sum of the squared retained minors has a positive lower
bound there. This gives finitely many interval charts with
two rates in $[-1,1]$ and the spin quadratic.

\paragraph{Exact spin elimination at the selected rate extremum.}
Use three homogeneous shape-velocity coordinates, one of
which is the reference rate $\sigma$, and the common spin
$\omega$. Write the homogeneous fourth inertia equation
as
\[
 H=h_2\omega^2+h_1\omega+h_0,\qquad h_2>0 .
\]
The stationarity equation and the fifth and sixth inertia
equations have degrees two, three and four. Reduce them
modulo $H$ in $\omega$, giving $p_j\omega+q_j$ for
$j=2,3,4$, where $p_j,q_j$ have degrees $j-1,j$ in the
shape-velocity coordinates. A common spin requires the six
equations
\[
 p_i q_j-p_j q_i=0\quad(2\le i<j\le4),\qquad
 h_2 q_j^2-h_1p_jq_j+h_0p_j^2=0\quad(2\le j\le4).
\]
If some $p_j\ne0$, these equations give the unique common
spin $-q_j/p_j$. If all $p_j=0$, they force every $q_j=0$,
and a real spin exists precisely when $h_1^2-4h_2 h_0\ge0$.
In this case both real roots can be tested in the remaining
inequalities. After setting $\sigma=1$ the six equalities
involve only the two bounded rate coordinates.

The degree-eight multiplication matrix for these forms has
45 rows and 53 columns. The file \path{rate_spin_projection.py}
checks full row rank at the unweighted equal-mass skew base
and at the weighted cocircular base for equal masses and
masses $(1,2,3,4)$. The selected minors are $87$ modulo 101
and $45,9$ modulo 103, respectively. The interval search in
\path{pair_rate_velocity.py} also uses the six projected
equations before lifting the spin. It excludes all six
reference pairs for the weighted selection throughout the
asymmetric equal-mass witness shape box of radius $10^{-8}$
through order six.

\paragraph{Geometry of the linear spin coefficient.}
Take centered positions $x$, write $\mathcal J$ for planar
rotation by a right angle, and use the mass inner product.
Decompose the homogeneous velocity as $w=\omega\mathcal J x+u$,
with $u$ orthogonal to $x,\mathcal J x,F_\perp$. Write
$R=E^*e_x$ for the reference axial vector, where
$Ew=w_3-w_4$, and let $R_\perp$ be its orthogonal projection
onto
\[
 \operatorname{span}\{x,\mathcal J x,F_\perp,\mathcal J F_\perp\}^{\perp}.
\]
Use the normalization $H=U''$ with the kinetic substitution.
Subtract the multiple of $H$ that cancels $\omega^2$ in
$L_{34}/d$. The coefficient of $\omega$ in this remainder is
\[
 2\langle \mathcal J R_\perp,u\rangle_m .
\]
Indeed the normalized stationarity equation has the same
spin terms as the reference acceleration since the pair rate
and $\mathcal Dd$ are invariant under common spin. Its
quadratic and linear coefficients are $1+IA_x/U$ and
$2\langle \mathcal J R,u\rangle_m$.
For $H$ the coefficients are $(I/U)H_\perp$ and
$2\langle\mathcal J F_\perp,u\rangle_m$, since
$DF[\mathcal J x]=\mathcal J F$. The ratio of the quadratic
coefficients is $(A_x+U/I)/H_\perp$. This is the coefficient
of $\mathcal J F_\perp$ in the projection of $\mathcal J R$
onto the four-dimensional span, since
$\langle R,F_\perp\rangle_m=A_x+U/I$. The other three
directions are orthogonal to $u$. That span is invariant
under $\mathcal J$, giving the stated formula.

If $R_\perp\ne0$, the zero-linear-coefficient branch of the
stationarity remainder is at most an affine line in the
two rate coordinates. If $R_\perp=0$, the remainder is a
spin-free quadratic. Equivalently in this latter geometry,
the two off-reference bodies satisfy
$F_i=a x_i+b\mathcal J x_i$ for the same $a,b$.
Indeed, identifying $\mathcal J$ with multiplication by $i$,
the two complex spans of $(x,F)$ and $(x,R)$ coincide.
Here $x,F$ are complex linearly independent, since total
torque would make any complex proportionality real and the
shape would be central. The vector $R$ is supported only on
the reference pair and cannot be proportional to $x$ because
the other two bodies are distinct.
The six elimination equations cover both geometries.

\paragraph{A position-only quadratic test through order four.}
On the linear velocity space given by the first and third inertia
equations, let $G$ be the homogeneous second Taylor coefficient
of the potential. At a weighted selection with reference pair
$ij$, both $G$ and $L_{ij}$ must vanish. If $G+\lambda L_{ij}$
is positive definite for some real $\lambda$, the reference
pair is excluded through order four. This uses only the shape.
The coefficients are given by the pair Hessian of the potential
and the weighted stationarity formula, without higher jets.

For example, this test applies near a shape where $G$ is positive
semidefinite and $L_{ij}$ is definite on its null space for each
pair. Choose the sign of $\lambda$ to make the null-space block
positive and take its magnitude small. The positive block of
$G$ remains positive, and the Schur complement correction to the
null-space block is quadratic in $\lambda$, whereas the positive
term there is linear. Thus one choice of $\lambda$ per pair works
on an open shape neighborhood, including shapes where $G$ is
indefinite if the neighborhood meets that set.

The file \path{weighted_quadratic_pencil.py} verifies an explicit
equal-mass box of radius $10^{-6}$ about the rational decimal
coordinates
\[
 z_1=(0.7509457,1.0459463),\qquad
 z_2=(-0.5234703,0.6048503),\quad z_3=e_x,\quad z_4=0 .
\]
The multipliers in pair order $12,13,14,23,24,34$ are
\[
 (-58/177,\ 26/159,\ 131/174,\ -203/171,\ 16/89,\ -35/146).
\]
All six pencils have strictly positive symmetric elimination
pivots on the whole box. The verifier also checks a direction
with positive reference rate where $G<0$ throughout the box.
Adding common spin preserves the six rates and makes $G$
positive for sufficiently large spin, so a zero of $G$ alone
is available with changing shape and a fastest-pair comparison.
The positive pencils exclude every velocity at the weighted
selection throughout this box.

\section{Selecting by the rate of affine dependence}
\label{sec:affine-rate}

The fixed-affine-dependence theorem gives a second orbit selection for
equal masses. Let $n_i$ be the alternating signed determinant of the
triangle opposite body $i$, with a common sign convention. Then
$\sum_i n_i=0$, $\sum_i n_i q_i=0$, and $A=\sum_i n_i^2=a_0$ is positive
at every noncollinear shape. Set $k_i=n_i^2/A$. The four numbers are
scale-invariant, and their sum is one. If they are all constant on an
open noncollinear interval, continuity fixes the normalized signed
vector $n/\sqrt A$ there. Section~\ref{sec:affine-dependence} then
forces a relative equilibrium.

Use the same asymmetry weight $W=1/d$ as for the pair rate. Each
score $W\dot k_i$ extends continuously by zero to collinear and
symmetric states. Indeed $|\dot k_i|\le4\|\dot n\|/\sqrt A$ and
$W\le A/(\epsilon J^2)$, so its product with $W$ tends to zero
near collinearity for bounded states of positive inertia. At other
symmetric states the rate is regular and $W$ tends to zero.
On every hypothetical nonrigid equal-mass orbit some score is
nonzero in every open time interval, since such an interval contains
an asymmetric noncollinear subinterval and the dependence varies
there. Maximizing the absolute scores over the compact orbit closure
and the four labels therefore gives an asymmetric noncollinear point
with at least one nonzero score. At every maximizing label its signed
score has zero first derivative and its squared score has nonpositive
second derivative. The maximum over each time interval $[-1,1]$ is
positive and continuous in the initial state. On the compact invariant
candidate set it has a positive uniform lower bound. This gives
uniform separation of the selected states from the zeros of $W$.

The rate $\dot k_i$ is a linear velocity form at fixed shape and is
independent of the $I'$ and $U'$ rows at a selected point, because it
is nonzero on the selected velocity. The total rank is three since
the equal-mass central configurations are already excluded. Fixing
this rate and the first and third inertia equations gives a regular
affine velocity chart with two shape rates and a common spin.
All three rows annihilate the common spin. Their squared minors
have a positive uniform sum at selected states by compactness.

For exact algebra set $N_i=n_i^2$ and $H_i=A\dot N_i-N_i\dot A$.
The score is $H_i/(d A^2)$ and the stationarity condition is
\[
 d A^2 (A\ddot N_i-N_i\ddot A)-H_i(d A^2)'=0 .
\]
At fixed shape this is quadratic homogeneous in velocity after
homogenizing the acceleration by the kinetic substitution from
Section~\ref{sec:diameter-condition}. The exact calculation takes
the first two physical time derivatives of the triangle determinants
and combines this form with the homogeneous inertia equations of
orders four, five, and six. A selected orbit must pass all those
conditions with nonzero velocity.

At the rational asymmetric cocircular base of
Section~\ref{sec:gram-flow}, the degree-eight multiplication matrix
has 165 rows and 259 columns for each label. For equal masses the
selected maximal minors are $71,30,93,58$ modulo 103 in label order.
At masses $(1,2,3,4)$ they are $67,44,51,46$. The file
\path{affine_rate_generic.py} checks all eight full ranks. Continuing
the minors with the cleared linear kernel and weight denominators
gives an open dense order-six exclusion for affine-rate stationary
states in the equal-mass shape space and in the joint space of shapes
and positive masses. In the joint space this is a statement about
the stationary states wherever the asymmetry weight is positive.
For equal masses every nonrigid orbit has a selected state and must
meet the resulting exceptional analytic locus there.

\section{Certified states passing high-order inertia tests}
\label{sec:high-order-witnesses}

There are real initial conditions with changing mutual distances and
many vanishing inertia derivatives. The following three examples are
in the unit-distance chart. The two asymmetric examples have six
distinct mutual distances. In the middle example the reflection in
the horizontal axis interchanges bodies 1 and 2, fixes bodies 3 and 4,
and negates the velocity after the same interchange. By uniqueness,
reflection with time reversal preserves the trajectory through that
state. Its inertia is even in time.
\[
\begin{array}{lcc}
\hline
\text{Masses and geometry} & \text{Last consecutive zero order} &
  \text{Sign at next order}\\
\hline
\text{Equal, asymmetric} & 10 & +\\
\text{Equal, reflection with time reversal} & 11 & +\\
\text{Unequal, asymmetric} & 13 & -\\
\hline
\end{array}
\]
For the third example, set \(m_4=1\). The three masses solved together
with the phase coordinates are near \((0.862017,0.731492,1.191994)\).
The exact box centers are the rational decimals embedded in the
verifier \path{inertia_jet_witness.py}.

The verification uses Taylor coefficients of \(MI\) and the Newtonian
pair forces. Each nonreversing example has one equation per variable.
In the reversing case five even derivative equations are solved in five
variables. Let \(B\) be the input box of radius \(r=10^{-11}\) in the
maximum norm centered at \(c\), let \(G\) denote the selected Taylor
coefficients, and choose a constant approximate inverse \(C\) of
\(DG(c)\). Arb enclosures verify
\[
 \sup_{x\in B}\|1-CDG(x)\|_\infty<\tfrac14,
 \qquad \|CG(c)\|_\infty/r<\tfrac14.
\]
Thus \(x\mapsto x-CG(x)\) is a contraction mapping the box into its
interior. The derivative bound makes \(C\) invertible, so its unique
fixed point is an exact zero of \(G\). The same box certifies positive
masses, noncollinearity, a changing mutual distance and the indicated
sign of the first failed derivative. Both asymmetric examples have
nonzero radial velocity for every longest pair. In the reversing
example the reference pair is strictly longest and has a strict local
maximum of its distance at that instant. The other five squared
distances are below one, the reference pair's radial speed vanishes
identically on the input chart, and the interval for its radial
acceleration is strictly negative.
For all three witnesses, every pair that can have the largest
absolute squared-distance rate has strictly nonzero second
derivative of squared distance. Thus each witness is excluded
by the rate-extremum condition, even if the reference pair is changed.

Consequently a universal pointwise test through order ten fails even
on asymmetric equal-mass states. Through order eleven it fails even
with the displayed local diameter conditions in the equal-mass chart.
Through order thirteen it fails on the joint space of positive masses
and asymmetric shapes. These obstructions concern finite tests at a
single instant.

\paragraph{A fifth-order control for the weighted selection.}
Use the rational shape-box center of the asymmetric equal-mass
example and take the original pair $14$ as reference. After the
linear constraints and the kinetic substitution, solve weighted
stationarity and the fourth and fifth inertia equations for the
two affine rates and the spin. The verifier
\path{weighted_rate_witness.py} gives a contraction on a box of
radius $10^{-11}$ about the decimal velocity center in that file.
The contraction bound is below $6\times10^{-10}$ and the
displacement divided by the box radius is below $6\times10^{-5}$.
It also verifies a uniform contraction in a velocity box of
radius $10^{-5}$ when the four position coordinates vary by at
most $10^{-10}$ about their rational center. Thus every shape in
this smaller box admits an exact velocity satisfying the first
five inertia equations and weighted stationarity.

The reference pair is strictly fastest in absolute rate throughout
the root enclosure. Independent Cartesian Taylor data give a
negative second derivative of its weighted rate at the stationary
point. In detail, let $s_k$ and $d_k$ be the ordinary time Taylor
coefficients of its squared distance and the weight denominator,
respectively. The second derivative of $W s'/2$ at stationarity
has numerator $3d_0s_3-d_2s_1$ and positive denominator $d_0^2$.
This numerator is negative throughout the verified enclosure.
By strictness of the pair comparisons, the reference remains
fastest on a short time interval, so this is a strict local
weighted maximum over the six pairs. The sixth inertia derivative
is positive, and is approximately $25705.19$ at the rational
shape center. The order-six interval exclusion above covers all
velocities in the larger shape box of radius $10^{-8}$. Hence on
the smaller box the local weighted selection conditions admit
velocities through order five, and order six excludes them.

\newpage
\section{Figures}
\begin{center}
\includegraphics[width=\linewidth]{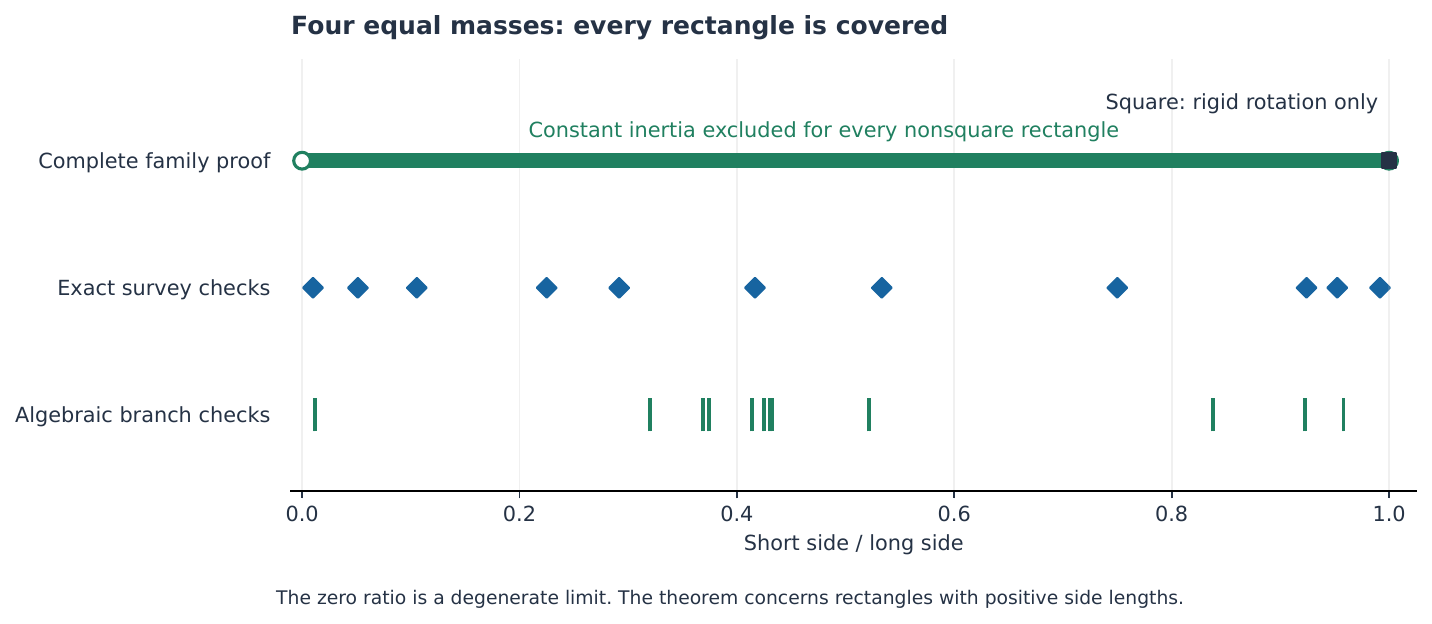}
\end{center}
\noindent\small Figure 1. Exact continuous and isolated exclusions.
The green interval excludes constant inertia at every nonsquare
rectangle; the square admits circular rigid rotation only.\normalsize

\begin{center}
\includegraphics[width=\linewidth]{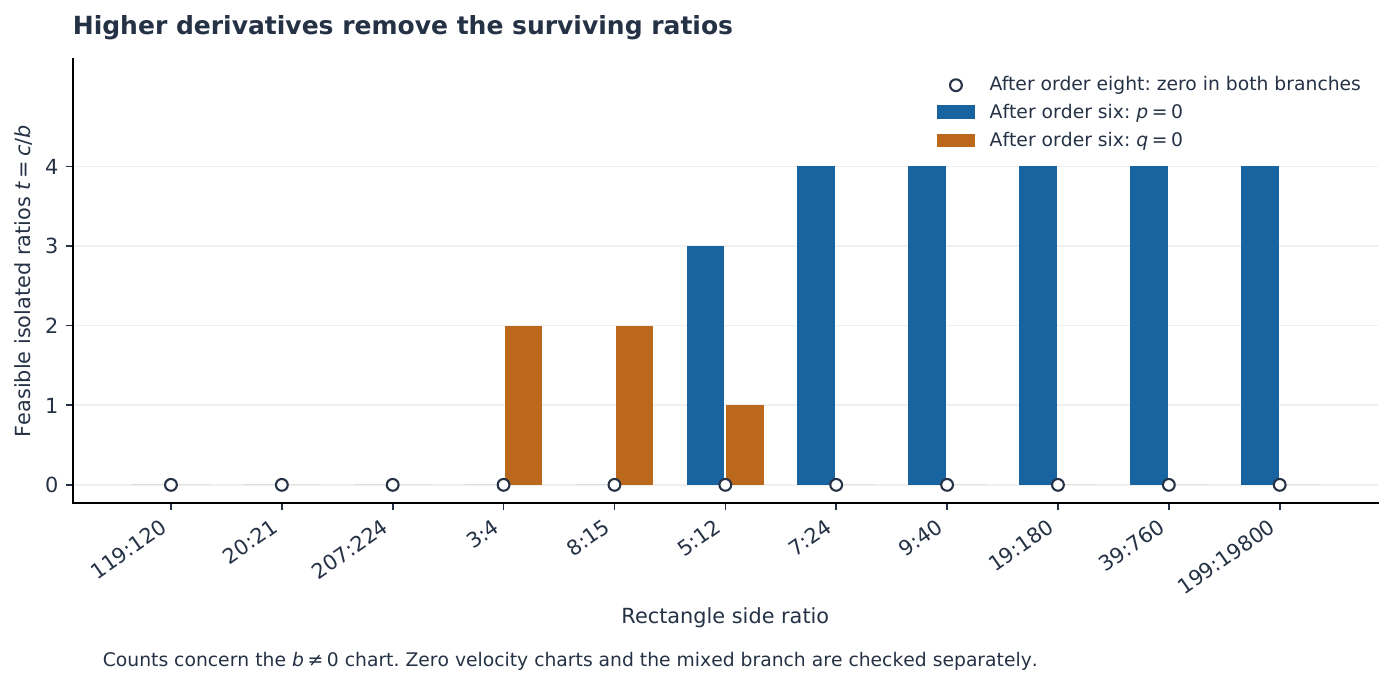}
\end{center}
\noindent\small Figure 2. Feasible isolated velocity ratios in the
surveyed zero mode branches. All are excluded by order eight.
The other velocity cases are checked separately.\normalsize

\newpage
\begin{center}
\includegraphics[width=\linewidth]{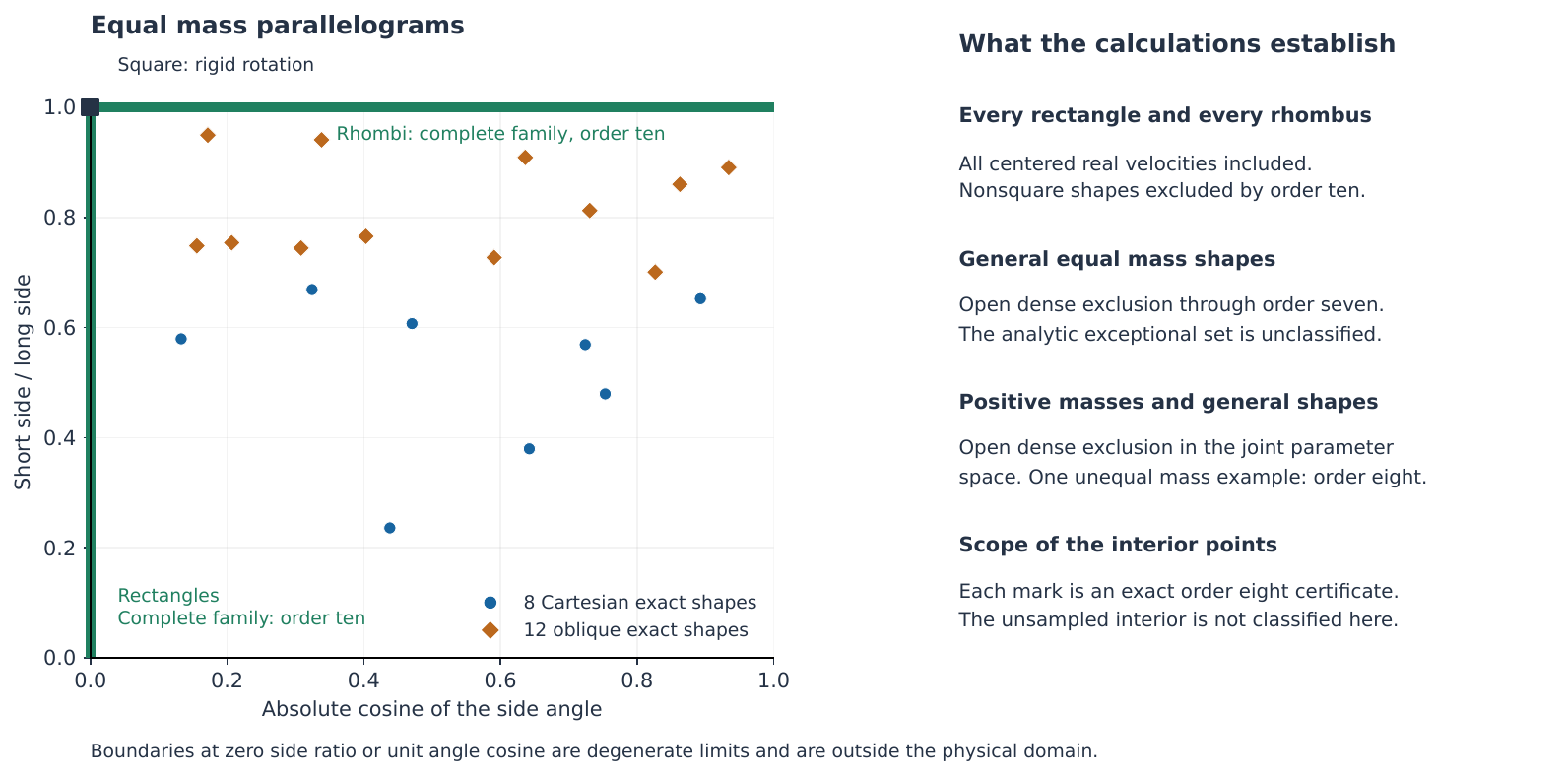}
\end{center}
\noindent\small Figure 3. Scope of the continuation calculations.
The rectangle and rhombus boundaries have complete family exclusions.
Interior marks are exact fixed shape certificates. The generic
analytic conclusion has an unclassified exceptional set, whose
location is not inferred from this sampling.\normalsize

\newpage
\begin{center}
\includegraphics[width=\linewidth]{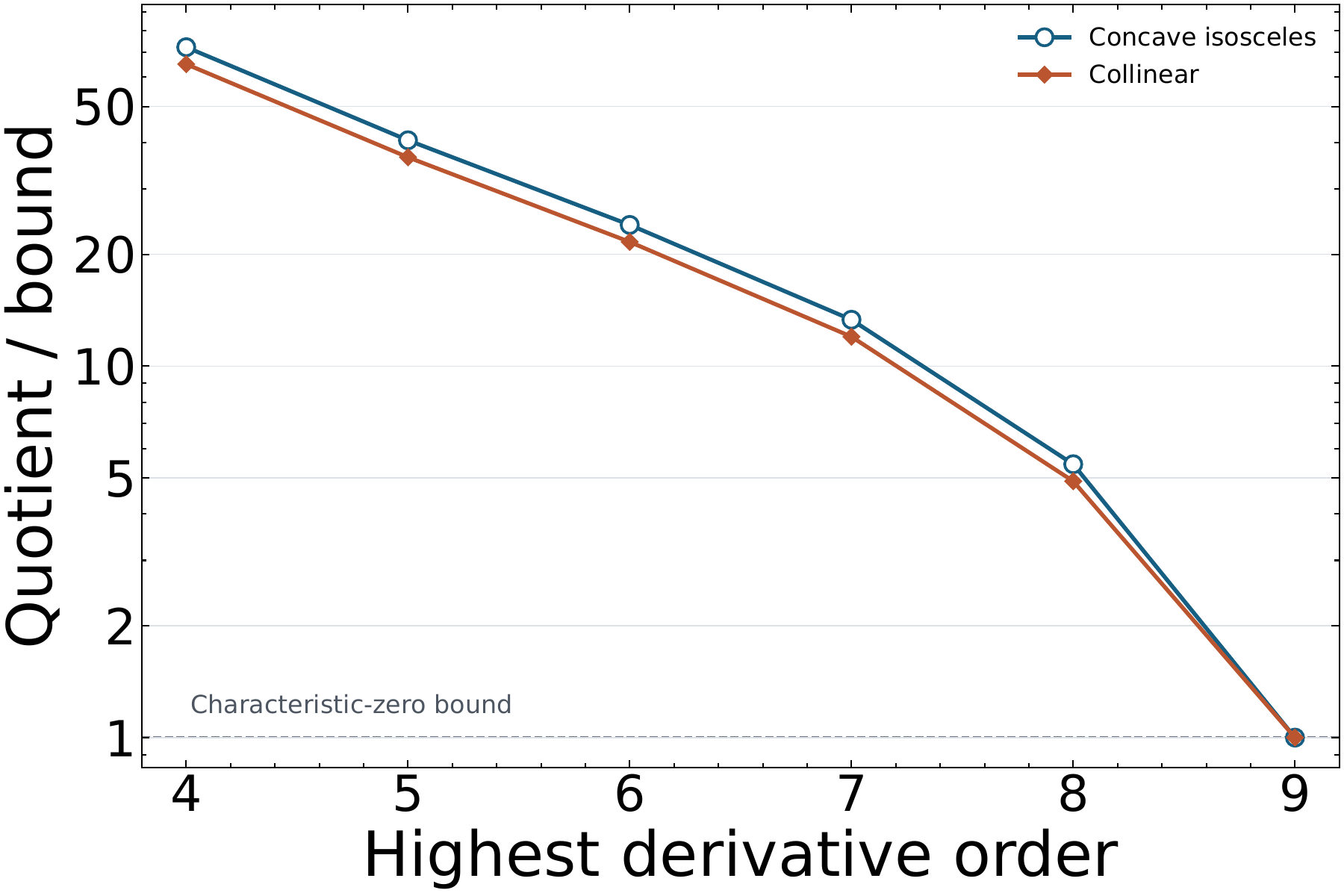}
\end{center}
\noindent\small Figure 4. Degree-11 quotient dimensions for the concave
isosceles and collinear central configurations over \(\mathbb F_{107}\)
and \(\mathbb F_{101}\), respectively. The dimensions are divided by the
proved order-nine characteristic-zero lower bounds of nine and ten.
At order nine both ratios reach one, giving the rank lift in
Section~\ref{sec:equal-central}.\normalsize

\newpage
\begin{center}
\includegraphics[width=\linewidth]{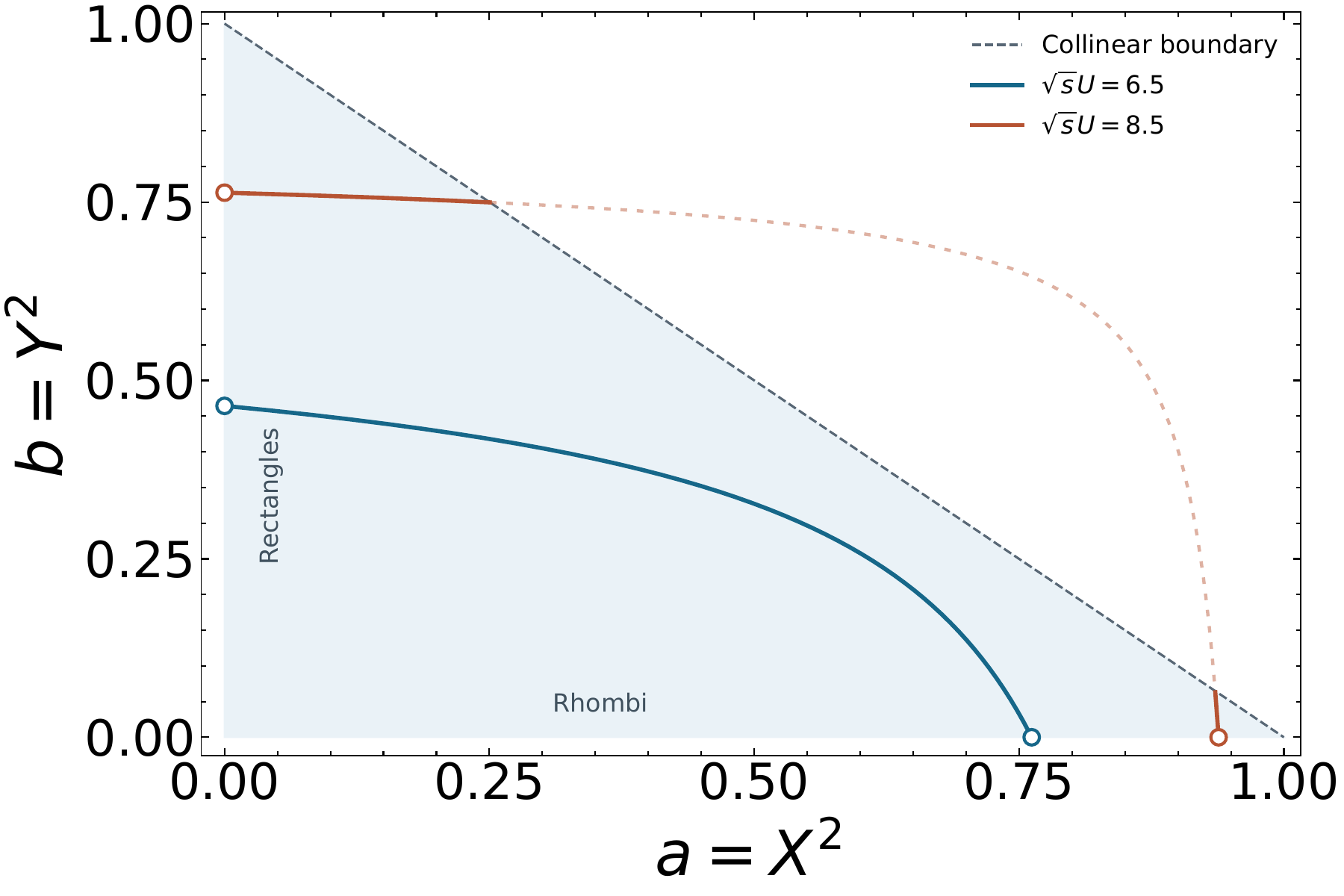}
\end{center}
\noindent\small Figure 5. Two levels of the invariant parallelogram
potential projected to \((a,b)=(X^2,Y^2)\). The shaded triangle is the
physical shape domain and the diagonal consists of collinear shapes.
The solid level arcs in this domain have an axis endpoint at a rectangle
or rhombus. Dotted portions show the continuation beyond the triangle.
The argument in Section~\ref{sec:parallelogram-orbits} applies at every
potential level.\normalsize

\section{Applications and outlook}\label{sec:applications}

Spacecraft formation flying raises a related question about which
geometries can be maintained during unpowered flight. NASA's
Magnetospheric Multiscale mission tracks the six pairwise separations
of its four spacecraft and uses predicted formation quality to plan
maintenance maneuvers~\cite{mmsformation}.

Distributed orbital computing gives a recent example in which both the
choice of orbit and the geometry within a cluster matter. Google's
Project Suncatcher considers a dawn--dusk Sun-synchronous orbit to
limit time in Earth's shadow. Its illustrative design places 81
solar-powered satellites in a compact formation at a mean altitude of
\(650\,\mathrm{km}\), with short distances between neighbors to support
high-bandwidth optical links. P\'enot and Balakrishnan study planar and
three-dimensional cluster layouts subject to minimum separation,
mutual shading, and inter-satellite line-of-sight
constraints~\cite{suncatcher,penotclusters}.

One possible extension of the derivative method is to compute
derivatives of the squared pairwise distances in Earth-centered
relative-motion equations. With rigorous bounds on Taylor remainders,
orbital perturbations, and initial-state uncertainty, these calculations
could be used to certify minimum separations and maximum ranges for
selected optical links throughout a prescribed coast interval.

\newpage
\appendix
\section{Exact numerator polynomials}\label{sec:polynomials}

For \(A(t)=\sum_{k=0}^{4}A_kt^k\) and
\(B(t)=\sum_{k=0}^{4}B_kt^k\), the coefficients are
\begin{center}
\small
\begin{tabular}{r r r}
\hline
\(k\)&\(A_k\)&\(B_k\)\\
\hline
4&468229768442932537107&5267706939917413941807\\
3&4836200788736419350528&20093448152609444579328\\
2&4277141608441499430192&18919558004835343063392\\
1&\(-8585492697706466230272\)&\(-5476073088150210281472\)\\
0&\(-8473493909824215175168\)&\(-9484666156041579347968\)\\
\hline
\end{tabular}
\end{center}
For \(C(t)=\sum_{k=0}^{6}C_kt^k\), the coefficients are
\begin{center}
\small
\begin{tabular}{r r}
\hline
\(k\)&\(C_k\)\\
\hline
6&1378478892213674646925694857510401\\
5&7186212698617216005782313081747456\\
4&9725086020873402449365621385960640\\
3&\(-645057387763061028559956553236480\)\\
2&\(-5825770931958533723116932977295360\)\\
1&455398685418791307848206207942656\\
0&1236317051920445582648519558168576\\
\hline
\end{tabular}
\end{center}
The exact coefficient lists, in descending powers, are also stored in
\texttt{rectangle\_certificate.json} and regenerated from Newton's
equations by the pilot script.